# The MOND research program: A white paper on status and prospects

MOND (Modified Newtonian Dynamics, or Milgromian Dynamics) posits that the mass discrepancies observed in galaxies and systems of galaxies are driven by new physics at low accelerations, below a new constant $a_0 \simeq 10^{-10}$ m s$^{-2}$, which appears in astronomical data with various different roles. The new physics may be modified gravity, modified inertia, or hybrid models where dark matter particles acquire MOND-like properties. MOND made a number of surprising, successful, a-priori predictions, such as the tight relations between the visible mass distribution and the observed dynamics of the diverse galaxy population at $z \simeq 0$, as well as the fast and early formation of galaxies and galaxy clusters at high $z$. This white paper reviews the successes, challenges, and prospects of the MOND research program. We discuss empirical tests of MOND across all relevant astrophysical systems, from small (Solar System, binary stars, globular clusters) through intermediate (galaxies, galaxy groups, galaxy clusters) to large (cosmology and the cosmic web) scales. We also discuss the theoretical progress in building relativistic MOND theories, some of which are able to reproduce the power spectrum of the cosmic microwave background and the linear matter power spectrum in cosmology. Finally, we discuss progress and prospects in performing N-body and hydrodynamical simulations in MOND. The MOND research program has been remarkably fruitful to date, and provides ample opportunity for future development.

**General coordinator:** Federico Lelli[1, 2, 3]

**Section coordinators:** Luc Blanchet[4], Françoise Combes[5, 6], W. J. G. de Blok[7, 8, 9], Harry Desmond[10], Antonaldo Diaferio[11, 12, 13], Benoit Famaey[14], Jonathan Freundlich[14], Stacy McGaugh[15], Mordehai Milgrom[16], Tobias Mistele[17], Marcel S. Pawlowski[18, 19, 20]

**Contributors:** Elena Asencio[21], Will Barker[22], Michal Bílek[23], Anthony G. A. Brown[24], Graeme Candlish[25], Kyu-Hyun Chae[26], Øyvind Christiansen[22], Pierfrancesco Di Cintio[27, 2, 28], Francis Duey[15], Amel Durakovic[29], Stephan W. H. Eijt[30], Stefano Ettori[31, 32], Eanna Flanagan[33], Hosein Haghi[34, 21, 35], Christopher Harvey-Hawes[36], Akram Hasani Zoonozi[34, 21], Konstantin Haubner[9, 2, 37], Aurelien Hees[38], Xavier Hernandez[39], Michael Hilker[40], Zichen Hua[41], Mark Huisjes[42], Mariana P. Júlio[20, 43], Jamie Kanehisa[20, 43], Tahere Kashfi[44], Anastasiia Lazutkina[45], Steffen Mieske[46], Cezary Migaszewski[47], Giacomo Monari[14], Oliver Müller[48], Srikanth Nagesh[48], Roman Nagy[49], Luisa Ostorero[11, 12, 50], Jan Pflamm-Altenburg[21], Tom Richtler[51], Nikolaos Samaras[52, 53], Emeric Seraille[54, 4], Sofia L. Splawska[55], Will Sutherland[56], Yong Tian[57], Andreea Varasteanu[58], Paul M. Visser[59], David M. J. Vokrouhlický[22, 60], Richard Woodard[61]

**Endorsers:** Magda Arnaboldi[40], Indranil Banik[10], Giacomo Beccari[40], David Benisty[62], Olivier Bienaymé[14], Celine Boehm[63, 64], Katherine Brown[65], Jean-Philippe Bruneton[66], Dmitry Budker[67, 68, 69, 70], Martin Bureau[58], Mariano Cadoni[1, 71], Marco Castellano[72], Laurent Chemin[14], Lodovico Coccato[40], Edvige Corbelli[2], Cédric Deffayet[54], Nathan Deg[73], Shantanu Desai[74], Francesco D'Eugenio[75, 76], Robin Eappen[21, 77], Riano Giribaldi[2], Andrea Giusti[78, 32], Anaelle Halle[5], Lavinia Heisenberg[79], Rodrigo Ibata[14], Lorenzo Iorio[80], Gyulia I. G. Józsa[81, 82], Justin Khoury[83], Marie Korsaga[84], Pavel Kroupa[21, 52], Pengfei Li[85], Martín López Corredoira[86, 87], Mario Mateo[88], Harsh Mathur[89], Emiliano Merlin[90], J. Christopher Mihos[15], David Nesvorny[91], Carlo Nipoti[78], Tom Oosterloo[7, 8], Padelis Papadopoulos[92, 93], Charalambos Pittordis[56], Lorenzo Pizzuti[94], Anastasia Ponomareva[58, 95], Marina Rejkuba[40], Annie C. Robin[96], Mahmood Roshan[44], Ippocratis Saltas[22], Srdjan Samurović[23], Subir Sarkar[97], Riccardo Scarpa[86], James Schombert[98], Paolo Serra[3], Francesco Shankar[99], Gauri Sharma[14], Paul Shepherd[56], Constantinos Skordis[22, 58], Amidou Sorgho[84], Kristine Spekkens[73], Nathaniel Starkman[89, 100], Salvatore Taibi[48], Guillaume Thomas[87, 86], Paolo Tozzi[2], Thijs van der Hulst[8], Erik Verlinde[101], Jenny Wagner[102], Arne Wickenbrock[67, 68, 69], Xufen Wu[103, 104], Hongsheng Zhao[105, 103, 106], Tom Zlosnik[107]

---

**Affiliations:**

[1] Dipartimento di Fisica, Università di Cagliari, Cittadella Universitaria, 09042, Monserrato, Italy

[2] INAF, Osservatorio Astrofisico di Arcetri, Largo Enrico Fermi 5, 50125, Firenze, Italy

[3] INAF, Osservatorio Astronomico di Cagliari, Via della Scienza 5, 09047, Selargius, Italy

[4] GRECO, Institut d'Astrophysique de Paris, UMR 7095, CNRS, Sorbonne Université, 98bis boulevard Arago, 75014 Paris, France

[5] Observatoire de Paris, LUX, CNRS, PSL Université, Sorbonne Université, 75014, Paris, France

[6] Collège de France, 11 Pl. Marcelin Berthelot, 75231 Paris

[7] Netherlands Institute for Radio Astronomy (ASTRON), Oude Hoogeveensedijk 4, 7991 PD Dwingeloo, The Netherlands

[8] Kapteyn Astronomical Institute, University of Groningen, PO Box 800, 9700 AV Groningen, The Netherlands

[9] Department of Astronomy, University of Cape Town, Private Bag X3, 7701 Rondebosch, South Africa

[10] Institute of Cosmology and Gravitation, University of Portsmouth, Dennis Sciama Building, Portsmouth PO1 3FX, UK

[11] Dipartimento di Fisica, Università degli Studi di Torino, Via P. Giuria 1, 10125, Torino, Italy

[12] INFN, Sezione di Torino, Via P. Giuria 1, 10125, Torino, Italy

[13] Accademia delle Scienze di Torino, via Maria Vittoria 3, 10123 Torino, Italy

[14] Université de Strasbourg, CNRS, Observatoire astronomique de Strasbourg, UMR 7550, 67000 Strasbourg, France

[15] Department of Astronomy, Case Western Reserve University, 10900 Euclid Avenue, Cleveland, OH 44106, USA

[16] Department of Particle Physics and Astrophysics, Weizmann Institute, Rehovot 7610001, Israel

[17] Max Planck Institute for Extraterrestrial Physics, Giessenbachstrasse 1, 85748 Garching, Germany

[18] Department of Physics, Chemistry and Pharmacy, University of Southern Denmark, Campusvej 55, 5230, Odense, Denmark

[19] Danish Institute for Advanced Study (DIAS), Fioniavej 34, 5230 Odense, Denmark

[20] Leibniz-Institut für Astrophysik Potsdam (AIP), An der Sternwarte 16, 14482 Potsdam, Germany

[21] Helmholtz Institut für Strahlen und Kernphysik, Universität Bonn, Nussallee 14-16, 53115 Bonn, Germany

[22] CEICO, Institute of Physics of the Czech Academy of Sciences, Na Slovance 1999/2, 182 00, Prague, Czechia

[23] Astronomical Observatory of Belgrade, Volgina 7, 11060 Belgrade, Serbia

[24] Leiden Observatory, Leiden University, Einsteinweg 55, 2333 CC Leiden, The Netherlands

[25] Instituto de Física y Astronomía, Universidad de Valparaíso, Avda. Gran Bretana 1111, 2340000 Valparaíso, Chile

[26] Department of Physics and Astronomy, Sejong University, 209 Neungdong-ro Gwangjin-gu, Seoul 05006, Republic of Korea

[27] Istituto dei Sistemi Complessi, Consiglio Nazionale delle Ricerche, Via Madonna del Piano 17, Sesto Fiorentino, 50019, Italy

[28] INFN, Sezione di Firenze, Via G. Sansone 1, Sesto Fiorentino, 50019, Italy

[29] University of Sarajevo (UNSA), Faculty of Science, Zmaja od Bosne 33-35, 71000 Sarajevo, Bosnia and Herzegovina

[30] Department of Radiation Science and Technology, Applied Sciences, Delft University of Technology, Mekelweg 15, 2629 JB Delft, The Netherlands

[31] INAF, Osservatorio di Astrofisica e Scienza dello Spazio, via Piero Gobetti 93/3, 40129 Bologna, Italy

[32] INFN, Sezione di Bologna, viale Berti Pichat 6/2, 40127 Bologna, Italy

[33] Department of Physics, Cornell University, Ithaca, NY 14853, USA

[34] Department of Physics, Institute for Advanced Studies in Basic Sciences (IASBS), PO Box 11365-9161, Zanjan, Iran

[35] School of Astronomy, Institute for Research in Fundamental Sciences (IPM), PO Box 19395 - 5531, Tehran, Iran

[36] Center for Theoretical Physics, Polish Academy of Sciences, Al. Lotników 32/46, 02-668 Warsaw, Poland

[37] Dipartimento di Fisica e Astronomia, Università degli Studi di Firenze, Via G. Sansone 1, 50019 Sesto Fiorentino, Firenze, Italy

[38] LTE, Observatoire de Paris, Université PSL, Sorbonne Université, Université de Lille, LNE, CNRS 61 Avenue de l'Observatoire, 75014 Paris, France

[39] Universidad Nacional Autónoma de México, Instituto de Astronomía, A. P. 70-264, 04510, CDMX, México

[40] European Southern Observatory, Karl-Schwarzschild-Strasse 2, 85748 Garching, Germany

[41] Astronomisches Rechen-Institut, Zentrum für Astronomie der Universität Heidelberg, Mönchhofstrasse. 12-14, 69120 Heidelberg, Germany

[42] CSG De Goudse Waarden Lyceum, Heemskerkstraat 105, 2805SN Gouda

[43] Institut für Physik und Astronomie, Universität Potsdam, Karl-Liebknecht-Strasse 24/25, 14476 Potsdam, Germany

[44] Department of Physics, Faculty of Science, Ferdowsi University of Mashhad, P.O. Box 1436, Mashhad, Iran

[45] Interdisciplinary Centre for Science and Technology Studies (IZWT), University of Wuppertal, Gaussstrasse 20, Wuppertal 42103, Germany

[46] European Southern Observatory, Alonso de Cordova 3107, Vitacura, Santiago, Chile

[47] Studiolo Continuum, Koobrzeg, Poland

[48] Institute of Physics, Laboratory of Astrophysics, Ecole Polytechnique Fédérale de Lausanne (EPFL), 1290 Sauverny, Switzerland

[49] Faculty of Mathematics, Physics, and Informatics, Comenius University, Mlynská dolina, 842 48 Bratislava, Slovakia

[50] INAF, Osservatorio Astrofisico di Torino, Via Osservatorio 20, 10025 Pino Torinese, Italy

[51] Departamento de Astronomía, Universidad de Concepción, Barrio Universitario s/n, Concepción, Chile

[52] Astronomical Institute, Faculty of Mathematics and Physics, Charles University, V Holešovičkách2, 180 00 Praha 8, Czech Republic

[53] Department of Physics, University of Ottawa, Ottawa, Canada K1N 6N5

[54] Laboratoire de Physique de l'École normale supérieure, ENS, Université PSL, CNRS, Sorbonne Université, Université Paris Cité, 75005 Paris, France

[55] McWilliams Center for Cosmology and Astrophysics, Department of Physics, Carnegie Mellon University, Pittsburgh, PA 15213, USA

[56] Astronomy Unit, School of Physical and Chemical Sciences, Queen Mary University of London, Mile End Road, London E1 4NS, UK

[57] Department of Physics, National Central University, Taoyuan 320317, Taiwan

[58] Sub-department of Astrophysics, Department of Physics, Denys Wilkinson Building, University of Oxford, Keble Road, Oxford, OX1 3RH, UK

[59] Delft Institute of Applied Mathematics, Delft University of Technology, Mekelweg 4, 2628 CD Delft, The Netherlands

[60] Institute of Theoretical Physics, Faculty of Mathematics and Physics, Charles University, V Holešovičkách 747/2, 180 00 Prague 8, Czechia

[61] Department of Physics, University of Florida, Gainesville, FL 32611, USA

[62] Department of Physics, Faculty of Exact Sciences, Bar-Ilan University Ramat-Gan, 5290002 Israel

[63] School of Physics, The University of Sydney and ARC Centre of Excellence for Dark Matter Particle Physics, NSW 2006, Australia

[64] The University of Edinburgh, School of Physics and Astronomy, EH9 3FD Edinburgh, UK

[65] Physics Department, Hamilton College, 198 College Hill Road, Clinton, NY 13323, USA

[66] LIED, CNRS UMR 8236, Université Paris Cité, F-75013 Paris, France

[67] Helmholtz-Institut Mainz, 55099 Mainz, Germany

[68] Johannes Gutenberg-Universität Mainz, 55128 Mainz, Germany

[69] GSI Helmholtzzentrum für Schwerionenforschung GmbH, 64291 Darmstadt, Germany

[70] Department of Physics, University of California, Berkeley, California 94720-7300, USA

[71] INFN, Sezione di Cagliari, Cittadella Universitaria, 09042 Monserrato, Italy

[72] INAF, Osservatorio Astronomico di Roma, Via Frascati 33, 00078 Monte Porzio Catone, Rome, Italy

[73] Department of Physics, Engineering Physics, and Astronomy, Queen's University, Kingston ON K7L 3N6, Canada

[74] Department of Physics, IIT Hyderabad, Kandi, Telangana-502284, India

[75] Kavli Institute for Cosmology, University of Cambridge, Madingley Road, Cambridge CB3 0HA, UK

[76] Cavendish Laboratory, Astrophysics Group, University of Cambridge, 19 JJ Thomson Avenue, Cambridge CB3 0HE, UK

[77] Department of Surface and Plasma Science, Faculty of Mathematics and Physics, Charles University, V Holešovičkách 2, 180 00 Prague 8, Czech Republic

[78] Dipartimento di Fisica e Astronomia “Augusto Righi”, Alma Mater Studiorum Università di Bologna, via Go-

betti 93/2, 40129 Bologna, Italy

[79] Institut für Theoretische Physik, Ruprecht-Karls-Universität Heidelberg, Philosophenweg 16, 69120 Heidelberg, Germany

[80] Ministero dell'Istruzione e del Merito, Viale Unità di Italia 68, 70125 Bari, Italy

[81] Max-Planck-Institut für Radioastronomie, Auf dem Hügel 69, 53121 Bonn, Germany

[82] Centre for Radio Astronomy Techniques and Technologies (RATT), Department of Physics and Electronics, Rhodes University, Makhanda, EC, South Africa

[83] Center for Particle Cosmology, Department of Physics and Astronomy, University of Pennsylvania, 209 South 33rd St, Philadelphia, PA 19104, USA

[84] Instituto de Astrofísica de Andalucía (CSIC), Glorieta de la Astronomía s/n, 18008 Granada, Spain

[85] School of Astronomy and Space Science, Nanjing University, Nanjing, Jiangsu 210023, People's Republic of China

[86] Instituto de Astrofísica de Canarias, C/ Vía Láctea s/n, 38205 La Laguna, Tenerife, Spain

[87] Universidad de La Laguna, Dpto. de Astrofísica, 38206, La Laguna, Tenerife, Spain

[88] Department of Astronomy, University of Michigan, 1085 S. University Avenue, Ann Arbor, MI 48109, USA

[89] Physics Department, Case Western Reserve University, 10900 Euclid Avenue, Cleveland, OH 44106, USA

[90] INAF, Osservatorio Astronomico di Padova, Vicolo dell'Osservatorio 5, 35122 Padova, Italy

[91] Department of Space Studies, Southwest Research Institute, 1301 Walnut St., Suite 400, Boulder, 80302, CO, USA

[92] Department of Physics, Aristotle University of Thessaloniki, Thessaloniki 54124, Greece

[93] Research Center for Astronomy, Academy of Athens, Soranou Efesiou 4, 11527 Athens, Greece

[94] Dipartimento di Fisica “G. Occhialini”, Università degli Studi di Milano Bicocca, Piazza della Scienza 3, 20126 Milano, Italy

[95] Centre for Astrophysics Research, School of Physics, Astronomy and Mathematics, University of Hertfordshire, College Lane, Hatfield, AL10 9AB, UK

[96] Université Marie et Louis Pasteur, CNRS, Observatoire des Sciences de l'Univers THETA Franche-Comté Bourgogne, Institut UTINAM, Observatoire de Besançon, BP 1615, 25010 Besançon Cedex, France

[97] Rudolf Peierls Centre for Theoretical Physics, University of Oxford, Parks Road, Oxford OX1 3PU, United Kingdom

[98] Department of Physics and Astronomy, University of Oregon, Eugene, OR 97403, USA

[99] School of Physics and Astronomy, University of Southampton, Highfield, Southampton SO17 1BJ, UK

[100] MIT Kavli Institute for Astrophysics and Space Research, Massachusetts Institute of Technology, Cambridge, MA 02139, USA

[101] Institute for Theoretical Physics, University of Amsterdam, Science Park 904, 1098 XH, Amsterdam, The Netherlands

[102] Helsinki Institute of Physics, P.O. Box 64, 00014 University of Helsinki, Finland

[103] Department of Astronomy, University of Science and Technology of China, CAS Key Laboratory for Research in Galaxies and Cosmology, Hefei 230026, China

[104] School of Astronomy and Space Science, University of Science and Technology of China, Hefei 230026, China

[105] Astrophysics Group, Imperial College London, Blackett Laboratory, Prince Consort Road, London SW7 2AZ, United Kingdom

[106] Institute for Advanced Study in Physics, Zhejiang University, Hangzhou 310058, China

[107] Institute of Theoretical Physics and Astrophysics, Faculty of Mathematics, Physics and Informatics, University of Gdańsk, 80-308 Gdańsk, Poland

# Contents

# 1 Introduction

**Coordinators:** Stacy McGaugh & Mordehai Milgrom

## 1.1 Basics of MOND

**Contributors:** Stacy McGaugh, Federico Lelli, Mordehai Milgrom, Anastasiia Lazutkina, Harry Desmond, Yong Tian

One of the most compelling, long-standing problems in physics is that of the missing mass. A broad array of astronomical observations indicate the need of additional mass or additional gravity to explain a variety of phenomena, such as the internal dynamics of galaxies and galaxy systems [1], the observed strength of gravitational lensing [2], the properties of the cosmic microwave background [3], and the evolution of the Universe as a whole [4]. These mass discrepancies are usually interpreted as requiring the existence of some novel form of non-baryonic dark matter (DM) [5, 6]. However, they could also be an indication of new dynamics, modifying Newtonian dynamics (ND) and general relativity (GR) at the relevant scales, without invoking DM.

Among the various ideas that extend dynamical theory beyond ND and GR, the most predictively successful hypothesis is MOND. The term MOND was originally introduced to stand for Modified Newtonian Dynamics [7–9], but it has become common to use it also for Milgromian dynamics in analogy to ND. Reviews of MOND can be found in Refs. [10–19].

This sub-section describes the basics of MOND and the current status of observational tests, while Sect. 1.2 review non-relativistic (NR) MOND theories, which represent the target weak-field regime of more fundamental relativistic theories. Subsequent sections detail future prospects to observationally test and theoretically develop the MOND paradigm. In particular, Sect. 2 describes tests in galaxies using mass models (Sect. 2.1) in conjunction with gas kinematics (Sect. 2.2), stellar kinematics (Sect. 2.3), and gravitational lensing (Sect. 2.4), as well as the privileged case of our own Galaxy (Sect. 2.5). Sect. 3 describes tests in galaxy systems, namely galaxy groups (Sect. 3.1) and galaxy clusters (Sect. 3.2), including possible solutions to the residual MOND mass discrepancy in clusters (Sect. 3.3). Sect. 4 describes tests on small scales, which have both advantages and disadvantages (Sect. 4.1); these scales include the Solar System (Sect. 4.2), wide binary stars (Sect. 4.3), and star clusters (Sect. 4.4). Tests on cosmological scales require the development of a full-fledged relativistic MOND theory; several possibilities are reviewed in Sect. 5. Next, Sect. 6 describes the use of state-of-the-art numerical codes (Sect. 6.1) to perform MOND simulations on the scales of galaxies (Sect. 6.2), galaxy groups and clusters (Sect. 6.3), and the whole Universe (Sect. 6.4). Finally, Sect. 7 provides a brief epilogue.

### 1.1.1 Empirical roots of MOND

New paradigms that radically depart from established ones are often launched by some new, unexpected, experimental or observational regularities. Keplers laws led to ND. The black-body spectrum, the photoelectric effect, and the Balmer spectrum of Hydrogen led to quantum theory. Such observed regularities — which may originally concern only limited circumstances, or may not be so clear-cut — may then be elevated by the new paradigm to a status of a law of general validity. However, the paradigm itself attains a much wider scope than the regularity that launched it, in describing a much larger variety of phenomena and in predicting additional, unsuspected laws and regularities. For example, ND predicted the dependence of Kepler's constant on the mass of the central star. Bohr's theory, launched by the Hydrogen spectrum, lead to predictions of spectra of other Hydrogen-like ions, including the dependence on the central charge, and beyond.

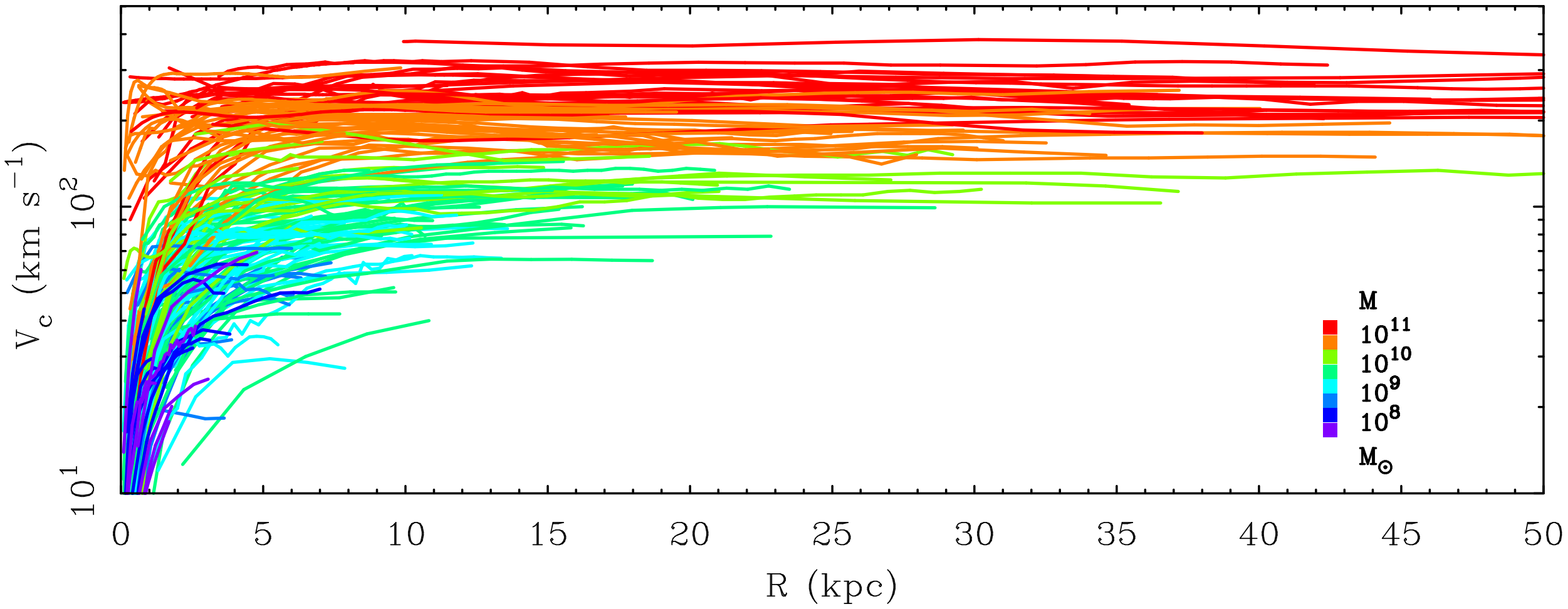

**Figure 1:** Rotation curves of nearby galaxies, illustrating their well-established proclivity to become flat at large radii (data from [20]). This behavior persists as far as has been observed, and is clearly in excess of what can be explained by ND with the visible stars and gas. Even so, there are clear empirical indications of a close connection between baryons and kinematics. For example, fast rotators have a higher baryonic mass (color coding).

A foundational observation leading to the emergence of the mass discrepancy problem in the 1970s and 1980s is the propensity for the rotation curves of galaxies to become asymptotically flat (Fig. 1), with the rotation speed $V_{\rm c}$ becoming approximately constant, $V_{\rm c}(R) \approx V_{\rm f}$, at large $R$. This behavior is observed both in optical data of ionized gas, typically probing until the edge of the stellar component [21–23], and in radio data of atomic gas, usually extending to much larger radii [24–26]. The flat rotation curves of bright spiral galaxies can be explained in ND without DM [27, 28], but only over a limited radial range. Clear evidence of an anomaly in the outer regions emerged when galaxies were systematically probed with radio interferometric observations [29–32]. The flatness of rotation curves was the initial inspiration for MOND, and MOND raised it to its cornerstone axiom, stating that the asymptotic flatness of the rotation curves of isolated galaxies is exact and universal.

Flat rotation curves are a law of nature within MOND, but not within the DM paradigm. In principle, it is possible to recover flat rotation curves by adding a DM halo with an appropriate volume density profile $\rho_{\rm DM}(r)$ that has (at least) two fitting parameters: a characteristic length $r_{\rm h}$ and a characteristic density $\rho_{\rm h}$. If we assume that $\rho_{\rm DM}(r) \propto r^{-2}$ at $r \gg r_{\rm h}$, then flat rotation curves at large radii are recovered by construction [30], albeit at the cost of an enclosed mass that diverges linearly with radius. Even with such an ansatz, flat rotation curves are not a natural outcome of disk-plus-halo models because the visible mass dominates in the inner parts of bright spirals, so the free parameters ($r_{\rm h}$, $\rho_{\rm h}$) need to be fine-tuned for each galaxy such that the declining contribution of the visible mass is precisely compensated by the rising contribution of the DM halo to keep $V_{\rm c}(r) = \text{const}$ [31]. Historically, this fine-tuning problem is referred to as the “disk-halo conspiracy”. A natural explanation for these observations does not emerge from cosmological structure formation simulations because DM halos are not found to follow a density profile $\propto r^{-2}$ out to very large radii. Instead, $\rho_{\rm DM}(r) \propto r^{-3}$ is predicted [33], implying a declining rotation curve before the virial radius of the DM halo.

The advent of MOND may be likened to the discovery of Kepler's laws combined with the advent of Newton's dynamics (e.g., $F = ma$), since it went beyond pinpointing known regularities to suggest a theoretical framework that made further predictions. Indeed, Kepler's laws in themselves do not make further predictions, not even for other solar-system phenomena, such as hyperbolic, unbound orbits. Only ND allowed us to make further predictions. Similarly, the flat rotation curves of some galaxies, in themselves, do not make any predictions, not even concerning the flatness of the rotation curves of other galaxies, to say nothing of predictions that are more removed, such as of motions on noncircular orbits. MOND allowed making further predictions, many of which have been later corroborated, as we detail in this section.

Many of these predictions were made already in the papers that first introduced MOND [7–9]. Notable among these is the prediction of large mass anomalies in low-surface-density galaxies, a class of objects that was not well-known at the time. More generally, a MOND theory can be used to predict the kinematics of any gravitational system in equilibrium solely from the observed mass distribution. The rest of this section is a succinct account of the basics of MOND and of its many ramifications and predictions.

### 1.1.2 Newtonian and deep-MOND regimes

There are many ways to modify ND so as to predict asymptotically flat rotation curves, e.g., by modifying ND at large distances introducing a length constant, $l_0$, and positing a force law $F = GM/Rl_0$ for $R \gg l_0$, or by modifying ND appropriately at low frequencies. MOND, however, noted that in the outer parts of galaxies the accelerations become small, so proposed a modification of ND at low accelerations. This necessitated introducing an acceleration constant, $a_0$, to serve both as the borderline acceleration between the Newtonian and the MOND regimes, and to enable dimensional consistency of deep-MOND relations with their Newtonian counterparts. Flat rotation curves with $V_c(R) = V_{\rm f}$ at large radii imply accelerations $a = V_{\rm f}^2/R$ that fall off as $R^{-1}$, while the acceleration predicted by Newtonian gravity far outside an observed gravitational mass, $M$, is $g_{\rm N} \simeq GM/R^2$, and falls off as $R^{-2}$. Comparing these two accelerations implies that in the asymptotically far regions

$$a = \sqrt{g_{\rm N}\, a_0}, \tag{1}$$

where some constant with the dimensions of acceleration, $a_0$, is indeed needed for dimensional reasons. This comparison in itself only defines $a_0$ for each galaxy separately; it does not require that $a_0$ is universal. But one of the crucial MOND propositions was that $a_0$ is a universal constant, common to all systems.

Equation (1), which describes the asymptotic part of rotation curves, is one relation describing dynamics in the deep-MOND limit (DML) of low accelerations ($a \ll a_0$). A more general definition of this limit will be described in Sect. 1.2.

As an important aside, note that in the common astrophysical jargon the term “baryonic mass” is often used for $M$. This is a misnomer that comes to distinguish it from DM; but $M$ should include masses that are not baryonic, such as electrons, pions, radiation, and black holes (BHs). To boot, the gravitational mass, $M$, of bound systems (such as neutron stars) is smaller than their baryonic mass, the difference being accounted for by their binding energy. In this paper, $M$ will stand for any type of mass that sources gravity in MOND, or in ND without the hypothetical DM.

The delineation between Newtonian and MOND regimes is illustrated by Fig. 2. While the Solar System and systems like close-binary stars that do not require DM are in the Newtonian regime, extragalactic systems that evince a mass discrepancy are not. Instead, they lie around, and to the left of the perpendicular line at $a_0$, a region that corresponds to $R \gtrsim r_{\mathrm{M}} \equiv \sqrt{GM/a_0}$, the MOND radius of the system. The scale $a_0$ is ubiquitous in the data (see Sect. 1.1.4 and Sect. 1.1.6).

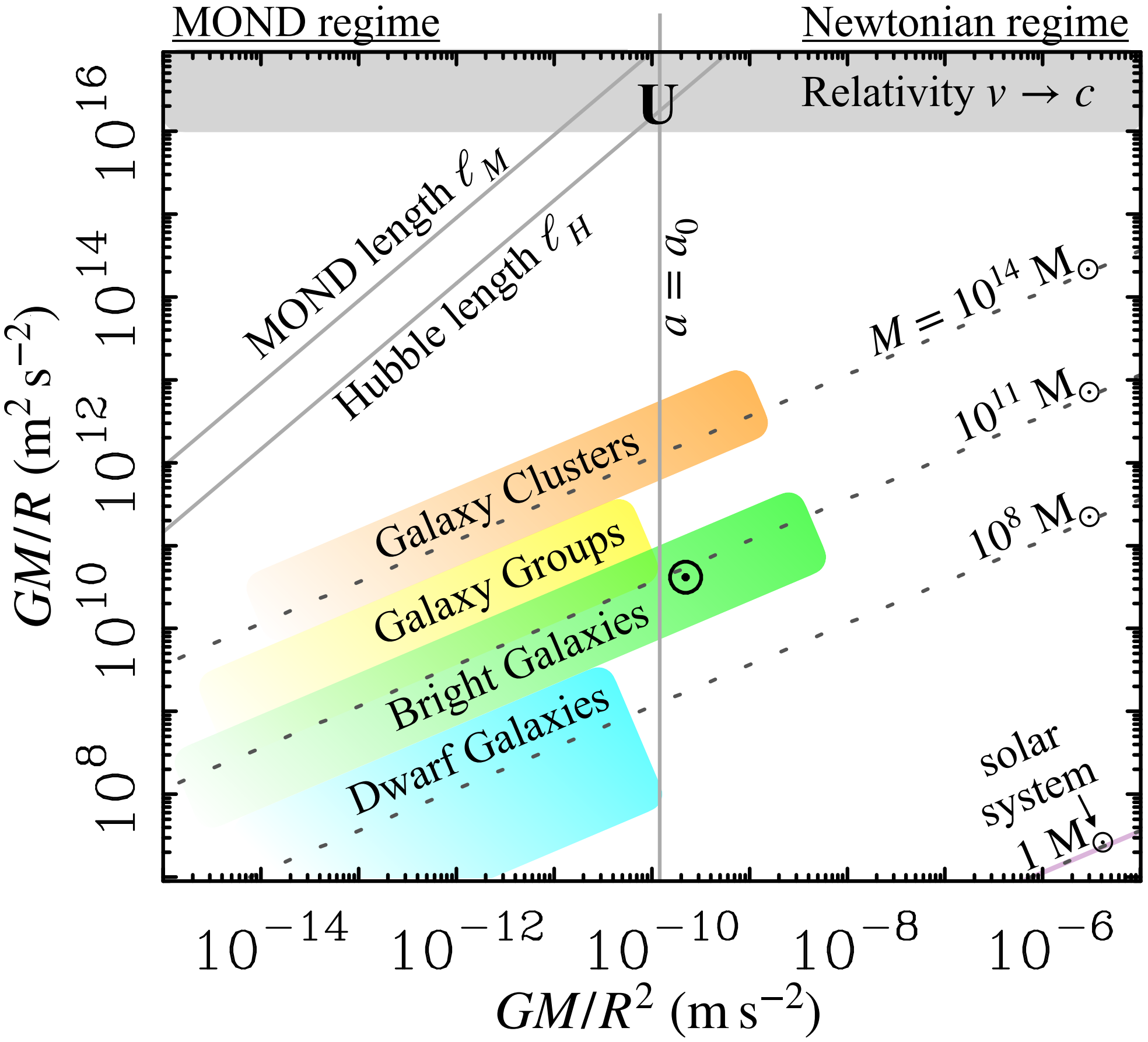

**Figure 2:** The characteristic Newtonian acceleration, $GM/R^2$, and Newtonian gravitational potential, $GM/R$, of some self-gravitating astrophysical systems over ten orders of magnitude. The vertical line at $a = a_0$ divides the MOND (left) and Newtonian (right) regimes. The diagonal lines show the Hubble length, $\ell_H \equiv c/H_0$, and the MOND length, $\ell_M \equiv c^2/a_0$. Dotted lines illustrate objects of various masses, as labeled. The locations of systems of interest are noted. Galaxy clusters and bright galaxies are frequently Newtonian in their central regions and transition to the MOND regime at larger radii. Galaxy groups and dwarf galaxies are often entirely in the MOND regime. The locus of orbits in the outer Solar System appears in the bottom right corner; the solar symbol near the center represents the Sun in our Galaxy. Relativistic effects become important near the top of the plot, the upper limit of which is $GM/R = c^2$. Compact systems like BHs and neutron stars fall off the right edge by many orders of magnitude. NR theories suffice to describe most of phenomena depicted here, with the exception of the Universe (**U**) as a whole which straddles the intersection of all regimes.

Figure 2 also shows where strong-field, relativistic effects are important (the grey band for $0.1c^2 \lesssim GM/R \lesssim c^2$). This regime is well removed from the MOND regime for systems that are small on cosmological scales. This clear separation of regimes follows from the “coincidence” whereby the MOND length approximately coincides in value with relevant cosmological lengths: the Hubble distance or the de Sitter radius associated with dark energy (DE, see the discussion around Eqs. (77) and (78) below). As a result, the only system for which both strong-field rela-tivity and MOND become relevant is the universe as a whole. Consequently, there is no conflict between the wealth of experimental data that corroborate GR [34] and the observational data that corroborate MOND in galactic systems (see the reviews listed above).

To properly address cosmology requires a relativistic theory that leads to MOND phenomenology in its NR limit, and that can also dispose of the need for DM in cosmology. There is also a need to describe relativistically weak-field phenomena, such as gravitational lensing by NR systems and gravitational-wave propagation away from compact objects. These should also be described by the weak-field limit of relativistic extensions of MOND theories. Such theories are discussed in Sect. 5.

In general, a NR MOND theory is one that satisfies certain basic postulates. These are detailed in Sect. 1.2. The main ones are: (1) In NR physics, there is a new fundamental constant with dimensions of acceleration, $a_0$. (2) Newtonian physics is restored at accelerations much larger that $a_0$. (3) The equations of motions for NR gravitational systems become scale invariant (SI) at accelerations much lower than $a_0$, that is, invariant under $(t, r) \rightarrow (\lambda t, \lambda r)$. As discussed in Sect. 1.2, these postulates are supplemented by requirements from the weak-field limit of relativistic theories, for example to ensure correct gravitational lensing, which still probes NR systems albeit with relativistic probes. Existing NR MOND theories, such as AQUAL (aquadratic Lagrangian) [35] and QUMOND (quasi-linear MOND) [36], satisfy these requirements.

### 1.1.3 The algebraic MOND law and the interpolation function

MOND was propounded based on the observation that mass discrepancies appear at the outskirts of disk galaxies, where accelerations are low. It then generalized this to predict that such discrepancies should appear only, and always, when the absolute acceleration is below $a_0 \simeq 10^{-10}\ \mathrm{m\,s^{-2}}$, where Eq. (1) then describes the relation between the predicted MOND acceleration $a$ and the Newtonian gravitational acceleration $g_{\mathrm{N}}$. To obtain a working formula that applies to the full range of accelerations, low and high, an interpolating vectorial ansatz was proposed [7],

$$\mu(x)\, \mathbf{a} = \mathbf{g}_{\mathrm{N}}, \tag{2}$$

where $x = a/a_0$, and the interpolation function (IF) $\mu(x)$ smoothly joins the limits of high and low acceleration. Newtonian behavior is retained in the limit of high accelerations: $\mu(x) \rightarrow 1$ for $x \gg 1$. In the deep-MOND regime of low accelerations, $\mu(x) \rightarrow x$ for $x \ll 1$, restoring Eq. (1). The IF is not specified by the core tenets of MOND; only the limits of high and low acceleration are fundamental.

Ref. [7] dictated that Eq. (1) and Eq. (2) should be applied strictly to describe the motion of test particles (e.g., stars and gas) in the mean field of their mother system (e.g., a galaxy). This was because it was realized that applying it to the motion of the massive body as well would imply an asymmetry of the two-body force, leading to momentum nonconservation, and possible self acceleration (see also Ref. [37], and a reassessment of this in Ref. [38]). To be able to describe – on a par with ND – general gravitating systems, with proper conservation of momentum, energy, and angular momentum, several full-fledge theories have been propounded over the years, which are derived from an action with the appropriate spacetime symmetries. Examples of such NR theories are described in detail in Sect. 1.2.

For simplicity and in default of a more fundamental prescription, most such theories, including AQUAL and QUMOND, have followed the spirit of the interpolation scheme of Eq. (2). They introduce, by hand, a single IF of a single variable that interpolates between the Newtonian action and one that properly describes the DML. This same IF then necessarily governs all the predictions that such theories make. It is important to appreciate, however, that such an interpolation scheme is highly simplified. MOND theories could have rather different interpolating schemes, not even necessarily describable by simple interpolation at the level of the action. Discussion of caveats against taking the implications of such simplified schemes too far are discussed, e.g., in Refs. [13, 39, 40]. Nevertheless, the use of the IF does capture the salient implications and predictions of MOND, and is very useful in analyzing the data, as long as we appreciate its possible limitations.

Equation (2) can also be inverted to express the MOND acceleration in terms of the Newtonian acceleration [7], and be written as

$$\mathbf{a} = \nu(y)\,\mathbf{g}_{\rm N}, \tag{3}$$

where $y = g_{\rm N}/a_0$. In this approach, $\nu(y) \to 1$ for $y \gg 1$ and $\nu(y) \to y^{-1/2}$ for $y \ll 1$. The respective IFs are related as $\nu(y) = 1/\mu(x)$, with $x$ and $y$ related by $y = x\mu(x)$. Equations (2) and (3) are equivalent, but, if we view $\mathbf{a}$ as the kinetic acceleration, their different forms point to two distinct possible interpretations of MOND. The former points to modified inertia (MI), the latter points to modified gravity (MG). The current status and future prospects in constructing MI and MG theories are described in Sect. 1.2 and Sect. 5.

For practical purposes, such as predicting the dynamics of galaxies and galaxy clusters, several IFs have been used in the literature. A general family is given by [41]:

$$\mu_n(x) = \frac{x}{(1 + x^n)^{1/n}} \qquad \longleftrightarrow \qquad \nu_n(y) = \left(\frac{1}{2} + \frac{1}{2}\sqrt{1 + \frac{4}{y^n}}\right)^{1/n}. \tag{4}$$

where $n$ is a positive rational number. The case $n = 1$ is often referred to as the “simple” IF [42], while the case $n = 2$ as the “standard” IF because it has been historically used to predict and fit the rotation curves of galaxies [8, 43–45]. Another two families, which can be analytically expressed only in terms of $\nu(y)$, are given by [41]:

$$\nu_n(y) = \frac{1}{\sqrt{1 - e^{-y}}} + n e^{-y}, \tag{5}$$

and

$$\nu_n(y) = \frac{1}{\left(1 - e^{-y^n}\right)^{1/2n}} + \left(1 - \frac{1}{2n}\right) e^{-y^n}. \tag{6}$$

In particular, Eq. (6) with $n = 1/2$ has been used to describe the radial acceleration relation (RAR, see Sect. 1.1.4) and is sometimes referred to as the “RAR” IF.

There was no guarantee that the MOND algebraic law (Eqs. (2) and (3)) will work beyond predicting asymptotic flatness. Indeed, once written, the force law is highly restrictive, much as Newton’s inverse square law is in the Solar System. It is predictive and subject to stringent tests [10–13, 15–19, 46, 47].

### 1.1.4 Primary predictions

Most of the data that test MOND were obtained long after it was hypothesized. These are briefly summarized below; for now it suffices to note that there have been many observations that were uniquely predicted *a priori* by MOND. These observations were frequently surprising from the perspective of the DM paradigm [12, 16, 47], requiring *ad hoc* adjustments to be made after the fact. These seldom provide a satisfactory explanation for the observed phenomena [47].

MOND theories share many predictions that follow from only the basic tenets. We call these primary predictions. This applies to both MG and MI formulations of MOND. These predictions are fundamental to the paradigm.

In brief, the primary predictions include [48, 49]

- The mass discrepancy occurs around and below the acceleration $a_0$.

- Asymptotically flat rotation curves: $V_{\rm c}(R) \rightarrow V_{\rm f}$ as $R \rightarrow \infty$ (modifies Kepler's 3rd law).

- The Mass−Asymptotic-Speed Relation (MASR): $V_{\rm f} = (a_0 GM)^{1/4}$ (modifies the dependence of Kepler's constant on the central mass).

- A correlation between the rotation curve shape and baryonic mass surface density.

- The RAR, $a \approx \nu(g_{\rm N}/a_0)\, g_{\rm N}$, relating the kinematic acceleration, $a$, to the detailed distribution of mass encapsulated in the Newtonian acceleration $g_{\rm N}$.

- The Central Surface Density Relation (CSDR): the central dynamical surface density, $\Sigma_0^{\rm d}$, correlates with the central baryonic surface density, $\Sigma_0$, with $\Sigma_0^{\rm d} \approx \Sigma_0$, for $\Sigma_0 \gg \Sigma_{\rm M}$, and $\Sigma_0^{\rm d} \approx (\Sigma_0 \Sigma_{\rm M})^{1/2}$, for $\Sigma_0 \ll \Sigma_{\rm M}$.

- Enhanced disk stability below the critical MOND surface density, $\Sigma_{\rm M} = a_0/2\pi G$ (corresponding to the Freeman Limit).

- The deep-MOND virial theorem: $\langle v^2 \rangle \approx (a_0 GM)^{1/2}$ where $\langle v^2 \rangle$ is the 3D mean-square velocity.

We briefly discuss the observational status of each of these, in turn, as they motivate further consideration of the hypothesis [50].

**The mass discrepancy appears around the MOND acceleration constant:** MOND modifies the dynamics at and below an acceleration $a_0$. Thus, one should see the apparent need for DM set in at that scale. Moreover, much below $a_0$ the amplitude of the discrepancy should scale as $a_0/a$, increasing as the acceleration decreases. This is observed [51, 52].

An important corollary is that there should be no apparent need for DM at high accelerations. This does not need to be the case in DM theories. For example, N-body simulations in the cold dark matter (CDM) framework predict a dense cusp in the density profiles of DM halos [33] that is not observed [53–55]. This cusp-core problem occurs because CDM models predict accelerations in excess of $a_0$ [51], while low-surface-brightness (LSB) galaxies have accelerations less than $a_0$ everywhere, as correctly anticipated by MOND [12, 47, 56]. More generally, CDM halos are scale-free, so a physical scale like $a_0$ should not be present [57].

**Asymptotically flat rotation curves:** Perhaps the most iconic prediction of MOND is that the velocities of a test particle on an orbit (not necessarily circular) around an isolated mass, $M$, become independent of the orbital size for asymptotically large orbits. In other words, if $\mathbf{r}(t)$ is such an asymptotic orbit then $\lambda\mathbf{r}(t/\lambda)$ is also an orbit, larger by a factor $\lambda$; the velocity on the former at $\mathbf{r}$ is the same as that on the latter at $\lambda\mathbf{r}$. This is a primary prediction of MOND, which holds in any MOND theory [48]. It follows from only the basic MOND axioms (see Sect. 1.2). As a special case, this implies that the rotational speed for NR test bodies on a circular orbit becomes asymptotically independent of radius. The analog prediction for gravitational lensing is that the light-bending angle for gravitationally lensed photons becomes asymptotically independent of impact parameter. This follows from the requirement of SI of the weak-field limit of relativistic theories (see Ref. [58] and Sect. 1.2), and it implies that circular-velocity curves deduced from lensing should be asymptotically flat. The requirement of “correct lensing” listed in Sect. 1.2 implies that circular velocities deduced from lensing are not only asymptotically constant, but also attain the same value as deduced from direct measurements of rotational speeds.

As discussed above, the asymptotic flatness of rotation curves was built into MOND as a cornerstone axiom, so care must be taken in examining it as a test of MOND. Its role is similar to that of Kepler’s laws in ND. On the face of it, the validation of these laws may not be viewed as a triumph of ND because ND was constructed to reproduce them. However, Kepler’s laws, as available to Newton, concerned only the Solar System, and their accuracy was limited by the observations at the time. So the fact that they have been subsequently verified for other systems, and to much higher accuracy, is definitely a triumph of ND. The same development has occurred, and the same logic and conclusion apply, in the case of universal asymptotic flatness as a prediction of MOND.

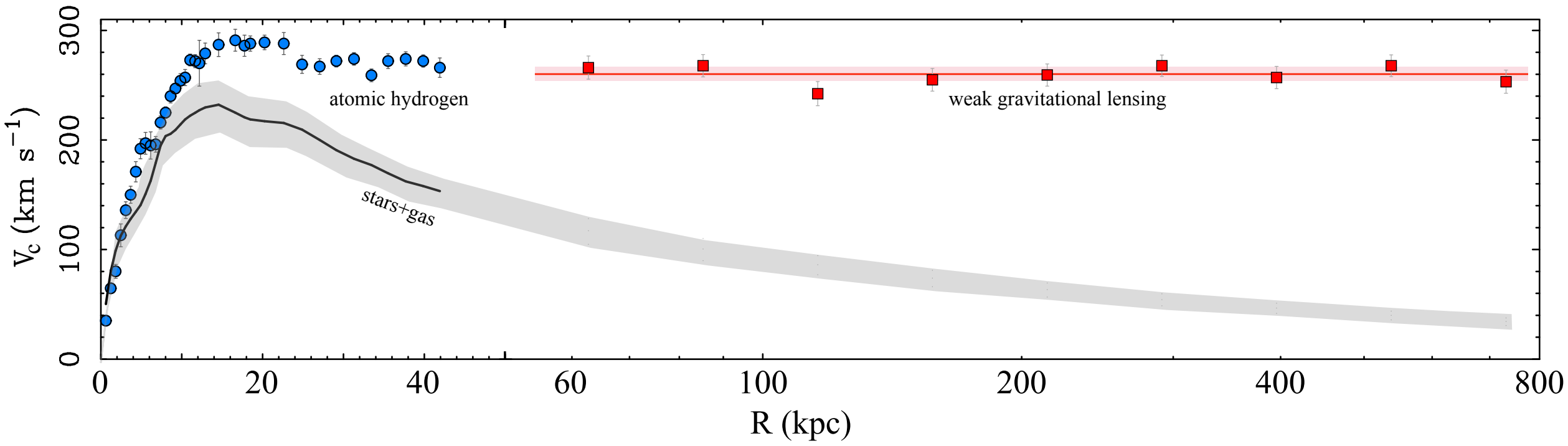

**Figure 3:** The rotation curve of UGC 11455 from 21 cm observations of the atomic gas (blue points, [59]) together with the Newtonian contribution of the observed stars and gas (black line, [20]). The grey band illustrates a 20% uncertainty in the stellar mass and extrapolates the baryonic mass ($2 \times 10^{11}\ \mathrm{M}_\odot$) to larger radii. Weak gravitational lensing observations of thousands of galaxies of similar mass (red points, [60]) trace the gravitational potential typical of isolated galaxies to much larger radii. The red line and band show the weighted average of the data and its uncertainty. The abscissa switches from linear to logarithmic at 50 kpc, the radius at which Fig. 1 ends.

In MOND, the extent of flatness is indefinite for an isolated system; otherwise, it will persist until the acceleration from external sources is not quite negligible compared to the internal acceleration of the galaxy under consideration [61–63] due to the external field effect (EFE, see Sect. 1.1.5). This is not the case in the DM paradigm, which generally predicts declining rotation curves at radii enclosing the bulk of the DM halo mass [33]. Consequently, probing increasingly larger radii offers a test of MOND and of DM (Fig. 3).

At present, the best probe of galaxies to large radii is weak gravitational lensing [64] (see Sect. 2.4). The rotation curves of isolated galaxies appear to remain flat to $\sim$Mpc scales [60] (Fig. 3). This is much farther out than was previously accessible with rotation curves. Whereas kinematic observations extend over tens of kpc, weak lensing probes an order of magnitude further out to hundreds of kpc. This corroborates the prediction that rotation curves remain flat, and does so well beyond the extent known when MOND was hypothesized. Moreover, this flatness persists beyond the notional virial radii of DM halos where a decline in $V_{\rm c}(R)$ should be observed [33].

**The mass–asymptotic speed relation:** MOND predicts a relation between the baryonic mass of an isolated system, $M$, and the value of the constant asymptotic rotation speed around it, $V_{\rm f}$,

$$V_{\rm f} = (a_0 G M)^{1/4}. \tag{7}$$

This simple equation contains four distinct predictions: (i) the relevant quantities to consider are only $V_{\rm f}$ and $M = M_\star + M_{\rm gas}$; (ii) the slope of the relation is 1/4; (iii) the normalization of the relation is $(a_0 G)^{1/4}$; (iv) there is no intrinsic scatter around the relation, so no other structural properties of the system (such as characteristic size or surface density) enters the relation. These predictions have been realized in the Baryonic Tully-Fisher Relation (BTFR) for rotating galaxies [65–69]. Hereafter, we use the historical term BTFR to refer to the empirical relation between baryonic mass and some velocity proxy in galaxies [70, 71], and the term MASR to indicate the specific MOND-predicted relation in Eq. (7), which is expected to apply to any “isolated” system (galaxies, galaxy groups, galaxy clusters) as long as $V_{\rm f}$ can be measured at large radii. Importantly, the MASR can be used to determine the value of $a_0$. Once $a_0$ is fixed using a given dataset (or a different MOND-predicted relation, see Sect. 1.1.6), Eq. (7) must apply to any other dataset.

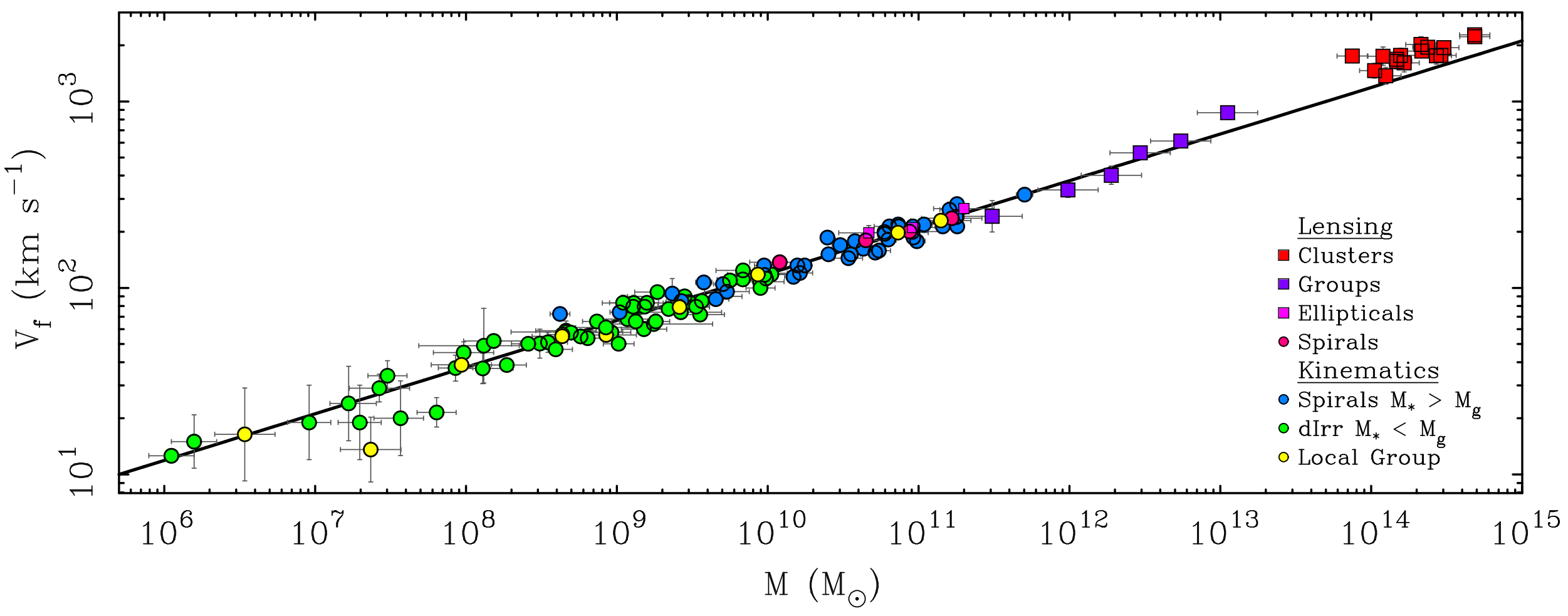

**Figure 4:** The MASR (also known as the BTFR). The data [72] represent systems where the flat circular speed has been traced to large radii by either gas kinematics or weak gravitational lensing, as noted in the inset. Rotating galaxies are depicted by circles and pressure-supported systems by squares. The line is the prediction of MOND (Eq. (7)). It has not been fit to these data.

The MASR predicted by MOND is in excellent agreement with the data for galaxies [65, 67] (see Sect. 2) and groups of galaxies [73–76] (see Sect. 3), over seven decades in mass (Fig. 4). The flat rotation speed is observed via gas kinematics [67, 77] or weak gravitational lensing [60, 72, 78] and the mass is the sum of observed gas and stellar masses. In galaxies, the gas mass [79] follows from the physics of the spin-flip transition of atomic hydrogen [80], while the stellar mass is estimated from the observed luminosity and stellar population models [81, 82] that are entirely independent of dynamical considerations. We simply plot the data: no fitting is involved.

The data for the most massive objects, rich clusters of galaxies, deviate from the predicted MASR. This goes in the sense that $V_{\rm f}$ is too high for the mass that meets the eye: MOND suffers a missing baryon problem in clusters [83–85]. This discrepancy and possible solutions are discussed at length in Sect. 3. In contrast, the cluster baryon fraction is in good agreement with the cosmic value expected in the ΛCDM paradigm, but this paradigm suffers from a missing baryon problem in all other systems [72]: it does not provide a satisfactory explanation of any of the non-cluster data in Figure 4 (see Sect. 1.1.8, Sect. 1.1.9, and Fig. 11). One must indulge in fine-tuning to match the baryon fractions of non-cluster systems in ΛCDM models by invoking baryonic feedback or other astrophysical effects [66, 72, 86, 87].

The data also pose a separate fine-tuning puzzle for any version of the DM paradigm, whether it is ΛCDM or not. In ND, the velocity depends on radius as well as mass. However, a dependence on radius is not observed: galaxies of the same mass but different size fall on the same MASR [67, 88–90]. Fine-tuning is required to accomplish this [47, 91]: The DM paradigm does not naturally predict the tight, radius-independent relation that is observed (Figure 4). MOND does.

**The inner shapes of rotation curves:** The flatness of rotation curves (Fig. 3) and the mass–asymptotic rotation speed relation (Fig. 4) reflect the global properties of galaxies. There is also information in the inner shapes of rotation curves. These vary systematically before becoming flat at large radii.

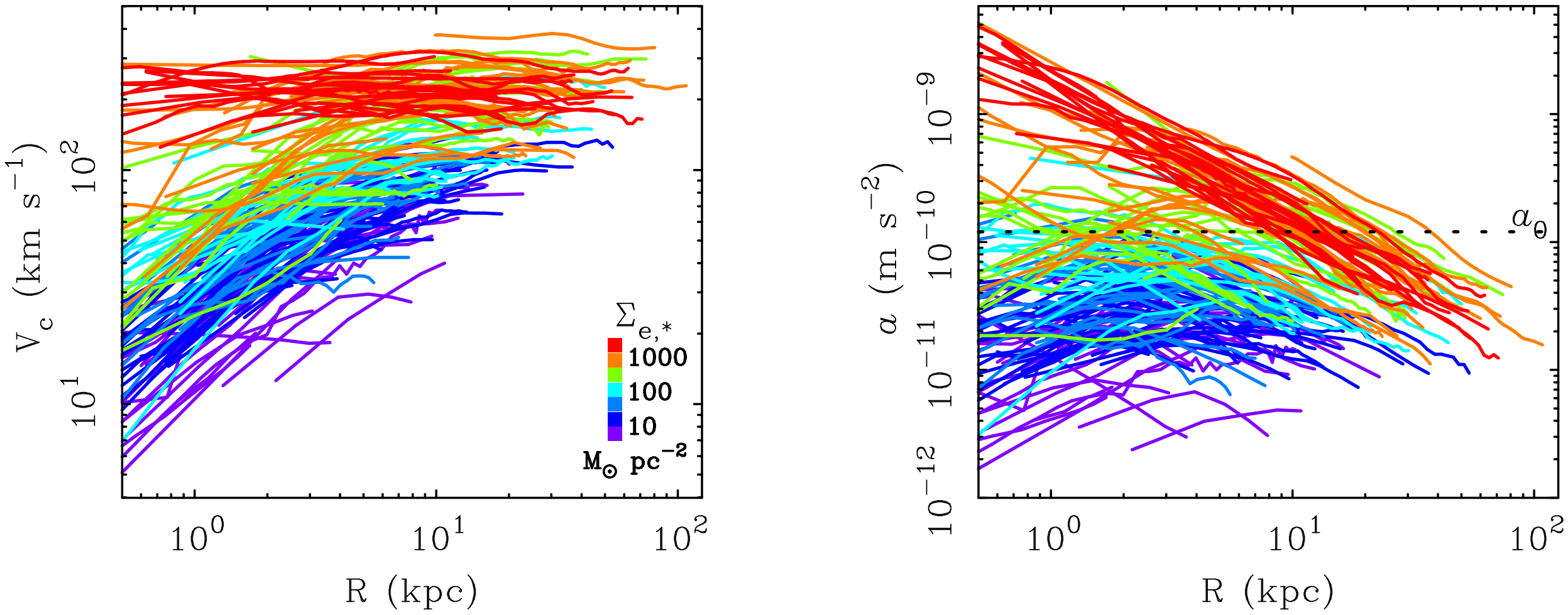

**Figure 5:** The rotation curves of galaxies in log-log space to emphasize their shapes (left) and the corresponding centripetal acceleration $a = V^2/R$ (right). The MOND acceleration $a_0$ is noted as the dotted line. The data [20] are the same as in Fig. 1 with galaxies color coded by their effective stellar surface density rather than mass. Reproduced from Ref. [47].

The shapes of rotation curves are observed to be intimately connected to the distribution of baryons (Fig. 5). High-surface-brightness (HSB) galaxies have rotation curves that rise steeply and flatten quickly, sometimes falling a bit to approach $V_{\rm f}$ from above. LSB galaxies have slowly rising rotation curves that gradually approach $V_{\rm f}$ from below. The variation in the inner rotation curve gradient correlates almost perfectly with surface brightness [92].

The centripetal acceleration also correlates with surface brightness (Fig. 5). HSB galaxies transition from the Newtonian regime in their inner regions to the MOND regime at large radii, while LSB galaxies are in the MOND regime at all radii. In the DM context, HSB galaxies are found to be baryon dominated in the inner parts while LSB galaxies are DM dominated everywhere. Nevertheless, the distribution of stars and gas is predictive of the observed dynamics in both galaxy types without reference to the DM that should dominate the mass budget.

The behavior of HSB galaxies corresponds to so-called maximum disk [30] in which stars dominate the mass budget at small radii and DM at large radii. This can be consistent with DM halos with low density cores, but conflicts with the dense, cuspy halos originally predicted within ΛCDM [33, 93]. It also contradicts the need to minimize the influence of the extent of the stellar mass discussed above in the context of the MASR where the total mass matters but its radius does not. More generally, there is no feature in the observed rotation curves of HSB galaxies that signals the transition from baryon-dominated to DM-dominated regions, giving rise to a fine-tuning problem that is historically referred to as “disk-halo conspiracy” [31].

The kinematic properties of LSB galaxies were largely unknown at the time that MOND was introduced [7]. Indeed, the vast majority of LSB galaxies had not yet been discovered; stellar disks were thought at that time to have a constant (high) surface brightness [94]. That LSB galaxies are inferred to be DM dominated is a consequence of their sub-$a_0$ accelerations (Fig. 5). MOND was the only paradigm to correctly predict [8] the observed behavior in advance [95].

Once written, modified force laws such as Eq. (2) make unique and inflexible predictions: the dynamics must follow from the observed mass distribution. The rainbow variation in Fig. 5 is the signature of MOND [8]. This is not anticipated in the DM paradigm, in which the dynamics should be driven by the DM, which need not correlate with the surface density of the baryons. The problem is summarized in Ref. [96], who note that “the luminous mass dominates the gravitational potential in the central regions, even in LSB dwarf galaxies.” This is a natural inference from the kinematic data, but stands in stark contrast to the stellar masses obtained from the photometry of LSB galaxies [82, 97], which are far too small to dominate the gravitational potential, even at small radii [53, 98]. This long-standing contradiction [89] to the conventional DM picture can only be reconciled by invoking artificially high stellar mass-to-light ratios [47, 99] or disregarding the obvious implications of the kinematic data as expressed by Ref. [96] and illustrated in Fig. 5.

**The radial acceleration relation:** MOND predicts a relation (Eqs. (2) and (3)) between the observed kinematic acceleration, $a$, at a given radius and that predicted in ND by the observed distribution of baryons, $g_{\rm N}$, at the same radius [7]. These accelerations are measured independently: $a = V_{\rm c}^2/R$ is the centripetal acceleration indicated by some kinematic tracer, while $g_{\rm N}$ follows from the solution of the Poisson equation given the observed mass distribution (see Sect. 2 for details). For example, in galaxies, the Poisson equation must be solved numerically to account for the specific geometry (e.g., the disk thickness) and the specific features observed in each individual system (e.g., “bumps and wiggles” in the baryonic mass distribution). Common analytic approximations to the baryonic mass distribution like the so-called exponential disk are not adequate. Historically, this relation has also been called the mass discrepancy–acceleration relation (MDAR) when the mass discrepancy $a/g_{\rm N} \approx M_{\rm dyn}/M$ is plotted against either $a$ or $g_{\rm N}$, but this has the disadvantage that the two axes are not independent.

The asymptotic limits of the RAR are primary MOND predictions: $a \to g_{\rm N}$ for $a \gg a_0$ and $a \to \sqrt{g_{\rm N}\, a_0}$ for $a \ll a_0$ (Eq. (1)). The shape of the relation in the transition around $a_0$ is not fundamental. Other detailed properties of the relation, like the expected amount of intrinsic scatter and possible second-parameter effects (e.g., geometric effects, the external field) depend on the specific MOND theory (see Sect. 1.2).

The existence of the RAR is surprising from the DM perspective [89, 100–103] as there is no reason to expect the baryons to have a strong local influence on the dynamics. This is especially true in systems where DM dominates everywhere, as in LSB galaxies [98]. Nevertheless, the evidence for the existence of this relation has grown steadily over the past few decades [51, 56, 100, 102–109].

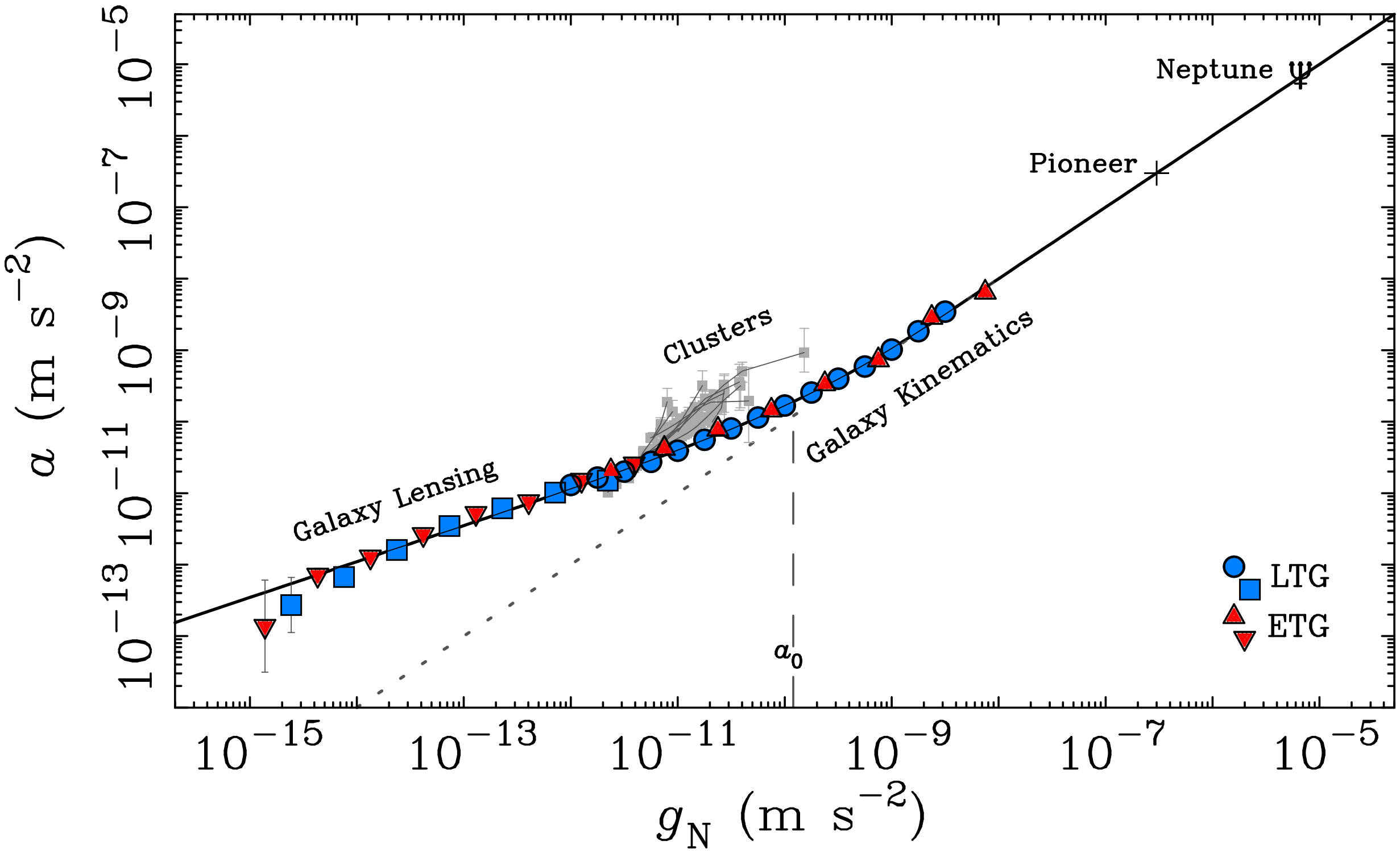

**Figure 6:** The RAR. Galaxy kinematics (circles and up-pointing triangles, [56, 110]) trace the transition around $a_0$, while weak gravitational lensing observations (squares and down-pointing triangles, [64, 111]) extend to very low accelerations. These independent methods are in good agreement where they overlap ($10^{-12} < g_{\rm N} < 10^{-11}$ m s$^{-2}$). The binned data represent hundreds to thousands of individual galaxies of both early (red) and late (blue) morphological types. Radially resolved data for ten galaxy clusters (squares connected by lines to distinguish individual clusters, [112]) are also shown. The Solar System is far removed from the MOND regime, as illustrated by Neptune and the Pioneer spacecraft. The dotted line shows purely Newtonian behavior while the solid line is MOND (specifically eq. 4 of [107]). The dashed line marks the acceleration constant $a_0$.

Kinematic data for galaxies of all morphological types fall along the RAR (Fig. 6). Despite the great diversity in the shapes and amplitudes of galaxy rotation curves $V_{\rm c}(R)$ and the corresponding baryonic distributions, the same data are practically indistinguishable along the RAR [51, 56, 107]. Importantly, different galaxies contribute with multiple points across the RAR and cover different portions of the relation: HSB galaxies start at $g_{\rm N} > a_0$, while LSB galaxies start at $g_{\rm N} < a_0$ (see Fig. 5). The fact that the outer parts of HSB galaxies overlap with inner parts of LSB galaxies on the RAR is surprising from a DM perspective [113]. This behavior was uniquely anticipated by MOND.

The data in Fig. 6 follow the prediction of MOND, in effect tracing its IF $\nu(y)$ (see Eq. (3)). The shape of the IF is only relevant around $a_0$; the kinematic data of galaxies provide an empirical estimate of its shape. The limiting behaviors at high and low acceleration provide a more fundamental test; these are readily apparent in Fig. 6.

Rich clusters of galaxies are the one type of extragalactic system that consistently does not adhere to the RAR. These most massive, gravitationally bound objects have higher accelerations than indicated by their known baryons [114], implying a larger mass discrepancy than can be explained by MOND. This is the same anomaly seen in Fig. 4, but with spatially resolved data from the hydrostatic equilibrium of the hot intracluster medium (ICM) [112]. Spatially resolved data from galaxy kinematics [115] and weak gravitational lensing [78] provide the same result. The bulk of the discrepancy occurs towards the centers of clusters, where the accelerations are higher than the outskirts.

As pointed out in [116], the relation given by Eqs. (2) and (3) encapsulates a prediction about the excess acceleration, $g_{\rm p}$, that MOND predicts over the Newtonian acceleration due to baryons. This excess would conventionally be attributed to a DM halo. MOND then predicts an upper limit to the acceleration attributable to this phantom DM halo [116]. For example, according to Eq. (3) (in the scalar form) this excess is given by $x_{\rm p} \equiv g_{\rm p}/a_0 = y\nu(y) - y$ where $y = g_{\rm N}/a_0$. With the asymptotic behaviors that MOND dictates for $\nu(y)$, this expression has a maximum, $x_{\rm p,max} \simeq 1$, which occurs at $y_{\rm max} \simeq 1$, for $\nu$ approaching 1 fast enough as $y \to \infty$ (as required by Solar-System constraints). The exact values of $x_{\rm p,max}$ and $y_{\rm max}$ depend on the choice of $\nu(y)$, with some examples given in Refs. [116, 117]. This leads to the prediction that the excess acceleration deduced, for example, from rotation-curve fits, will never much exceed $a_0$. For LSB galaxies, which have accelerations well below $a_0$ everywhere, $y_{\rm max}$ is not reached, so the maximum, $g_{\rm p,max}$ is not reached. For HSB galaxies, $y_{\rm max}$ is reached, so they are predicted to exhibit the maximum “halo acceleration”. These predictions have been verified in Refs. [51, 117, 118].

**The central surface density relation:** For a flattened mass distribution such as a disk galaxy, Newton’s shell theorem does not apply and the gravitational acceleration at a given radius $R_0$ depends on the full mass distribution, including mass at $R > R_0$ [119]. This fact makes the RAR even more surprising because it relates two local quantities, $a(R)$ and $g_{\rm N}(R)$, that depend on the global mass distribution at each and every $R$. This fact also prompts the study of the relation between the surface density of baryonic mass and that of “dynamical” mass for $R \to 0$.

The central surface density of baryons in a galaxy, $\Sigma_0$, is directly observable, modulo the necessary conversion from light to stellar mass. The central dynamical surface density (in Newtonian terms), $\Sigma_0^{\rm d}$, follows from an integral over the rotation curve [119], the chief contribution to which is the inner gradient $V/R$ as $R \to 0$ [120]. These quantities correlate (Figure 7). At high surface densities, their difference is smaller than the errors $\Sigma_0^{\rm d} \approx \Sigma_0$. At low surface densities, the amplitude of the mass discrepancy increases systematically. This behavior came as a surprise from the DM perspective [89, 92, 113], and more generally from a Newtonian perspective because $\Sigma_0^{\rm d}$ should depend on the total mass distribution at every radius, not only on $\Sigma_0$ for $R \to 0$ [120, 121].

It is straightforward to derive the central surface density relation from MOND [122]. The MOND acceleration constant defines a critical, universal surface density $\Sigma_{\rm M} \equiv a_0/(2\pi G)$. For $\Sigma_0 \gg \Sigma_{\rm M}$, we have $\Sigma_0^{\rm d} - \Sigma_0 \approx \Sigma_{\rm M} \ll \Sigma_0$. For the opposite limit of low surface densities, AQUAL [35] and QUMOND [36] predict for disk galaxies $\Sigma_0^{\rm d} \to (4\Sigma_{\rm M}\Sigma_0)^{1/2}$. The shape of the transition $\mathcal{S}(\Sigma_0/\Sigma_{\rm M})$ is expressed as an integral over the IF $\nu(y)$ [122]. This matches the data well: the functional form seen in Figure 6 translates directly to Figure 7.

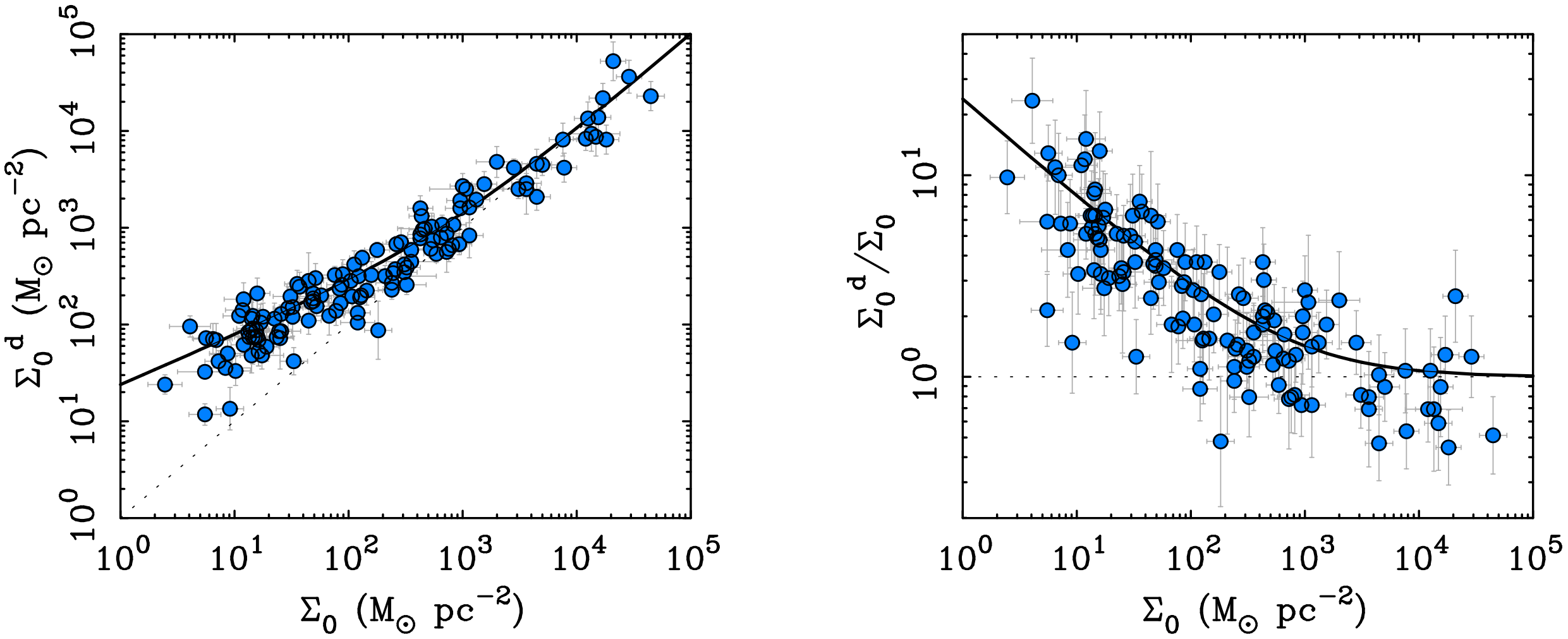

**Figure 7:** The CSDR for disk galaxies (data from [120]). The central dynamical surface density (left panel), or equivalently, the amplitude of the mass discrepancy (right panel) correlates with the observed central baryonic surface density. At high surface densities, the data show no discrepancy: the observed baryons suffice to explain the observed dynamics at small radii. As the baryonic surface density declines, the discrepancy grows systematically. The dotted line shows $\varSigma_0^{\rm d} = \varSigma_0$. The solid line follows from MOND, specifically eq. 9 of Ref. [122], which is derived from the specific MOND theories AQUAL [35] and QUMOND [36].

While the above-mentioned, exact MOND predictions were derived from AQUAL and QUMOND for disks, a CSDR is a primary prediction of MOND, in that it is predicted for all MOND theories, and for all system types. This has been shown in Ref. [123], and discussed more generally in Ref. [124]. In particular, the general result is that $\varSigma_0^{\rm d} \rightarrow \varSigma_0 + \beta\varSigma_{\rm M}$, for $\varSigma_0 \gg \varSigma_{\rm M}$, and for low surface densities, it is generally predicted that $\varSigma_0^{\rm d} \rightarrow \alpha(\varSigma_{\rm M}\varSigma_0)^{1/2}$, where $\alpha$ ($= 2$ in the above special case) and $\beta$ are of order unity, but may depend on the system type and on the exact MOND theory. Once such a relation (and likewise the BTFR and the RAR) is established observationally, they attain a value of their own, irrespective of the way they were arrived at, and as such can serve as testbeds for any theory, not only for MOND.

The more specific MOND prediction, $\varSigma_0^{\rm d} - \varSigma_0 \approx \varSigma_{\rm M}$ for high surface densities, is vindicated by several studies that extracted estimates of what they viewed as the central surface density of the DM halos of disk galaxies [118, 125–127]. (Except for Ref. [118] these analyses were not conducted with MOND in mind.) They used rotation-curves fits with various cored DM halos, extracting the best-fit central density, $\rho_0$, and core radius, $R_0$, of the “halo”. These studies found that for HSB galaxies $\Sigma_{\rm h} = \rho_0 R_0$ is distributed in a narrow range of $100 - 150 {\rm M}_\odot\,{\rm pc}^{-2}$, to be compared with $\varSigma_{\rm M} = 137~{\rm M}_\odot\,{\rm pc}^{-2}(a_0/1.2 \times 10^{-10}~{\rm m\,s}^{-2})$.

**Disk stability:** The stability of spiral galaxies was a foundational concern in the development of the DM paradigm. A thin, dynamically cold, self-gravitating disk of stars is unstable [128, 129]. Without some stabilizing agent, spiral galaxies cannot persist for a Hubble time as observed [130, 131]. This problem is addressed by placing galaxies inside massive, spheroidal DM halos [128, 132].

MOND also provides stability to sustain dynamically cold disks [133–136]. In the DML, accelerations scale as the square root of the Newtonian one; so small changes in density (seeds of potential instabilities) cause only half of the out-of-equilibrium acceleration than would be caused in ND. The added stability differs in important respects from that of a DM halo. MOND only aids stability in the MOND regime; it provides no stabilizing influence at high surface density when $\Sigma_0 \gg \Sigma_{\rm M}$. There is no such scale in a DM context; a denser disk could be sustained in an appropriate halo. In the MOND regime, there is only a modest variation in the stability conferred with surface density [134]. In contrast, stability with DM is a competition between the instability of a self-gravitating disk and the stabilizing influence of the halo [132]. Consequently, DM-dominated LSB galaxies are considerably more stable [137] than their counterparts in MOND.

The differences in predicted stability properties provide tests. The upper limit to the surface density for which MOND provides stability predicts an upper limit to the surface of brightness of pure disk galaxies. Observationally, such a limit is known [94]. Indeed, galaxies with $\Sigma_0 > \Sigma_{\rm M}$ tend to be early-type spirals (Sa-Sc) with quasi-spherical bulges that provide some stability, while galaxies with $\Sigma_0 < \Sigma_{\rm M}$ tend to be later morphological types (Sd-dI) [138] that are often pure disk galaxies [139].

At low surface densities, LSB galaxies lack sufficient self-gravity to grow bars and spiral structure within dynamically dominant DM halos. In MOND, disks are always self-gravitating, so such structures occur naturally. This difference led to the prediction [95] that a MOND disk interpreted through the lens of a conventional analysis would infer much heavier disks in LSB galaxies than expected for normal stellar populations. Exactly this was subsequently found [47, 99, 140].

**The deep-MOND virial theorem:** There is a virial theorem that holds for isolated, self-gravitating system of pointlike masses, $m_p$, in the low-acceleration limit. Similarly to ND, this deep-MOND virial theorem relates the 3D mass-weighted mean-square velocity $\langle v^2 \rangle$ to the masses, but there is no dependence on the characteristic radius or size of the system:

$$\langle v^2 \rangle = \frac{2}{3}(a_0 G M)^{1/2} \left[ 1 - \sum_p \left( \frac{m_p}{M} \right)^{3/2} \right], \tag{8}$$

where $M$ is the total mass $M = \sum_p m_p$. This relation holds in a large class of MG theories that includes AQUAL and QUMOND [50], for which it was derived earlier (see Sect. 1.2). Examples of systems to which this relation can be applied include dwarf spheroidal galaxies (dSphs), dwarf elliptical galaxies (dEs), and loose groups of galaxies. The term $\sum_p (m_p/M)^{3/2}$ can be important for groups of galaxies with a handful of dominant members, but is negligible for a galaxy with millions or billions of stars. Relating the observable line-of-sight velocity dispersion ($\sigma$) to $\langle v^2 \rangle$ by $\langle v^2 \rangle = 3\sigma^2$, which holds for isotropic dispersions, Eq. (8) reduces to

$$\sigma = \left( \frac{4}{81} \, a_0 G M \right)^{1/4}. \tag{9}$$

This equation is broadly consistent with the empirical Faber-Jackson relation [141–143].

While relation Eq. (8) holds in a large class of MOND MG theories for an arbitrary, isolated, DML system, it is a special case of a general, primary MOND prediction of the form

$$\langle v^2 \rangle^{1/2} = \kappa (a_0 G M)^{1/4}, \tag{10}$$

where $\kappa$ is a coefficient of order unity that can depend on the theory and on the system through dimensionless attributes of the system (such as the mass ratios $m_p/M$). The exact definition of $\langle v^2 \rangle^{1/2}$ is also theory dependent [49]. In any event, the observed, line-of-sight velocity dispersions that are used in plotting such $\sigma - M$ relations never adhere to a theoretically dictated definition, such as the mass weighted 3D dispersion; they can only be taken as approximations of the theoretical quantities that appear in the predictions.

It is important to note that, despite the similar appearances, the DML virial relation, Eq. (10), is quite different and independent of the MASR/BTFR, Eq. (7); one does not follow from the other. The MASR is a universal prediction that holds, in its unique form, in all theories that embody MOND's basic axioms, for all isolated systems (high-acceleration or not), and connects quantities that are defined in the same way for all systems, but it only concerns the asymptotic behavior. The DML virial relation pertains only to systems that are fully in the DML, pertains only to measurements in the bulk of the system, and involves a velocity parameter whose exact definition depends on the theory at hand, and a coefficient that depends both on the theory and on the specific system type.

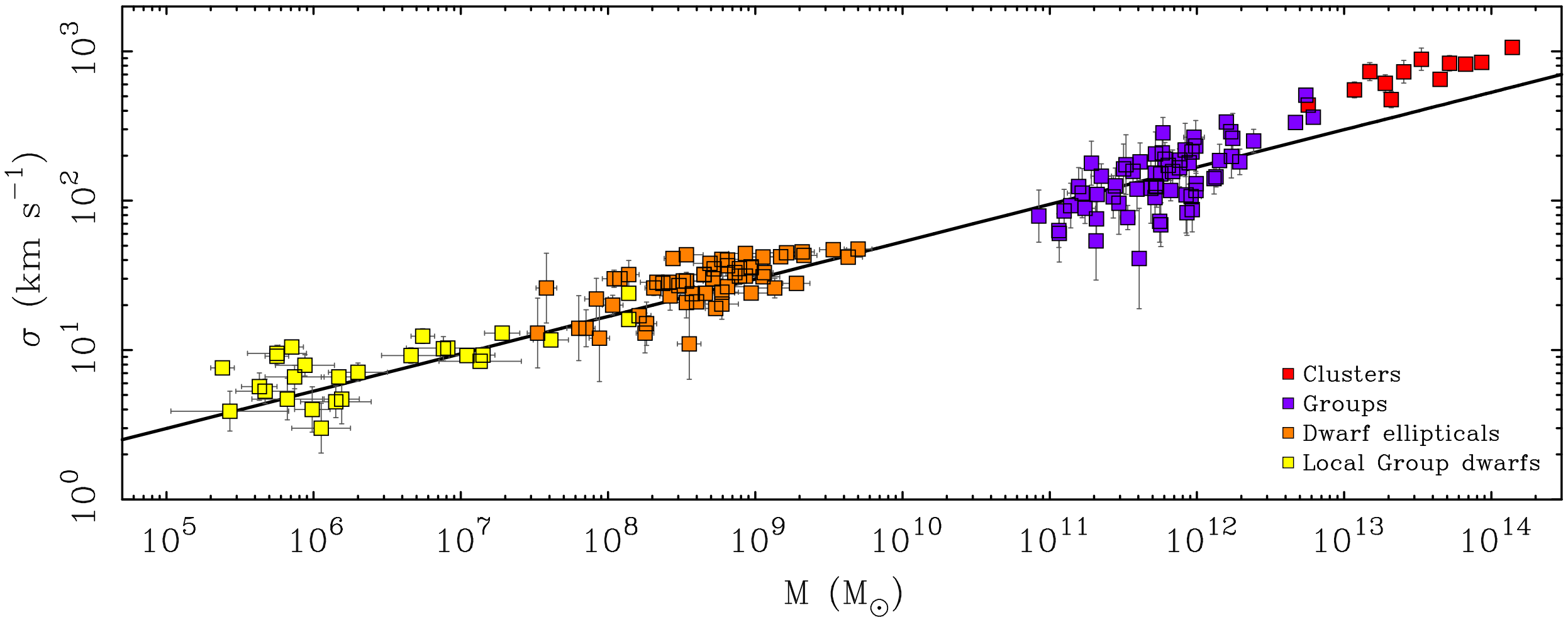

**Figure 8:** The baryonic mass-velocity dispersion relation for low-acceleration ($g_{\rm N} < 0.6\,a_0$), pressure-supported extragalactic systems (data from [143]). These include groups and clusters of galaxies together with individual dEs in galaxy clusters and dSphs in the Local Group, as noted in the inset. The line is not a fit to the data. It represents the MOND virial theorem, Eq. (9), for $a_0 = 1.2 \times 10^{-10}\ \mathrm{m\,s^{-2}}$ assuming spherical objects with isotropic orbits in the DML.

Figure 8 shows the observed mass–velocity dispersion relation for pressure-supported extragalactic systems. The black line shows the MOND prediction from Eq. (9), it is not a fit to the data. Objects have been selected to be in the low-acceleration regime where the MOND virial relation[1] applies [143]. The specific criterion that has been adopted is $g_{\rm N} < 0.6\,a_0$. This excludes the vast majority of giant elliptical galaxies, which are generally in the Newtonian regime. Indeed, the interior regions of bright ellipticals evince a surprising dearth of DM in a $\Lambda$CDM context, a condition that MOND correctly anticipated [144]. Moreover, while the addition of radius as a third variable does not improve the $M - \sigma$ relation of low-acceleration systems [143], it does so in high-acceleration systems, leading to the so-called Fundamental Plane of elliptical galaxies [145, 146]. These facts are a natural result of high acceleration objects behaving in a Newtonian fashion and low-acceleration objects behaving as expected in MOND [143].

[1] Galaxy clusters only reach the DML in their outskirts, so are not fully in the DML that is appropriate here. We include them anyway to show that the same discrepancy occurs when velocity dispersion is measured as when other measures are used (see Fig. 4 and Fig. 6).

Figure 8 connects low-acceleration pressure-supported systems over eight orders of magnitude in mass, from tiny dwarf galaxies to large groups of galaxies. These are very different systems with different formation mechanisms and evolutionary histories. There is no reason in ΛCDM for them all to fall along the same relation between baryonic mass and the velocity dispersion dominated by DM, let alone the relation predicted by MOND.

There should be some modest deviations from Eq. (9). Real objects do not need to be spherical, nor enjoy orbital isotropy as assumed, so departures from these naive limits will contribute to the scatter in Fig. 8. An additional source of scatter in this relation is potentially given by the MOND EFE, which we describe next.

### 1.1.5 The external-field effect

An intriguing feature of MOND [7] is the EFE. The EFE does not necessarily arise in all theories that obey the MOND postulates, so it is not a primary prediction in the same sense as those discussed above. However, it can be said to be generic in MOND, in that it does occur naturally in most plausible MOND theories, so it is a strong expectation. Its exact workings may depend strongly on the theory [48, 147].

The EFE arises because MOND is intrinsically non-linear and all tangible accelerations matter, irrespective of their source. The argument of the IF $\mu(a/a_0)$ is the amplitude of the vector sums of all accelerations $a = |\sum_i \mathbf{a}_i|$, of both internal, $g_{\rm int}$, and external, $g_{\rm ext}$, origin. For example, the internal acceleration of a dwarf satellite galaxy is that due to its constituent stars, while the external acceleration is that due to the host galaxy it orbits. Consequently, the EFE violates the strong equivalence principle, but not the weak or Einstein equivalence principles.

**Table 1:** Regimes of Acceleration

| Regime | Acceleration | Effective Force | Example |
| --- | --- | --- | --- |
| Newtonian | $g_{\rm int} \gg a_0$ | $a \approx g_{\rm N}$ | Inner solar system |
| Newtonian | $g_{\rm ext} \gg a_0 \gg g_{\rm int}$ | $a \approx g_{\rm N}$ | Terrestrial laboratory |
| Quasi-Newtonian | $g_{\rm int} \ll g_{\rm ext} \ll a_0$ | $a \approx (a_0/g_{\rm ext})\, g_{\rm N}$ | Dwarf satellite galaxy |
| Deep MOND | $g_{\rm ext} \ll g_{\rm int} \ll a_0$ | $a \approx (g_{\rm N}\, a_0)^{1/2}$ | Isolated LSB galaxy |

The action of the EFE depends on the internal and external accelerations, and their relation to $a_0$ and to each other. The various relevant regimes of the EFE are listed in Tab. 1. In addition to the Newtonian limit and the DML, the EFE has two notable effects. First, a Newtonian external field imposes Newtonian behavior on sub-systems it contains even if their internal accelerations are in the MOND regime. For example, an Eötvös-type apparatus that achieves interparticle accelerations $g_{\rm int} \ll a_0$ [148] will nevertheless return Newtonian results because it is located on the surface of the Earth where $g_{\rm ext} \simeq 10^{11}\, a_0$. This is also true in MI MOND, as the rotational acceleration of the Earth around the sun is $g_{\rm ext} \simeq 10^8\, a_0$. Second, a MONDian external field modifies the effective force law in the MOND regime. In the example of a dwarf galaxy orbiting a more massive host galaxy, it can happen that $g_{\rm int,dwarf} < g_{\rm ext,host} < a_0$. In this case, the effective force is quasi-Newtonian: it has the Newtonian dependence on size and mass, but a boosted effective value of Newton's constant $G_{\rm eff} \rightarrow G_{\rm N}/\mu(x) \approx (a_0/g_{\rm ext})\, G_{\rm N}$ [7, 149]. In the case of sub-$a_0$, wide-binary stars in the Solar neighborhood that are subject to the EFE of the Milky Way (MW), we have a different hierarchy $g_{\rm WB} < a_0 < g_{\rm MW}$, since $g_{\rm MW} \approx 2a_0$, and a special treatment of the problem is required in each specific MOND theory. For an example of a treatment of the problem in QUMOND see [150].

The direction of the external field can also make itself felt in the internal dynamics, breaking the rotational symmetry that underlies the dynamics of isolated systems. Depending on the specific theory, this can have important observable effects; for example, for wide-binary dynamics in the MW [150], on the formation of asymmetric stellar streams and tidal tails of star clusters [151, 152], or on the dynamics of solar-system bodies [153–155].

A common case is a pressure-supported system (e.g, a dwarf satellite galaxy or a star cluster) orbiting a mother system (a bright galaxy). When $g_{\text{int}} \ll g_{\text{ext}} \ll a_0$, the subsystem is dominated by the EFE and is expected to have a quasi-Newtonian velocity dispersion

$$\sigma_{\text{EFE}} = \left(\frac{G_{\text{eff}} M}{3 r_{1/2}}\right)^{1/2} \approx \left(\frac{a_0 G M}{3 r_{1/2} g_{\text{ext}}}\right)^{1/2}, \tag{11}$$

where $r_{1/2}$ is the 3D half-mass radius of the subsystem. This approximation is useful but not always valid in practice because many dwarf satellites have $g_{\text{int}} \simeq g_{\text{ext}}$, so that both terms in $\mu(|\mathbf{g}_{\text{int}} + \mathbf{g}_{\text{ext}}|/a_0)$ matter [156]. Additionally, Eq. (11) assumes that the EFE is adiabatic, so that $g_{\text{ext}}$ can be treated as a constant. In several situations, however, the external field may vary (both in strength and in direction) on time scales comparable to or shorter than the internal dynamical timescales, so the subsystem does not have enough time to adapt to the time-varying EFE. In these cases, detailed numerical simulations are needed to understand the impact of the EFE on the internal dynamics of the subsystem [157, 158].

The EFE is unique to MOND; there is no analogous physical effect in GR. In principle, everything in the Universe creates an EFE everywhere, so there should be an effective minimum acceleration pervading the cosmos, varying with location depending on the large scale distribution of matter [62]. This minimum cosmic EFE has approximate amplitude of about $1 - 2\%$ of $a_0$ [61, 62].

Some of the applications of the EFE that have been considered besides those mentioned above include: warps in galactic disks induced by the EFE due to a neighboring body [159]; effects of a host galaxy on its dwarf satellites [157, 160, 161]; specifically, the effects of the MW on its satellites [162], and the EFE on so-called ultra-diffuse galaxies (UDGs) [156, 163]. In clusters of galaxies, the EFE due to the cluster field may strip its dwarf members of protection against disruption [164]. Similarly, disk galaxies that traverse the central regions of rich clusters may encounter external accelerations mildly in excess of $a_0$, depriving them of stability, which may be relevant to the galaxy morphology-density relation [165, 166].

It is also worth noting that it is not only a dominant external field that may affect the global dynamics. Even if $g_{\text{ext}} \not\gg g_{\text{int}}$, the EFE can have more subtle, but important, effects. For example, it can enter the dynamics at the outskirts of the subsystem even if it does not greatly change its global internal dynamics. Possible effects of the external field from the large-scale structure of the Universe have been reported on the outer parts of galaxy rotation curves in Refs. [61–63, 167, 168], and on the outskirts of galaxy clusters in Ref. [169]. Ref. [170] demonstrated subtle effects on the inner dynamics of M33 due to EFE by the subdominant field of M31.

### 1.1.6 The acceleration constant

MOND involves a new constant with units of acceleration, $a_0$. It appears in astronomical data (Fig. 2) in a number of distinct ways:

- the normalization of the MASR, $a_0 = a_{\rm MASR} = V_{\rm f}^4/(GM)$ (Fig. 4);

- the transition scale in the RAR, $a_0 = a_{\rm RAR}^{\rm break}$ (Fig. 6);

- the normalization of the low-acceleration branch of the RAR, $a_0 = a_{\rm RAR}^{\rm low}$, as determined by the inner regions of DML systems, for which $g = (g_{\rm N} a_{\rm RAR}^{\rm low})^{1/2}$ (Fig. 6);

- the normalization from weak gravitational lensing, $a_0 = a_{\rm WGL}$, at low accelerations, from the lensing excess mass surface density rather than kinematics;

- the transition scale in the central surface density relation, $a_0 = 2\pi G \Sigma_{\rm CSDR}^{\rm break}$ (Fig. 7);

- the normalization of the low-surface-density branch of the CSDR, $a_0 = 2\pi G \Sigma_{\rm CSDR}^{\rm low}$, as determined by the inner regions of DML systems, for which $\Sigma_0^{\rm d} \approx (\Sigma_0 \Sigma_{\rm CSDR}^{\rm low})^{1/2}$;

- the upper limit for disk stability, $a_0 = 2\pi G \Sigma_{\rm stab}$ (e.g., Fig. 8 of Ref. [12]);

- the low-acceleration virial relation $a_{\rm vir} = 81\sigma^4/(4GM)$ (Fig. 8).

We make the distinction in subscripts and superscripts above because each of these scales could, in principle, be different. Indeed, in a universe driven by DM, they need not occur in the data at all, much less be the same [e.g., 121].

**Table 2:** Representative Measurements of $a_0$

| **Method** | **Type** | $\boldsymbol{a_0}$ **[**$10^{-10}$ $\rm m\,s^{-2}$**]** | **Comment** |
| --- | --- | --- | --- |
| Mass-asymptotic speed relation | $a_{\rm MASR}$ | $1.24 \pm 0.14$ | From Ref. [171]. See also [121] |
| Rotation-curve fits & the RAR[1] | $a_{\rm RAR}$ | $1.20 \pm 0.20$ | A typical value [43, 56, 108] |
| Weak gravitational lensing | $a_{\rm WGL}$ | $1.12 \pm 0.18$ | From spirals in Ref. [111] |
| Central surface density relation[1] | $2\pi G \Sigma_{\rm CSDR}$ | $0.90 \pm 0.30$ | From Ref. [121] |
| DML virial theorem | $a_{\rm vir}$ | $1.08 \pm 0.21$ | From groups in Ref. [143] |

[1] We do not distinguish here between the scale at the break and that along the low-acceleration branch though that is possible in principle [see 56, 120].

**Measurements of $a_0$:** Table 2 lists some determinations of $a_0$ from various methods. The simplest approach is to measure $\langle a_{\rm MASR} \rangle = V_{\rm f}^4/(GM)$ for galaxies calibrating the BTFR [9]. This approach is independent of the IF of MOND and, indeed, is how $a_0$ was first determined [8]. A systematic in measuring $a_0$ from the MASR is that the observed velocity at accessible radii in disk galaxies can differ subtly from the asymptotic value of a point mass due to geometric effects, requiring a small correction, so that in practice $\langle a_{\rm MASR} \rangle = \chi V_{\rm f,obs}^4/(GM)$ with $\chi \lesssim 1$ of order unity [95]. For realistic disk galaxies of finite thickness, $\chi \simeq 0.80 \pm 0.05$ [65, 121]. Another systematic is given by the stellar mass-to-light ratios $\Upsilon_\star$ assumed to measure $M$ [67]. Measuring the BTFR of gas-rich galaxies is an effective way to minimize the uncertainty due to $\Upsilon_\star$ because the systematic uncertainty in the stellar mass becomes a minor contribution to the error budget when the stars are outweighed by the gas [66, 171]. The data for such galaxies tend to have large random errors (Fig. 4), so this method improves accuracy at the expense of precision.

The most precise method to measure $a_0$ is the RAR where the same acceleration constant appears in three distinct roles. One of these is equivalent to its appearance in the MASR, which is subsumed by the RAR, namely the normalization of the acceleration constant from the outer, flat part of the rotation curves, $a = V_{\rm f}^2/R = (a_{\rm MASR}g_{\rm N})^{1/2} \simeq (a_{\rm MASR}GM/R^2)^{1/2}$. In this respect, an important advantage of the RAR is that the disk geometry is already accounted for in the computation of $g_{\rm N}$ (see Sect. 2.1 for details), so there is no need for the correction factor $\chi$. The other two roles are: (1) as the transition scale $a_{\rm RAR}^{\rm break}$ along the abscissa of the relation and (2) as the normalization of the acceleration constant $a_{\rm RAR}^{\rm low}$ from the inner rotation curves of LSB galaxies, as it appears in Eq. (1), in which $g_{\rm N} \neq GM/R^2$ due to the non-spherical geometry. This is distinct from the low-acceleration RAR defined by the asymptotically flat rotation curves. Even if one takes the validity of the MASR for granted, there is no reason why the inner rotation curves of LSB galaxies should fall on such a tight relation – let alone of the type predicted by MOND, and with the same value of the acceleration. Indeed, that it should be so was a major prediction of MOND [7]. To make an empirical fit of the RAR with a double power-law requires four free parameters [56]; MOND captures this remarkable behavior with a single number $a_0$. The RAR method depends on the accuracy of the stellar mass-to-light ratios $\Upsilon_\star$ and the assumed IF [56, 107] (see Sect. 2.1.5). The basic result is remarkably stable against various systematics and has not changed meaningfully over the course of four decades [43, 56, 107, 108, 168, 172]; Tab. 2 provides a summary value.

Weak gravitational lensing also pinpoints the acceleration constant. These data are very different from the kinematic data that established the RAR, yet yield the same result within the uncertainties [111]. The kinematic data show the transition around $a_0$, while the weak lensing data probe the DML, thus illustrating two of the roles of $a_0$ mentioned above: the location of the break and the normalization at low accelerations. These need not be the same in the DM paradigm, nor even occur in scale-free cold DM.

The acceleration constant can also be measured from the CSDR (Fig. 7) by equating $\Sigma_{\rm M}$ with $\Sigma_{\rm CSDR}$ so that $a_0 = 2\pi G\Sigma_{\rm CSDR}$, where one forces the two in-principle-independent characteristic surface densities in this relation to be the same: $\Sigma_{\rm CSDR}^{\rm break} = \Sigma_{\rm CSDR}^{\rm low} \equiv \Sigma_{\rm CSDR}$. This has been done [121], but the precision of the method is low due to uncertainties in the intrinsic thickness of the stellar disk [120], while its accuracy depends on the shape of the IF via $\mathcal{S}(y) = \int_0^y \nu(y)\,dy$ [122]. Nevertheless, similarly to the RAR, MOND reduces the number of potential free parameters from four to one: $a_0$. The resulting value is consistent with more precise methods, which it need not be in DM.

In principle, it should also be possible to constrain $a_0$ from the bright edge of the surface brightness distribution of galaxy disks, i.e., the Freeman limit [94]. In practice, this is difficult due to the complexities of stability in Newtonian disks [129]. HSB galaxies often have substantial quasi-spherical bulge components; these can play the same stabilizing role as DM halos, thus blurring the edge of disk stability. Nevertheless, it is intriguing that the Freeman limit, $145~{\rm L}_\odot\,{\rm pc}^{-2}$ [94], is very close to $\Sigma_{\rm stab} = \Sigma_{\rm M} = 137~{\rm M}_\odot\,{\rm pc}^{-2}$ for $a_0 = 1.2 \times 10^{-10}~{\rm m\,s}^{-2}$. In addition, galaxy disks form two distinct families in the baryonic mass–size plane [138]. The split occurs almost exactly at $\Sigma_{\rm stab} \simeq \Sigma_{\rm M}$. It differentiates between HSB disks that have prominent internal structures (bulges, bars, and prominent spiral arms) from LSB disks that lack bulges and have only weak spiral arms or irregular morphologies [138]. Indeed, HSB disks are morphologically classified as spiral galaxies with various bulge-to-disk ratios (Sa, Sb, Sc), while LSB disks are generally classified as nearly bulgeless spirals (Sd), magellanic spirals (Sm), or dwarf irregulars (dI) [173].

The MOND virial theorem can also be applied to obtain $a_{\rm vir} = (81/4)\langle\sigma^4/(GM)\rangle$ for pressure-supported systems for which $g_{\rm N} \ll a_0$ at every radius. This has not been widely applied in practice as uncertainties in the anisotropy of orbits impair the accuracy of this method, as does the susceptibility of dwarf galaxies to environmental effects [157, 174]. As a worked example, Tab. 2 reports $a_{\rm vir}$ from the galaxy groups illustrated in Fig. 8. In the future, the ideal objects with which to apply this method would be isolated dSphs, preferably even more isolated than the important example of And XXVIII [160].

It is important that all of these different methods point to the same acceleration constant. There is no reason for these independent entities to all share the same acceleration constant. Indeed, no such scale should occur with cold DM, which is scale free. Nevertheless, to astronomical accuracy, $a_{\rm MASR} = a_{\rm RAR} = a_{WGL} = 2\pi G\Sigma_{\rm CSDR} = 2\pi G\Sigma_{\rm stab} = a_{\rm vir} = a_0$. The acceleration constant of MOND is imprinted on extragalactic objects across the sky in all these separate ways. That the same number crops up in multiple distinct ways is reminiscent of the experimental emergence of Planck's constant as a quantity informing the need for a new theory [16].

The acceleration constant $a_0$ is in the data. Remarkably, the deduced values of $a_0$ using all the above methods have remained consistent with each other since the first rotation-curves-fit determination in 1988 of $a_0 = 1.5 \pm 0.7 \times 10^{-10}~{\rm m\,s^{-2}}$ [175] using the data from Ref. [32].

**The $a_0$-cosmology connection:** It was noted in Ref. [7] that the value of $a_0$ as determined at the time – mainly from the MASR/BTFR and the DML virial relation – is of the same order as the cosmologically significant acceleration derived from the Hubble-Lemaître constant $H_0$, namely $a_0 \sim cH_0$. This observation – of potentially high significance and deep implications – has been extended in Ref. [176] to involve other cosmologically significant accelerations, such as that defined by a cosmological constant $a_0 \sim c^2\Lambda^{1/2}$, and possibly one associated with a spatial curvature of the universe, $a_0 \sim c^2/R_c$ (consistent with limits we had at the time for $\Lambda$ and $R_c$). Now that we have a better determination of all the parameters involved, we can write more precisely that

$$a_0 \simeq \frac{a_H}{2\pi} \qquad \text{and} \qquad a_0 \simeq \frac{a_\Lambda}{2\pi}, \tag{12}$$

where

$$a_H \equiv cH_0, \qquad\qquad a_\Lambda \equiv c^2\sqrt{\Lambda/3}. \tag{13}$$

Ways in which either of these coincidences can arise and various possible ramifications are discussed in Ref. [177] (and see Sect. 5.7 and Sect. 7). Here we note only that such a coincidence may point to deep connections between cosmology and dynamics within local systems.

**Significant constants and system parameters defined by $a_0$:** With $a_0$ at our disposal, and in combination with $c$ and $G$, we can construct constants with the units of length, time, and mass – analogous to the Planck units that are constructed from $\hbar$, $c$, and $G$: (1) the MOND length $\ell_{\rm M} \equiv c^2/a_0$, which by Eqs. (77) and (78) is of the order of the Hubble distance, or the de Sitter radius; (2) the MOND time $t_{\rm M} \equiv c/a_0$, which is of the order of the Hubble time; and (3) The MOND mass $M_{\rm M} \equiv c^4/Ga_0$, which is of order the mass enclosed by the particle horizon. These quantities, which involve $c$, may be relevant in the relativistic context. Another NR constant is the MOND surface density, $\Sigma_{\rm M} \equiv a_0/2\pi G$, which, as we saw above, plays an important role in galaxy structure.

Furthermore, given the mass of a system, $a_0$ defines significant NR system parameters, such as the asymptotic speed $V_{\rm f} \equiv (MGa_0)^{1/4}$, and the MOND radius $r_{\rm M} \equiv (GM/a_0)^{1/2}$ – whose roles are discussed above – and a MOND specific-angular-momentum parameter $j_{\rm M} \equiv V_{\rm f}r_{\rm M} = (M^3G^3/a_0)^{1/4}$, which can play important roles in disk-galaxy dynamics and evolution [178]. Note that Newton's constant and the acceleration constant appear together in different combinations, sometimes as a product and sometimes as a ratio.

### 1.1.7 Cosmology and structure formation

As a NR extension of ND, MOND provides an adequate description of many systems in the low-acceleration regime. This is not the case for cosmology (Fig. 2), which requires a deeper, fully relativistic theory (Sect. 5). Some essential results can nevertheless be obtained, the first being that nothing about MOND contradicts the empirical pillars of cosmology. The early high-density Universe is far removed from the MOND low-acceleration regime, so the usual results are readily recovered [179, 180]: the Universe is expanding from a hot Big Bang that produced the light elements during primordial nucleosynthesis and the relic radiation field we observe as the Cosmic Microwave Background (CMB). However, secondary effects on CMB properties (e.g., weak-lensing, Sunyaev-Zeldovich and Sachs-Wolfe effects, as well as foreground contamination) depend on how fast structures develop, so they may be different under different cosmologies [181–184].

The most obvious first attempt to construct a MOND cosmology is to consider the expansion of a uniform density sphere in analogy with Newtonian cosmology. This does not provide a satisfactory cosmology [37] as the introduction of $a_0$ makes the problem scale-dependent. However, this approach is essentially the solution of the top-hat overdensity problem in MOND and therefore provides deep insight into structure formation in MOND [179]. Assuming that $a_0$ does not vary with cosmic time, this basic approach led to a number of heuristic predictions [179]:

- Massive galaxies ($M \simeq 10^{11}\ \mathrm{M}_\odot$) form rapidly and are in place by $z \simeq 10$ [179].
- Galaxy clusters ($M \simeq 10^{14}\ \mathrm{M}_\odot$) are in place at $z \simeq 3$ [179].
- Superclusters ($M \simeq 10^{16}\ \mathrm{M}_\odot$) are forming now at $z \simeq 0$ [179].
- The present-day Universe is inhomogeneous on scales up to a few hundred Mpc [37, 179].
- Reionization happens early ($z \gtrsim 15$) leading to a large optical depth ($\tau \gtrsim 0.15$) [185].
- The 21 cm absorption signal during cosmic dawn ($z \simeq 20$) and during the dark ages ($z \simeq 100$) can be deeper than is possible in $\Lambda$CDM [186].

These predictions are expected to be rather generic to MOND dynamics in an expanding background, but are not primary predictions (in the sense of Sect. 1.1.4) and may not hold in every MOND theory or relativistic extension thereof.

The physics behind these heuristic predictions is straightforward: structure forms faster in MOND than in the $\Lambda$CDM paradigm. A crucial underlying reason for this is the fact that the Jeans mass, $M_J$ – the minimal mass that can collapse gravitationally in a medium of given temperature and density – is very different in MOND than in standard dynamics. In ND, $M_J \approx (k_B T/mG)^{3/2} \rho^{-1/2}$, whereas in the DML,

$$M_J \approx 9(a_0 G)^{-1}(k_B T/\mu_m)^2, \tag{14}$$

where $\mu_m$ is the mean molecular weight in the medium [176]. The DML Jeans mass thus does not depend on the density, only on the temperature. As shown in Ref. [176], $M_J$ right after recombination was $\sim 10^5 \mathrm{M}_\odot$ – the typical mass of globular clusters (GCs) – if the value of $a_0$ then was the same as today.

For masses that exceed $M_J$, pressure can be neglected and the dynamics become purely gravitational, affected by the Hubble-Lemaître expansion on one hand, and by the DML self attraction on the other. Detachment from the Hubble-Lemaître expansion can be seen to occur at later and later times the larger the mass. After detachment, collapse is essentially governed by the DML dynamics and occurs freely until pressure becomes important again. The governing equation during this last stage of free collapse is given by [37, 179]:

$$\dot{r}^2 = \dot{r}_i^2 - \left(\frac{16\pi}{3} a_0 G \rho_b r_0^3\right)^{1/2} \ln\left(\frac{r}{r_i}\right), \tag{15}$$

where $r$ is the evolving radius of a sphere of comoving radius $r_0$ with initial radius $r_i$ and expansion rate $\dot{r}_i$ and density $\rho_b$. The initial expansion rate $\dot{r}_i$ is simply the Hubble-Lemaître parameter at decoupling when Eq. (15) can first apply. This happens early enough ($z \simeq 200$ [187]) that the subsequent timing is not sensitive to the precise initial conditions. In contrast, the maximum radius $r_{\max}$ obtained by the overdensity is exponentially sensitive to the initial conditions (see eq. 13 of Ref. [179]).

MOND naturally forms large scale structure [188–190]. In MOND – unlike standard dynamics – the growth of even the small, initial perturbations is nonlinear, so it can achieve a factor of $\sim 10^5$ growth since $z \simeq 10^3$ without DM [10]. The chief difference is that the cosmic web emerges more rapidly in MOND than in ΛCDM [46].

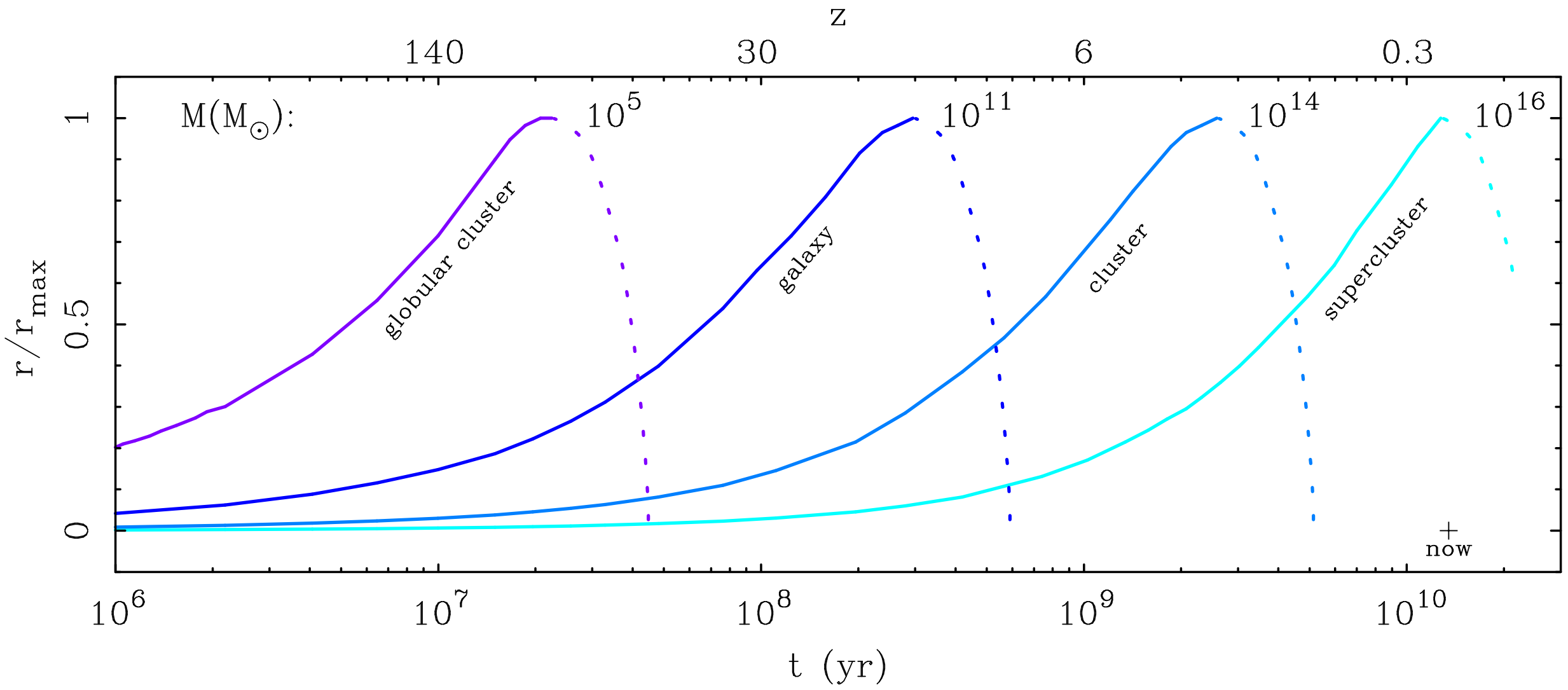

**Figure 9:** The expansion (solid lines) and collapse (dotted lines) of spherical regions of various baryonic masses in MOND (Eq. (15)) as a function of time [179]. GCs are the first structures to form [176, 191]. Large galaxies form in a few hundred million years; rich clusters in a few billion years; superclusters would be nearing maximum expansion today. The redshift scale on the top axis assumes vanilla ΛCDM for reference, but the time-redshift relation may differ in a deeper theory. Adapted from Ref. [181].

**Massive galaxies at $z \simeq 10$:** A consequence of the non-linearity of MOND is that objects should grow and collapse more rapidly than in the ΛCDM paradigm (Figure 9). GCs naturally emerge as the first objects to satisfy the Jeans criterion for collapse [176, 191], and thus contain the oldest stars today. Bright galaxies were explicitly predicted to emerge at $z = 10$ by MOND [179]. This prediction was made a quarter century in advance of the corroborating observations by JWST [192–194] (Figure 10). The contemporaneous prediction of ΛCDM cosmology was that it would take much longer to assemble massive galaxies, which should not emerge until $z \simeq 1$ [195].

The gradual assembly of massive objects is inherent to hierarchical formation with a linear growth rate, so more recent ΛCDM simulations have persistently failed to anticipate high-$z$ structures prior to their observation [181]. The rate of mass assembly in the ΛCDM paradigm is too slow to explain some objects in the high-$z$ Universe unless essentially all of the available baryons form into stars practically instantaneously [196, 197]. Importantly, not only bright galaxies are observed at $z \gtrsim 10$, but the overall galaxy population has evolved more rapidly than anticipated by ΛCDM simulations: there are passive (quenched) galaxies at $2 < z < 5$ [198] with inferred formation times of $z \simeq 10$, there are regularly rotating gas disks at $z \simeq 5-7$, there are disk galaxies with well-developed structures (spiral arms, bars, pseudobulges) at $z \simeq 3$ [181]. MOND was the only paradigm to predict such rapid galaxy formation in advance [179].

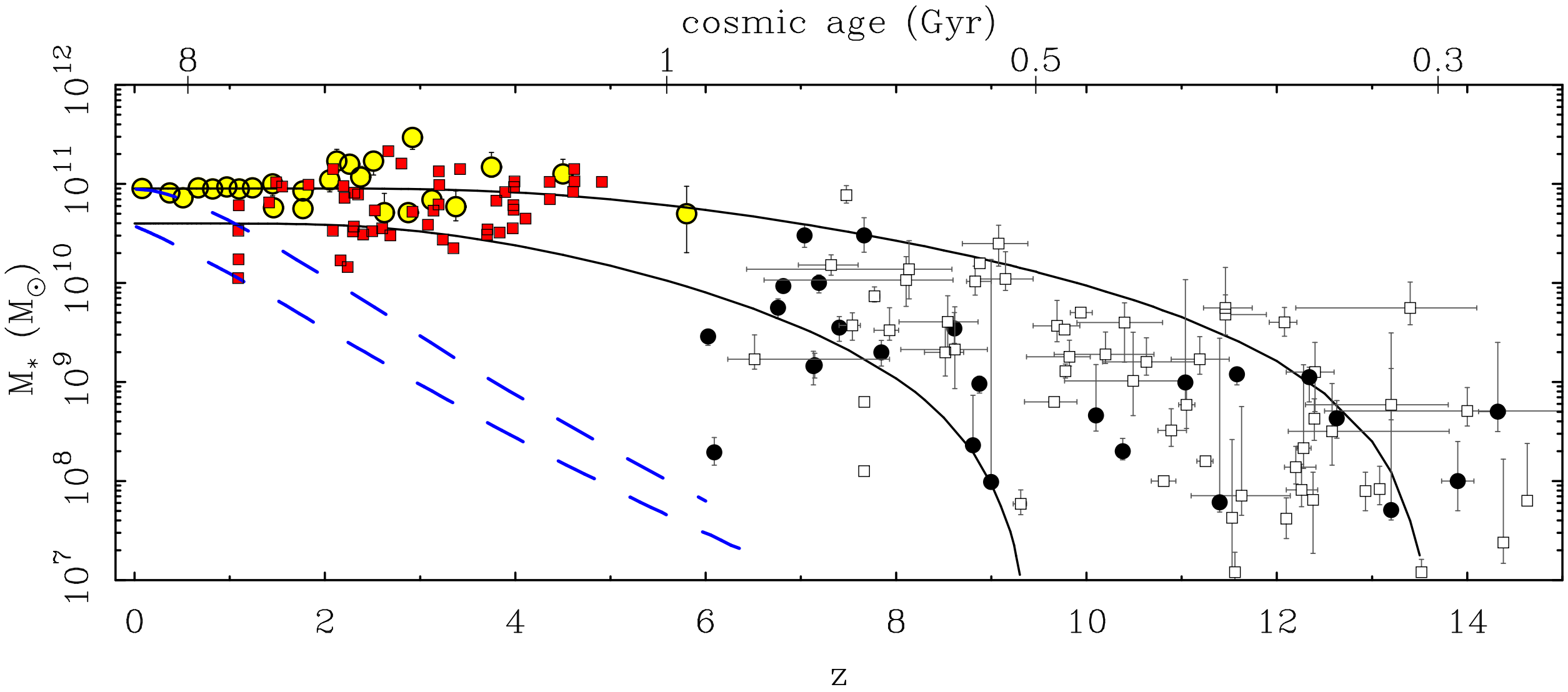

**Figure 10:** The stellar masses of galaxies as a function of redshift, with the corresponding cosmic age noted at top [181]. Yellow circles represent galaxy clusters with many galaxies each [199–201]. Red squares are individual quiescent galaxies [196, 198]. JWST observations of galaxies at $z > 6$ are represented by filled points for spectroscopic redshifts [197, 202–205] and open points for photometric redshifts [206–212]. Lines show the evolutionary trajectories predicted by ΛCDM (dashed blue lines, [213]) and MOND (solid lines, [214]) for early type galaxies that have stellar masses of 4 and $9 \times 10^{10}$ $M_\odot$ at $z = 0$. Massive galaxies in the first billion years came as a tremendous surprise for ΛCDM cosmology, but were explicitly predicted by MOND [179].

**Galaxy clusters at $z \simeq 3$:** The rapid, nonlinear growth of structure would also naturally explain the early appearance of clusters of galaxies [215, 216]. Rich clusters appear earlier [215] and are more massive [217] than anticipated in ΛCDM, and themselves are clustered already at surprisingly high redshift ($z \simeq 6$ [216]). The velocity dispersions of clusters of galaxies at $z > 2$ are roughly double that seen in ΛCDM simulations, but consistent with the inferred masses of such objects in MOND [181]. MOND also anticipated the early emergence of the cosmic web as traced at $z \approx 6$ by the quasar correlation function [218].

**Voids, superclusters, and inhomogeneity at $z \simeq 0$:** In the late Universe, voids are expected to be both large and empty [46, 190], an observation that is challenging to explain in the ΛCDM paradigm [219]. By the same token, vast structures like Laniakea [220] and Hooleilana [221] have more complex velocity fields than anticipated by linear theory, and may be superclusters near maximum expansion at present. On the largest scales, the Universe may become inhomogeneous and anisotropic at late times [37], although the scale of inhomogeneity depends on the accelerated expansion, which imposes homogeneity on the largest scales [179]. For a review of these aspects see [222].

In this context, the near equality $a_0 \simeq a_\Lambda$ is particularly intriguing. Importantly, the persistent cosmic dipole anomaly, that is, the discrepancy between the amplitude of the CMB dipole and that of the kinematic dipole inferred from galaxy number counts, has become very significant ($\sim 5\sigma$) using both radio and near-infrared (NIR) surveys [223, 224]. This discrepancy may indicate an anisotropic and inhomogeneous Universe on scales of hundreds of Mpc, as predicted by MOND long ago [37, 179]. Large-scale inhomogeneity may also have implications on the measurements of $H_0$ [225–228].

**Early reionization at $z > 15$:** Rapid structure formation predicts early reionization [51]. The universe must transition from the dark ages of neutral gas following recombination to the highly ionized state of the inter-galactic medium (IGM) today. The timing of the appearance of the first ionizing sources is earlier in MOND than in $\Lambda$CDM so that the onset of reionization should occur at $z > 10$ [180] instead of $z < 10$ [229, 230]. The specific model of Ref. [185] has $\tau = 0.17$, but the precise value is challenging to specify given the astrophysical uncertainties [231]. Observational recovery of the history of reionization is a work in progress [232], but there are already indications of some lines of sight that are surprisingly transparent to ultraviolet radiation to $z \simeq 13$ [203, 233]. Indeed, there appear to be too many ultraviolet photons at high redshift [234, 235] to be consistent with Planck constraints [236] on reionization in the context of $\Lambda$CDM. This is precisely the tension anticipated to be caused by early structure formation in MOND [185].

**Strong 21-cm absorption signal:** The emergence of the first stars at cosmic dawn should result in an absorption signal in 21 cm against the backdrop of the CMB [231]. The absorption signal is likely to be stronger in MOND than in $\Lambda$CDM [186]. Indeed, the model of Ref. [185] predicts cosmic dawn at $z = 17$ and an absorption depth consistent with that reported by EDGES [237]. The absorption signal should also be stronger during the dark ages ($z \simeq 100$) when baryonic oscillations may still be present as sharp features in the power spectrum. At later times, nonlinear mode mixing is expected to smooth over such features [101], reducing their utility as tests at low redshift [238].

**Cosmic microwave background:** A widespread presumption seems to be that non-baryonic, cold DM is the *only* way to fit the acoustic power spectrum of the CMB. It is not: there are now multiple examples of relativistic extensions of MOND that can explain these observations [239–241]. The scalar fields in these theories can oscillate independently from the baryons in analogy with cold DM, generalizing the possible explanations for these data (see Sect. 5). It is also possible to reproduce the observed linear matter power spectrum at $z \simeq 0$ [239], though it remains to be seen whether this is in line with what we describe above.

**Hubble tension:** There is a significant tension [242] between the expansion rate of the universe measured locally ($H_0 = 73.50 \pm 0.81 \text{ km s}^{-1} \text{ Mpc}^{-1}$ [243]) and that obtained from CMB experiments ($H_0 = 67.19 \pm 0.38 \text{ km s}^{-1} \text{ Mpc}^{-1}$ [244]). The analysis of the acoustic power spectrum of the CMB assumes linear growth in order to calculate the effects of gravitational lensing [245] between the emission of the background radiation from the surface of last scattering at $z = 1090$ and its observation at $z = 0$. If structure grows more rapidly than that, as expected in MOND [179, 214] and seen in JWST observations [181], there may be excess lensing that subtly skews the determination of $H_0$ [182]. If so, the systematic error in $H_0$ is not in local data but in the assumptions made in the analysis of the CMB data (not in the data themselves).

The MOND acceleration constant as it appears in the BTFR gives $H_0 = 75.1 \pm 2.7 \text{ km s}^{-1} \text{ Mpc}^{-1}$ [69], consistent with local determinations. More generally, MOND implies the need for a deeper theory (Sect. 5), so tensions in cosmic parameters (and the need to invoke DM and DE) may be indications that $\Lambda$CDM is merely an approximation to the deeper theory.

### 1.1.8 Tests of MOND: predictive successes and falsification claims

There are many tests of MOND. A summary of tests is given in Tables 3 and 4. Tab. 3 lists primary predictions that follow from the basic axioms of MOND [48, 49] or are otherwise generically anticipated (e.g., disk stability). Tab. 4 includes predictions that were derived in specific MOND theories, such as AQUAL, QUMOND, Aether-Scalar-Tensor (AeST), and Khronon (see Sect. 1.2 and Sect. 5), or are based on some auxiliary assumptions. Specific MOND theories (e.g., MG vs. MI) may differ in their predictions here. In these tables, the check mark indicates that the test has been passed, the cross mark that it has not been passed, and the question mark that the situation is unclear. How we decide between theories depends on how we weigh the various lines of evidence listed in these tables.

MOND makes specific predictions for the dynamics of systems in the low-acceleration regime. A remarkable number of these predictions have been corroborated by subsequent observations. Many of these predictions are unique to MOND, and often lack satisfactory interpretations in terms of DM [12, 47]. We do not expect a universe made of DM to look so much like MOND.

As with any theory, some observations are problematic for MOND. The vast majority of these problems have been resolved over time [10, 12, 13, 16, 18, 46, 47, 246, 247]. To give a specific example, Ref. [248] pointed out that the dwarf galaxy DDO 154 provides a strong test of MOND because it is in the low-acceleration regime and is composed mostly of gas so that the stellar mass-to-light ratio is functionally irrelevant as a fitting parameter, thus making this galaxy a practically parameter-free test. Ref. [249] found that the outer part of the rotation curve of this galaxy was not flat but declining, contradicting MOND. Subsequent, more extended observations [250] showed instead that the rotation curve remains flat to larger radii, as expected in MOND. Consequently, what appeared to be falsification instead turned out to be corroboration. There are now many examples of gas rich dwarf galaxies that provide positive, parameter-free tests of MOND [251]. This archetypal story has been repeated many times: the observational experience has been that as the data improve, they usually converge to the predictions of MOND [12, 18, 95].

Nevertheless, genuine problems do exist, some of which might rise to the level of falsification. Given that any test involves auxiliaries, “falsification” is rarely a one-line verdict in practice. A pragmatic standard for considering an anomaly to constitute a serious problem has been amply investigated in the philosophy of science [252, 253]: (i) the anomaly is robust across independent analyses, (ii) it is specific and discriminating, and (iii) repairing it requires some major new fix that is not independently motivated.

Two prominent examples of observations that have been pointed out as possibly fatal for MOND are clusters of galaxies and galaxies that appear to lack DM. Galaxy clusters are genuinely problematic for MOND, but are not a clean win for $\Lambda$CDM cosmology either. Galaxies that appear to lack DM do not satisfy either (i) or (ii). We discuss each in more detail below.

**Table 3:** MOND Primary Predictions and Tests

| System | Prediction | Result | References |
|---|---|---|---|
| **Rotationally Supported Galaxies** | | | |
| | **Rotation Curves** | | |
| | Asymptotically Flat Rotation Curves | ✓ | [31, 59, 96, 254–260] |
| | Flatness Extended by Weak Lensing | ✓ | [60, 64] |
| | Detailed Rotation Curve Fits | ✓ | [43–45, 172, 251, 261–263] |
| | **Mass–Asymptotic Speed Relation** | | |
| | BTFR with slope 4: $M = AV_{\mathrm{f}}^4$ | ✓ | [65, 68, 70, 71, 260, 264] |
| | BTFR Normalization $= \chi(a_0 G)^{-1}$ | ✓ | [66, 121, 171] |
| | No Second Parameter Dependence | ✓ | [67, 88, 90, 265] |
| | Negligible Intrinsic Scatter | ✓ | [66–68, 71, 266–268] |
| | **Radial Acceleration Relation** | | |
| | Newtonian limit $a \to g_{\mathrm{N}}$ for $a \gg a_0$ | ✓ | [51, 56, 105, 107] |
| | DML $a \to (g_{\mathrm{N}}\, a_0)^{1/2}$ for $a \ll a_0$ | ✓ | [51, 56, 105–108, 111] |
| | Small Intrinsic Scatter | ✓ | [56, 106, 108, 168, 269, 270] |
| | **Central Surface Density Relation** | | |
| | Surface Density Scale $\Sigma_M = a_0/(2\pi G)$ | ✓ | [120, 121, 123, 133, 271] |
| | $\varSigma_0^{\mathrm{d}} \to \varSigma_0$ for $\varSigma_0 \gg \Sigma_M$ | ✓ | [120–122, 124] |
| | $\varSigma_0^{\mathrm{d}} \to (4\varSigma_{\mathrm{M}}\varSigma_0)^{1/2}$ for $\varSigma_0 \ll \Sigma_M$ | ✓ | [120–122] |
| | No Second Parameter Dependence | ✓ | [120] |
| | Small Intrinsic Scatter | ✓ | [120] |
| | Maximum Disk Surface Density | ✓ | [47, 95, 116, 133] |
| **Pressure Supported Galaxies** | | | |
| | Weak Gravitational Lensing Masses | ✓ | [64, 72, 272] |
| | Small Discrepancies in Giant Ellipticals | ✓ | [144, 161, 273–279] |
| | Large Discrepancies in Dwarf Spheroidals | ✓ | [56, 149, 280, 281] |
| | Detailed $\sigma(r)$ in Dwarf Spheroidals | ? | [282–285] |
| | Newtonian virial theorem for $g_{\mathrm{N}} \gg a_0$ | ✓ | [102, 142, 143, 286] |
| | DML virial theorem for $g_{\mathrm{N}} \ll a_0$ | ✓ | [102, 142, 143, 286] |
| **Novel Galaxy Types** | | | |
| | Low Surface Brightness Galaxies | ✓ | [45, 95, 98, 261, 287] |
| | Gas Dominated Galaxies | ✓ | [171, 251, 288] |
| | Ultra Diffuse Galaxies | ? | [156, 247, 289–293] |
| | Ultra Faint Dwarfs | ? | [56, 174, 285, 294] |
| **Groups of Galaxies** | | | |
| | Galaxy Kinematics | ✓ | [9, 73–76, 143] |
| | Gravitational Lensing | ✓ | [72] |
| **Clusters of Galaxies** | | | |
| | Galaxy Kinematics | ✗ | [9, 115] |
| | Hot-Gas Hydrostatic Equilibrium | ✗ | [83, 84, 295–299] |
| | Gravitational Lensing | ✗ | [114, 300–304] |
| | Mass–Temperature Relation Slope | ✓ | [46, 305, 306] |

**Table 4:** MOND Secondary Predictions and Tests

| System | Prediction | Result | References |
|---|---|---|---|
| **Binary Stars** | | | |
| | Wide Binary Orbits | ? | [307–319] |
| **Systems Subject to Disruption** | | | |
| | Asymmetry of Star Cluster Tidal Tails | ✓ | [152, 320, 321] |
| | Dwarf Galaxies in Galaxy Clusters | ✓ | [164] |
| **Rotationally Supported Galaxies** | | | |
| | Stellar Population Mass-to-Light Ratios | ✓ | [45, 51, 322] |
| | Stellar Bars and Spiral Arms | ✓ | [47, 136, 161, 323, 324] |
| | Vertical Dynamics | ? | [47, 95, 325–328] |
| **Binary & Interacting Galaxies** | | | |
| | Pairwise Velocities | ✓ | [9, 18, 329, 330] |
| | Dynamical Friction | ? | [135, 331–333] |
| | Tidal Tail Morphology | ✓ | [333] |
| | Tidal Dwarf Galaxies | ? | [334–337] |
| | Polar Rings | ✓ | [338] |
| | Planes of Satellites | ? | [339, 340] |
| **Clusters of Galaxies** | | | |
| | Collision Velocities | ✓ | [217, 341, 342] |
| | Bulk Velocities | ✓ | [343, 344] |
| | Early Formation | ✓ | [181, 201, 217] |
| **Structure Formation** | | | |
| | Galaxy Power Spectrum | ✓ | [10, 188–190] |
| | Baryon Acoustic Oscillation | ? | [345] |
| | Large, Mostly Empty Voids | ✓ | [46, 219] |
| | Massive Galaxies at $z \gtrsim 10$ | ✓ | [179, 181] |
| | Early Emergence of Cosmic Web | ✓ | [218, 346, 347] |
| | Early Reionization | ? | [185] |
| | Dark Ages & Cosmic Dawn | ? | [186] |
| **Cosmology** | | | |
| | Geometry | ? | [239–241] |
| | Expansion History | ? | [239–241] |
| | Background Radiation | ✓ | [239–241] |
| | Big Bang Nucleosynthesis | ✓ | [179] |
| **External Field Effect** | | | |
| | EFE in Dwarf Satellite Galaxies | ? | [149, 160, 174, 281, 294, 348] |
| | EFE from Large Scale Structure | ? | [61–63, 169, 349] |
| **Solar System** AQUAL/QUMOND EFE Quadrupole | | | |
| | Cassini Spacecraft | ✗ | [153–155, 350–352] |
| | Trans-Neptunian Objects | ✓ | [353, 354] |
| | Long Period Comets | ✗ | [355] |

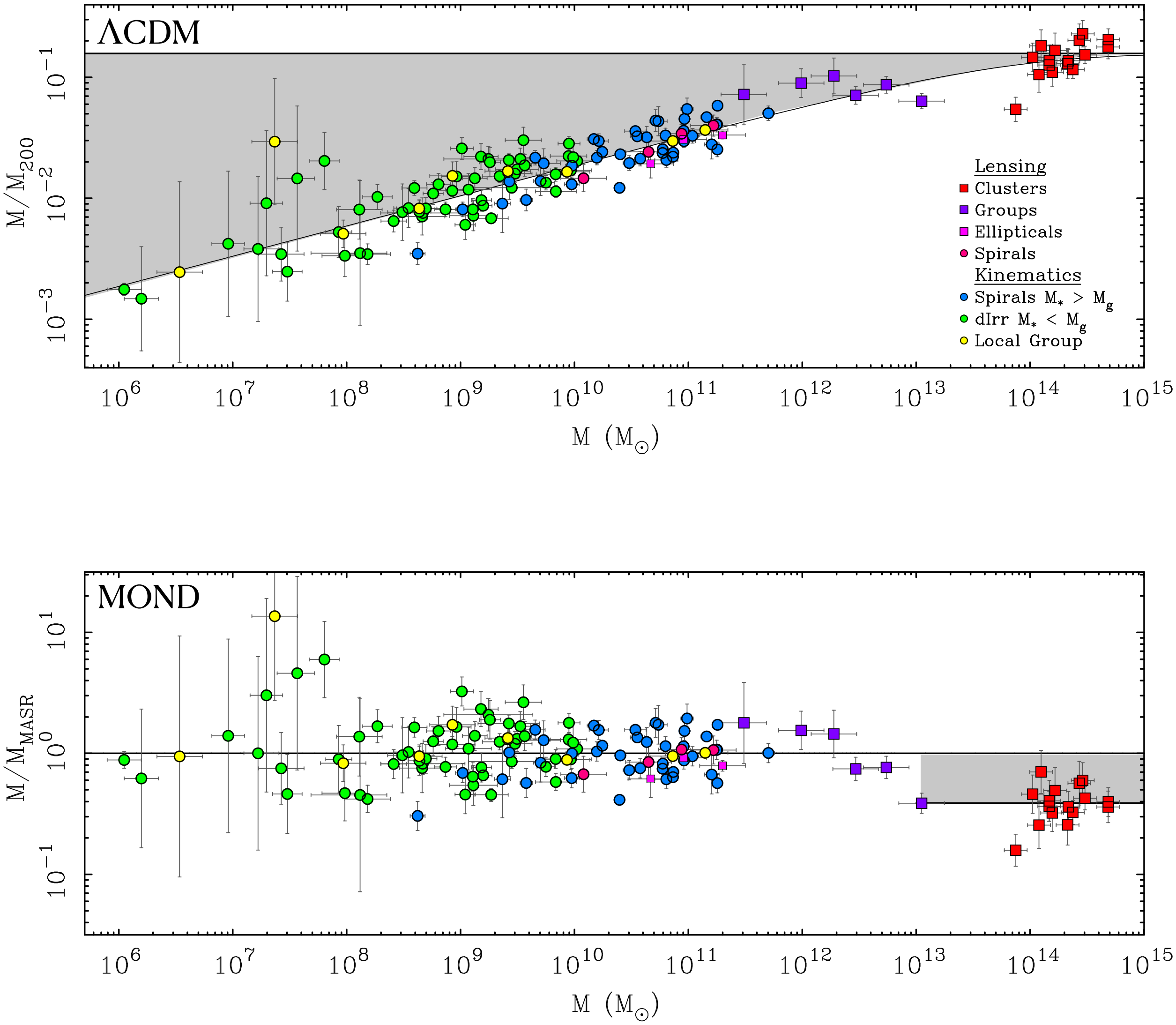

**Figure 11:** The baryon fraction in ΛCDM (top panel) and MOND (bottom panel) over 9 orders of magnitude in baryonic mass $M$. The data [72] are the same as in Fig. 4, with the halo mass in ΛCDM taken to be $M_{200} = (3.3 \times 10^5 \; \mathrm{M}_\odot \, \mathrm{km}^{-3} \, \mathrm{s}^3) \, V_{\mathrm{f}}^3$ [72] and $M_{\mathrm{MASR}}$ from Eq. (7) in MOND. In both theories, there are objects for which the mass of detected baryons falls short of that expected for the observed kinematics (shaded regions). In ΛCDM, rich clusters of galaxies are consistent with the cosmic baryon fraction (horizontal line), but lower mass systems fall short by an increasingly large factor. In MOND, the situation is reversed: galaxy clusters suffer a missing baryon problem, but lower mass systems do not.

**Clusters of galaxies including the Bullet Cluster:** The amplitude of the mass discrepancy in rich, X-ray emitting clusters of galaxies is not entirely explained by MOND [83, 84, 114, 115, 296, 298]. These systems require more mass than meets the eye, a seemingly dire problem for a theory that would dispose of the need for dark matter. However, “dark matter” is an imprecise term. In conventional cosmology, there is a clear need for some form of non-baryonic DM that itself requires new physics. This is not the case in MOND, where the unseen mass in clusters could be some non-luminous form of mundane material [85, 169, 356].

For many decades after Zwicky’s pioneering work on clusters [357], the dominant form of normal matter was thought to be the stars in cluster galaxies. It was only with the advent of X-ray satellite telescopes that the plasma in the ICM was recognized to outweigh the stars in galaxies. In effect, there had been two missing mass problems, one of them being the unseen baryons of the ICM. So it has already happened that there was a large but unseen reservoir of baryons, and it could happen again [85, 169, 356]. In ΛCDM, rich clusters have baryon fractions consistent with the cosmic value, but all systems of lower mass fall short (Fig. 11), so there is a need for unseen baryons in both paradigms [72, 86, 87, 358]. Surely, we must worry about the factor of $\sim$2 of missing baryons required by MOND in galaxy clusters, as well as the factor of $\sim$100 of missing baryons required by ΛCDM in dwarf galaxies (Fig. 11).

Perhaps the most famous example of DM in clusters is the Bullet Cluster [359]. This is a dramatic illustration of the same problem noted above. Since the residual mass discrepancy in clusters was already known [10], it would have been strange had the Bullet Cluster not shown the same discrepancy as other clusters. The only new constraint on the nature of the unseen mass provided by the Bullet Cluster is that it is collisionless, as it appears to follow the galaxies rather than the shocked plasma of the ICM [360]. Indeed, the distribution of the observed baryons is predictive of the shape of the gravitational lensing signal in MOND [303, 304].

The high collision speed of the Bullet Cluster [359] provides a separate test of both DM and MOND. This is problematic for ΛCDM [361, 362] but occurs naturally in MOND [341]. So the need for unseen mass may favor ΛCDM, but the collision velocity favors MOND. Taking both results at face value, this one object falsifies both theories.

Clusters provide other tests. These include the slope of the mass-temperature relation, the formation epoch of massive clusters, and their bulk velocities. Conventionally we expect the X-ray emitting gas to follow a mass-temperature relation $M \sim T^{3/2}$ while MOND predicts $M \sim T^2$; the latter is more consistent with the data [46, 306]. MOND predicts [179] that massive clusters should form earlier than expected in ΛCDM; there is growing evidence for this [181, 217, 342]. Similarly, it is possible for the bulk velocities of clusters to be large in MOND [343], a puzzling result in ΛCDM [344]. Neither MOND nor ΛCDM provide a completely satisfactory explanation for clusters of galaxies; which seems better depends on which observations are considered more important.

**DM-free galaxies:** An isolated system in the low-acceleration regime should exhibit a mass discrepancy. A failure to do so would be a counterexample to MOND. Dedicated searches have been made for such systems among tidal dwarf galaxies (TDGs) [334, 336, 363, 364].

Tidal interactions between giant galaxies produce tidal debris that might sometimes form new dwarf galaxies [365]. Thanks to the expected difference in the phase-space distribution of dark and luminous matter in disk galaxies, the two mass components can separate, potentially leading to TDGs that lack DM. In contrast, a force law like MOND cannot be switched off or stripped away, so ironically, a TDG that shows no need for DM would be a positive indication of the existence of DM.

Applications of this test are mixed, with some favoring MOND [334] and others favoring DM [336]. A problem with interpreting these data is that the more obvious TDG candidates appear in systems where the interaction is still ongoing, so they may not have had time to settle into an equilibrium configuration [336] as assumed by most analyses. This issue afflicts all current claims of DM-free galaxies: it is unusual to find a galaxy devoid of DM in a universe made of DM that requires DM to form galaxies, so one is driven to interpretations that involve rather dramatic non-equilibrium events [366], at which juncture there is no reason to expect the equilibrium predictions of either DM [367] or MOND [156, 157] to hold.

Perhaps the most famous example of a putative DM-free galaxy belongs to the class of UDGs: NGC 1052 DF2 [289]. The stars-only velocity dispersion of NGC 1052 DF2 is about 8 km s$^{-1}$, but there are a number of measurements in the literature, the most recent of which are $6.3^{+3.1}_{-3.7}$ km s$^{-1}$ and $9.2^{+3.8}_{-4.5}$ km s$^{-1}$ [368]. These are consistent with stars alone, but do not differ significantly from the MOND prediction of $13.4^{+4.8}_{-3.7}$ km s$^{-1}$ [290]: all three of these numbers are consistent with 10 km s$^{-1}$ at $1\,\sigma$. In addition, any dynamical analysis of UDGs (both in MOND and in ND with DM) critically depends on their assumed distances, which are significantly uncertain (see Sect. 2.1.4 for a detailed discussion).

**The rest of the Universe:** The problems noted above should be considered in conjunction with the many predictive successes of MOND (Tab. 3) — successes that are not shared by DM [47]. The vast majority of galaxies are in excellent agreement with MOND, which has enjoyed repeated success across a wide variety of heterogeneous systems. Many of the observations that test MOND arrived decades after its introduction in 1983. As databases expanded and diversified, the same core MOND predictions have been repeatedly confronted with genuinely new measurements for different types of systems (see Tab. 3 and Tab. 4). MOND has excelled at predicting the properties of new types of galaxies, correctly anticipating the properties of LSB galaxies, dwarf galaxies both with and without large amounts of atomic gas, and bright galaxies at high redshift. It is the only theory that has been repeatedly employed successfully to correctly predict the kinematics of specific galaxies in the real universe [160, 171, 281, 290, 294], a capacity not provided by cosmological DM simulations that can at best quantify the statistical properties of simulated galaxy-like objects. The pattern of novel predictive successes has repeated and persisted to the point that it is no longer plausible to attribute the agreement to coincidence. For an incorrect theory to enjoy so many unique predictive successes seems miraculous [369].

There is a separate question of how agreement with data is achieved. If a framework can accommodate almost any outcome by sufficiently flexible adjustments, then agreement is evidentially weak: the test has little confirmatory force when a hypothesis can pass it even if it was false, i.e., when the test did not place the claim at genuine risk [252]. MOND is parametrically simple, so it has a restrictive structure: there is limited scope to accommodate discrepant data by varying parameters from system to system. There is a one-to-one correspondence between the observed distribution of matter and the separately measured gravitational acceleration. This is not the case in DM models, which inevitably require more parameters to describe the unseen mass and thus have access to a vastly larger parameter space of possible outcomes. There is, in particular, no reason to expect a one-to-one correspondence between baryons and kinematics when DM dominates the dynamics. Yet this is true across populations of galaxies (the RAR) and also within individual galaxies, where features like bulges and spiral arms in the light distribution have corresponding features in the kinematics (Renzo's rule [370]). Fitting such details is a hallmark of MOND but a non sequitur with DM. Consequently, the predictions of MOND are subject to considerably greater risk than those of DM models: it is easier to tell if MOND goes wrong than if DM does so [261]. Of the two, it is DM that can accommodate virtually any observation.

### 1.1.9 Accommodation in $\Lambda$CDM cosmology

There are various studies claiming that the MOND phenomenology is “natural” in a $\Lambda$CDM context [371–374]. These claims of “naturalness” can be easily refuted. First of all, from a methodological perspective, it is self-evident that reproducing some phenomenology a-posteriori carries less evidentiary weight than predicting it a-priori [375]. In addition, many of these claims often re-produce only a small subset of the MOND phenomenology, while failing in others. Reproducing a semblance of the RAR is often depicted as a success in this regard, but doing so is a necessary but not sufficient requirement. For example, Ref. [376] claims to reproduce the RAR, but fails to reproduce the rotation curves of individual galaxies [377]. Moreover, these simulations cover only 0.05% of the mass range of the rotationally supported galaxies that define the empirical RAR [56]. This obviously provides no explanation for the many galaxies outside the simulated mass range, which includes many low mass galaxies that are known to be problematic for ΛCDM in terms of the cusp-core [378] and diversity [89, 113, 287] problems.

In general, it is important to appreciate how these ΛCDM models are built and how they work. On top of the cosmological simulations of pure DM halo formation, which employ relatively simple physics, there are a variety of approaches to treat the much more complicated baryonic physics, which determines how the directly observed Universe should look. These approaches range from simple analytic considerations and semi-empirical models [93, 267, 269, 373, 379], to hydrodynamical simulations [372, 374, 376, 380]. We discuss the basics of two general approaches in turn without delving into the many detailed differences between competing implementations.

**Semi-empirical models and abundance matching:** Semi-empirical models do not explicitly model the formation and evolution of the baryonic components of galaxies, but assume that they will form “just right” inside ΛCDM-motivated halos, resembling present-day galaxies in their structural properties (masses, sizes, gas fractions, and so on). Namely, they aim to reproduce the salient properties of the observed Universe by making various plausible assumptions or by taking partial inputs from observations regarding the properties of the baryonic component that forms within a given DM halo. The idea behind these models is to isolate the complex baryonic physics of galaxy formation from the properties of DM halos predicted by cosmological N-body simulations. Thus, these models test the “backbone” ΛCDM cosmology in a most favorable scenario. The basic input, in addition to ΛCDM cosmology, is that the predicted abundances of DM halos must match the observed abundances of galaxies, so a DM halo of a given mass is assigned to a galaxy of a given stellar (or baryonic) mass with a typical scatter of 0.1-0.2 dex. This scatter is meant to account for the complexity of galaxy formation and evolution inside DM halos [381, 382], but may, in fact, be an unrealistic underestimate. This procedure is generally called “abundance matching”.

The ΛCDM halo mass function is a power law with a steep slope, while the observed stellar mass function is a Schechter function with a shallower power-law slope below a characteristic mass, so one immediately infers two general results: (1) the ratio of detected baryons to DM must systematically change with halo mass (Fig. 11), and (2) there is a characteristic stellar mass scale of $\sim 5 \times 10^{10}\ \mathrm{M}_\odot$ in galaxy formation, corresponding to the knee of the Schechter function [383]. The first result indicates that the variation in the apparent baryon fraction implied by abundance-matching models is similar to that implied by the observed BTFR when interpreted in a ΛCDM context [72, 379]. This makes it possible to crudely approximate the observed BTFR within the mass range below the knee of the Schechter function. The second result, however, is highly problematic because it implies that the BTFR should display a change in slope or some curvature corresponding to the knee of the Schechter function. This is not observed [260, 384]; the BTFR/MASR is linear (in log space) from $M \simeq 10^6\ \mathrm{M}_\odot$ up to $M \simeq 10^{13}\ \mathrm{M}_\odot$ (Fig. 4).

Reproducing a relation like the RAR requires additional assumptions on the baryonic mass distribution, the halo density profile, and their characteristic sizes [267, 269, 373, 379]. This is because abundance matching in itself speaks only of the total halo and baryonic masses of a galaxy, while the RAR speaks of local halo and baryonic accelerations, which require knowledge of the detailed mass distributions $\rho_{\mathrm{DM}}(r)$ and $\Sigma_b(R)$ of the two components. To complicate things further, if one introduces in abundance-matching models the single aspect of galaxy formation physics that we know well — the gravitational pull of baryons inside DM halos — the resulting adiabatic contraction of DM halos leads to model galaxies that do not match the observed RAR [93]. Instead, to reproduce the observations, DM halos need to expand rather than contract after baryons fall in their potential wells [267, 269, 385]. Despite its apparent absurdity, this idea is at the base of many $\Lambda$CDM models in which supernovae and black-hole (BH) feedback counteract halo contraction, leading to a net halo expansion. Such a halo expansion should occur not only in low-mass galaxies with shallow potential wells (e.g., to solve “cusp-core” problem [378]) but also in high-mass galaxies [386, 387] where their deep potential wells makes it more difficult to obtain the required expansion [388].

Most importantly, even in this most favorable scenario where baryonic physics is assumed to work “just right”, the hierarchical growth of DM halos imprints a scatter on the dynamical scaling laws (e.g., BTFR, RAR, CSDR) that is larger than observed [67, 267, 269, 387]. The level of scatter implemented in the abundance-matching procedure is likely a lower limit to the true intrinsic scatter expected in the general DM paradigm, given the complexity of baryonic physics. If galaxies form inside DM halos, their dynamical scaling laws should display significant intrinsic scatter, contrary to observations (Figs. 4, 6, 7, 8).

**Hydrodynamic simulations:** Cosmological hydrodynamic simulations aim to model the complex physics of galaxy formation (gas accretion, gas cooling, star formation, BH formation, stellar and BH feedback, and so on) together with the hierarchical growth of DM halos across cosmic time. Most of these physical processes occur at physical scales that are unresolved in these cosmological simulations, so they are modeled using so-called “sub-grid” prescriptions. The various parameters in these sub-grid prescriptions are generally tuned to reproduce the observed stellar mass function (or the stellar mass – halo mass relation from abundance-matching studies), as well as other properties of galaxies at $z \simeq 0$, which vary depending on the simulation [389]. Then, given the results of semi-empirical abundance-matching models, it should not be surprising that some simulations are able to provide BTFR and RAR in the right ballpark [374, 376, 380]. Yet, other simulations with similar baryonic physics do not reproduce the observed relations [106, 390]. Clearly, the outcome of these hydrodynamical simulations is not generic, but depends on the sub-grid prescriptions. More worryingly, some simulations are modified a-posteriori (so-called “post processing”) to match the observations, such as the arbitrary rescaling of the stellar mass employed in Ref. [372] to match the RAR. In the DM context, the observed coupling between baryons and dynamics is unnatural: the baryonic physics of galaxy formation inside DM halos must work in unexpected ways to mimic MOND.

**Weak lensing constraints:** Usually, the claims to explain the MOND phenomenology in terms of $\Lambda$CDM apply only over a finite dynamic range in acceleration. No existing $\Lambda$CDM model survives the test provided by data from the weak gravitational lensing of isolated galaxies [64, 111]. These data imply circular-velocity curves that remain flat for many hundreds of kpc (Fig. 3), beyond the nominal virial radii of DM halos where declining circular velocities should be observed. In terms of acceleration, these data extend the RAR to $a \simeq 10^{-13}\ \mathrm{m\,s^{-2}}$ where the predictions of different models diverge. For example, Ref. [373] find that their AM models predict a minimum observed halo acceleration of $a_{\mathrm{min}} \simeq 10^{-11}\ \mathrm{m\,s^{-2}}$, above which the RAR must remain. This is clearly excluded by the observed dynamics of galaxy groups (e.g., [76]), and the more recent lensing data (Fig. 6), implying accelerations as low as $\sim 10^{-12}\ \mathrm{m\,s^{-2}}$ and lower. In contrast, Ref. [391] find that their simulations predict that the RAR returns to Newtonian behavior at low acceleration parallel the dotted line in Fig. 6, which is also not observed. These two examples of ΛCDM models make very different predictions; others are possible. By adjusting the various free prescriptions that go into the simulations, ΛCDM could be made to accommodate any outcome between these extremes. For example, yet another ΛCDM simulation [390] gives a RAR that shows no break at all, with a single slope that conflicts with observation at both low and high accelerations. Only MOND survives the test posed by recent data at accelerations $< 10^{-11}\ \mathrm{m\,s^{-2}}$ [76, 111].

These considerations do not establish that MOND is correct, but they do provide strong reasons to take it seriously as a research program.

## 1.2 Nonrelativistic theories

**Contributor:** Mordehai Milgrom

The final theory behind MOND has not been pinpointed yet. Instead, there are several full-fledged theories, and several frameworks for theory classes that have been put forth, and that have served for making detailed predictions. These theories cannot be fully trusted on all their predictions – they can, in fact, differ greatly among themselves on some so-called “secondary” predictions. But all these theories agree on some core of “primary” predictions. (Many predictions of both types are described in Sect. 1.1.) This is because all these theories share some basic core tenets of MOND, with the primary predictions following from only these tenets. We can take the following as the defining tenets for nonrelativistic MOND [e.g., 48, 49]:

1. MOND introduces a new constant, $a_0$, with the dimensions of acceleration, which marks the boundary between the Newtonian and the deep-MOND regime, and appears ubiquitously in deep-MOND dynamics.

2. A MOND theory should tend to ND in the limit of high accelerations (formally achieved by taking $a_0 \to 0$ in the theory’s action, or in relations that follow from the theory).

3. In the opposite DML, the dynamical equations of motion become spacetime SI [392]; i.e., invariant under

   $$(t, \mathbf{r}) \to \lambda(t, \mathbf{r}). \tag{16}$$

   In action-based theories, it is enough that the action scales by a multiplicative factor to ensure this (see, e.g., Refs. [50, 392]). This limit is achieved formally by taking in a MOND relation, $a_0 \to \infty$, and $G \to 0$, while $\mathcal{A}_0 \equiv G a_0$ is kept fixed. SI is required also in the weak-field (static) limit of relativistic MOND theories.

4. As a minimalist requirement – and until forced to proceed otherwise – we should require that $a_0$ is the sole new dimensionful constant in the theory.

   Additional requirements that we want to make, that are not MOND specific, are

5. The usual conservation laws (energy, momentum, and angular momentum) hold.

6. Some form of boost invariance – like Galilei invariance in ND, and Lorentz invariance in standard relativity. Reference [393] (Sec. III there) brings reasons to require this. For example, two identical galaxies that move with respect to each other should have the same internal dynamics.

7. Universality of free fall in a gravitational field even in the DML.

8. Specifically, small composite bodies should move on the same trajectories whatever the internal accelerations of their constituents are, i.e., whether they are high or low in the MOND sense. This is the requirement of a “correct” center-of-mass motion of composite bodies.

9. Dynamics of test bodies asymptotically far from a bound and isolated massive body should depend only on the total mass of the body.

   While this section deals with NR theories, we note that even before addressing fully relativistic aspects of MOND theories, we need to supplement the above by a requirement from the weak-field (“static”) limit of viable relativistic theories, to ensure that they predict “correct lensing” by systems that, in themselves, are NR, such as galaxies and other galactic systems. The requirement is as follows:

10. Relativistic test particles (e.g., light) and NR ones (e.g., stars and gas in galaxies) point to the same mass anomalies in NR systems. For metric, MG, relativistic theories, this means that the weak-field metric can be brought to the same form as in GR in terms of the NR gravitational potential – the Newtonian potential in GR, and the MOND potential in MOND) (see Sect. 5).

All the relativistic theories discussed in Sect. 5 satisfy this last requirement, which implies, for instance, that the weak-field limit of such theories is SI in the above sense [58].

These tenets alone, while quite powerful, do not dictate the dynamics under all circumstances. For this we need a full-fledged MOND theory, on a par with ND. A NR MOND theory is one that embodies these tenets.[2]

The Newtonian action underlying the dynamics of a self-gravitating, many-body system of (pointlike) masses $m_{\rm p}$, on trajectories $\mathbf{r}_{\rm p}(t)$, is $I = \int L~dt$, with the Lagrangian

$$L = -\frac{1}{8\pi G}\int (\nabla\phi_{\rm N})^2 d^3r + \sum_{\rm p} m_{\rm p}\left[\frac{1}{2}\mathbf{v}_{\rm p}^2 - \phi_{\rm N}(\mathbf{r}_{\rm p})\right]. \tag{17}$$

Here, the first term is the gravitational Lagrangian, the second is the particle kinetic action, and the last is the particle-gravity interaction Lagrangian, and $\phi_{\rm N}$ is the Newtonian potential.

A NR MOND theory modifies this action into one that satisfies the basic tenets of MOND. Such a theory should predict the motions of bodies in gravitating systems. This involves predicting particle trajectories, $\mathbf{r}(t)$, velocities, $\mathbf{v}(t)$, accelerations, $\mathbf{a}(t)$, or alternatively, velocity and acceleration fields $\mathbf{v}(\mathbf{r})$ and $\mathbf{a}(\mathbf{r})$. Such quantities are then, clearly, some of the degrees of freedom (DoFs) a MOND theory involves. Their behavior under the scaling of Eq. (16) is obvious.

But MOND theories can involve additional, “auxiliary” DoFs, such as potential fields. These DoFs, call them $\Psi_k$, collectively, can be of any tensorial rank, not only scalars. They do not, generally, have well defined scaling behavior. For example, the MOND potential in a MG theory goes from a $r^{-1}$ behavior in the high-acceleration regime to a $\ln r$ behavior in the DML. However, to ensure SI, the DML forms of such DoFs have to attain a well defined behavior under scaling. Their $[m][\ell][t]$ dimensions, and their behavior under scaling are determined by the way they appear in the theory.

SI in the DML is the main novelty in MOND and is in the basis of some of its important primary predictions. When deriving such predictions one can employ dimensional arguments combined with the SI. It is convenient in such derivations, to normalize the extra DoFs such that, like $\mathbf{r},~\mathbf{v},~\mathbf{a}$, (a) they do not have mass dimensions, always possible by renormalizing the DoFs by powers of $G$, and (b) their scaling dimension, $s$, matches their $[\ell][t]$ dimensions [49, 394]. Namely, if the theory implies that some $\Psi_k$ scales under the scaling of Eq. (16) as $\Psi_k \to \lambda^s\Psi_k$, then, it has dimensions $[\Psi_k] = [\ell]^\beta[t]^\gamma$, such that $\beta + \gamma = s$; this can be arranged by renormalizing $\Psi_k$ by powers of $a_0$. We shall refer to this choice of normalizations as “standardized”.[3]

[2] If need be one can, in principle, relax some of these tenets, e.g., including dimensionful constants in addition to $a_0$. But then some of the compelling and parsimonious simplicity of minimalist MOND is lost, as well as some of its “primary” predictions. The discussion below assumes that all the tenets are obeyed.

[3] Time and coordinates are other dimensionful quantities that enter the theory through space and time derivatives, they clearly already have the above properties, and their presence does not stand in the way of our argument.

For example, the Newtonian potential $\phi_{\rm N}$, which scales like $1/r$, does not satisfy requirement (b), since it has $s = -1$, but $\beta + \gamma = 0$; but, $\tilde{\phi}_{\rm N} \equiv a_0 \phi_{\rm N}$ does have this property.

An immediate result of tenets 3 and 4 is that in the DML of any NR MOND theory (with the “standardized” normalization of the DoFs) only the combination $\mathcal{A}_0$ can appear, not $a_0$ or $G$ separately [48, 49]. This is a hallmark of the DML of MOND theories.[4]

The sole appearance of $\mathcal{A}_0$, in turn, leads to a larger, two-parameter family of scalings under which the DML is invariant, for an isolated system of point masses, $m_{\rm p}$, whose trajectories are $\mathbf{r}_{\rm p}(t)$. These are (dropping the particle index p)

$$m \to \alpha m, \quad \mathbf{r}(t) \to \lambda \mathbf{r}(t/\gamma), \quad \mathbf{v}(t) \to \alpha^{1/4} \mathbf{v}(t/\gamma)$$

$$\mathbf{a}(t) \to \alpha^{1/2} \lambda^{-1} \mathbf{a}(t/\gamma), \quad \mathbf{g}_{\rm N}(t) \to \alpha \lambda^{-2} \mathbf{g}_{\rm N}(t/\gamma), \tag{18}$$

($\gamma \equiv \lambda \alpha^{-1/4}$). Or, for the continuum description, where the system is described by the density and velocity fields $\rho(\mathbf{r}, t)$ and $\mathbf{v}(\mathbf{r}, t)$,

$$\rho(\mathbf{r}, t) \to \alpha \lambda^{-3} \rho(\mathbf{r}/\lambda, t/\gamma), \quad \mathbf{v}(\mathbf{r}, t) \to \alpha^{1/4} \mathbf{v}(\mathbf{r}/\lambda, t/\gamma),$$

$$\mathbf{a}(\mathbf{r}, t) \to \alpha^{1/2} \lambda^{-1} \mathbf{a}(\mathbf{r}/\lambda, t/\gamma), \quad \mathbf{g}_{\rm N}(\mathbf{r}, t) \to \alpha \lambda^{-2} \mathbf{g}_{\rm N}(\mathbf{r}/\lambda, t/\gamma). \tag{19}$$

As shown in Ref. [392], these scalings hold irrespective of the use of standardized normalizations for the auxiliary DoFs (used sometimes only to facilitate the derivation).

In coming to modify the Newtonian action, the most straightforward approach is, arguably, to modify the first term in Eq. (17) into what we would regard as MG theories. Theories that modify the particle-kinetic action can be classified as MI theories [40, 395, 396]. We can also write theories that modify both terms [147, 397]. In all existing MOND theories, the third, $m\phi$, term is not modified.

We can also write theories that start from the equations of motion, without an action basis.

In the relativistic domain, the classification into MG and MI theories is less well defined.

We do not know to what extent MOND enters nongravitational dynamics, but it must do so if MOND turns out to involve modification of inertia. As an example, the inertia of electromagnetic waves is governed by Maxwell’s equations, which will have to be modified to account for gravitational lensing a-la-MOND.

### 1.2.1 Modified gravity

The gravitational sector of MG theories may involve additional gravitational DoFs, $\Psi_k$ – possibly of higher tensorial ranks – that do not couple directly to the masses. So, $\phi$ alone is identified as the MOND gravitational potential, since the particle equation of motion is $d\mathbf{v}/dt = -\nabla\phi(\mathbf{r})$.

**Phantom “dark matter”:** The departure of such theories from ND is in the replacement of the Newtonian potential, $\phi_{\rm N}$, with the MOND potential $\phi$. We can then draw on our intuition and experience with ND, and describe some consequences of MOND MG theories in terms of the Newtonian results for the “dynamical” density distribution [398]

$$\rho_D \equiv \frac{1}{4\pi G}\Delta\phi. \tag{20}$$

[4] As an equivalent definition of the DML, it was shown in [48] that a MOND theory tends to an appropriate DML if, when written in terms of standardized DoFs, it tends to a finite (not infinite and not zero) limit under the following operations: Replace everywhere $G \to \xi G$, $a_0 \to \xi^{-1} a_0$, which correspond to the values of these constants in length and time units rescaled by $\xi^{-1}$. Then, take the limit $\xi \to \infty$. Such a nontrivial limit is clearly invariant under further scaling, and so is SI. And, clearly, only $\mathcal{A}_0$ can appear in the resulting limit.

This fictitious density yields a Newtonian potential $\phi$. The effects of the MOND modification can thus be described as the added Newtonian effects due to a “phantom” density

$$\rho_P \equiv \rho_D - \rho, \tag{21}$$

where $\rho(\mathbf{r}, t) = \sum_{\rm p} m_{\rm p}\delta^3[\mathbf{r} - \mathbf{r}_{\rm p}(t)]$ is the active, gravitational mass density of (“baryonic”) matter. See examples of applications of this concept, e.g., in Sect. 2.4, Sect. 4.2.1, and Sect. 4.2.2.

The effects of phantom matter cannot always be mimicked with real DM. For example, $\rho_P$ is predicted to be negative in some regions of space (see examples in Ref. [398], and the potential for detecting such regions with gravitational lensing, in Sect. 2.4).

**MG theories:** A general, MG Lagrangian would then be of the form [50]

$$L = L_{\rm f}[\phi, \Psi_k; a_0, G] + \sum_{\rm p} m_{\rm p}\left[\frac{1}{2}\mathbf{v}_{\rm p}^2 - \phi(\mathbf{r}_{\rm p})\right], \tag{22}$$

where $L_{\rm f}$ may be a general functional of $\phi$ and $\Psi_k$, and a function of $a_0$ and $G$ (with the standardized DoFs, its mass dimensions can only come from $G^{-1}$, which has to factor out). Even more general Lagrangians consider that $a_0$ may depend on the depth of the gravitational potential, such as in the extended MOND (EMOND) theory proposed by Ref. [399], where $a_0$ is replaced by some $a_0(\phi)$.

Because we are dealing with NR theories, we assume that the instantaneous gravitational fields are determined by the instantaneous mass distribution. $L_{\rm f}$ is thus “static”, i.e., it does not depend explicitly on time, nor does it involve time derivatives of the fields: it is time local, but it may be space-nonlocal.

As shown in Ref. [50], in theories that are governed by the Lagrangian of Eq. (22), the gravitational force on a massive body that is part of a larger system, can be conveniently written in terms of some “stress tensor”, $\boldsymbol{\mathsf{P}}$, that is derived from $L_{\rm f}$. For fields that are solutions of the field equations,[5] we have,

$$\boldsymbol{\nabla} \cdot \boldsymbol{\mathsf{P}} = -\rho\nabla\phi; \tag{23}$$

so, the force on a body in a system is

$$\mathbf{F} = -\int_{\mathcal{V}} \rho\nabla\phi \ d^3r = \int_{\mathcal{V}} \boldsymbol{\nabla} \cdot \boldsymbol{\mathsf{P}} \ d^3r. \tag{24}$$

where the integral is over any volume $\mathcal{V}$ that contains the body, and no other masses.[6] This is very useful, because it shows that in such theories, the force can be written as a surface integral over any surface, $\Sigma_v$, that contains only the body:

$$\mathbf{F} = \int_{\Sigma_v} \boldsymbol{\mathsf{P}} \cdot d\boldsymbol{\sigma}, \tag{25}$$

[5] Relation Eq. (23) is not an identity, it holds provided $\phi$ and $\Psi_k$ are solutions of the field equations.

[6] $\boldsymbol{\mathsf{P}}$ is expressed in terms of the gravitational DoFs. For example, for AQUAL (described below), $\boldsymbol{\mathsf{P}} = \frac{a_0^2}{4\pi G}(\mathcal{F} - 2\mu a_0^{-2}\nabla\phi \otimes \nabla\phi)$ was derived in Ref. [400], where $\mathcal{F}$ is the gravitational Lagrangian density of AQUAL, and $\mu = \mathcal{F}'$ is its IF.

This implies, e.g., that the self-force on an isolated mass vanishes (since $\mathbf{\mathsf{P}}$ vanishes fast enough at infinity).

Importantly, it also underlies the proof that in all such theories, the force on a composite body, of mass $M$, in a constant-acceleration, external, gravitational field, $\mathbf{g}_{ext}$, is $\mathbf{F} = M\mathbf{g}_{ext}$. This means that the center-of-mass acceleration of the body is $\mathbf{g}_{ext}$, irrespective of the internal accelerations inside the body. This ensures the “correct” center-of-mass motion of composite bodies. For example, it implies that stars, whose internal accelerations are high, still move in galaxies as test particles, and according to the predictions of MOND.

Such an expression of the force, as in Eq. (25), also lies in the basis of important predictions of such theories, such as those described below.

Consider now the DML of such a general theory, where SI requires that all terms in $L$ transform in the same way under the scaling of Eq. (16). Thus, the DML $\phi$ must transform as $\mathbf{v}^2$, namely, $\phi(\mathbf{r}) \rightarrow \phi(\mathbf{r}/\lambda)$ – it has scaling dimension 0 – which agrees with its dimensions. (In the Newtonian limit, $\phi$ is the Newtonian potential and has scaling dimension -1.)

SI also requires (with the standardized dimensions of $\Psi_k$) that in the DML, $L_{\rm f}$ has scaling dimension 0, and – considering also its dimensions – it implies, in turn, that it takes the form

$$L_{\rm f} \rightarrow L_{\rm f}^{\rm DML}[\phi, \Psi_k; a_0, G] = \frac{1}{\mathcal{A}_0}\tilde{L}_{\rm f}[\phi, \Psi_k], \tag{26}$$

where no dimensionful constants appear in $\tilde{L}_{\rm f}$, whose dimensions are $[\ell]^6[t]^{-6}$, which match its scaling dimensions.

For a DML system, all such MOND theories predict the relation [50]

$$\sum_{\rm p} \mathbf{r}_{\rm p} \cdot \mathbf{F}_{\rm p} = -\frac{2}{3}\mathcal{A}_0^{1/2}\left[M^{3/2} - \sum_{\rm p} m_{\rm p}^{3/2}\right], \tag{27}$$

where $\mathbf{F}_{\rm p}$ are the gravitational forces acting on the pointlike constituents, which are at positions $\mathbf{r}_{\rm p}$, and $M = \sum_{\rm p} m_{\rm p}$. The accelerations the bodies are subject to are $\mathbf{a}_{\rm p} = \mathbf{F}_{\rm p}/m_{\rm p}$.

From Eq. (27) follow some very useful consequences. For example, the DML force between two “point” masses, $m_1$ and $m_2$ – such as two galaxies in a pair – a distance $\ell$ apart, is

$$F(m_1, m_2, \ell) = \frac{2}{3}\frac{\mathcal{A}_0^{1/2}}{\ell}[(m_1 + m_2)^{3/2} - m_1^{3/2} - m_2^{3/2}]. \tag{28}$$

Also a consequence of relation Eq. (27) is a DML virial relation shown as Eq. (8) in Sect. 1.1, where some of its consequences are discussed.

The specific MG theories that have been put forth so far, and which are described below, are also space-local, in that

$$L_{\rm f} = \int \mathcal{L}_{\rm f}[\phi, \Psi_k; a_0, G]\; d^3r, \tag{29}$$

where $\mathcal{L}_{\rm f}$ is a function of finite-order space derivatives of the gravitational DoFs.

With the standardized normalization of $\Psi_k$, SI and dimensional consistency imply that the DML of $\mathcal{L}_{\rm f}$ must be of the form

$$\mathcal{L}_{\rm f} \rightarrow \mathcal{L}_{\rm f}^{\rm DML} = \frac{1}{\mathcal{A}_0}\tilde{\mathcal{L}}[\phi, \Psi_k], \tag{30}$$

where, $a_0$ and $G$ do not appear in $\tilde{\mathcal{L}}$, which has dimensions $[\ell]^3[t]^{-6}$, and which transforms under scaling as $\tilde{\mathcal{L}}_{\rm f} \rightarrow \lambda^{-3}\tilde{\mathcal{L}}_{\rm f}$.

An important subclass of such theories comprises theories where the extra gravitational DoFs are all scalar potentials, $\psi_1,\ \psi_2, ..., \psi_n$, and $\mathcal{L}_{\mathrm{f}}$ is a function of only $\nabla\phi$ and the gradients $\boldsymbol{\nabla}\psi_i$. In such theories, the MOND acceleration field, $\mathbf{g} = -\nabla\phi$, for one-dimensional (e.g., spherical) mass distributions, is a universal function of the Newtonian acceleration field [39]. In this case, $\mathbf{g}$ and all the $\boldsymbol{\nabla}\psi_i$ are radial. Applying Gauss's law to the field equations, and eliminating all the auxiliary gradients from the field equations, we can write

$$g(r) = \nu[g_{\mathrm{N}}(r)/a_0]g_{\mathrm{N}}(r), \tag{31}$$

where $g_{\mathrm{N}}$ is the amplitude of the Newtonian field, and $\nu(y)$, which is unique for the theory, has the high- and low-acceleration MOND asymptotic behaviors. This “one-dimensional IF”, is relevant only for one-dimensional systems, and it does not appear explicitly in the Lagrangian; rather, it emerges from the functional dependence of and the derivatives of the Lagrangian with respect to the various gradients.

In all theories in this subclass, the rotation curve of a spherical mass system is determined by the Newtonian field through the universal IF $\nu(y)$. Equation (31) then serves as a general anchor, indicating that the predicted rotation curve for a general disk-plus-bulge system is not greatly off this relation. One reason to expect this is that all such theories satisfy the DML virial relation, Eq. (8). For pure-disk galaxies, this reads

$$\langle V^2\rangle = \frac{2\pi}{M}\int \Sigma(r)V^2(r)r\ dr = \frac{2}{3}(MGa_0)^{1/2}. \tag{32}$$

Dividing by any fiducial radius $R$, this implies that $\langle V^2\rangle/R = (2/3)(a_0MG/R^2)^{1/2}$, which means that globally, DML disks are predicted to fall on the DML branch of the RAR, $\langle g\rangle \approx (a_0\langle g_{\mathrm{N}}\rangle)^{1/2}$. This may indicate that one does not expect some drastic change also in the local RAR in going from spheres to disks. (When a bulge is present the situation is even nearer the spherical case.)

This subclass of theories includes the following MOND MG theories: AQUAL [35], QUMOND [36], and tri-potential MOND (TRIMOND) [39]. AQUAL and QUMOND have been the workhorses of MOND studies (see, e.g., Refs.[157, 320, 333, 340, 401–404]), and are briefly described as follows:

In AQUAL, $\phi$ is the only gravitational DoF and

$$\mathcal{L}_{\mathrm{f}} = -\frac{a_0^3}{8\pi\mathcal{A}_0}\mathcal{F}\left[\frac{(\nabla\phi)^2}{a_0^2}\right]. \tag{33}$$

The field equation for the MOND potential, replacing the Newtonian Poisson equation, is

$$\nabla\cdot\left[\mu\left(\frac{|\nabla\phi|}{a_0}\right)\nabla\phi\right] = 4\pi G\rho, \tag{34}$$

where $\mu(x) \equiv \mathcal{F}'(x^2)$.

Scale invariance of the DML requires that, in this limit, $\mathcal{F}(y) \to (2/3)y^{3/2}$, for which

$$\mathcal{L}_{\mathrm{f}}^{\mathrm{DML}} = -\frac{1}{12\pi\mathcal{A}_0}|\nabla\phi|^3. \tag{35}$$

This DML theory is conformally invariant (beyond its scale invariance), with interesting consequences. In particular, the conformal symmetry affords analytic solution for some idealized configurations [405].

QUMOND has one extra potential, $\psi$ (defined to have its standardized normalization), and

$$\mathcal{L}_{\rm f} = -\frac{1}{8\pi\mathcal{A}_0}\left\{2\nabla\phi\cdot\nabla\psi - a_0^3 Q\left[\frac{(\boldsymbol{\nabla}\psi)^2}{a_0^4}\right]\right\}. \tag{36}$$

The field equations imply that $\psi = a_0\phi_{\rm N}$, where $\phi_{\rm N}$ is the Newtonian potential, and then the MOND potential solves the linear equation

$$\Delta\phi = \boldsymbol{\nabla}\cdot\left[\nu\left(\frac{|\nabla\phi_{\rm N}|}{a_0}\right)\nabla\phi_{\rm N}\right], \tag{37}$$

where, $\nu(y) \equiv Q'(y^2)$. Scale invariance requires that in its DML, $Q(z) \to (4/3)z^{3/4}$, for which

$$\mathcal{L}_{\rm f}^{\rm DML} = -\frac{1}{8\pi\mathcal{A}_0}[2\nabla\phi\cdot\boldsymbol{\nabla}\psi - (4/3)|\boldsymbol{\nabla}\psi|^{3/2}]. \tag{38}$$

QUMOND was generalized in Ref. [406] into a generalized QUMOND (GQUMOND).

TRIMOND has two extra potentials, $\psi$, and $\varphi$, with

$$\mathcal{L}_{\rm f} = -\frac{1}{8\pi\mathcal{A}_0}[2\nabla\phi\cdot\boldsymbol{\nabla}\psi - a_0^3\mathcal{F}(x, y, z)], \tag{39}$$

where, in terms of standardized DoFs,

$$x \equiv (\boldsymbol{\nabla}\psi)^2/a_0^4, \quad y \equiv (\boldsymbol{\nabla}\varphi)^2/a_0^{2(1-s)}, \quad z = 2\boldsymbol{\nabla}\psi\cdot\boldsymbol{\nabla}\varphi/a_0^{3-s}, \tag{40}$$

and $\mathcal{F}$ is a dimensionless function satisfying the basic tenets of MOND. Here, $s$ is the scaling dimension of the DML form of $\varphi$, which is determined by the theory, i.e., by the DML form of $\mathcal{F}$.

As in QUMOND, the field equations imply that $\psi = a_0\phi_{\rm N}$ (hence, its scaling dimension is -1).

In AQUAL and QUMOND – which are special cases of TRIMOND – SI fixes uniquely the DML Lagrangian [Eq. (35) and Eq. (38)]. But in TRIMOND, the DML Lagrangians constitute a family involving functions of two variables, which, given the value of $s$, can be written as [39]

$$\mathcal{L}_{\rm f}^{\rm DML} = -\frac{1}{8\pi\mathcal{A}_0}[2\nabla\phi\cdot\boldsymbol{\nabla}\psi - |\boldsymbol{\nabla}\psi|^{3/2}\mathcal{F}_{\rm D}(\hat{y}, \hat{z})], \tag{41}$$

where

$$\hat{y} \equiv (\boldsymbol{\nabla}\varphi)^2|\boldsymbol{\nabla}\psi|^{(s-1)}, \qquad \hat{z} \equiv 2(\boldsymbol{\nabla}\psi\cdot\boldsymbol{\nabla}\varphi)|\boldsymbol{\nabla}\psi|^{(s-3)/2}. \tag{42}$$

$\hat{y}$ and $\hat{z}$ have zero scaling dimension (and are dimensionless), and $\mathcal{L}_{\rm f}^{\rm DML}$ has scaling dimensions $-3$ for any choice of $\mathcal{F}_{\rm D}$, which ensures SI.

*TRIMOND (and theories with even more auxiliary gravitational DoFs) is, indeed, a rather richer class of theories, which have yet to be explored properly.*

Because we are using DoFs with standardized normalization (and because the Lagrangian has mass dimensions 1), $a_0$ and $G$ appear in all the above DML gravitational Lagrangians only in the prefactor $\mathcal{A}_0^{-1}$, as already stated for the general case in Eq. (30).

### 1.2.2 Modified inertia

In nonrelativistic MI theories, the Newtonian, kinetic action $I_{\rm K} = (m/2)\int \mathbf{v}^2\, dt$ is replaced by a MOND kinetic action

$$I_{\rm K} = m\mathcal{I}[\{\mathbf{r}(t)\}; a_0], \tag{43}$$

where $\mathcal{I}$ is some universal functional of the particle trajectory, designated here by $\{\mathbf{r}(t)\}$, and a function of $a_0$. This universality ensures the universality of free fall. The other terms are not modified; so, $\phi$ still satisfies the Newtonian Poisson equation, and is thus the Newtonian gravitational potential (its standardized counterpart is $a_0 f_{\rm N}$). The particle equation of motion has the form

$$\boldsymbol{\mathcal{A}}[\{\mathbf{r}(t)\}; t, a_0] = -\nabla\phi_{\rm N}[\mathbf{r}(t)], \tag{44}$$

where $\boldsymbol{\mathcal{A}}$ – having dimensions of acceleration – is a functional of the trajectory, and a function of the time [possibly via $\mathbf{r}(t)$ and its derivatives], and of $a_0$. $-\nabla\phi_{\rm N}[\mathbf{r}(t)]$ is the Newtonian acceleration at the position of the particle at time $t$. (The right-hand side is time local, the left-hand side is not necessarily local.)

In the DML, SI dictates that $\boldsymbol{\mathcal{A}}[\{\mathbf{r}(t)\}; t, a_0] \to a_0^{-1}\boldsymbol{\mathcal{U}}[\{\mathbf{r}(t)\}; t]$, with $\boldsymbol{\mathcal{U}}$ depending only on the trajectory (and no dimensionful constants appearing).

With an action basis, the theory obeys the standard conservation laws with the appropriate definition of energy, momentum, and angular momentum, if it enjoys the standard spacetime symmetries. However, in some approaches, we may want to relinquish the requirement that the equations of motion be derived from an action principle, as long as we can ensure the existence of conserved quantities.

A general result that concerns such theories, derived in Ref. [393]– amounting to a theorem – is as follows: An action of the form given by Eq. (43), that has the Newtonian and MOND limits, and is Galilei invariant, cannot be time local. Namely, it cannot be a Lagrangian theory with a Lagrangian that depends on a finite number of time derivatives of $\mathbf{r}(t)$.[7] This may be one of the reasons that we have not seen much work on MI MOND – nonlocal theories being more difficult to write, and rather less amenable to investigation.

Another interesting and useful general prediction of such theories concerns circular orbits in an axisymmetric mass distribution, with obvious relevance to rotation curves in disk galaxies [393]. A circular orbit with constant value of the orbital speed is fully given by the orbital radius, $r$, and the constant orbital velocity, $V$. This means that any functional of the orbit – specifically, $\boldsymbol{\mathcal{A}}$ in Eq. (44) – must be a *function* of only $r$, $V$, and $a_0$. Thus, on dimensional grounds, we have

$$|\boldsymbol{\mathcal{A}}| = \frac{V^2}{r}\mu\left(\frac{V^2}{ra_0}\right), \tag{45}$$

and $\boldsymbol{\mathcal{A}}$ is directed towards the orbital center. Here, $\mu(x)$ is universal for a given theory, and has to have the Newtonian limit $\mu(x \to \infty) \to 1$, and $\mu(x)/x \to 1$ for $x \to 0$ (for the standard normalization of $a_0$). The equations of motion then give, for such circular orbits, the universal algebraic relation between the MOND acceleration, $a$, and the Newtonian one, $g_{\rm N}$,

$$a\mu(a/a_0) = g_{\rm N}, \tag{46}$$

which can be inverted to

$$a = g_{\rm N}\nu(g_{\rm N}/a_0). \tag{47}$$

[7] Neither can the Lagrangian be a limit of such theories, with the order of the largest derivative going to infinity.

This has the same form as Eq. (31), but each is valid in its own circumstances: Eq. (31) for all trajectories in spherical (more generally, one dimensional) mass configurations, in a certain subclass of MG, Lagrangian theories. Eq. (47) is valid only for circular orbits in an axisymmetric potential in MI theories,

It is important to note that this strict, algebraic relation is predicted only for exact circular orbits in the symmetry plane of a system. Corrections – relatively small in most instances, but which may be important, e.g., when comparing MG with MI – need to be made to account for departures from the ideal case of a planar, circular orbit. Additional acceleration components, in the galactic disk, and perpendicular to it, modify this relation in ways that depend on the theory, and on the system (see, e.g., Ref. [396, 407]). These corrections lower the predicted accelerations somewhat, especially in the inner parts of disk galaxies, and bring the predicted values closer to those predicted by MG theories, such as AQUAL [407]. These corrections were unwittingly ignored in past studies that compared the predictions of the two theory types, such as those of [408–410].

Examples of MI, MOND theories that satisfy the requirements of the above-mentioned theorem (and hence are time-nonlocal) are discussed in Refs. [40, 393, 396]. It is easy to write actions that are local, but do not satisfy some of the above underlying requirements. For example, the kinetic Lagrangian $L_{\rm K} = (1/2)\mathbf{v}^2 f(\mathbf{a}^2/a_0^2)$, with $f(z \to \infty) \to 1$, and $f(z \ll 1) \propto z^{1/2}$, has the proper DML and Newtonian limit. So it predicts asymptotic flatness, the MASR, the MDAR, etc. But, it is not Galilei invariant; this is reflected in the fact that the velocity, not only higher derivatives, appears in the equation of motion; so the MOND relations are predicted only if the system is at rest with respect to some absolute frame. (Also, the theory is of higher-order, and so suffers from Ostrogradsky instabilities). Other examples are given in Ref. [147].

Strict MG and MI are only the two ends of a gamut of possible theories that satisfy the basic MOND tenets. More generally, one can write theories that modify all terms in the action. Some model examples are described in [147].

Developing and studying theories that go beyond MG – whether they modify inertia alone, or other parts of the action as well – are promising directions in the MOND research program. Modifying inertia would constitute a more profound and far-reaching departure from standard dynamics than modifying gravity alone. It also appears to be technically more challenging; but this by no means argues against the approach.

Be that as it may, effective, MI, MOND theories, even if they are not fundamental, serve the important purpose of demonstrating some of the possible variety in MOND prediction, even among theories that satisfy all the MOND basic tenets.

**Some prominent differences between MG and MI:** A major difference between the MI and MG theories of the classes described above is the following [396]: In the MG theories, we only modify the first term in the Newtonian Lagrangian, Eq. (17). As a result, the gravitational accelerations of bodies are still given by the field $-\boldsymbol{\nabla}\phi$. The theory thus defines an acceleration field such that all bodies have the same acceleration at a given position, no matter what their trajectory is. In contradistinction, in MI theories, the acceleration of a body may depend on its trajectory; i.e., different bodies may have different accelerations at the same position.[8] The extent to which this happens is strongly theory dependent. So, an acceleration field (and thus a MOND-potential field) may not even be well defined (unless we restrict its definition to a specific probing method, such as rotation curves). As a result, the concept of phantom DM is also not well defined

[8] This does not conflict with the universality of free fall, which states that test-particle trajectories (not their local acceleration) in a gravitational field do not depend on their internal structure.

in MI theories.

As detailed in Sect. 5.7.1, this is similar to what happens in special relativity. Among other things, special relativity modifies Newtonian inertia,[9] where, e.g., the acceleration of an electron at a given position in an electric field depends on the electron's velocity vector, and is not even in the electric-field direction. In general, in such MI theories, there is a conserved momentum defined, $\mathbf{p}$, such that $m^{-1}d\mathbf{p}/dt$ is the same for all bodies at the same position. But this time derivative is not the acceleration, which is the quantity we can measure from observed galactic dynamics.

Additional differences are detailed in Ref. [396]; they include the following:

(a) Different predictions of some MI theories from those of some MG theories (such as AQUAL and QUMOND) for the external-field effect, as regards its strength and its dependence on the attributes of the system concerned. Such differences can be particularly important when the external acceleration is near or somewhat above $a_0$, as is the case for the Galactic field near the solar position. Such differences may lead to important differences between the predictions of theories that concern the wide-binary tests (see Sect. 4.3), or dynamics perpendicular to the galactic disk. Differences in the predicted EFE are discussed in Sect. 1.2.3.

(b) Greatly different predictions of MOND corrections to GR that concern planetary dynamics in the solar system (see Sect. 4.2.1). Such corrections, as predicted by theories such as AQUAL and QUMOND, result from the (artificial) deposition of phantom matter around the point where the galactic field cancels the solar field [153, 154]. This phantom matter adds to the MOND field everywhere in the system. It can affect, even if weakly, the motions of all bodies in the solar system, even of the planets, which are characterized by very large accelerations. In contradistinction, in MI, what determines the departure from standard dynamics is the actual acceleration of the body at the position it is in. So for the planets, the departure can be quite negligible in practice.

For similar reasons, the MOND effect discussed in Ref. [411] is peculiar to MG theories, and does not appear in MI theories.

(c) Dynamical friction has not been studied in MI, but it most probably acts quite differently than in MG.

(d) In MI – for example, if inertia emerges or is modified due to the interaction of matter fields with some omnipresent medium, a la mach principle – it is natural for gravitational wave (GW) packets and light wave packets to have the same world lines (in particular the same speeds), as seems to be the case [412]. This is not as natural (but possible [413]) in MG frameworks.

(e) Due to their likely time nonlocality, even NR MI theories may predict hysteresis effects in motions, which are absent in NR, MG theories.

Further, matter-of-principle aspects of MI MOND are discussed in Sect. 5.7.

### 1.2.3 Nonlinearity and the external-field effect

Of the many ramifications of MOND, the EFE deserves special mention (see details in Sect. 1.1.5). It refers to the fact that in MOND the internal dynamics of a subsystem that is falling freely in an external gravitational filed of a mother system can be strongly affected by the external field. This is so even if the external acceleration field is constant across the subsystem; so it is not due to tidal influences. The EFE bespeaks a breakdown of the strong equivalence principle – and so cannot be mimicked by DM. It results from the nonlinear nature of MOND, even in the NR regime[10].

[9] It may also turn out to be the case that, as in special relativity, MOND is founded on boost invariance that differs from Galilei's invariance. In this case, it may perhaps be formulated as a local theory [395].

[10] GR is also nonlinear but it does obey the strong equivalence principle, which precludes an EFE.

The effect was identified in Ref. [7], where a classification of subsystems was proposed according to whether their internal accelerations, $g_{\rm int}$, are typically smaller or larger than the external acceleration, $g_{\rm ext}$, and whether each of these is smaller or larger than $a_0$. Since, generically, the MOND acceleration is monotonic in the Newtonian acceleration, and since they tend to cross the $a_0$ threshold together (though not always), these comparisons can sometimes be made, more conveniently, with the Newtonian accelerations.

While the EFE is generic in MOND; i.e., it is expected to show up in some form in any acceptable MOND theory, the details of its workings can be classified as secondary predictions, in that they may depend, even strongly, on the specific MOND theory at hand. The question of inevitability of an EFE has been discussed in Ref. [48].

In particular, it has been demonstrated that the workings of the EFE may depend not only on the internal and external accelerations – as it does, e.g., in AQUAL and QUMOND – but also on other attributes, for example, on the ratio of characteristic external and internal frequencies [40, 396].

Both the strength and the direction of the external field are imprinted on the internal dynamics in ways that are theory specific. Differences in the EFE between AQUAL and QUMOND are discussed in [36], and possible differences in the EFE between some MG and MI theories are discussed in [396].

Some of the applications of the EFE have been discussed in Sect. 1.1.5.

# 2 Tests in Galaxies

**Coordinators:** Antonaldo Diaferio, Erwin de Blok, Federico Lelli, Tobias Mistele

## 2.1 Mass models

**Contributors:** Federico Lelli, Stacy McGaugh, Hosein Haghi, Akram Hasani Zoonozi, Francis Duey, Oliver Müller

### 2.1.1 Basic considerations

MOND allows predicting the observed kinematics of galaxies from the distribution of stars and gas, $\rho$. However, we do not directly observe $\rho$, but the sky-projected distribution of the integrated starlight in some photometric band and that of the line emission of some gas species. The procedure of measuring $\rho$ from broadband images and gas maps is generally called “mass modeling”.

In MOND it is crucial to measure $\rho$ with high accuracy because relatively small uncertainties in the baryonic mass distribution may lead to significant discrepancies when comparing observed and predicted kinematics. The situation is very different in a DM context because the DM halo is supposed to largely dominate the gravitational potential, so the free parameters in the halo profile (typically two or more) can cover up for possible inaccuracies in the baryonic mass model. For example, with DM halos it is possible to fit the rotation curve of a galaxy using the baryonic mass profile of another different galaxy [261]. A similar exercise unavoidably and correctly fails in MOND [261]. These basic considerations highlight the difficulty in comparing dynamical analyses using MOND (where $\rho$ is the only input) with those using DM halos (where some $\rho_{\rm DM}$ is added) because the necessary assumptions and free parameters have different weights and play different roles, which cannot be captured by blind statistical test (such as those in Ref. [414]). Importantly, if we aim to discriminate between different MOND theories, we need to model the baryonic gravitational contribution with an accuracy better than about 10% [407], which is very challenging.

The vast majority of galaxies have a main symmetry axis, so they can be modeled as disks, oblate spheroids, and (more rarely) prolate spheroids. Only the most massive ellipticals in galaxy clusters show evidence for triaxiality [415]. Thus, we generally use a cylindrical coordinate system $(R, z, \theta)$ where $z$ is aligned with the symmetry axis. Non-axisymmetric features are common in disk galaxies (spiral arms, stellar bars, boxy-peanut bulges), but they are generally difficult to model and, for simplicity, are just included in the error budget, so that $\rho$ is assumed to be independent of $\theta$. It is then convenient to consider the centripetal acceleration in the galaxy mid-plane,

$$a(R, z = 0) = \frac{V_{\rm c}^2(R, z = 0)}{R} \tag{48}$$

where $V_{\rm c}$ is the circular velocity of a test particle. The same concept also applies to spherical systems, where $a(r) = V_{\rm c}^2(r)/r$ with $r$ is the radius in spherical coordinates.

Observationally, $a = V_{\rm c}^2/R$ can be measured using different techniques that are described in detail in the following sub-sections: gas rotation curves (Sect. 2.2), Jeans’ analysis of non-collisional tracers such as stars, GCs, and planetary nebulae (Sect. 2.3), and gravitational lensing (Sect. 2.4). The specific case of the MW is described in Sect. 2.5 because measuring $a = V_{\rm c}^2/R$ requires different techniques given our internal viewpoint. In this sub-section, instead, we focus on measuring $\rho$ from broadband photometric images and emission-line maps. Specifically, Sect. 2.1.2 describes how we measure the baryonic mass of galaxies, Sect. 2.1.3 how we model their intrinsic 3D geometry, and Sect. 2.1.4 how we estimate their distance, which affects both masses and sizes. To illustrate a concrete application of mass models in MOND, Sect. 2.1.5 describe fits to the gas rotation curves of disk galaxies, but a similar methodology applies to $V_{\rm c}(R)$ measured with different methods in different types of galaxies.

### 2.1.2 Baryonic mass

The baryonic mass $M$ of a galaxy is given by two main components: the stellar mass $M_*$ and the gas mass $M_{\rm g}$. The mass in dust and planets is negligible. The stellar mass typically includes the mass of stellar remnants (white dwarfs, neutron stars, and BHs). The relative contributions of $M_*$ and $M_{\rm g}$ can vary substantially from galaxy to galaxy depending on the total baryonic mass and environment [e.g., 121]. For example, dwarf galaxies in galaxy clusters are largely devoid of gas ($M \simeq M_*$), while those in the field are heavily gas dominated ($M \simeq M_{\rm g}$).

**Stellar mass:** The stellar mass of galaxies is best traced using surface photometry in NIR bands, such as the K band centered at 2.2 $\mu$m, the WISE [3.4] band centered at 3.4 $\mu$m, and the Spitzer [3.6] band centered at 3.6 $\mu$m. This occurs because the stellar mass-to-light ratios ($\Upsilon_\star$) in the NIR are not very sensitive to the galaxy star-formation history, chemical enrichment history, and dust extinction [71, 416]. However, any stellar mass estimate systematically depends on the adopted stellar initial mass function (IMF), as we discuss later on. To a first approximation, one can assume that the $\Upsilon_\star$ in the NIR is constant for a given galaxy type or galaxy component (disks, bulges, ellipticals) with an accuracy of about $25\% - 30\%$ [322, 417]. Empirically, this simple assumption returns very tight dynamical laws with small or negligible intrinsic scatter [56, 67, 120]. To improve the accuracy, one can exploit the expected dependency of $\Upsilon_\star$ on Hubble type [81] and/or on “wide” galaxy colors that consider an optical and a NIR magnitude [82, 97], such as $V - [3.6]$. The latter approach is more accurate and precise, but requires at least two high-quality images, so it may be prohibitive to complement the large HI samples that are expected from the SKA observatory and its pathfinders (see Sect. 2.2.2).

In principle, the accuracy on $M_*$ could be improved using the largest possible number of photometric bands to construct the spectral energy distribution of the galaxy and fit it with stellar population synthesis models [418, 419]. In practice, however, stellar masses from fitting the spectral energy distribution do not reduce the scatter on the dynamical laws with respect to simpler approaches [268, 420]. To some extent, this is expected because most regions of the spectral energy distribution (ultraviolet, optical, far-infrared) are less sensitive to the stellar mass of galaxies and more sensitive to other physical properties, such as star formation, dust attenuation, and dust emission. Thus, the fitting codes may try to reproduce these regions at the expense of the NIR region, where the bulk of information on $M_*$ resides. Improvements in stellar population synthesis models and fitting codes are desirable to attempt reducing the uncertainties on stellar masses below $25\% - 30\%$.

In addition to varying from galaxy to galaxy, the value of $\Upsilon_\star$ is expected to vary within a galaxy due to radial trends in stellar populations (different ages and metallicities) and dust extinction. To model these trends, one may either use color profiles to construct a stellar mass surface density profile, or attempt a pixel-by-pixel estimate of $\Upsilon_\star$ to construct a 2D stellar mass map. These techniques are promising but require images with comparable depth in multiple photometric bands, as well as reliable stellar population models. Another possibility is to obtain integral-field unit (IFU) spectroscopy and attempt full spectral fitting at each pixel [e.g., 421]. In principle, this approach is ideal but becomes time-expensive in LSB galaxies. It is also limited by the field of view of the IFU, which may not cover the entire galaxy. In addition, it relies on the optical part of the spectrum, which depends significantly on the star-formation history and dust extinction. In any case, to differentiate between different MOND theories [e.g., 409], addressing this level of complexity may be necessary.

The main systematic for measuring $M_*$ is the assumed stellar IMF. In general, the IMF is defined for (and best measured in) individual star-forming molecular gas clumps, which have a stellar population of approximately the same age and metallicity [422, 423]. When measuring the stellar mass of an entire galaxy, we need to assume either a galaxy-wide IMF or a regionally averaged IMF, depending on whether we use a spatially integrated or a spatially resolved approach, respectively [424]. When a universal canonical IMF is assumed for the galaxy-wide IMF, the dynamical laws of galaxies are very tight [56, 67, 120], indicating that there is little room for substantial variations in the IMF and the implied $M_*$. However, several studies suggest the possibility of a variable galaxy-wide IMF [425], in agreement with the integrated galaxy-wide IMF (IGIMF) theory [426]. The IGIMF theory accounts for the possible dependence of the IMF on several galaxy properties: star-formation rate, metallicity, and gas density. On the one hand, the IGIMF theory predicts that high-mass galaxies with high star-formation rates in their early evolutionary phases (such as ellipticals) form proportionally more high-mass stars (“top-heavy” IMF), leading to faster metal enrichment [427] and a larger fraction of stellar remnants (white dwarfs, neutron stars, and BHs), thus a higher $\Upsilon_\star$ with respect to a universal IMF [428]. On the other hand, the IGIMF theory predicts that low-mass galaxies with low star-formation rates (such as LSB dwarfs) form proportionally less high-mass stars (“top-light” IMF), which has important implications for star-formation rates measured using various tracers [429] but less so for the final stellar mass [428]. The IGIMF framework may have important implications for galactic scaling relations, such as the slope and intrinsic scatter of the BTFR [430, 431]. Incorporating IGIMF-based stellar populations into MOND analyses is an important prospect, especially for massive elliptical galaxies.

**Gas mass:** The gas mass is usually dominated by atomic gas with $T \simeq 10^3 - 10^4\,\mathrm{K}$, which is directly traced by the 21 cm line of atomic hydrogen (HI). The conversion from HI luminosity to HI mass is known from atomic physics [80], so the only relevant uncertainty is in how well we measure the HI luminosity. The HI line is optically thin, but minor corrections for HI self-absorption might be necessary in edge-on disks [432]. To obtain the atomic gas mass, the HI mass is multiplied by a factor $X^{-1} \simeq 1.4$ to account for Helium and heavier elements, where $X$ is the hydrogen fraction. For primordial gas from Big-Bang nucleosynthesis, $X^{-1} = 1.33$ but this factor is expected to be higher in present-day galaxies due to stellar chemical enrichment. The precise value of $X$ can be estimated knowing the gas-phase metallicity, which requires optical spectroscopic observations. However, the variation in $X^{-1}$ is very small [79]: considering the mass-metallicity relation of galaxies, one finds $X^{-1} = 1.34$ for a low-metallicity dwarf with $M_* = 5 \times 10^7\ \mathrm{M}_\odot$ and $X^{-1} = 1.41$ for a high-metallicity spiral with $M_* = 5 \times 10^{10}\ \mathrm{M}_\odot$. Thus, possible improvements in estimating $X^{-1}$ are at the level of a few percent at best, which is much smaller than typical uncertainties in the HI flux ($10\% - 15\%$).

Molecular gas with $T \simeq 10 - 100$ K is generally subdominant: the fraction of molecular-to-stellar mass is around 7% in star-forming galaxies [79, 433], while that of molecular-to-atomic gas mass is around 30%, but can vary substantially from galaxy to galaxy [433]. In mass models, molecular gas is often neglected and/or implicitly included in the stellar gravitational contribution [20], given that the molecular disk has a similar spatial extent as the stellar disk (see Fig. 19). However, if we aim to discriminate between different MOND theories, we need to reach an accuracy better than 10% and account for molecular gas. Unfortunately, molecular gas is difficult to trace because $H_2$ has no permanent dipole moment, so no dipolar rotational transition. The rotational quadrupole transitions and the vibrational transitions of $H_2$ trace warmer gas with $T \gtrsim 100-1000$ K, so they do not probe the bulk of the cold molecular gas. The best alternative is to observe rotational transitions of carbon monoxide (CO), then estimate the molecular gas mass $M_{\rm mol}$ via

$$M_{\rm mol} = \alpha_{\rm CO} L_{\rm CO}, \tag{49}$$

where $L_{\rm CO}$ is the CO luminosity (typically of the $J = 1 \rightarrow 0$ transition) and $\alpha_{\rm CO}$ is the molecular mass-to-light ratio. Estimating $\alpha_{\rm CO}$ is difficult because it depends on the gas metallicity, gas density, gas temperature, ultraviolet radiation field, cosmic rays, and virial state of individual giant molecular clouds [434]. Nevertheless, it is sensible to assume that typical spiral galaxies have the same $\alpha_{\rm CO}$ as that of the MW, where $\alpha_{\rm CO}$ can be directly inferred in giant molecular clouds [434]. Higher values of $\alpha_{\rm CO}$ are found in low-metallicity conditions, such as dwarf galaxies, while lower values $\alpha_{\rm CO}$ are found in high-density conditions, such as the centers of starburst galaxies. Ideally, the best way to estimate $\alpha_{\rm CO}$ in external galaxies is to obtain multi-transition CO observations to build the spectral-line energy distribution and fit it with radiative transfer models. This approach is both observationally and computationally expensive, so it can realistically be applied only to small representative samples of galaxies. Moreover, there may be substantial amounts of CO-dark molecular gas, especially in low-metallicity conditions where C and O are depleted, such as dwarf galaxies and the outer parts of spiral galaxies [435]. Direct estimates of CO-dark molecular gas are difficult to obtain, so the best approach may be to introduce a free parameter in the mass models similar to the stellar mass-to-light ratio [105]. Another way to estimate $M_{\rm mol}$ is to measure the dust mass by fitting the spectral energy distribution of the galaxy in the far-infrared, then assume a typical dust-to-gas ratio, but the systematic uncertainties of this method are not always under control. In any case, the obvious starting point is to analyze spatially-resolved CO($J = 1 \rightarrow 0$) observations to measure the CO gravitational contribution, eventually treating $\alpha_{\rm CO}$ as a nuisance parameter in rotation-curve fits (see Sect. 2.1.1).

Ionized gas with $T \simeq 10^4$ K is totally negligible. Massive halos of warm/hot ionized gas with $T \simeq 10^5 - 10^7$ K are predicted in a $\Lambda$CDM context, but their actual properties are uncertain. In elliptical galaxies, hot ionized gas is detected via X-rays observations; the hot gas mass is typically only $0.1\% - 1\%$ of $M_*$ within the stellar body [436–438]. Its dynamical importance may increase at larger radii, depending on various assumptions and extrapolations. Within the typical radii probed by usual kinematic tracers, the contribution of warm/hot ionized gas is negligible [439]. Deep observations in the soft X rays with future facilities may potentially improve our understanding of hot gas halos around galaxies.

### 2.1.3 Baryonic 3D geometry

Stellar and gas maps provide column densities projected along the line of sight, but gravity demands the 3D mass volume density $\rho$, so we need to deproject the observations assuming some 3D geometry. These deprojections are trivial in two extreme cases: a sphere and a razor-thin disk. Luckily, the differences in the Newtonian circular velocities for these two extreme 3D geometries are at most 25% in the inner galaxy regions (for the same projected mass distribution). For more realistic 3D geometries, such as flattened spheroids and finite-thickness disks, the differences are significantly smaller (see Fig. 1 in Ref. [440]). Similar differences are expected in MOND, so the baryonic 3D geometry is not absolutely crucial to test the general MOND paradigm. However, to distinguish between different MOND theories, we need to reach accuracies better than 10%, so the 3D geometry of baryons needs to be accurately modeled.

**Gas distribution:** Cold gas is generally distributed in a thin disk, so the deprojection is trivial. The disk thickness can be measured directly in edge-on galaxies [e.g., 441, 442] as well as in our own MW [443]. The typical thickness of the HI disk is about $100 - 200$ pc within the bright stellar disks [443], implying that the ratio between scale-heights and scale-lengths can be above 10. At a finer level of detail, two potential complications are represented by “flares” and “warps”.

Flares are radial variations in the disk thickness, which are expected at large radii due to the weaker vertical restoring force. Disk flares can be directly measured only in the special case of well-resolved edge-on galaxies, which appear to show a radial increase in the thickness of the HI disk, potentially up to several kpc [442, 444]. Substantial flares are predicted in the context of ND with spherical DM halos [445, 446]. In MOND, flares are expected to be somewhat less strong because the effective gravitational potential is more flattened than a sphere near the disk plane, so the vertical restoring force is enhanced. Precise calculations of disk flares in MOND are lacking and represent an interesting prospect. However, to account for flares in MOND rotation-curve fits, one needs an iterative approach because flares depend on the gravitational potential, and vice versa. In addition, while flares may be precisely calculated in MG theories, a similar calculation is currently impossible in MI theories (see Sect. 1.2).

Warps are variations in the symmetry axis of the disk, which are identified by radial variations in the inclination and/or position angle of the disk. They are common in the outer parts of HI disks [447] and could be a general feature of MOND due to the combined effect of the EFE and enhanced tides [159]. Warps are modeled when deriving rotation curves (see Sect. 2.2), but they are generally neglected when computing the gravitational acceleration because they break the assumption of axial symmetry. It is unclear whether warps are stable configurations, but some of them are relatively symmetric, suggesting that their ages may be comparable to the orbital times in the outermost parts of the disk, reaching up to $\sim$3 Gyr in the most extreme cases [448]. A proper modeling of the gravitational contribution of warped disk is an interesting prospect because it could constrain the 3D shape of the gravitational potential, similar to the more extreme cases of polar-ring galaxies, which are discussed in Sect. 2.3.2.

**Stellar distribution:** For several galaxy types, the stellar distribution is well described by a single component with fixed 3D geometry. Ellipticals and passive dwarfs are generally well reproduced by an oblate, prolate, or triaxial spheroid [e.g., 415]. Very late-type galaxies (Sd, Sm, dI) are well described by a single (possibly thick) stellar disk [e.g., 20]. In these cases, one can use the observed surface density profile (or the 2D stellar-mass map) to calculate the gravitational contribution under the appropriate geometry [e.g., 440]. The main issue is estimating the observed axial ratio of the stellar structure, which is relatively easy for passive galaxies with regular morphologies, but can be very hard for star-forming galaxies with irregular morphologies due to star formation and dust lanes. Knowing the galaxy inclination from kinematic data, the observed axis ratio can be used to estimate the intrinsic axis ratio, so the 3D geometry. However, kinematic inclinations are often very uncertain so the opposite approach is often used: one assumes some reasonable average intrinsic axis ratio to estimate the inclination from the observed axis ratio.

In the case of spiral and lenticular galaxies, stars are distributed in different structures with different $\Upsilon_\star$ and 3D geometries. Thus, we need to decompose the observed surface brightness profile (or the 2D image) in different components and calculate their separate gravitational contributions, assuming different 3D geometries and/or stellar mass-to-light ratios. The simplest approach is to have a two-component model: bulge plus disk. Bulge-disk decompositions can be done using either a parametric or a non-parametric approach. In the parametric approach, one assumes predetermined functional forms for the two components, such as an exponential profile for the disk and a Sersic profile for the bulge [449]. This approach may be relatively automated, but is not ideal for building mass models because it washes out features in the surface brightness profiles, which generally correspond to features in the circular-velocity curves [370], as expected in MOND. In the non-parametric approach, one keeps all these observed features but needs to extrapolate the disk inwards and the bulge outwards by defining (generally by eye) the radius where the former starts to dominate over the latter [20]. In short, even using the simplest possible two-component model, bulge-disk decompositions are not trivial and subjected to some level of subjectivity.

A bulge+disk model is a major simplification of observational reality because both bulges and disks are themselves multi-component systems. High-resolution imaging of the centers of nearby galaxies revealed that bulges can be very complex structures, including a nearly spherical component (a “classical bulge”), a boxy-peanut structure (a “pseudo-bulge”), a stellar bar that is responsible for creating the pseudo-bulge, a nuclear disk, a nuclear bar, and a nuclear star cluster [450]. For example, our Galaxy contains all these different structures within its inner 2 kpc [451]. The stellar disk can often be divided into a “thin disk” mostly made of young stars (implying a relatively low $\Upsilon_\star$) and a “thick disk” mostly made of old stars (implying a relatively high $\Upsilon_\star$). This division is often adopted for the stellar disk of our Galaxy [452]. In external galaxies, thin and thick disks can be separated only in edge-on systems, but dust extinction often complicates the interpretation [453]. In addition, flares and warps can occur in stellar disks too, the MW providing again a nice example [452]. The necessity or not of modeling these multi-component and possibly non-axisymmetric structures depends on the quality and spatial resolution of the kinematic data. In many practical cases, the simple bulge+disk approximation suffices [20]. However, if we aim to reach accuracies of the order of $5\% - 10\%$ in the inner galaxy regions to discriminate between different MOND theories, we may need to deal with this complexity.

### 2.1.4 Galaxy distances

The circular velocity curves predicted by MOND depend critically on the galaxy distance $D$ because $M \propto D^2$, affecting their amplitude, and because $a \propto 1/D$, affecting their shapes. In general, this is not the case for mass models with DM halos because the halo parameters provide enough freedom to fit a galaxy at the wrong distance by varying the halo mass or halo concentration.

A notable example for the impact of distance measurements in testing MOND is given by the putative “DM-free” galaxy NGC1052-DF2 [289], whose low velocity dispersion indicates the presence or not of a mass discrepancy (so of DM in ND) depending on the assumed distance [454–456]. Another example is the gas-rich dwarf galaxy AGC 242019, whose rotation curve cannot be explained by MOND considering the nominal distance obtained from the Hubble flow [457]. However, AGC 242019 lies in the sky region near the Virgo cluster, where flow models have multiple solutions for a given redshift; remarkably, a rotation-curve fit with MOND using the distance as a free parameter “selects” one of these independent, physical, flow solutions [247]. To provide accurate predictions and make sensible tests for MOND, we need robust distance estimates.

Ideally, we would like to have redshift-independent distances that are both accurate and precise. Various methods provide redshift-independent distances with typical errors of $3\% - 10\%$, such as the Cepheids period-luminosity relation [458], the tip of the red giant branch (TRGB) [459], the surface brightness fluctuations (SBF) [460], and supernovae (SN) of type Ia (SNIa) [461]. Each method has its advantages and disadvantages, as summarized in Tab. 5. These redshift-independent distances are available only for a restricted numbers of objects and generally require HST or JWST observations. Thus, galaxy samples with spatially resolved kinematic data generally use whatever is available [e.g., 20, 69].

**Table 5:** Distance methods, their typical errors on individual galaxies, current distance limits using HST and/or JWST, and expected distance limits using the up-coming ESO ELT.

| Method | Error | HST/JWST | ESO ELT | Notes |
| --- | --- | --- | --- | --- |
| Cepheids | $3-5\%$ | $D < 40$ Mpc | $D < 80$ Mpc | Applicable to star-forming galaxies |
| TRGB | $3-5\%$ | $D < 30$ Mpc | $D < 100$ Mpc | Applicable to any galaxy |
| SBF | $5-10\%$ | $D < 300$ Mpc | $D < 400$ Mpc | Most reliable in passive galaxies |
| SNIa | $5-10\%$ | $z < 2$ | $z < 4-5$ | Applicable only to specific galaxies |
| Flow models | $> 10\%$ | Any $D$ | Any $D$ | Precision decrease at small $D$ |

In the near future, the ESO ELT will allow us to routinely measure TRGB distances out to $D \simeq 20$ Mpc with expected accuracies of $\sim 5\%$, and could potentially be pushed out to $D \simeq 100$ Mpc. The ELT will also allow us to routinely measure SBF distances out to $\sim$400 Mpc, and could be pushed to $D \simeq 1000$ Mpc in very bright ellipticals. Thus, the TRGB and SBF methods will probably become the best options to follow up galaxy samples with spatially resolved kinematic data. In addition, ongoing and planned wide-field spectroscopic surveys (e.g., DESI, Euclid, RST, 4MOST) will provide many SNIa distances. However, they will generally be at $z > 0.1$ ($D \gtrsim 400$ Mpc), which is quite far for obtaining reliable kinematic data. Yet, there may be substantial overlap between SNIa samples and galaxy kinematic samples.

An intriguing new avenue to measure distances is the GC velocity dispersion [462]. In this method, the velocity dispersion of an individual GC is related to its mass or luminosity, which allows measuring a distance. The advantage of this technique is that every type of galaxy can host GCs, so the method does not depend on the galaxy type. However, the method requires spectroscopic follow-up observations of previously identified GCs.

Notably, distance determinations using dynamical laws (such as the Tully-Fisher relation, the Faber-Jackson relation, and the Fundamental Plane) should not be used to test MOND because these scaling laws are a prediction of the theory (see Sect. 1.1), so one would run into circular arguments.

In the lack of redshift-independent distances, the only remaining option are flow distances, which correct the expansion velocities from the Hubble-Lemaître law for the peculiar velocities of galaxies. Various flow models exist; their uncertainties can be very high (up to 100%) at small distances [463] but they decrease with increasing distance because the typical peculiar velocities of galaxies ($200 - 300$ $\mathrm{km\,s^{-1}}$) become a smaller and smaller fraction of the expansion velocities. At $D > 100$ Mpc, the dominant uncertainty is in the actual calibration of $H_0$, so flow distances can be safely used with typical errors of 10%. Improving flow models is an important prospect for studying statistical HI samples of thousands (or even hundreds of thousands) of galaxies, which are expected from SKA pathfinders and ultimately SKA, as we discuss in Sect. 2.2.2.

### 2.1.5 Rotation-curve fits

To illustrate a concrete application of the baryonic mass models, we now focus on disk galaxies in which $V_\mathrm{c}(R)$ is measured from gas kinematics (see Sect. 2.2). However, the majority of the following considerations apply to any type of galaxy in which $V_\mathrm{c}(R)$ may be measured using different techniques, such as stellar kinematics (Sect. 2.3) or gravitational lensing (Sect. 2.4).

The simplest and most common approach is to apply the algebraic MOND law Eq. (3): $a =$

$\nu(y)g_{\rm N}$, where $y = g_{\rm N}/a_0$. The Newtonian acceleration

$$g_{\rm N} = -\frac{\partial \Phi_{\rm N}}{\partial R} \tag{50}$$

is obtained by solving the standard Poisson equation given the observed baryonic distribution $\rho$,

$$\nabla^2 \Phi_{\rm N} = 4\pi G\rho. \tag{51}$$

Thus, MOND effectively amplifies the acceleration predicted in ND by the factor $\nu(y)$, which itself depends only on the observed baryonic distribution.

Strictly speaking, Equation (3) is rigorously valid only in two specific cases: (i) in MG theories, such as AQUAL and QUMOND, for any orbit in spherically symmetric systems [35, 36], and (ii) in MI theories for exactly planar, circular orbits in axisymmetric systems [393, 396]. Both conditions never hold exactly in real galaxies because (i) no galaxy is exactly spherically symmetric, and (ii) kinematic tracers such as gas and stars are never exactly on planar orbits but possess vertical motions and accelerations. To test MG theories, we need to numerically solve the modified Poisson's equations specific to each theory, given the observed $\rho$ [407, 464]. To test MI theories, the situation is more complex, but the general effect of non-planar motions is to make the MI solution closer to the AQUAL one for flattened systems [396]. In both cases, the differences from using Equation (3) are of the order of $5\% - 10\%$ in the predicted circular velocities [19, 407], so they are subdominant with respect to other systematics, such as the stellar mass-to-light ratio (Sect. 2.1.2), the baryonic 3D geometry (Sect. 2.1.3), the galaxy distance (Sect. 2.1.4), and possible non-circular motions due to stellar bars, spiral arms, and other perturbations (Sect. 2.2.2). For example, MOND fits to SPARC rotation curves [20] using Eq. (3) [263] are virtually identical to fits that include corrections for flattened systems in AQUAL [350] and QUMOND [155]. If we aim to distinguish between different MOND theories, truly excellent data are required to make subtle distinctions [409].

To test the general MOND paradigm, using the algebraic MOND law (Eq. (3)) is sufficient. Then, the linearity of Eq. (51) enables us to solve it separately for each observed baryonic component. As we described in Sect. 2.1.3, the most important components in star-forming galaxies are the gas disk, the stellar disk, and the stellar bulge. Solving the Poisson equation provides the predicted radial force and hence the gravitational contribution of each baryonic component, with velocities summing in quadrature:

$$V_{\rm N}^2(R) = V_{\rm bulge}^2(R) + V_{\rm disk}^2(R) + V_{\rm gas}^2(R). \tag{52}$$

The MOND-predicted rotation curve then follows from Eq. (3) such that $V_{\rm c}^2(R) = \nu(y)V_{\rm N}^2(R)$. This economical procedure has repeatedly proven successful in many different types of galaxies in tests spanning many decades [43–45, 172, 261–263]. Every galaxy is an individual with its own unique mass distribution, so each galaxy provides a distinct test of MOND. There is no guarantee that this will work out, as indeed it does not for hypothesized force laws that are not equivalent to MOND [51, 89, 465].

Once $a_0$ is specified (Tab. 2), the rotation curve $V_{\rm c} = \sqrt{gR}$ can − in principle − be predicted with no free parameters. In practice, some nuisance parameters are introduced to account for observational uncertainties that systematically affect the mass models and/or the rotation-curve fits. Usually, there are three main nuisance parameters: the stellar mass-to-light ratio $\Upsilon_\star$ (or equivalently the stellar mass, see Sect. 2.1.2), the galaxy distance $D$ (see Sect. 2.1.4), and the galaxy inclination $i_{\rm d}$ (see Sect. 2.2). Bulge and disk components may have different mass-to-light ratios, as expected from stellar population considerations, resulting in an additional parameter accounting for the uncertainties in the bulge mass. The equivalent parameter for the gas mass generally plays a minor role in rotation-curve fits (see Sect. 2.1.2), but it could be introduced as another nuisance parameter if necessary [61, 105]. Using Bayesian statistics, these parameters are constrained to vary only within observationally motivated priors [168, 263, 466, 467]. Thus, the importance of these parameters vary from galaxy to galaxy depending on how well the respective quantities are measured.

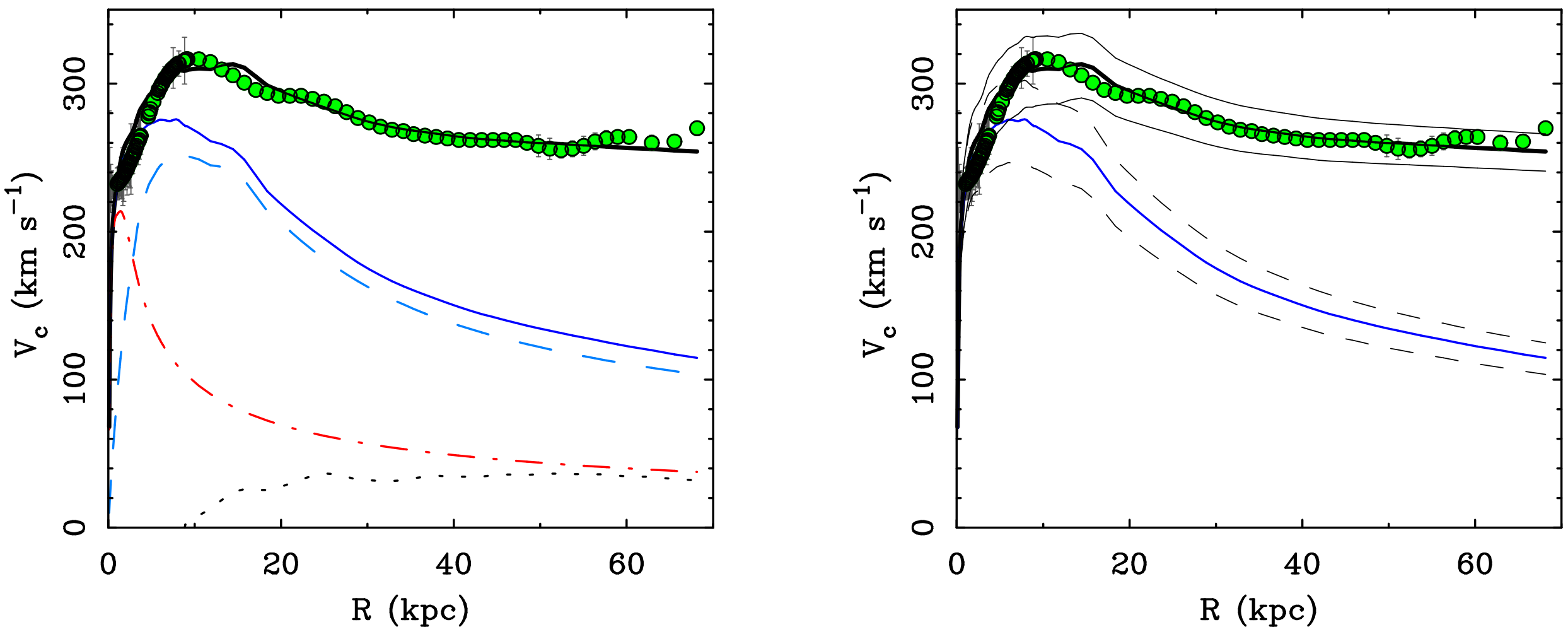

**Figure 12:** MOND fit to the rotation curve of the spiral galaxy UGC 2953 [263]. The left panel shows the Newtonian gravitational contributions of the individual baryonic components: gas disk (dotted line), stellar disk (dashed line), and stellar bulge (dash-dotted line). These components sum to the solid blue line (Eq. (52)). Application of Eq. (3) maps $g_{\rm N}$ to $g$, which is fit (solid black line) to the observed $V_{\rm c} = \sqrt{aR}$ by adjusting the stellar mass-to-light ratio $\Upsilon_\star$. The best-fit returns $\Upsilon_\star = 0.62\ {\rm M}_\odot/{\rm L}_\odot$ in the 3.6 $\mu$m band. The right panel shows the effects of decreasing or increasing the mass-to-light ratio by a mere 20% as dashed lines for $V_b(R)$ and thin solid lines for the corresponding MOND rotation curve.

To illustrate the impact of the stellar mass-to-light ratio, Figure 12 shows the MOND fit to the rotation curve of UGC 2953. This spiral galaxy is dominated by stars ($M_* \simeq 1.6 \times 10^{11}\ {\rm M}_\odot$) with a small gas fraction ($f_g \simeq 0.06$). The fit is strongly dependent on the stellar mass-to-light ratio: a 20% difference is readily perceptible. The best-fit value is nevertheless in good agreement with the expectations for the stellar population of such a galaxy [97]. In general, the mass-to-light ratios obtained from MOND fits are in excellent agreement with independent stellar population models [416], recovering the correct amplitude, dependence on color, and the expected amount of band-pass dependent intrinsic scatter [12]. This provides some encouragement that $\Upsilon_\star$ has the expected physical meaning and is not just an arbitrary tuning parameter [12].

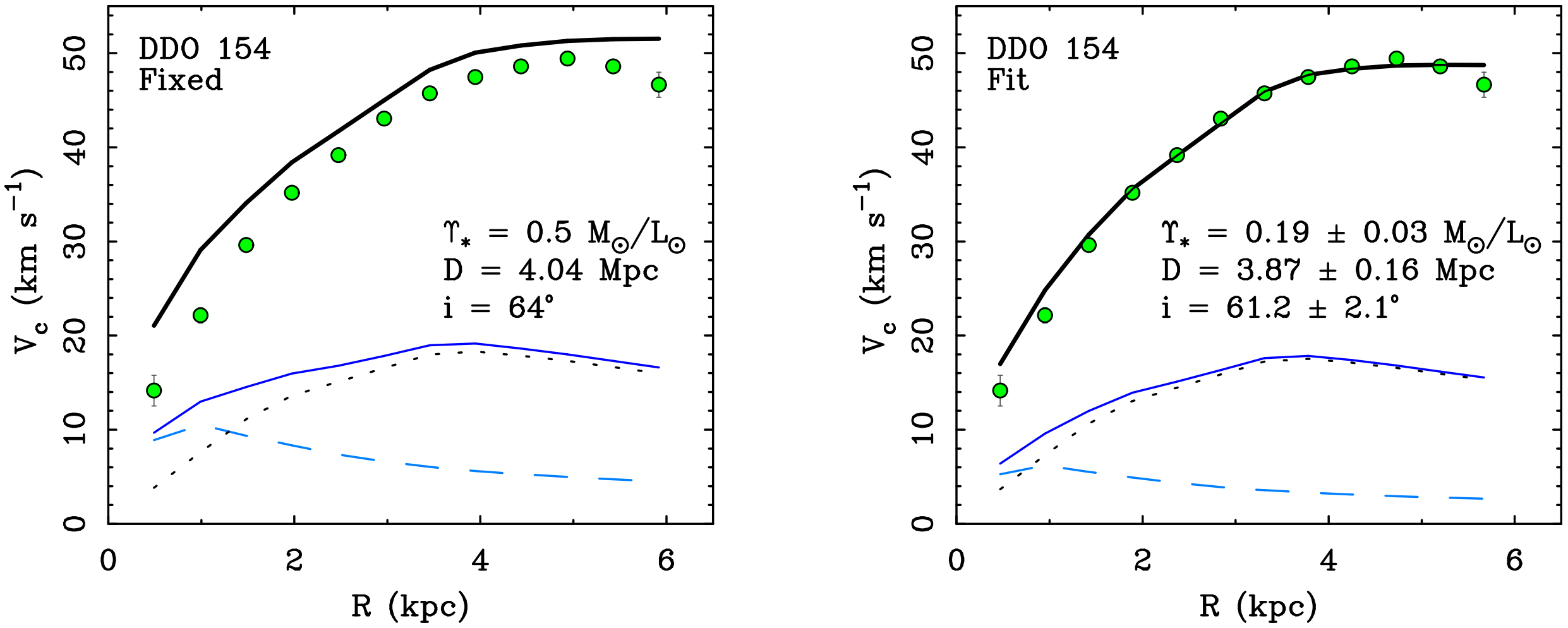

**Figure 13:** The rotation curve of the gas rich dwarf galaxy DDO 154. Lines have the same meaning as in Fig. 12. The left panel shows the prediction of MOND with no fitting: the stellar mass-to-light ratio, distance, and inclination are held fixed at their nominal values in the SPARC database [20]. The right panel shows the fit obtained by marginalizing over these three parameters [263]. Distance plays an important role in this case by slightly reducing the gas mass.

To illustrate the impact of distance uncertainties, Figure 13 show the MOND fit to the rotation curve of DDO 154 (Figure 13). This dwarf galaxy is practically all gas ($f_g \gtrsim 0.95$), so the stellar mass-to-light ratio only impacts the innermost region. It has no power to adjust the fit at large radii, but the distance does because $M_{\rm g} \propto D^2$. The distance to DDO 154 measured with the Cepheids period-luminosity relation is $4.04 \pm 0.04$ Mpc [468]; with the tip of the red giant branch it is $3.94 \pm 0.11$ Mpc; the MOND fit yields $3.87 \pm 0.16$ Mpc. These agree with each other within the errors, which are small by the standards of extragalactic distance measurements. Given the uncertainties, MOND does a good job of parameter-free prediction for gas-rich galaxies [251].

Inclination uncertainties have a similar effect as distance uncertainties, but they change the overall normalization of the observed circular-velocity curve rather than the MOND prediction. Inclination uncertainties are important only in face-on galaxies because $V_{\rm c} \propto V_{\rm l.o.s.}/\sin(i_{\rm d})$, where $V_{\rm l.o.s.}$ is the sky-projected velocity along the line of sight. A good practice is to simply exclude face-on galaxies with $i_{\rm d} \lesssim 40^\circ$ in any dynamical study [469]. Still, there are strong claims on both MOND and DM models based on face-on galaxies [292, 470, 471]; these can generally be refuted by changing the inclination by a few degrees, well within the real observational uncertainties [247].

The left panel of Fig. 14 shows the results of applying the MOND prediction to 175 galaxies [20] with no fitting; the observed scatter is small (about $25\%-30\%$) and largely driven by observational uncertainties [56, 107]. The right panel of Fig. 14 shows the outcome of optimizing $\Upsilon_\star$, $D$, $i_{\rm d}$ within their observational uncertainties; the scatter substantially decreases to a mere 13% on average [263]. This residual scatter may be driven by hard-to-model uncertainties in $g_{\rm N}$ such as possible radial variations in $\Upsilon_\star$ (Sect. 2.1.2) or the 3D geometry of baryons (Sect. 2.1.3), as well as in $a$ such as possible non-circular motions and disk asymmetries (Sect. 2.2). There is very little room for other physical sources of scatter [168, 263, 269]. However, the residual scatter may potentially point to the need to go beyond fitting the algebraic MOND law, such as using AQUAL or QUMOND. To distinguish between these possibilities, we need to measure both $\rho$ and $a$ to a better accuracy than about 10%, which is a major observational challenge.

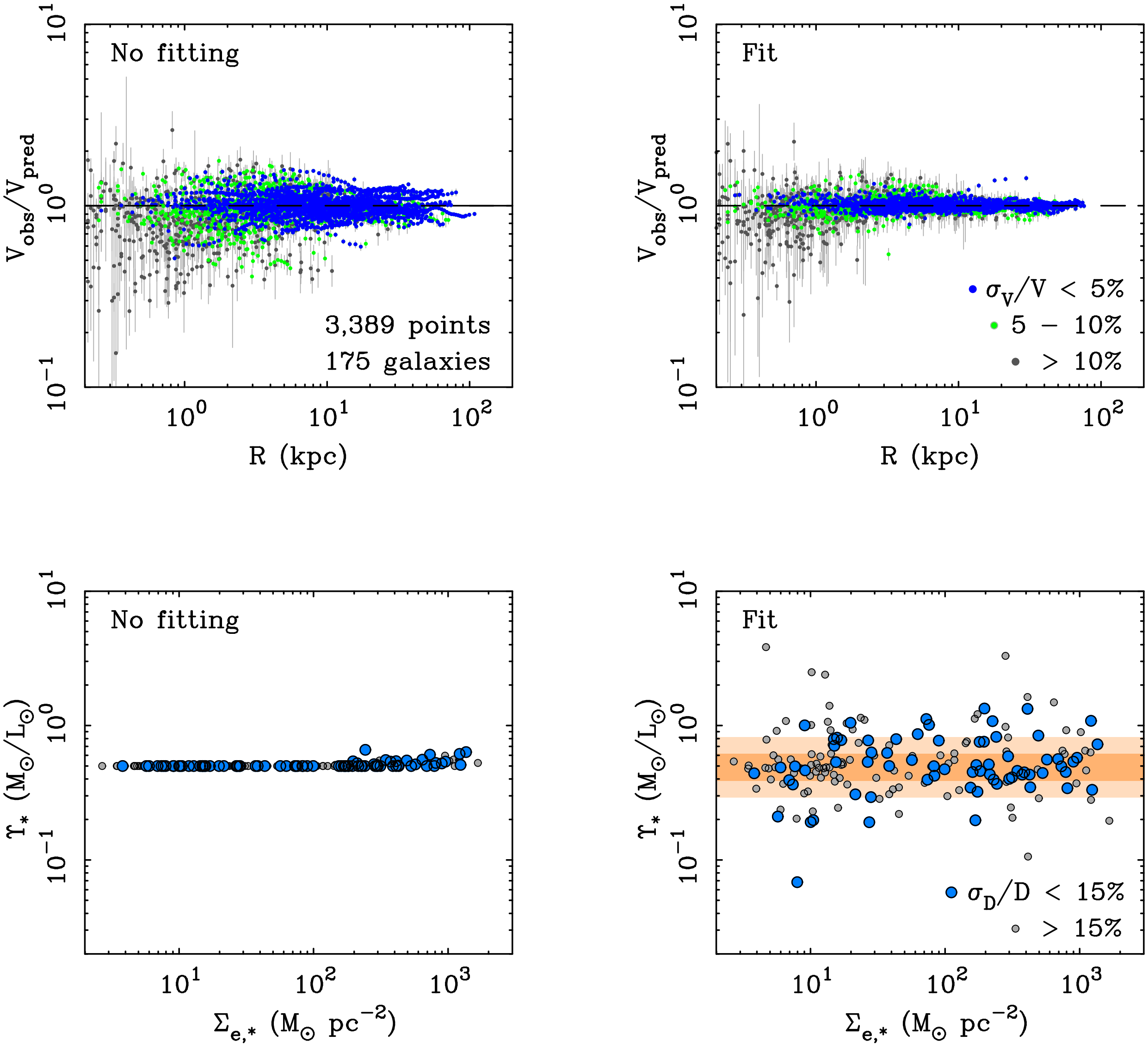

**Figure 14:** Residuals from the RAR (top-left panel, [56]) and MOND fits (top-right panel, [263]) as a function of radius for galaxies in the SPARC sample [20]. No fitting is performed in the top-left panel: these are the residuals by fixing both distances and inclinations to their measured values without accounting for their uncertainties, and by fixing the stellar mass-to-light ratio in the $3.6\mu$m band at 0.5 $M_\odot/L_\odot$ for all stellar disks and 0.7 $M_\odot/L_\odot$ for all bulges [107] (bottom-left panel). The scatter is reduced when a Bayesian fit is performed marginalizing over these three quantities [263] (top-right panel). The reduction in scatter is largely explained by that in the stellar mass-to-light ratio (bottom-right panel). Intrinsic scatter in $\Upsilon_\star$ is inevitable; the amount observed is consistent with stellar population models [416, 472]. Adapted from Ref. [47].

Each galaxy has its own unique mass distribution and rotation curve, so there is value in looking at the individual fits that contribute to Fig. 14. These are shown in Figures 15−18. Most galaxies are well-fit, but there are a few “goofy” cases. These include (i) edge-on galaxies for which the determination of $\rho$ is difficult due to projection effects and dust extinction (IC4202 in Fig. 15, UGC 4278 in Fig. 16, NGC 3877 in Fig. 17), (ii) LSB galaxies that are intrinsically more difficult to study due to their faint emission (F579-V1 and F571-8 in Fig. 16, D631-7 in Fig. 17), and (iii) very low-mass galaxies for which the observed rotation curve needs to be corrected for the (often hard-to-model) pressure support (UGC 7577 and PGC 51017 in Fig. 18). These cases are inevitable in astronomy; the quality of the fits generally tracks the quality of the data. Importantly, the same exercise is not possible with DM halos. There is no formula like Eq. (3) that enables the prediction of $V_{\rm c}(R)$ given only $\rho(R, z)$. Actually, given both $\rho(R, z)$ and $V_{\rm c}(R)$, it is always possible to obtain a fit with a DM halo model, so the most uncertain data are not “recognized” by the fit.

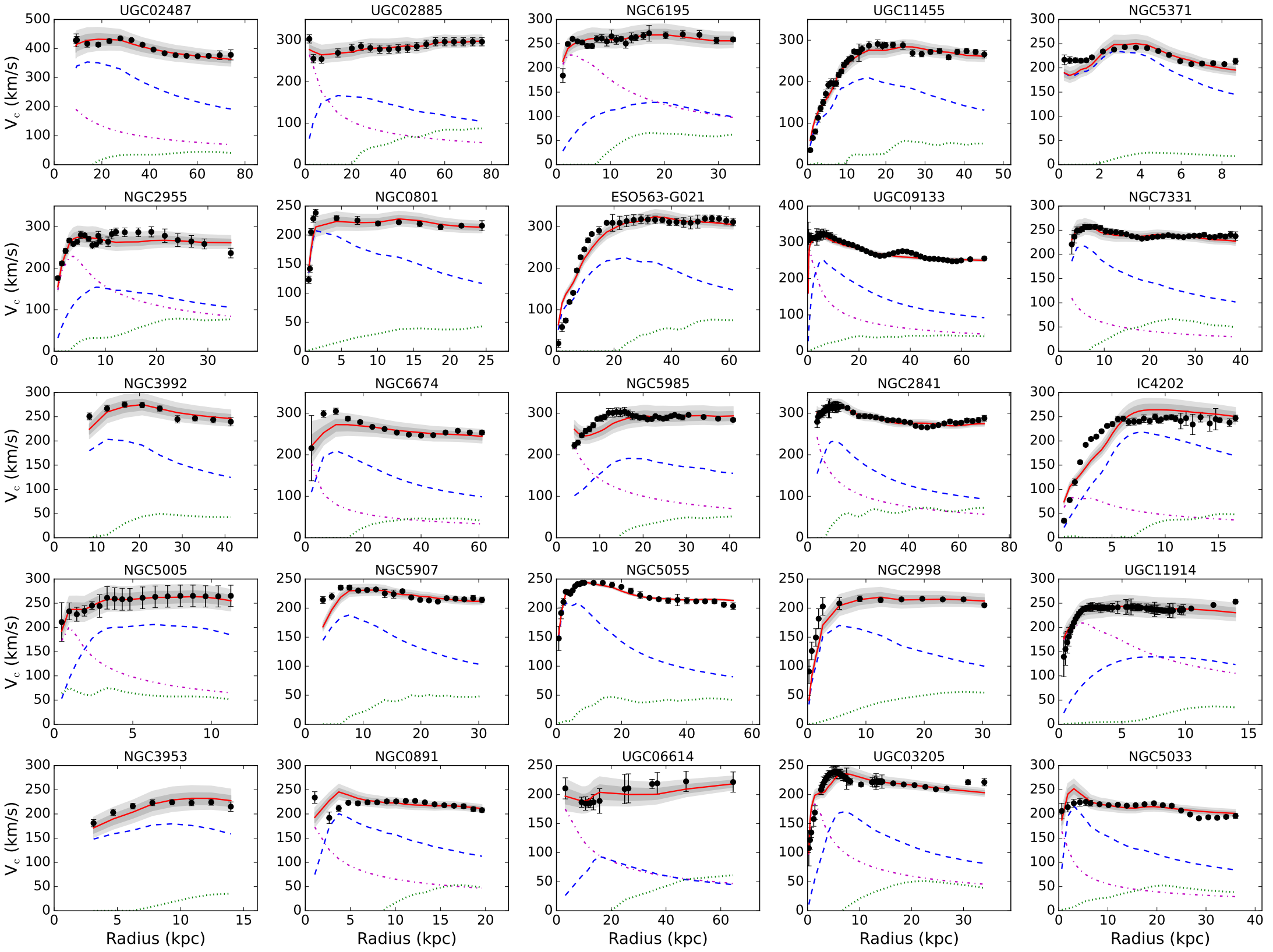

**Figure 15:** Rotation-curve fits of galaxies contributing to Figure 14. Each galaxy is named on the top label. The numbers in parentheses note the SPARC quality flag [20] and quantify the relative change in distance and inclination from the initial priors. Points with errorbars show the observed rotation curve, whose absolute normalization is set by the best-fit disk inclination. The Newtonian gravitational contributions are shown by the green dotted line for the gas disk, the blue dashed line for the stellar disk, and the purple dot-dashed line for the stellar bulge (when present). The MOND fit is shown by the red line. The dark gray and light gray bands show the 68% and 95% confidence regions, respectively, considering the posterior distribution of $\Upsilon_\star$, so they do not include additional uncertainties on galaxy distance and disk inclination. Adapted from Ref. [263].

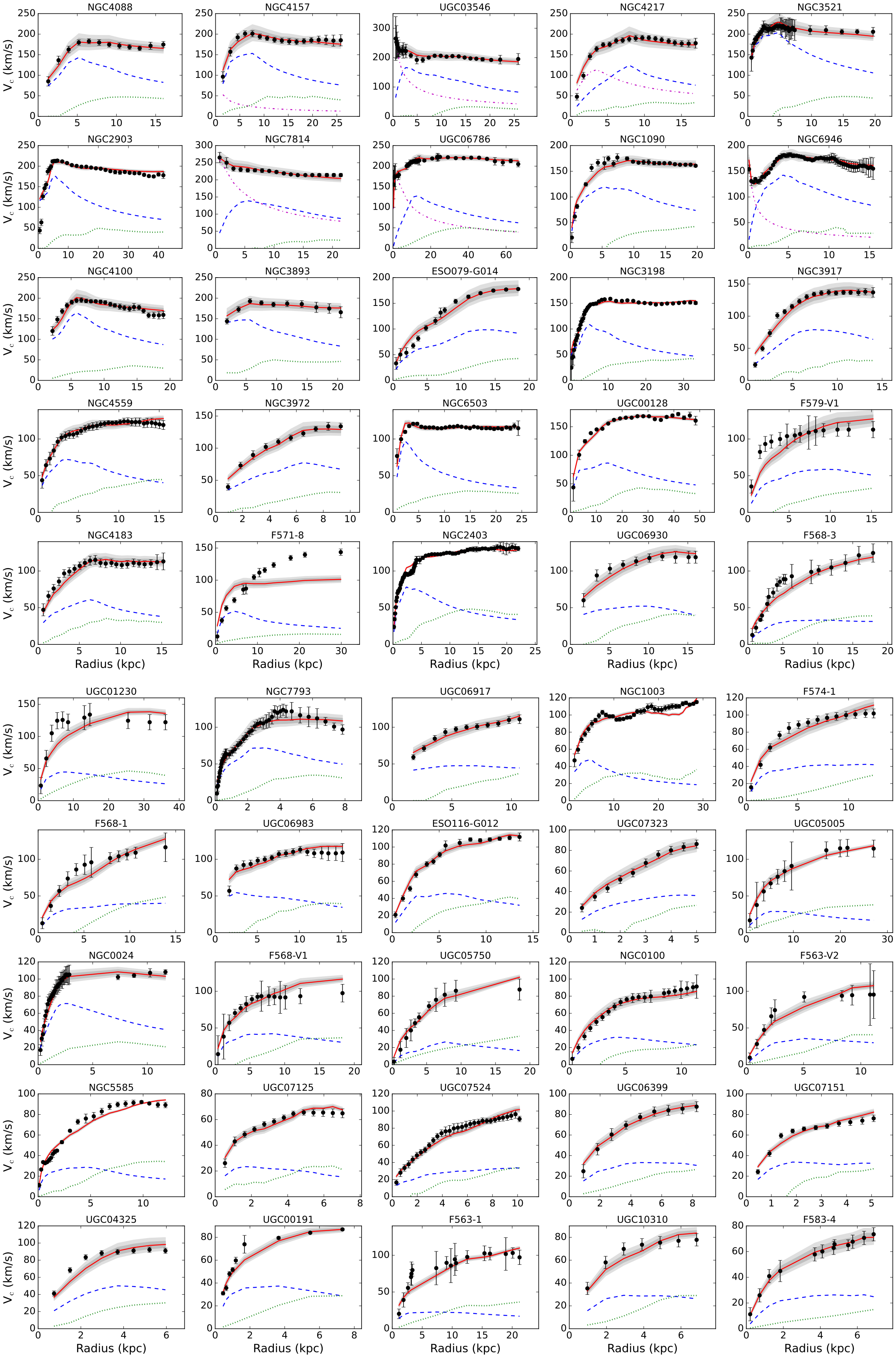

**Figure 16:** Same as Figure 15. Adapted from Ref [263].

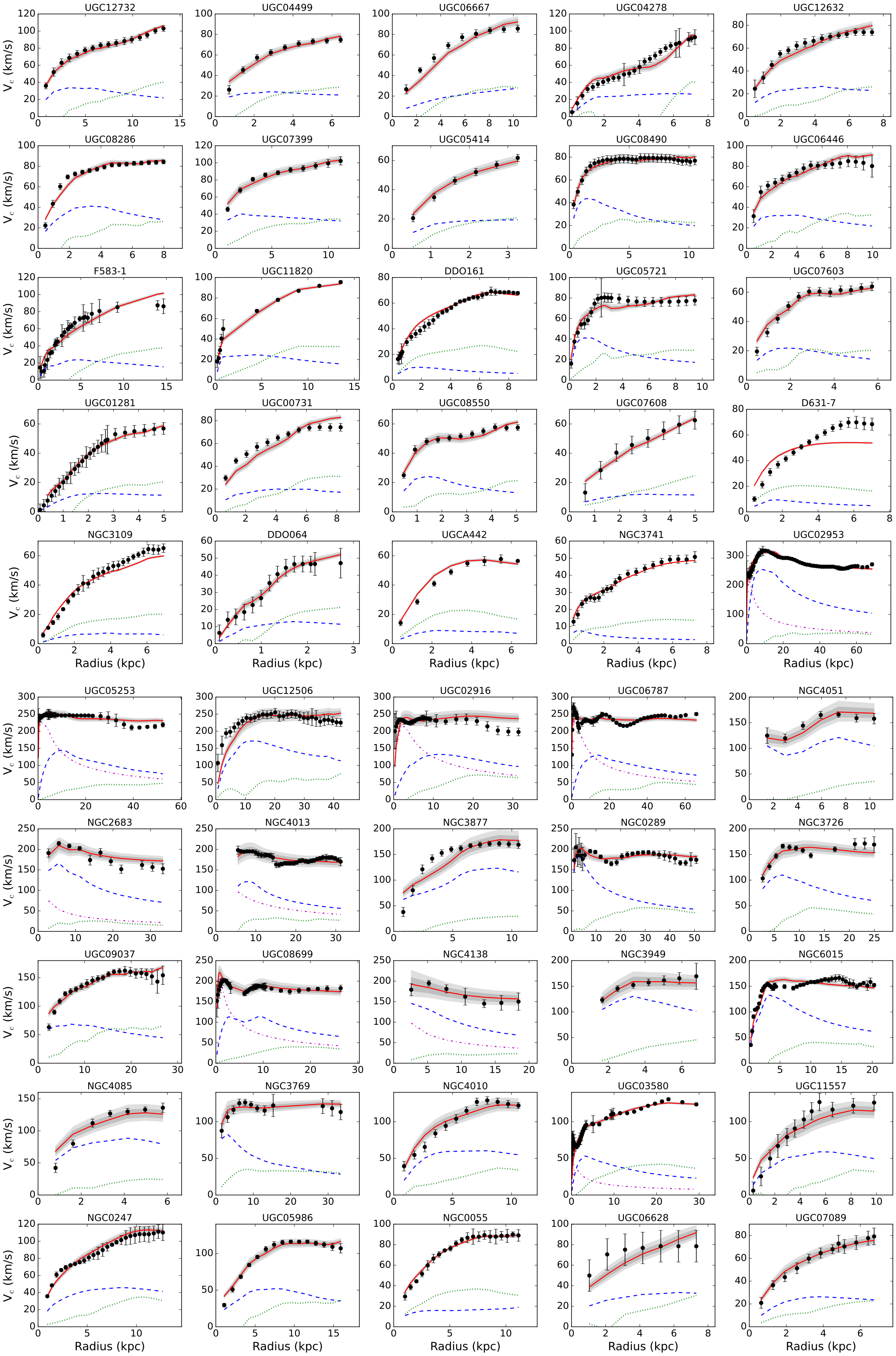

**Figure 17:** Same as Figure 15. Adapted from Ref. [263].

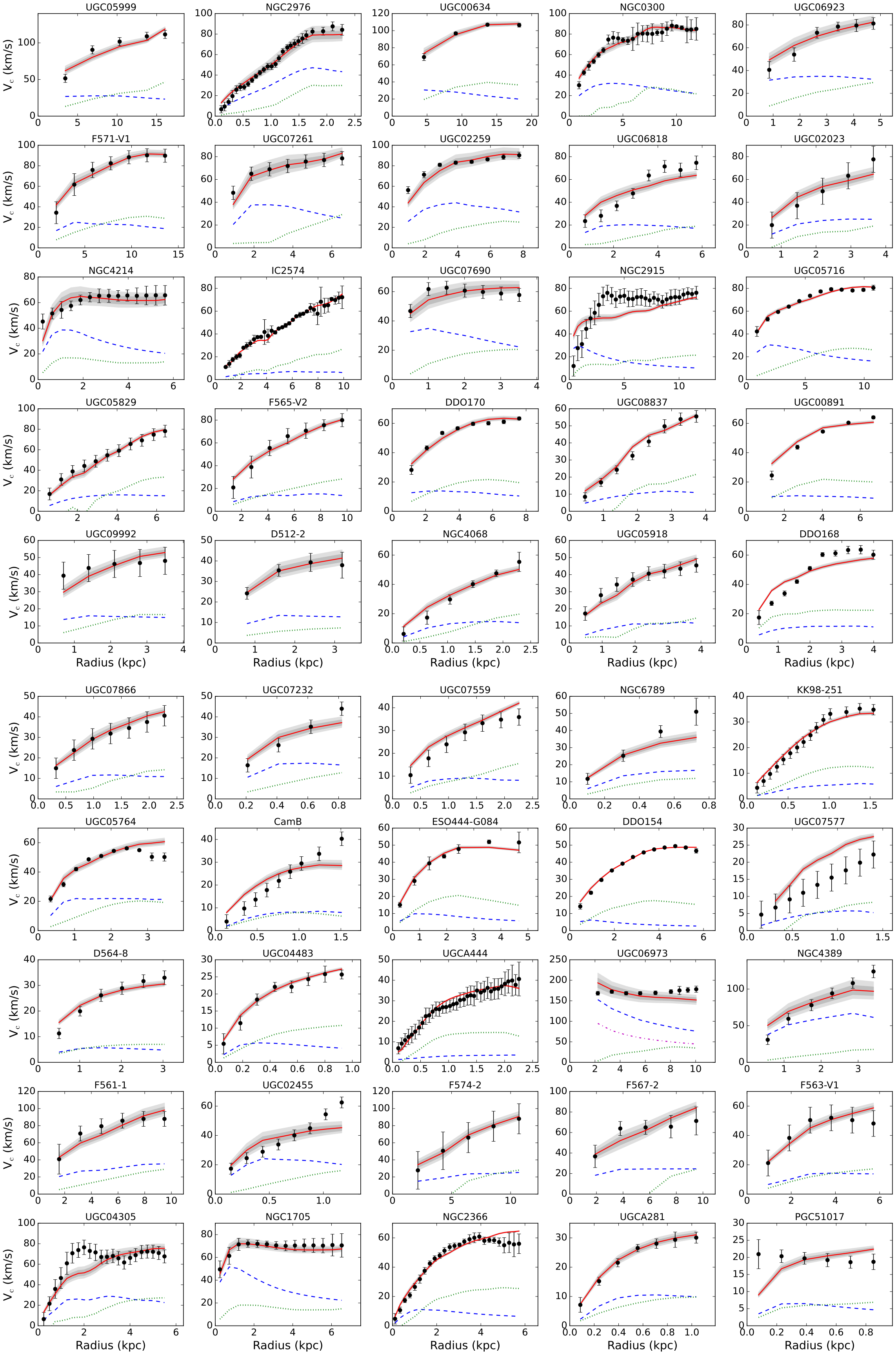

**Figure 18:** Same as Figure 15. Adapted from Ref. [263].

## 2.2 Gas kinematics

**Contributors:** Federico Lelli, Konstantin Haubner, Jonathan Freundlich, Erwin de Blok, Andreea Varasteanu

### 2.2.1 State of the art and open questions

To measure the radial acceleration of galaxies ($a = V_{\rm c}^2/R$), the kinematics of “cold gas” ($T \lesssim 10^4$ K) is an optimal tool for various reasons [e.g., 440]: (1) the cold gas is generally distributed in a thin rotating disk, so it is relatively easy to model and deproject from the sky plane to the galaxy plane; (2) the gas velocity dispersion from thermal and turbulent motions ($\sigma_{\rm g}$) is usually much smaller than the gas rotation velocity ($V_{\rm rot}$), so the pressure support is negligible and $V_{\rm rot}$ is a good proxy of the circular velocity of a test particle; (3) even when $\sigma_{\rm g}$ is comparable to $V_{\rm rot}$ (e.g., the lowest mass galaxies), it is sensible to assume that the velocity dispersion tensor is isotropic due to frequent collisions between gas particles (contrary to the case of stars), so one can measure $V_{\rm c}$ by applying a simple asymmetric-drift correction; (4) several gas species emit bright emission lines, so the study of cold gas kinematics can be pushed to high $z$, as we describe in Sect. 2.2.3.

A drawback of cold gas kinematics is that it is generally restricted to star-forming late-type galaxies (LTGs; spirals and dwarf irregulars) that have a substantial inter-stellar medium (ISM). However, some passive early-type galaxies (ETGs; ellipticals, lenticulars, and dwarf ellipticals) may also have cold gas disks, especially those residing outside galaxy clusters [473–475]. Massive ETGs often have a hot gaseous halo ($T_{\rm g} = 10^7 - 10^8$ K), which is visible through X-ray emission and can be used to measure the radial acceleration assuming hydrostatic equilibrium [56, 476]. We do not discuss hot gas observations in this section because the relevant techniques are very similar to those for studying the ICM of galaxy clusters, which are discussed in Sect. 3. The mass content of the hot gas is discussed in Sect. 2.1.2.

In general, three main gas tracers can be used to study galaxy kinematics: (1) molecular gas ($T \simeq 10 - 100$ K), observable via rotational transitions of carbon monoxide (CO), (2) atomic gas ($T \simeq 10^2 - 10^4$ K) such as neutral hydrogen (HI) observable via its hyper-fine structure transition line at 21 cm [477], and (3) ionized gas ($T \simeq 10^4$ K) observable through various optical emission lines, such as the H$\alpha$ line of the Balmer series and the [OIII] line of doubly ionized oxygen. A comparison of these components for the nearby galaxy NGC 6946 is shown in Fig. 19. As exemplified there, the HI disk of galaxies is often two times as extended as the stellar, molecular, and ionized gas disks. This makes HI observations particularly important for tests of MOND because they probe the regime where $a < a_0$. Moreover, atomic gas is the dominant mass component of the ISM, so the same HI observations can be used to measure the gravitational contribution of the gas disk (see Sect. 2.1.2). HI gas is often the only available gaseous tracer for low-mass and LSB galaxies, which have $a < a_0$ at all radii, allowing for particularly powerful tests [251, 261].

The main disadvantage of HI observations is the faintness of the 21 cm line, which has limited the available sample sizes and restricted HI studies to $z \simeq 0$. In this context, the SPARC project was an important step forward, as it combines 175 HI rotation curves from the literature with NIR surface photometry to trace the stellar mass distribution [20]. In this way, SPARC allowed for many novel tests of MOND [e.g., 61, 67, 263], such as studying with high accuracy the BTFR [67, 70, 71] and establishing the CSDR [120] and the RAR [56, 107]. However, larger and better galaxy samples are needed to address several fundamental questions:

- Can we distinguish between MG and MI? Can we rule out specific MOND theories such as AQUAL, QUMOND, and TRIMOND? [e.g., 409, 410]

- What are the observational signatures (if any) of the EFE on galaxy kinematics? Do they depend on the galaxy large-scale environment? [e.g., 61, 62, 168]

- Do $a_0$ and/or the IF vary with cosmic time? [e.g., 108, 478]

These questions can be addressed by fitting individual rotation curves with different MOND theories (see Sect. 2.1.5) and/or by studying empirical scaling relations (BTFR, CSDR, RAR, and so on). For example, the BTFR should display no intrinsic scatter for any MOND theory, provided that the measured flat rotation velocity is a good proxy of the MOND asymptotic velocity for isolated systems. Instead, the RAR is expected to show some tiny intrinsic scatter in both MG and MI theories because the algebraic MOND law does not hold exactly (see Sect. 1.2); in MG theories the scatter may correlated with the surface density of the disk [407] while in MI theories with the vertical motions (e.g., velocity dispersion) of the kinematic tracer [396]. In the following, we discuss planned facilities and future surveys that may allow us to address these key questions.

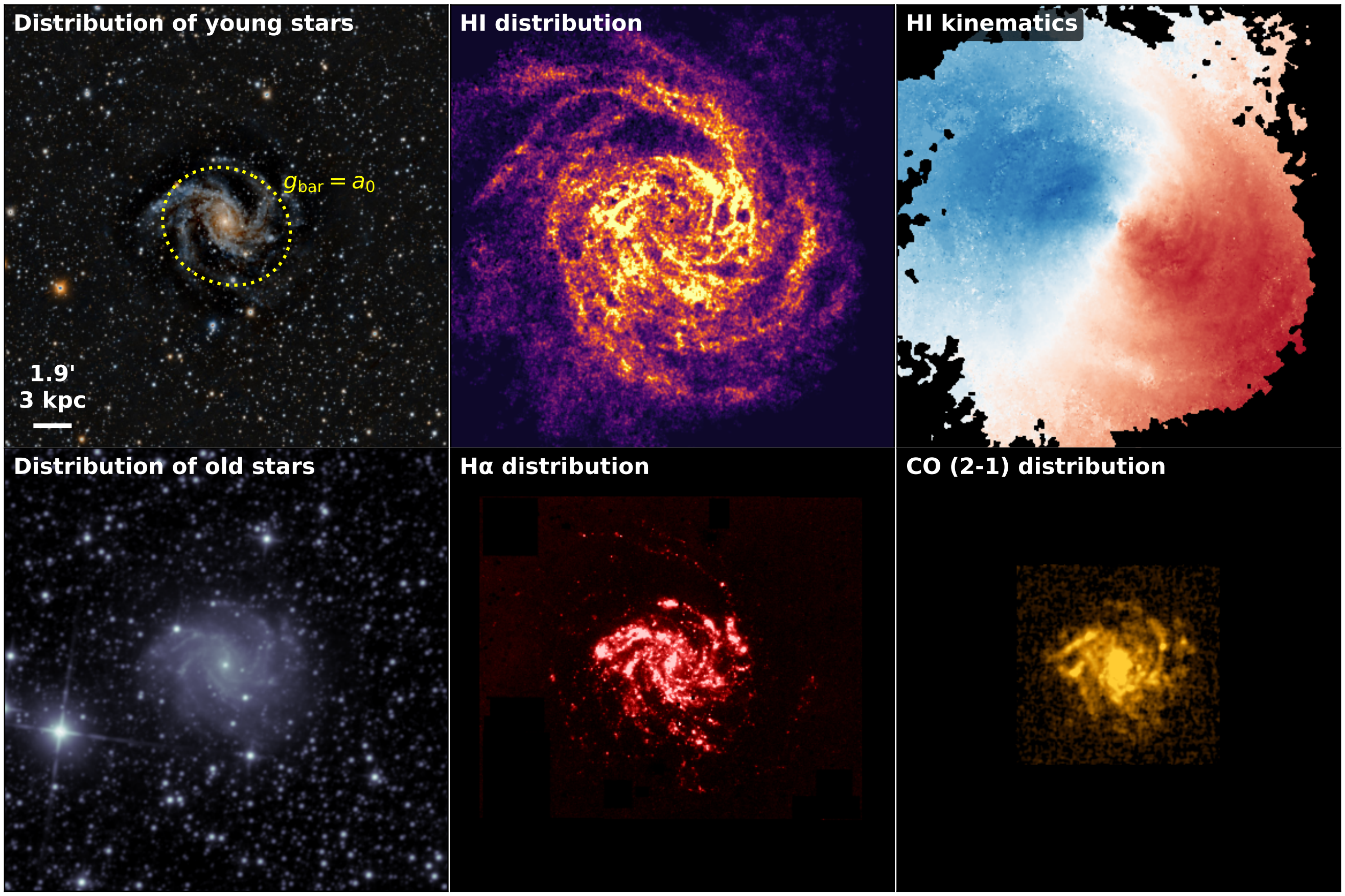

**Figure 19:** Multi-wavelength view of a typical HSB disk galaxy (NGC 6946). From top-left to bottom-right (all images are at the same scale): optical *gri* image from Pan-STARRS [479] tracing the young stellar disk; HI column density map from THINGS [480] tracing the atomic gas disk; HI line-of-sight velocity field from THINGS [250] tracing the atomic gas kinematics; NIR image from WISE band 1 [481] tracing the old stellar disk; H$\alpha$ map [482] tracing the ionized gas disk; CO(2-1) map [483] tracing the molecular gas disk. In the optical panel, the yellow ellipse indicates the radius of $\sim$6 kpc where the baryonic acceleration has dropped to a value of $a_0$. HI gas is the only tracer that extends into the MOND regime in HSB galaxies.

### 2.2.2 Prospects in the nearby Universe

**Statistical samples of rotation curves:** During the next decade, large samples of extended rotation curves will become available from high-resolution and high-sensitivity HI surveys with the SKA and the DSA, as well as from preparatory studies with their pathfinders [484]. For example, SPARC will soon be superseded by BIG-SPARC [485], a database of about 2000 galaxies with homogeneously derived rotation curves from various HI surveys (the main contributor being AWES with WSRT/APERTIF [486, 487]) and NIR surface photometry from the WISE survey [82, 488]. In addition, the WALLABY project with ASKAP is starting to provide a large number of spatially resolved HI observations [489, 490]. WALLABY is expected to result in about 10,000 rotation curves by the end of the survey in 2030. Making another leap in survey volume, the DSA project [491] is expected to detect millions of galaxies in HI up to $z \simeq 1$ and resolve the kinematics of about 20,000 of them out to $\sim$100 Mpc. The sheer power of these future datasets will allow us to investigate the intrinsic scatter of the dynamical laws (BTFR, RAR, and so on) and their possible dependence on environment, which is expected in MOND due to the EFE [62].

Importantly, every single object effectively allows for an individual test of MOND [175]. On the quantitative side, this will allow for testing MOND in a statistical fashion with thousands of rotation curves, instead of a few hundreds of objects [e.g., 263]. On the other hand, the large samples will allow selecting special sub-samples of particularly interesting galaxy populations. A key galaxy population is given by gas-dominated LSB galaxies. When accurate distances are available and the geometry is well constrained, these galaxies allow for MOND predictions of the rotation curves with zero free parameters [251] because (i) they are heavily gas dominated, so the assumed stellar mass-to-light ratios play almost no role, and (ii) they are low-acceleration systems in the deep MOND regime, so insensitive to the exact shape of the IF. This makes them prime candidates for the distinction between MG and MI theories [409]. Another population of interest is represented by polar-ring galaxies, which allow for a measurement of the kinematics along two different axis, constraining the 3-dimensional shape of the gravitational potential [492, 493]. A more challenging class of objects to study is that of TDGs, which are low-mass galaxies forming out of tidal debris during the interaction of two more massive galaxies [334, 336, 363]. TDGs are expected to be devoid of DM in a $\Lambda$CDM context, whereas they should show the usual acceleration-dependent discrepancy in MOND (modulo potential complications due to the EFE). However, the necessary assumption of TDGs being in dynamical equilibrium might not be valid for young objects [336, 337], so having large samples of TDGs with different ages may help to understand their dynamical status.

Crucially, the massive data flows of the future facilities, potentially producing tens of thousands of HI rotation curves, demand a large degree of automatization and associated quality control. Studies using Apertif and WALLABY data are already indicating some of the quality checks and constraints that need to be implemented [489, 494]. This is important for a proper identification and study of outliers from dynamical scaling relations [e.g., 247, 292]. While such galaxies might constitute genuine falsifications of MOND, an increase in their numbers is expected simply from a larger subsample of galaxies that are unsuited for kinematic analysis due to low data quality and/or out-of-equilibrium dynamics. To a large extent, this is more relevant in MOND than in $\Lambda$CDM because dynamical fits to rotation curves contain no additional free parameters beyond the nuisance parameters (typically mass-to-light ratio, distance, and inclination) and are therefore less forgiving. Major concerns are the observational sensitivity and resolution because the majority of the detected HI sources from ongoing and future wide-field HI surveys will be marginally detected and marginally resolved [486, 495]. Regardless of the quality of the detections, it is important to provide accurate estimates for galaxy distances and their uncertainties [e.g. 463] and for the disk inclinations $i_{\rm d}$ [247, 293, 494]. In particular, since $V_{\rm rot} \propto 1/\sin(i_{\rm d})$ for the rotation velocity $V_{\rm rot}$, the inferred kinematics are sensitive to small changes of $i_{\rm d}$ when galaxies are close to face-on view ($i_{\rm d} \sim 0\,\mathrm{deg}$). At the same time, the true value of $i_{\rm d}$ is hard to estimate in face-on disks because the axis ratio depends on $\cos(i_{\rm d})$ and intrinsic deviations from axisymmetry can mimic elevated inclinations [247]. Crucially, this is not just a problem of data quality in the sense that better observations can only marginally improve the situation. The advisable strategy is to exclude all galaxies with $i_{\rm d} \lesssim 40\,\mathrm{deg}$ from kinematic analyses. Fortunately, the large overall sample sizes in the next decades will still provide large enough subsamples to determine whether there are genuine outliers from MOND expectations.

**Detailed studies of nearby galaxies:** A complementary approach is to obtain high-quality HI data for smaller, representative samples of galaxies, pushing in terms of either sensitivity or angular resolution. High-sensitivity data are important to trace very low column densities in the farthest reaches of the HI disks and therefore sample very low accelerations, where the cosmic EFE from the large-scale structure of the Universe may start to play a role. For example, the MHONGOOSE survey with MeerKAT [496] observed 30 nearby disk and dwarf galaxies reaching column densities of $\sim 5 \times 10^{17}$ $\mathrm{cm}^{-2}$ ($\sim$2 dex deeper than usual HI data, such as those in Fig. 19). In some of these galaxies, it will be possible to trace accelerations of a few percent of $a_0$, which are comparable to the mean external gravitational field that nearby galaxies are subjected to [61]. The SKA-Mid telescope in its AA* configurations will provide observations comparable to those of MHONGOOSE in only a fifth of the time, and can therefore routinely probe the outermost HI disks of hundreds rather than tens of galaxies [484].

Furthermore, high-resolution data probe the gas kinematics at small radii, where different MOND theories make subtly different predictions [410]. The inner regions of galaxies can be probed using H$\alpha$ or CO observations, which have higher angular resolutions than HI observations. However, combining different gas tracers is not trivial and subject to potential biases. In addition, H$\alpha$ and CO kinematics are difficult to study in the very low-mass galaxies due to, respectively, their patchy star-formation activity and low metallicities. In principle, the SKA-Mid AA4 configuration (currently under discussion) could be able to probe the star-forming parts of the disks at angular resolutions of $\sim 1'' - 2''$, so it could allow for the derivation of HI rotation curves with comparable spatial resolution as H$\alpha$ and CO data [484].

Importantly, testing MOND with an accuracy better than 10% (e.g., to distinguish between different MOND theories) demands a sophisticated kinematic modeling that takes into account second-order effects, beyond a simple rotating disk model. A prime complexity is represented by radial and non-circular motions, which are common in the inner galaxy regions due to bars, spiral arms, and other non-axisymmetric structures. In the outer galaxy regions, variations in the disk orientation (warps) and disk thickness (flares) are also common and must be distinguished from possible non-equilibrium signatures (clouds, filaments, and so on). The latter becomes particularly important for MHONGOOSE-like observations, which show that in many galaxies the outer HI disk has a very different geometry and kinematics compared to the inner disk. In MOND, warped and asymmetric disks with non-circular orbits are expected at large radii (low accelerations) due to the vectorial nature of the EFE [159, 293], so modeling these complexities is not just a technical nuisance but an intrinsic aspect of testing different MOND theories. Even when all these effects are under control, reaching an accuracy better than 10% also demands a sophisticated modeling of the 3D spatial distribution of the baryonic mass (gas and stars), as we describe in Sect. 2.1.3.

**Extended rotation curves at $z > 0$:** Ongoing and future surveys with precursors and pathfinders of the SKA are expected to detect individual galaxies in HI emission out to $z \simeq 0.5$. For example, the MIGHTEE-HI survey [497] with the MeerKAT telescope is one of the first deep, medium-wide interferometric surveys undertaken for atomic hydrogen. With its high sensitivity and angular resolution, MIGHTEE-HI resolves galaxies in HI emission out to $z \simeq 0.1$, enabling studies of scaling relations beyond the local Universe. The LADUMA survey with MeerKAT [498] and the DINGO survey with ASKAP [499] are pushing to even higher $z$, but it is still unclear up to which $z$ individual galaxies will be detected and spatially resolved in HI.

At these intermediate redshifts ($0.1 < z < 1$), studies of scaling relations may need to be done using spatially unresolved quantities derived from global HI profiles. This introduces systematics that will need to be properly understood before comparisons with local relations can be made, such as the use of HI line-widths rather than the flat rotation velocity in the outer parts [68]. The HI line-width depends on both the rotation-curve shape and the gas distribution, so it may not have a one-to-one relation with the intrinsic kinematics [e.g., 71].

The SKA-Mid in its AA* configuration should be able to spatially resolve HI emission in galaxies up to $z \lesssim 0.5$, while the subsequent AA4 configuration could potentially probe the HI kinematics of MW-like galaxies up to $z \simeq 1$ [484]. Thus, we may be able to constrain the possible variation of $a_0$ and/or the IF over $\sim$8 Gyr of the Universe's lifetime. To reach even higher $z$, alternative gas tracers need to be used, as we describe in the next sub-section.

### 2.2.3 Prospects in the early Universe

Primeval galaxies in the early Universe[11] are expected to follow the MOND primary predictions (see Sect. 1.1.4) as soon as they attain dynamical equilibrium. This may happen very early in a MOND cosmology, possibly as early as $z \simeq 10$ [179]. In particular, the asymptotic slopes of the dynamical scaling laws (BTFR, CSDR, and RAR) should not vary with $z$ because they are dictated by the basic MOND postulates (see Sect. 1), whereas their normalization may potentially vary in case $a_0$ evolves with cosmic time. In contrast, in the DM framework, the dynamical scaling relations of galaxies must be the end result of the haphazard process of galaxy evolution across cosmic time, so they are expected to change and/or break down at high $z$ when galaxies are young [e.g., 500]. Probing these dynamical scaling relations at different cosmic epochs is a key tool to distinguish between the MOND and DM paradigms, as well as to constrain specific MOND theories.

The immediate observational barrier to measuring extended rotation curves at $z > 1$ is that the HI line cannot be detected in emission in individual galaxies, and will remain so even with the upcoming SKA. This requires to pivot towards other gas tracers, such as those listed in Tab. 6. In the following, we describe advantages and disadvantages of these alternative gas tracers. For all of them, a major limitation is that they generally probe only the inner high-acceleration regions of massive galaxies (see Fig. 19), making the determination of the outer parts of the rotation curve a challenging task (see Fig. 20).

**Ionized gas:** Over the past two decades, the development of IFU instruments at the ESO VLT (e.g, SINFONI, MUSE, and KMOS) enabled to spatially resolve the kinematics of ionized gas in galaxies at cosmic noon ($z \simeq 1 - 3$), mostly using the H$\alpha$, [OIII] 5007Å, and [OII] 3727Å lines. These observations showed that rotation-supported disks are ubiquitous in star-forming galaxies at these epochs [501–505]. However, measuring rotation curves necessitates deep observations [506–512] or stacking techniques [513–515]. Some studies reported rotation curves that decline very steeply in the outer parts [507, 513], which would be at odds with the MOND predictions in the absence of a strong EFE. Subsequently, these results were challenged by other teams [510, 514, 515] and actually revised by the same team [508, 511], providing rotation curves that can be rising, declining, or flat, as expected from H$\alpha$ rotation curves at $z \simeq 0$ due to their limited spatial extent. Indeed, the rotation curves in question are restricted to the inner parts of massive galaxies, are limited by the spectral and spatial resolution (so-called beam-smearing effects), and suffer from significant modeling uncertainties [e.g. 514]. For example, in several studies the kinematic analysis is performed by fitting the emission-line data with a model that includes a DM halo [508, 509, 511, 512], rather than obtaining a model-independent measurement of the rotation curve [506, 515], so the results are not directly applicable to MOND. Nevertheless, in the $\Lambda$CDM context, these different studies have reported a correlation between the DM mass fraction and the stellar (or baryonic) surface density, which is expected in MOND and reminiscent of the central density relation (see Sect. 1.1.4).

[11] Hereafter, the term “early Universe” is used in a rather loose way to indicate cosmic epochs at $z > 1$.

**Table 6:** Gas kinematics tracers at high $z$. Upcoming instruments are indicated with a dagger. The maximum $z$ is tentative and achievable only with ALMA, JWST and SKA-Mid.

| Tracer | Gas phase | Rest wavelength | Redshift range | Main Telescopes |
|---|---|---|---|---|
| HI | Atomic | 21 cm | $0 - 1$ | SKA-Mid$^{\dagger}$ |
| CO(1-0) | Molecular | 2.6 mm | $0 - 5$ | ALMA, NOEMA |
| CO(2-1) | Molecular | 1.3 mm | $0 - 5$ | ALMA, NOEMA |
| CO(3-2) | Molecular | 870 $\mu$m | $0 - 7$ | ALMA, NOEMA |
| CO(4-3) | Molecular | 650 $\mu$m | $0 - 7$ | ALMA, NOEMA |
| [CI](1-0) | Molecular | 610 $\mu$m | $0 - 7$ | ALMA, NOEMA |
| [CI](2-1) | Molecular | 370 $\mu$m | $0 - 7$ | ALMA, NOEMA |
| [CII] | Multiphase | 158 $\mu$m | $3 - 13$ | ALMA, NOEMA |
| [OIII] | Ionized | 88 $\mu$m | $3 - 14$ | ALMA, NOEMA |
| H$\alpha$ | Ionized | 656.3 nm | $0 - 13$ | ELT$^{\dagger}$, JWST, VLT |
| [OIII] | Ionized | 500.7 nm | $0 - 14$ | ELT$^{\dagger}$, JWST, VLT |
| [OII] | Ionized | 372.7 nm | $0 - 14$ | ELT$^{\dagger}$, JWST, VLT |

The upcoming ELT will provide a leap in both sensitivity and spatial resolution, which will allow us to better resolve the inner region of galaxies and thus mitigate the beam-smearing effects that are currently plaguing rotation-curve studies at $z \simeq 1-3$. The HARMONI IFU will deliver 3D data cubes that allow for the construction of detailed velocity fields and stellar mass maps, while the ANDES high-resolution spectrograph will measure the inner gas kinematics with unprecedented velocity resolutions for ionized gas. Most importantly, the large collecting area of the ELT will allow us to detect very faint H$\alpha$ emission, so we may probe the outer regions of high-mass galaxies and/or extend kinematic studies to low-mass galaxies, which should already show a significant mass-discrepancy in their inner parts according to MOND. Finally, recent programs with JWST have extended the redshift range of H$\alpha$ kinematical studies up to $z \simeq 5-6$, using the JWST/NIRSpec IFU [516] and the JWST grism spectroscopy [517, 518]. In principle, JWST/MIRI may observe H$\alpha$ emission at much higher $z$ (theoretically up to $z \simeq 40$), albeit the spatial resolution and sensitivity of the data will be a limiting factor. The combination of ELT and JWST may thus allow us to probe ionized gas kinematics over the entire history of the Universe.

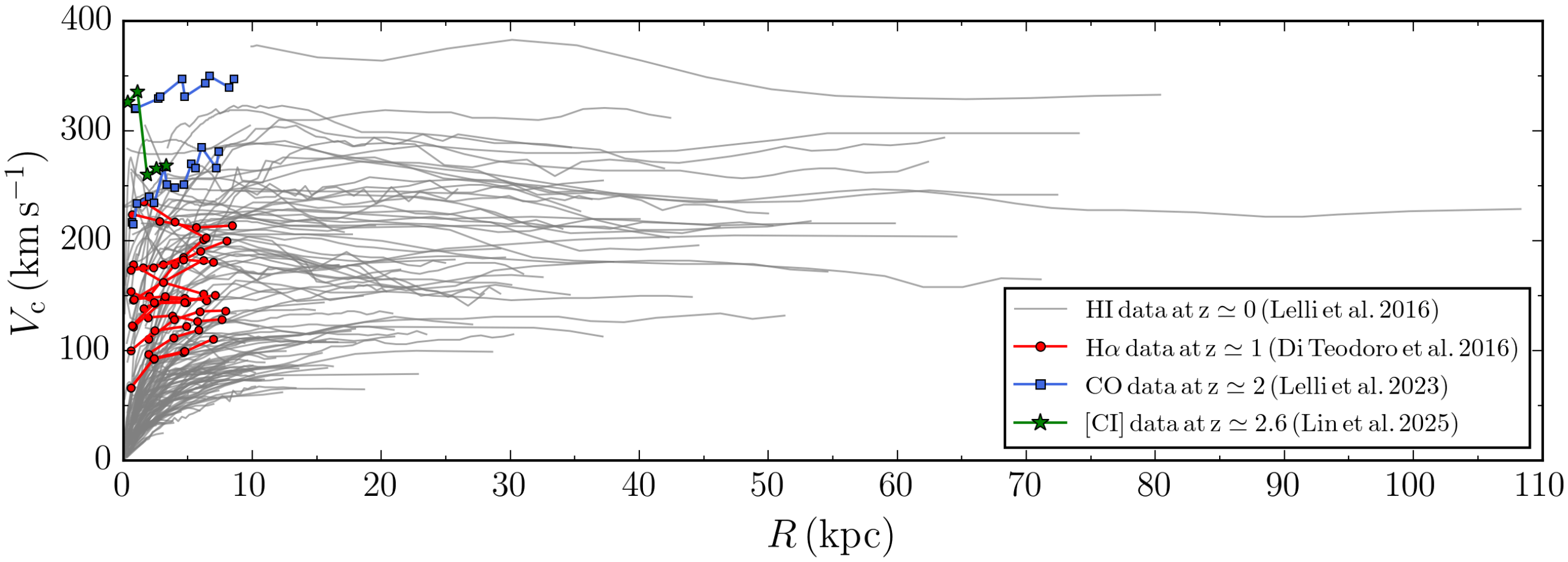

**Figure 20:** Comparison between galaxy rotation curves from HI data at $z \simeq 0$ [20], H$\alpha$ data at $z \simeq 1$ [506], CO data at $z \simeq 2$ [478], and [CI] data at $z \simeq 2.6$ [519]. Rotation curves from [CII] data at $z \gtrsim 4$ are not shown here because they typically extend only out to 3-5 kpc [520, 521].

**Molecular gas:** Interferometers in the mm/submm regime, such as ALMA and NOEMA, allow targeting a variety of molecular gas tracers at high $z$, such as CO and [CI] (see Tab. 6). In particular, low-$J$ CO transitions like CO(1-0) and CO(2-1) trace the bulk molecular hydrogen, so they have the advantage of providing simultaneously both the gas kinematics and the molecular mass distribution (see Sect. 2.1). High-$J$ CO transitions like CO(3-2) and CO(4-5) can be mapped by ALMA up to higher $z$ [522], but probe denser gas and are less faithful tracers of the molecular mass distribution. The [CI] lines of atomic Carbon are expected to be good tracers of the molecular gas mass [523] but they are generally weak, so studies of [CI] kinematics at high $z$ are rare [519, 524]. Currently, mass models based on CO and/or [CI] rotation curves exist for only a few galaxies at $z \simeq 1-3$ [478, 519, 525, 526]. These studies show that massive galaxies at cosmic noon are consistent with being baryon dominated in the central parts, as expected in MOND for a constant value of $a_0$, but the uncertainties on stellar and gas masses are a main limiting factor [478]. In the near future, the CONDOR Large Program with ALMA will provide spatially resolved CO(2-1) data for ten disk galaxies at cosmic noon, increasing the number of objects with accurate rotation curves and mass models, at least in their inner galaxy regions.

In addition to the limitation posed by the physical extent of molecular gas disks, tracers involving “heavy” elements (C and O) may introduce a bias towards massive, metal-enriched regions. This is particularly important for CO lines because low-metallicity molecular gas is underluminous in CO for a given $H_2$ column density. As a result, the outer low-metallicity regions of galaxies are difficult to trace using CO emission, and low-mass low-metallicity galaxies are often undetected in the CO lines [e.g. 434]. In fact, the $\alpha_{\rm CO}$ conversion factor (see Sect. 2.1.2) depends strongly on metallicity, as well as on other physical conditions such as the average cloud density and temperature, the surrounding ultraviolet radiation field, and cosmic rays. In addition, the spectral-line energy distribution of the CO gas, which characterizes the excitation pattern of the different CO transitions, evolves with redshift due to the evolving physical conditions of the ISM [e.g. 527], being affected by processes such as shocks, turbulence, and heating. Thus, it is unclear whether the local determinations of $\alpha_{\rm CO}$ apply to high $z$ [434, 528]. The proposed ALMA2040 facility, which is an hypothetical major extension of ALMA, may substantially increase the line sensitivity, so it may allow us to trace CO rotation curve out to large radii in high-mass galaxies and/or extend CO kinematic studies to low-mass galaxies.

**Far-infrared lines:** The [CII]-158 $\mu$m line of singly-ionized Carbon deserve special attention. The [CII] line is the major coolant of the ISM and one of the brightest lines in the far-infrared portion of the spectrum. It is thought to trace all the different phases of the ISM: atomic, molecular and ionized. Importantly, the [CII] has a ionization potential of 11.26 eV, which is very close to the HI ionization potential of 13.6 eV, so the [CII] emission may potentially be cospatial with the HI emission (as long as the dependence on the C/H abundance is moderate). The [CII] line has been extensively used to study the kinematics of galaxies at $z > 4$ [520, 521, 529–534], revealing that regularly rotating disks exist up to $z \simeq 7$ [535]. The current rotation curves, however, are generally limited to 3-5 kpc and consistent with inner baryon domination [520, 536], as expected in MOND if $a_0$ does not strongly evolve with $z$. There is evidence for extended [CII] envelopes around galaxies at $z \simeq 4 - 6$ from stacking experiments [537, 538] and low resolution data [539, 540], so there is the hope of obtaining more extended [CII] rotation curves with deep ALMA integrations and/or by building ALMA2040.

Another interesting line in the far-infrared is the [OIII] 88 $\mu$m transition, which probes ionized gas and is exceptionally bright in young galaxies at $z > 7$ [541, 542] with impressive ALMA detections at $z \simeq 12$ [543] and $z \simeq 14$ [544]. To date, there are no kinematic studies using the [OIII] 88 $\mu$m line at high $z$, largely due to the current limits of ALMA, but it is likely that the [OIII] 88 $\mu$m emission will be similarly extended as the H$\alpha$ emission. Again, building ALMA2040 may be the only possibility to spatially resolve the gas kinematics of galaxies at these very high $z$ via the [OIII] 88 $\mu$m line.

**Gas mass distribution:** In general, the current inability to detect the HI line in high-$z$ galaxies prevents us from not only tracing the outer parts of the rotation curves, but also obtaining a precise determination of the gas mass, which is likely dominated by atomic gas (see Sect. 2.1.2). Together with often incomplete molecular gas measurements, this leads to a very uncertain baryonic mass budget and induces reliance on empirical scaling relations to estimate the gas mass. Given that any rigorous test of gravitational laws depends on the accuracy of the input baryonic mass distribution, these systematic uncertainties in the total gas mass constitute another significant bottleneck for high-$z$ dynamical modeling. Current scaling relations for the molecular gas fraction were established from measurements up to $z \simeq 3.5$ [545, 546], while atomic gas measurements are currently only available for $z \lesssim 1$ and often rely on stacking multiple galaxies [547–551]. The SKA will improve the situation with stacking experiments at $z > 1$ and possibly targeting gravitationally lensed galaxies. However, to have proper mass models in the early Universe, the only possibility is to start designing a much larger version of the SKA for the next generation of astronomers.

## 2.3 Stellar kinematics

**Contributors:** Michal Bílek, Michael Hilker, Zichen Hua, Mariana Júlio, Federico Lelli, Stacy McGaugh, Oliver Müller, Marcel Pawlowski, Tom Richtler, Sofia Splawska

### 2.3.1 Modeling non-collisional tracers

Unlike star-forming galaxies, cold gas disks are not ubiquitous in passive galaxies (ellipticals, lenticulars, and passive dwarfs), so gas rotation curves are not readily available. To date, rotation curves from H$\alpha$, CO, and HI observations have been derived only for a few ellipticals and lenticulars [474, 475, 552]. To investigate the gravitational accelerations of passive galaxies, it is more common to use different tracers such as stars, GCs, planetary nebulae (PNe), and satellite galaxies. These tracers are non-collisional and their kinematics can show a mixture of rotation and pressure support, so one generally needs to model both rotational and random motions, including a proper understanding of orbital anisotropy.

To model non-collisional tracers, several methods are available, in increasing order of precision and computational complexity: Jeans spherical modeling [553, 554], Jeans axisymmetric modeling [553, 555], Jeans anisotropic modeling [556, 557], and Schwarzschild modeling [558]. The spherical Jeans modeling assumes spherical symmetry, but a correction for rotation can be included [559]. The Jeans axisymmetric modeling consistently accounts for rotation and pressure support, but assumptions are needed on the shape and orientation of the velocity dispersion tensor [556, 557]. The Jeans axisymmetric modeling is appropriate for oblate and prolate rotators, which is the case of most ellipticals, lenticulars, and dwarf ellipticals [415, 560], but cannot properly model triaxial systems. Schwarzschild modeling has the least assumptions and treats the triaxiality precisely, but is the most computationally intensive. For all these methods, the typical input variables are the line-of-sight velocity (moment one) and line-of-sight velocity dispersion (moment two) in terms of their radial profiles or 2D sky maps; higher moments can also be considered when high-quality data are available. The necessary kinematic data can be obtained either from the integrated starlight of the overall stellar component or from the spectra of bright individual tracers, such as red-giant-branch stars, GCs, PNe, and satellite galaxies. For Local Group galaxies, proper motions can also be used in the modeling. It is also possible to self-consistently combine multiple tracers [e.g., 561]. The other necessary input is the spatial distribution of the kinematic tracers.

Differently from the derivation of gas rotation curves, these modeling methods require some assumptions on the gravitational field (for example, a parametric form for the DM density profile). In a MOND context, the gravitational field is driven by the baryonic distribution only, but the details depend on the exact MOND theory (see Sect. 1.2). To our knowledge, only codes for Jeans spherical analysis have been developed in MOND [e.g., 562, 563]. An important prospect for the future would be to modify existing public codes, such as GravSphere [564], MAMPOSSt [565], JAM [556, 557] and DYNAMITE [566–568] to work with MOND gravity. Such codes would be necessary for testing whether the observed stellar kinematics agrees with MOND, for fitting the stellar mass-to-light ratios, determining the orbital anisotropy, and so on.

In principle, with the existing Newtonian codes, it is possible to determine the gravitational field empirically if the DM halo is modeled in a very flexible way with enough free parameters [115, 563]. However, a proper testing of the MOND paradigm requires the development of MOND-specific codes for modeling stellar kinematics, especially if we aim to distinguish between different MOND theories.

**Table 7:** Future spectroscopic instruments to study spatially resolved stellar kinematics. The WST is a proposed facility that has not been funded yet.

| Instrument | Type | Field of View | $R_{\rm spec}$ | Tracer | Max $D$ | Coverage |
|---|---|---|---|---|---|---|
| **VLT** | | | | | | |
| BlueMUSE | IFU | $1.4' \times 1.4'$ | $\sim$4000 | Integrated light | 100 Mpc | 40 kpc |
| | | | | GCs | 50 Mpc | 20 kpc |
| | | | | PNe | 50 Mpc | 20 kpc |
| | | | | Individual stars | 2 Mpc | 0.8 kpc |
| MOONS | 1000 fibers | $24' \times 24'$ | $\sim$5000 | GCs | 20 Mpc | 140 kpc |
| | | | | PNe | 20 Mpc | 140 kpc |
| | | | | Individual stars | 1 Mpc | 7 kpc |
| **ELT** | | | | | | |
| HARMONI | IFU | $6'' \times 9''$ | $\sim$3500 | Integrated light | $z \simeq 2$ | 50$\times$77 kpc |
| MOSAIC | 8 IFUs | $2.5'' \times 2.5''$ | $\sim$5000 | Integrated light | $z \simeq 2$ | 21 kpc |
| | 200 fibers | $6' \times 6'$ | $\sim$5000 | GCs | 100 Mpc | 175 kpc |
| | | | | PNe | 100 Mpc | 175 kpc |
| | | | | Individual stars | 5 Mpc | 9 kpc |
| **WST** | | | | | | |
| WST-MOS | 30000 fibers | $2^\circ \times 2^\circ$ | $\sim$4000 | GCs | 100 Mpc | 3.4 Mpc |
| | | | | PNe | 100 Mpc | 3.4 Mpc |
| | | | | Individual stars | 2 Mpc | 70 kpc |
| WST-IFU | IFU | $3' \times 3'$ | $\sim$3500 | Galaxies | 100 Mpc | 86 kpc |

### 2.3.2 Integrated-light spectroscopy in passive galaxies

The optical and NIR spectra of galaxies, resulting from the integrated light of different stellar populations, contain various features that can be used to study stellar kinematics, especially absorption lines from stellar atmospheres (e.g., the Ca II H & K lines at $\sim 393 - 397$ nm, the Mg b triplet at $\sim 517$ nm, the Ca T triplet at $\sim 850 - 866$ nm). Historically, stellar kinematics has been studied using long-slit spectroscopy along the photometric major axis of galaxies, where most of the kinematic information is contained for oblate rotators. However, galaxies are not necessarily oblate rotators and may show mismatches between their kinematic and photometric axes. The situation has been largely improved with the advent of IFU spectroscopy, which provides full 2D maps of the line-of-sight velocity and velocity dispersion over a substantial fraction of the stellar body (depending on the instrument and on the galaxy distance). For example, with state-of-the art and future IFUs (such as MUSE, BlueMUSE, MOONS, HARMONI/ELT), high signal-to-noise ratios can be reached down to faint surface brightnesses ($\mu_{\rm lim} \simeq 27$ mag/arcsec$^2$) and limiting magnitudes for point sources ($V_{\rm lim} \simeq 24 - 27$ mag). Tab. 7 lists the characteristics of future and/or proposed IFUs and multi-object spectrographs (MOS). In the following, we describe how these techniques can be used to test MOND in very different types of passive galaxies, spanning about 10 orders of magnitude in stellar mass and 7 orders of magnitude in stellar surface density (see Fig. 21).

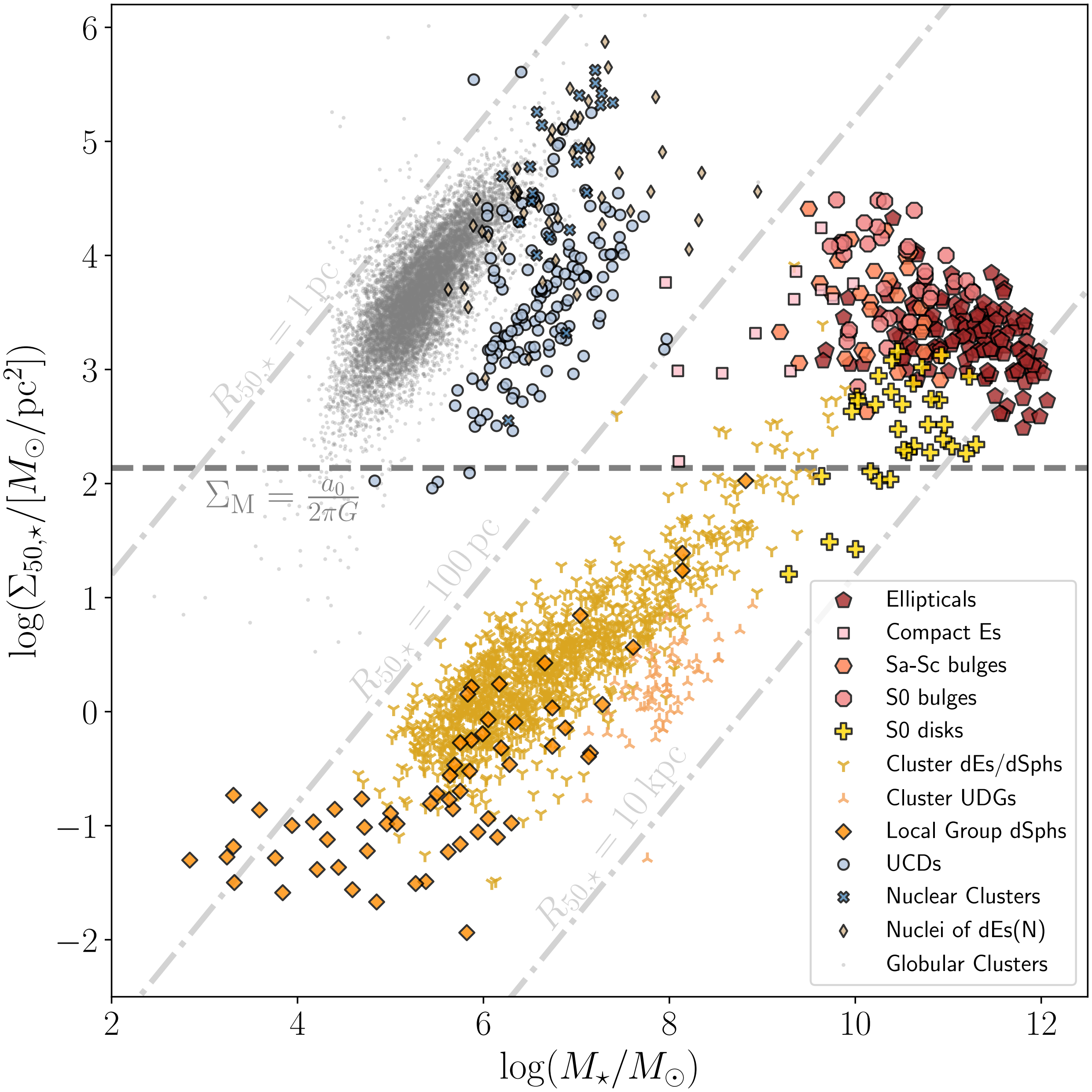

**Figure 21:** Structural properties of different families of passive stellar systems. The stellar mass (equivalent to the baryonic mass) is plotted against the mean stellar surface density $\Sigma_{50,\star}$ within the half-mass radius $R_{50,\star}$. The diagonal dash-dotted lines corresponds to different values of $R_{50,\star}$. The dashed line corresponds to the characteristic MOND surface density. In the absence of the EFE, objects above or below this line are expected to be in the Newtonian or Milgromian regime, respectively. The data are drawn from different compilations [569–571].

**Ellipticals & Lenticulars:** These bright passive galaxies, collectively referred to as ETGs, tend to have stellar masses of $\sim 10^{10}-10^{12}$ $\mathrm{M}_\odot$ and mean surface densities of $\sim 100-10,000$ $\mathrm{M}_\odot\,\mathrm{pc}^{-2}$ (see Fig. 21), implying high accelerations ($g_{\mathrm{N}} > a_0$) within their stellar body. According to MOND, ETGs must generally show no or little mass discrepancies in their inner parts, similar to HSB spiral galaxies (see Fig. 19). This prediction is largely confirmed by stellar kinematic data [e.g., 56]. Indeed, MOND-independent analyses in a $\Lambda$CDM context find that ETGs generally have negligible DM fractions within their half-light radius and can be fitted by baryon-only models [e.g., 572]. A sharp test in this context is provided by two extreme types of ETGs: (1) low-mass compact ellipticals, such as M32 in the Local Group, which may be the outcome of tidal stripping of more massive ETGs [573, 574], and (2) high-mass “relic” ellipticals, which may be the unaltered descendants of compact massive galaxies at high $z$ [575, 576]. In both cases, modeling of their stellar kinematics indicates negligible mass discrepancies out to large radii [577, 578], as expected in MOND. The lack of DM in the inner, high-acceleration regions of ETGs is an important test of MOND. Stronger tests can be obtained by studying their outermost, low-acceleration regions, which can be probed using deep IFU data from future instruments and/or kinematic tracers extending out to large radii, such X-ray-emitting gas [56, 476, 579], GCs, and PNe (see Sect. 2.3.4). Another interesting test is studying the stellar kinematics of ETGs across cosmic time, which has become possible with JWST up to $z \simeq 2-3$ [580, 581]. Assuming that $a_0$ does not strongly vary with cosmic time, massive ETGs are predicted to be baryon-dominated in their inner parts at every $z$, which is in agreement with some JWST results [580] but not with others [581]. Considering the pioneering nature of these JWST observations, additional studies are needed to clarify the situation.

**Dwarf ellipticals:** These dim passive galaxies are most common in galaxy clusters. They are morphologically similar to bright ellipticals (so their historical nomenclature) but display different structural properties, having surface brightness profiles that are generally close to an exponential profile (with Sérsic index $n_{\rm s} \lesssim 1$) [e.g., 582, 583]. Dwarf ellipticals are found over a broad range of stellar masses ($\sim 10^5 - 10^{10}$ $\mathrm{M}_\odot$) and mean surface densities ($\sim 0.1 - 100$ $\mathrm{M}_\odot\,\mathrm{pc}^{-2}$), overlapping with the population of dSphs in the Local Group (see Fig. 21). Indeed, dEs and dSphs are probably the same galaxy type [582]. It is likely that both dEs and dSphs are descendants of gas-rich dwarf galaxies that have been stripped of their gas by environmental effects [e.g., 571, 583, 584]. Some dEs have central stellar nuclei that reach very high surface densities of $\sim 10^4 - 10^6$ $\mathrm{M}_\odot$ $\mathrm{pc}^{-2}$, comparable to those of the most massive GCs (see Fig. 21). The study of the stellar kinematics of dEs lead to varied results about their mass discrepancies (or DM content) within the half-mass radius, ranging from no discrepancies [585], to small ones [586, 587] to large ones [588]. According to MOND, the internal dynamics of dEs must depend on both their internal acceleration (which can vary substantially depending on their mean surface density and on whether they are nucleated or not) and on the properties of the EFE in galaxy cluster (see Sect. 1.1.5). The varied results on the internal dynamics of dEs are in line with this expected complexity. In particular, assessing the strength of the EFE is generally difficult because one should know the 3D distance of the dEs with respect to the cluster center and have a precise model of the mass distribution of the galaxy cluster, including both the smooth cluster potential and individual massive galaxies. Future kinematic studies of large samples of dEs at different cluster radii may provide strong tests of the EFE in MOND. In particular, the ESO ELT will allow for the determination of TRGB distances of individual members of the Virgo and Fornax clusters, so we may perform more accurate tests of the EFE.

**Ultra-compact dwarfs:** Ultra-compact dwarfs (UCDs) are passive objects with stellar masses similar to dwarf galaxies ($M_* \simeq 10^5 - 10^8$ $\mathrm{M}_\odot$) but much higher mean surface densities of $10^3 - 10^5$ $\mathrm{M}_\odot$ $\mathrm{pc}^{-2}$, similar to those of GCs (see Fig. 21). UCDs are generally thought to be the remnant cores of nucleated dEs, after their outer stellar envelopes have been stripped by environmental processes [e.g., 589, 590]. Alternatively, UCDs have been proposed to form monolithically (like most GCs) or from the merger of less massive star clusters, which are copiously formed in starburst galaxies [591]. In any case, UCDs are high-acceleration systems ($g_{\rm N} \gg a_0$), so MOND predicts that they show no mass discrepancy. This is confirmed by studies of their stellar kinematics [592, 593]. Mass discrepancies in the central parts of some UCDs have been reported, but they are generally interpreted as evidence for massive BHs [594–596], or out-of-equilibrium dynamics [597, 598], or of a large population of stellar remnants resulting from a top-heavy IMF [599, 600].

**Ultra-diffuse galaxies:** These LSB dwarf galaxies were first discovered in the Virgo cluster in the 1980s [601]. Recently, they have been renamed UDGs [602] and became the focus of substantial interest because deep wide-field photometric surveys have detected large numbers of them, both in clusters, in groups, and in the field environment [e.g., 603, 604]. Several studies suggest that UDGs are not a peculiar type of galaxy, but an extension of dwarf galaxies to lower surface densities [e.g., 604–606]. For example, they are found to be either passive, gas-poor systems in galaxy clusters (similarly to dEs) or star-forming, gas-rich systems in the field (similarly to dIs). UDGs are interesting objects to test MOND because they probe very low accelerations, so they are predicted to show large mass discrepancies at all radii. This general prediction is confirmed by their stellar kinematics [607, 608], but the EFE due to the cluster environment complicates the overall interpretation [609]. Using stellar and GC kinematics, three UDGs have been claimed to show no mass discrepancies [289, 610, 611]. This contradicts the basic predictions of both $\Lambda$CDM and MOND, albeit the EFE may play an important role in MOND [163, 290]. In any case, the observational situation is very unclear due to the uncertain distances of these galaxies [454, 456] and the complications due to prolate stellar rotation [611, 612]. Some gas-rich UDGs have also been claimed to lack DM and deviate from the BTFR using HI observations [292], but most of them are face-on systems in which inclination uncertainties play a major role [247]. New studies of the internal kinematics of UDGs represent an exciting way to test MOND and the EFE.

### 2.3.3 Integrated-light spectroscopy in star-forming galaxies

As we discussed in Sect. 2.2, the internal dynamics of star-forming galaxies is best studied using gas rotation curves because the kinematic modeling is straightforward, contrary to the case of non-collisional tracers. However, stellar kinematics can provide important, independent tests of MOND based on (i) the properties of stellar bars, (ii) the vertical dynamics of stellar disks, and (iii) the special case of polar-ring galaxies.

**Stellar bars:** Interactions between the substructures of a disk galaxy can − in principle − demonstrate the presence or absence of DM particles through the dynamical friction test, independently of MOND. If stellar bars were moving inside a DM halo, the dynamical friction of the DM particles would slow down the bar. However, such deceleration has not been observed in nearby barred galaxies [613–615]. A bar slow-down has been claimed in the MW [616], but this apparent deceleration could be partly degenerate with the effect of spiral arms [617, 618]. In general, stellar bars are expected to rotate faster in MOND than in a DM context. Existing IFU surveys indicate that the majority of stellar bars do rotate fast [619–622]. Ongoing surveys are also studying the relations between the bar properties (pattern speed, strength, length) and the baryonic properties of galaxies (e.g., bulge-to-disk ratio, gas fraction, stellar populations) across cosmic time [622, 623], possibly up to $z \simeq 3 - 4$ with JWST [624, 625]. The existence of these relations are generally expected in MOND because the bar angular momentum can only be transferred to other baryonic components, given the absence of a DM halo. Future IFU surveys may clarify the connections between the bar properties and the overall baryonic properties of galaxies.

**Vertical dynamics:** The stellar vertical motions can be used to estimate the disk mass, so the stellar mass-to-light ratio, independently of stellar population synthesis models [626]. For a self-gravitating Newtonian disk, the stellar surface density $\Sigma_\star$ at a given radius $R$ is given by

$$\Sigma_\star = \frac{\sigma_{\rm z}^2}{\pi k G h_{\rm z}} \tag{53}$$

where $\sigma_{\rm z}$ is the velocity dispersion along the vertical direction $z$, $k$ is a dimensionless parameter that depends on the vertical density distribution, and $h_{\rm z}$ is the characteristic scale height of such a distribution [627]. For typical vertical density profiles, such as $\exp(-z/h_{\rm z})$ and $\mathrm{sech}^2(z/h_{\rm z})$, the value of $k$ ranges from 1.5 to 2 [628]. Unfortunately, $\sigma_{\rm z}$ and $h_{\rm z}$ cannot be precisely measured in the same galaxy: $\sigma_{\rm z}$ is best measured in face-on disks while $h_{\rm z}$ in edge-on ones.

The DiskMass survey [628] measured $\sigma_{\rm z}$ in a sample of face-on disks and statistically inferred $h_{\rm z}$ using an empirical relation between $h_{\rm z}$ and $h_{\rm R}$ from edge-on disks ($h_{\rm R}$ being the disk scale length). The DiskMass team concluded that the stellar disks of HSB galaxies are submaximal [326, 629], i.e., they provide a gravitational contribution smaller than 30% in the inner galaxy regions. This result is in contrast with MOND predictions because HSB galaxies are predicted to show small or null mass discrepancy in their inner high-acceleration regions ($g_{\rm N} \gtrsim a_0$). In other words, the mass-to-light ratios predicted by MOND are a factor of $\sim$2 higher than inferred by the DiskMass survey, corresponding to nearly maximal disks in HSB galaxies. Another way to look at the same observations is to use the mass-to-light ratios from MOND rotation-curve fits to predict the vertical velocity dispersion [327]. Intriguingly, the shapes of the observed and predicted $\sigma_{\rm z}$ profiles agree well, but the former are systematically smaller than the latter by about 25% on average [630].

The DiskMass data are puzzling in a DM context too because such submaximal disks are not self-gravitating anymore, so Eq. (53) does not apply and the vertical restoring force of the DM halo needs to be taken into account. This makes stellar disks even more submaximal [631], so much so that HSB spiral galaxies would become gas dominated and not be able to sustain spiral density waves [20]. A possible explanation to this conundrum is that the assumed scale-heights are not representative for the measured velocity dispersions [630, 632]. Indeed, $h_{\rm z}$ is measured from NIR images that probe old ($>$2 Gyr) stellar populations, while $\sigma_{\rm z}$ is measured from integrated optical spectra that mix the light of stars of different ages. In the MW, young stellar populations are observed to have smaller vertical velocity dispersions and scale heights than old stellar populations, so measuring $\sigma_{\rm z}$ from the combined starlight leads to an underestimate of $\Sigma_\star$ because $h_{\rm z}$ is representative only of the older, kinematically-hot stellar disk [633]. This interpretation is confirmed by observations of PNe in nearby spirals, as we discuss at the end of Sect. 2.3.4. High-resolution multi-wavelength spectro-photometric studies of large samples of edge-on galaxies are an important prospect to better constraint the $h_{\rm R} - h_{\rm z}$ relations of different stellar populations, so to better link $h_{\rm z}$ with the measured $\sigma_{\rm z}$ in face-on galaxies.

**Polar-ring galaxies:** These peculiar objects are characterized by an outer ring of gas and stars that rotates around the pole of the central galaxy [634]. Polar-ring galaxies are generally thought to form when a compact galaxy experience a gas-rich minor merger or a gas accretion event. The host galaxy has to be compact otherwise the material in the galaxy plane (such as an extended HI disk) would collide with the polar material, slowing it down via dynamical friction and causing the ring to quickly collapse. Indeed, polar rings are typically found around gas-poor lenticulars and (more rarely) ellipticals [492, 635]. A few exceptions exist, such as the polar ring around the spiral galaxies NGC 660 [636] and NGC 2748 [637]. In general, the kinematics of these objects can be studied combining the stellar kinematics of the host galaxy with the gas kinematics of the polar ring. In its usual MG formulations, MOND makes a clear prediction: the measured velocity in an extended polar ring seen edge-on should exceed that in the more compact host galaxy at the same radii. This occurs because, as seen from orbits within the ring, the host galaxy appears relatively compact and spheroidal, whereas, as seen from orbits within the host, the extended ring breaks the axisymmetry. An asymmetry between the two velocity curves is obviously expected in Newtonian gravity without DM but should be largely erased in the presence of a shared spherical DM halo. In MOND, the asymmetry remains and is even boosted. This prediction is consistent with the available observations, making it a success for MOND [492, 493]. More observations of polar-ring galaxies, as well as detailed mass modeling, are an important prospect to further test MOND.

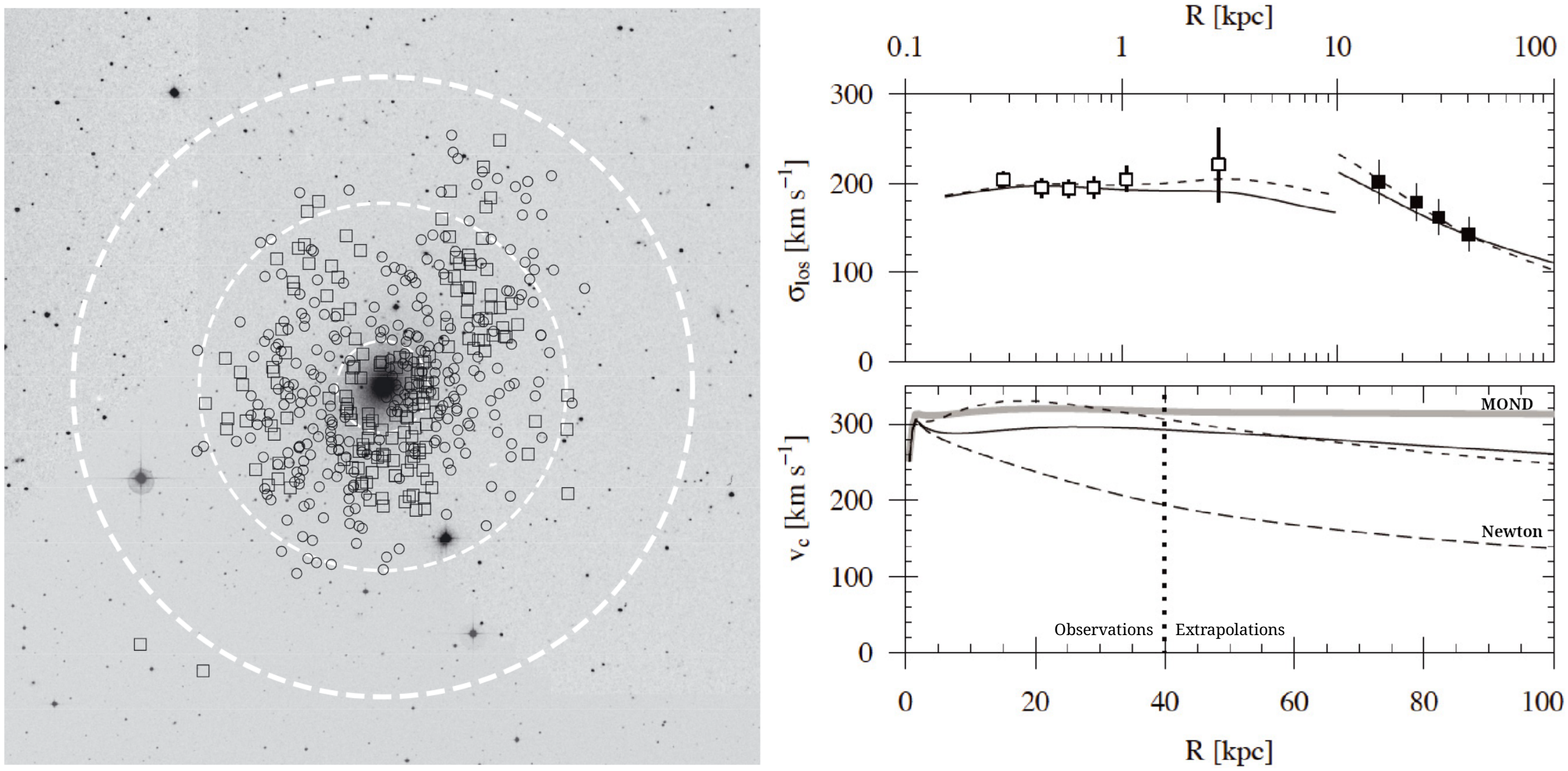

**Figure 22:** Dynamical analysis of the elliptical galaxy NGC 4636 using GCs [638]. Left panel: the GCs of NGC 4636 are shown with open circles and squares. White dashed lines correspond to radii of about 10, 40, and 70 kpc. Top-right panel: the velocity dispersion profile of NGC 4636 combining integrated-light stellar spectroscopy (open squares) and GCs (filled squares). The solid and dashed lines show the results of two different isotropic models with DM halos. Bottom-right panel: The circular velocity curves from the isotropic models (solid and short-dashed lines) are compared with the Newtonian prediction with no DM (long-dashed line) and the MOND prediction (gray thick line). The radial axis switches to a linear scale; the dotted vertical line at 40 kpc corresponds to the outermost GC measurement. The MOND prediction is in agreement with the available data; beyond 40 kpc different models make different predictions that could be tested by targeting GCs at larger distances. All panels reproduced from Ref. [638].

### 2.3.4 Globular clusters & planetary nebulae

The main limitation of stellar kinematics is that it cannot probe the gravitational potential of galaxies in their outer regions ($R \gtrsim 1 - 2R_{\text{eff}}$), where the surface brightnesses are too low for spectroscopic observations. At large radii, however, it is possible to obtain spectroscopic data for compact point-like tracers with high surface brightnesses, such as GCs and PNe, so to measure their line-of-sight velocities via absorption or emission lines, respectively.

**Globular Clusters:** GCs are star clusters of almost spherical appearance, exhibiting a wide range of stellar masses ($\sim 10^4 - 10^7$ $\mathrm{M}_\odot$), mean surface densities ($\sim 10^2 - 10^6$ $\mathrm{M}_\odot$ $\mathrm{pc}^{-2}$), and typical radii of $\sim 1 - 10$ pc (see Fig. 21). GCs are mostly made of old stars, so their line-of-sight velocities can be measured via absorption lines. The entirety of GCs within a galaxy is called a GC system. The distribution of GC masses within GC systems is scale-free and follows a power-law distribution with masses up to $10^7\,M_\odot$. The richness of a GC system depends on the environment: isolated galaxies have poor GC systems, while galaxies in clusters, particularly the Brightest Cluster Galaxy (BCG) at the center, host very rich GC systems with up to many thousands of GCs. The characteristic radius of a GC system is about four times larger than the effective radius of the host galaxy with a mild dependence on galaxy mass [639], so GC systems offer a truly extended kinematic tracer (see Fig. 22).

The gravitational potential of a galaxy may be constrained by simultaneously using spectroscopy of the galaxy itself at small galactocentric radii and of GCs at large galactocentric radii. The reliability of the analysis depends most prominently on the number of probes available, which in turn depends on the richness of the GC system, the distance of the host galaxy, and the instrumental capabilities. A convincing example is NGC 4636, a bright elliptical galaxy in the outskirts of the Virgo cluster with about 450 GC radial velocities [276], whose kinematics is fully consistent with the MOND expectation (see Fig. 22). Several additional ETGs have been studied using GC kinematics and have generally been found to be consistent with MOND [562, 563, 640–646]. Spectroscopic studies of GC systems are currently restricted to galaxies at distances smaller than 40 Mpc, which corresponds to the limiting magnitude to reach the turnover magnitude of the GC luminosity function with S/N=5. Future spectroscopic instruments on the ELT and possibly the Wide-field Spectroscopic Telescope (WST) can probe distance beyond 100 Mpc (see Tab. 7), increasing the number of galaxies for which the GC kinematics can be used to test MOND.

Isolated ellipticals may be powerful discriminators between DM and MOND because the GC system probes only the gravitational potential of the host galaxy, not that of the cluster or group in which the elliptical resides. However, they have less GCs. An example of an isolated elliptical galaxy is NGC 5812, where radial velocities of about 30 GCs could be measured [647]. Considering that thirty tracers is the lower limit for sensible dynamical work, the GC kinematics of NGC 5812 is found to be consistent with MOND expectations. Large number of isolated ellipticals may be discovered by ongoing and up-coming wide-field surveys, such as Euclid, RST, and LSST. These photometric surveys will lead to the characterization of the GC populations of thousands of ETGs (from dwarf galaxies to giant ellipticals) in multiple colors (from optical to NIR) in large cosmic volumes, offering the opportunity for various spectroscopic follow-up studies.

In most GC systems, the metallicities and colors of GCs form a bimodal distribution, which leads to the distinction between red, metal-rich GCs and blue, metal-poor GCs. The two types also differ by other properties, including spatial distribution and kinematics. When red and blue GCs are modeled as two tracer populations, it helps us to obtain better constraints on the gravitational field of the host than if they were treated as a single population [e.g., 276].

Another interesting aspect is represented by the radial volume density profiles of GC systems, which can be described by a broken power-law profile [563]. In giant ETGs, the break radius of GC systems approximately coincides with the MOND radius of the galaxy [648], which is where the gravitational field equals $a_0$. The GC systems of ETGs of all masses follow this relation, even when separating the GCs into red and blue subpopulations [649]. A number of potential explanations of the coincidence of the break radius and the MOND transitional radius have been explored, but none of them was successful [649]. A better understanding of the formation of GC systems in the MOND context may shed new light on this striking concurrence.

**Planetary Nebulae:** PNe are expanding shells of ionized gas expelled by intermediate-mass stars towards the end of their lives. They emit bright emission lines, so they can be observed up to large radii ($\sim 100 - 200$ kpc) and therefore low accelerations [e.g., 650–653]. Given that intermediate-mass stars (with $M_\star \simeq 1 - 8$ $\mathrm{M}_\odot$) have very different lifetimes, PNe can trace the kinematics of stellar populations with different ages and metallicities.

PNe played an important role in the debate between maximal or submaximal disks in spiral galaxies, which we discussed in Sect. 2.3.3. In particular, observations of PNe in two face-on spirals allowed for the derivation of separate $\sigma_{\mathrm{z}}$ for young and old stellar populations [654, 655], revealing that HSB galaxies are baryon dominated in the inner regions (nearly maximal disks), in agreement with MOND predictions [656]. Observations of PNe in a larger sample of face-on galaxies would be useful to confirm this conclusion.

Large samples of PNe around ETGs enrich the kinematical probes around these galaxies [657]. The spatial distribution of PNe can probe both the inner metal-rich stellar component of ETGs and their outer metal-poor stellar halo, so PNe can constrain the velocity dispersion profiles and angular momentum of different components [658, 659]. However, evidence of triaxial structures, such as kinematic twists and misalignments, may complicate the kinematic analysis in the outer parts [658]. In addition, PNe contribute to the intracluster light in galaxy clusters, offering an extended kinematic tracer near the transition between the BCG potential and the cluster potential [650–653]. To date, there are only a few analyses of PNe kinematics in MOND [144, 656], so they represent an important future prospect. In particular, the joint analysis of different dynamical traces in ETGs, such as X-ray emitting gas and gravitational lensing, may allow constraining the degree of orbital anisotropy in the GC and PNe systems.

### 2.3.5 Individual-star spectroscopy

For galaxies in the Local Group, it is possible to obtain high-sensitivity and high-resolution spectra of individual stars, so measure their individual line-of-sight velocities. This has net advantages over integrated-light spectroscopy: (i) we can push studies of stellar kinematics down to very low masses and surface brightnesses because the observational limits are set by the magnitudes of individual stars, not by the galaxy surface brightness, (ii) we can measure low velocity dispersions more precisely due to the absence of the instrumental point-spread function affecting the integrated starlight spectra, (iii) when enough stars are observed, we can measure high-order statistical moments of the velocity distribution, which are useful for Schwarzschild modeling (see Sect. 2.3.1). The main disadvantage is that individual-star spectroscopy can currently be obtained only in the Local Group ($D \lesssim 1$ Mpc) and under low crowding conditions (low stellar densities). Historically, individual-star spectroscopy has been obtained for passive dwarfs (dSphs/dEs) orbiting around the MW and our neighbor M31; similar observations are becoming common also for star-forming dwarfs that are generally found in the outskirts of the Local Group [660]. Importantly, the lowest-mass galaxies known to date, the so-called ultrafaint dwarfs (UFDs) with $M_\star \simeq 10^3 - 10^5$ $\mathrm{M}_\odot$, are found only in the Local Group and can only be studied via individual-star spectroscopy.

**State-of-the-art in the Local Group:** Dwarf galaxies in the Local Group probe very low internal accelerations, so they provide robust tests of MOND and its EFE. MOND has successfully explained the velocity dispersions of many MW and M31 dwarf satellites with minimal parameters [280, 281, 661]. Several predictions were made a priori, where $\Lambda$CDM either failed or had no clear prediction [160]. However, the more recently discovered UFDs systematically deviate from the expectations of MOND, having inflated velocity dispersions beyond what can be explained by isolated MOND or a static EFE [56, 174, 285].

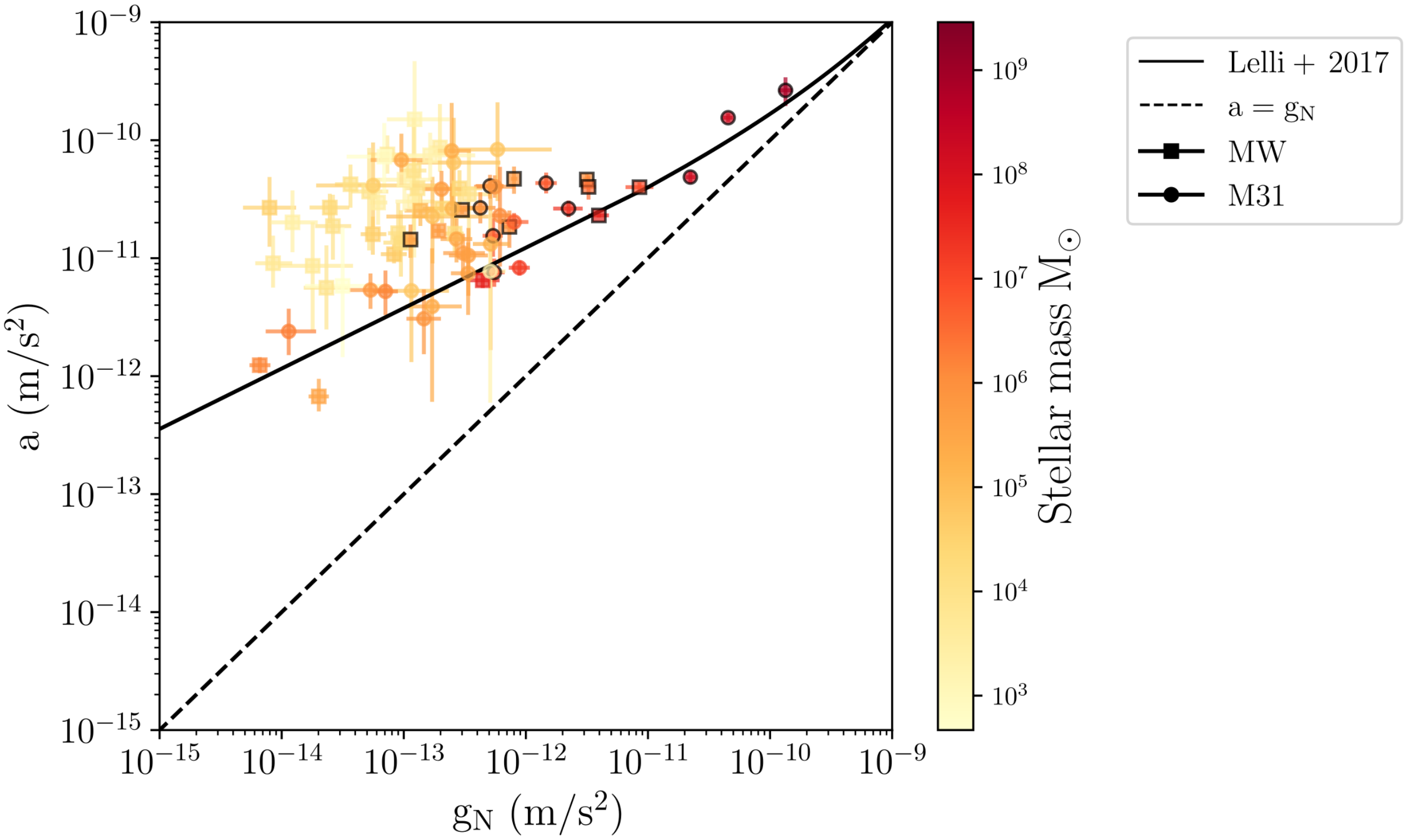

**Figure 23:** The RAR of dSph satellites of the MW (squares) and M31 (circles), using galaxy parameters from the Local Volume database [662]. Error bars show formal uncertainties in the velocity dispersion, distance, half-light radius, and stellar mass. All quantities are evaluated at the half-light radius, where the effects of orbital anisotropy are minimized and the velocity dispersion is a good proxy of the internal acceleration [56, 663, 664]. Black outlines indicate “classical” systems.

The first systematic study of dSphs on the RAR by Ref. [56] showed that the “classical” bright dwarf satellites of the MW and M31 are overall consistent with the MOND prediction within the uncertainties, whereas the UFDs tend to lie systematically above the MOND prediction, to display substantial scatter, and to trace a possible flattening of the RAR at low accelerations. Figure 23 shows the RAR of dSphs in the Local Group with updated data and newly discovered systems (see also [285, 665]). The observed gravitational acceleration $a$ is computed using the simple mass estimator $M(<R_{\rm h}) = 4R_{\rm h}\langle\sigma^2_{\rm los}\rangle/G$ where $R_{\rm h}$ is the 2D projected half-light radius [664]. The Newtonian gravitational acceleration $g_{\rm N}$ is derived from parameters of the stellar distribution, assuming a mass-to-light ratio of 2 $M_\odot/L_\odot$ in the $V$-band. Half-light radii, stellar masses, and velocity dispersions are taken from the Local Volume Database [662][12]. The overall picture described in

[12] https://github.com/apace7/local_volume_database

Ref. [56] is confirmed. Interestingly, the color coding shows that the most deviant galaxies are the least massive ones, for which the measurements are necessarily the most uncertain and tidal perturbations may be most important. However, there are some galaxies (Antlia B, Eridanus II, and Leo T) that are far enough from both the MW and Andromeda to not having been plausibly affected by tides [285], yet they deviate from the RAR in a similar way to the more nearby UFDs. Importantly, UFDs deviate from the RAR in the opposite direction with respect to naive EFE expectation (cf. with Sect. 1.1.5). A thorough understanding of systematic errors affecting the location of dSphs on the RAR is still lacking. Two major observational effects are (i) undetected binary stars, and (ii) disequilibrium dynamics caused by the combined effect of tidal forces and a non-adiabatic EFE [56, 174, 283]. In the following, we discuss prospects in these regards.

**Binary stars:** Undetected binary stars may alter the measured velocity dispersion by several kilometers per second, comparable to some of the observed velocity dispersions themselves [666]. Recent MOND-independent studies find that corrections to $\sigma_\star$ for undetected binaries become very important for $M\star \lesssim 10^5$ $\mathrm{M}_\odot$ [667], which is almost exactly when dSphs start to deviate from the RAR (see Fig. 23). Assuming that the binary population of dSphs has similar properties to the binary population in the solar neighborhood (binary fraction, period distribution, and so on), Ref. [667] find that the observed velocity dispersions of UFDs can be systematically overestimated up to a factor of $\sim 1.7$, which is comparable to what is needed – on average – to move UFDs back on the RAR [440]. To improve the situation, we need multi-epoch spectroscopy to identify binaries and correct for their effect on the velocity dispersions [668], as well as larger samples within each galaxy to mitigate the effect of undetected binaries through statistics. For example, 4MOST will obtain 100,000 stellar spectra in dSphs and constrain their binary fraction and period distribution [669]. However, even with these new observations, long-period binaries will not be detected, so it will remain difficult to determine the exact binary fraction in UFDs. In addition, increasing the statistics is not readily possible in UFDs because these extremely low-mass galaxies simply do not have enough red supergiants to be targeted with high-resolution spectroscopy. In the near future, the ELT will be able to measure line-of-sight velocities down to main-sequence stars thanks to its unprecedented resolution and collecting area, so providing proper statistics even in UFDs.

**Disequilibrium dynamics:** Disequilibrium dynamics may affect both the velocity dispersion and the half-light radii, so both $a$ and $g_{\mathrm{N}}$ in the RAR plane. In MOND, disequilibrium dynamics is expected from the combined effects of tidal forces and the EFE. As in usual ND, tidal forces are important when the variation in the external field across the subsystem is larger than the internal field of the subsystem. Specific to MOND, instead, the EFE may drive disequilibrium dynamics when acting in a non-adiabatic fashion, i.e., when the variation in the external field occurs on timescales shorter than the internal dynamical timescales of the subsystem [159, 670]. Due to the orbital motion of the satellite galaxy around its host galaxy, the external field must vary in both strength and direction with the orbital phase. The variation may be particularly strong at pericenter, so that the internal dynamics of the satellite may not have enough time to adjust to the varying EFE. In particular, Ref.[157] provides a criterion for when both nonadiabaticity and tidal forces become important:

$$\gamma = \left(\frac{D}{r}\right)^{3/2} \left(\frac{m}{M}\right)^{1/2} \tag{54}$$

where $m$ is the mass of the satellite, $M$ is the mass of the host, $r$ is the size of the satellite, and $D$ is its distance from the host. This essentially counts the number of internal orbits a star makes within a dwarf for every orbit the dwarf makes around its host. An approximate rule of thumb is that the adiabatic condition may hold when there are enough internal orbits to adjust to the changing external field; in practice $\gamma > 2\pi$ appears to work [174]. This rule is not exact as it depends on the eccentricity of the orbit ($D$ varies). It certainly does not hold when $\gamma \lesssim 1$, in which case an object is not a satellite so much as it is a collection of individual stars on similar orbits. All the UFDs of the MW have small $\gamma$, so one expects stellar streams to be associated with disrupting dwarfs [151, 174, 320, 671, 672]. In intermediate cases, the size and velocity dispersion of a dwarf may vary with the phase of the orbit as its distance from the host varies [157]. An observation made today is merely one snapshot of this process.

These considerations make dSph satellites more susceptible to disequilibrium dynamics in MOND than in DM theories. The basic expectation is that dSphs deviating from the RAR should show signs of tidal disruption, so a major prospect is to check individual systems for such signs. Ideally, we should obtain deep, wide-field images of UFDs, especially in the outskirts of each system, because the detection of tidal streams would confirm the suspicion that the velocity dispersions of these galaxies are inflated by nonequilibrium dynamics. Additionally, detection of a velocity gradient with large spectroscopic samples would be another indicator of tidal disruption. These observations would be strong tests of MOND because (i) they could confirm or not the deviation of dSphs from the MOND predictions, and (ii) the probability of tidal stripping for a system with a given orbit and baryonic distribution is different from $\Lambda$CDM. Interestingly, observational signatures of tidal disruption have already been reported in several dSphs, such as Carina [673], Ursa Major I [674], Ursa Major II [675], Tucana III [676], Hercules [677], and Bootes I [678, 679].

Considering (i) the MOND sensitivity to the unique baryonic distribution of each galaxy, (ii) the greater tidal susceptibility depending on the satellite's orbit, and (iii) the non-trivial effects of a time-varying EFE, numerical simulations on a system-by-system basis are necessary (see Sect. 6). To properly constrain MOND simulations of satellite galaxies, it is important to know their orbit around the host, which is possible by measuring their proper motions, as we discuss in the next paragraph. A special case in this context is the Crater II dwarf galaxy, which is one of the most extended ($R_{\rm h} \simeq 1.1$ kpc) and lowest surface brightness ($\sim 30.6$ V mag arcsec$^{-2}$) satellites of the MW [680]. The remarkably low velocity dispersion of Crater II ($\sigma_{\rm V} \simeq 2.7 \pm 0.3$ km s$^{-1}$) was predicted a-priori by MOND considering the EFE [294] and subsequently confirmed by individual-star spectroscopy [681]. However, it is unclear whether such a galaxy could survive and be in dynamical equilibrium in MOND, so tailored numerical simulations considering its specific orbit are necessary. For comparison, the $\Lambda$CDM paradigm faces even more serious problems in explaining the properties of Crater II, given that its low velocity dispersion can be reproduced only with tidal stripping from the MW but its large extent is inconsistent with this hypothesis [682].

**Proper motions:** Bulk proper motions are needed to constrain the orbits of the satellite galaxies, thus to evaluate their infall histories, possible past encounters with their host, and the potential for having been affected by tidal effects. To date, we have proper motions for about 50 MW satellites [683, 684] and several M31 satellites [685–687]. However, no systematic studies of their implied orbits within the MOND paradigm have been carried out yet, and the results of $\Lambda$CDM investigations are confusing. For example, Draco and Carina have nearly identical baryonic mass distributions and orbits, but they have significantly different dynamical mass profiles, challenging the idea that their deviations from the RAR are due to disequilibrium dynamics [285, 688]. However, Carina is known to have a very peculiar star-formation history with three distinct bursts separated by no star-formation activity [689], so something unusual has surely happened in the past history of this galaxy, which must have been transitioning multiple times from gas-rich to gas-poor. Moreover, the orbital reconstructions in MOND may be different from those considering ND with DM halos, so the computations need to be carried out again in a MOND context.

In addition, internal proper motions in conjunction with line-of-sight velocities allow us to measure 3D velocities in the galaxy rest-frame, so to construct very accurate dynamical models (e.g., with strong constraints on orbital anisotropy and on possible rotation). Another important test with 3D velocities is to search for possible outward motions because galaxies that have been tidally disturbed in MOND are expected to puff up [157]. Similarly, if gas-poor dSphs are the descendants of gas-rich dwarfs that have lost their gas by ram-pressure stripping [690], the gas-rich progenitors must have suddenly lost a major source of their gravitational potential in a MOND context, resulting in an expected expansion of the stellar component. Thus, we may observe outward stellar motions if the gas stripping event is relatively recent [691]. To date, proper motions for individual stars have been measured in two dSphs of the MW: Draco and Sculptor [692, 693]. However, these proper motions are based on HST data and thus limited to very small parts of the galaxies. Future prospects to improve the proper-motion accuracies and push to more distant targets include combinations of HST, JWST, Roman and Euclid data across different epochs, as well as exploiting the up-coming ELT and LSST. The latter one may push the measurement of proper motions to fainter stars, although with larger errors than Gaia. The proposed Theia mission, if approved, could increase the precision of proper motions for targeted observations of MW satellites, aiming for sub-micro-arcsecond values [694]. Another proposed mission that may substantially improve the situation is GaiaNIR [695], a concept expanding Gaia to NIR wavelengths, which is expected to improve proper motions for stars previously observed by Gaia by a factor of 10 to 20.

**Prospects beyond the Local Group:** Currently, individual-star spectroscopy is limited to galaxies in the Local Group due to the available instrumentation, making observations outside of the Local Group virtually impossible with reasonable observing times. For example, the VLT instruments are not working at the diffraction limit, so their angular resolution is still mainly driven by atmospheric turbulence. However, ongoing and upcoming photometric surveys (e.g., Euclid, LSST, MATLAS) will provide $\sim$2 million candidate dwarf galaxies outside the Local Group, so instruments capable of spectroscopic follow-up will be crucial for any understanding of the dynamics of these systems.

A major facility in construction is the ESO ELT. Thanks to its powerful adaptive optics systems, the ELT will provide space-based image quality with a much larger aperture than any space telescope currently has. With the HARMONI instrument at the ELT, we will be able to resolve stars up to the distance of Virgo, increasing the frontier of resolved spectroscopy by an order of magnitude and enabling access to thousands of galaxies, instead of a handful.

A proposed facility is the WST, which is a wide-field, high-multiplex MOS with $10^3-10^4$ fibers. The WST could be able to measure redshifts and velocity dispersions of dwarf galaxies beyond the Local Group with short-enough exposure times to enable us to catch up with the large numbers of photometric candidates from wide-field photometric surveys. With individual-star spectroscopy outside of the Local Group, we could measure velocity dispersions to study dynamical scaling relations, such as the RAR, and compare them with Local-Group dwarfs. Studying the adherence to scaling relations of *isolated* dSphs outside the Local Group is a robust test of MOND. Given the potentially problematic cases within the Local Group, studying scaling relations in other satellite systems will help us to determine whether MOND can indeed address these issues. It will also be important to see whether deviations from dSph scaling relations depend on the environment of the host, for example, whether the host galaxy living in a pair is a potential factor.

These spectroscopic observations will be possible in the near future by following-up numerous photometric surveys, so predictions of the dynamics of dwarf galaxies outside the Local Group can already be made a priori, making them a strong test for MOND. Such predictions, including the EFE, have been made for a set of UDGs in the Local Volume [163]. However, this effort needs to be expanded for the thousands of dwarf galaxies [696] soon being available for targeted follow-up observations. However, making these predictions require accurate distances for the target galaxy as well as distances for potential companion galaxy producing an EFE.

## 2.4 Gravitational lensing

**Contributors:** Christopher Harvey-Hawes, Michal Bílek, Tobias Mistele, Yong Tian

Massive objects such as galaxies and galaxy clusters deflect light from background sources due to their gravity. This gravitational lensing effect can be used to study the gravitational potential and, therefore, MOND.

An important technical consideration is that light propagates with a relativistic speed, namely the speed of light, while the core tenets of MOND make predictions only about non-relativistic phenomena. In addition, interpreting lensing observations requires a theory of cosmology since lenses and sources are typically located at cosmological distances. Here, the core tenets of MOND also make no prediction. Thus, only specific relativistic theories of MOND make falsifiable predictions about lensing, not MOND as a whole paradigm. That is, strictly speaking, only individual relativistic theories of MOND can be confirmed or excluded by lensing observations.

In practice, however, this is only a relatively minor concern. Many of the most attractive theoretical models of MOND have the property that lensing observations can be interpreted as in GR, just with an additional phantom dark matter (PDM) mass component which can be predicted from the non-relativistic limit (see Sect. 1.2), i.e. in the same way as, for example, rotation curves. In more technical terms, these are models where 1) the effects of (modified) gravity on matter can be written in the form of an effective metric to which matter is minimally coupled and 2) the effective metric has the same general form as in GR, i.e. the metric has the form of a Friedmann-Lemaître-Robertson-Walker (FLRW) background with gravitational potentials on top (that is Eq. (3.38) in Ref. [697]). Importantly, the gravitational potentials are allowed to deviate from GR. As an example, this argument is made in a more explicit way for a specific theory (AeST) in sec. 4 of Ref. [698] (see also sec. 2.2.2 of [699] for a similar argument in the context of non-relativistic MOND). In general, it follows by retracing the derivation in sec. 3.2 of Ref. [697]. In the rest of this subsection, we assume this type of relativistic completion that allows using the standard gravitational lensing formalism of GR. This subsection is concerned with galaxy lenses; gravitational lensing is also an important observational technique for galaxy clusters, which are discussed separately in Sect. 3.2.

### 2.4.1 Strong lensing

Strong gravitational lensing (SGL) refers to the deflection of light by a gravitational field that produces multiple images, arcs, or rings. This happens when light passes sufficiently close to a massive object, where its gravity is sufficiently strong. SGL is conventionally considered only as a secondary probe of MOND because the Einstein radius, which determines the scale where SGL effects occur, is generally smaller than the MOND radius (see Sect. 1.1.2), which determines the scale beyond which MOND effects occur [177]. For a given baryonic mass $M$, the MOND radius $r_M$ is given by

$$r_{\mathrm{M}} = \left(\frac{GM}{a_0}\right)^{1/2}, \tag{55}$$

and the Einstein radius $R_E$ of an enclosed spherically symmetric system is given by

$$R_{\mathrm{E}} = \left(\frac{4GM_{\mathrm{tot}}}{c^2}\frac{D_{LS}D_L}{D_S}\right)^{1/2}, \tag{56}$$

where $M_{\mathrm{tot}}$ is the total gravitational mass according to GR including (phantom) dark matter, $D_{\mathrm{L}}$ the angular diameter distance of the lens, $D_{\mathrm{S}}$ the angular diameter distance of the source, and $D_{\mathrm{LS}}$ the angular diameter distance between the lens and the source. Thus, the ratio $R_E/r_M$ is given by $2(M_{\text{tot}}/M)^{1/2}(D_{LS}D_L/D_S\ell_M)^{1/2}$ with the MOND length $\ell_M = c^2/a_0$. It is straightforward to see that this is typically smaller than unity from the fact that $\ell_M$ is numerically comparable to the Hubble distance $c/H_0$. Thus, the effects of MOND are suppressed in the spatial regions probed by SGL.

However, the Einstein radius $R_E$ is a 2D projected radius whereas the MOND radius $r_M$ is a 3D radius, and lensing is sensitive to all the PDM projected along the line of sight [41]. Due to this projection effect, SGL does pick up signals from the deep-MOND regime, even if $R_E$ is smaller than $r_M$. For example, PDM has been shown to contribute $\approx 15\%$ of the total projected matter contained within the Einstein radius even for perfectly spherical lens models [277]. This same projection effect also means that the EFE may play a role for SGL, even though its effects are similarly restricted to relatively large 3D radii.

In addition, the extent to which SGL probes the DML depends on the geometry of the lens; heavy deviations from spherical symmetry can introduce further MONDian contributions to the generated deflection angle. In particular, the contribution of a PDM disk present in disk galaxies leads to a large boost to the associated deflection angle and corresponding caustic areas compared to disk galaxies modeled with ND and an equivalent DM halo (see Fig. 24 and refs. [700, 701]). Therefore, SGL can provide a powerful tool for investigating the full range of accelerations relevant to MOND, depending on the geometry of the system under observation. Below we list some of the tests expected to be feasible with upcoming large survey data paired with high-resolution imagery.

**Individual systems image fitting:** MOND is already capable of successfully modeling SGL phenomena in individual elliptical galaxy systems, with the Sloan Lens Advanced Camera Survey sample exhibiting only small mass discrepancies — corresponding to little inferred DM in a Newtonian framework — as expected for such high-acceleration objects [271, 277]. However, with higher resolution imagery and a broader variety of lenses expected from next-generation surveys, further tests of MOND will be available in the near future:

*Disk galaxies and elliptical lenses*— A key next step is to extend individual SGL system fits to both elliptical and disk galaxies, comparing observed image positions, magnifications, and shear patterns with model predictions. Disk galaxies are of particular interest due to their large deviation from spherical symmetry and the contribution of a PDM disk. Such analyses can directly test whether MOND can accurately reproduce the structure of multiple-image configurations without invoking DM halos. We note that strong-lensing constraints are subject to well-known degeneracies, with model-independent information largely confined to the mass enclosed by the Einstein radius and to local properties at the image positions; inference about the wider mass distribution therefore retains a dependence on the assumed parametrization, in both DM and MOND analyses [702–704].

*Exotic lenses*—Extending MOND modeling to more complex systems, such as double lens plane or multi-plane lensing (e.g. [705]), offers a powerful means of probing MOND across diverse mass distributions and geometries.

*Strong lensing coupled with kinematical data*—Combining SGL analyses with independent kinematical data, such as rotation curves for disk galaxies or stellar velocity dispersions for elliptical galaxies, will enable joint constraints on the IF, the acceleration scale $a_0$, and the effective PDM halo shape implied by MOND, as well as the stellar mass-to-light ratio of the deflecting galaxies. This multi-probe approach can be directly compared against DM alternatives to assess which framework better explains the combined photometric, dynamical, and lensing data.

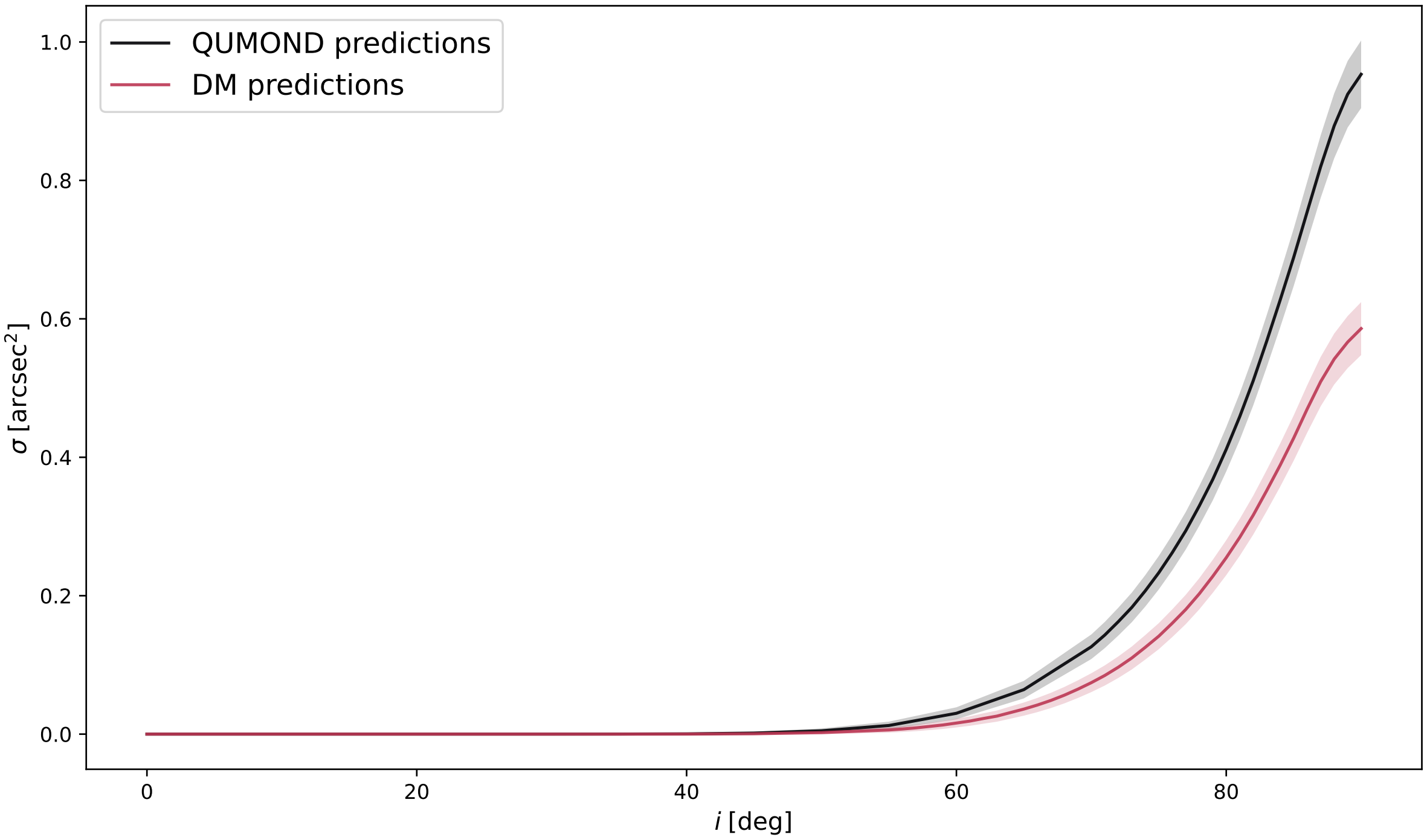

**Figure 24:** Dependence of the SGL cross-section on the galaxy inclination angle in QUMOND and DM scenarios, for a MW-like galaxy consisting of an exponential disk with an exponential vertical profile and a Plummer bulge. The DM halo is a non-singular isothermal sphere fitted to reproduce the same rotation curve as QUMOND predicts for the same baryon distribution; see Ref. [700] for the full model and parameter values. The lens and source are at redshifts $z_{\rm L} = 0.5$ and $z_{\rm S} = 2.0$. Shaded areas represent one standard deviation uncertainties around the obtained SGL cross-section curves. Reproduced from Ref. [700].

**Statistical studies of lensing images:** Given that the predictions of MOND and those of Newton plus DM are similar in many galaxy-scale lensing systems, statistical studies may present the clearest means of distinguishing between the two frameworks. LSST and *Euclid*, amongst other surveys, will provide vast amounts of data that can enable population-level analyses. A selection of future research avenues are described in the following:

*Image configurations with disk lenses* — Since the distribution of PDM in MOND for disk galaxies differs markedly from the DM halos of $\Lambda$CDM, the corresponding image configurations in SGL are expected to differ as well. Large statistical samples of disk lenses could thus reveal systematic offsets in image positions that help discriminate between MOND and DM scenarios.

*Number count predictions in upcoming surveys* — As SGL depends on the projected mass along the line of sight, the inclination of a disk galaxy lens strongly influences its lensing properties. For a disk galaxy in MOND, the PDM density is concentrated within the disk, producing a larger deflection angle than an equivalent spherical DM halo in $\Lambda$CDM [700]. Consequently, MOND predicts a boosted deflection angle and larger caustic areas (see Fig. 24), and therefore (i) a higher fraction of high-inclination disk galaxy lenses and (ii) an overall increase in the number of detectable disk lenses. Future work may focus on obtaining precise numerical estimates of number count predictions for both MOND and DM models in upcoming *Euclid* and LSST surveys.

*Multi-scale strong and weak lensing combination* — Joint analyses combining weak and strong lensing across both disk and elliptical galaxies offer an opportunity to constrain the shape of the effective halo potential, the form of the IF, and the role of the EFE. Systems embedded in group or cluster environments are especially valuable for testing MONDs predictions in non-isolated regimes against DM alternatives. In particular, within the $\Lambda$CDM framework, there is an excess of galaxy-galaxy lensing systems in observed galaxy clusters that is unexplained by hydrodynamical cosmological simulations [706]. We already expect a boosted lensing effect in many galaxy-scale lensing systems in MOND compared to DM-based alternatives [700] and therefore, an investigation into whether MOND can explain this tension is highly relevant.

*Constraining MOND universality*—A statistical fit of the MOND acceleration scale $a_0$ and IF parameters across a catalog of galaxy lenses would provide a population-level test of the universality of MOND. Furthermore, these statistical analyses can be extended to probe possible redshift evolution in $a_0$, in conjunction with other weak lensing studies. Finally, these tests can be used to compare different formulations of MOND and their respective IFs (which differ for flattened mass distributions [707]) and to establish a preferred form by fitting each formulation to the same catalogue of lensing observations and comparing the resulting Bayesian evidences.

**Time-delay cosmography:** Strongly lensed transient sources provide a unique avenue for determining cosmological distances, the Hubble-Lemaître constant ($H_0$), and the MOND acceleration scale $a_0$, as well as for probing lens properties through the measured time delays between multiple images. In the $\Lambda$CDM framework, strong-lensing analyses are affected by degeneracies associated with the unknown DM distribution in the lens. In MOND, where the gravitational potential is determined primarily by the observed baryonic mass distribution, these degeneracies are substantially reduced. The remaining uncertainties arise mainly from projection effects and from matter distributed along the line of sight. Consequently, MOND-based time-delay cosmography can, in principle, constrain two of the following three quantities simultaneously: the baryonic mass of the lens, the Hubble-Lemaître constant, and the MOND acceleration scale. For example, three quasar time-delay measurements have already been employed to jointly constrain $H_0$ and the baryonic mass under the assumption of a fixed MOND acceleration scale [708]. In that analysis, the lensing potential was modeled using a relativistic extension of MOND, where the lensing equation depends on the local acceleration relative to $a_0$. This connects the inferred time-delay distances directly to MOND parameters rather than to those of the standard $\Lambda$CDM cosmology, thereby providing a MOND-specific route to infer both $H_0$ and $a_0$. Moreover, gravitational time-delay measurements near low-acceleration saddle points in the Solar System offer a unique opportunity to probe relativistic MOND in a regime that has not yet been experimentally explored. Such measurements could directly constrain the MOND acceleration scale and the functional form of the IF. Potential tests of MOND based on time-delay are outlined below.

In the MOND framework, the gravitational deflection angle and corresponding potential depend nonlinearly on the local acceleration through the IF $\mu(a/a_0)$. Since the observed time delay between multiple lensed images is proportional to the gravitational potential difference, variations in $\mu$ or $a_0$ modify the expected delay for a given baryonic mass distribution. Hence, by jointly fitting the image configurations and measured time delays, one can directly test the consistency of MONDian deflection laws and the associated IF.

*Time-delay cosmological analyses*—Time-delay cosmography has been historically limited by the quantity and quality of available observations. However, forthcoming wide-field surveys and next-generation space telescopes will enable the precise determination of time delays between images of bright high-$z$ objects, alongside detailed modeling of their lens mass distributions. With improved constraints on the baryonic mass distributions that define these models, tighter bounds can be placed on the MOND formulation, its IF, and the characteristic acceleration scale $a_0$, by fitting the observed image configurations and corresponding time delays.

*Solar system tests*—Shapiro time delay stands as the fourth classical confirmation of GR, but it has not yet been examined in the low-acceleration regime of the Solar System within the framework of MOND. Although most Solar System dynamics occur well above the MOND acceleration threshold ($a \gg a_0$), localized low-acceleration regions do exist, such as the gravitational saddle points between the Sun and planets. A dedicated Shapiro time-delay or signal-propagation experiment in these regions could thus constrain the MOND IF and provide a clean null test for relativistic MOND extensions.

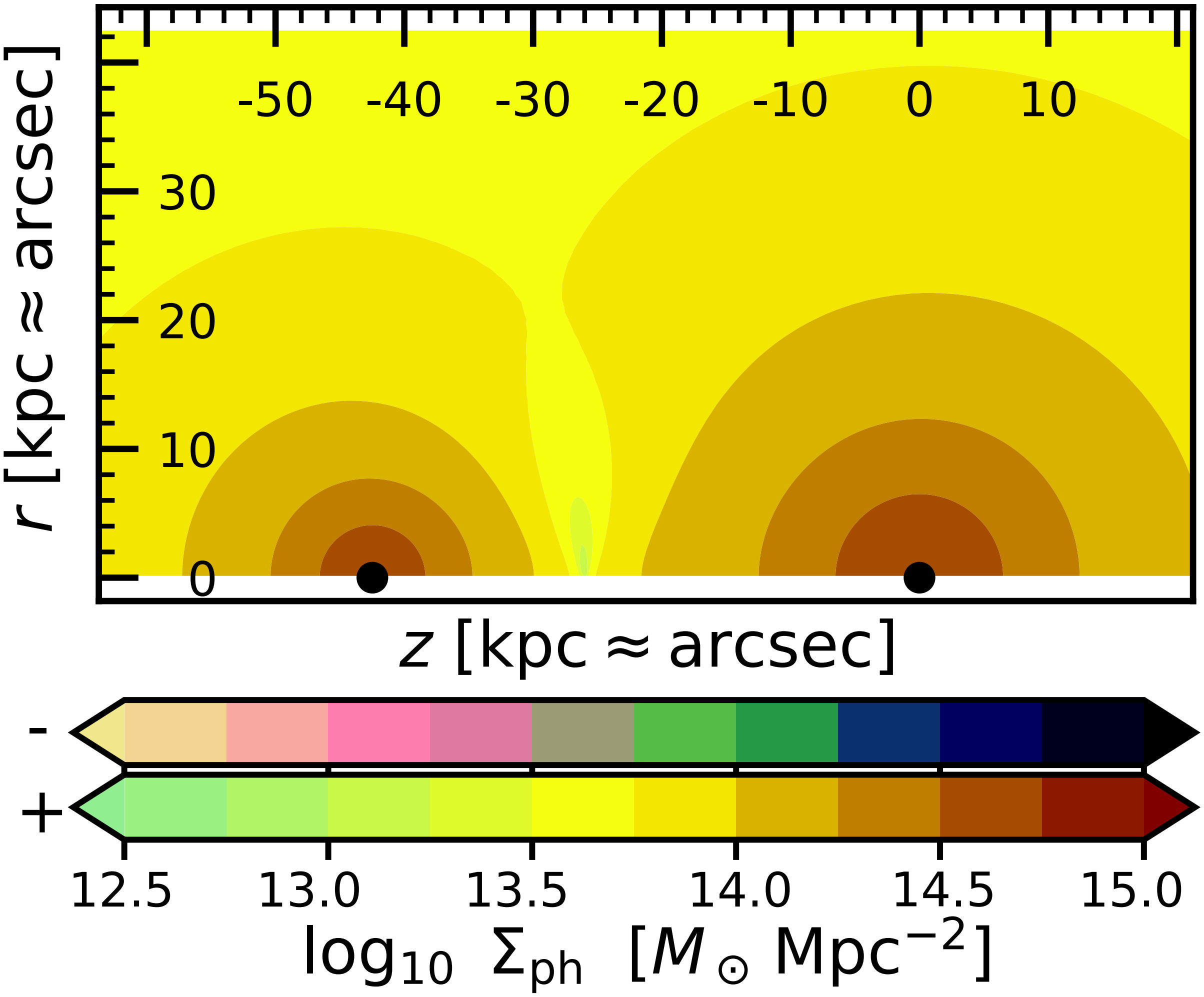

**Figure 25:** Surface density of phantom dark matter around a pair of point masses, seen perpendicularly to the connecting line. Note the depression of the surface density in between the point masses, giving the impression of “repelling” DM halos, squashing each other. The left and right points have the masses of 0.4 and $1 \times 10^{11}\,M_\odot$, respectively, the intensity of the external field is $0.03\,a_0$, and the lens lies at a distance of 200 Mpc. Reproduced from Ref. [709].

### 2.4.2 Weak lensing

Compared to SGL, weak gravitational lensing occurs at larger galactocentric radii where the gravitational accelerations are typically well below $a_0$. Due to the weakness of the effect, there are no multiple images or similar. Instead one analyzes small distortions in the shapes of background galaxies that are only detectable statistically.

Weak gravitational lensing has been used to measure scaling relations such as the RAR and the BTFR at much larger galactocentric distances than traditional HI rotation curves [60, 64, 111, 272]. It has also been used to confirm the flatness of circular velocities out to hundreds of kpc [60, 64]. In addition to probing larger galactocentric distances, weak lensing allows one to probe both rotating and pressure-supported galaxies. This allows to test the MOND prediction that scaling relations such as the RAR are universal across morphological types [110].

A valuable technique has been the non-parametric deprojection formula from [60, 111], which allows one to convert the observed shear into the radial acceleration $a$ of a test particle on a circular orbit,

$$a(r) = 4G \int_0^{\pi/2} d\theta \, \Delta\Sigma \left( \frac{r}{\sin\theta} \right) \, . \tag{57}$$

Here, $\Delta\Sigma$ is the excess mass surface density which is the tangential shear times the critical surface density. Importantly, this formula is model-independent, i.e. it does not assume a specific profile for the matter and PDM distributions. In this formula, $a(r)$ is the acceleration $GM_{\mathrm{tot}}(< r)/r^2$ with $M_{\mathrm{tot}}(< r)$ not including potential contributions from the homogeneous cosmological background. If desired, these contributions can easily be added by hand by assuming a background cosmology, but since a constant background density does not induce accelerations in test particles this is not needed for many applications regarding accelerations. In any case, such background contributions are often negligible in practice.

An important prospect will be probing the redshift evolution of scaling relations such as the RAR. Surveys such as *Euclid* or LSST will enable such studies out to $z \sim 2$. Due to the larger statistics and larger availability of spectroscopic redshifts, these surveys may further enable a stricter selection of isolated galaxies which is an important limiting factor in existing studies.

Another aspect to be tested is the effect of the external field at large radii. When stacking multiple galaxies immersed in an external field with a random direction, the average PDM halo is predicted to show a sharp truncation at the radius where the external field equates the gravitational field produced by the galaxy itself [709].

For the testing of MOND and distinguishing between its variants, the case of irregular gravitational lenses seems very promising. Ref. [709] investigated in detail the cases of galaxy pairs and galaxies in a homogeneous external gravitational field. In between of a galaxy pair, at least in some variants of MOND, there is a region of a negative density of the PDM (see also Ref. [398]). After projection, the surface density of PDM is at most slightly negative, since in 3D, the region of the negative PDM density is surrounded by regions of positive PDM density. Still, if the surface density of PDM were reconstructed supposing GR, the volume of negative PDM density would leave a morphological imprint in the form of DM halos that appear squashed as if they were repelling each other, see Fig. 25. The deformation of the PDM halos in galaxy pairs may be detectable even with existing data, see Ref. [709]. Whether such a feature is also expected within $\Lambda$CDM remains to be addressed. For a galaxy in an external field, such as caused by a galaxy cluster, a similar region of negative PDM will cause the halo to appear shifted against the direction of the external field (see also Ref. [710]).

Finally, similarly as for SGL, an interesting test will be to use gravitational lensing around edge-on galaxy lenses to see if the inferred ellipticity of the DM halo agrees with the MOND predictions.

### 2.4.3 Upcoming surveys

The next generation of lensing surveys will revolutionize MOND-related lensing studies (see Tab. 8). For example, regarding SGL, they will produce unprecedentedly large and homogeneous databases of galaxy-galaxy lenses across cosmic time. Space-based missions, such as CSST [711], Euclid [712], and RST [713], are expected to identify on the order of $10^5$ strong lens candidates each, with sub-arcsecond image quality over wide fields. The LSST [714] will complement these data with a vast ground-based sample, detecting up to $10^5$ lens systems by the end of the decade. Regarding weak lensing, important improvements will be the better statistics (both due to larger lens samples and higher source number densities) and a much improved redshift range.

**Table 8:** Forecasted capabilities of next-generation lensing surveys relevant for MOND.

| **Parameter** | **Euclid** | **CSST** | **RST** | **LSST** |
| --- | --- | --- | --- | --- |
| Type | Space | Space | Space | Ground |
| Telescope [m] | 1.2 | 2.0 | 2.4 | 8.4 |
| Sky Coverage [$deg^2$] | $\sim$14,000 | $\sim$17,500 | $\sim$5,000 | $\sim$18,000 |
| Resolution [$''$] | $\sim$0.1 | $\sim$0.15 | $\sim$0.11 | $\sim$0.7 |
| Lens Yield Forecast | $\sim$170,000 | $\sim$160,000 | $\sim$160,000 | $\sim$120,000 |
| Lenses Redshift | - | $\sim 0.7$ | $\sim 12$ | - |
| Launch / Operations Start | July 2023 | Late 2026 | Aug 2026 | June 2025 |
| 1st Major Data Release | Nov. 2026 | TBD | TBD | 2027 |

## 2.5 The Milky Way

**Contributors:** Antonaldo Diaferio, Giacomo Monari, Elena Asencio, Luisa Ostorero, Benoit Famaey, Anthony Brown, Roman Nagy, Stacy McGaugh, Marcel Pawlowski

Our own Galaxy (the MW) is an exceptional laboratory where tests of MOND can be carried out at a precision unattainable in external galaxies. However, the MW is more complicated to decipher due to our position within it. The dynamics of the MW can be studied on a star by star basis, an approach that has taken off dramatically with the advent of the data releases from the Gaia astrometric mission [715].

Methods to model the exquisite amount of data from Gaia mostly stem from the Collisionless Boltzmann Equation (CBE) which states that the value of the probability distribution function (or simply the distribution function) of finding a star at the phase-space position $(\boldsymbol{x}, \boldsymbol{v})$ is conserved along orbits in phase space. Because the CBE does not require that the acceleration field is due to a mass distribution through Poisson's equation, the CBE is valid also in the MG interpretation of MOND, where we can define a gravitational potential and hence an acceleration. On the contrary, the CBE does not hold in MI theories, where the kinetic Lagrangian, and hence the inertial terms, are modified. The two main methods that stem from the CBE are:

- Distribution-function-based modeling, which consists in fitting directly the distribution function to the data (preferably in observable space). The distribution function is usually a function of the integrals of motion of the acceleration field so that it is a solution of the CBE (Jeans theorem).

- Jeans modeling, which consists in working with the moments of the distribution function and to compare them with the kinematic moments of the observed distribution of stars, and relate them to the acceleration field through the CBE.

In the following, we discuss the dynamics of the MW disk using both gas and stellar tracers (Sect. 2.5.1), the dynamics of the MW stellar halo (Sect. 2.5.2), and the prospects from the upcoming Gaia data releases (Sect. 2.5.3).

### 2.5.1 Dissecting disk dynamics

**Dynamics in the Plane of the Disk:** The inner rotation curve of the MW can be probed with the terminal velocity method based on the maps of the longitude, $l$, vs. the line-of-sight velocity, $V$, of the interstellar gas [716, 717]. There is good agreement between measurements of molecular gas traced by CO [718] and atomic gas traced by the 21 cm line of HI [719, 720]. There is also good agreement between the terminal velocity data and the stellar motions observed by Gaia [721], provided that the term in the Jeans equation for the gradient of the tracer population takes into account the bumps and wiggles due to spiral structure [439].

The inner rotation curve of the Galaxy is baryon-dominated in accordance with MOND expectations [42]. Indeed, a MOND fit to the terminal velocities interior to the solar circle recovers the kinematic signature of spiral structure [722]. These bumps and wiggles correspond well to spiral arms known from star counts [439]. Beyond the solar circle, MOND predicts a slowly declining rotation curve that is in reasonable agreement with subsequent data (Figure 26) and those still further out [723, 724].

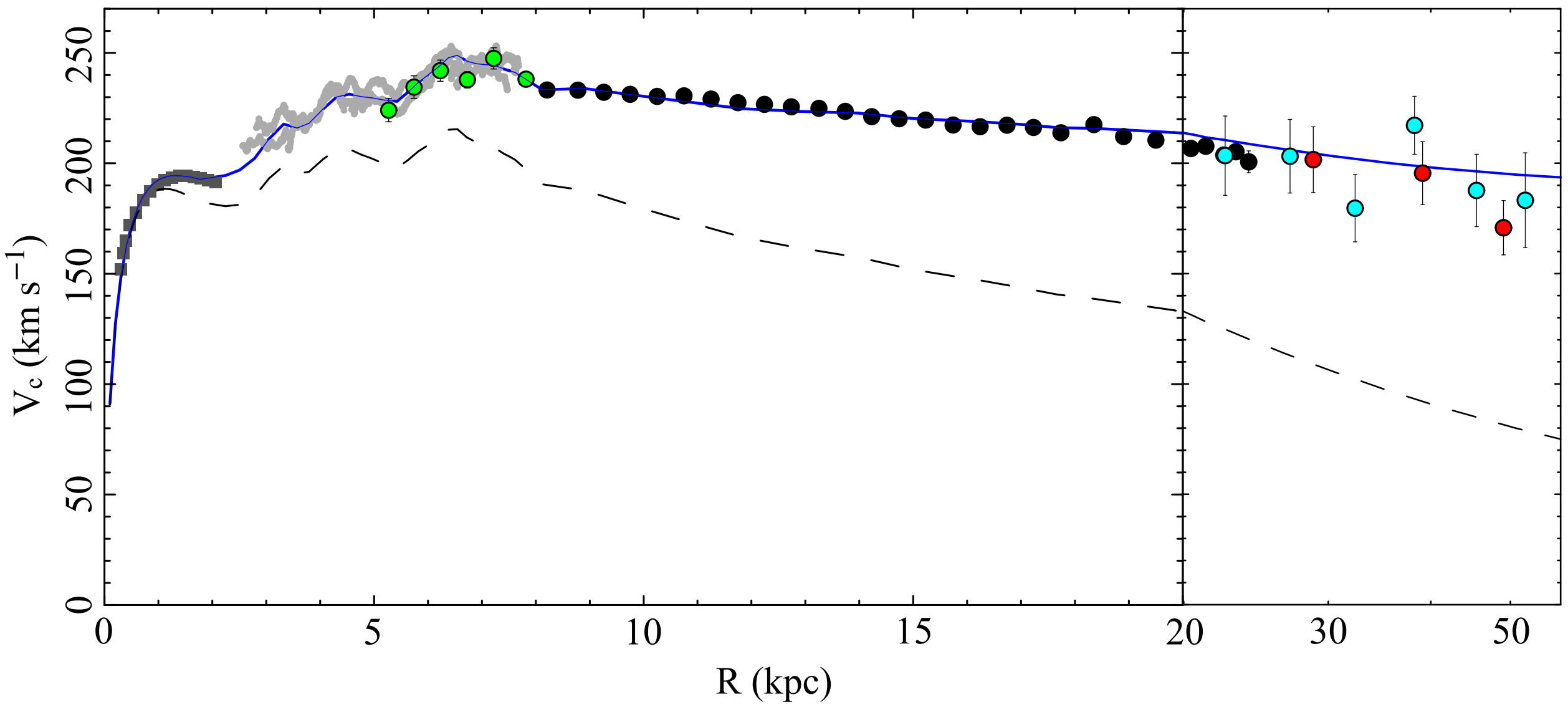

**Figure 26:** The rotation curve of the MW traced by stars at $R < 2.2$ kpc (squares, [725]), both stars (green circles, [439]) and gas (grey points, [719, 720]) at $2.5 < R < 8$ kpc, stars from Gaia DR3 at $8 < R < 25$ kpc (black circles, [726]), and halo stars further out where the abscissa becomes logarithmic (red-giant-branch stars as red circles and blue-horizontal-branch stars as cyan circles, [727]). The MOND rotation curve (blue line, [722]) was fit to the gas at intermediate radii: everything beyond $R > 8$ kpc is a prediction. The dashed line illustrates the contribution of stars and gas in ND. The inner Galaxy is in the high acceleration regime: $a(R_0) = 1.8\,a_0$, with $R_0 \simeq 8.2$ kpc the distance of the Sun to the Galactic center [728]. The bumps and wiggles correspond to spiral structure [439]. Adapted from Ref. [723].

Exterior to the solar circle the tangent point method cannot be applied, limiting the usefulness of data from interstellar gas. Using probes for which accurate distances can be obtained, namely stars, comes with its own limitations, in particular the non-negligible asymmetric drift correction and other terms in the Jeans equation. Moreover, using modeling based either on Jeans equations or on direct-distribution function needs the Galaxy to be in equilibrium. The equilibrium assumption is far from being clear in the outer Galaxy. Notwithstanding such difficulties, one can nevertheless use stellar tracers to measure the outer MW rotation curve.

The results of Jeans modeling from Ref. [721] indicate that the rotation curve is not perfectly flat, but declines slowly, in good agreement with MOND expectations [439]; see also the analysis of Ref. [729] based on the third Data Release (DR) of Gaia. On the contrary, Ref. [730] found that the rotation curve sharply declines, in an almost Keplerian fashion, beyond 20 kpc. This result is difficult to explain both in the DM context [731] and in the MOND framework [732], and may be an artifact of a neglected structure in the outer disk [733]. More recently, DESI [734, 735] finds higher velocities out to 80 kpc that do not show a Keplerian fall, and that are consistent with the prediction of MOND from Ref. [439].

Analyses based on the Jeans equation or phase-space distribution functions assume dynamical equilibrium. However, the outer disk might be out of equilibrium, especially beyond Galactocentric distances of $\sim 20$ kpc [736], as suggested by the asymmetric warp and flaring of the stellar disk. In the MOND context, the out-of-equilibrium dynamics of the outer disk could also be related to a past MW - Andromeda encounter [340, 737]; such an encounter might also be an explanation of both the planar disposition of the MW and Andromeda satellites [340, 402] and the preference for a similar orbital pole direction for most MW substructures which have not been affected by precession [738–740] (see also Sect. 3.1).

**Vertical Dynamics:** Vertical Jeans and distribution function analyses of Gaia data, assuming an approximately steady-state and axisymmetric ideal Galaxy (see [724, 741] for reviews and [742] for a recent analysis based on Gaia DR3), yield percent-level constraints on the MWs mid-plane gravity. These studies consistently find no dynamically significant dark disk, especially with a different scale-length than the baryonic one as predicted by AQUAL/QUMOND [325]. As already noticed in the classical work of Ref. [743], the main tension arises because local data require a strong enhancement of radial but not vertical accelerations and MOND-like scalar amplifications of gravity cannot reproduce both simultaneously [328], similarly to the combination of the MW rotation curve and the vertical phase-space spirals observed by Gaia [744]. Indeed, Gaia has revealed clear non-equilibrium features – bending and breathing modes, and the phase-space spiral in $(z, v_z)$ – that question the equilibrium assumption [e.g., 745]. Such perturbations can bias Jeans and distribution function inferences but also provide new probes of the vertical restoring force. In particular, the morphology of the phase-space spiral could directly test the non-linear vertical response predicted by MOND. Probing this feature is one of the most important prospects for MOND in the MW. Once the non-equilibrium dynamics is under control, if it ever can be, a precise assessment of the difference between the radial and vertical boost of gravity can pinpoint towards the theoretical framework underpinning MOND, namely different versions of MG or even MI.

Recent measurements of direct Galactic accelerations based on pulsar timing and other time-domain techniques [746] provide an unprecedented probe of the MW gravitational field that does not rely on equilibrium assumptions or orbit-averaged kinematics. Analyses of binary pulsar accelerations have revealed a local acceleration field that is asymmetric and inconsistent with commonly adopted smooth Newtonian potentials, while yielding estimates of the local midplane mass density in agreement with classical Oort-limit determinations. Notably, when the observed baryonic contribution is accounted for, these studies find that the inferred local DM density is consistent with zero within uncertainties. Again, if true, this result would pose the question of whether the radial and vertical boosts should be different in the fundamental theory underpinning the radial MOND boost. But note that a recent non-parametric analysis of pulsar accelerations [747] finds that, with current data, the local DM signal cannot yet be unambiguously detected: the inferred density is consistent with a uniform distribution within uncertainties, and possible asymmetries remain dominated by measurement noise.

**Flare and Warp:** Recent high-precision astrometry from Gaia DR3, combined with spectroscopic observations, have revealed robust evidence about stellar and gaseous disc flare increasing significantly in the outer Galaxy [748, 749], with evolution in vertical scale height from sub-kiloparsec in the solar neighborhood to several kiloparsec at large Galactocentric distances. Moreover, a strong correlation of flare with stellar age in outer regions has been observed, with both thin and thick disks [750]. Observations reveal a complex warp structure with multiple Fourier modes and evolving parameters [751], along with strong age dependence of warp amplitude [752–754] and north-south asymmetry. Recent studies have discovered warp precession with measurements ranging from retrograde to prograde precession rates of 2-13 km $s^{-1}$ $kpc^{-1}$ [755–758]. These analyses confirm earlier results from Gaia DR2 that numerous phase-space spirals and corrugations of the plane imply a dynamically young and perturbed non-axisymmetric MW disk [745]. In the context of MOND, the MW-Andromeda past encounter, that might have originated the MW thick disk, might perhaps also have been the cause of the warp [340, 402]. Ref. [759] demonstrated that MG naturally produces the observed HI flare in the outer Galactic disk, showing that MOND provides excellent fit to the observed HI scale heights beyond Galactocentric distances of 17 kpc. Ref. [742] analyzed vertical stellar kinematics from Gaia DR3 through Jeans equation analysis, finding that both spherical DM halo models and MOND are compatible with the observed data within large uncertainties. The Gaia DR4 followed by Gaia DR5 (anticipated at the end of 2030) and future astrometric missions (e.g., GaiaNIR mission [760, 761]), with improved proper-motions precision and substantially enhanced astrometric data, will allow precise measurements of stellar vertical kinematics for distances $>$20 kpc where the transition to the deep-MOND regime becomes significant, thus providing direct kinematic tests of MOND.

**Stellar Bar:** The MW is strongly non-axisymmetric [e.g., 617], dominated by a central bar whose pattern speed may be decreasing over time [616]. In the DM framework, such a slowdown arises naturally from dynamical friction against the massive halo. In contrast, MOND predicts much weaker barhalo coupling, implying that bars should remain fast over secular timescales. Observational hints of a slowing bar therefore tend to favor the dark-halo scenario and pose a potential challenge for MONDian dynamics, unless additional non-linear or external-field effects can mimic effective dynamical friction. Understanding how the angular momentum transfer from the bar to the gaseous disk exactly works in a MOND context will also be crucial. Many simulations are still needed (see Sect. 6.2.1). On the other hand, it is also possible that the apparent deceleration of the MW bar is not caused by dynamical friction, but due to a partial degeneracy with the effect of spiral arms [e.g., 617, 618].

Gaia has revealed extended and asymmetric tidal streams around several open clusters (e.g. Hyades, Praesepe). There are also asymmetric streams around GCs, such as Palomar 5. Open clusters are on nearly circular orbits, so eccentric orbits cannot be the main reason for their tidal tail asymmetries. In Newtonian models, these features could trace the response to non-axisymmetric perturbations such as the Galactic bar [762]. In MOND, similar asymmetries actually arise fully naturally from the non-linear EFE [e.g., 321], without invoking halo torques or bar resonances [151, 152]. The morphology of open-cluster streams thus offers a direct probe of the interplay between non-axisymmetries and Milgromian dynamics in the Galactic disk (see also Sect. 3.1.7, Sect. 4.4, and Sect. 6.2).

### 2.5.2 Probing the stellar halo

Jeans and distribution-function analyses of Gaia halo tracers (blue-horizontal-branch stars, K giants, RR Lyrae) constrain the MW outer potential, yielding total masses of order $(0.6 - 1.2) \times 10^{12} M_\odot$ in the DM scenario [763]. These models assume dynamical equilibrium of the stellar halo. However, such assumptions likely fail, because the halo is highly inhomogeneous, being dominated by debris from Gaia-Sausage-Enceladus. Measurements of the escape-speed curve from the high-velocity tail of local halo stars [764–767] provide complementary constraints on the Galactic potential depth, but are affected by the same non-equilibrium and spatial inhomogeneities as halo-based models. In any case, putting all these constraints together within a MOND context is an interesting prospect. Clearly, this argument only holds within the framework of the MG models of MOND; in MI models, it may take a completely different form. This caveat also holds for all the issues illustrated below in this subsection.

**Hyper-Velocity Stars:** Hyper-Velocity stars (HVSs) can effectively probe the gravitational field of the MW in its outer regions. HVSs were predicted to exist by Ref. [768] as the result of the interaction between the supermassive BH at the Galactic center and a binary star system: this encounter ejects one of the binary members as a HVS, with a speed of several hundreds km $s^{-1}$ or more, larger than the MW escape speed. Other mechanisms can in principle generate HVSs, including the gravitational interaction of binary stars with a binary supermassive BH at the Galactic center [769]. Because of their high velocity, HVSs can be observed at distances of tens to hundred kiloparsec from the Galactic center, and can thus probe, in principle, different regions of the Galactic halo.

HVSs are ejected from the Galactic center on radial trajectories with a null tangential velocity component in the Galactocentric reference frame. Afterwards, they acquire non-null tangential velocity components due to the asphericity of the Galactic gravitational potential (e.g., [770]). Different approaches were proposed to constrain the Galactic potential in the CDM model (e.g., [771, 772]). In the context of MOND, non-radial motion can only be the result of an aspherical distribution of the baryonic matter in the Galactic components, namely disk, bulge, stellar halo, and hot gas corona. On the contrary, deviations from radial trajectories in the CDM model are mostly due to the asphericity of the DM halo.

The first attempt to probe MOND with HVSs was proposed by Chakrabarty et al. [773]. They showed that, in QUMOND, the presence of a triaxial bulge and/or an aspherical hot gaseous halo makes the HVSs acquire an azimuthal velocity, $v_\phi$, whose magnitude is always lower than a radial-dependent upper limit, $v_\phi^{\rm max}(r) \sim 40(r/{\rm kpc})^{-1}$ km $s^{-1}$. On the contrary, in Newtonian gravity and in presence of a triaxial DM halo, this velocity limit may easily be exceeded. Therefore, a small sample of HVSs can in principle enable to distinguish a QUMOND scenario from the standard model with DM.

HVSs were serendipitously discovered in 2005 [774]. However, identifying high-speed stars as actual HVSs ejected from the Galactic center is far from obvious (e.g., [775]). In fact, high-speed stars in the MW halo might easily rather be runaway stars which are ejected from the star cluster where they formed, mostly OB associations, or from a multiple system in the Galactic disk [776]. Determining the origin of a star from the Galactic center requires tracing its trajectory back in time with an assumed gravity theory and gravitational potential. Clearly, this approach generates a circularity problem when we wish to use HVSs to constrain the MW gravitational field. High-speed stars that can be considered HVSs at a reasonably confidence level, at least in standard gravity, are currently very few [777–779].

A further complication originates from the MW environment: the trajectories of HVSs can extend to a few tens of kiloparsec and can thus be further affected by MW surrounding galaxies, such as the Large Magellanic Cloud (LMC) and the Small Magellanic Cloud (SMC) [780, 781]. This effect complicates the assessment of the origin of the trajectory of the observed star from the Galactic center and thus its identification as HVSs [782].

Two fundamental improvements are therefore required to use HVSs as probes of the theory of gravity and of the MW gravitational potential: (1) the development of an unambiguous procedure to assess the actual origin from the Galactic center of a high-speed star, that guarantees its genuine HVS nature in the model one wishes to constrain, and (2) the reduction of the uncertainties on the proper motions and distance of the HVS to robustly tracing its trajectory back in time. Sub-microarcsecond accuracy, as pursued for the Theia astrometric mission [783], promises to provide a decisive step forward to solve these issues and perform decisive tests of MOND [773].

**Stellar Streams:** Similarly to HVSs, stellar streams from dwarf galaxies and GCs can also be used to infer the shape of the MW gravitational potential (see [772] and references therein). Depending on the method and the Galactocentric position of the probed streams, the inferred MW potential shape can vary significantly among different studies. These discrepancies could be explained if the MW potential was assumed to be triaxial instead of axisymmetric [772].

In a MOND model, the shape of the potential must follow the baryon distribution, but this correlation is not necessarily true for DM models. The study of Koop & Helmi [671] for the Helmi streams [784, 785] found that these streams are divided into two distinct clumps in the angular momentum phase space and that this configuration can only be sustained for a long time if the streams are embedded in a Galactic DM halo with a prolate shape. In their simulated MOND model, they found that the clumps intermix within 100 Myr. This result could indicate a problem for the MOND model, unless it can be shown that an aspherical baryonic distribution in the Galaxy can also generate the right potential to maintain this configuration. It could also indicate that the Helmi streams are significantly younger than expected. This possibility might not be so far-fetched given that these are streams at a Galactocentric distance $\lesssim 20$ kpc, and are therefore subject to interactions with the Galactic disk, as well as precession effects [740, 786].

On the other hand, other studies suggest that the Galactic DM halo is oblate [757, 787–790] rather than prolate, as requested by Koop & Helmi [671]. An oblate DM halo would support the work of Thomas et al. [320], who showed that the orbit of the Sagittarius stream in MOND is practically indistinguishable from its orbit in a quasi-spherical DM halo with axis ratio $= 0.9$. The authors noted that this degeneracy appears in this particular case because the Sagittarius dwarf is very massive and therefore it is barely affected by the EFE of the Galaxy [791]. However, other substructures, like the GC Palomar 5, are fainter and should therefore be affected by it. The EFE manifests by causing asymmetries in the gravitational potential experienced by the substructures orbiting the Galaxy. For instance, tidal streams formed as the tidal tails of an EFE-dominated dwarf or GC will present asymmetries in terms of length and mass content. Observations of the tidal tails of Palomar 5 have indeed shown an asymmetry, and, as discussed above, open clusters too [321].

Asymmetries in the gravitational potential could also be appreciated if the precession rates of the leading and trailing tidal arms of a MW substructure were different from each other. Performing this test would require having fairly accurate radial and proper-motion information, which is currently not available for most streams [792].

**The Magellanic Clouds:** Coming back to the Sagittarius stream, it is noteworthy that Thomas et al. [320] had to invoke a triaxial hot gas corona to explain the detailed kinematics of the leading arm in the MOND framework. In the DM context, these measures are nowadays attributed to the effect of a massive LMC [793]. It is an important prospect to study in detail how the effects of the LMC and of a potential hot gas corona in the outer MW could be reconciled with all the available data on the Sagittarius stream. In the DM context, a massive, DM dominated, LMC may explain the potentially observed wake and dipole of the outer halo. However, it should also be noted that having a large DM content in the LMC implies that the SMC will experience a very strong dynamical friction effect from the LMC, which then makes it hard to explain their relative velocities and the fact that they have not already merged [794–796]. It was already shown that the LMC appears in the correct location and with the correct baryonic mass to produce the observed warp of the MW in MOND [159]; it would thus be relevant to run detailed simulations of the interaction of the Magellanic Clouds between themselves and with the MW in the MOND context, noting that the masses of the Clouds were probably much bigger in the past [797].

### 2.5.3 Prospects from the Gaia mission

The last Gaia data release, Gaia DR4, is based on 5.5 years of Gaia observations. The astrometric results show that, from Gaia DR3 to DR4 (34 vs. 66 months of data), uncertainties on parallaxes and proper motions are expected to improve by a factor of $\sqrt{2}$ and $2\sqrt{2}$, respectively, across all magnitudes. At the bright end ($G < 13$) the parallax uncertainties show even larger improvements, due to better control over systematics. The formal parallax uncertainties vary from $\sim 10$ $\mu$as at the bright end ($6 < G < 13$) to $\sim 400$ $\mu$as at $G = 20$. For proper motions the corresponding numbers are $\sim 5$ $\mu$as $yr^{-1}$ and $\sim 200$ $\mu$as $yr^{-1}$. The radial velocity uncertainties range from 0.3 $km\,s^{-1}$ at the bright end to $\sim 3$ $km\,s^{-1}$ at 14th magnitude, to 10–20 $km\,s^{-1}$ at 16th magnitude. The number of sources with reliable radial velocities is expected to be on order of 85 million. A more detailed preview of Gaia DR4 can be found in [798] and [799].

Gaia DR5 will be based on the data collected during the full extended Gaia mission, almost doubling the observational time baseline from 5.5 to 10.5 years. This extension allows addressing new science cases that cannot be done with Gaia DR4. The basic mission products, positions, parallaxes, photometry, and radial velocities increase in precision by a factor $t^{0.5}$ (i.e. $\sim 40\%$ improvement in precision), while proper motions increase much more rapidly in precision with $t^{1.5}$, a factor of about 2.8 from Gaia DR4 to Gaia DR5. The latter implies that proper motions at a certain precision will be accessible within a volume that is $\sim 23$ times larger.

Plans for a next astrometric survey mission after Gaia already started to develop in 2013 in response to the European Space Agency's call for proposals for the next large class space science missions. The plans evolved into the GaiaNIR concept [761]. GaiaNIR builds on the success of the Gaia mission by extending the survey concept into the NIR wavelength range which will allow the study of dust-obscured regions of the MW, in particular in the disk. Overlap in the wavelength range between Gaia and GaiaNIR will allow making a combination of the two mission's measurements to achieve very high precision in proper motions over a time baseline of decades. The proper motions derived from the Gaia-GaiaNIR combination will reach sub-$\mu$as $yr^{-1}$ accuracy levels, corresponding to tangential velocities of less than 1 $km\,s^{-1}$ at 100 kpc.

# 3 Tests in Galaxy Groups & Clusters

**Coordinators:** Benoit Famaey, Jonathan Freundlich & Marcel Pawlowski

## 3.1 Galaxy groups and interactions

**Contributors:** Elena Asencio, Michal Bílek, Benoit Famaey, Jonathan Freundlich, Jamie Kanehisa, Tobias Mistele, Oliver Müller, Marcel Pawlowski

### 3.1.1 General remarks

As a matter of principle, the fundamental scaling relations of MOND, such as the MASR and the virial relation for systems in the DML (see Sect. 1.1), should be universally obeyed across all scales, from individual galaxies to galaxy groups and clusters. In galaxy groups, the observational situation is more complex than in individual galaxies, since these systems are not rotationally supported and the tracers available to map the gravitational potential are often scarce. Despite these limitations, galaxy groups offer a unique and complementary testing ground for MOND, potentially reaching very low accelerations that are generally not accessible around galaxies, apart from the special case of isolated galaxies with weak lensing data [60]. Indeed, because of their sizes, these systems can reach internal accelerations as low as $\sim a_0/100$, allowing to dynamically probe the very deep MOND regime. They also constitute a distinct type of systems, with their own evolutionary histories and underlying physical processes, so in the $\Lambda$CDM context they are not generally expected to follow the same scaling relations of galaxies.

Currently, observations of intermediate-richness groups with baryonic masses around $\sim 10^{12} \mathrm{M}_\odot$ show global velocity dispersions that align well with MOND virial predictions [76]. The gravitational acceleration around groups could also be probed using weak gravitational lensing. For example, a non-parametric method such as that of Mistele et al. [60, 78, 111] can test whether it decays as $1/r$. As shown in [72], galaxy groups seem to adhere to the BTFR when the gravitational lensing signal is converted into a circular velocity. But getting a reasonable S/N requires stacking many groups. Challenges are miscentering, which affects small radii, and contributions from surrounding structures, which affect large radii. Upcoming facilities will help reduce the statistical uncertainties: Euclid will enable to stack weak-lensing signals across many groups, instruments like MOSAIC at the VLT will yield high-precision measurements of the systemic velocities (redshift) of galaxy members and GCs within distant group members, and the wide-field depth of LSST will allow for the identification of vast populations of UDGs and faint dwarfs within groups. Better understanding the systematics may also be possible using cosmological simulations in a MOND context (see Sect. 6), once such simulations are developed within a proper relativistic formulation of the paradigm (see Sect. 5).

Beyond equilibrium dynamics, the fossil records of galactic assembly provide an additional discriminatory tool. Deep imaging of nearby galaxies frequently reveals morphological signatures of past interactions, such as stellar streams, plumes, and shells. Similarly, deep HI observations often uncover disk asymmetries (the so-called lopsidedness phenomenon) as well as extended gas streams, tails, and bridges [496]. Interestingly, TDGs can form during galaxy interactions out of the tidal material [336, 800, 801] and may be potentially linked with the formation of planes of satellites, such as those observed in the Local Group and beyond. Studying these phenomena is particularly interesting because dynamical friction is expected to be weaker in MOND than in a DM context, because the EFE should play a critical role in shaping these tidal features, and because tidal forces are expected to be significantly stronger in Milgromian dynamics than in Newtonian gravity [157, 159].

### 3.1.2 Virial dynamics of groups

Newtonian analyses of galaxy groups reveal exceptionally large mass anomalies. In fact, these systems exhibit the largest dynamical-to-luminous mass discrepancies found in any class of galactic-scale structures. For example, [802] identified Newtonian $B$-band mass-to-light ratios as high as $M/L_B \sim 300 - 1200$. Similarly, [803] found typical Newtonian $K$-band values ($M/L_K$) reaching several tens. In the MOND context, such extreme discrepancies are a natural consequence of the systems' physical scales: galaxy groups are highly extended, diffuse structures characterized by the lowest accelerations in any extragalactic system.

In the DML, the three-dimensional velocity dispersion scales directly with the total baryonic mass through the virial relation, with a relation between the two of the form $\sigma_3 = \kappa(MGa_0)^{1/4}$ (as detailed in Sec. Sect. 1). While MG theories predict a precise, universal value for the dimensionless coefficient $\kappa$, the exact numerical value is secondary to the existence of the scaling relation itself. The relation is a primary prediction, where $\kappa$ can depend on dimensionless attributes (mass ratios, aspect ratios, etc.) but is of order unity, as notably shown in [49].

Direct applications of MOND to group dynamics demonstrate remarkable accuracy. The group sample from Ref. [802] was analyzed under MOND by Ref. [74], yielding physically reasonable baryonic mass-to-light ratios that eliminate the massive Newtonian gaps. A culled subsample from Ref. [803], evaluated in Ref. [76], demonstrates how closely MOND tracks baryonic matter. As shown in Fig. 27, the resulting MOND $M/L_K$ distribution yields a highly realistic median value of 0.7, aligning tightly with standard stellar population synthesis models. As a consequence, galaxy groups do not form an independent population in the RAR but smoothly extend the acceleration-controlled scaling laws traversed by dwarf galaxies, elliptical galaxies, and rotationally supported disks. We note that Ref. [102] was probably the first to plot the RAR for pressure-supported system, including galaxy groups.

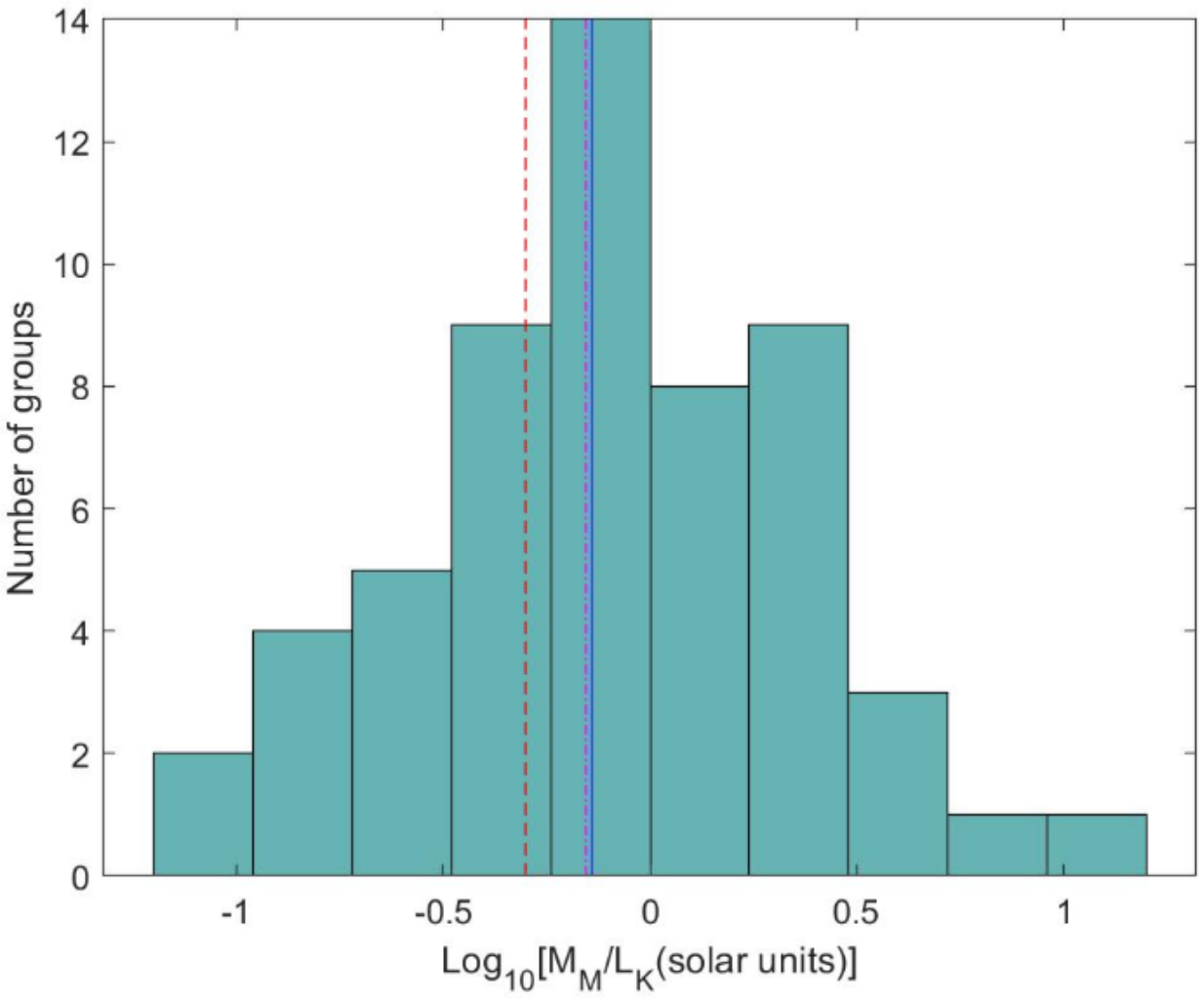

**Figure 27:** Distribution of the MOND dynamical mass-to-light ratio $M_M/L_K$ [76] for a subsample of galaxy groups from Ref. [803]. The median value is $0.72M_\odot/L_{K,\odot}$ (solid blue vertical line), in agreement with standard stellar population synthesis models. Reproduced from Ref. [76].

Galaxy groups possess physical radii comparable to the core sizes of rich galaxy clusters, yet they possess total baryonic masses and internal velocity dispersions comparable to those of massive individual isolated galaxies. If the missing mass anomaly were a function of purely spatial scales, galaxy groups and galaxy cluster cores should exhibit identical relative mass discrepancies. Hence, galaxy groups rule out alternative modifications of gravity based on spatial scale rather than acceleration scale. The capacity of MOND to simultaneously govern binary galaxies, small groups, and rich clusters is not a modern adjustment, as it was already analysed in the foundational papers of the paradigm ([9]; see also [73]).

While the theoretical framework governing group virial dynamics is robust, empirical evaluations are bounded by distinct observational and environmental systematic challenges. Firstly, many physical groups contain only a modest number of bright tracer galaxies, which introduces substantial statistical noise when calculating global velocity dispersions. Secondly, converting line-of-sight radial velocities into a three-dimensional velocity dispersion requires assumptions regarding isotropy. Furthermore, distinguishing bound group members from unbound interlopers or transient, non-virialized structures presents an observational challenge. Finally, because groups are extended and weakly bound, their internal dynamics can be modified by the gravitational fields of surrounding large-scale structures through the EFE, which requires detailed modeling of the local cosmic environment. Next-generation wide-field spectroscopic and deep redshift surveys will enable to identify tens of thousands of highly isolated galaxy groups with secure member identification. When combined with high-resolution X-ray observations of the diffuse intra-group gas which provides a continuous, hydrostatic tracer of the underlying potential to complement discrete galactic velocities and weak gravitational lensing mapping, the virial dynamics of groups will provide a testing ground for MOND.

### 3.1.3 Dynamical friction

An important difference between DM and MOND-like models is the dynamical friction caused by the gravitational drag of the “sea” of DM particles [e.g., 804]. In DM-based frameworks, this friction exacerbates a satellite galaxy’s momentum loss, accelerating its sinking into the host galaxy’s gravitational potential. Accounting for it often complicates historical orbit reconstructions; for instance, [805] found that, for a DM-dominated MW, it was not possible to find consistent infall solutions for the classical satellites that matched their present-day positions and motion vectors, and concluded that these could be better explained within a DM-free paradigm.

Dynamical friction affects the timescale in which galaxy interactions take place. When two DM-dominated galaxies interact with each other, the dynamical friction of their DM haloes slows down the galaxies, typically forcing a swift merger. This tension is clearly illustrated in the M81 galaxy group, where numerical simulations show that standard DM halos should have triggered a rapid merger of the core triplet within a billion years, which can only be avoided by invoking highly improbable, unbound, synchronized initial trajectories for the three main group members [806, 807]. Conversely, galaxies in MOND experience much less deceleration during fly-by encounters and are far more resilient against merging. This lower dissipation rate could explain how interacting groups remain distinct, and it supports the hypothesis that the MW satellite population consists of tidal remnants from a past MWM31 interaction [340, 402, 737, 739, 808].

One potentially problematic observation without the help of efficient dynamical friction is the observation of far-away debris associated to the Sagittarius stream, dynamical friction being a building-block of the current best model of the stream [793], together with a massive LMC. Fully reproducing the Sagittarius stream in a MOND context is therefore an important prospect in this regard [see 320, for preliminary but not fully satisfactory models].

### 3.1.4 Local Group dynamics

The two major galaxies of the Local Group, the MW and Andromeda, are currently approaching each other. Their dynamics can be used to estimate the total mass of the Local Group with the so-called Timing Argument [809–816]. This approach assumes that the galaxies started to move away from each other at the time of the Big Bang. Gravity has then acted to slow down and eventually reverse their motion. At least one such reversal is required to arrive at their current separation and mutual velocity. Solving this two-body system under the assumption of ND and adopting the current observed distance, velocity, and age of the Universe then gives the total mass of the two galaxies. A first revision of velocity already implies the pair to contain much more mass than is observable in baryons, classically stated as supporting evidence for the presence of massive DM halos. Multiple past passages would imply even higher total masses, in conflict with classical dark-matter-based expectations. Additionally, in a DM framework such past passages would result in an in-spiral and merger of the two galaxies due to the dynamical friction of their DM halos.

In MOND, the total mass of the involved galaxies is readily accessible, as they are expected to only consist of the observable baryonic components, but this mass would source a higher acceleration than in the Newtonian case. Solving the two-body problem in MOND [737, 817], indicates that the galaxy pair must have had one past encounter, most likely 7 to 11 Gyr ago. A complication here is the EFE due to large-scale structures, which however mostly affects the exact timing of such a past encounter. MOND thus implies very different predictions on the past dynamics of the Local Group than the DM model. Empirically confirming or refuting the occurrence of a past encounter of the MW and Andromeda has therefore strong prospects of testing MOND. However, this is challenging due to the long time since this potential encounter, which likely has washed out most of the immediate signatures of such an event. One prospect here is that a past encounter could have resulted in strong tidal interactions of the early galaxies, which was proposed to have caused tidal debris reminiscent of the orientation of the known planes of satellite galaxies of the MW and Andromeda [340, 402]. These early simulations were rather simple, assuming very extended galactic disks, and only modeling the distribution of tidal debris on gas, without accounting for the formation of TDGs. A potential challenge is reconciling this scenario with the ages of stellar populations in satellite galaxies, which requires an early MW-M31 interaction.

Progress here can be made with more detailed, high-resolution simulations that also account for star formation and feedback processes in MOND. However, it remains unclear what the early MW and Andromeda are expected to have looked like in MOND. It is nowadays clear that rotationally supported disks can exist early-on (see Sect. 1.1.6). In addition, accurate proper motions of the MW-M31 system would allow to constrain the specific past trajectory, and whether it is consistent with orbits required to form tidal debris at the right time and in the desired orientations, which is governed by the interplay of the mutual orientations of the galactic disks and their orbit. Another important aspect, as shown in recent works based on ND, concerns the implications of the LMC and M33 galaxies on the barycenter motion of the MW and M31 [816, 818], works that will need to be adapted to the MG framework for more accurate timing argument investigations in MOND.

As a side note, it is interesting to note that Ref. [819] found that summing up the matter density in the Local Volume ($\sim 11$ Mpc) led to a smaller density than the cosmic one, meaning that a large fraction of DM should be dispersed outside the virial and collapsing zones of galaxy groups. As shown by Ref. [820], the DM density inferred by Ref. [819] is actually the PDM density expected in MOND on such scales.

### 3.1.5 Other galaxy pairs

As for the case of the MW and Andromeda in the Local Group, systems of paired galaxies – modeled as two-body problems – generally occur at accelerations consistently low enough to lie within the deep MOND regime. In such cases where $a \ll a_0$, the force between two galaxies is inversely and linearly proportional to their separation distance $r$, and their mutual velocity is $\propto M^{1/4}$ and independent of pair separation [50, 821]. We note that the coefficient in the expression of the intervelocity between galaxy pairs is not universal in MOND. For example, its expression for circular-orbit binaries in MI was derived in [396] and its dependence on the mass ratio is different from that in MG. More generally, while the dependence on dimensionless attributes (mass ratio, orbital parameters) can differ among MOND theories, the primary prediction is that the intervelocity is independent of separation and scales as $M^{1/4}$. As such, measurements of the intervelocity between galaxy pairs serve as a useful probe of MONDian gravity and are insensitive to the use of different IFs in the intermediate Newton-MOND regime. A sample of galaxy pairs that lie within a given luminosity range should yield a peak in their intervelocities set by the characteristic mass of said sample.

While three-dimensional measurements of pair intervelocities are not generally available, the kinematics of a sufficiently large sample can be statistically de-projected under the assumption that no preferential viewing orientation exists. After performing such a de-projection on a catalog of isolated galaxy pairs taken from the HyperLEDA database [822], Scarpa et al. [329] reported a prominent peak at $\sim 150\,\mathrm{km\,s^{-1}}$ – one fully consistent with expectations in MOND assuming $M/L_{\mathrm{B}} = 1$ [823]. This is in line with [330], who confronted an observed sample of binary galaxies with Monte Carlo realizations of binary-galaxy orbits in MOND and found that while near-circular orbits require implausibly high mass-to-light ratios ($M/L \sim 45$), high-eccentricity orbits with $M/L \sim 5$ reasonably match the data. However, it was later claimed that a peak with a similar magnitude and location can also be reproduced in $\Lambda$CDM simulations [824], preventing the result from constituting an unambiguous success for MOND. We nevertheless note that $\Lambda$CDM simulations are tuned to reproduce relations such as those resulting from abundance matching, which may force the ratio between baryonic and DM mass at $z = 0$ to be such that the maximum velocity correlates with the baryonic mass. While it is unclear whether this approach is sensitive enough to discriminate between $\Lambda$CDM and MOND predictions, the presence or absence of environmental effects – such as a model-dependent EFE in the latter paradigm – may result in a distinguishable difference in the peak's behavior given sufficiently precise radial velocities and a strongly constrained range of paired galaxy masses. The peak position and behavior might also differ with redshift, between a standard cosmological, dark-matter based and a MOND framework.

### 3.1.6 Galaxy interactions

Galaxies affected by the EFE should be more susceptible to tidal effects with respect to Newtonian DM models and the isolated MOND regime. This is because the EFE weakens a galaxy's self-gravity by reducing the MOND effect, making its dynamics more Newtonian. Tidal disturbances on the morphology and kinematics of dwarf galaxies have already been observed in the Local Group [174, 234, 672, 689, 825–831] and in the Fornax Cluster [164]. These features arise naturally in the MOND context, as many of these dwarf galaxies are subject to the EFE. Conversely, they may be difficult to explain in a $\Lambda$CDM context, as substantial tidal disturbances of the stars generally require substantial stripping of the surrounding dark halo [832–834]. Only dwarfs with cuspy central DM halos can survive after being stripped of their outer DM halos, because the cusp significantly contributes to stabilize the dwarf [835, 836]. This also means that dwarfs with cuspy DM halos do not experience a long-lived enhancement of their velocity dispersions due to tides [837]. It is therefore not possible to reconcile the tidal features observed in these dwarfs and their flat velocity dispersion profiles [838], as this can neither be explained with tides or with DM in a ΛCDM context. Another possibility is that some of the dwarfs’ features attributed to tidal effects are actually caused by other phenomena such as mergers and accretion events [839, 840]. However, this is also an unlikely scenario, given that these mergers are expected to be fairly uncommon for most of the considered dwarf galaxies [841].

**Tidal streams.** Stellar streams are typically remnants of small satellite galaxies and GCs that were (or are being) destroyed by tidal forces from their hosts. Their morphologies and kinematics are sensitive to the gravitational potential they move in. They have the advantage that to a large extent, their evolution can be modelled analytically. From the point of view of testing MOND, they can be used in several ways (see Sect. 2.5.2). Firstly, streams can be used to infer the profile and the flattening of the gravitational potential of galaxies, which can be compared to MOND predictions, with or without a hot gas corona [320]. Then, stream trajectories can be deflected by flybys of other objects. In the ΛCDM context, simulations have shown that the Magellanic Clouds could be efficient perturbers [842]. It would be interesting to simulate the interaction in the MOND context, making use of the fact that the masses of the Clouds were probably much bigger in the past [797]. In contrast, perturbations of the streams by DM subhalos [e.g., 843] could exclude MOND. Some candidate perturbed structures have been noted [844], but similar features could be induced by known baryonic objects [845] and even form in completely smooth gravitational potentials [846]. Finally, in the MOND context, asymmetries in streams arise naturally, favoring either the leading or the trailing tail depending on the stream formation mechanism (specifically, whether the stars undergo gradual “leaking”, i.e. continuous escape across the tidal radius, or sudden “shocking”, i.e. impulsive stripping during disk crossings or pericenter passages), and this could explain asymmetries observed both in some GC streams [151] and open cluster streams within the MW disk [152]. Simulations have predicted a stream extending from the Fornax dwarf galaxy, which has not been observed yet [672].

**Deformations.** The region of negative PDM density between satellite and host is not only expected to induce asymmetric streams in the MOND context, but also to cause the satellite to take an ovoidal shape [151, 672]. The satellite should indeed be elongated approximately toward the host, with the narrow end of the teardrop-shaped equipotential surface pointing towards the host. The satellites of the Andromeda Galaxy and Cen A seem to be the best place to search for this effect [672]. A similar effect is the lopsided appearance of galaxies falling in galaxy clusters predicted by simulations [847–849], which is a consequence of the EFE. Outskirts of the galaxy are expected to be shifted typically in the direction away from the cluster center.

**Shells.** Stellar shells generally form following nearly radial mergers [850], with their number and sizes growing over time depending on the host galaxy’s gravitational potential [851]. Historically, images of shells helped establish that the missing mass problem extends to elliptical galaxies and thus offered one of the first testing grounds for MOND beyond spiral galaxies [852]. While the methods used at the time were prone to systematics [853], it turned out later that even with more robust methods [854–857] using shell radii alone to test gravitational models is fundamentally limited. Indeed, for a given observed galaxy with shells and a prescribed gravitational potential, it is almost always possible to find a formation scenario of the shells such that the shell radii are explained [858, 859]. Consequently, analytical models of shell radii are currently more useful for determining the time since a merger – assuming a known potential – rather than testing MOND itself. However, for galaxies without kinematic measurements, e.g. in particular at high redshift, applying these models to shell radii may provide one of the only viable methods to probe the gravitational potential. Besides shell radii, spectral-line profiles of shells bring information about the gravitational potential of the galaxy [860] and concrete predictions for these profiles in MOND have already been proposed [856, 861]. Furthermore, reproducing the internal morphology of shells through numerical simulations provides a promising avenue to use shells to test MOND and other potential solutions to the missing mass problem. For example, simulations of the shells in NGC 474 showed that while some features are more naturally reproduced within MOND, others align better with $\Lambda$CDM [859].

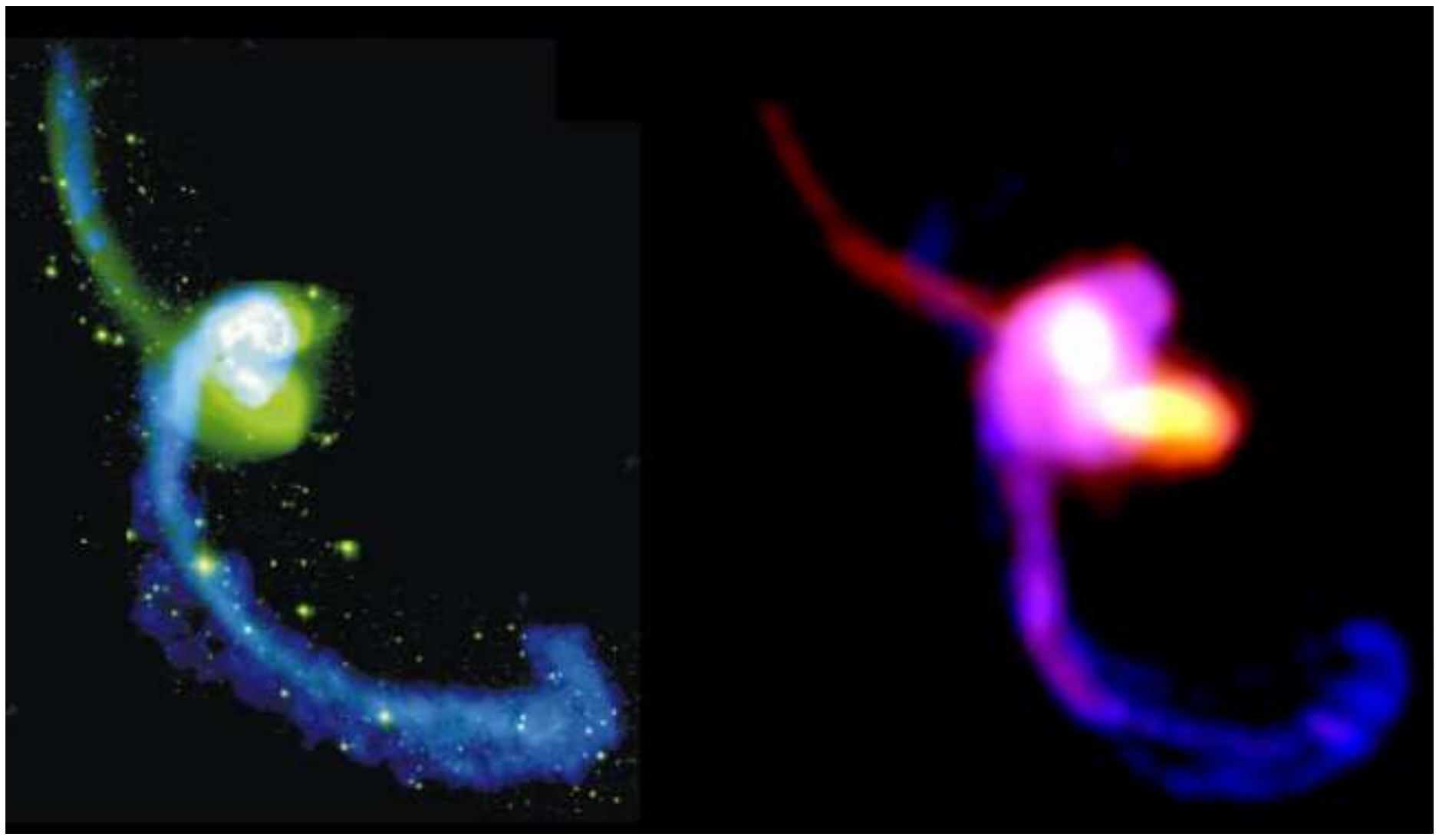

**Figure 28:** Comparison between multi-wavelength observations of the Antennae galaxies [862] (left panel) and a simulation in the MOND context [333] (right panel). In the observations, HI atomic gas is shown in blue, optical light in green. In the simulation, gas is shown in blue, stars in yellow/red. See also Ref. [863]. Reproduced from Ref. [333].

**Tidal tails.** Tidal tails are elongated structures of stars and gas drawn out of galaxies by gravitational forces during interactions [864]. Historically, they have served as an important diagnostic for the mass discrepancy problem, since a massive DM halo depends a galaxy's potential well, binds the stellar material more strongly, and can thus inhibit the formation of such tails [865, 866]. Tidal tails can form in MOND [867], and it was possible to reproduce the morphology of some observed systems such as the Antennae galaxies in the MOND context [333, 863], as shown in Fig. 28. Interestingly, mergers are not strictly necessary to form tidal tails in MOND, as even non-merging galaxy flybys can produce long tails [402]. More generally, non-merging galaxy flybys in MOND can produce a large variety of tidal features that are usually attributed to mergers, which might have consequences on estimates of the galaxy merging frequency [868]. Numerical simulations have shown that tidal debris from galactic interactions can collapse to form TDGs within both the $\Lambda$CDM framework [801, 869] and MOND [333, 340, 402, 863] but TDGs are easier to form in MOND than in $\Lambda$CDM [333, 863]. Because these TDGs originate from the same tidal tail, they are born with highly correlated positions and velocities, naturally forming thin, co-rotating “planes of satellites” around the host galaxy. The orientation of such a plane is governed by the interplay between the mutual orbital angular momentum of the interacting galaxies and their internal disk angular momenta. Even the existence of counter-rotating members within these planes is well-accounted for, as such orbits can arise from near head-on collisions producing debris in opposite directions, or from tidal tails of a fly-by galaxy sweeping across the center of the other host galaxy, reversing the orbital sense of subsequently accreted material [870]. This was proposed as the possible origin of the formation of the planes of satellite galaxies in a MOND context [340, 402, 737].

### 3.1.7 Planes of satellites

The observed occurrence of planes of satellites, as shown in Fig. 29, has been argued to favor MOND over $\Lambda$CDM [871]. First, cosmological simulations in the $\Lambda$CDM framework rarely produce such thin, kinematically coherent planes from the accretion of DM subhaloes and would a priori rather predict close to isotropic distributions and random kinematics for satellite systems [738, 872, 873]. Works in the $\Lambda$CDM framework have argued that planes of satellites could form through accretion along the filaments of the cosmic web [874], that the presence of a massive satellite like the LMC could enhance the planarity of the satellite population [875], that planes of satellites would be transient [876]. In all cases however, the main argument is that the Local Group could be a rare system, highlighting the need to assess the phase space distribution of satellites in other galaxy groups. This is especially relevant since observations reveal the Local Group may not be an anomaly: most nearby satellite systems appear to reside in highly anisotropic, co-rotating structures [877, 878]. MOND produces planes of satellites more naturally, as the tidally stripped gas can more easily fragment and collapse into self-gravitating TDGs given its enhanced self-gravity at low accelerations, and the reduced dynamical friction makes high-velocity fly-bys and hence tidal tails more frequent. Secondly, TDGs in the $\Lambda$CDM framework are expected to retain little DM from their parent haloes as these are largely undisturbed while gas and stars are stripped into the tails [869, 879]. The high observed velocity dispersions and rotation curves observed in satellites within planes may thus be better explained in the MOND framework [334, 363], but see [336]. Nevertheless, this raises the question of how a MOND cosmology might perform, and whether it will indeed be better at explaining the observed planes of satellites. If planes of satellites are indeed ubiquitous, a future successful MOND framework must demonstrate that it can produce stable planes of satellites with a higher frequency than $\Lambda$CDM. Does the absence of DM-induced dynamical friction, which in the $\Lambda$CDM model tends to sink satellites towards the host, make co-rotating dwarf galaxies more common? Does structure formation in a MOND framework result in more kinematically coherent, flattened systems of primordial satellite galaxies? Will there be a difference between satellite galaxies formed as TDGs and rotating in a plane, and dwarf galaxies formed through primordial gas collapse?

On the observational side, observing more planes of satellites is critical, especially because it could force a paradigm shift away from $\Lambda$CDM if they were shown to be universal. Indeed, it would prove that the mechanism creating these planes is intrinsic to galaxy evolution rather than an accident. It would also imply that a large number of satellites are formed during galactic interactions, which would shift the emphasis of mass assembly from the stochastic accretion of the $\Lambda$CDM hierarchical paradigm to a more interaction-driven process and worsen the “missing satellite problem” by leaving the population of primordial DM haloes predicted by $\Lambda$CDM unaccounted for. Measuring the velocity dispersion of satellites residing in these planes would further allow us to discern whether these systems exhibit the high velocity dispersions predicted by MOND (modulo the EFE) or the low, baryon-dominated dispersion expected for DM-deficient TDGs in $\Lambda$CDM.

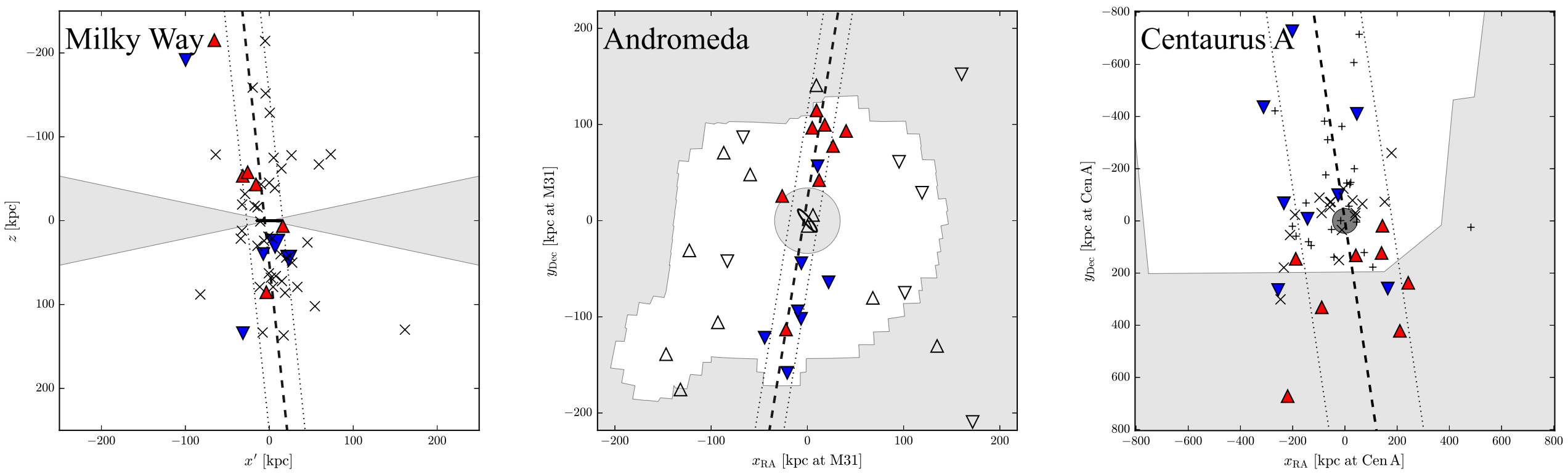

**Figure 29:** Planes of satellites in the MW, Andromeda and Centaurus A approximately seen edge-on. The orientations and widths of the best-fit satellite planes are shown as dashed and dotted lines. Satellite galaxies belonging to the planes with measured velocities are indicated as colored triangles whose orientation and color indicate whether they are approaching (blue, downward) or receding (red, upward) relative to their host. Satellites with velocity measurements not belonging to the planes are shown as open triangles. Satellites without proper motions (for the MW) or line-of-sight velocities (for Centaurus A) are shown as crosses. Gray areas indicate regions with observational limitations. Reproduced from Ref. [872].

The MW and Andromeda galaxy are the most meticulously characterized systems harboring planes of satellites, owing to the availability of accurate 6D data (3D positions and 3D velocities) for the former and 4D data (3D positions and line-of-sight velocity) for the latter. However, the farther a potential host galaxy is, the less we know about their satellite system. Beyond the Local Group, distance uncertainties quickly reach the extent of a satellite group: for example at a distance of 10 Mpc, a 5% distance uncertainty translates to 500 kpc, which is larger than the diameter of the MW plane. Consequently, it is necessary to rely exclusively on on-sky positions. But this introduces significant projection effects, where the observed flattening of a potential plane-of-satellite is affected by inclination. In the most unfavorable face-on orientation, a plane-of-satellites would exhibit no apparent flattening; in the most favorable edge-on orientation, the true flattening could be measured from on-sky positions alone. This makes it challenging to estimate the fraction of planes of satellites in the Universe simply from the flattening. Therefore, velocities are an additional, crucial component. The significance of the well-studied cases of satellite planes arises not only from their spatial alignment but also from their strong associated kinematic correlations. If satellites reside in a co-rotating structure, a distinct rotational signal will remain detectable from spectroscopic line-of-sight velocities even at intermediate inclinations, analogous to rotation curves in spiral galaxies. Combined with morphological classification, these velocities further help determine which candidate dwarf galaxies around a distant host are indeed likely satellite galaxies. Current and future facilities, including MUSE at the VLT, Euclid, the ELT, and proposed instruments like the WST, will be able to provide a large number of candidate satellite systems, with their 2D positions and velocities. Exploiting these incomplete but statistically significant datasets will require the development of new methods to estimate the true fraction of planes of satellites.

An important issue for TDGs as a potential formation scenario for planes of satellites is the stellar population of these objects. If they formed in the same event out of the material of the tidal tails, these dwarfs should share similar star formation histories and a chemistry consistent with their origin in pre-processed material of a more massive host galaxy. Currently, for the dwarf galaxies around the MW and Andromeda, where excellent measurements of these properties are available, there seems to be no common history or chemistry between the dwarfs [880, 881]. So, even if MOND can explain the occurrence (and frequency) of planes of satellites, it will suffer from a *TDG sibling problem*: the TDGs – i.e. the siblings which have formed from the same parental material – need to evolve differently to explain the observed diversity in these properties. It should be noted that this TDG sibling problem is not exclusive to MOND, but applies to the TDG hypothesis in any framework. Furthermore, the TDG scenario may not account for all observed planes of satellites. For instance, it is unlikely that the highly flattened and rotating system described by [882] consists of TDGs, given that the central binary appears too low in mass and its mutual orbit too tight to have generated them. In the MOND context, the past MW-M31 encounter could be the main culprit for the formation of planes around both galaxies of the Local Group: in the case where the encounter happens early enough, the “pre-processed” material could be almost primordial and allow the different TDGs to evolve independently, but it is not clear at all whether such an early encounter can produce the correct orientation and dynamics of the planes [340].

On the simulation side (see Sect. 6.3.1), MOND simulations have simulated galaxy encounter events and the formation of tidal debris, as well as spots where TDGs might form [323, 333, 340, 863, 883]. However, these structures were not evolved over several Gyr, nor was the formation of the TDGs resolved. Yet, there is a clear need to perform such simulations. They will further tell whether such TDGs can survive their initial star formation event and its feedback, form in sufficient number and with sufficient masses to be comparable to observed satellite dwarf galaxies, and are dynamically stable and can turn into long-lived dwarf galaxies, as there might be gravitational influences of the host galaxy and its bar which might de-stabilize the TDGs along their orbits, as well as the EFE, which might disrupt the TDGs in the first place. We note that TDGs have been shown to be very stable over a Hubble time in the Newtonian framework [829, 884], such that they can be expected to be stable in the MOND context, even in the presence of the EFE, given the increased gravitational acceleration.

## 3.2 Galaxy clusters

**Contributors:** Elena Asencio, Antonaldo Diaferio, Stefano Ettori, Benoit Famaey, Jonathan Freundlich, Michael Hilker, Tobias Mistele, Marcel Pawlowski, Tom Richtler, Yong Tian

### 3.2.1 General remarks

The failure of MOND to predict the observed gravitational acceleration within the central regions of galaxy clusters from observed baryons only is probably the most long-standing challenge for the paradigm (see Sect. 1.1.4 and Sect. 1.1.8). Conversely, it can also be considered as a very specific prediction of MOND that more baryonic mass still needs to be found within clusters, or as a very useful guide for theoretical model-building of the potential fundamental theory underpinning the MOND paradigm.

The *slope* of the baryonic mass vs. temperature (or velocity) relation predicted by MOND in galaxy clusters [305] is consistent with the data, but not its normalization. MOND slightly underpredicts the temperature (or velocity). If we phrase this discrepancy in terms of velocity, the observed baryons account for about 80% of the observed velocity in MOND, which corresponds to a discrepancy of a factor of two in mass [83, 84, 112, 114, 169, 295–299, 302, 885]. This mismatch is most striking in the intermediate regime between low and high acceleration conditions, associated to the regions around a few hundred kpc [e.g., 84, 112, 114, 169, 298, 299, 302], as can be seen in Fig. 30 in terms of the RAR. In these regions, missing mass is observationally needed in ND, as shown in Fig. 31, but the acceleration is still slightly larger than $a_0$, meaning that MOND does not predict any significant boost to Newtonian gravity. Hence, the discrepancy in these regions is much larger than a factor of two. Said otherwise, the residual missing mass in MOND is essentially concentrated in the central parts of galaxy clusters, followed by a sharp cut-off. Moreover constraints from interacting clusters (such as the Bullet cluster) indicate that this residual missing mass to behave in a collisionless fashion. A detailed discussion on the possible nature of this residual missing mass in the MOND context is given in Sect. 3.3.

In the outskirts of galaxy clusters, some data also tend to indicate that the gravitational acceleration could fall more sharply than predicted by MOND. This potential tension is observationally much less clear than the one in the central regions due to the need of extrapolating the gas mass profiles at large radii [114], as well as the possibility of hydrostatic bias when the hot gas is used to trace the gravitational acceleration [169]. Clearly, the outskirts of galaxy clusters needs further observational scrutiny. In case the discrepancy at large radii will be confirmed, it could potentially be explained away in some relativistic versions of MOND that induce oscillations of the gravitational field implying a sharp drop of the acceleration at large radii [886].

### 3.2.2 Virialized clusters

In the central regions of galaxy clusters, a few hundred kpc from the center, gravitational accelerations generally exceed $a_0$ by up to an order of magnitude. This puts these regions in the Newtonian regime, where MOND does not predict any enhancement of the gravitational field. However, empirical data from X-ray gas temperature profiles, galaxy kinematics, and SGL consistently indicate the need for an additional missing mass, which would correspond to non-baryonic DM in the $\Lambda$CDM framework and should constitute a residual missing mass in MOND [169, 298, 302]. Recent studies indicate that this missing mass apparently tracks rather well the hot gas distribution in the central regions, followed by a sharp cut-off. Another question is whether the shape of the RAR at low accelerations in the outskirts of clusters falls below the MOND expectation:

this tension apparently becomes milder when taking into account the EFE [169] but the question remains open. Let us now review prospects to continue to observationally probe the distribution of both the central core of residual missing mass and the acceleration in the outskirts.

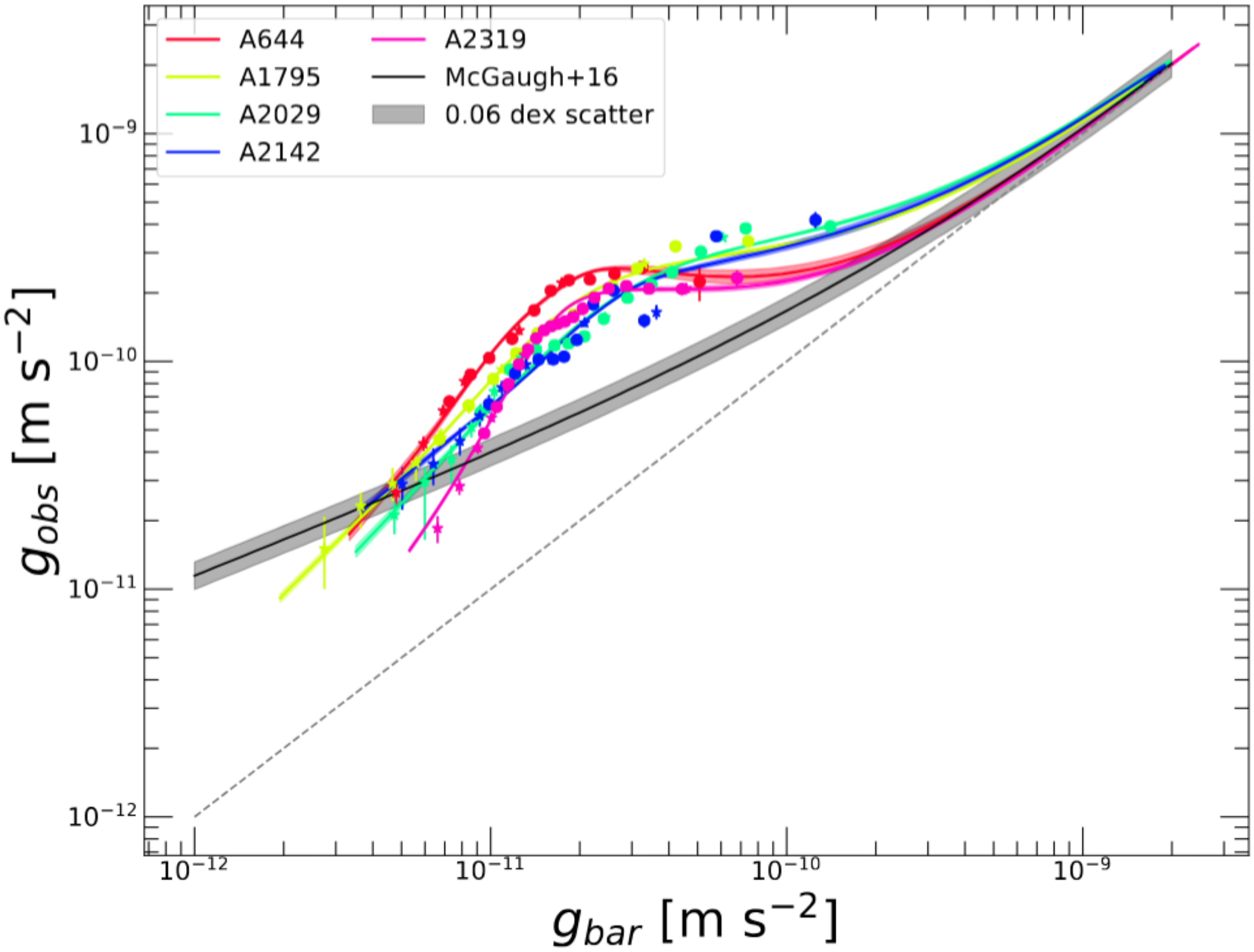

**Figure 30:** The RAR for X-COP galaxy clusters [887]. The colored curves are fits obtained with a $\Lambda$CDM model (baryons+Einasto halo). The black curve and shaded area show the RAR for disk galaxies [56, 107] and the associated 0.06 dex scatter. The dashed line indicates the one-to-one relation. A similar result was obtained using galaxy kinematics [115]. Reproduced from Ref. [112].

**Hydrostatic equilibrium.** A galaxy cluster's gravitational field can be probed by assuming its gravity is in hydrostatic equilibrium with the hot, optically thin ICM, which is the dominant baryonic component. This plasma emits X-rays through Bremsstrahlung and produces a signal in mm bands through inverse Compton scattering of CMB photons by high-energy electrons, resolved as the Sunyaev-Zeldovich effect. Assuming spherical symmetry, we have

$$a(r) = -\frac{1}{\rho_{\rm gas}(r)} \frac{dP_{\rm gas}(r)}{dr}, \tag{58}$$

where $a$ is the gravitational acceleration, $P_{\rm gas}$ the gas pressure, and $\rho_{\rm gas}$ the gas volume density. For an ideal gas,

$$P_{\rm gas}(r) = \frac{k_{\rm B}}{\kappa m_{\rm p}} \rho_{\rm gas}(r) T_{\rm gas}(r), \tag{59}$$

where $k_{\rm B}$ is Boltzmann's constant, $m_{\rm p}$ the proton mass, and $\kappa$ the mean atomic weight of the gas that depends on its chemical composition ($\kappa = 0.6$ for fully ionised gas with solar abundances).

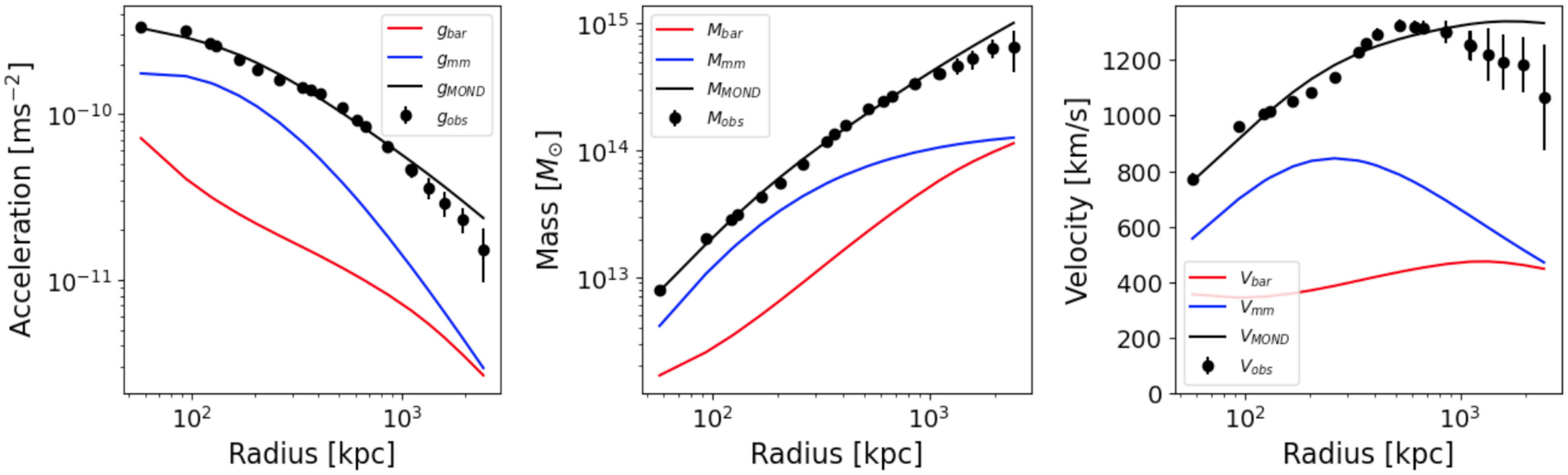

**Figure 31:** Acceleration (left panel), enclosed mass (middle panel), and circular velocity (right panel) profiles of the X-COP galaxy cluster A1795. The black line shows the MOND best-fit results, including the contribution of visible baryons (red line) and a missing mass component (blue line), with a basic modeling of the EFE. In this case, the missing-to-visible mass ratio ($M_{\mathrm{mm}}/M_{\mathrm{bar}}$) is $\sim 5$ at $\sim 200$ kpc but decreases to $\sim 1$ at large radii. Reproduced from Ref. [169].

To constrain the cluster's potential, the gas density and temperature radial profiles are derived directly from X-ray observations, and the gas pressure is reconstructed from the Sunyaev-Zeldovich signal but requires high-accuracy measurements. This is necessary to model them properly and evaluate their first derivative appearing in Eq. (58). Current X-ray data (from the NASA mission Chandra and the ESA mission XMM-Newton) cover routinely the plasma emission on arcsec scales well above the cluster's core and, in a few cases, out to the virial radius. Sunyaev-Zeldovich profiles extend to a few megaparsecs ($\sim 1.5 - 2$ times the virial radius), but with lower spatial resolution (from $\sim 7$ arcmin in Planck to one arcmin in SPT and 15 arcsec with NIKA-2). The combination of these datasets allows us to probe the thermodynamic state of the gas, and to estimate the total gas mass, which constitutes more than 80% of the total observed baryon budget (essentially gas and stars in galaxies; see [112]), with an accuracy of a few per cent.

Challenges for X-ray observations are to probe more efficiently (i.e. with a reasonable amount of exposure time) the following aspects: (1) the level of clumpiness, substructures and dynamical state of the gas, (2) the presence of cold plasma in the core, where the cooling is expected to be a dominant effect, and (3) the physical conditions of the extremely low-density regions in cluster outskirts, where the Coulomb collision time of electrons and protons becomes longer than the age of the Universe and accretion of material from the field is still occurring, preferentially not isotropically but along filaments. To these purposes, new instruments are planned, such as the ESA L-mission NewAthena [888]. Some instruments are already operating with enhanced capabilities, improving, for instance, the spectral resolution from the hundreds of electron-volts (typical of detectors like charge-coupled devices) to about 4 eV, as achieved by the calorimeter Resolve on board the Japanese-US satellite XRISM. The latter is delivering unprecedented results on the amount of gas turbulence and bulk motions in the inner regions for a few massive nearby objects, quantifying the level of non-thermal pressure support which biases the reconstructed hydrostatic mass to lower values [889]. Quantifying this hydrostatic bias is crucial.

**Gravitational lensing.** Another way to probe the gravitational potential around galaxy clusters is gravitational lensing (see Sect. 2.4 for a general introduction to lensing in the context of MOND).

An advantage of gravitational lensing is that no assumptions of dynamical equilibrium are required. The cores of galaxy clusters, typically within a few hundred kpc, can be probed using strong lensing, while the outskirts, beyond a few hundred kpc, can be probed using weak gravitational lensing. One observes the distortion and magnification of background sources and, from that, one infers information about the mass distribution of the galaxy cluster (in the context of MOND, “mass” includes both baryonic and phantom mass and is a measure of the total gravitational potential). There are two main quantities that are typically inferred in this way: Maps of 2D projected surface mass density (“kappa maps”), which can be obtained without having to assume any symmetry, and 3D deprojected mass profiles, which can be obtained under the assumption of spherical symmetry (see Eq. (57) with $M(r) = g_{\rm obs}(r)r^2/G$). Importantly, both can be measured in a non-parametric way, i.e. without assuming a specific mass profile. One practical limitation, especially at large cluster-centric distances, is that lensing is sensitive to all mass along the line of sight, including contributions from the local environment and the intervening large-scale structure. In MOND, the EFE may further complicate the interpretation of observations at large distances. Wide-area surveys such as KiDS, DES, and HSC cover a significant fraction of the sky and provide weak-lensing data for a large number of clusters, while targeted observations using instruments such as HST and JWST provide deep data for individual objects. In the future, surveys using instruments such as Euclid, Rubin, and RST will greatly increase the numbers of available cluster lenses and background sources (which will provide better statistics), and they will allow to probe a larger number of clusters at high redshift ($z > 1$).

**Kinematics of cluster galaxies.** One can model the kinematics of the cluster using its member galaxies as dynamical tracers [890]. This is typically done by applying the Jeans equation in spherical symmetry, as implemented in tools such as MG-MAMPOSSt [891, 892] or GravSphere [115], but see also [893]. However, adopting the Jeans equation introduces the mass-anisotropy degeneracy and the need to assume a parametric form for the profile of the velocity anisotropy parameter $\beta(r)$. Using multiple different tracers of the gravitational potential may partially lift this degeneracy [e.g., 894], making spectroscopic surveys of galaxies within the cluster complementary to X-ray and lensing analyses. On a related note, it is not necessarily true that relativistic theories of MOND would necessarily yield the same result from lensing and dynamics; there might be a “gravitational slip” in such theories, where the gravitational field governing non-relativistic kinematics diverges from the spatial curvature deflecting photons. The weak-lensing and rotation curves data for galaxies tend to indicate that there is no deviation, the MOND prediction being well recovered from lensing data out to much larger radii than what rotation curves can probe [60]. However, in a case where the residual missing mass of MOND might be related to some new DoF in parent relativistic theories, this does not guarantee a similar result in galaxy clusters. Making combined analyses of X-ray data, spectroscopic surveys of cluster galaxies and gravitational lensing to quantify whether the inferred dynamical masses truly coincide is therefore an important prospect. Let us note that a small difference in the Newtonian context could in principle be strongly amplified in the MOND context, leading to relative differences of inferred residual missing mass that could become truly substantial.

**Prospects for studying the cluster-BCG connection.** Central galaxies in galaxy clusters provide alternative probes for measuring the potential well. The dynamics of central galaxies must be different from isolated galaxies, because the tracer populations of GCs and PNe with radial orbits communicate with the entire cluster. Therefore, tracers at large radii are needed, where the tracer surface densities are low. A few hundred GC velocities are required to move beyond ideal Jeans dynamical models with only one uniform tracer population. The integrated galaxy light can be used for dynamical information out to typically 20 kpc (see Sect. 2.3). For relatively nearby clusters (Fornax, Virgo, Hydra I, Centaurus), it has been possible to measure velocities of GCs and PNe out to radii of 150 kpc [for Fornax see, e.g. 638, 653, 895]. The capability to constrain the potential depends in these cases crucially on the number of probes available, and even more so when higher moments of the velocities should be considered to detect deviations from isotropy. Numbers higher than a few hundreds are available only for NGC 1399 (Fornax) and M87 (Virgo). The combined analysis of the rising velocity dispersion of stars and GCs around the central galaxy in the Hydra I cluster, NGC 3311, has shown that the velocity dispersion can be boosted by kinematical sub-structure while the lower envelope of the velocity dispersion profile is consistent with a MOND model [896]. The instrumental requirements for doing more detailed studies do not exist at the moment due to limitations in sensitivity, areal coverage, and the multiplexing capabilities of current instruments (see Tab. 7 in Sect. 2.3 for more detailed characteristics of future instruments, mainly at the VLT and the forthcoming ELT). But even the limited data suggest that the estimated mass profiles grow much more rapid than naively expected from Jeans modelling of MONDian phantom halos, which is also supported by lensing analyses of more distant galaxy clusters [114, 302].

### 3.2.3 The clusters’ outskirts

In the cluster outer regions, where the gravitational acceleration drops below $a_0$, the missing mass problem might be alleviated [169]. But this apparent improvement could be amplified until it becomes a new problem. If the inferred enclosed mass of the cluster at large radii becomes equivalent to its baryonic mass, then combining this with the residual missing mass in the central parts would lead to the inference of “negative phantom mass” in the outskirts unless the EFE is particularly strong [169]. This might perhaps be accommodated in a theoretical extension of classical MOND where the residual missing mass would actually be additional “phantom mass” internal to the parent theory [886], but it would make much less sense if the residual missing mass is real matter, in the form of cold gas clouds for instance.

However, estimating the amount of baryonic mass generating the Newtonian acceleration $a_N$ in these outer regions is difficult because the X-ray surface brightness of the hot gas generally drops below the sensitivity of current X-ray telescopes (though one can obtain constraints at large radii by stacking many clusters using wide-area X-ray surveys such as the eROSITA all-sky survey [897]). Only planned missions, like NewAthena [888], or technologically very challenging solutions, such as the Cosmic Web Explorer [898], will be able to resolve and characterize the entire emission from gas hotter than $T > 10^6$ K up to radii comparable to $R_{200}$ (as defined in the $\Lambda$CDM context) and beyond. Similarly, probing the individual galaxy motions in the cluster outskirts is quite demanding. Spectroscopic surveys require large survey areas on the sky: the size of these areas decreases with the cluster distance, but the required exposure time proportionally increases. With current observing facilities, clusters at redshift in the range $z \sim 0.1 - 0.3$ provide the best trade-off between cluster distance and exposure time to probe the outer region of clusters out to a few times $R_{200}$ with a few hundreds galaxy spectra per cluster [899, 900]. The outskirts of clusters usually show a rather complex dynamics, with inhomogeneous distributions of galaxies, falling groups and filamentary structures [901–904]. Recent algorithms can effectively identify these structures [905, 906]. This identification is crucial for appropriate modeling of the MOND expectations, because these regions are out of equilibrium and the EFE due to the surrounding structure might not be negligible. The complications due to the inhomogeneous distribution of galaxies can be alleviated by stacking clusters. The best approach is to stack clusters with similar proper size and estimated mass [899], rather than adopting normalizations in terms of $R_{200}$ and $M_{200}$, because the latter approach would be $\Lambda$CDM-based, and also prone to introduce systematic errors that are difficult to handle. The stacking procedure was already shown to be effective at constraining different MG models [907–909].

The outer regions are unlikely to be in dynamical equilibrium, however, so the Jeans analysis would be inappropriate. Two independent methods do not rely on dynamical equilibrium: the caustic method and gravitational lensing. The two methods are affected by different systematic errors at large radii: in gravitational lensing, key issues are the correct estimate of the redshift distribution of the background source galaxies and the separation between foreground, background and cluster galaxies [910], whereas the caustic technique is mostly affected by projection effects and poor sampling [911–913]. Nevertheless, when compared with each other, the two methods usually return consistent results to within $\sim 30\%$ around the virial radius [914, 915]. Combining kinematics and weak lensing information can further improve the mass estimate by 10-30% [916]. The caustic method still includes information on the velocity anisotropy $\beta(r)$, but its correct modeling is not crucial; indeed the combination of the caustic technique with the lensing signal can constrain $\beta$ [916]. Weak-lensing observations can also probe radii beyond the virial radius without having to assume dynamical or hydrostatic equilibrium. Non-parametric deprojection techniques allow to infer mass profiles in a model-independent way [78, 114].

At large radii, numerical simulations in a $\Lambda$CDM context find a steep drop in density corresponding to accreting collisionless matter reaching its apocenter after first infall. The radius where this occurs is called the splashback radius. In principle, a related feature should also exist in MOND due to the collisionless galaxies, though, depending on how it is probed, it may be weaker because there is no collisionless DM component. The position, its shape, and its relative strength in different probes (such as galaxy number densities or weak lensing shear) can in principle distinguish between different models of DM and MOND. The predictions in MOND will be be model-dependent and will have to be theoretically worked out for any model of interest, either (semi-)analytically or with the help of numerical simulations. Measurement prospects improve with data from surveys from instruments such as Euclid or Rubin.

### 3.2.4 Interacting clusters

Beyond individual systems, galaxy clusters are frequently observed as dynamic groups of interacting subclusters. Among these, the Bullet Cluster (1E 0657558, shown Fig. 32), which is a system formed by two colliding subclusters at redshift $z = 0.296$ [917], represents one of the most debated challenges to MOND. In this system, the hot, X-ray-emitting plasma is distributed across two peaks separated by a projected distance of $\sim 300$ kpc. One peak displays a prominent bow shock, indicating a collision with the main plasma peak approximately 100 Myr prior to the currently observed state. Crucially, the galaxy concentrations and the weak gravitational lensing peaks, where most of the cluster's mass should be, coincide with one another but are offset from the plasma, appearing further towards the periphery at a separation of $\sim 700$ kpc [359]. This indicates that the galaxies were not slowed down by the shock, as expected for a collisionless system, and it is consistent with a system where the mass budget is dominated by collisionless DM following the galaxy distribution.

In MOND, it is generally expected that the phantom mass density will not trace the baryonic density. Indeed, the phantom density around a disk galaxy becomes spherical at large radii, and most of the phantom mass resides where baryons do not. In specific three-peak configurations, it is possible, for a given lensing potential, that the two outer baryonic density peaks in MOND would lie more inward than their phantom counterparts [300]. However, a relativistic theory reducing to AQUAL or QUMOND in the quasi-static limit is not sufficient on its own to account for the Bullet Cluster lensing mass [918]. After some debate, recent results [303, 304] now fully agree with each other that the amount of residual missing mass in this cluster is indeed no different from that in virialized clusters of similar mass, namely a global ratio of lensing mass over baryonic mass of about $\sim 2$. The residual missing mass is indeed centered on the galaxy concentrations [303, 304, 918], which would be consistent with it being composed of unseen baryons in the form of gas clouds, or some form of hot non-baryonic DM. In this regard, the challenge that the Bullet Cluster poses to MOND is not any different from the missing mass problem that had already been identified for the galaxy cluster scale. This problem and its possible solutions are discussed in Sect. 3.3.

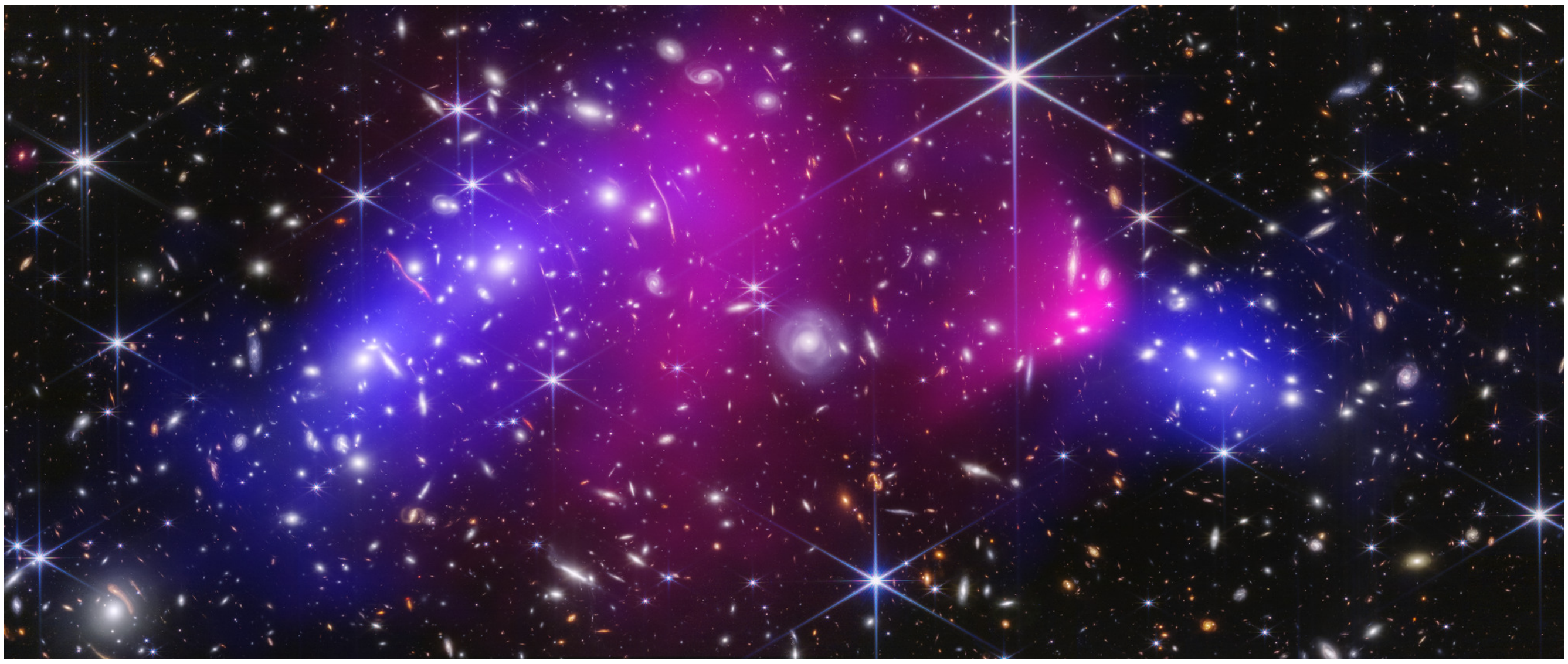

**Figure 32:** Central regions of the Bullet Cluster, as seen by JWST in the NIR light (background image), Chandra X-ray observatory in the hot X-rays (pink), and gravitational lensing (blue). Credits: NASA, ESA, CSA, STScI, CXC; Science: James Jee (Yonsei University, UC Davis), Sangjun Cha (Yonsei University), Kyle Finner (Caltech/IPAC).

Another striking property about the Bullet Cluster is the high infall velocity of its two subclusters ($V_{\rm infall} \approx 3000$ km s$^{-1}$) given the large mass of this object in the ΛCDM framework ($M_{200} \approx 1.6 \times 10^{15}~M_{\odot}$). Such a combination of high mass and high velocity is atypical for cosmological structures [361, 919]; under standard energy equipartition processes, massive structures generally lose kinetic energy through interactions with lower-mass objects, leading to a trend where the most massive systems exhibit lower relative velocities. Based on ΛCDM simulations, Kraljic & Sarkar [361] estimated that only 0.1 objects like the Bullet Cluster at $z < 0.3$ should exist across the entire sky. Given that the cluster was identified with a survey area covering only 5.5% of the sky [920], Asencio et al. (2021) [217] evaluate the probability of such a detection at approximately $5 \times 10^{-3}$, hence identifying the Bullet Cluster as an outlier in the ΛCDM framework. Other objects equally or more extreme than the Bullet Cluster have already been found, the most well-known example being the El Gordo galaxy cluster. El Gordo has similar properties to the Bullet Cluster – that is, it is an interacting galaxy cluster with $V_{\rm infall} \approx 3000$ km s$^{-1}$ [921] and $M_{200} \approx 2 \times 10^{15}\ M_\odot$ [922]. Since it is at a higher redshift $z = 0.87$ [923], it appears even more atypical than the Bullet Cluster. Asencio et al. [342] notably estimated the likelihood of finding an object like El Gordo in the survey area in which it was discovered to be around $7 \times 10^{-8}$ in the $\Lambda$CDM framework. Other galaxy clusters whose properties appear similarly atypical in the $\Lambda$CDM framework include A1758 at $z = 0.279$ with $M_{200} \approx 3 \times 10^{15}\ M_\odot$ [924], MACS J1149.5+2223 at $z = 0.544$ with $M_{500} \approx 1 \times 10^{15}\ M_\odot$ [925], PLCKG214.6+37.0 at$z \approx 0.47$ with $M_{200} \approx 1 \times 10^{15}\ M_\odot$ [926]. Together, these examples highlight a possible challenge for $\Lambda$CDM, although it has also been argued that the occurrence of Bullet Cluster-like systems may not be as low as claimed [927, 928]. To rigorously evaluate this tension, characterizing the statistical distribution of collision velocities as a function of mass, $N(v|M)$, is crucial. While $\Lambda$CDM predictions for $N(v|M)$ are increasingly well-calibrated through large-volume, high-resolution $N$-body simulations, analogous predictions in MOND are currently hindered by the lack of full cosmological hydrodynamical simulations. Even though MOND cosmological models are still under development (see Sect. 6), some approximations tend to indicate that MONDian gravity may lead to the formation of more massive structures with higher peculiar velocities [343, 929], although there is a clear risk that it produces too many massive structures under such approximations. An exciting prospect is to simulate the formation and collision of galaxy clusters in a MOND cosmological framework (such those from AeST and Khronon theories) to check whether it is possible to explain the existence and properties of the observed massive colliding clusters.

## 3.3 Nature of the mass discrepancy

**Contributors:** Françoise Combes, Antonaldo Diaferio, Stefano Ettori, Benoit Famaey, Jonathan Freundlich, Federico Lelli, Tobias Mistele, Amel Durakovic, Hosein Haghi, Akram Hasani Zonoozi

### 3.3.1 General constraints on the missing mass

As discussed in the previous section, while MOND can greatly reduce the mass discrepancy in the outer regions of galaxy clusters, it cannot explain it away in the central parts. A residual discrepancy remains. The possible ways out for MOND are of two types: either (i) this discrepancy indicates that the weak-field limit of the fundamental parent theory is more subtle than classical MOND theories as currently formulated, i.e., that MOND is an incomplete paradigm, or (ii) it could be taken as a MOND prediction for more, yet undetected, matter (either baryonic or non-baryonic) to be found within the central regions of galaxy clusters. If one follows the second possibility and assumes that the discrepancy is due to undetected “missing matter”, then this residual missing mass needs to satisfy the following empirical constraints:

- At the scale of the whole cluster, it must be of the same order of magnitude as the total observed baryonic mass [e.g., 78, 84, 114, 169, 296, 298, 302], which consists of hot gas in the ICM for about 90%, and of stars and ISM gas in galaxies for the remaining 10%. Thus, it seems improbable that the missing mass is due to a wrong weighting of cluster galaxies because they should be $10 - 20$ times more massive than commonly estimated, which would invalidate most MOND results on galaxy scales (but see also [356]).

- It must be more centrally concentrated than the ICM but less concentrated than the BCG, being actually predominant at $\sim 200 - 300$ kpc from the cluster center [e.g., 84, 169, 302]. For example, a cored density profile with a sharp cutoff at large radii (outer slope steeper than $-3.5$) provides satisfactory results [169, 302]. The discrepancy cannot be explained with a global rescaling of the baryonic content [169], but it can be rather well parametrized as a simple rescaling of the observed ICM content in the central parts, followed by a sharp cut-off [302].

- It must be non-collisional, so it segregates from the hot gas during the collision of two galaxy clusters, such as the Bullet Cluster [300, 359, 918]. Thus, some form of diffuse gas (in addition to the usual ICM) is not a viable possibility.

In the following, we describe several possibilities for the nature of this hypothetical missing mass.

### 3.3.2 Baryonic missing mass

Any cosmological model with standard Big-Bang nucleosynthesis (fixing the baryons-to-photons ratio) and a standard interpretation of the CMB radiation (providing $\Omega_\gamma$) has $\Omega_{\rm b} \simeq 0.05$. Considering this cosmological baryon density, the observed baryonic content of collapsed structures (galaxies, galaxy groups, and galaxy clusters) corresponds to only 10% to 25% (at most) of $\Omega_{\rm b}$ [930], leading, in any paradigm, to a large amount of “missing baryons”. Figure 33 shows a compilation of observational measures of the baryon census in the nearby Universe by Ref. [931]. The common interpretation is that the missing baryons are in the form of a diffuse warm-hot intergalactic medium (WHIM) with $T \simeq 10^5 - 10^8$ K, which comprise both the circum-galactic medium (CGM) of individual galaxies and the more extended IGM in-between galaxies. However, the precise amount of observed baryons in the WHIM is very uncertain [931, 932], leaving a lot of room for additional yet-undetected baryons in galaxy clusters, where only about 5% of $\Omega_{\rm b}$ would be needed to explain away the MOND discrepancy. The possibility of missing baryons in galaxy clusters is generally not considered in a $\Lambda$CDM cosmology because galaxy clusters are the only structures in which the observed baryon fraction ($M/M_{200}$) is approximately comparable to $\Omega_{\rm b}/\Omega_{\rm DM}$, as expected [72]. In a MOND cosmology, instead, nothing prevents a substantial amount of the missing baryons to be located in galaxy clusters, possibly in a cold phase ($T \lesssim 10^4$ K). If these missing baryons really exist in galaxy clusters, they would represent a major problem for $\Lambda$CDM because they would lead to the bizarre result that $M/M_{200} > \Omega_{\rm b}/\Omega_{\rm DM}$. In the following, we discuss three possible specific forms for these potential missing baryons in galaxy clusters, which are not mutually exclusive and may coexist at the same time.

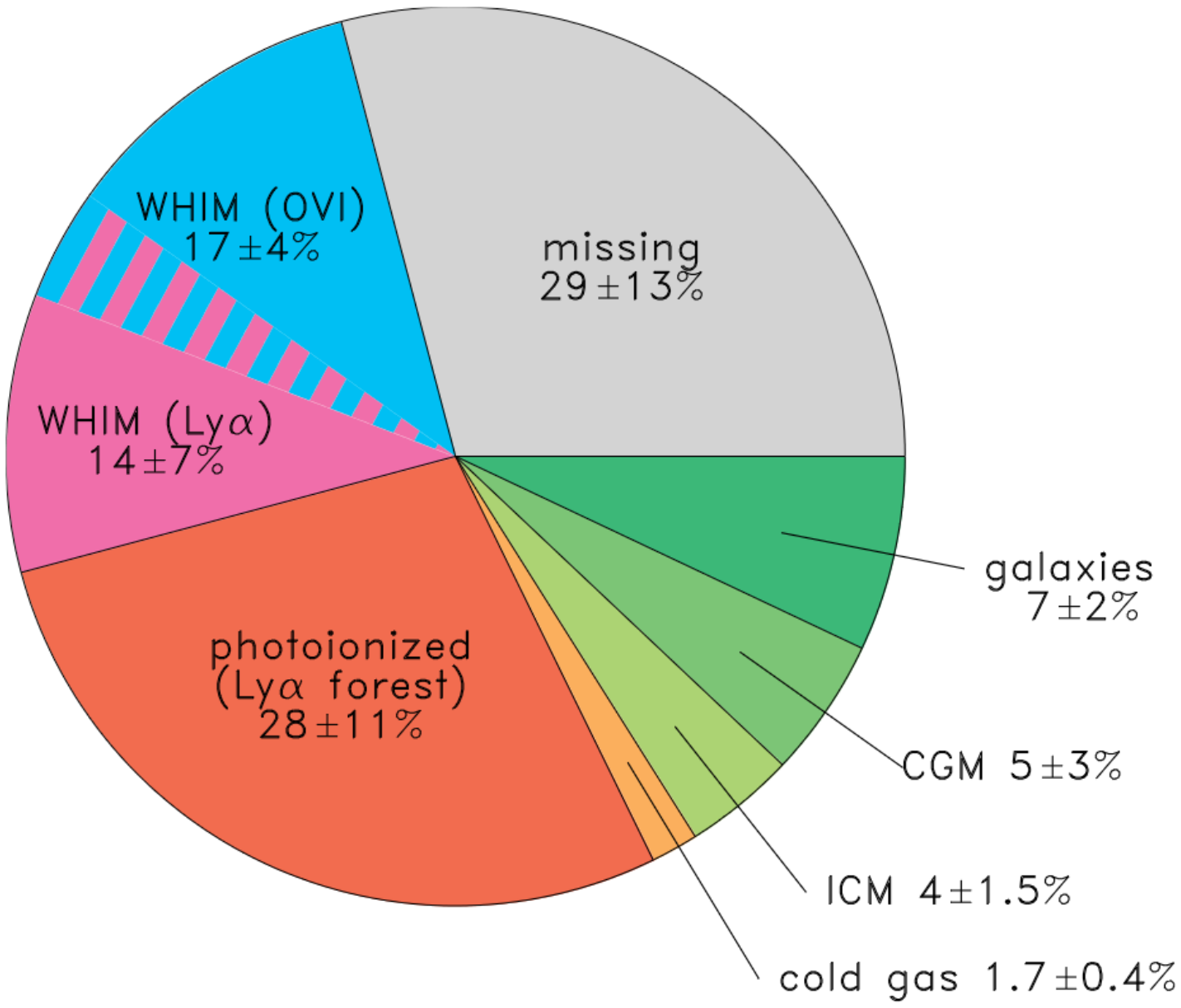

**Figure 33:** Compilation of observational measurements of the baryon census in the low-redshift Universe, where $\sim$30% of the baryons are missing. Even assuming that the IGM harbors enough baryons to account for the missing baryonic fraction (see, e.g., [932]), observational uncertainties remain substantial enough to accommodate a residual mass in galaxy clusters of the same order of magnitude as the ICM ($\sim$4%). Reproduced from Ref. [931].

**(i) Cold atomic gas clouds.** To maintain the inferred collisionless behavior required by colliding systems like the Bullet Cluster, a viable candidate for the missing mass would be a population of dense, compact clouds of cold gas. Composed primarily of atomic hydrogen, these clouds would be embedded within the ICM but they would never have collapsed into stars or galaxies [85, 169]. Such clouds would need to be high in number but fill a tiny fraction of the cluster volume. For example, if they have masses of about $10^4$ $\mathrm{M}_\odot$, one would need about $10^{10}$ of them within the inner $\sim$500 kpc of galaxy clusters to fully resolve the mass discrepancy. This is comparable to the number of stars in a typical galaxy but spread over a $\sim 10^5$ larger volume. This scenario raises both theoretical questions and observational challenges.

From a theoretical point of view, we should understand how such clouds may form, stabilize, and interact with the hot ICM. Interestingly, the existence and survival of HI clouds in the ICM is predicted by cosmological simulations in a $\Lambda$CDM context [933]. An important prospect is to readdress this question with more specific simulations in a MOND context, but it is already intriguing that simulations with a rather standard hydrodynamical modeling form long-lived gas clouds in the ICM. Furthermore, the presence of these compact clouds may provide a solution to the long-standing “cooling flow” problem in galaxy clusters [934]. Unlike Active Galactic Nucleus (AGN) feedback, which is time-dependent and direction-dependent [935], a population of compact clouds would serve as a large reservoir of kinetic energy that can continuously and isotropically heat the ICM via cloud-ICM dynamical friction [85]. Detailed hydrodynamical simulations in a MOND context are needed to investigate this possibility in detail.

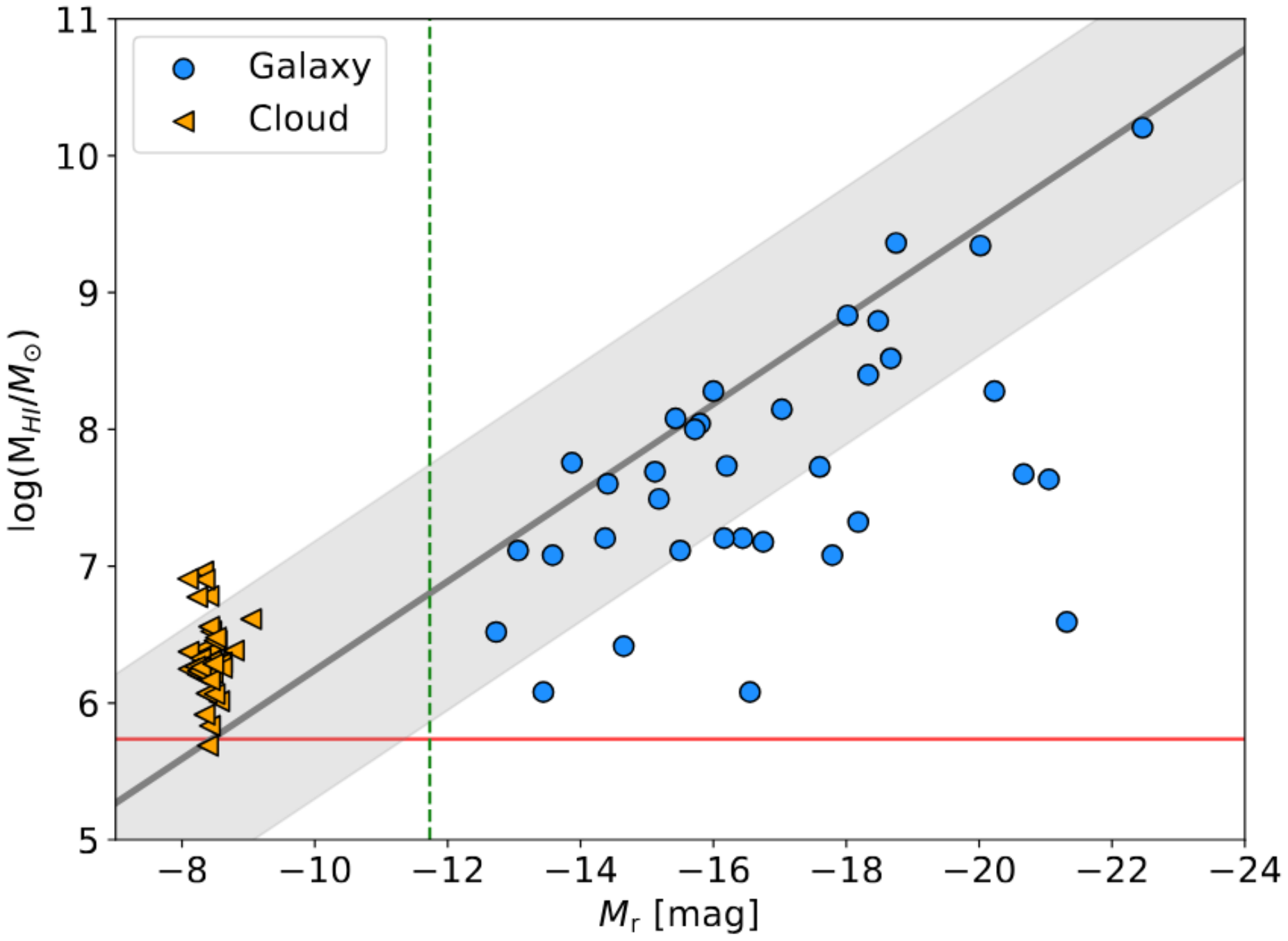

**Figure 34:** HI mass versus $r$-band magnitude for the deepest observations currently available in the nearby Fornax cluster [936], uncovering a population of HI clouds with masses $\sim 10^6\ M_\odot$ and no optical counterpart. Galaxies detected in both HI and optical light are shown as blue-filled circles, HI clouds are shown as orange left-pointing arrows corresponding to the $5\sigma$ upper limits of the $r$-band magnitude. The gray line with its shaded region represents the relation found for typical star-forming, gas-rich, field galaxies in the Canes Venatici volume [937]; the horizontal red line highlights the detection limit of the HI observations. Reproduced from Ref. [938].

From the observational point of view, these HI clouds must be less massive than $(0.5-1) \times 10^6$ $\mathrm{M}_\odot$, which is the point-source sensitivity of the deepest HI surveys available for the nearest galaxy clusters [936, 939]. Interestingly, HI clouds with no optical counterparts have already been detected in the Fornax cluster [938], as shown in Fig. 34, as well as in the Local Group [940]. While the total mass of these free-floating HI clouds remains orders of magnitude too low to resolve the MOND mass discrepancy, they may represent the “tip of the iceberg” because the majority of such gas clouds could lie below the current detection limits. Even if individual clouds remain unresolved, their combined signal may produce a detectable surface brightness when smoothed over large physical scales. In the near future, the SKA-Mid telescope will allow pushing down the HI point-mass sensitivity by another order of magnitude, so we may be able to detect HI clouds with masses of $\sim (0.5-1) \times 10^5\ \mathrm{M}_\odot$. Given that we do not know the mass distribution of these hypothetical HI gas clouds, it is unclear whether new surveys with SKA-Mid will be sufficient to clarify the situation. Detecting these clouds in absorption will be even more difficult – if not impossible – because they are expected to have small radii, leading to small sky covering factors and extremely small probabilities (of the order of 1 in a billion) of laying in front of a strong emitting source. Indeed, assuming that the cold gas clouds are in pressure equilibrium with the hot ICM, they are expected to have radii smaller than $\sim$50 pc for gas at $T \simeq 10^4$ K, and even smaller at lower temperatures [169]. Small area and volume covering factors are also inferred by assuming that the cooling rate of the ICM is balanced by the kinetic heating rate from the clouds [85]. Indirect detections of cold HI gas clouds may come from studying the properties of giant Ly$\alpha$ nebulae of ionized gas, illuminated by a central AGN. For example, a study of Ly$\alpha$ nebulae around massive quasar-host galaxies at $z \simeq 3$, which are presumably the progenitors of present-day BCGs, find that the cold gas occupies $\lesssim 1\%$ of the volume but is about as massive as the hot gas [941].

**(ii) Cold molecular gas clouds.** Cold molecular hydrogen clouds represent another viable candidate for the missing mass. At temperatures between 10 and 30 K, these symmetric molecules are essentially invisible because they lack a permanent dipole moment and cannot radiate [435]. They can only emit via weak quadrupole transitions, but since the first excited state sits 512 K above the ground state (corresponding to the $J = 2-0$ S(0) line at 28$\mu$m), it remains unpopulated in such cold environments. Cold molecular clouds in galaxies are generally traced by the CO molecule, which is the most abundant after $H_2$ ($CO/H_2 \sim 10^{-4}$), but it is a poor tracer in metal-poor regions where carbon and oxygen abundances are low. Extrapolating the exponential decline in both metallicity and stellar surface density toward larger radii, it is thus possible to conceive that galaxy outskirts and the surrounding ICM harbor vast quantities of invisible cold molecular gas, at least comparable to the amount of atomic gas (HI) reservoir. This cold molecular gas component would likely exhibit a highly clumpy and fragmented structure driven by its self-gravity. Being nearly in isothermal equilibrium with the 3 K CMB, it would organize into a hierarchical fractal structure of dimension $D < 2$ from scales of a few Astronomical Units (AU) up to the 100 pc scales typical of giant molecular clouds [942]. The surface filling factor of these molecular gas clouds would be less than 1%, and the associated collisional time scales would be paradoxically shorter than the collapse time at each scale, due to the aggregated fractal structure, resulting in a statistically dynamical equilibrium that effectively prevents the gravitational collapse required for star formation. We note that adding such a component to the outer parts of galaxies and not just to the ICM may require lowering the value of $a_0$ to reproduce observed rotation curves [105].

The amount of cold molecular gas is expected to be even more significant at high redshift, given the observed increase in molecular gas fraction within galaxies [545]. As galaxy clusters collapse at $z > 2$ and undergo cluster collisions and mergers, the molecular component undergoes a complex thermal cycle, where it is partially heated while the remainder persists or cools and re-fragments. A fraction of this gas is locally detectable in cool-core clusters, where some of the hot gas cools down and flows towards the center to fuel the supermassive BH of the central BCG while AGN feedback ejects metal-rich gas across 100 kpc scales [935]. The long-sustained cycle of supermassive BH fueling and feedback from the BCG provides an extended reservoir of metal-enriched cold molecular gas that continuously survives and reforms in the multiphase ICM. In nearby galaxy clusters, such as the prototypical Perseus, $10^{10} - 10^{11}\ M_\odot$ of molecular gas has been detected through CO emission around the BCG, at 10 kpc scales [943–945]. It is therefore possible to extrapolate much larger quantities at cluster scales. To fully resolve the mass discrepancy, the required amount of cold molecular gas would need to be $\sim 10^{14}\, M_\odot$ within $\sim 500$ kpc in a typical rich cluster. The molecular clouds could typically have roughly a Jupiter mass ($\sim 10^{-3}\, M_\odot$) and a radius of a few AU, at temperatures near $\sim 3 - 10$ K. These numbers would imply $\sim 10^{17}$ individual clouds in a typical rich cluster, yet with a sky covering factor of only $\sim 10^{-4}$ in the core. Moving at cluster velocity dispersions ($\sim 1000$ km s$^{-1}$), the kinetic energy reservoir of these clouds in the core alone exceeds the thermal energy of the hot gas by more than an order of magnitude, providing a natural and long-lived heating source against radiative cooling, as explained by Milgrom [85]. Observationally, these $H_2$ clouds would be nearly impossible to detect directly but could in principle be detected through transient X-ray flashes from individual collisions or through gravitational microlensing of multiply-imaged quasars behind cluster cores.

**(iii) Stellar remnants:** MOND-independent studies have noted that galaxy clusters may have additional mass in the form of stellar remnants (e.g., BHs, neutron stars, nebulae, and so on) [946]. The reason is that the metallicity of the ICM in high-mass galaxy clusters is too high to be explained by the currently visible stellar population. This is known as the missing metal conundrum [947]. A possible explanation is that early populations of high-mass stars produced most of the metals in their respective galaxy clusters. These early populations may no longer be visible in galaxy clusters, but stellar remnants should still contribute to the total mass budget of these systems. However, to fully explain the MOND discrepancy in galaxy clusters, one would need a truly exceptional population of stellar remnants that is $10-20$ times more massive than the present-day stellar populations. Moreover, when considering the actual distribution of the residual missing mass, highly concentrated in the core of clusters but *not* following the BCG profile, one realizes that it would need to locally outweigh the ICM (in the central few hundred kpc) by almost an order of magnitude. Stellar masses would then need to be locally enhanced by an incredible factor of $\sim 100$.

Some studies (see e.g. [356, 427]) suggest that replacing the canonical IMF with the physically motivated IGIMF, which varies with star formation rate and metallicity, and predicts that massive elliptical galaxies formed with top-heavy IMFs, yields stellar mass-to-light ratios that are 46 times higher than those obtained with a standard IMF.

This substantially increases the estimated cluster baryonic mass but, again, would make it challenging to explain the detailed profile of the residual missing mass, which does *not* follow the central BCG concentration [169, 302]. Nevertheless, detailed studies of the populations of X-ray binaries and/or pulsars in galaxy clusters may shed new light on this issue. The possibility of localizing GWs from the mergers of BHs and neutron stars may also clarify whether galaxy clusters possess an anomalous population of stellar remnants. Beyond stellar remnants, it has also been suggested in [948] that yet undetected LSB galaxies such as UDGs may contribute to the missing mass in galaxy clusters.

**Recent results regarding the missing mass in galaxy clusters.** In the core of galaxy clusters, recent evidence of the improved modeling of the XMM-RGS spectra with intrinsic absorption suggests that *hidden* cold material associated with the cooling flow is deposited with a rate ranging between 1–5 $M_{\odot}$ yr$^{-1}$ in elliptical galaxies to 10–20 $M_{\odot}$ yr$^{-1}$ in Brightest Group Galaxies, to 20–100 $M_{\odot}$ yr$^{-1}$ in BCGs, and up to more than 1000 $M_{\odot}$ yr$^{-1}$ in unique distant clusters [934]. Moreover, the issue of the claimed soft X-ray/extreme ultraviolet soft excess detected in the central regions (and in some cases out to the virial radius) of a few clusters, including Coma, remains unresolved. The origin of this excess can be either due to emission from filaments along the line of sight or a manifestation of a population of relativistic electrons that induces inverse-Compton interactions with the CMB photons [949, 950]. In the outskirts, the mounting evidence of filamentary accretion of gas around massive halos (see e.g. the regions around the Fornax cluster and the A3391/95 complex as mapped with eROSITA [951, 952]) points towards the presence of material not isotropically distributed beyond 1-2 Mpc, which needs to be better characterized to reconstruct the EFE more properly. A further test for the role of the EFE can be to evaluate it in a dense environment for which a detailed mass distribution is known, such as for some known nearby galaxy super-clusters, with the Shapley supercluster being a paradigmatic case [953, 954].

### 3.3.3 Non-baryonic hot dark matter

As described in Sect. 1.1, the main advantage of the MOND paradigm is to naturally explain the well-established, remarkable regularities in galaxy dynamics, *not necessarily* to get rid of non-baryonic DM, although that is obviously an aesthetic bonus. Thus, it is sensible to consider the possibility of non-baryonic DM in galaxy clusters. For example, it was originally proposed that the missing mass may be due to standard (active) neutrinos with a mass of about 2 eV, which was consistent with the experimental upper limit available at the time. Such neutrinos would collapse on galaxy cluster scales with roughly the right density from the Tremaine-Gunn limit [84, 918, 955], but be too hot to collapse on smaller scales, so all the classic MOND results in galaxies would be preserved. This possibility is now ruled out by the KATRIN experiment, since the upper limit on the effective electron neutrino mass is $m_\nu < 0.45$ eV at 90% confidence level [956]. Let us note that the cosmological limits within the $\Lambda$CDM cosmological model are *much* tighter than that, as the sum of the three neutrino masses must be smaller than 0.072 eV at 95% confidence [957]. Thus, the possibility of discovering a higher mass of active neutrinos in the lab still remains a tantalizing possibility that would necessarily imply a cosmological paradigm shift. Such massive active neutrinos could then still ease the residual missing mass problem of MOND in galaxy clusters, i.e., imply less baryonic missing mass to explain away the discrepancy, perhaps in combination with missing baryons.

In any case, the MOND paradigm is not intrinsically incompatible with the existence of cosmologically relevant hot non-baryonic DM, such as *sterile* neutrinos with masses of $\sim 1-10$ eV. In the standard context, sterile neutrinos are good candidates for warm-cold DM, depending on their mass. Their decay would produce a sharp monochromatic X-ray line at half the particle's rest-mass energy. A candidate line at 3.55 keV was reported in stacked cluster and M31 spectra [958, 959], but has not been confirmed by subsequent observations [960, 961]. The current (XRISM/Resolve) and future (X-IFU/NewAthena) generations of high-resolution X-ray spectrometers will provide the energy resolution needed to either detect or definitively rule out such a decaying DM signature. In the MOND context, the non-baryonic DM needed in clusters should be much lighter and hotter than that, at the mass scale of a few eV for a fermion. The proposal of hot dark matter (HDM) in the form of sterile neutrinos has been studied in detail both in terms of their potential contribution to the residual missing mass of galaxy clusters and for their cosmological relevance [929, 962–967]. One of the main practical advantage of such an idea was that it allowed in principle a “consistent” cosmology (not quite, but at least a realistic ansatz) in which simulations of structure formation could be run. This has sometimes been called the $\nu$HDM cosmology ($\nu$ referring here both to neutrinos and to the IF of MOND). Simulations within this framework have allowed to actually rule it out, by systematically overproduce massive structures at all redshifts [e.g., 929, 965, 967]. While it could be qualitatively argued that this problem might be mitigated if we reside in a local underdensity, this remains speculative and considerably diminishes the appeal of such models. A more promising avenue may be to explore the cosmological consequences of relativistic realisations of MOND directly (see Sect. 5), and in this context some form of HDM could still, in principle, constitute a significant fraction of the matter density of the order of $\Omega_b$. To explain away the missing mass in galaxy clusters, only 5% of the HDM should have collapsed in ‘cluster HDM halos’. One prospect is to simulate this in the context of AeST [239] or Khronon [240] cosmology (see Sect. 5.4 and Sect. 6.3). This would be applicable to any form of very light fermionic thermal relic or more generally any form of HDM.

### 3.3.4 Beyond the standard MOND predictions

Relativistic extensions of MOND and gravitational theories encompassing MOND in weak-field quasi-static situations, in particular the AeST or Khronon theory, *do* predict deviations from the algebraic MOND relation at large distances, even in spherically symmetric and isolated systems. In the particular case of the quasi-static weak-field limit of AeST and Khronon theory this takes the form of an oscillating gravitational force, typically on Mpc scales. The details of these oscillations depend both on a model parameter and a per-system boundary condition. This is particularly relevant to the possibility of a gravitational field decreasing *faster* than MOND in the outskirts of clusters, which however is less well established. But, in principle, the first upwards-bending phase of such oscillations may also explain the missing mass in galaxy clusters. The theoretical predictions still need to be worked out and compared to observations in detail. This effect is hard to estimate reliably and may require numerical simulations. One of the main challenges of such a solution to the residual missing mass problem of MOND would be to explain the observations of interacting clusters such as the Bullet Cluster. It is one thing to potentially allow for a peak in the central regions of clusters at equilibrium, but it is another one to predict that such peaks would be located further out from the main peaks of the baryonic mass in interacting clusters. To account for those offset peaks, the only plausible route would likely be to invoke the fact that the subclusters are moving at about 1% of the speed of light, meaning the system is not strictly in the quasi-static limit. In a multifield theory, baryons and field perturbations might not propagate at the same speed. Even so, reproducing the detailed lensing map of the Bullet Cluster, while maintaining the correct fraction of residual missing mass, could still be quite challenging.

Another example of deviations from the algebraic MOND relation are models where $a_0$ depends on the value of the gravitational potential (not its gradient) [399], which could be translated into a dependence on the scalar field in a multi-field theory. These models would benefit from being quantitatively re-evaluated with the latest observational data, also making sure not to disagree with the latest galaxy-scale observations at large radii from weak lensing, which complicates the matter. As stated earlier, none of these frameworks would necessarily be mutually exclusive with missing baryons hidden in galaxy clusters or with some form of HDM.

A last intriguing point to mention is that the velocity dispersion profiles of UDGs in rich clusters appear to be in full agreement with isolated MOND predictions [609], but not in groups [e.g., 290], which could mean that the EFE is screened precisely where the residual missing mass appears. Note, however, that another possibility involves a scenario where UDGs in rich clusters are, in fact, out-of-equilibrium objects on their first infall onto the cluster [158].

The solution may actually be a non-trivial combination of all the possibilities mentioned in this section, with a possible deviation from classical MOND on cluster scales, combined with some form of HDM (active neutrinos, sterile neutrinos, light thermal relics) and missing baryons hidden in clusters (atomic gas clouds, molecular gas clouds, stellar remnants). The prospects here are mostly theoretical and on the simulations side, exploring the vast parameter space at hand.

# 4 Tests on Small Scales

**Coordinators:** Harry Desmond & Benoit Famaey

## 4.1 MOND at small-scales

**Contributors:** Xavier Hernandez, Harry Desmond, Jan Pflamm-Altenburg, Will Sutherland, Kyu-Hyun Chae, Paul Visser

### 4.1.1 Pros and cons of MOND tests at small scales

The original focus for MOND was *primarily* to explain galactic dynamics[13] without the need to invoke any unobserved DM component [7]. For many years, subsequent developments centered upon exploring further possible gravitational anomalies at galactic scales and above, and upon understanding galactic dynamics. For example, although the classic review of Ref. [12] includes a significant discussion of the Solar System and a brief discussion of GC outskirts, it does not present small-scale tests of MOND as on-par with galactic ones (and does not mention wide binaries as a major observational probe of the low-acceleration regime). More recently, it has been increasingly recognized that low acceleration systems at small scales are also abundant and would furnish independent tests on MOND, providing complementary constraints from those appearing at galactic scales. An early attempt in this direction was [968] looking at the outskirts of GCs with the aim of probing the low-acceleration regime in systems far smaller than galaxies.

Furthermore, the limits on the local density of DM coming from analysis of the MW vertical stellar kinematics, of only about $0.01\mathrm{M}_{\odot}\ \mathrm{pc}^{-3}$ [e.g., 969], imply that for systems below pc scales with masses of order $1M_{\odot}$, in the DM context, any allowed DM component would be a negligible fraction of the baryonic mass of the system. Thus, gravitational anomalies at small scales have in principle the potential to be discriminating between “missing mass” and “modified dynamics”. However, given that the exact consequences of the EFE in MOND depend on the underlying theory (see Sect. 1.2), any small scale gravity test undertaken within the Galactic disk or the Solar Neighborhood (where the EFE is non-negligible and typically higher than $a_0$), i.e. the regions where the most high quality *Gaia* data are available, will *not* be a test of the primary predictions of MOND (namely the deep-MOND ones). This necessarily implies a lower degree of certainty than for galactic systems. Given the current lack of a complete underlying theoretical framework for MOND, the final MOND prediction is harder to pin down: it depends on the details of the transition function (if such a concept truly exists at all in the underlying theory) and of the EFE, as well as on any variation of these with dynamical parameters.

Related to the above point, we are generally moving from the static, cylindrically symmetric potentials of the galactic case to more complex symmetries, e.g., the case of highly eccentric wide binaries where the internal potential becomes time-dependent and variations in the relevance of the EFE will appear with regard to the time-dependent angle between the line joining both stars and the direction to the Galactic center. For these reasons, it is often the case that the approach has been simply to try to determine if there is evidence for any gravitational anomaly with respect to the much simpler Newtonian predictions, leaving for later studies the comparison to more complicated and uncertain detailed MOND predictions.

[13] The initial MOND trilogy considered much beyond rotation curves: vertical motions and the Freeman and Fish laws for disks, elliptical galaxies, binary galaxies, galaxy groups and clusters, the Virgo infall, and even solar system constraints.

In this introductory sub-section, we present again the classical EFE (already described in Sect. 1), as expected to apply to Solar Neighborhood MOND predictions. The following sub-sections summarize a range of small-scale gravitational tests, starting from the Solar System (where the EFE will again be a central issue, Sect. 4.2), then following up with Wide Binaries (Sect. 4.3), and ultimately searching for potential MOND signatures in star clusters (Sect. 4.4).

### 4.1.2 The external-field effect at the Solar neighborhood

The EFE has been described in detail in Sect. 1. Small-scale dynamical systems probe the regime in which internal gravitational accelerations can fall below the MOND scale $a_0$, while the external gravitational field acting on the system is observationally well characterized, at least on average. In MG formulations of MOND, the total gravitational field $\boldsymbol{g}$ is determined by a non-linear field equation rather than by superposition of internal and external sources (see Sec. 1.2). Consequently, the internal dynamics of a subsystem depends not only on its own mass distribution but also on the external acceleration $\boldsymbol{g}_{\rm e}$ acting on its center of mass. This phenomenon (the EFE) is a generic prediction of MOND arising from the non-linear dependence of $\boldsymbol{g}$ on the Newtonian field $\boldsymbol{g}_{\rm N}$. However, its exact consequences on the dynamics are theory-dependent. The rest of this section will mostly refer to its consequences in AQUAL and QUMOND, but it is important to keep in mind that these are not primary predictions. In general, the EFE leads to a breakdown of the strong equivalence principle, though not the Einstein equivalence principle or the weak equivalence principle. Any discussion of Solar System dynamics, wide binaries, or star clusters in MOND must take the EFE into account, unless there is a specific mechanism to avoid the EFE in a specific theory. In this subsection we use $g_{\rm N,e}$ for the Newtonian external field that enters the QUMOND notation and the IF arguments; the corresponding MOND external field is denoted $g_{\rm e}$ only when the actual physical acceleration is meant.

In the absence of an external field, the DML is defined by the condition $g_{\rm N} \ll a_0$, which implies (see Sect. 1) $g \simeq \sqrt{g_{\rm N} a_0}$, leading to flat circular velocity curves and a logarithmically divergent gravitational potential. Under these idealized conditions, very low-density systems would be far more tightly bound than in Newtonian gravity: for instance, the characteristic velocity dispersion of a spherical system of mass $M$ and half-light radius $R$ would scale as $(GMa_0)^{1/4}$ rather than $(GM/R)^{1/2}$. However, for any realistic small-scale system embedded in the MW potential, the external Newtonian field $g_{\rm N,e}$ generated by the Galaxy modifies this behavior (see also Sect. 1.1 and 1.2). When $g_{\rm N,e}$ dominates over the internal Newtonian field $g_{\rm N,i} = GM/R^2$, the IF $\nu(g_{\rm N}/a_0)$ saturates at

$$\nu_{\rm e} \equiv \nu(g_{\rm N,e}/a_0), \tag{60}$$

and the internal dynamics enter the *quasi-Newtonian regime*

$$g_i \simeq \nu_{\rm e}\, g_{\rm N,i}, \tag{61}$$

removing the DML divergence and restoring an inverse-square force law with an effective gravitational constant which is larger than G. In this regime, internal motions behave as if Newtonian gravity holds with an effective gravitational constant $G_{\rm eff} = \nu_{\rm e} G$. Therefore, MOND does *not* generically predict large boosts to internal binding on small scales at the Solar Neighborhood; the magnitude of the effect depends critically on the ratio $g_{\rm N,i}/g_{\rm N,e}$. If considering only its averaged effect on the magnitude of the gravitational acceleration, several formulae can be used, under different assumptions, to evaluate it [609, 707]. For instance, within QUMOND, the one-dimensional expression of Ref. [12, Eq. (59)] applies when the internal and external fields are aligned, whereas Eqs. (29) and (30) of Ref. [609] correspond respectively to an average over spherical shells and to the case where the two fields are perpendicular; a more complete set of cases is tabulated in Table 1 of Ref. [707]. However, these one-dimensional approximations are only approximations precisely because the EFE also induces an angular dependence on the internal gravitational potential. In the specific case of QUMOND [36], for a point mass $M$ embedded in a dominant external field, the potential at $r \to \infty$ (far zone expansion) is [14]:

$$\Phi(r, \theta) = -\frac{GM\nu_{\rm e}}{r} \left(1 + \frac{K_{\rm e}}{2} \sin^2 \theta\right) + \mathcal{O}(r^{-2}), \tag{62}$$

where $\theta$ is the angle with respect to $\boldsymbol{g}_{\rm N,e}$ and

$$K_{\rm e} \equiv \left.\frac{\partial \ln \nu}{\partial \ln g_{\rm N}}\right|_{g_{\rm N}=g_{\rm N,e}}. \tag{63}$$

Because $K_{\rm e} < 0$ in the transition regime, the potential well deepens slightly along the external field direction and becomes shallower in the perpendicular direction. This induces a quadrupolar contribution to the internal force field, implying that MOND predicts not only modified binding energies but also orientation-dependent internal accelerations, which can manifest in asymmetric tidal tails, orientation-dependent evaporation, and small systematic deviations from spherical symmetry in loosely bound systems. In addition to this effect of the far zone expansion valid in the outskirts of EFE-dominated systems, the near zone expansion also implies a quadrupolar distortion of the potential in the inner Solar System. In that case the system is not in the low-binding-energy regime, but the external Galactic field induces a small quadrupolar perturbation to the Newtonian potential acting on the planets. This would lead to anomalous accelerations of order $\sim 10^{-4} a_0$ at the orbit of Saturn, implying a supplementary precession of the planetary orbits, together with slow drifts in eccentricity and mean anomaly [154]; of these it is the precession that the tracking data effectively constrain, the mean-anomaly signature being largely reabsorbed by the global ephemeris fit and the eccentricity drift negligible. The resulting deviation of the Earth–Saturn one-way range reaches a few hundred metres over the $\sim$10–20-year Cassini arc [155]. Such effects provide one of the principal channels through which Solar System dynamics can constrain MOND as we will see in the next subsection. Note that all of this refers to AQUAL and QUMOND, hence, and that the consequences of the EFE described here do *not* necessarily apply to other MOND theories, particularly MI variants.

Wide binaries are systems in the low binding energy regime probing the far zone expansion, where $g_{\rm N,i}$ falls below $a_0$ while $g_{\rm N,e}$ from the Galaxy remains $\mathcal{O}(a_0)$. For a binary of total mass $M$ and separation $s$, the internal acceleration satisfies

$$g_{\rm N,i} = \frac{GM}{s^2} \lesssim a_0 \quad \Leftrightarrow \quad s \gtrsim 7\,{\rm kAU} \left(\frac{M}{M_\odot}\right)^{1/2} \tag{64}$$

where kAU are kilo-AU. However, because $g_{\rm N,e} \approx 1.8a_0$ near the Solar radius, such systems do not reach the deep isolated MOND regime. The expected acceleration lies between the Newtonian value and $\sqrt{g_{\rm N,i} a_0}$, with the enhancement depending on $s$, the system's Galactic position, and the orientation of the orbital plane relative to $\boldsymbol{g}_{\rm N,e}$. The resulting distribution of relative velocities at fixed projected separation therefore provides in principle a discriminating prediction that differs from both Newtonian gravity and from MOND without the EFE.

[14] See also Ref. [35, Eq. 32] for the AQUAL ($\mu$) formulation, whose far-zone quadrupole coefficient differs from the QUMOND one by $\sim$20–30% at the Solar external field (the two coincide only in the $K_{\rm e} \to 0$ limit).

Star clusters, on the other hand, span the full MOND transition. Open clusters in the Galactic disc show velocity dispersions consistent with the forced-Newtonian, quasi-Newtonian and DML regimes. Similarly, GCs are mostly in the Newtonian regime but outer-halo GCs can reach radii where $g_{\rm N,i}$ falls below both $a_0$ and the weak Galactic field. In these cases, velocity dispersions, tidal radii, and escape rates depend sensitively on $g_{\rm N,e}$, and the quadrupolar distortion in the potential can imprint morphological asymmetries in tidal features. Importantly, MOND does not predict universally inflated velocity dispersions in such clusters; the outcome depends on their orbits through the Galactic field and their instantaneous acceleration environment.

## 4.2 Solar System

**Contributors:** Harry Desmond, Benoit Famaey, Aurélien Hees, Paul Visser, Cezary Migaszewski, David Vokrouhlicky, Kate Brown

The positions of planets, moons and comets in the Solar System have been measured over hundreds of years, and modern radio-tracking data combined with century-old measurements allow very precise monitoring of the motion of Solar System objects. These detailed and long-term observations have provided a rich dataset to test gravitational theories. In particular, the (residual) rate of precession of the perihelion of Mercury was problematic in the context of Newtonian gravity. This small effect was ultimately explained by GR. Hence, finding today a deviation from GR in the Solar System could be a true smoking gun for MG.

### 4.2.1 Predictions from AQUAL and QUMOND

Within the Solar System, three types of effects can arise due to MOND as MG: (i) the direct MOND modification to the amplitude of the force, (ii) the Solar System non-sphericity, and (iii) the EFE due to the Galactic gravitational field. All three effects are related to the shape of the transition between the deep-MOND regime ($a \ll a_0$) and the Newtonian regime ($a \gg a_0$), parametrized by the IF of MOND.

Given current observational constraints, the effect of AQUAL or QUMOND on Solar System scales reduces to a global quadrupolar contribution generated by the EFE of the MW: indeed, the first effect (amplitude of the force) does exclude a large class of IFs but can also be made negligibly small for appropriate IFs, whilst the second effect (non-sphericity) is also much smaller than the EFE one for acceptable IFs. Relativistic, post-Newtonian (PN) corrections to this modeling would naturally depend on the specific relativistic formulation of the MOND theory, but as long as the theory asymptotes to QUMOND or AQUAL at scales relevant for the MW and the Solar System, such corrections should remain negligible compared to the modified Newtonian contribution, being relatively suppressed by $\mathcal{O}(GM_\odot/c^2R) \sim \mathcal{O}(10^{-8})$.

In the weak-field, NR limit relevant for planetary dynamics, most covariant MG theories developed to date do reduce to either AQUAL or QUMOND (see Sect. 1.2 and Sect. 5 for details). These are the “workhorses” classical theories of MOND. In QUMOND it is convenient to write $\boldsymbol{g} = -\boldsymbol{\nabla}\Phi$ with $\Phi = \Phi_{\rm N} + \Phi_{\rm p}$, where $\Phi_{\rm N}$ is the Newtonian potential obeying $\nabla^2\Phi_{\rm N} = 4\pi G\rho$, and $\Phi_{\rm p}$ obeys a Poisson equation sourced by an effective (“phantom”) density [398]:

$$\nabla^2\Phi_{\rm p} = 4\pi G\rho_{\rm p}, \qquad \rho_{\rm p} = \frac{1}{4\pi G}\boldsymbol{\nabla}\cdot\left[\left(\nu\left(\frac{|\boldsymbol{g}_{\mathbf{N}}|}{a_0}\right) - 1\right)\boldsymbol{\nabla}\Phi_{\rm N}\right], \tag{65}$$

with $\boldsymbol{g}_{\mathbf{N}} = -\boldsymbol{\nabla}\Phi_{\rm N}$, $a_0$ the MOND acceleration scale, and $\nu(y)$ the IF, where $y \equiv |\boldsymbol{g}_{\mathbf{N}}|/a_0$, with $\nu \to 1$ for $y \gg 1$ and $\nu \to y^{-1/2}$ for $y \ll 1$. Many IF families have been studied; a useful set (employed in recent joint Solar–System/galaxy analyses) is

$$\nu_n(y) = \left[\frac{1 + (1 + 4y^{-n})^{1/2}}{2}\right]^{1/n}, \tag{66a}$$

$$\nu_\delta(y) = \left(1 - e^{-y^{\delta/2}}\right)^{-1/\delta}, \tag{66b}$$

$$\nu_\gamma(y) = \left(1 - e^{-y^{\gamma/2}}\right)^{-1/\gamma} + \left(1 - \frac{1}{\gamma}\right)e^{-y^{\gamma/2}}. \tag{66c}$$

In Fig. 35, we display the phantom density $\rho_{\rm p}$ for the $\delta = \gamma = 1$ IF, i.e. the “RAR IF” used to fit the data in Refs. [56, 107]. This phantom density is computed using Eq. (65) in a configuration where the Sun and Jupiter both act as gravitational sources, but the Figure would be indistinguishable if only the Sun acted as an internal gravitational source. The Galactic center lies towards the right of the Figure. With this IF, the phantom density in the inner Solar System is essentially zero. It is effectively zero around the Sun, zero around Jupiter, and zero around Saturn. It is a common misconception that the details of the few-body dynamics in a MOND context could be at play in the inner Solar System. This is not the case, since the phantom density becomes non-negligible *only* at several hundreds of AU, and further becomes non-spherical with negative zones [398] only around the MOND radius. Let us now examine the three effects previously mentioned, with this $\delta = \gamma = 1$ IF (the RAR IF) as a prime example.

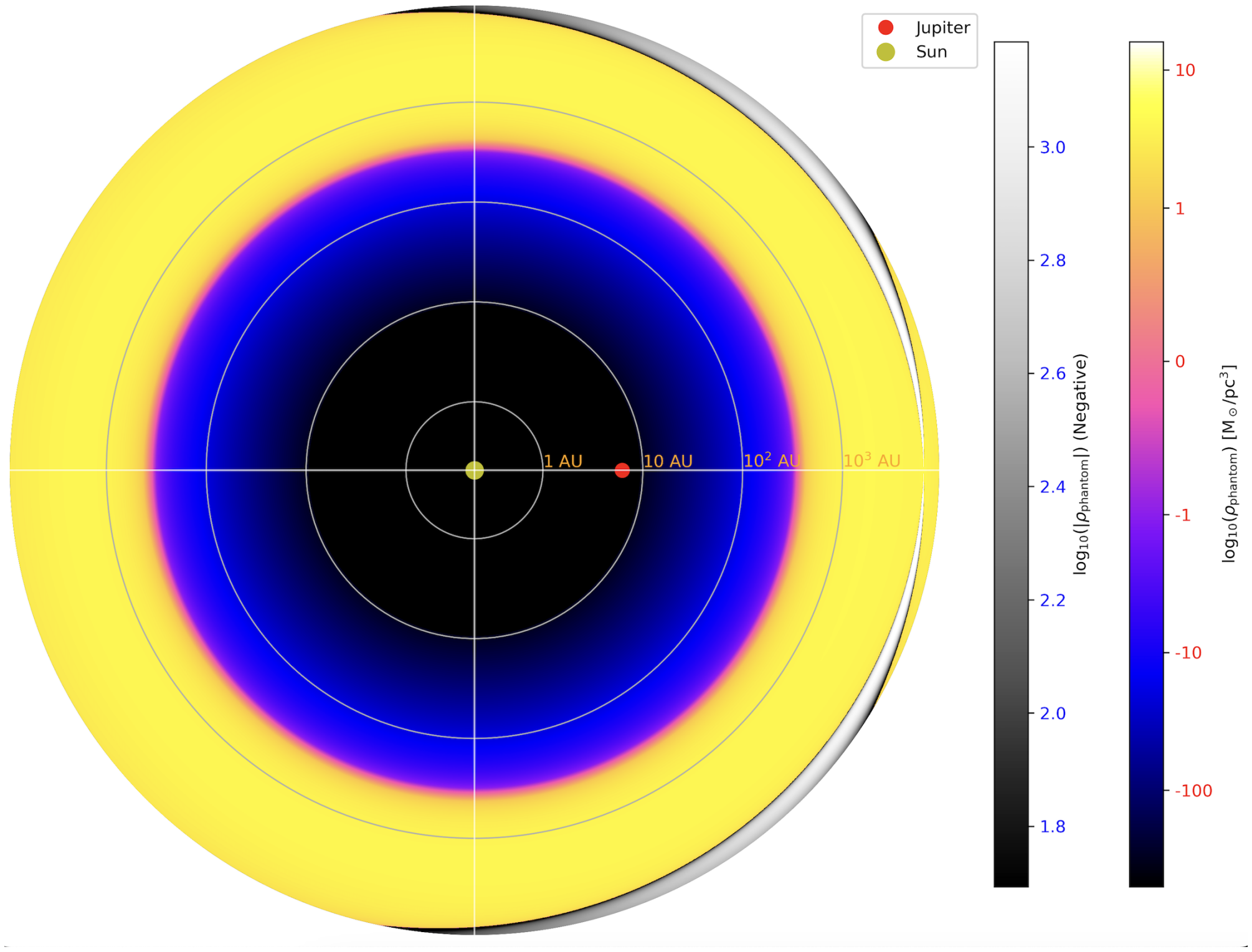

**Figure 35:** Distribution of the phantom density for the $\delta = \gamma = 1$ IF (the RAR IF), computed using Eq. (65) including both the Sun and Jupiter as sources. The Galactic Center direction is towards the right. All scales are logarithmic. Clearly, the phantom density is essentially zero within $\sim$100 AU and the QUMOND quadrupole is entirely related to the aspherical phantom density deposited at much larger distances. Reproduced from Ref. [155].

**Direct MOND modification to the acceleration amplitude:** This effect is generic (i.e., it belongs in principle to MI as well as MG), and is related to how fast the acceleration field transitions to the Newtonian one, *above* $a_0$. This is equivalent to quantifying the residual anomalous force at high accelerations. In the context of AQUAL and QUMOND, this effect is directly related to the local phantom density distribution. As can be seen in Fig. 35, the phantom density for the $\delta = 1$ RAR IF is essentially zero within 100 AU, and this effect is completely negligible. On the contrary, for the $n = 1$ ‘simple’ function, $\mu(x) = x/(1 + x)$ with $x \equiv g/a_0$, it would be non-zero and lead to a constant anomalous acceleration of $a_0$. Such an anomalous acceleration could have been useful to explain the old “Pioneer anomaly” but it can actually be straightforwardly ruled out in the Solar System. Such constraints are extensively discussed in Refs. [7], [970], [971], and [972].

**The phantom asphericity due to the Solar System asphericity:** The second effect pertains to the fact that the Solar System, including planets, is actually aspherical. In an aspherical system, even an isolated one, an anomalous quadrupolar contribution to the potential generically appears in MOND MG theories [411]. The effect arises because, even if the phantom density is effectively zero in the inner Solar System, the phantom mass distribution *beyond* the MOND radius is aspherical when the source also is, inducing a small quadrupolar correction. Again, if the IF approaches ND fast enough above $a_0$, the effect can be made hardly detectable in the inner Solar System, although it can never be exactly zero. For the $\delta = \gamma = 1$ IF, this effect is *seven* orders of magnitude below current observational limits.

**The phantom asphericity due to the EFE:** Finally, the non-sphericity of the phantom density, visible in the outer Solar System in Fig. 35 and related to the EFE, is the source of a quadrupole field [15] in the *inner* Solar System that acts as the main correction to ND in QUMOND (as in AQUAL). This quadrupole field is typically quantified by one parameter for its amplitude, denoted $Q_2$. Let us however note that, beyond this quadrupolar contribution, the flattened phantom density due to the EFE also gives rise to higher multipolar moments. These contributions relative to the quadrupole have been shown to scale as $(r/r_{\rm M})^{\ell-2}$, with $r_{\rm M} \equiv \sqrt{GM_\odot/a_0}$ the MOND radius, $\ell$ the index of the multipole, and $r$ the typical size of the system considered, here 10 to 20 AU for the major planets. For the inner Solar System dynamics, i.e. for $(r/r_{\rm M}) \leq 10^{-2}$, the $\ell = 3$ octupole contribution is therefore $\sim 100$ times smaller than the quadrupolar one and can also be safely neglected. However, when probing the effect of MOND on far trans-Neptunian objects or long period comets [355], one then probes more than just the quadrupole, and the octupole does play a role. This is discussed in more detail in, e.g., Refs. [153] and [154].

More quantitatively, in the inner Solar System, for IFs that approach the Newtonian regime sufficiently rapidly at high accelerations (unlike, e.g., the $n = 1$ ‘simple’ function), the local phantom density is negligible (see Fig. 35) and $\Phi_{\rm p}$ is locally harmonic. In a barycentric frame the leading non-vanishing multipole is then (in the inner Solar System) a trace-free quadrupole, so that the MOND correction as a function of position can be parameterized as

$$\Phi_{\rm p}(\boldsymbol{x}) \simeq -\frac{Q_2}{2} \left[ (\hat{\boldsymbol{e}} \cdot \boldsymbol{x})^2 - \frac{|\boldsymbol{x}|^2}{3} \right], \tag{67}$$

where $\boldsymbol{x}$ is the barycentric position vector, $\hat{\boldsymbol{e}}$ points towards the Galactic center (the direction of the external field), and $Q_2$ quantifies the quadrupole amplitude.[16] The anomalous acceleration is

$$\boldsymbol{g}_{\rm p} = -\boldsymbol{\nabla}\Phi_{\rm p} = Q_2 \left[ (\hat{\boldsymbol{e}} \cdot \boldsymbol{x})\, \hat{\boldsymbol{e}} - \frac{\boldsymbol{x}}{3} \right]. \tag{68}$$

It is worth stressing that this EFE-driven MONDian acceleration has exactly the same spatial structure as the Newtonian tidal field of a distant, point-like massive perturber (e.g. an unseen planet) lying in the direction of the Galactic centre: expanding the perturber's potential about the Sun yields, at leading order, precisely a trace-free quadrupole aligned with $\hat{\boldsymbol{e}}$, with $|Q_2| = 3GM_{\rm p}/D_{\rm p}^3$ for a perturber of mass $M_{\rm p}$ at distance $D_{\rm p}$. The Cassini constraint on $Q_2$ (Sect. 4.2.2) therefore translates directly into a bound on such a hypothetical perturber, and vice versa — with the caveat that the equivalence is exact only for a perturber towards the Galactic centre, whereas a real planet could lie in any direction.

[15] This quadrupole field obeys the Laplace equation, hence it is associated with *zero* phantom density locally.

[16] This form is equivalent to $\Phi_{\rm quad} = \frac{1}{2} Q_2 r^2 (3\cos^2\theta - 1)$ up to a convention for the trace-free piece.

The key theoretical point is that, for AQUAL/QUMOND-like MG theories, $Q_2$ is set mainly by the behavior of $\nu(y)$ in the *intermediate* regime around the Newtonian external field acting on the Sun (i.e. $y \sim |\boldsymbol{g}_{\textbf{N,ext}}|/a_0 = \mathcal{O}(1)$). This differs from Solar–System “residual” tests at $y \gg 1$: making $\nu(y) \to 1$ extremely rapidly at high $y$ can suppress anomalous forces in the inner Solar System, but does *not* in general erase the EFE quadrupole because the quadrupole is sourced by the non-spherical phantom density at distances of order the MOND radius, where the external and internal fields are comparable. In QUMOND one can write

$$Q_2 = -\frac{3a_0}{2r_{\rm M}}\, q = -\frac{3a_0^{3/2}}{2\sqrt{GM_\odot}}\, q, \tag{69}$$

where $q$ is a dimensionless integral depending only on the IF and on $e_N \equiv |\boldsymbol{g}_{\textbf{N,ext}}|/a_0$ [153, 154]. For IFs successful on galaxy rotation curves, the predicted magnitude is typically $|Q_2| \sim 10^{-26}\,\mathrm{s}^{-2}$, i.e., $|\boldsymbol{g}_{\rm p}| \sim 10^{-4}\, a_0$ at the position of Saturn.

A common theoretical simplification in computing the MOND prediction for $Q_2$ is to model the internal source as a spherically symmetric Sun. This has now been checked explicitly by including Jupiter in the QUMOND calculation of the quadrupole [155], see also Fig. 35. Because the quadrupole is sourced mainly by the phantom density at $\mathcal{O}(R_M)$ distances, where the Sun–Jupiter separation is tiny in MOND units, Jupiter's leading effect is to rescale the effective internal mass in $R_M$:

$$Q_2' \simeq Q_2 \sqrt{\frac{M_\odot}{M_\odot + M_{\rm Jup}}} = Q_2 (1+\beta)^{-1/2}, \qquad \beta \equiv \frac{M_{\rm Jup}}{M_\odot} \sim 10^{-3}, \tag{70}$$

implying $\Delta Q_2/Q_2 \simeq -\beta/2 \simeq -5 \times 10^{-4}$, i.e. a 0.05% effect, with further corrections suppressed by $\mathcal{O}(\beta w^2) \sim 10^{-9}$, where $w \equiv D_{\odot-\rm Jup}/r_{\rm M} \sim 7 \times 10^{-4}$. Thus, at current observational precision, the planetary contribution to the *theoretical* MOND prediction of $Q_2$ is negligible, and the inner Solar System signal is well captured by a single constant quadrupole aligned with the Galactic field. Higher multipoles from the EFE are also suppressed by powers of $R/R_M$ and are negligible for inner-planet dynamics (but not for trans-Neptunian objects or long-period comets). More generally, fully self-consistent MOND few-body calculations for star–multi-planet systems and Kuiper-belt objects in the Galactic field remain technically nontrivial because the non-linearity of AQUAL/QUMOND prevents a simple superposition of pairwise forces.

Finally, possible MOND effects in the inner Solar System in small regions where the combined gravitational field of the Sun and a planet vanishes have been discussed in Refs. [973, 974] and [18]. Such effects have been shown to be fully negligible in the additional presence of the Galactic external field, and for any IF satisfying the Cassini probe constraints [352].

### 4.2.2 Quadrupole moment from the Cassini probe

For IFs successful to predict the detailed shape of galaxy rotation curves, the predicted magnitude in AQUAL/QUMOND is typically $|Q_2| \simeq 10^{-26}\,\mathrm{s}^{-2}$. The most precise empirical constraint on $Q_2$ comes from radio tracking of the Cassini spacecraft, primarily through the long time series of Earth–Saturn ranging data. While first sensitivity estimates, based on the secular advance of the argument of perihelion of Saturn in the ephemerides of Ref. [975] and INPOP [972], were derived in Refs. [153, 154] — and are best regarded as sensitivity analyses rather than as constraints proper [976] — a first direct fit of planetary ephemerides based on the modified equations of motion, and using nine years of Cassini data, led to [350–352]

$$Q_2 = (3 \pm 3) \times 10^{-27}\,\mathrm{s}^{-2} \qquad (1\sigma), \tag{71}$$

while a recent update [155] has used the full dataset employed to build the latest JPL planetary and lunar Development Ephemeris series, the JPL DE440 ephemerides [977], extending the Cassini arc through August 2017, and crucially estimating $Q_2$ simultaneously with all other ephemeris parameters in the global DE440 fit. The constraint is

$$Q_2 = (1.6 \pm 1.8) \times 10^{-27}\,\mathrm{s}^{-2} \qquad (1\sigma), \tag{72}$$

an improvement of $\simeq 40\%$ in accuracy. The same analysis reports consistent null results when $Q_2$ is estimated from two independent Cassini subsets (2004–2012 and 2012–2017, each combined with the remaining DE440 data), with the larger uncertainties expected from the shorter arcs. A simple range-signal estimate indicates that a MOND-like value of $\sim 10^{-26}\,\mathrm{s}^{-2}$ would induce $\mathcal{O}(10^2\,\mathrm{m})$ deviations in the Earth–Saturn one-way range over the mission duration, far above the $\sim$few-metre post-fit residual level, underscoring the constraining power of Cassini in combination with the global ephemeris dataset.

**Interpretation and tension with galaxy data:** Because AQUAL and QUMOND make a non-zero prediction for $Q_2$, Eq. (72) can be interpreted as a sharp hypothesis test of AQUAL/QUMOND-like theories. This strengthened Cassini/DE440 constraint forces $\nu(y)$ to be extremely close to Newtonian at the Solar external field strength, implying very sharp transitions across $y \sim \mathcal{O}(1)$. In the MW, this $Q_2$ constraint in turn severely constrains the boost to the Galactic radial acceleration at the Sun to be less than 2% (at 95% confidence level) of the Newtonian baryonic acceleration [155], in extreme tension with even the most conservative estimates on such a boost from the MW rotation curve (at least 10%). This additionally leads to severe tension with the IF shapes favored by external-galaxy rotation-curve data (e.g., SPARC and the RAR [350]). With the updated $Q_2$ posterior, the inferred discrepancy between RAR-based IF constraints and the Solar–System quadrupole can reach the $\sim$ 3–15$\sigma$ level depending on the galaxy subset and mass-modelling assumptions (with the fiducial SPARC $M/L$ treatment yielding $\sim 15\sigma$). This strengthens earlier conclusions that standard MG formulations consistent with AQUAL/QUMOND are strongly disfavoured. There are however two caveats to this. First, the same analysis [350] found that bulge-free SPARC galaxies prefer significantly sharper $\nu(y)$ than the others, greatly mitigating the tension with the Solar System quadrupole (although even this subset is in $\gtrsim 3\sigma$ tension with the updated Cassini data). Second, the RAR analysis of [108], using MIGHTEE rather than SPARC, also found a sharper transition ($\delta \approx 4$) in little tension with Cassini. These imply that there may be systematics in the SPARC data that confound the clean kill that the RAR $\times$ Cassini measurements would otherwise seem to imply for MOND MG theories. However, the constraint on the MW rotation curve seems hard to escape.

The $Q_2$ constraint would also imply a negligible effect in wide binary systems when interpreted in the context of AQUAL or QUMOND. This does not mean that there is no deviation from Newton in the dynamics of wide binaries, but that such a deviation would conflict with QUMOND or AQUAL once the Solar System constraints are taken into account. Theoretical developments of new frameworks allowing, or not, for a $Q_2$ value below current limits, together, or not, with a deviation from Newton in wide binaries, are therefore important prospects at such scales.

**Addressing systematic issues:** A possible concern is that a quadrupolar acceleration at Saturn is comparable to accelerations induced by uncertainties in other fitted ephemeris parameters (e.g. $GM_\odot$ and outer-planet gravitational parameters), hence it is possible that a non-zero $Q_2$ could be “absorbed” by re-fitting these quantities. This concern is well founded in general: the quadrupole signature is not orthogonal to the ephemeris parameter manifold, and the DE440-based analysis explicitly notes that a large part of the raw $Q_2$ signature is reabsorbed in the fit due to correlations with other estimated parameters. The crucial methodological point, however, is that this does *not* invalidate the constraint, provided that $Q_2$ is estimated *simultaneously* with all relevant ephemeris parameters using the full data set. In that case, the reported uncertainty on $Q_2$ is already marginalized over these correlated directions. This directly addresses the most serious version of the criticism that one cannot take masses and orbital elements from a GR ephemeris solution and then “post-process” for $Q_2$ [976]; instead $Q_2$ must be included as a solve-for parameter in the global fit, as done in the DE440-based analysis. At the same time, strong correlations mean that the effective information on $Q_2$ can be a small difference between partially degenerate contributions. This can increase sensitivity to modeling details (data weighting, arc selection, noise correlations, nuisance parametrization) and motivates validation beyond internal covariance estimates. It is however largely addressed by showing consistency across independent Cassini subsets. Further dedicated end-to-end mock tests would be valuable to fully quantify robustness to correlations and possible remaining subtle systematics. Ideally, one would also want to test against a future independent Solar System experiment. Finally, let us also note that the presence of a “Planet IX” could also perturb the actual AQUAL/QUMOND prediction and make the constraint less strong.

Cassini constraints rely on radiometric tracking observables whose modeling includes relativistic corrections and light propagation (Shapiro delay). In the absence of a fully specified relativistic MOND theory, it is not guaranteed that the MOND correction $\Phi_p$ enters the space-time metric used for light propagation in the same way as in GR with an added potential. In practice, the development-ephemeris framework is based on a parametrized post-Newtonian (PPN) approximation and the quadrupole is incorporated directly into the equations of motion. PN corrections to this modeling would depend on the relativistic completion, but for any theory reducing to AQUAL/QUMOND in the relevant weak-field limit they are expected to be suppressed relative to the leading Newtonian-order quadrupole by $\mathcal{O}(GM_\odot/c^2R) \sim 10^{-8}$ and thus negligible at current precision. Nevertheless, the detailed mapping between $\Phi_p$ and the light-time model is, strictly, theory-dependent but has been shown to be fully negligible, [see Figure 1 from 351]. It is therefore conservative to view Eq. (72) primarily as a robust constraint on a *phenomenological quadrupole* in the Solar System dynamics, with the translation into exclusions of MOND MG IFs based on an additional but well-founded (without inducing other problems) assumption about the relativistic embedding of the MOND potential.

**Perspectives:** The severity of the Cassini/DE440 bound applies to MG theories that reduce to AQUAL/QUMOND and hence predict an EFE quadrupole of the form Eq. (67) in the inner Solar System. Other interpretations of the MOND paradigm, such as MI, need not generate a Solar quadrupole at all and can therefore evade this constraint: in MI formulations what matters is the actual acceleration of the body considered, and since the planets are always at accelerations far above $a_0$ their motion remains essentially Newtonian regardless of the weak external Galactic field. Even within MG, more elaborate constructions could in principle suppress the effective EFE on Solar-System scales (e.g. by introducing additional scales or screening). Investigating such MG model-building and developing further MI theories is therefore an important prospect for MOND at Solar System scales. Note that the notion of a universal IF entering all aspects of MOND is necessarily an oversimplification. It is not even clear that MOND as a whole (as opposed to specific phenomena) must forcibly be characterized by a single IF, even in MG: for example, in TRIMOND an IF appears with explicit dependencies on more than one variable. There is also the possibility that an effective-field-theory is defined only in the DML and that the transition to the Newtonian regime is due to a re-summation of quantum effects in the effective theory: this would also be more complicated than a single IF. This is the case of, e.g., the model of Sect 5.6.2 using a generalization of the Euler-Heisenberg Lagrangian to a non-Abelian field, where the transition to the Newtonian regime is necessarily very complicated and probably very different from a single IF.

### 4.2.3 Anomalies in the Solar System

A few phenomena and properties of the Solar System are still unexplained and could provide hints towards possible modifications of dynamics. If the Solar System evolved from an axially-symmetric initial state, a number of the properties of its present configuration stand out and require explanation. These are: (i) the Solar axial tilt, (ii) L4-L5 asymmetry of Jupiter Trojans, (iii) retrograde trans-Neptunian objects in the Kuiper Belt, (iv) orbital clustering of the extreme trans-Neptunian objects, (v) warping of the mean plane of the Kuiper belt, (vi) detached objects, like Sedna, which have very large perihelia. Explanations of these anomalies fall in the following categories: (i) external perturbation via a stellar flyby, maybe in the Sun's birth cluster, (ii) an unknown perturber in the Solar System, i.e. Planet IX, (iii) the AQUAL/QUMOND-like quadrupole from the Galactic EFE (but keeping it consistent with current observational constraints at the $10^{-27}\mathrm{s}^{-2}$ level).

**Inner Solar System: Solar tilt** The present value of the tilt of the Sun's rotation axis with respect to the ecliptic is about $6^\circ$. This is large compared to the tilt-angles of the orbits of the planets. In GR, the strong equivalence principle would preserve the total angular momentum vector of the Solar System over the duration of its lifetime (galactic tides are negligible on this scale). The AQUAL/QUMOND-like quadrupole would lead to a torque on the orbits of the planets, but not on the Sun [354]. The result would be a net Solar tilt of the correct order of magnitude. However, preliminary calculations with the EFE in MOND (circular orbit, no other MOND correction) give a direction of tilt that is incorrect. These calculations need to be done in more detail, and various models need to be compared.

**Outer Solar System: trans-Neptunian objects** A group of 17 trans-Neptunian objects in the Kuiper belt have highly elliptic orbits which are aligned in the perihelion position. This led to the proposal of the existence of a ninth planet [978], which should have an orbit with a semimajor axis of over 250 AU. It was demonstrated in Ref.[353] that AQUAL/QUMOND predicts a similar alignment. Moreover, here the alignment needs to be towards the Galactic center due to the orientation of the $Q_2$ quadrupole. This is qualitatively in agreement with the observation. As noted in Sect. 4.2.1, the EFE quadrupole is formally equivalent to the tidal field of a distant point-mass perturber towards the Galactic centre, so the two scenarios are degenerate for such a body and the Cassini bound on $Q_2$ maps directly onto its mass and distance.

**Remote Solar System: Detached disk and long-period comets** Although precision measurements like radar ranging are unavailable for the trans-Neptunian region, and few objects have been detected in this region, the remote Solar System still is a very interesting testing ground for MOND. In particular, the orbits of Oort-cloud comets are in principle affected by MOND through the EFE, an effect studied analytically — including its imprint on the comets’ aphelia distribution — in Refs. [979–981]. AQUAL-based Simulations have been performed by Refs. [354, 355, 982]. The work of Ref. [355] contains simulations of the full 4.4 Gyr evolution of the Solar System and includes the following effects: (i) Strong tides and close passages in the Solar-System’s birth cluster environment, (ii) continuous close encounters from passing stars, (iii) orbital (mean-motion) resonances, (iv) (artificial) migration of the gas giants, (v) a jumping Neptune to model one giant planet instability, (vi) galactic tides, (vii) a multipole expansion for the galactic EFE, (viii) (artificial) migration of the Solar System in the galactic disk, resulting in an initially stronger EFE. In the initial state the gas giants are in a resonant configuration. Furthermore, $N = 10^6$ test particles are included. The resulting particle distributions are then compared to known trans-Neptunian objects from the detached disk, which have orbits with semimajor axes beyond 100 AU and perihelia larger than 30 AU, as well as to 116 accurately known Long-Period comets, with perihelia below 4 AU. Two AQUAL models have been tested; the IFs are given by Eq. (66a). One IF is for $n = 2$ having a smooth transition and the other IF is for $n = 10$ having a sharp transition. The results for AQUAL with a smooth $n = 2$ IF show that more objects from the scattered disk are transported to a detached disk, which they say is inconsistent with current observations. In particular, the AQUAL simulation contains too many trans-Neptunian objects with large perihelia and large inclinations. Both the AQUAL model with a sharp IF and the simulation with an active birth cluster show transport from the scattered disk to the detached disk beyond 400 AU. However, here direct observational comparisons are much more uncertain.

The results for the comets are more clear. All observed Long-Period comets have a narrow distribution in semi-major axis with a peak value at $10^4$–$10^5$ AU: this is called the Oort peak. The Newtonian model produces this peak, but both AQUAL models result in much wider distributions. It is important to note that such modeling tests MOND MG effects beyond only the quadrupole of the inner Solar System, and are therefore complementary to it, reaching the same conclusion although always within AQUAL/QUMOND modelling context, not MOND MG theories in general, and certainly not MI variants. Devising and studying MOND Lagrangians that can evade these Solar System constraints is an important prospect for the years to come.

## 4.3 Wide binaries

**Contributors:** Kyu-Hyun Chae, Harry Desmond, Xavier Hernandez, Cezary Migaszewski, William Sutherland, Steffen Mieske

### 4.3.1 Background

Observed binary stars vary greatly in orbital period and size (i.e., separation between the stars). As close pairs obey Kepler's laws, i.e., Newtonian gravity, there arises a natural question of whether Newtonian gravity will continue to hold indefinitely as the period/separation gets larger and the internal accelerations decrease into the MOND $a < a_0$ regime. Binary stars are classified by period or separation, and classification scheme varies depending on the author. For example, the scheme by Ref. [983] classifies binaries of interest in the present context as follows: intermediate binaries with $50 < s < 1000\,\mathrm{AU}$, wide binaries with $1000 < s < 10000\,\mathrm{AU}$, and very wide binaries with $s > 10000\,\mathrm{AU}$ where $s$ is the 2D separation projected on the sky plane. The MOND regime is expected approximately for $s > 4000\,\mathrm{AU}$. The maximum possible separation for gravitationally-bound binaries is unclear, but binaries with separations up to tens of kAU are found [984]. Here we will not make such a distinction, and the term “wide binaries” (or sometimes simply “binaries”) will refer to any of intermediate, wide, or very wide binaries, which have been considered recently in studying gravity.

Wide binaries are of great importance in experimental studies of gravity at low acceleration for two reasons among others. First, since wide binaries of diverse separations are found, they can be used to probe gravity as a function of separation, or equivalently as a function of internal acceleration in the relative motion, crucially over a broad acceleration range including accelerations higher than, near, or lower than $a_0$. Second, the inferred low density (see Sect. 4.1) of hypothetical DM in the Solar Neighborhood rules out any potentially relevant missing mass component for this test. This means that unlike galaxies and galaxy clusters, gravity can be tested with wide binaries regardless of any hypothetical DM (this statement does not apply to “Modified DM” models discussed in Sect. 5).

In experimental studies of gravity with wide binaries, the most reliable application is to test Newtonian gravity as a function of acceleration because the Newtonian prediction is unique and can be accurately dealt with. Testing Newtonian gravity as a function of acceleration is also a useful first-order (but most reliable) route to study MOND because it allows to determine whether any deviation from Newton occurs, and the character of any such deviation, if present. Existing MOND models can also be tested more directly with wide binaries. Those direct tests require calculating detailed MOND orbital dynamics, so they are more involved and more prone to systematic errors since the predictions of MOND gravitational theories are complex and can only be dealt with numerically, and since multiple theories could underpin the MOND paradigm with different dynamical consequences.

Concerning wide binary tests, there are several practical difficulties: (i) the orbital periods are very long, $\gtrsim 10^5$ years, so only relative velocities are measurable, not accelerations; (ii) relative velocities are below $1\,\mathrm{km\,s^{-1}}$ and require signal-to-noise accuracies close to 10; (iii) in most cases only 2D angular separations are measurable, particularly given the lack of high quality radial velocities in the Gaia catalog; (iv) individual orbital solutions are generally unobtainable due to the long periods; and (v) faint or unresolved additional companions may perturb the velocity of one or both objects in an apparent wide “binary”. It is useful to introduce a parameter to represent the fraction of those contaminated apparent binaries

$$f_{\text{multi}} \equiv \frac{\text{\# of apparent binaries with additional component(s)}}{\text{\# of apparent binaries}}, \tag{73}$$

which depends on the samples, through the selection criteria used to define each. Any sample can further include gravitationally-unbound pairs (fly-bys, chance associations). These are excluded not because gravity fails to act on them, but because an unbound pair's relative velocity is not set by a bound orbit and so cannot be modelled in the velocity–separation tests; as the total energy is not directly measurable, binding is assessed statistically rather than through an exact energy criterion. The presence of fly-bys/chance-associations can be substantially reduced using various observed properties such as parallax, proper motion, angular separation, and local sky density [984], essentially by requiring consistency in 3D separation and 3D relative velocity between the pair [311].

Requiring high quality observations currently confines samples to the solar neighborhood, $d \lesssim 300\,\text{pc}$, where the Galactic acceleration is $\approx 1.8a_0$. The first studies of wide binaries as a MOND test were proposed by X. Hernandez and colleagues [985, 986]; these early studies established the feasibility and importance of the test, but due to the limited precision of the Hipparcos proper-motion data then available, lacked the resolution to reach any conclusion. The launch of the Gaia spacecraft in 2015 has now improved the precision of proper-motion data, with relative velocities measurable to $\sim 0.03\,\text{km}\,\text{s}^{-1}$ precision at around 200 pc distance, and also precise parallax distances allowing good stellar mass estimates from a main-sequence mass-luminosity relation and, more recently, Gaia-FLAMES masses which use purpose-built isochrones.

### 4.3.2 Overview of the methods

Because orbital periods exceed $\sim 10^5$ years, an observed wide binary provides only an instantaneous relative displacement and velocity $(\mathbf{r}, \mathbf{v})$ between the two stars (Fig. 36). If all six components were precisely measured, an individual orbital solution could be obtained for a given gravity model (e.g., with $G_{\text{eff}} \neq G$, where $G$ is Newton's constant), but this is possible only in exceptional cases such as the $\alpha$-Cen AB and Proxima system [987]. In general the line-of-sight separation $z'$ is unmeasurable, being tiny compared to the distance to the system, and radial velocities are much less precise than Gaia sky-plane velocities. Most gravity tests are therefore statistical and based on the 2D sky-plane data of large samples. Only recently have 3D analyses of small samples been initiated (Sect. 4.3.4), based on Gaia DR3 radial velocities [316], on precise HARPS radial velocities [988], and on fully general Bayesian modeling [317, 989, 990].

The physical basis of all tests is that the kinematic acceleration $v^2/r$ (with $v \equiv |\mathbf{v}|$, $r \equiv |\mathbf{r}|$) must, in Newtonian gravity, track the Newtonian field $g_{\text{N}}(r) = GM_{\text{tot}}/r^2$, where $M_{\text{tot}}$ is the total mass. Here $\mathbf{r}$ and $\mathbf{v}$ denote the internal separation and velocity of star B relative to star A (Fig. 36), the natural coordinate since Gaia measures each star's astrometry individually: in the relative coordinate, the two-body problem reduces to an equivalent one-body problem, which is why the relevant Newtonian field involves the total mass $M_{\text{tot}}$.

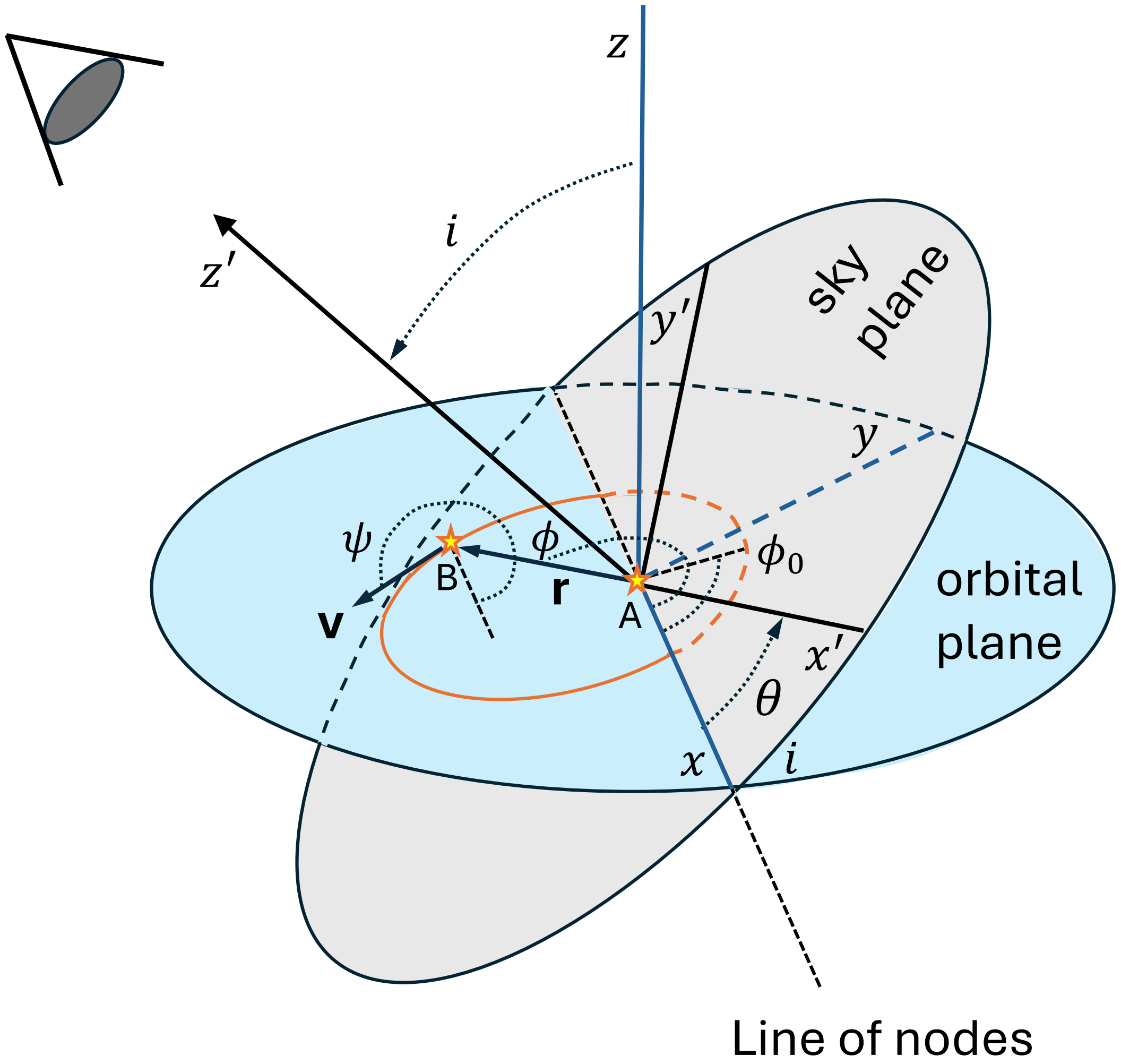

**Figure 36:** General 3D geometry of a wide binary. We intentionally use relative coordinates and not coordinates with respect to the center of mass. The notation is $\mathbf{r} = (x', y', z')$ and $\mathbf{v} = (v_{x'}, v_{y'}, v_{z'})$ for the *relative* displacement and velocity of Star B with respect to Star A, where $z'$ refers to the line-of-sight (radial) direction and we define $v_r \equiv v_{z'}$. See [317] for the definition of all the other parameters. Reproduced from Ref. [317].

For the (generic) case of elliptical orbits [991], Newton predicts

$$\frac{a(r)}{g_{\mathrm{N}}(r)} = 2 - \frac{r}{r_a} = \frac{1 + 2e\cos(\phi - \phi_0) + e^2}{1 + e\cos(\phi - \phi_0)}, \tag{74}$$

where $r_a$, $e$, $\phi$ and $\phi_0$ are the semi-major axis, eccentricity, phase, and argument of the periastron (Fig. 36). Since $r$ and $v$ are not directly measurable, the tests exploit the sky-projected separation $s$ and relative velocity $v_p$: their values are unpredictable for a single binary, but their statistical distributions over a population follow from the known or assumed distributions of inclination, eccentricity, and orbital phase. Tab. 9 summarizes the four statistical methods used with 2D data; each compares a gravity-sensitive quantity $Y$ to an independent variable $X$, either through the median scaling $Y(X)$ or through the full distribution of $Y$ in bins of $X$:

- The *stacked velocity profile* $v_p(s)$, the very first proposed test [985], whose medians are robust provided contaminants are under control [308, 311];

- The *normalized velocity profile* $\tilde{v}(s/r_{\rm M})$, where $\tilde{v} \equiv v_p/v_N(s)$ with $v_N(s) \equiv \sqrt{GM_{\rm tot}/s}$ the Newtonian circular velocity at $s$, and $r_{\rm M} \equiv \sqrt{GM_{\rm tot}/a_0}$ the MOND radius; up to projection effects, $\tilde{v}^2$ and $(s/r_{\rm M})^{-2}$ trace the physically meaningful ratios $a/g_{\rm N}$ and $g_{\rm N}/a_0$ [312];

- The $\tilde{v}$*-distribution* in bins of $s$ or $s/r_{\rm M}$ [309, 310, 318, 992, 993], which uses the finer details of the full distribution and requires forward-modeling of projection effects;

- The *acceleration-plane test*, in which the 2D data are Monte-Carlo deprojected to the $(g_{\rm N}, a)$ plane: the deprojection of an individual binary is scattered over the possible inclinations, eccentricities and phases, but the medians of thousands of simultaneously deprojected binaries are stable and can be compared to mock Newtonian samples [307, 311–313, 994].

**Table 9:** Statistical methods of testing gravity based on sky-projected velocities of wide binaries [316]

| **Method** | $Y$ **(gravity sensitive)** | $X$ **(independent)** | **Comments** |
| --- | --- | --- | --- |
| Stacked velocity profile | $v_p$ | $s$ | optimally using pure binaries |
| Normalized velocity profile | $\tilde{v}(\equiv v_p/v_N(s))$ | $s/r_{\rm M}$ | optimally using pure binaries |
| $\tilde{v}$-distribution | $\tilde{v}$ distribution | $s$ (or $s/r_{\rm M}$) | optimally using full $\tilde{v}$ distributions, discrete histograms sometimes used |
| Acceleration plane test | $a(\equiv v^2/r)$ | $g_{\rm N}(\equiv GM_{\rm tot}/r^2)$ | Monte Carlo deprojection required |

**Notes.** $s$ = sky-projected separation, $r_{\rm M}$ = MOND radius, $v_p$ = magnitude of the sky-projected relative velocity, $v_N(s)(\equiv \sqrt{GM_{\rm tot}/s})$ = Newtonian circular velocity at $s$, $v(\equiv |\mathbf{v}|)$ = magnitude of the 3D relative velocity $\mathbf{v}$, $r$ = physical separation in 3D space.

Because the velocity measurements are made in spherical coordinates while the barycenter moves relative to the Sun, “perspective effects” of order $v_{\rm sys}(s/d)$ bias the apparent relative velocities [995]. With $v_{\rm sys} \sim 30\,{\rm km\,s^{-1}}$ and typically $s/d \lesssim 10^{-3}$, they matter only for the widest and nearest systems (e.g., $s > 10$ kAU and $d < 100$ pc) and can be corrected using the formulae of Ref. [994].

**Kinematic contaminants:** The dominant systematics are kinematic contaminants: unresolved hierarchical systems, which bias the inferred mass and boost the observed relative velocity, and unbound flybys or chance alignments. Flybys are either kept in the sample and modeled through a free parameter [309, 310, 318], or removed using empirical indicators such as the $\mathcal{R}$ parameter of Ref. [984] or consistency requirements on the 3D displacements and velocities of the pair [311, 312, 994]. Hidden close companions can be flagged through Gaia’s renormalized unit weight error (`ruwe`), which quantifies the excess astrometric noise of the single-star solution and thus flags unresolved close companions [996, 997], the color-magnitude diagram, the S/N of the velocities, and ideally Speckle-interferometric follow-up [998], as recently implemented in [990]. Strictly pure samples, with $f_{\rm multi} = 0$, are mandatory for individual orbit modeling [988, 990]. Since this cannot be strictly achieved for large statistical samples, two approaches coexist: (a) calibrating $f_{\rm multi}$ on a high-acceleration (small-separation, hence Newtonian) subsample selected with uniform criteria, and assuming the calibrated value to hold at wider separations, the natural approach in the acceleration-plane test [307, 311, 312, 994], and effectively also in median-based profile tests when stringent cuts make the sample pure in the median sense [308, 311, 313, 994]; or (b) fitting $f_{\rm multi}$ and the flyby fraction simultaneously with gravity in the $\tilde{v}$-distribution test [309, 310, 318].

**Stellar-mass systematics:** A systematic shared by all of these tests, independent of contamination, is the adopted stellar mass. The inferred anomaly is directly coupled to it — for the per-system 3D inference $\gamma \equiv G_{\rm eff}/G \propto M_{\rm tot}^{-1}$, and for the velocity statistics $\tilde{v} \propto M_{\rm tot}^{-1/2}$ — so a systematic mass *under*estimate mimics a MOND-like boost while an over-estimate masks one. Except for the Sun and $\alpha$ Cen, stellar masses are not measured but inferred from spectrophotometry and evolutionary tracks, and are most reliable near the main-sequence turn-off and subgiant branch ($3.5 \lesssim \log g \lesssim 4.6$) — the regime deliberately targeted by the 3D HARPS samples [988]. The leading residual is a temperature-scale bias, correlated with stellar type and reaching $\sim 5\%$ in mass for the hottest stars; a *uniform* offset of this size is largely absorbed by analyses calibrated against the Newtonian high-acceleration regime, but any component correlated with separation or stellar type could imprint a spurious trend, or mask a real one, and so warrants explicit control (Giribaldi et al., in prep.).

**MOND predictions:** Predicting these statistics in MOND is itself non-trivial, because a Solar-neighbourhood binary is dominated by the Galactic external field. Most published predictions solve for a massless test particle orbiting a point mass in a constant external field — in QUMOND with the field aligned to the orbital axis, or in AQUAL azimuthally averaged at a typical tilt [707, 999], often implemented through algebraic fitting formulae for the EFE-modified force law [1000, Eq. (23)]. Full two-body QUMOND solutions [150] depart appreciably from this test-particle limit in the Newton–MOND transition regime, where the approximations over-estimate the anomaly; since that regime occupies a substantial fraction of most samples, the predicted signal is itself uncertain — a caveat applying equally to claimed detections and to claimed null results.

### 4.3.3 Results based on 2D data

Projecting a bound orbit onto the sky plane yields $v_p = (GM_{\rm tot}/s)^{1/2}\,\tilde{v}$, with, e.g. [313],

$$\tilde{v} = \sqrt{\gamma_g}(1 - \sin^2 i \sin^2 \phi)^{1/4} \left[ \frac{1 + e^2 + 2e\cos(\phi - \phi_0) - \sin^2 i(\cos\phi + e\cos\phi_0)^2}{1 + e\cos(\phi - \phi_0)} \right]^{1/2}, \tag{75}$$

where $i$ is the inclination. The gravity boost factor is $\gamma_g \equiv G_{\rm eff}/G$ ($= 1$ for Newton). The parameters $(i, e, \phi, \phi_0)$ are unknown for any individual binary, but their population distributions are known: isotropic inclinations, uniform $\phi_0$, phase occupancy $\Delta\phi \equiv \phi - \phi_0$ proportional to the time spent at each phase (e.g., Equation (13) of Ref. [313]), and eccentricity distributions from independent determinations [991] or treated as a systematic. The resulting Newtonian $P(\tilde{v})$ distributions peak near $\tilde{v} \approx 0.5$ and fall towards the absolute maximum $\sqrt{2}$, with an upper tail rather insensitive to eccentricities (90th percentile $\approx 0.94$ [1001]). Crucially, hidden companions and chance alignments broaden this distribution in a way partially degenerate with a gravity boost (e.g., Figure 15 of [312]): the treatment of this degeneracy is what distinguishes the analyses below. Observations can then be confronted with the models either by comparing observed $v_p$ or $\tilde{v}$ distributions to densely sampled model distributions, or by deprojecting the observed values; both routes yield consistent results.

**Median-based tests:** While early studies were carried out with pre-DR3 data [992, 993, 1001], we focus here on Gaia DR3 results. Analyses of the profile $v_p(s)$ for samples with the highest Gaia data qualities over $0.2 < s < 30$ kAU [308, 311, 313] find that the medians follow the Keplerian scaling $\langle v_p(s) \rangle \propto s^{-1/2}$ for $s < 2$ kAU without any mass adjustment, consistent with recent Speckle observations of 391 binaries drawn from these samples indicating that $\approx 95\%$ are pure [990], compared to $\approx 60\%$ for general samples, but depart from it at $2 \lesssim s \lesssim 5$ kAU and run parallel to it at larger $s$ [311]. Similarly, auxiliary analyses of the scaling $\tilde{v}(s/r_{\rm M})$, with $f_{\rm multi}$ calibrated through the acceleration-plane test, report agreement with Newton at low $s/r_{\rm M}$ and a $\approx 25\%$ velocity boost for $s/r_{\rm M} \gtrsim 0.5$ [312, 994], though whether this departure reflects gravity or residual contamination is itself debated (see below).

**$\tilde{v}$-distribution tests:** Ref. [309, 310, 318] fitted the full $\tilde{v}$ distribution ($0 \leq \tilde{v} \leq 4$) of general (impure) samples, modelling mixed populations of binaries, triples and flybys whose fractions are fitted independently for each gravity model, with the triple-dominated tail $1.5 < \tilde{v} < 3$ constraining $f_{\rm multi}$. Unlike the acceleration-plane analyses below, their post-selection triple fraction ($f_{\rm trip}$, the relevant analogue of $f_{\rm multi}$) is not pre-calibrated on a high-acceleration Newtonian subsample, but fitted jointly with the gravity model and flyby normalisation across all separation bins. The principal constraint on $f_{\rm trip}$ comes from the high-$\tilde{v}$ tail ($\tilde{v} > 1.5$), which their simulations predict to be triple-dominated. Their finding is that Newtonian gravity fits the distribution better than the MOND models considered (Fig. 37). Ref. [319] reached the same conclusion from a strictly selected sample of 1421 binaries, finding no boost and noting that dropping the projection or colour–magnitude cuts can itself manufacture a spurious signal. At the catalogue level, Ref. [1002] reached a similar null conclusion from the distribution of projected orbital momenta of $\sim 10^5$ resolved Gaia DR3 binaries. Conversely, Ref. [312], using broader samples with $f_{\rm multi}$ calibrated on the Newtonian regime and a simulation-based MOND model, and Ref. [313], using smaller but stringently selected pure samples, both report a low-acceleration boost — $\gamma_g = 1.5 \pm 0.2$ in the latter — with agreement with Newton at high accelerations. A limitation common to all of these is the uncertainty in the MOND predictions themselves (Sect. 4.3.2). Most recently, Ref. [1003] reexamined these quality-control and multiple-star-modelling choices across all three 2D tests — including implementing the triple model of Ref. [318] — and report that the anomaly persists, attributing the opposing null results to bypassed $f_{\rm multi}$ calibration, quality-cut biases, or insufficient low-acceleration statistics. Specifically, they infer $0.07 < f_{\rm multi} < 0.12$ from deep Newtonian-regime data, below the value fitted by Ref. [318], and argue that the $\sigma_{\tilde{v}} < 0.1$ quality criterion of Ref. [310] preferentially removes high-$\tilde{v}$ pairs at large $s$. They further find that, once the triple fractions are calibrated on Newtonian-regime data, the inferred anomaly agrees with the realistic numerical QUMOND orbit solutions of Ref. [150] rather than the earlier approximate ones. The contradictory conclusions trace back to methodological differences — sample selection, the treatment of flybys and hidden triples, whether $f_{\rm multi}$ is calibrated on high-acceleration binaries or fitted jointly with gravity, and the handling of projection effects — and fully identifying their source remains an important prospect.

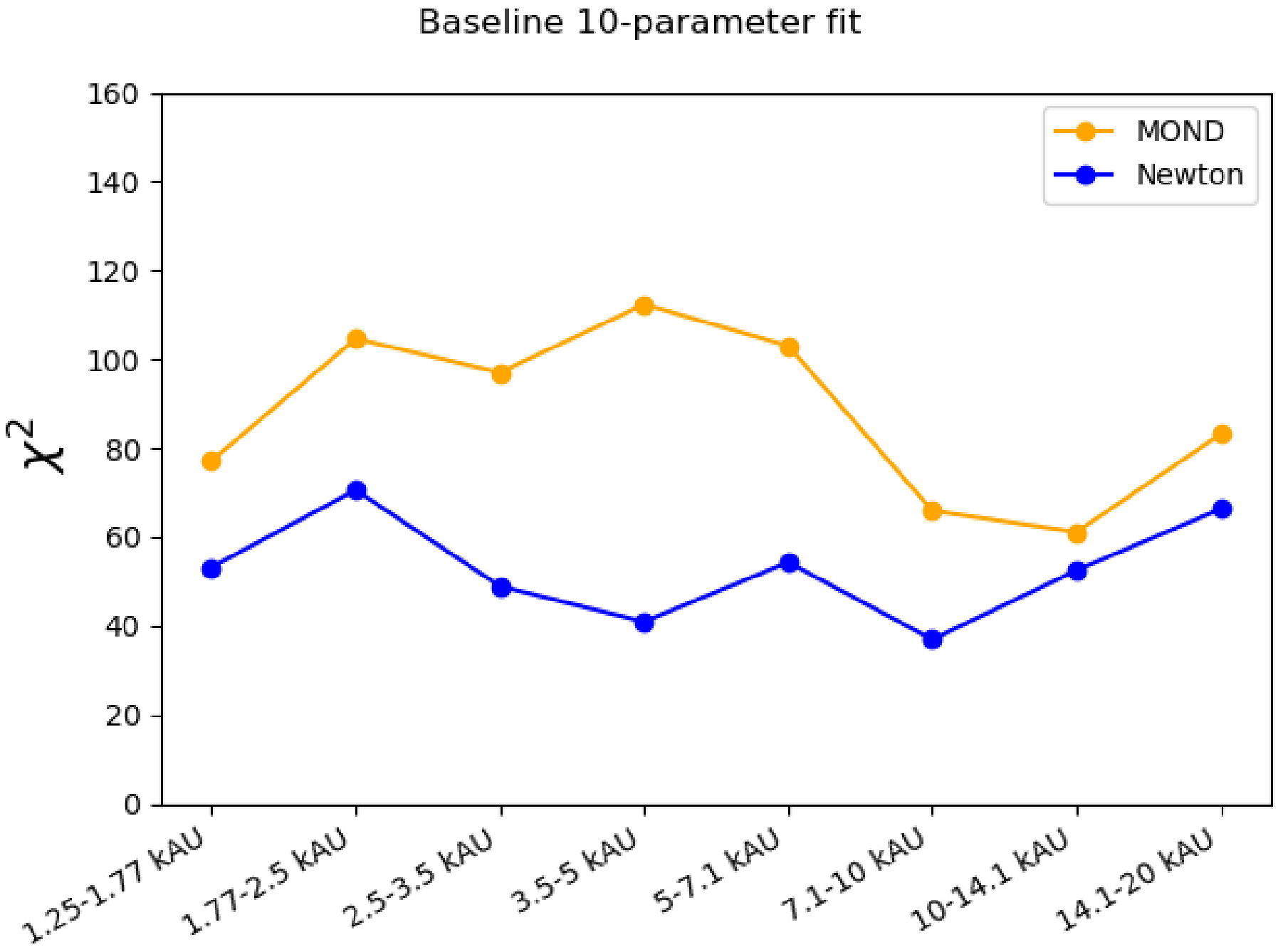

**Figure 37:** Goodness of fit ($\chi^2$; lower is better) of the Newtonian and MOND models to the observed wide-binary $\tilde{v}$ distribution, per sky-projected-separation bin, from the mixture-model analysis of Ref. [318]: the Newtonian model (blue) is favoured over MOND (orange) in every separation bin. Reproduced from Ref. [318].

**Acceleration-plane test:** Ref. [307] introduced the Monte Carlo deprojection of the 2D data $(s, v_p)$ into the $(g_{\rm N}, a)$ acceleration plane described in Sect. 4.3.2. An individual binary cannot be used to test gravity but if thousands of binaries are simultaneously deprojected, their collective distribution is well defined on the acceleration plane despite individual scatters. This method's advantage is that the Newtonian regime is unambiguously identified in this plane, so that $f_{\rm multi}$ can be calibrated by requiring the high-acceleration bins to match mock Newtonian data; the median orthogonal offset of the observed distribution from the Newtonian one at lower accelerations then directly measures the boost factor $\gamma_g$. This method yielded a claimed $> 5\sigma$ discrepancy with Newton, with $\gamma_g \approx 1.4$–$1.5$ in the low-acceleration regime [307]. This is illustrated in Fig. 38 [312], which plots the residual $\delta_{\rm obs-newt}$ between the observed and Newton-predicted distributions in bins of acceleration. It shows that once $f_{\rm multi}$ is calibrated on a high-acceleration bin, an apparent anomaly grows towards lower accelerations; it cannot be absorbed by varying $f_{\rm multi}$ (the three columns within each sample), which would spoil the agreement in the Newtonian bins, and two samples (the two rows) requiring very different $f_{\rm multi}$ values exhibit nearly identical anomaly trends. This inference nonetheless hinges on calibrating $f_{\rm multi}$ against mock Newtonian data in the high-acceleration bins — the same assumption disputed by the $\tilde{v}$-distribution analyses above.

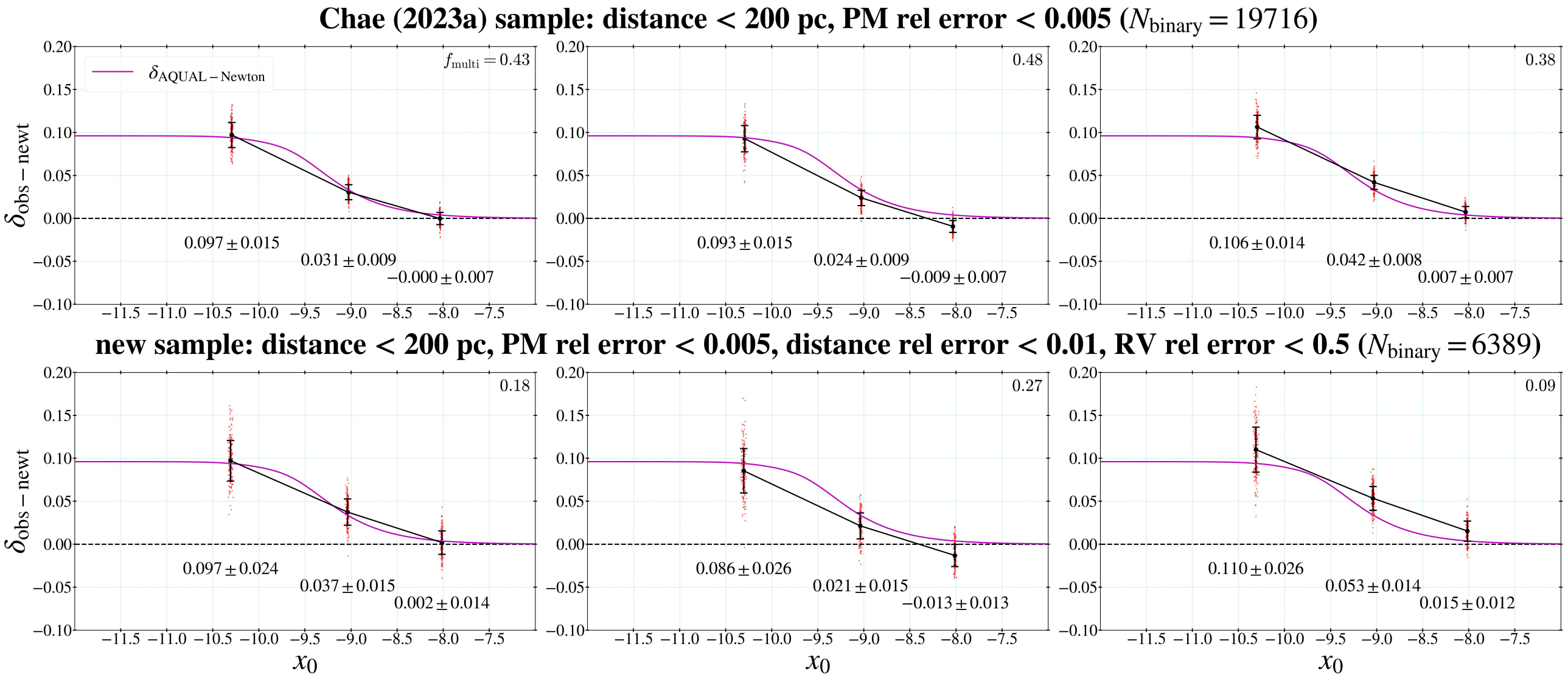

**Figure 38:** Low-acceleration gravitational anomaly from the acceleration-plane test (Monte Carlo deprojection of the 2D data): the residual $\delta_{\rm obs-newt}$ between the observed and Newton-predicted distributions. $x_0$ on the $x$-axes is defined as $(\log_{10} g_{\rm N} + \log_{10} g)/2 = \log_{10} \sqrt{g_{\rm N} g}$, with accelerations in $\mathrm{m\,s^{-2}}$. High-acceleration bins (right of each panel) agree with Newton once $f_{\rm multi}$ is calibrated there, while the anomaly grows towards low accelerations. The columns vary $f_{\rm multi}$, while the rows vary the sample selection cuts. The magenta curve is the AQUAL prediction. Adapted from Ref. [312].

### 4.3.4 Results based on 3D data

Since 2025, analyses based on 3D data $(\mathbf{r}, \mathbf{v})$ constitute the new forefront of wide-binary gravity research. Compared to 2D approaches, they allow a more direct, per-system investigation of orbits and gravity; because gravity is sensitive to the 3D speed $v$, tens of binaries can suffice where 2D tests require thousands; and they may reveal exceptional individually anomalous systems, reminiscent of the historical Mercury anomaly. In practice, only five of the six components are precise: Gaia DR3 already provides $(x', y', v_{x'}, v_{y'})$ accurately, the radial separation $z'$ remains unmeasurable (Sect. 4.3.2), and the precision of $v_{z'}$ is the limiting factor.

Two kinds of 3D approaches have been published [316, 317, 988], both assuming bound elliptical orbits but exploiting Kepler's second law differently. In the “gravity inference” approach [316, 317], the orbital phase (true anomaly) is assigned a prior proportional to the time spent at each phase (e.g., Equation (13) of Ref. [313]), and Bayesian modeling yields, for each binary, the posterior probability density function of the gravitational anomaly parameter

$$\Gamma \equiv \log_{10} \sqrt{G_{\rm eff}/G}, \tag{76}$$

with $\Gamma = 0$ for standard gravity and $\Gamma \approx 0.07$ for MOND. Since individual posteriors are broad, the posteriors of binaries in a similar acceleration regime are “consolidated” into a single probability density function by taking their normalized product [1004]; for weakly informative priors, this approximates a joint inference assuming a common underlying $\Gamma$ for the subsample (the prior on $\Gamma$ is uniform and we are not interested in the normalization of the posterior probability density function for $\Gamma$). This was first implemented with Gaia DR3 radial velocities and a simplified geometry (fixed line of nodes) [316], then with a fully general algorithm applied to the 32 binaries (eight at low acceleration) with precise HARPS radial velocities assembled by Refs. [988] [317].

In their own analysis of that sample, Ref. [988] found Newtonian solutions for all but one binary and no trend with separation or acceleration. Both studies report $\Gamma > 0$ for the low-acceleration subsamples and $\Gamma = 0$ for the higher-acceleration ones (right panel of Fig. 39), with the caveat that, in the pilot study, the low-acceleration constraint is dominated by a single binary, without which the consolidated result ($\Gamma = 0.063^{+0.065}_{-0.041}$) becomes statistically compatible with Newton [317]. More recently, from a dedicated sample of 36 low-acceleration binaries selected with multi-epoch radial velocities and Speckle imaging, Ref. [990] report a significant discrepancy with standard gravity (left panel of Fig. 39).

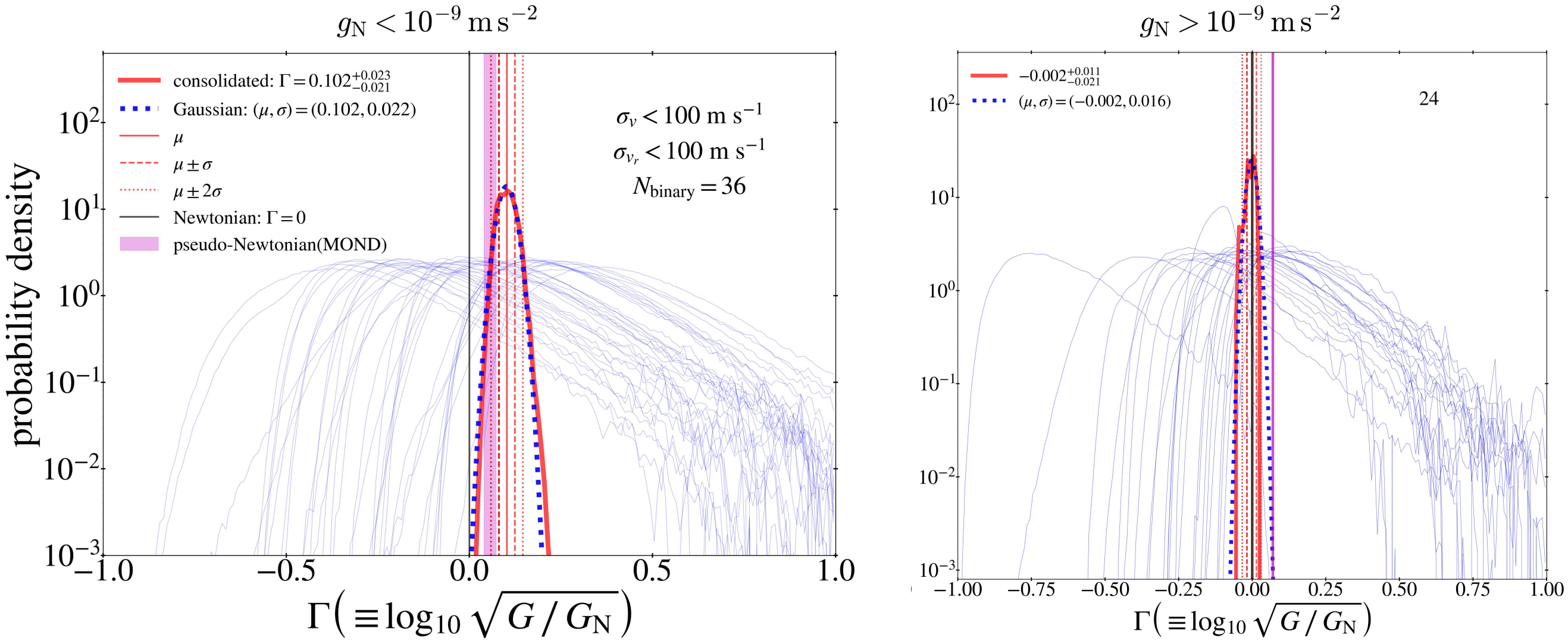

**Figure 39:** 3D gravity inference on $\Gamma \equiv \log_{10}\sqrt{G_{\rm eff}/G}$ (written $\log_{10}\sqrt{G/G_{\rm N}}$ on the reproduced panel axes): thin blue curves are individual binary posteriors, thick red curves their consolidated probability density functions (black line: Newton, $\Gamma = 0$). Left panel: the dedicated sample of 36 low-acceleration binaries [990], with consolidated $\Gamma = 0.102$ (magenta band: the MOND expectation). Right panel: the high-acceleration subsample of the pilot HARPS sample [317], which reproduces $\Gamma \approx 0$ as a control. Adapted from Ref. [317] and Ref. [990].

In the “statistical testing” approach, orbital solutions are derived per binary within a fixed gravity model, and the resulting population distributions of the fitted parameters are confronted with theoretical expectations, most importantly the phase distribution, which is degenerate with the gravity strength. Ref. [988] report viable Newtonian solutions for all but one of their 32 binaries (interpreted as unbound), noting an overabundance of phases near periastron. A reanalysis of the same sample by Ref. [317] instead finds the Newtonian phase distribution improbable (Anderson–Darling $p \approx 0.002$), driven largely by the low-acceleration binaries — a significance that itself depends on the assumed eccentricity and phase-occupancy priors, so the two studies disagree on interpretation as much as on the numbers.

### 4.3.5 Future prospects

Possible MOND signatures in wide binaries remain heavily debated (see Sect. 4.3.3), with different analyses of essentially the same Gaia data reaching opposite conclusions; it is also worth recalling that any significant boost in agreement with AQUAL/QUMOND would not be compatible with the AQUAL/QUMOND constraints in the Solar System (Sect. 4.2.2) [155, 350]. Because this disagreement stems from sample purity, the modelling of kinematic contaminants, and the accuracy of the MOND predictions rather than from the raw astrometric precision, resolving it will require larger and cleaner samples, targeted follow-up observations, and improved theoretical modelling. Here we outline the principal avenues.

There are obvious improvements in the future with the release of Gaia DR4 in late 2026, and DR5 in 2030; these will provide substantially improved the precision of proper motions using time baselines respectively $1.9\times$ and $3.6\times$ longer than DR3, and this will also allow using slightly fainter stars and a larger distance limit to expand the wide binary sample size over current samples from DR3. However, better proper-motions precision alone will not be sufficient to disentangle the issue of triples and unbound systems. Fortunately, a majority of triples which are not already flagged by Gaia parameters can be detectable in future data with realistic ground-based followup: Ref. [998] found that some 85% to 90% of model triple systems can be flagged by a combination of Gaia DR5 non-linear proper-motion data, plus high-resolution speckle observations of the type recently introduced in Ref. [990], or coronagraphic imaging from 8m class telescopes. There is a fortunate coincidence that 10-year Gaia DR5 data can detect non-linear orbital motion (acceleration) for most inner binaries up to $\sim 20$ AU separation, while speckle or coronagraphic imaging can directly resolve the additional star beyond 20 AU. The undetected triples are mostly late-M stars or brown dwarfs at separations 25 to 100 AU which are faint, challenging to resolve and have long orbital periods, thus weak acceleration.

Note that parts of the parameter space of close hidden binaries cannot be removed by realistic Gaia data cuts: Ref. [318] estimated that 40% of model triples survive their cuts using DR3 parameters alone, and Ref. [998] estimated that 10-15% remain undetected even with DR5 and extensive ground-based followup; therefore, obtaining completely pure samples of wide binaries with no third object is probably unrealistic, and some modelling of residual triple contamination will be necessary if using Gaia alone. The latter can be optimally informed by modelling to determine the fraction of triple systems that evade the data cuts employed, as well as by a characterization of the kinematics of the triple systems that could survive imposed cuts.

Another notable point is that in the modeling of Ref. [318], the key difference between Newtonian and MOND-like predictions is concentrated in the region $0.8 \leq \tilde{v} \leq 1.5$. The models show a crossover in this region: below $\tilde{v} < 0.8$ pure binaries dominate, then from $\tilde{v} > 0.8$ the fraction of triples rises steeply to become dominant above $\tilde{v} > 1.5$, along with a small fraction of unbound systems. It may well be possible to improve the efficiency of followup observations by concentrating followup on a subset of wide “binaries” in this $\tilde{v}$ range, rather than random-sampling. Further studies are required to clarify the optimum observing strategy given finite observing time.

In addition, ground-based high-resolution spectroscopy can measure the third component of $\mathbf{v}$, the radial velocity difference. The required precision $\sim 0.03\,\mathrm{km\,s^{-1}}$ is costly in terms of telescope time, especially for the fainter stars at magnitude $G \sim 17$, but followup of selected subsamples is feasible. Given radial velocity difference observations, it is possible to scan the remaining 1D parameter space of unknown line-of-sight separation to search for viable Newtonian orbits: if a MOND boost is really present, in some cases this may lead to no viable Newtonian solution, or an ensemble of Newtonian solutions with an unrealistic distribution of orbit phases concentrated close to pericenter. An early pilot study of this method has been given by Refs. [317, 988]. Multi-epoch radial velocity followup can also eliminate close triples by detecting radial-velocity variation, although note that most triples of short enough periods to show radial-velocity variation can be eliminated in future by simply waiting for Gaia DR4 or DR5 astrometric wobble or acceleration measurements.

Finally, sharpening the predicted signal itself remains necessary: as discussed in Sect. 4.3.2,

the analytic approximations over-estimate the amplitude of the expected anomaly relative to more realistic numerical solutions of wide-binary orbits, in the transition regime that occupies a substantial fraction of most samples [150]; further refinement of these calculations is therefore an important goal in its own right. It is also worth mentioning that some versions of MOND might not predict any boost in wide binaries, so that an absence of boost would not constitute a falsification of MOND (at least not more than the absence of quadrupolar signature in the Solar System).

## 4.4 Star clusters

**Contributors:** Stephan Eijt, Benoit Famaey, Xavier Hernandez, Mark Huisjes, Jan Pflamm-Altenburg

Star clusters' interest for testing MOND is twofold: (i) their internal accelerations can drop below $a_0$, in the outskirts of GCs or throughout low-mass systems, and (ii) most of them are typically embedded in an external Galactic field that is comparable to, or larger than, $a_0$, so that in classical MOND theories such as AQUAL and QUMOND their internal dynamics is strongly shaped by the EFE (see Sect. 1.1.4 and Sect. 1.2). Globular and open clusters play different roles in this respect: the former are massive, internally (quasi-)Newtonian over most of their extent, and collisional over a Hubble time, while the latter are low-mass systems with internal accelerations well below $a_0$ but subject in the Solar neighbourhood to an external field of $\sim 1.5{-}2\,a_0$, making them a direct testbed for the EFE itself, including its directional effect leading to possible asymmetries in dynamical signatures. Since systems sharing similar internal accelerations can nonetheless differ by orders of magnitude in relaxation time and collisionality, it has been proposed to classify star clusters and galaxies jointly through a MOND depth index alongside dynamical-maturity and collisionality indices [1005].

### 4.4.1 Globular clusters

Our own Galaxy is surrounded by $> 150$ GCs, typically 10-12 Gyr old, with masses of $\sim 10^4{-}10^6\,M_\odot$ and stellar velocity dispersions of $\sim 1{-}10\ \mathrm{km\,s^{-1}}$. While dense clusters such as Omega Centauri (NGC 5139) are expected to obey Newtonian gravity throughout, internal accelerations fall below $a_0$ in the outer parts of some clusters (e.g., NGC 2419) or even throughout the cluster (e.g., NGC 288, see e.g. Ref. [1006]). Since most Galactic GCs reside in the inner halo, where the external field is of order $a_0$ or larger, the EFE drives even their low-density outskirts towards quasi-Newtonian behavior in AQUAL/QUMOND; this has prompted some studies to concentrate on clusters at large galactocentric distances, where the Galactic external field is weak and the isolated deep-MOND regime is expected to apply.

It is important to state clearly what MOND does and does not predict for these pressure-supported systems. For systems lying entirely in the DML, isothermal spheres have finite total mass and obey a mass-velocity-dispersion relation, $\langle\sigma^2\rangle = \frac{2}{3}\sqrt{GMa_0}$ for isotropic velocity distributions, where $\langle\sigma^2\rangle$ is the *system-wide* 3D velocity variance [1007]; more generally, DML polytropes with equation of state $P = \kappa\rho^{1+\frac{1}{n}}$ have, for all $n < \infty$, a finite radius at which both the density and the velocity dispersion vanish [1008]. MOND therefore does *not* predict a universal shape for the projected dispersion profile $\sigma(R)$, and in particular does not predict an asymptotically constant $\sigma(R)$. Moreover, unlike the circular speed, for which $V^2(R)/R$ directly measures the local acceleration, a local $\sigma(R)$ is not by itself a probe of the enclosed mass or of the acceleration: inferring these requires a full Jeans analysis involving the gradients of $\sigma$ and of the density, the velocity anisotropy, and, for Galactic GCs, the EFE.

With this in mind, the observational literature can be summarized briefly. Refs. [968, 1009] reported that the outer slopes $d\sigma(R)/dR$ of MW GCs decrease beyond radii that approximately coincide with the internal crossing of $a_0$. Refs. [1010, 1011] modeled both distant and EFE-dominated clusters in MOND and concluded that the data were insufficient to discriminate between Newtonian and MOND predictions, while Refs. [1012, 1013] reported a better fit to Newtonian expectations, invoking Newtonian tides. Refs. [1014–1016] fitted Galactic GCs with models transitioning from a

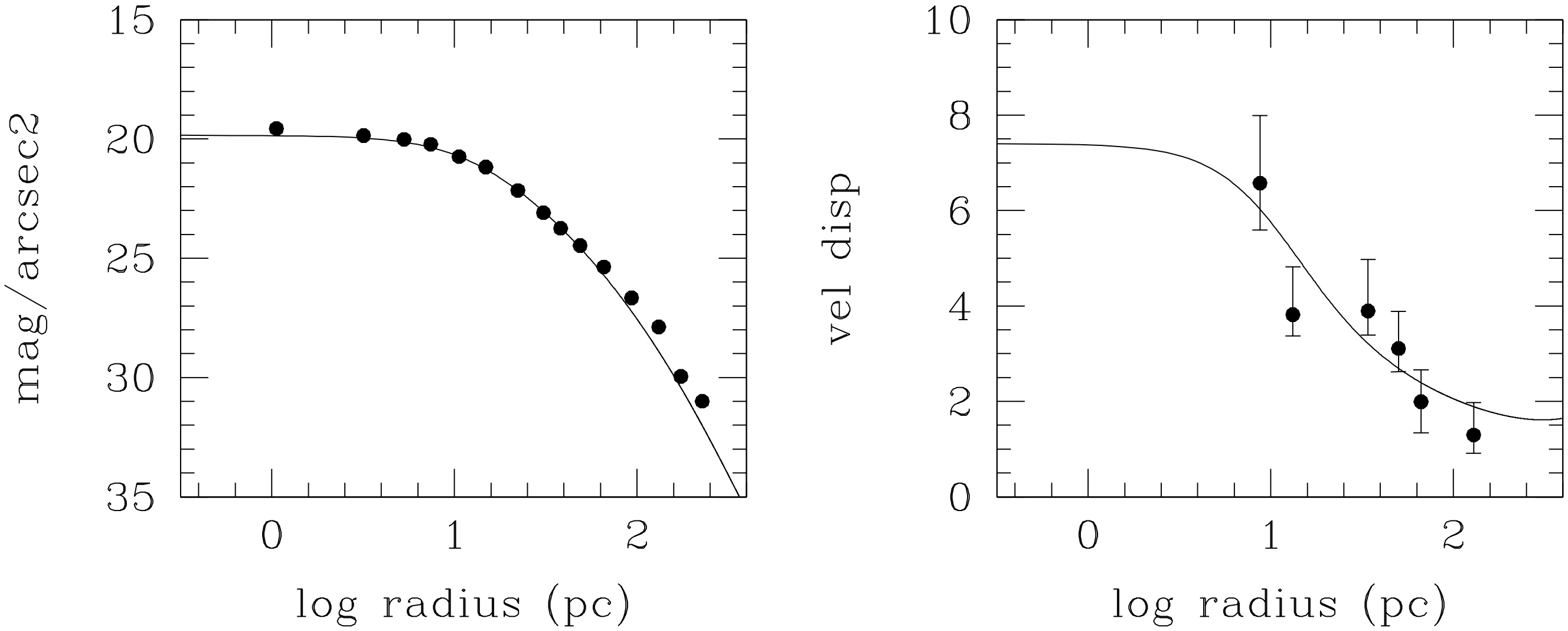

**Figure 40:** Surface brightness (left panel) and line-of-sight velocity dispersion in $\mathrm{km\,s^{-1}}$ (right panel) as a function of projected radius for a well-studied GC: NGC 2419 (points). The black lines show the MOND polytropic, anisotropic model of Ref. [1025], whose polytropic index runs from $n \approx 9.2$ near the center to $n \approx 12$ at $R \approx 200\,\mathrm{pc}$. Only the MOND model is plotted here: Newtonian models describe the same data comparably well [1022, 1024], and the systematic uncertainties intrinsic to GC observations (projection, rotation, anisotropy, mass segregation, varying mass-to-light ratio) dominate over the statistical differences between fits. The figure should therefore be read as demonstrating the viability of a MOND model for the best-studied individual cluster, not as discriminating between the two theories. Note also that the dispersion declines with radius rather than tending to a constant, consistent with the DML polytrope result that $\sigma$ vanishes at a finite radius [1008]. Reproduced from Ref. [1025].

Newtonian interior to a DML-like isothermal envelope, using Gaia DR2 and Keck kinematics from the catalog of Ref. [1017] and population masses from Ref. [1018], and reported a scaling between cluster masses and the large-radius dispersion amplitude reminiscent of the DML $M$-$\sigma$ relation, with no correlation between that amplitude and the expected strength of Newtonian tides. These claims should however be interpreted with caution: the adopted empirical profiles consist of an exponential decline plus a constant, and the data themselves neither require nor demonstrate a constant asymptotic dispersion, being equally well described by forms declining to zero; the large-radius dispersion amplitude is in any case not the system-wide dispersion entering the DML $M$-$\sigma$ relation, which moreover applies only to systems wholly in the DML, whereas these GCs are largely Newtonian in their bulk. Membership systematics and small-number statistics also grow rapidly in precisely the outer regions of interest [1019]. Within ND, the observed outer flattening has been attributed to tides, to chaotic internal dynamics [1020], or to energetically unbound stars [1021]. The best-studied individual case is NGC 2419, whose surface brightness and line-of-sight dispersion profiles were debated as a possible crucible between Newtonian gravity and MOND [1022–1025]. The conclusion is that a MOND polytrope with $n$ increasing from 9.2 near the center to $n \approx 12$ at $R \approx 200\,\mathrm{pc}$ describes the data at least as well as the Newtonian models [1025] (Fig. 40), and that systematic uncertainties intrinsic to GC observations (projection, rotation, anisotropy, mass segregation, varying mass-to-light ratio) actually dominate over the statistics of model fits.

To summarize, existing velocity dispersion profiles of GCs neither establish a MOND behavior nor exclude it: local dispersion profiles only constrain gravity through full Jeans modeling, which for Galactic GCs must include the EFE. Homogeneous Jeans-based analyses of GC samples in the acceleration plane, analogous to galactic RAR studies but with the EFE included, have not yet been carried out and constitute an obvious avenue for future work, in which improved observations (membership, proper motions, binarity) will be at least as important as modeling. A further caveat is that such Jeans modeling assumes dynamical equilibrium, whereas many GCs may not be fully in equilibrium — an additional reason they do not yet furnish clean tests of gravity.

### 4.4.2 Open clusters

Open clusters have typical stellar masses of $\sim 10^2 - 10^3 \, M_\odot$ and internal accelerations well below $a_0$, but they orbit within the Galactic disk where the external field is $\sim 1.5 - 2 \, a_0$ (in the Solar neighbourhood). In AQUAL and QUMOND, the EFE then predicts quasi-Newtonian internal dynamics (with a slightly renormalized gravitational constant), so that any robust evidence of deep-MOND-like internal kinematics in open clusters would be in tension with the classical formulation of the EFE. This makes open clusters an interesting testbed, and the Gaia mission has transformed the available statistics: the catalog of Refs. [1026–1028] (hereafter HR134) provides homogeneous memberships (via HDBSCAN clustering in position-proper-motion-parallax space), structural parameters, velocity dispersions, and stellar population masses for several thousand clusters.

Using this catalog, Ref. [1029] recently analyzed 3618 open clusters within 3 kpc of the Sun and 150 pc of the midplane, estimating for each cluster a “kinematic acceleration” $a = 3\sigma_\star^2/R_{1/2}$ and a baryonic one $g_{\rm N} = GM_\star/(2R_{1/2}^2)$, where $R_{1/2}$ is the HR134 projected half-member radius (its use as a spherical characteristic radius introduces an order-unity systematic). The claimed result is that the $\sim 90\%$ of clusters with $N_\star \leq 250$ resolved members (median $M_\star \approx 3.1 \times 10^2 \, M_\odot$, $\sigma_{3D} \approx 1.5$ km s$^{-1}$, $R_{1/2} \approx 3.8$ pc) occupy a compact region of the mass-velocity-dispersion plane lying close to the low-mass extrapolation of the DML $M$-$\sigma$ relation $M = \frac{9}{4}\sigma^4(Ga_0)^{-1}$; fitting the RAR functional form to the same subsample returns $a_0 \approx (1.2\text{–}1.4) \times 10^{-10}\,\mathrm{m\,s^{-2}}$ (within $\pm 0.5$ dex), with approximately Gaussian residuals showing no dependence on galactocentric radius, height, ellipticity, age, tidal-tail fraction, or color-magnitude-diagram quality. The richest clusters ($N_\star > 500$, 4% of the sample) are instead reported to lie near the Newtonian virial expectation, with intermediate systems in between, which the authors interpret in terms of the deep-MOND, quasi-Newtonian and Newtonian regimes. It is worth emphasizing precisely which MOND prediction is being probed here, namely the DML $M$-$\sigma$ (virial) relation, and *not* the MASR/BTFR. These are distinct and independent predictions of MOND, with a different status, and they involve system attributes of different types (see Sect. 1.1, where the two relations are consistently presented and tested separately). The MASR concerns only the asymptotic behavior of the circular speed: it holds for all systems, whether or not their bulk is at low acceleration, is closely tied to the asymptotic flatness of rotation curves, and follows in all theories embodying the basic tenets of MOND, for all systems, with exactly the same form and coefficient. The DML $M$-$\sigma$ relation instead concerns the bulk velocity dispersion of systems lying wholly in the DML, has nothing to do with the flatness of any velocity run, and both the appropriate definition of $\sigma$ and the coefficient of the relation are theory dependent, the latter also depending on the system type through dimensionless attributes (mass ratios, aspect ratios, etc.). One of the two relations could in principle hold without the other.

These claims are very recent, not yet independently confirmed, and should be regarded with caution. At dispersions of $\sim 1$ km s$^{-1}$, the measured $\sigma_\star$ is highly sensitive to membership contamination, unresolved binaries (modeled by HR134), and the dynamical state of dissolving clusters:

energetically unbound “potential escapers” can remain temporarily trapped within the Jacobi radius [1030] and may represent $\sim$30-40% of members in clusters of $\sim 10^2$ stars [1031], inflating the measured dispersion. A further concern is that the $N_\star$ grouping is simultaneously a proxy for cluster mass (hence internal acceleration) and for the reliability of the kinematic measurement, the richest, and kinematically most robust clusters being precisely those found on the Newtonian relation; disentangling these two effects is essential.

In Newtonian terms, taking the low-$N_\star$ result at face value would require these clusters to be several times more strongly bound than allowed by their stellar mass, which cannot be attributed to DM in the $\Lambda$CDM context; a mundane explanation must therefore operate by inflating the measured dispersions. Conversely, if confirmed, deep-MOND-like behavior in systems embedded in a $>a_0$ external field would conflict with the EFE of AQUAL/QUMOND, and could only be accommodated in MOND formulations where the EFE is substantially modified or absent [396]. Future analyses combining improved Gaia data, independent membership determinations, and dynamical modeling of cluster dissolution will be necessary to decide between these possibilities and to perhaps pick up mass and/or scale dependencies not included in AQUAL or similar proposals [e.g., 1032].

### 4.4.3 Dynamical evolution of star clusters

In contrast to spiral galaxies, where the internal gravity is balanced by the circular motion of matter around a common center, star clusters are pressure-supported systems, in which the random motions of stars compensate the internal gravitational attraction. Pressure-supported stellar systems form several families in the half-light-radius-baryonic-mass plane discussed by Ref. [1033], with massive ellipticals extending to half-light radii of order $10^4$ pc while globular and open clusters occupy parsec-scale radii over a wide range of masses. Other pressure-supported systems, such as UCDs, dEs, and dSphs, occupy related regions of this broader size–mass plane (see Sect. 2.3 and Fig. 21 for the closely related mass–surface-density plane), but we focus here on the open- and globular-cluster regimes. Although in principle similar dynamical systems, they differ crucially in how they must be modeled: the two-body relaxation timescale [1034, Eq. (1.38)] is of order millions of Hubble times for elliptical galaxies but only 10-100 Myr for open clusters. Systems younger than the two-body relaxation timescale are collisionless and can be reliably evolved using the potential obtained from a field equation (e.g., Poisson, AQUAL or QUMOND) with a smooth density; systems older than the two-body relaxation timescale are collisional, and their evolution is driven by energy redistribution between individual stars, requiring the computation of individual particle accelerations that account for the graininess of the mass distribution. In Newtonian gravity this machinery, direct $N$-body integration with the $r^{-2}$ inter-particle force, rests on six decades of algorithmic development initiated and led by Sverre J. Aarseth (1934-2025; Refs. [1035–1038]), whereas no equivalent toolset yet exists in MOND; the developments described below are first steps in that direction.

**Asymmetric tidal tails** Using the PoR code [1039] to study the formation of tidal tails around GCs in QUMOND, Ref. [151] noted for the first time that the tidal tails could become strongly asymmetric in a MOND context because of the directional consequences of the EFE. In fact, two regimes would exist within a GC plunged into the QUMOND EFE of the MW: (i) inside the MOND radius, the restoring force towards the center of the GC is predicted to be stronger on the near-side (closer the center of the Galaxy) than on the far-side; (ii) at several MOND radii, the effect is reversed, namely the restoring force is much stronger on the far-side. From there, the MOND-induced asymmetry of tidal tails could strongly depend on the physical mechanisms leading to the tidal tails formation in the simulation. In the case of Ref. [151], the Pal 5 stream was mostly generated through disk shocking, hence mostly affected by the first regime, populating the trailing tail slightly more than the leading tail. On the contrary, if letting the tidal stream from through a continuous leaking through Lagrange points along a quasi-circular orbit, then it is expected that the leading tail should be more easily populated than the trailing tail.

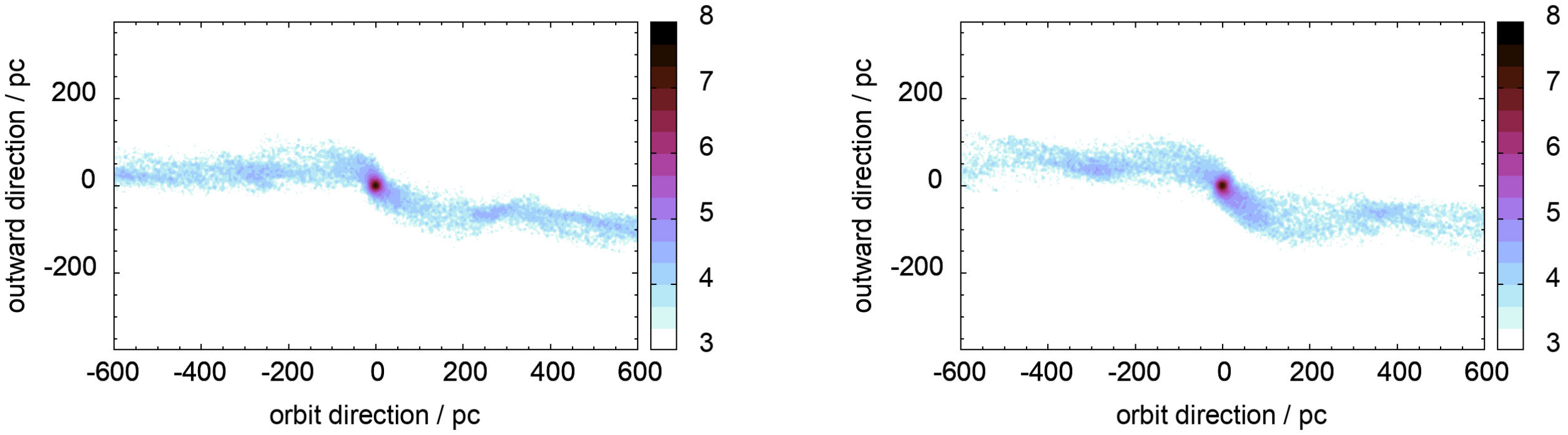

**Figure 41:** Simulated surface density of an open cluster of initial mass $5000\,M_\odot$ at an age of 600 Myr, computed with the PoR code (see Sect. 6.1) in Newtonian (left) and QUMOND (right) dynamics [152]. The Galactic center is towards the bottom of each panel and the orbital direction is to the right; the color scale is illustrative only. The QUMOND model develops a more lopsided tail structure, a consequence of the directional dependence of the EFE, whereas the Newtonian model remains close to symmetric. Whether real clusters show this signature is not settled: the four clusters analyzed in Refs. [152, 321] do contain more stars in their leading tails, but an automated search over 476 clusters found no net preference for either arm [1043], and a benchmarked reanalysis found a more populated leading arm in only 55% of the most reliably detected tails [1044]. Two of the four panels of Fig. 8 of Ref. [152] are reproduced.

The Gaia astrometric database led to the discovery of asymmetric tidal tails in the Hyades [1040, 1041], where the leading arm contains 65% of all tidal-tail stars; the earliest detections concerned the inner tails, while the asymmetry interpretation relies on subsequent membership analyses, including the compact convergent-point method of Ref. [1041]. This degree of asymmetry has been claimed to be incompatible with the evolution of a single star cluster in ND [1042], although such significance estimates are necessarily model dependent. For this test it is important that the clusters considered be on near-circular Galactic orbits, since eccentric orbits can generate apparent tail asymmetries even in ND, as is often relevant for GCs. In a MONDian context, low-mass open clusters are strongly affected by the EFE, and modeling their evolution consistently with a MOND field equation requires particle accelerations for discrete systems. As a first step, the QUMOND PoR code was again applied to the formation of tidal tails and compared to the Hyades, Praesepe, Coma Berenices (Melotte 111), and NGC 752 [152]: in QUMOND the asymmetry varies with time more strongly than in ND and reaches the observed values (Fig. 41), although the smoothed-density particle-mesh (PM) approach reaches its resolution limit for clusters of 2000-5000 $M_\odot$. A subsequent study of the Hyades, Praesepe, Coma Berenices, and COIN-Gaia 13 found that all their tidal tails contain more stars in the leading tail, and claimed the combined sample to be inconsistent with evaporation in ND [321]; the relevant asymmetry here is primarily a number asymmetry in the leading tail, the full tail length being harder to measure robustly.

On the other hand, an automated search for tidal tails in Gaia DR3 [1043], applied to the 476 clusters of the catalog of Ref. [1045], found that one-third of the clusters have one tail at least twice as populated as the other, but detected no statistical preference for the leading or trailing arm over the full sample, although some of the detected tails show strong line-of-sight overdensities of candidate members, and the shortest detected tails end only a few parsec outside the tidal radius [1046]. The Hyades themselves have symmetric tails up to $\approx$20 pc outside their tidal radius, the asymmetry growing continuously only beyond that distance [1042]. In a follow-up study benchmarking published tail-identification methods against numerical simulations, Ref. [1044] found that, among the most reliably detected tails, 38 of 69 clusters (55%) have a more populated leading arm and 41 of 69 (59%) a longer leading arm. Broad automated catalog searches remain sensitive to tail-detection and membership-selection systematics.

**MOND dissolution timescales** The first and simplest step towards collisional star cluster dynamics in MOND is to postulate the validity of Milgrom's law, formulated for circular motion in disk galaxies, in vectorial form for point-mass systems [38]. This has some drawbacks, as it was pointed out early on that a non-equal-mass isolated two-body system in deep MOND then suffers a self-acceleration, as linear momentum is not conserved [37]. However, the deep-MOND equations of motion of such a system can be derived from a time-independent Lagrangian in which the Newtonian masses are replaced by their square roots in both the kinetic and potential terms, possessing the same symmetries as the Newtonian two-body Lagrangian; numerical simulations show the Newtonian center of mass wobbling around a MOND center of mass that moves with constant velocity. This formulation also possesses an EFE. Nevertheless, its main serious inconsistency is that an internally Newtonian binary moves on an externally Newtonian, rather than MONDian, trajectory.

In ND the dissolution timescale of a star cluster is proportional to the inverse square root of the gravitational constant [1047]. Since the internal dynamics of open clusters is EFE-dominated in MOND, the effective dissolution timescale is expected to be shorter than the Newtonian one by the factor $\mu(g_{\rm ext}/a_0)$ [38, Eq. (60)]: solar-vicinity clusters should thus dissolve 8% faster than in ND, and MOND simulations of Hyades-type clusters in fact show a 25% faster dissolution [38]. Interestingly, observed disruption timescales are indeed shorter than Newtonian expectations: analyses of the catalog in Ref. [1048] and of the Gaia DR2 catalog of Ref. [1045] yield disruption timescales of $\approx$1.3-1.5 Gyr for a $10^4\,M_\odot$ cluster in the solar neighbourhood [1049], about 5 times shorter than obtained from Newtonian $N$-body simulations in a Galactic tidal field [1050], while the analogous analysis of the alternative Gaia DR2 catalog of Ref. [1051] gives 2.9 Gyr [1052], still shorter than the Newtonian expectation by a factor $\sim$2.5. The discrepancy is larger than the classical MOND-EFE prediction, so other astrophysical effects must contribute, but the sign of the effect is that expected in MOND.

The most recent development in MOND particle dynamics concerns QUMOND. Since the differential operator of the QUMOND field equation is linear, the potential is given by a Green's-function integral [36, Eq. (9)], and by treating particles as limits of Dirac sequences, the acceleration of an individual particle can be written as its Newtonian acceleration plus a QUMOND contribution expressed as a three-dimensional integral [150, Eqs. (18) & (19)]. Unlike in ND, the relative motion of a two-body system is then *not* equivalent to a test particle orbiting a central particle of combined mass: the relative acceleration between two $1\,M_\odot$ stars separated by of order the MOND radius is boosted by a factor 1.2 to 1.3 for the simple transition function, versus 1.44 for the effective one-body system [150]. Numerical treatments of wide binaries have so far sidestepped the non-linearity of MOND by adopting the effective one-body description (see Sect. 4.3), and may therefore overestimate the MOND effect, a caveat also directly relevant to the wide-binary tests discussed in Sect. 4.3. The Green's-integral particle accelerations have since been optimized and combined with an embedded Runge-Kutta integrator [1053], opening the way to remodeling wide binaries and, by straightforward extension, to collisional $N$-body modeling of open clusters and the Solar system in QUMOND; the analogous programme in AQUAL requires solving three-dimensional non-linear Fredholm integral equations of the second kind [150]. Existing $N$-body and hydrodynamical codes for MOND simulations are described in detail in Sect. 6.

# 5 Relativistic Theories and Cosmology

**Coordinators:** Luc Blanchet & Mordehai Milgrom

## 5.1 Preamble – fundamental questions

**Contributors:** Will Barker, Luc Blanchet, Mordehai Milgrom, Richard Woodard

### 5.1.1 Generalities

It has been clear right from the outset that MOND requires a relativistic formulation. This is, firstly, because we think that relativity is the adequate framework for dynamical laws. And, secondly, because besides the NR galactic dynamics, which MOND tackled initially, there are relativistic phenomena – such as cosmology and gravitational lensing – that also exhibit mass discrepancies of the kind that MOND aims to account for without DM or with some kind of modified dark matter (MDM). Such a relativistic MOND theory must account for the following:

1. The wealth of observational laws, regularities, and phenomena exhibited by the dynamics of galactic systems, for which NR MOND accounts so well, as detailed in Sect. 1.1;

2. The observations of gravitational lensing, as detailed in Sect. 1.1 and Sect. 2.4;

3. The fact that gravitational radiation propagates at the speed of light – even as it passes in regions of space that exhibit mass discrepancies – as evidenced by the multi-messenger observation of a binary neutron star merger [412];

4. All aspects of the observed cosmology, accounting, in particular, for the effects that are conventionally attributed to DM, including the cosmological expansion history, the pattern of the CMB anisotropies, baryonic acoustic oscillations, and structure formation;

5. The observed phenomenology on small scales, as described in Sect. 4, such as constraints on solar-system dynamics (see Sect. 4.2).

There are other intriguing, if less pressing, observations that we may want a fundamental MOND theory to account for. One of these is the fact that the ratio of the average cosmic densities of “dark matter” and baryons is of order unity (approximately 5, to be specific). This coincidence is intriguing, and arguably calls for an explanation, because, as far as we know, the two densities were fixed at very different epochs, and by very different physical processes.[17]

Another remarkable observation – more at the heart of MOND, and perhaps even more begging for an explanation – is the numerical “coincidence” between the MOND acceleration constant $a_0$ and two cosmological acceleration parameters, noted already at the time of MOND’s advent, and reviewed in Ref. [177]. From Table 2 in Sect. 1.1 we know that $a_0 \simeq 1.2 \times 10^{-10}\,\mathrm{m/s^2}$, as measured in several independent ways. From the Hubble-Lemaître constant $H_0$ and the “dark-energy” curvature, $\Lambda$, one can form the two acceleration parameters

$$a_H \equiv cH_0, \qquad\qquad a_\Lambda \equiv c^2\sqrt{\frac{\Lambda}{3}}. \tag{77}$$

[17] DM types and scenarios that could purportedly account for this coincidence are reviewed, e.g., in Refs. [1054, 1055], and a possible explanation within MOND without DM in Ref. [1056] (see also Sect. 5.5.2).

In particular, if $\Lambda$ represents a cosmological constant, then $a_\Lambda$ is the surface gravity of the horizon of de Sitter space-time [1057] whose curvature radius is $(\Lambda/3)^{-1/2}$. With $H_0 \simeq 70\,\mathrm{km/s/Mpc}$ and $\Lambda \simeq 1.466\,10^{-52}\,\mathrm{m}^{-2}$ (or $\Lambda \simeq 3.827\,10^{-122}$ in Planck units) this gives the following numerical coincidences

$$a_0 \simeq \frac{a_H}{2\pi} \qquad \text{and} \qquad a_0 \simeq \frac{a_\Lambda}{2\pi}. \tag{78}$$

Some general thoughts on how such a coincidence (either of the two) can arise are discussed in Ref. [177]. It is clear, generally, that if such a coincidence is fundamental, it will have to find its explanation within a relativistic theory, since it involves cosmology, and as is witnessed by the appearance of $c$ in Eq. (78). Indeed, it follows naturally in several relativistic MOND formulations that $a_0$ should be of the order of $a_\Lambda$, although the exact value of their ratio is not dictated by these theories. These theories include bimetric MOND (BIMOND, Sect. 5.5.2) and variable-$G$ MOND (VGMOND, Sect. 5.5.2), relativistic dipolar dark matter (DDM, Sect. 5.6.1), and the Khronon theory (Sect. 5.4.4). See also the taxonomy of MOND theories in Fig. 42 below.

The fact that today $a_H \simeq a_\Lambda$ is intriguing in itself. While this may not be directly related to MOND, it does raise a crucial question: The expansion rate varies with cosmic time, while the DE, even if somewhat variable, is nearly constant in comparison. Thus both coincidences cannot have held across cosmic history. Then, if one of these coincidences is indeed fundamental, and needs to be accounted for by a relativistic theory, which of the two is it? If the former, then $a_0$ will be found to vary with cosmic time; if the latter, $a_0$ should be found to be constant (or nearly constant). We do not yet have a definitive observational answer to this question, with only weak limits on the variability of $a_0$ [478, 1058].

In the relativistic MOND theories mentioned above, an acceleration (or length $\ell_{\mathrm{M}} \equiv c^2/a_0$) enters the Lagrangian in two roles; in one as a proxy for a cosmological constant, and in another as the critical acceleration scale in galaxy dynamics. Based on parsimony, one takes these two appearances to be defined by one and the same constant. This reasonable assumption leads to the near equality of Eq. (78). Such an assumption would be justified if both cosmology and local dynamics are affected by the same agent that leaves its imprint in the form of $a_0$ on both. However, as effective theories, these are silent on the possible, more fundamental, meaning of this parameter.

But the coincidence may also be telling us that we have so far been going the wrong way about constructing theories. In all theories propounded to date, the theory comes first; local dynamics and cosmology are then treated as independent systems described by solutions of the theory. But the coincidence in Eq. (78) may indicate that we need to describe cosmology and local systems as parts and parcels of the same system. Namely, that local (e.g., galactic) dynamics cannot be formulated or understood in isolation, but that cosmology and galactic dynamics constitute an inseparable system that the theory must treat as unity (in the spirit of Mach's principle). In such a theory, there will be no room for two acceleration constants; the constant that characterizes cosmology necessarily fixes the one that appears in galactic dynamics. This, for example, is the case in the MOND-from-vacuum framework [1059] to be briefly discussed in Sect. 5.7.1, and this may also be a feature of the emergent gravity scenario reviewed in Sect. 5.8.1; however, we note that none of these ideas constitute a full-fledged theory yet.

Whether the coincidence described in Eq. (78) is fundamental or only accidental, it has some important “practical” implications; some of these are reviewed in Ref. [177]. One implication that is especially pertinent for the construction of relativistic theories is that there are no local (“sub-Universe”) systems that are both of (relativistically) strong field ($GM/r \simeq c^2$) and in the MOND regime ($GM/r^2 \lesssim a_0$). The two requirements would imply that the system's size is larger than the MOND length: $r \gtrsim \ell_{\mathrm{M}} = c^2/a_0$. But, according to the coincidence expressed by Eq. (78), $\ell_{\mathrm{M}}$ is larger than the “size of the Universe”; i.e., the Hubble distance, and the de Sitter radius defined by $\Lambda$ (see also Fig. 2). This means, in turn, that the only strong-field, relativistic system a MOND theory is called to describe is the Universe at large (in addition to phenomena such as GWs and gravitational lensing, which are, however, weak-field, if relativistic, phenomena). In particular the only BHs that are in the MOND regime would have an horizon at least the size of the Universe.

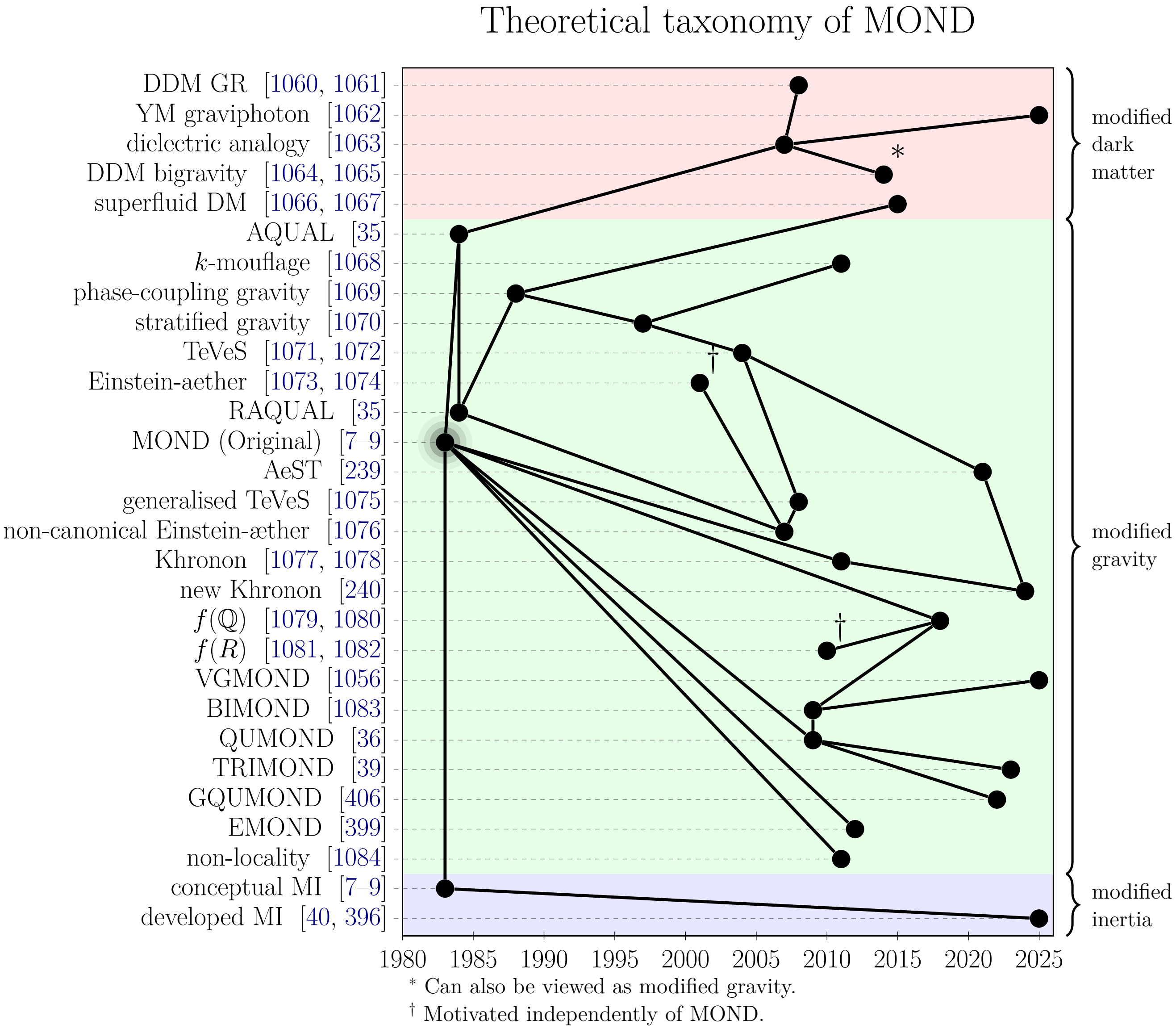

**Figure 42:** Theoretical taxonomy of selected MOND theories discussed in this section, showing their historical development, relationships and specific nature. The theories are classified following three main categories: modified gravity, modified dark matter, and modified inertia. The Einstein-æther and $f(R)$ theories are distinguished as not being motivated by MOND. The DDM bigravity is hybrid, as it can be viewed as both MG and MDM.

### 5.1.2 Classification of theories

Practically all full-fledged relativistic MOND theories propounded to date can be described as MG or MDM effective theories. “Effective” in that their starting point is an action principle, supposed to describe some more fundamental, microscopic, “physical” concept.

- “MG” describes theories that modify only the Einstein-Hilbert, gravitational action of GR. For most MG theories, the modification is in the addition of some extra fields besides the metric spin-2 field of GR: scalar, vector, or even an extra spin-2 field. Examples of such theories are the Relativistic AQUAL (RAQUAL) theory [35], the tensor-vector-scalar (TeVeS) theory [1071, 1072], and, more advanced in this vein, the BIMOND [1083], AeST [239], and Khronon [240] theories.[18]

- “MDM” describes theories that, as in the DM paradigm, assume the existence of some form of matter with exotic properties, in addition to baryons, whose unusual effects on, or interaction with, baryons produce the MOND phenomenology on galactic scales, while it plays the same role as DM in cosmology. The class of DDM models (e.g., [1060, 1061]) belong to this category, as well as the superfluid DM (SFDM) model [1066, 1067, 1085].

There are also some models that involve both a modification of gravity and a modification of DM; those models can be called “MG-MDM” or “hybrid”. An instance is the DDM bigravity model described in Sect. 5.5.4. In addition, theories that modify (also) other parts of the action, in particular the free matter actions for ordinary matter (without invoking DM), can be called modified-inertia “MI” theories – since inertia is encapsulated in the free actions of the matter DoFs.

So, a possible classification of MOND theories is to MG, MDM, and MI theories. Following this classification, and as a way of summary and introduction to the following sections, Fig. 42 represents a possible taxonomy of most existing MOND theories. Since to date we do not have full-fledged MI theories, we shall concentrate on MG and MDM, and discuss only briefly some issues concerning MI theories, in Sect. 5.7.

A theorem by Lovelock [1086] states that GR is the only theory that (i) is defined in four dimensions, (ii) is derivable from an action with special relativity as its zero-gravity limit, (iii) has as the only gravitational DoFs the components of a single metric, (iv) has field equations that are of second order, (v) is local.

Thus, effective, relativistic MG extensions of MOND must break with one of the restrictions of Lovelock’s theorem. This necessity is also imposed on us for another reason that is specific to MOND: In a MOND theory, we must identify a quantity constructed from the gravitational DoFs that has the dimensions of an acceleration, which, when compared with $a_0$, tells us whether we are in the MOND or in the GR regime. But, we cannot construct such a covariant quantity from a single metric and its first derivatives, since the Christoffel symbol, which may play the role of an acceleration, is not a tensor.

In light of this, we can classify MG theories according to which of the Lovelock premises they violate. In principle, a MG theory can violate more than one of the Lovelock premises. But, each such violation complicates the theory in some way, so parsimony has dictated only one departure in all the theories propounded to date.

As we shall see, most relativistic MG theories depart from GR by employing gravitational DoFs besides the metric. The extra fields then enable one to construct scalars built from first derivatives that have dimensions of acceleration, and which serve as indicators of where we are with respect to the MOND regime.

[18] The AeST and Khronon theories can be described as effective, relativistic MG theories that encompass MOND in weak-field, quasistatic situations.

In this context, it is helpful to note that Nature has thus far proven to be remarkably economical in its introduction of fundamental bosonic DoFs, and so it is chiefly the effective theory interpretation that lends credence to the use of new, non-gauge fields, as in the above MG theories. Introducing such non-gauge fields contrasts with the conservative standpoint, that every force-carrier arises from an underlying gauge principle which uniquely determines the coupling between the bosonic fields and the other fields (particles) and the full non-linear phenomenology. This paradigm is attractive because it is strongly predictive. GR itself strictly obeys this principle, as it is the classical theory of a spin-2 field, with the general covariance of GR reducing to the gauge invariance of the spin-2 field at the linear approximation. The only known exception to the gauge principle occurs in the electroweak sector because the “gauge” bosons are massive. Even in this case, however, the Higgs field and the symmetry breaking were introduced in the face of strong evidence, so as to make the fundamental gauge invariance to be compatible with the measured masses of bosons.

If one repudiates DM, as MG models do, there is overwhelming evidence that GR breaks down in the limit of low accelerations (see Sect. 1). One can wonder then whether one should, in constructing relativistic MG theories, strive to motivate all extra fields with a gauge symmetry. In practice, this would appear too restrictive, arguably to the point of being paralyzing. Indeed, we should not be discouraged in the use of extra non-gauge fields, so long as we are engaging in *phenomenological* model-building. Phenomenological models, constructed in response to this large body of phenomenological evidence, do not propose that gravity is exempt from the gauge principle at some fundamental level. Rather, the connection to fundamental theory remains to be worked out in detail.

We however note that, when considering alternative models of the MDM type (instead of MG), the use of the gauge symmetry can permit one to connect the model to fundamental physics, e.g. justifying the model as being due to a new, supposed-to-be fundamental sector of particle physics. An example of this approach to MDM *à la* MOND is the non-Abelian Yang-Mills graviphoton model [1062] described in Sect. 5.6.2, which is based on the $SU(2)$ gauge symmetry, and permits one to recover in a natural way the DML.

Other MG MOND theories depart from the Lovelock premises by breaking general coordinate (or diffeomorphism) invariance. For instance one may have a theory which depends only on the metric, but is only invariant under the subgroup of diffeomorphisms leaving invariant some preferred time foliation. Such a theory would imply a breaking of the local Lorentz invariance (LLI). The Khronon theories [240, 1077, 1078], when written in coordinates adapted to the time foliation, are of this type. Another example is the MOND theory described in Ref. [1079], which also purely depends on the metric.

We note that such non-covariant theories may be thought of as holding in a fixed gauge (or fixed class of coordinate systems), and that they can be “covariantized” – i.e., generalized to a covariant theory that applies in all coordinate systems – by the introduction of extra DoFs, so-called Stückelberg fields [1087]. For instance this is the role of the Khronon field, to be the Stückelberg field which permits us to restore the broken diffeomorphism invariance. And, in the noncovariant theory of Ref. [1079], the covariantized version is the MOND adaptation of a $f(\mathbb{Q})$ theory, which introduces as extra DoF the connection of a flat metric.

Yet other MG MOND theories depart from the Lovelock premises by forgoing locality. In Sect. 5.5.1, a non-local MOND theory employing a single metric is described, whose action involves the gradient of the *inverse* scalar d’Alembertian operator acting on the Ricci scalar.

Because some MG MOND theories may be plagued with a ghost, let us insist again that in all these theories we are very likely dealing with a low energy effective field theory, rather than an extension of a fundamental theory. This is deeply rooted in the phenomena we seek to explain, which seem to be limited to very large structures in comparison with microscopic scales,[19] and it has important implications concerning the numerous “no-go” theorems which constrain fundamental theory. For example, it is well known that there can be no fields of spin 3 or higher on a flat space-time background which interact with only a finite number of fields through local terms involving no more than second derivatives [1088]. This is a powerful obstacle to extensions of fundamental theory; but, it does not precludes the existence of atomic and molecular systems with arbitrarily high angular momenta. Those systems are not fundamental but they might be all we need to explain phenomena on large scales. Similarly, the fact that fundamental bosonic strings can exist only in $D = 26$ spacetime dimensions [1089] does not prevent us from tying our $D = 4$ shoes. And one can observe that the explosive instability associated with ghosts derives from the infinite volume of phase space in the ultraviolet [1090]. Any local, fundamental theory with ghosts has them at all scales, so interacting ghosts are fatal to a fundamental theory, but a low energy effective field theory need not even apply in the ultraviolet [1091]. We provide further comments on ghosts in Sect. 5.5.5.

**Notation:** Below we shall describe most MOND theories (whether MG or MDM) interchangeably by their action, denoted $S$, or by their Lagrangian $L$, or by their Lagrangian density $\mathcal{L}$, which are related by $S = \int \mathrm{d}t\, L$ and $L = \int \mathrm{d}^3\mathbf{x}\, \mathcal{L}$ (with three-dimensional volume element denoted $\mathrm{d}^3\mathbf{x}$ or $\mathrm{d}^3x$ or $\mathrm{d}^3r$, and with $\mathrm{d}^4x = c\mathrm{d}t\mathrm{d}^3\mathbf{x}$). We generally use the sign conventions of Misner, Thorne and Wheeler [1092] and notably the mostly plus signature: $(-1, 1, 1, 1)$. We often try to keep explicit the factors of $G$ and $c$.

[19] Of course MOND is defined by a characteristic scale of *acceleration*, not of distance. However, all of the structures for which there is evidence that MONDian gravity supersedes GR are vastly larger than the characteristic scales of extensions of fundamental theory.

## 5.2 Insightful analog models

In considering candidate theories for a new range of phenomena – whose nature and foundations are still little understood – it may be useful to envisage and employ models that build on other physical phenomena that exhibit some similar behavior patterns. Such models, even if unrelated physically to the phenomena at hand, may be useful in elucidating aspects of the new phenomena that are more difficult to notice without the models; they may also point the way to developing theories for the new phenomena. This is possible because the models are based on physics that is much better understood and well-studied than the phenomena they model, and so they may be much more amenable to development and exploration. Such models can then serve as scaffolds for constructing the desired theories, later to be removed, or they may remain as some physical basis for the new theory.

A famous example is Maxwell's reliance on mechanical models of the electromagnetic æther, involving vortices and idle wheels, to describe and elucidate various electromagnetic phenomena: magnetic phenomena, electric currents, statical electricity, and the action of magnetism on polarized light [1093].

Closer to the present subject, an analog model for gravity near a black-hole horizon, with the emission of Hawking radiation, has been proposed in Ref. [1094], and various models of general-relativistic gravity are reviewed in Ref. [1095]. Analog models for relativistic gravity and inertia of massive particles in acoustic “spacetimes” were presented in Ref. [1096]. All these, however, reproduce and mimic aspects of standard, relativistic dynamics, without elements of MOND.

One branch of analog models that were proposed in connection with MOND emerged after it was realized that many aspects of MOND NR phenomenology can be accounted for by a nonlinear modification of the Poisson equation for the gravitational potential, $\phi$ – the AQUAL theory [35],

$$\boldsymbol{\nabla} \cdot \left[ \mu(|\boldsymbol{\nabla}\phi|/a_0) \boldsymbol{\nabla}\phi \right] = 4\pi G\rho, \tag{79}$$

generalizing the Poisson equation, for which $\mu \equiv 1$. It has been noted [400] that a similar equation describes quite a few apparently unrelated physical problems.

For example: (i) it describes the shape of a membrane of extremal area, subject to a dictated boundary and to applied forces (represented by $\rho$); (ii) it describes the electric potential in a nonlinear medium whose dielectric constant depends on the field strength; (iii) it describes the flow field in a potential, stationary, fluid with a barotropic equation of state $p = p(\varrho)$, where $\varrho$ is the fluid density ($\rho$ then represents the density of fluid sources, and is not related to $\varrho$). More examples can be found in Ref. [400].

The first two of the above analogs [(i) and (ii)] have inspired the two models described in some detail below. These particular models may, in fact, turn out to be more than mere mathematical analogs, as they may point to some physics at the roots of MOND. In particular the dielectric analog (ii) has inspired several relativistic theories for MOND falling under the name of DDM – these are part of the larger class of MDM theories, see Fig. 42.

### 5.2.1 The membrane picture of MOND

**Contributor:** Mordehai Milgrom

Inspired by the various membrane-world pictures that have been propounded in, e.g., Refs. [1097–1100] – which, however, do not seem to have aspects directly pertinent to MOND – a simple membrane-world model has been developed, with MOND in mind. In this simplistic MOND membrane model [1101, 1102], our space is taken to be a closed membrane, with the topology of a three-dimensional sphere, embedded in a higher-dimension flat space.[20] With the simple model, one hopes to derive the NR, MG MOND theory, AQUAL, whose field equation for the gravitational potential is Eq. (79), and whose Lagrangian is of the form

$$L \propto \int \mathcal{F}\left[(\nabla\phi/a_0)^2\right] \mathrm{d}^3r, \tag{80}$$

with $\mu(x) \propto \mathcal{F}'(x^2)$. This model was inspired by an analog mechanical problem [1102]: The shape of a “membrane”, embedded in a (Euclidean) space with one codimension, is determined by extremizing some “energy functional”. For example, when the energy of the membrane is proportional to its volume, its shape extremizes a functional of the form shown in Eq. (80), with $\mathcal{F}(y) \propto (1+y^2)^{1/2}$ (not what is needed in MOND), where $\phi/a_0$ then stands for one of the coordinates in the embedding space. Effects of gravity among masses in the membrane emerge in the presence of a gravitational field, $a_0$, in the embedding space. $\phi/a_0$ is then the coordinate along the external field, and $\phi$ is the emergent gravitational potential in the membrane.

Extending this mechanical model, one envisages a membrane that has a mass density $\sigma$ and tension $T$ – both could be identified with the corresponding attributes of the quantum vacuum. In the NR description, there is one extra dimension. The membrane is subject to a central gravitational potential field in the embedding space, $\varepsilon(\xi)$, where $\xi$ is the radial coordinate in the embedding space, measured from the center of the force. $\varepsilon(\xi)$ couples linearly to masses (as in gravity). In equilibrium, and neglecting to lowest order mass inhomogeneities, $\rho \ll \sigma$, on the membrane ($\rho$ represents the baryon mass distribution), the membrane attains a spherical shape centered at the origin, with a radius $\ell_0$ that is determined by the balance of the tension with the central force. For a three-dimensional membrane, the global tension force is $F_T \sim T\ell_0^2$ and the total gravitational force $F_G \sim \varepsilon'(\ell_0)\sigma\ell_0^3$, up to a numerical factors coming from the spherical geometry ($\varepsilon' \equiv \mathrm{d}\varepsilon/\mathrm{d}r$). We take the central force to be attractive on positive masses (e.g., on $\sigma$), $\varepsilon' > 0$, and the tension tending to inflate the membrane.

Balance between the forces then fixes $\ell_0$ to be the solution of

$$a_0 \equiv \varepsilon'(\ell_0) \sim T/\sigma\ell_0 = c^2/\ell_0, \tag{81}$$

where $c \equiv (T/\sigma)^{1/2}$ is the speed of propagation of small perturbations on the membrane. $T$ and $\sigma$ may depend on how stretched the membrane is, i.e., on the radius of the membrane – in which case the relevant values are those they have at balance. But they may also be constants, as is the case for the vacuum energy-momentum tensor, where they depend only on microphysics.

The membrane radius at equilibrium, $\ell_0$, and the mean curvature of the membrane at equilibrium, $\ell_0^{-2}$, appear, respectively, as the “de Sitter radius”, and as the associated cosmological constant, in the physics confined within the membrane.

Masses on the membrane, of density $\rho(\mathbf{r}) \ll \sigma$, where $\mathbf{r}$ is the (Cartesian) position vector within the membrane, produce indentations, described by $\xi(\mathbf{r}) = \ell_0 - \zeta(\mathbf{r})$ on the membrane, see Fig. 43 below. If these are shallow, i.e., if $\zeta \ll \ell_0$, we can write the potential energy of these indentations, due to the external field $\varepsilon$, as

$$\int \varepsilon[\xi(\mathbf{r})]\rho(\mathbf{r})\mathrm{d}^3r \approx -\int \varepsilon'(\ell_0)\zeta(\mathbf{r})\rho(\mathbf{r})\mathrm{d}^3r \ + \ \text{const} = \int \phi(\mathbf{r})\rho(\mathbf{r})\mathrm{d}^3r \ + \ \text{const}, \tag{82}$$

[20] The hope is that such a model can be generalized to yield relativistic theories, for example, starting from a membrane with de Sitter topology and geometry, embedded in a higher-dimensional spacetime.

where $\phi(\mathbf{r}) \equiv -a_0\zeta(\mathbf{r})$, is thus to be identified with the NR MOND potential.

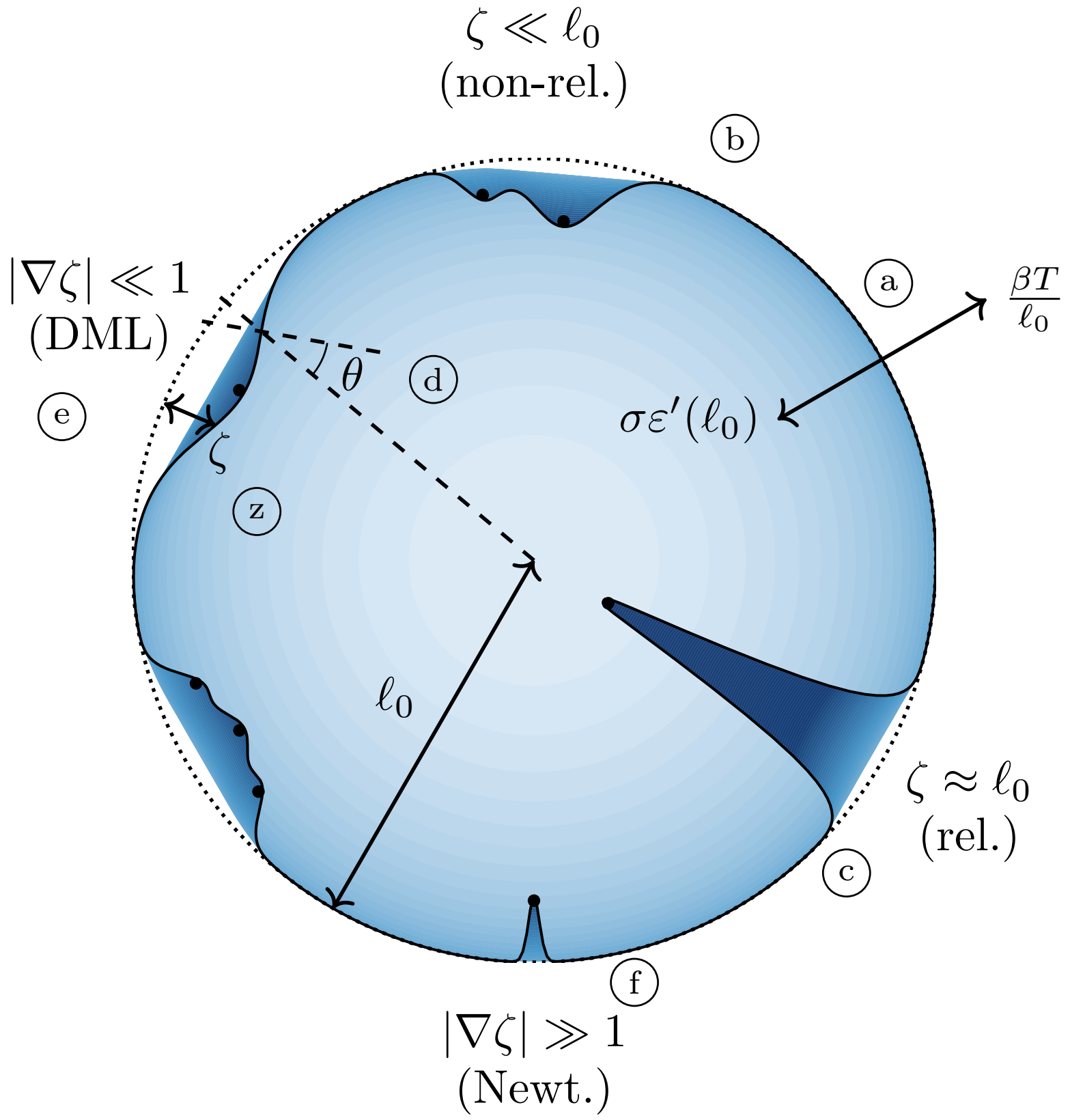

$$\phi/c^2 = -a_0\zeta/c^2 = -\zeta/\ell_0 \qquad \boxed{\phi = -a_0\zeta} \qquad tg(\theta) = |\vec{\nabla}\zeta| = |\vec{\nabla}\phi/a_0|$$

$$c^2 \approx T/\sigma \qquad a_0 \equiv |\varepsilon'(\ell_0)|$$

**Figure 43:** Schematics of the membrane dynamics: The membrane (of density $\sigma$) and masses on it couple to a spherical potential $\varepsilon$ in the embedding space. The membrane thus attains an on-average spherical shape of radius $\ell_0$, for which the force due to membrane pressure (tension), $T$, which per unit volume is $\beta T/\ell_0$ ($\beta$ is a geometrical factor of order unity) is balanced by the force per unit volume $\sigma\varepsilon'(\ell_0) \equiv \sigma a_0$ (encircled “a” in the figure). The speed of propagation of perturbations on the membrane is $c^2 = \alpha^{-1}T/\sigma = (\beta\alpha)^{-1}\ell_0 a_0$ ($\alpha$ of order unity). The NR gravitational potential $\phi \equiv -a_0\zeta$, where $\zeta$ is the local departure from sphericity (encircled “z”). A shallow depression $\zeta \ll \ell_0$, which is equivalent to $|\phi| \ll c^2$, characterizes NR gravity (encircled “b”), an approximation that is broken where $\zeta \not\ll \ell_0$ (encircled “c”). $\theta$ is the angle between the normal to the membrane and the radial direction (encircled “d”). The limit $|\tan\theta| \ll 1$ – the same as $|\boldsymbol{\nabla}\zeta| \ll 1$, and the same as $|\nabla\phi| \ll a_0$ – corresponds to the DML (encircled “e”), while $|\tan\theta| \gg 1$ is the Newtonian limit (encircled “f”).

The gravitational Lagrangian in Eq. (80) is the energy function of the membrane; i.e., the extra energy it costs to distort the spherical membrane into the shape $\xi(\mathbf{r})$. The argument of the Lagrangian density, $\mathcal{F}$, has a geometrical meaning: it is $(\nabla\phi/a_0)^2 = \tan^2\theta$, where $\theta$ is the angle between the normal to the membrane and the radial $\xi$ direction, see Fig. 43.

The preferred (radial) direction in the embedding space – defined by the gravitational force field – thus dictates which coordinate is to be interpreted on the membrane as the gravitational potential. And, importantly, it also enters the energy functional of the membrane, as it defines the angle $\theta$. This indicates that to get a MOND-like phenomenology on the membrane, an additional interaction of the membrane with the external field is needed, one that depends also on their relative orientation.

The model is rather primitive at present. But it already has several important consequences, which, hopefully, will carry to more sophisticated models:

1. The dimensionless ratio, $|\boldsymbol{\nabla}\phi/a_0| = \tan\theta$, which we want to appear in the argument of the Lagrangian density, has a simple geometrical meaning. Such a geometrical meaning does not appear in any MOND theory to date.

2. The model accounts naturally for the fact the MOND hinges on accelerations, and shows how $a_0$ emerges naturally as a constant in local gravity.

3. The “old cosmological constant problem” – namely, the fact that a very large cosmological constant, expected from quantum field theory, does not show up in Nature – is absent here, because the “vacuum” here does not self gravitate. Large as they may be, $\sigma$ and $T$ themselves disappear from the dynamics in the membrane, and of the membrane itself. They do not determine the mean curvature of the membrane; this is determined by $T/\sigma$ and $\varepsilon$, as per Eq. (81).

4. The value of $a_0$ turns out, inescapably, to be given by $a_0 \sim c^2/\ell_0$, which would account for the $a_0$-cosmology coincidence, Eq. (78).

5. The “new cosmological constant problem” is naturally solved, as the small value of the cosmological constant – i.e., the large value of $\ell_0$ – is unrelated to microphysics, as encapsulated, e.g., by the Planck length. It is determined by (the weakness of) the field $\varepsilon$.

The approximation of small perturbations on the membrane’s spherical shape breaks down when $\zeta \not\ll \ell_0$, i.e., $|\phi| \not\ll c^2$ ($a_0$, and the relation between $\phi$ and $\zeta$ are relevant only for this case). This is similar to the relativistic breakdown of ND. The DML corresponds to $\tan\theta \ll 1$; namely, to small angles between the membrane normal and the radial direction. The Newtonian limit is when the “walls” of the indentation are steep. As in the real world, this membrane world does not allow systems that are both relativistic, hence $\zeta \sim \ell_0$, and in the DML, which would mean that $|\boldsymbol{\nabla}\zeta| \ll 1$.

The general schematics and various relations that underlie the membrane model are shown in Fig. 43, streamlined from that shown in Ref. [1102].

Some desiderata and possible future directions in developing this model are as follows:

1. Find plausible reasons for a membrane energy function that aligns with MOND.

2. Extend to relativity, at the level of sophistication on a par with that in Refs. [1097–1100]. Gravity is described by many “potentials”; so, presumably we shall need to consider more extra dimensions, with a given geometry in the embedding space, replacing the simple NR radial potential field.

3. For example, describe the membrane as a 4-dimensional de Sitter sphere.

4. Ensure that the solutions of the old and new cosmological constant problems survive in a more realistic theory.

### 5.2.2 The dielectric analogy of MOND

**Contributors:** Luc Blanchet, Emeric Seraille

The MOND equation in the AQUAL form of Eq. (79) enjoys a remarkable analogy with the Gauss law of standard electrostatics for the electric field inside a polarizable dielectric medium [1063]. The analog of the electric field $\boldsymbol{E}$ is the gravitational field $\boldsymbol{g} = -\boldsymbol{\nabla}\phi$, while the analog of the displacement field $\boldsymbol{D}$ in the electrostatic case (see the Fig. 44) is

$$\boldsymbol{D} \;\longleftrightarrow\; \mu\,\boldsymbol{g} = \Big(1+\chi\Big)\,\boldsymbol{g} = \boldsymbol{g} - 4\pi G\,\boldsymbol{\Pi}, \tag{83}$$

where we write the MOND IF in the form $\mu = 1 + \chi$, with $\chi$ interpreted as a coefficient of “gravitational susceptibility”. Then $\boldsymbol{\nabla}\cdot\boldsymbol{D} = \rho_{\text{free}}$, where $\rho_{\text{free}}$ is the density of free charges in electrostatics (cf. the caption of Fig. 44), is the analog of the AQUAL equation. As in dielectrics, the susceptibility coefficient is a function of the norm of the gravitational field: $\chi = \chi(g)$. The “gravitational polarization” $\boldsymbol{\Pi}$ is aligned with the gravitational field and given by

$$\boldsymbol{\Pi} = -\frac{\chi}{4\pi G}\,\boldsymbol{g}. \tag{84}$$

In such interpretation $\chi$ characterizes the response of a non-linear “dipolar gravitational” medium to an applied gravitational field. The polarization masses are naturally interpreted as the DM, in this case the DDM, with effective density given by

$$\rho_{\text{DDM}} = -\boldsymbol{\nabla}\cdot\boldsymbol{\Pi}. \tag{85}$$

For the moment we have just stated a formal analogy. However, let us show that this analogy could actually be deeply rooted to MOND, and point the way towards a physical explanation for MONDian DM [1063]. To see that, let us view the digravitational medium as consisting of individual dipole moments $\boldsymbol{\pi}$ with number density $n$, so that the polarization is $\boldsymbol{\Pi} = n\,\boldsymbol{\pi}$. Furthermore, following the dielectric analogy, let us suppose that the dipoles are made of a doublet of particles, one with positive gravitational mass $m_{\text{g}} = +m$ and one with negative gravitational mass $m_{\text{g}} = -m$, with the inertial mass of both types of particles being positive and given by $m_{\text{i}} = +m$. If the two masses $m_{\text{g}} = \pm m$ are separated by the spatial vector $\boldsymbol{\xi}$, pointing toward the direction of the positive mass, the dipole moment and polarization are

$$\boldsymbol{\pi} = m\,\boldsymbol{\xi}, \qquad\quad \boldsymbol{\Pi} = r\,\boldsymbol{\xi}, \tag{86}$$

where $r = m\,n$ is the gravitational-mass density of the dipole moments.

In the gravitational field of an external mass (made of ordinary matter) the ordinary particle $(m_{\text{i}}, m_{\text{g}}) = (m, m)$ is accelerated toward the external mass, but the exotic particle $(m_{\text{i}}, m_{\text{g}}) = (m, -m)$ is repelled. Thus the external field exerts a torque on the dipole moment which tends to align it with (and in the same direction as) the gravitational field. Comparing with Eq. (84) we conclude that the susceptibility coefficient $\chi$ must be negative in the gravitational case,

$$\chi < 0, \tag{87}$$

contrary to the electrostatic case where $\chi_e > 0$. This simply results from the fact that alike masses attract each other while opposite ones repel, and corresponds to “anti-screening” of the external mass by the polarization masses (as opposed to the usual screening occurring in dielectrics).

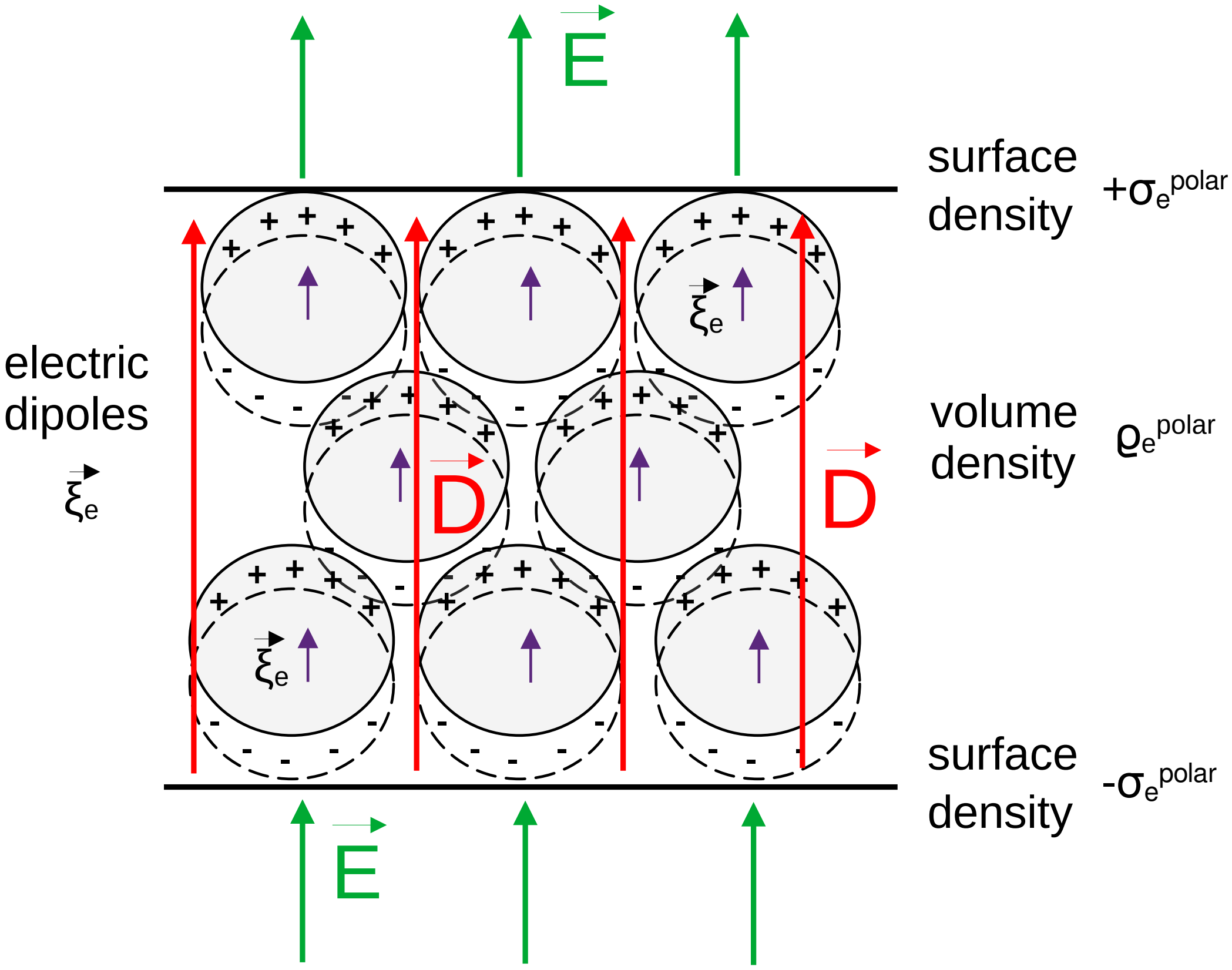

**Figure 44:** Inside a dielectric material, embedded in an external electric field $\boldsymbol{E}$, the electric charges are displaced from their equilibrium positions, causing electric polarization. The dielectric displacement field is defined such that $\boldsymbol{\nabla} \cdot \boldsymbol{D} = \rho_{\text{free}}$ where $\rho_{\text{free}}$ is the density of free charges generating the external field. Thus, the displacement field $\boldsymbol{D}$ differs from the electric field $\boldsymbol{E}$ due to the polarization of the medium, $\boldsymbol{D} = \epsilon_0 \boldsymbol{E} + \boldsymbol{\Pi}_e$ where $\boldsymbol{\Pi}_e$ is the electric polarization related to the polarization (bounded) charges in the medium with $\rho_{\text{polar}} = -\boldsymbol{\nabla} \cdot \boldsymbol{\Pi}_e$. Furthermore, the electric susceptibility $\chi_e$ is defined as the proportionality coefficient between the electric field and the polarization, $\boldsymbol{\Pi}_e = \epsilon_0 \chi_e \boldsymbol{E}$. In nonlinear dielectric media the susceptibility is a function of the norm of the electric field: $\chi_e = \chi_e(E)$. (See [1103] for a standard textbook).

The result (87) is crucial, as it is predicted by MOND: indeed, we have $0 < \mu < 1$ in a straightforward interpolation between MOND and the Newtonian regime, hence $\chi < 0$ and we have even $\chi \simeq -1$ in the MOND regime. This supports the interpretation of the polarization masses as the DM we see in galaxies – i.e., $\rho_{\text{DDM}}$ given by Eq. (85) – resulting from a polarization mechanism in the gravitational field of the galaxy.

The second important feature of the model is that, since the microscopic constituents of the dipole $(m, m)$ and $(m, -m)$ repel each other gravitationally, one must invoke an additional attractive interaction, of non-gravitational origin, acting only on the DM constituents, to oppose to the gravitational field and permit one to reach some stable equilibrium situation.

Finally it is tempting to interpret the polarizable DM medium as a sea of virtual pairs of particles and antiparticles. Although this idea poses a lot of problems, let us examine a few orders of magnitude that such hypothetical medium would have. We thus suppose that the doublets of particles $(m, \pm m)$ are actually virtual particle-antiparticle pairs, with polarization field and individual dipole moments given by Eq. (86). The separation between particles and antiparticles should be of the order of the Compton wavelength, $\xi \sim \lambda_{\rm C} \equiv \hbar/(mc)$, thus

$$\Pi \sim \frac{n\hbar}{c}. \tag{88}$$

On the other hand, in the MOND regime we have $g \simeq a_0$, so from Eq. (84) with $\chi \simeq -1$ the polarization field is of order $\Pi \simeq a_0/(4\pi G)$, hence we obtain the following estimation of the medium density,

$$n \sim \frac{a_0 c}{4\pi G\hbar} \sim 4.3 \times 10^{35}\,\mathrm{cm}^{-3}. \tag{89}$$

This gives a characteristic length for the separation inside pairs,

$$\xi \sim n^{-1/3} \sim 1.3 \times 10^{-12}\,\mathrm{cm}, \tag{90}$$

and an estimation of the mass of the DM particles,

$$m \sim \frac{\hbar}{\xi c} \sim 14\,\mathrm{MeV}. \tag{91}$$

Interestingly, these estimations, where the value of MOND's acceleration scale plays the crucial role, turn out to be very close to typical estimations for the standard vacuum of quantum chromodynamics [1104].

**NR Lagrangian model exploiting the dielectric analogy:** DM is thus assumed to be a dipolar medium made of particles with masses $(m_{\rm i}, m_{\rm g}) = (m, \pm m)$, interacting with the standard Newtonian gravitational force (with potential $\phi$) and, in addition, with some internal non-gravitational attractive force, with potential $\psi$ in the NR approximation. In this model, in the absence of baryons to polarize the medium, the dipolar medium is “inactive”, in the sense that the separation vector $\boldsymbol{\xi}$ between the constituents of the dipole moments is zero, so the gravitational mass of the dipoles is zero and hence there is no DM. When we approach a baryonic mass distribution the medium becomes active, i.e. the dipoles open up and the DM appears [1063].

The NR Lagrangian of the particles reads (see the Appendix of [1062])

$$L_{\rm DDM} = \sum_{(m,m)} m \left[ \frac{1}{2} \boldsymbol{v}_+^2 - \phi(\boldsymbol{x}_+) - \psi(\boldsymbol{x}_+) \right] + \sum_{(m,-m)} m \left[ \frac{1}{2} \boldsymbol{v}_-^2 + \phi(\boldsymbol{x}_-) + \psi(\boldsymbol{x}_-) \right], \tag{92}$$

where the particles $(m, \pm m)$ are summed over, with respective positions $\boldsymbol{x}_\pm$ and velocities $\boldsymbol{v}_\pm = \mathrm{d}\boldsymbol{x}_\pm/\mathrm{d}t$. Their interaction produces microscopic dipole moments $\boldsymbol{\xi} = \boldsymbol{x}_+ - \boldsymbol{x}_-$ and the position of the composite dipolar particle is given by the center of inertial masses, i.e., $\boldsymbol{x} = \frac{1}{2}(\boldsymbol{x}_+ + \boldsymbol{x}_-)$. Expanding the Lagrangian to second order in the dipole moment, it comes

$$L_{\rm DDM} = \sum_{\rm dipoles} m \left[ \boldsymbol{v}^2 + \frac{1}{4} \left( \frac{\mathrm{d}\boldsymbol{\xi}}{\mathrm{d}t} \right)^2 - \boldsymbol{\xi} \cdot \boldsymbol{\nabla} \big( \phi + \psi \big) + \mathcal{O}(\xi^3) \right]. \tag{93}$$

We add the ordinary particles (baryons) which obey the standard Newtonian Lagrangian,

$$L_{\rm b} = \sum_{\rm baryons} m_{\rm b} \left[ \frac{\boldsymbol{v}^2}{2} - \phi \right], \tag{94}$$

and specify the kinetic terms for the Newtonian potential $\phi$ (namely the standard Newtonian Lagrangian) and for the internal interaction potential $\psi$. The total Lagrangian reads

$$L = -\frac{1}{8\pi G} \int \mathrm{d}^3\mathbf{x} \left[ |\boldsymbol{\nabla}\phi|^2 + a_0^2 \, F\left( \frac{|\boldsymbol{\nabla}\psi|^2}{a_0^2} \right) \right] + L_{\mathrm{DDM}} + L_{\mathrm{b}}, \tag{95}$$

where we have introduced a function $F$ which will eventually be linked to the MOND IF. The baryons obey the standard acceleration law, $\mathrm{d}\boldsymbol{v}/\mathrm{d}t = -\boldsymbol{\nabla}\phi$, where the Poisson equation obeyed by the Newtonian potential has now acquired the DM contribution given by Eq. (85),

$$\Delta\phi = 4\pi G \Big[ \rho - \boldsymbol{\nabla} \cdot \boldsymbol{\Pi} \Big]. \tag{96}$$

Here the baryon's density is $\rho = m_{\mathrm{b}} n_{\mathrm{b}}$. Varying with respect to $\boldsymbol{x}$ and $\boldsymbol{\xi}$ we obtain the equations of motion of the particles and the evolution equations of the dipole moments as

$$\frac{\mathrm{d}\boldsymbol{v}}{\mathrm{d}t} = -\frac{1}{2} (\boldsymbol{\xi} \cdot \boldsymbol{\nabla}) \boldsymbol{\nabla} \Big( \phi + \psi \Big) + \mathcal{O}(\xi^3), \tag{97a}$$

$$\frac{\mathrm{d}^2\boldsymbol{\xi}}{\mathrm{d}t^2} = -2 \boldsymbol{\nabla} \Big( \phi + \psi \Big) + \mathcal{O}(\xi^2). \tag{97b}$$

Last but not least, we obtain the field equation for the internal potential $\psi$ as

$$\boldsymbol{\nabla} \cdot (\chi \, \boldsymbol{\nabla}\psi) = -4\pi G \, \boldsymbol{\nabla} \cdot \boldsymbol{\Pi} + \mathcal{O}(\xi^2), \tag{98}$$

where we pose $\chi = F'$ [with $F'(x) \equiv \mathrm{d}F/\mathrm{d}x$] which should be negative for the internal force to be attractive, see Eq. (87). Importantly, the latter equation can be integrated in closed form as

$$\chi \boldsymbol{\nabla}\psi = -4\pi G \, \boldsymbol{\Pi} + \mathcal{O}(\xi^2). \tag{99}$$

Combining this with the evolution equation of the dipole moment (97b) one obtains a harmonic oscillator forced by the gravitational field $\boldsymbol{g} = -\boldsymbol{\nabla}\phi$,

$$\frac{\mathrm{d}^2\boldsymbol{\xi}}{\mathrm{d}t^2} + \omega^2 \, \boldsymbol{\xi} = 2\boldsymbol{g} + \mathcal{O}(\xi^2), \tag{100}$$

in close analogy with ordinary plasma oscillations in electrodynamics [1103]. The plasma frequency is here given by

$$\omega = \sqrt{-\frac{8\pi G \, r}{\chi}}. \tag{101}$$

It depends on the density $r = m \, n$ of the DM medium, see Eq. (86), and on the strength of the internal interaction which is encoded into $\chi$. Finally it is clear from Eq. (97) that a situation of equilibrium is possible when the internal force compensates the gravitational force: $\boldsymbol{\nabla}\phi + \boldsymbol{\nabla}\psi = \mathbf{0}$. At equilibrium the dipolar particles are at rest and the dipole moments remain constant, the Eq. (84) is satisfied, and the Poisson Eq. (96) exactly reproduces the MOND equation:

$$\boldsymbol{\nabla} \cdot (\mu \, \boldsymbol{\nabla}\phi) = 4\pi G \, \rho. \tag{102}$$

The MOND IF is $\mu = 1 + \chi$, which is indeed a function of the norm of $\boldsymbol{g}$ since $\boldsymbol{\nabla}\psi = -\boldsymbol{\nabla}\phi = \boldsymbol{g}$ at equilibrium. To account for the deep-MOND regime, the function $F$ must behave as $F(x) = -x + \frac{2}{3} x^{3/2} + \mathcal{O}(x^2)$ when $x \to 0$, and it must tend to a constant when $x \to \infty$ to recover the usual Newtonian regime. Relativistic models implementing the dielectric analogy will be described in Sect. 5.5.4, Sect. 5.6.1 and Sect. 5.6.2.

## 5.3 Scalar-tensor theories

In this section we describe early relativistic scalar-tensor theories of MOND, which, while having a MOND limit and also being relativistic, fail by not being stable or not accounting for gravitational lensing or cosmology. However, these theories are instructive as they teach us about some of the obstacles in the path to an observationally viable, complete theory of MOND.

### 5.3.1 Relativistic AQUAL

**Contributors:** Amel Durakovic, David Vokrouhlickỳ

The first relativistic theory of MOND, called RAQUAL for “relativistic aquadratic Lagrangian”, was considered already in the early days of MOND, in the appendix of [35]. In RAQUAL, the MOND effect is mediated by a scalar field $\phi$ which, together with the Einstein metric $\tilde{g}_{\mu\nu}$, governs the gravitational sector, and permits defining a new metric, the physical metric, related conformally to the Einstein metric,

$$g_{\mu\nu} = \mathrm{e}^{2\phi} \tilde{g}_{\mu\nu}, \tag{103}$$

which describes the space-time on which particles move as geodesics. Since $\phi$ enters the expression for the metric $g_{\mu\nu}$ that particles are subject to, it influences their motion beyond what the Einstein metric $\tilde{g}_{\mu\nu}$ prescribes. Hence, gravity is modified. The full RAQUAL action is

$$S = S_{\mathrm{EH}} + S_\phi + S_m. \tag{104}$$

The first term is the standard Einstein-Hilbert term for the Einstein metric, which governs GR,

$$S_{\mathrm{EH}} = \frac{c^3}{16\pi\tilde{G}} \int \mathrm{d}^4x \sqrt{-\tilde{g}}\, R[\tilde{g}_{\mu\nu}]. \tag{105}$$

The second term is a scalar kinetic term, which determines the departure from Einstein gravity,

$$S_\phi = -\frac{c^3}{2k^2l^2\tilde{G}} \int \mathrm{d}^4x \sqrt{-\tilde{g}}\, f(X), \tag{106}$$

where

$$X \equiv kl^2 \tilde{g}^{\alpha\beta} \partial_\alpha\phi \partial_\beta\phi, \tag{107}$$

is the standard kinetic term, $l \propto \ell_{\mathrm{M}} \equiv c^2/a_0$, where $\ell_{\mathrm{M}}$ is the MOND length, and $k$ is a dimensionless constant. This kinetic term, with the aquadratic function $f$, is of the same type that was later introduced as kinetic quintessence or K-essence models of DE in cosmology [1105, 1106]. For static and NR weak fields the metric is mostly diagonal with $g_{00} = -1 - 2\Phi/c^2$ and the gravitational potential can be written as $\Phi = \phi_{\mathrm{N}} + c^2\phi$, where $\phi_{\mathrm{N}}$ is the Newtonian potential. For *static* configurations the MOND equation is recovered as the scalar field obeys

$$c^2 \boldsymbol{\nabla} \cdot \left[ f'(kl^2|\boldsymbol{\nabla}\phi|^2) \boldsymbol{\nabla}\phi \right] = k\tilde{G}\rho, \tag{108}$$

where $f'(X) \equiv \mathrm{d}f/\mathrm{d}X$, which also implies that the gravitational field $\Phi$ obeys the MOND equation once appropriately identifying the constant $l$ as $l = (c^2\sqrt{3k})/(4\pi\xi a_0)$ where $\xi = G/\tilde{G}$ is the ratio between the measured Newton’s constant and $\tilde{G}$. Finally, the third term in the RAQUAL action (104) is the matter action which depends on the *physical* metric (103) to which, as we said, all the matter fields are universally coupled.[21]

To obtain the MOND limit the aquadratic function must behave as $f(X) \propto X^{3/2}$ when $X \to 0$, and it should tend to a constant when $X \to \infty$ to recover the Newtonian limit. Define

$$\tilde{\mu}(s) = \frac{4\pi}{k} f'(a_0^2 k l^2 s^2/c^4), \tag{109}$$

which governs the MOND interpolation scheme between the DML and the Newtonian regime.

This NR limit is not equivalent to AQUAL with some IF $\mu$ that can be gotten from $\tilde{\mu}$, because the gradients of the three potentials $\Phi$, $\phi_{\mathrm{N}}$, and $\phi$ are not generally aligned. Still, the two NR theories predict the same gravitational field for one-dimensional systems — such as spherically symmetric ones, where all the gradients are aligned and are related algebraically — if their IFs are related by $s\tilde{\mu}(s) + s = x$, where $s = x[1 - \mu(x)]$.

A novel feature of the model is the presence of scalar waves, since in a relativistic theory signals cannot be transmitted instantaneously. As shown in [1107, 1108], perturbations of the scalar field do not propagate on the Einstein metric $\tilde{g}_{\mu\nu}$, but rather on an effective metric

$$G^{\mu\nu} = f'(X)\tilde{g}^{\mu\nu} + 2f''(X)\tilde{g}^{\mu\alpha}\,\tilde{g}^{\nu\beta}\,\partial_\alpha\phi\partial_\beta\phi. \tag{110}$$

For the theory to have a well-posed Cauchy problem, the scalar equation must be hyperbolic with respect to this effective metric and have a Hamiltonian bounded from below. In vacuum, this imposes the stability constraints

$$f'(X) > 0 \quad \text{and} \quad 2Xf''(X) + f'(X) > 0, \tag{111}$$

while the propagation speed of scalar modes $c_s$ can exceed $c$ in the deep MOND regime. The superluminal propagation of the scalar field was initially considered in Ref. [35] to be a drawback of the theory. But note that, as emphasized in Refs. [1107, 1108], the absence of superluminal propagation is actually not required for the consistency of the model. Indeed, even if $\phi$ propagates superluminally, this does not affect the causality, provided that the effective metric $G_{\mu\nu}$ remains globally hyperbolic and time-orientable.

The well-posedness of the Cauchy problem inside matter is more subtle. In theories with disformal couplings (such as TeVeS), the coupling to the energy-momentum tensor modifies the scalar equation, which can lead to a loss of hyperbolicity in high-density regions [1108]. The purely conformal coupling of RAQUAL [Eq. (103)] avoids this pathology [1107]. Nevertheless, the presence of matter can still drive the field into regions where the stability condition $2Xf'' + f' > 0$ is violated, constraining the choices of the free function $f$ to ensure viability in stellar interiors. However, the model is not viable, since it cannot account for the observed mass discrepancies inferred from gravitational lensing in GR [1109]. Null geodesics are not modified by multiplying the Einstein metric by a conformal factor $\mathrm{e}^{2\phi}$ as in Eq. (103). So, while this factor does yield a MOND effect for time-like geodesics of NR particles, it does not affect light rays. One loophole is that the energy density of the scalar field itself acts as a source to the conventional (Einstein) metric $\tilde{g}_{\mu\nu}$, so the presence of the scalar field would cause some gravitational lensing, but relying on this mechanism to produce lensing effectively reintroduces DM [1107]. Hence the RAQUAL model does not reproduce the observed lensing attributed to DM.

[21] The conformal coupling (103) could be generalized as the “disformal” coupling (still in scalar-tensor theories):

$$g_{\mu\nu} = A^2(\phi, s)\tilde{g}_{\mu\nu} + B(\phi, s)\partial_\mu\phi\partial_\nu\phi,$$

where $s \equiv \tilde{g}^{\rho\sigma}\partial_\rho\phi\partial_\sigma\phi$ (see [1107] for a discussion).

### 5.3.2 Phase coupling gravitation

**Contributor:** Tobias Mistele

One of the motivations behind the phase-coupling gravity (PCG, [1069]) is to avoid exotic features of RAQUAL such as superluminal propagation. It is based on the following observation: Consider a complex scalar field $\varphi$ and consider splitting $\varphi$ into its phase and modulus, say $\varphi = \frac{1}{\sqrt{2}} A\, \mathrm{e}^{i\theta}$, with the Lagrangian density

$$\mathcal{L} = \left(\partial_\mu \varphi\right)^* \left(\partial^\mu \varphi\right) - V\left(\varphi^* \varphi\right) + \kappa\theta\rho, \tag{112}$$

where $\rho$ is the baryon density (or some relativistic quantity reducing to $\rho$ in the NR limit). The coupling of the baryons to the phase $\theta$ is what gives the theory its name. In terms of the amplitude and phase of $\varphi$ the Lagrangian becomes

$$\mathcal{L} = \frac{1}{2} A^2\, \partial_\mu\theta\, \partial^\mu\theta + \frac{1}{2} \partial_\mu A\, \partial^\mu A - V\left(\tfrac{1}{2} A^2\right) + \kappa\theta\rho. \tag{113}$$

The $\theta$-equation of motion reads

$$\partial_\mu \left(A^2\, \partial^\mu\theta\right) = \kappa\rho. \tag{114}$$

In the absence of baryons, this equation reduces to $\partial_\mu j^\mu = 0$ where $j^\mu = A^2 \partial^\mu\theta$ is the conserved (Noether) current associated with the shift-symmetry of the action under $\theta \to \theta + \text{const}$, reflecting the $U(1)$ symmetry of the model in this case.

The main observation is that Eq. (114) is a RAQUAL type field equation, if we can arrange that $A^2$ is a function of $\sqrt{-\partial_\mu\theta\, \partial^\mu\theta}$. In particular, a DML equation is gotten if $A^2 \propto \sqrt{-\partial_\mu\theta\, \partial^\mu\theta}$. To see this, consider the $A$-field equation which reads

$$A\, \partial_\mu\theta \partial^\mu\theta - \partial_\mu \partial^\mu A - A\, V'\left(\tfrac{1}{2} A^2\right) = 0. \tag{115}$$

When $(\partial_\mu \partial^\mu A)/A$ is negligible, this reduces to just an algebraic equation for $A$, namely $V'\left(\frac{1}{2} A^2\right) = \partial_\mu\theta \partial^\mu\theta$, which, with the appropriate choice of $V$, would give a RAQUAL type equation for $\theta$. In the DML we need a sextic potential, which gives the desired property that $A^2 \sim \sqrt{-\partial_\mu\theta \partial^\mu\theta}$.

The biggest issue with this construction is that the signs do not work out. By construction $A^2$ must be positive. Also, in the static, DML, we have $\partial_\mu\theta \partial^\mu\theta = -|\boldsymbol{\nabla}\theta|^2$. Thus, the $A$-field equation becomes, after neglecting $\partial_\mu \partial^\mu A$,

$$|\boldsymbol{\nabla}\theta|^2 = -V'\left(\tfrac{1}{2} A^2\right). \tag{116}$$

This forces the sign of our sextic potential to be negative, $V \sim -A^6$, which leads to instabilities. In addition, as the original RAQUAL, this theory does not account correctly for the observed gravitational lensing around galaxies.

### 5.3.3 $f(R)$ theories

**Contributors:** Eanna Flanagan, Mordehai Milgrom, Richard Woodard

GR can be modified by replacing the Ricci scalar $R$ in the Einstein–Hilbert action with a general function $f(R)$. The corresponding action takes the form

$$S = \frac{1}{16\pi G} \int \mathrm{d}^4 x\, \sqrt{-g}\, f(R) + S_m[g_{\mu\nu}, \Psi_m], \tag{117}$$

where $S_m$ denotes the matter action, a functional of the matter fields $\Psi_{\rm m}$. By varying this action with respect to the metric, one obtains fourth-order field equations that reduce to Einsteins equations in the limit $f(R) = R - 2\Lambda$. Such models can mimic the effects of DE or drive early-universe inflation [1081, 1082, 1110]. The dynamics of $f(R)$ gravity can also be recast in scalartensor form through a conformal transformation, where the theory possesses an additional scalar DoF, $\phi$, often referred to as the “scalaron”. Defining the Planck mass $m_p$ by $m_p^{-2} = 8\pi G$, the action in terms of the new variables $(\bar{g}_{\mu\nu}, \phi)$ is

$$S = \int \mathrm{d}^4x \, \sqrt{-\bar{g}} \left[ \frac{1}{2} m_p^2 \bar{R} - \frac{1}{2} \bar{g}^{\mu\nu} \nabla_\mu \phi \nabla_\nu \phi - V(\phi) \right] + S_m[\mathrm{e}^{-\alpha(\phi)} \bar{g}_{\mu\nu}, \Psi_m], \tag{118}$$

where $\alpha(\phi) = -\sqrt{2/3}\, \phi/m_p$ (see, e.g., [1107] for a derivation). If we define the field $\Phi = \Phi(\phi)$ by $f'(\Phi) = \mathrm{e}^{\alpha(\phi)}$, and define the function $F(\phi) = f(\Phi(\phi))$, the potential is given by

$$V(\phi) = \frac{m_p^2}{2} \, \frac{\phi F'(\phi) - F(\phi)}{F'(\phi)^2}. \tag{119}$$

The original metric in terms of the new variables is $g_{\mu\nu} = \mathrm{e}^{-\alpha(\phi)} \bar{g}_{\mu\nu}$. Viable models must satisfy solar-system and cosmological constraints, requiring that the scalaron be screened in high-density environments, *via* the chameleon mechanism or other similar mechanisms. There exist currently viable models of late-time cosmic acceleration of this kind, for example those of Refs. [1111, 1112].

As modifications of gravity, $f(R)$ theories are metric-based, diffeomorphism invariant and local. In fact, they represent the only stable models with these three properties, avoiding any ghost DoF and the generic instability of higher-derivative theories [1090]. These theories cannot, however, describe the deep MOND regime, as we show now.

Using dimensional analysis, we note that in such theories we cannot have both SI and the sole appearance of the dimensionful constant $\mathcal{A}_0 = G a_0$ in the NR, DML of the theory, as required by the MOND phenomenology (see Sect. 1.2). These are required to give asymptotically flat rotation curves, and the DML scaling relations, such as the MASR, and the scaling of the MOND acceleration as $g \propto \sqrt{g_{\rm N}}$ in the DML (as in Eq. (1)).

To replace $R$ in the Einstein-Hilbert Lagrangian density by $f(R)$, to ensure the correct dimensions in Eq. (117), we need to introduce a constant, $\ell_0$, of the dimension of a length (in addition to reinstalling $c$). The Lagrangian density is thus written as

$$\mathcal{L} = \sqrt{-g} \left[ \frac{c^4}{16\pi G \ell_0^2} f(\ell_0^2 R) - \rho c^2 \right], \tag{120}$$

where $\rho$ denotes the scalar density of matter (baryons), following the universal coupling of matter fields to the metric in Eq. (117). The NR (quasi-static) metric can be brought to the leading order form

$$\mathrm{d}s^2 = -\left(1 + \frac{2\varphi}{c^2}\right) c^2 \mathrm{d}t^2 + \left(1 - \frac{2\psi}{c^2}\right) \mathrm{d}\mathbf{x}^2. \tag{121}$$

In GR, $\varphi = \psi$ follows from the field equations, but this does not follow *a priori* in $f(R)$ theories.[22] The potential $\varphi$ governs slow motions in galactic systems, and it would be the MOND potential if such a theory could be made to work. Following Eq. (120), in the NR approximation, the kinetic action of particles, and their interaction with gravity, are the same as in the Newtonian case.

[22] Apart from the obstacles to an $f(R)$ MOND theory we discuss here, the fact that such theories may not ensure that $\varphi = \psi$, as in GR, would predict the wrong gravitational lensing.

Given the leading-order metric (121), the NR (or PN) limit of $R$ reads

$$R_{\text{NR}} = \frac{\Delta\Psi}{c^2} + \frac{S(\boldsymbol{\nabla}\varphi, \boldsymbol{\nabla}\psi)}{c^4} + \mathcal{O}\left(\frac{1}{c^6}\right), \tag{122}$$

where the leading term when $c \to \infty$ depends on the combination $\Psi = 4\psi - 2\varphi$, and where $S(\boldsymbol{\nabla}\varphi, \boldsymbol{\nabla}\psi)$ in the PN correction is a scalar, quadratic in the variables, with no $c$ appearing in it. The appropriate PN remainder is also indicated.

Since the first term in Eq. (122) is a total divergence, the quadratic order correction $S$ must be taken into account when computing the Lagrangian in GR. In $f(R)$ theory, one may think at first sight that only the first term in Eq. (122), when inserted into the Lagrangian, gives the leading Newtonian approximation. However, taking only the lowest-order term in Eq. (122) leads to a degenerate theory, which is inconsistent with nonzero matter density, and again we need to keep the next order PN correction term.

Using Eqs. (120) and (122), the NR Lagrangian density can thus be written as

$$\mathcal{L} = \left[1 + \frac{1}{c^2}\Big(\varphi - 3\psi\Big) + \mathcal{O}\left(\frac{1}{c^4}\right)\right] \frac{c^4}{16\pi G \ell_0^2} f(\ell_0^2 R_{\text{NR}}) + \rho_*\left(-\varphi + \frac{v^2}{2}\right), \tag{123}$$

where the first factor comes from the PN expansion of $\sqrt{-g}$, and where $\rho_* = \sqrt{-g}\rho u^0$ stands for the NR density of matter. For the argument below it is sufficient to keep only the leading (Newtonian) matter term.

For the DML to obey SI, all terms in the Lagrangian density have to transform in the same way under spacetime scaling $(t, \mathbf{x}) \to \lambda(t, \mathbf{x})$. For the interaction term in Eq. (123), $-\rho_*\varphi$, to scale like the kinetic one, $\rho_* v^2/2$, $\varphi$ has to be assigned scaling dimension 0 (i.e., it has to be taken invariant to scaling). Thus, $\psi$ must also be assigned this scaling dimension. This is because $S$ is quadratic in $\boldsymbol{\nabla}\varphi$ and $\boldsymbol{\nabla}\psi$ and depends on both variables; so, it cannot have a well-defined scaling dimension unless the two potentials transform in the same way. Likewise, this is necessary for $\Delta\Psi$ to have a well-defined scaling dimension. The last term in $\mathcal{L}$ thus has scaling dimension $-3$. Since the scaling affects only the derivatives in $R_{\text{NR}}$, it has scaling dimension $-2$, and so, for $\mathcal{L}$ to have scaling dimension $-3$, we have to have $f(X) \propto X^{3/2}$.

It is straightforward to see that the resulting NR Lagrangian (123) involves two dimensionful constants, one which can be taken as

$$\frac{Gc^2}{\ell_0} = Ga_0 = \mathcal{A}_0, \tag{124}$$

where we define here $a_0 \equiv c^2/\ell_0$ to make contact with MOND. The other constant that appears in the NR limit is $c$. This is seen in the explicit expression for the Lagrangian

$$\mathcal{L} \propto \frac{1}{\mathcal{A}_0}\left[c^2\Delta\Psi + S(\boldsymbol{\nabla}\varphi, \boldsymbol{\nabla}\psi) + \frac{2}{3}\Big(\varphi - 3\psi\Big)\Delta\Psi + \mathcal{O}\left(\frac{1}{c^2}\right)\right]^{3/2} + \rho_*\left(-\varphi + \frac{v^2}{2}\right). \tag{125}$$

Such a DML contender theory is SI, as witnessed by the appearance of only constants whose values do not change under the same rescaling of length and time units, such as $\mathcal{A}_0$ and $c$. These two are the only independent constants of this property that we can build from the available $G$, $c$, and $\ell_0$. It thus predicts asymptotically flat rotation curves. But, it cannot satisfy the required DML scalings, as evidenced observationally, because of the extra appearance of $c$ in the Lagrangian (125). In an acceptable MOND theory, only $\mathcal{A}_0$ should appear in the DML, as explained in detail in Sect. 1.2. As an example, if only $\mathcal{A}_0$ appears in the NR theory, then the only expression with the dimensions of velocity that can be constructed from a mass $M$ and $\mathcal{A}_0$ is $(M\mathcal{A}_0)^{1/4}$, which implies the MASR/BTFR unavoidably. But if another constant, with the dimensions of velocity, is present, any expression of the form $(M\mathcal{A}_0)^{1/4}\mathcal{Q}[(M\mathcal{A}_0)^{1/4}/c]$ is a velocity, for an arbitrary function $\mathcal{Q}$. Indeed, an expression connecting $M$ with the asymptotic speed is bound to involve also $c$, conflicting with the MOND MASR.

Similar issues arise in other attempts to reproduce MOND in NR theories that introduce new constants with dimensions other than of acceleration. They can reproduce asymptotically flat rotation curves, by taking a SI form, but without $a_0$ they, per force, predict the wrong MASR [394]. For example, if one new constant, $\ell_0$, with the dimension of length appears in a NR theory, as in [1113], one predicts a MASR of the form $V_\infty^2 \propto GM/\ell_0$. Note that this directive applies specifically to constants that appear in the NR limit. Introducing a length constant in a relativistic theory is not necessarily deleterious, since such a constant may appear in its NR limit, combined with $c$, to give $a_0$. For example, the length constant, $\ell_{\rm M}$, introduced in BIMOND (see Sect. 5.5.2), the noncovariant theory of Ref. [1079], or $f(\mathbb{Q})$ theories (see Sect. 5.5.3), ends up appearing as an acceleration constant $a_0 = c^2/\ell_{\rm M}$ in the NR limits of these theories, which results in proper MOND theories.

To avoid such conundrums it has been proposed to make the new dimensionful parameters that appear in the models, such as the length parameter, dependent upon global properties of the system [1113–1116], e.g., making the new parameter a function of the mass of the system under consideration. But, introducing the mass of the system – a global attribute – into an otherwise local action does not make sense. Other attempts to make such theories compatible with MOND involved introducing other fields, such as torsion [1117] or nonmetricity [1118]. We do not discuss these models which go beyond the $f(R)$ paradigm. In Sect. 5.5.3 we discuss so-called $f(\mathbb{Q})$ theories – aquadratic generalizations of “symmetric, teleparallel GR”, which are, in turn, equivalent to constrained BIMOND-type theories.

Finally we present a different argument that $f(R)$ theories cannot describe the DML, based on the counting of the number of derivatives acting on the weak field potential. In the Newtonian regime the invariant element governing the motion of a star around a galaxy in spherical geometry takes the form

$$\mathrm{d}s^2 = \left[-c^2 + 2\varphi(r)\right]\mathrm{d}t^2 + \mathrm{d}\mathbf{x}^2 + \mathcal{O}\left(\frac{1}{c^2}\right). \tag{126}$$

The centripetal acceleration of a particle experiencing a circular orbit in this geometry readily follows from the geodesic equation (since matter is universally coupled to the metric) as

$$\frac{v^2}{r} = -\varphi'(r). \tag{127}$$

If the central force is caused by a mass density $\rho(r)$ which is always in the deep MOND regime, and $M(r) = 4\pi \int_0^r \mathrm{d}r' r'^2 \rho(r')$ is the mass enclosed at radius $r$ then a local version of the BTFR (known as the algebraic RAR or MDAR) implies

$$v^4 = (r\varphi')^2 = a_0 G M(r) \quad \Longrightarrow \quad \frac{1}{a_0 r^2}\left[(r\varphi')^2\right]' = 4\pi G\rho. \tag{128}$$

The matter side of this equation is not changed from ND. The gravitational side has *two* powers of the Newtonian potential and *three* derivatives. The argument is that this can never represent the NR limit of the variation of the $f(R)$ action (117), i.e.,

$$R_{\mu\nu} f'(R) - \frac{1}{2} g_{\mu\nu} f(R) + \left[g_{\mu\nu}\Box - \nabla_\mu \nabla_\nu\right] f'(R) = \frac{8\pi G}{c^4} T_{\mu\nu}, \tag{129}$$

because both the Ricci tensor and the Ricci scalar have a net number of *two* derivatives, either both acted on the same weak field or as the product of two, singly differentiated weak fields.[23] Making the first two terms of Eq. (129) start at quadratic order in the weak field expansion implies $f(R) \sim R^2$, which gives *four* derivatives. Making the last two terms start at quadratic order implies $f(R) \sim R^3$, which gives *six* derivatives. In neither case can one recover two weak fields with *three* derivatives as required in the local BTFR (128).

[23] Here the weak field can be any linear combination of the potentials $\varphi$ and $\psi$ in Eq. (121).

## 5.4 Vector-tensor theories

It had been realized that conformally coupled scalar-tensor theories (Sect. 5.3) are not a promising avenue for constructing MOND theories with correct gravitational lensing. Indeed, to produce the amount of lensing as observed, one must depart from the conformal relation $g_{\mu\nu} = \mathrm{e}^{2\phi}\tilde{g}_{\mu\nu}$ postulated in RAQUAL, between the Einstein metric, $\tilde{g}_{\mu\nu}$, which is sourced only by baryons in the standard way, and the physical metric, $g_{\mu\nu}$, to which matter couples minimally. To achieve this, a vector field, $A_\mu$, was introduced as an additional gravitational DoF. This was first done in Sanders’ stratified theory [1070], where the vector field is nondynamical (i.e., given as an external field, without dynamical evolution specified by the theory), and, later, in Bekenstein’s TeVeS theory [1071], which was built on it, and made the vector field dynamical. The TeVeS theory was, historically, the first full-fledged relativistic theory with MOND phenomenology in the NR limit, and predicting the correct light deflection and gravitational lensing — a major improvement with respect to RAQUAL.

TeVeS (described in Sect. 5.4.1) has become a bellwether and a model for the line of vector-tensor relativistic MOND theories that have followed. These theories are, at present, among the most advanced MG, relativistic, MOND theories, and two of them, AeST and the Khronon theory, detailed in Sect. 5.4.3 and Sect. 5.4.4 below, reproduce the same early cosmology as the standard $\Lambda$CDM model.

### 5.4.1 Tensor-Vector-Scalar theory

**Contributors:** Will Barker, Oyvind Christiansen, Amel Durakovic, David Vokrouhlickỳ

**Stratified theory:** In this theory [1070] a non-conformal (“disformal”) relation between the Einstein-frame metric $\tilde{g}_{\mu\nu}$ and the physical (or Jordan-frame) metric $g_{\mu\nu}$ is postulated, which, in addition to the dynamical scalar field $\phi$ in RAQUAL (see Sect. 5.3.1), also contains a non-dynamical vector field $A_\mu$. With the added vector field, a departure from the conformal form with desired effects reads

$$g_{\mu\nu} = \mathrm{e}^{-2\phi}\tilde{g}_{\mu\nu} - 2\sinh(2\phi)A_\mu A_\nu, \tag{130}$$

where the vector field is constrained to be a unit time-like vector with respect to the Einstein metric, i.e., $\tilde{g}^{\mu\nu}A_\mu A_\nu = -1$. Thus, in the stratified theory the Weak Equivalence Principle holds as all matter fields are universally coupled to the physical metric (130). On the other hand, the theory contains the Einstein-Hilbert term (105) for the Einstein metric $\tilde{g}_{\mu\nu}$. While the vector field was kept non-dynamical, the scalar part of the action reads

$$S_\phi = -\frac{c^3}{16\pi G}\int \mathrm{d}^4x\sqrt{-\tilde{g}}\Big[\hat{\mu}\Big(\tilde{g}^{\mu\nu} - A^\mu A^\nu\Big)\nabla_\mu\phi\nabla_\nu\phi + V(\hat{\mu})\Big], \tag{131}$$

where $\hat{\mu}$ denotes a non-dynamical scalar field (i.e., with no associated kinetic term).[24] The choice of the potential function $V(\hat{\mu})$ ultimately determines the MOND IF, which however is not directly read from the action. In particular the MOND acceleration $a_0$ is introduced at the level of the potential $V$. Stationary variation of the action with respect to $\hat{\mu}$ yields the constraint

$$\Big(\tilde{g}^{\mu\nu} - A^\mu A^\nu\Big)\nabla_\mu\phi\nabla_\nu\phi = -\frac{\mathrm{d}V}{\mathrm{d}\hat{\mu}}, \tag{132}$$

[24] The circumflex distinguishes $\hat{\mu}$ from the IF of RAQUAL $\tilde{\mu}$ (see Sect. 5.3.1) and the standard IF of AQUAL $\mu$.

from which, given a potential $V(\hat{\mu})$, it is possible to find $\hat{\mu}$ as a function of the scalar $(\tilde{g}^{\mu\nu} - A^\mu A^\nu)\nabla_\mu\phi\nabla_\nu\phi$, which in this relativistic theory is the analog of the norm of the gradient of the scalar field. The scalar field $\phi$ obeying

$$\tilde{\nabla}_\mu(\hat{\mu}(\tilde{g}^{\mu\nu} - A^\mu A^\nu)\nabla_\nu\phi) = 8\pi G J, \tag{133}$$

where $J = \mathrm{e}^{-2\phi}(g^{\mu\nu} + 2\mathrm{e}^{-2\phi}A^\mu A^\nu)T_{\mu\nu}$, exhibits no superluminal propagation modes, contrary to the case of the RAQUAL model in Sect. 5.3.1.[25]

**Standard TeVeS:** The inclusion of a dynamical vector field $A_\mu$ was a major step forward which yielded TeVeS [1071], containing a vector sector in the action given by

$$S_A = -\frac{c^3}{16\pi G}\int \mathrm{d}^4x\sqrt{-\tilde{g}}\left[\frac{K_\mathrm{B}}{2}F_{\mu\nu}F^{\mu\nu} - \lambda\Big(A_\mu A^\mu + 1\Big)\right], \tag{134}$$

where $F_{\mu\nu} = \partial_\mu A_\nu - \partial_\nu A_\mu$ is the Faraday tensor of the vector field, and indices are raised and contracted with the Einstein metric $\tilde{g}_{\mu\nu}$. Here $K_\mathrm{B}$ is a dimensionless constant, and $\lambda$ is a Lagrange multiplier enforcing the unit time-like constraint of the vector field.

The cosmology and astrophysical predictions of TeVeS have been extensively studied [1119–1123] (see [1124] for a review). As shown in [1119] and subsequently verified in [1125], TeVeS can reproduce the observed matter power spectrum at the linear level. However, as also shown in [1119], it disagrees with the observed spectrum of CMB anisotropies, even when adding a cosmological constant and neutrinos. TeVeS is also inconsistent with the measurement of the speed of GWs by the LIGO-Virgo collaboration [412] (see Ref. [1126] for a discussion).

The PPN parameters of TeVeS, including the preferred frame parameters that are crucial in the presence of a vector field, have been computed in Ref. [1127].

In addition, it was shown that TeVeS is highly constrained by the absence of dipolar GW emission from the pulsar-white dwarf system PSR J1738+0333 [1128], and is practically incompatible with the observations of the double pulsar system PSR J0737−3039, which essentially test the scalar sector of TeVeS [1129]. These systems are characterized by accelerations that are many orders of magnitude larger than $a_0$, where, in principle, a relativistic MOND theory should be made very close to GR. While TeVeS recovers GR in the static, high-acceleration regime of the solar system, the non-static, radiating sector of the theory differs from GR due to the scalar field, hence the above constraints (see Sec. IV D of [1107] for further discussion).[26]

**Generalized TeVeS:** To address the disagreement with the CMB spectrum of anisotropies in cosmology, and problems such as the development of caustic singularities in the vector field at timescales relevant to structure formation [1130], a generalization of the original TeVeS formulation was proposed in Ref. [1075], where the vector part of the Lagrangian, instead of taking the simple electromagnetic-like form in Eq. (134), takes the form of the general Einstein-æther Lagrangian, given below in Eq. (135). The theory therefore involves four dimensionless constants, denoted $K_\mathrm{B}, K_+, K_0, K_A$ and corresponding to the four constants $c_1, c_2, c_3$ and $c_4$ in the Einstein-æther Lagrangian. Actually, it was shown in Ref. [1131] that TeVeS can be regarded as a non-canonical

[25] Note that the combination $\tilde{g}^{\mu\nu} - A^\mu A^\nu$ is introduced here to avoid superluminal propagation, and should not be confused with a projector such as $q^{\mu\nu} = g^{\mu\nu} + A^\mu A^\nu$ used in Eq. (139) of AeST theory.

[26] By contrast, for instance, the Khronon theory described in Sect. 5.4.4 recovers GR for high accelerations, with the same GW tensorial modes as for GR, and with the scalar mode being non propagating in this limit, thus being harmless for binary pulsar tests.

Einstein-æther theory with a non-unit norm vector field. This added flexibility allows the vector field perturbations to behave as a nearly pressureless fluid in cosmology, effectively supporting a growing mode that mimics CDM and is in agreement with CMB observations and fixes the caustics problem, at the cost of more freedom in the Lagrangian.

Nevertheless, tensor mode GWs in generalized TeVeS, including its limiting TeVeS case, propagate with a speed different than that of light [413, 1090, 1132] and restrict its ability to reproduce MOND phenomenology without fine-tuning [1133].[27]

### 5.4.2 Non-canonical Einstein-aether theory

**Contributors:** Will Barker, Oyvind Christiansen, Amel Durakovic, David Vokrouhlickỳ

The idea of a unit-timelike vector field, as introduced in Sect. 5.4.1, lies at the heart of the Einstein–æther theory, which refers to the general gravitational model with a vector field and no scalar field. The model has a long history. In particular, Dirac proposed that the normalized electromagnetic potential be time-like. Today we imagine such $A^\mu$ as being the four-velocity of an “æther” fluid, which in contrast to the famous $19^{\text{th}}$ century luminiferous æther, is not a fixed, non-dynamical medium, but a dynamical field that can evolve and interact with gravity and matter. Fields which obey such unit-timelike conditions have a growing importance in MG theories [240, 1077, 1134, 1135]. By embedding Dirac’s model directly into GR, we obtain the minimal Einstein–æther theory with a Maxwell-like kinetic term, which is an important progenitor to other modern MG theories, such as bumblebee [1136–1138] and Hořava-Lifshitz gravity [1139–1141], as well as to AeST in Sect. 5.4.3.

Einstein–æther theories have also been motivated as a phenomenological approach to local-Lorentz-invariance violation [1073, 1074]. A preferred time direction is described by the dynamical, timelike unit vector $A^\mu$. Such a vector field specifies a particular rest frame at each point of space-time, hence it breaks the local-Lorentz-invariance symmetry in a dynamical way. The Lagrangian is $L = L_{\text{EH}} + L_{\text{Ae}}$ where $L_{\text{EH}}$ is the standard Einstein-Hilbert term (for the metric $g_{\mu\nu}$) and

$$L_{\text{Ae}} = \frac{c^3}{16\pi G}\Big[\mathcal{K}^{\mu\nu\rho\sigma}\nabla_\mu A_\rho \nabla_\nu A_\sigma + \lambda(A^\mu A_\mu + 1)\Big]. \tag{135}$$

The Lagrange multiplier $\lambda$ enforces the normalization condition $A^\mu A_\mu = -1$. The tensor $\mathcal{K}^{\mu\nu\rho\sigma}$ represents the most general combination of the metric and field such that the Lagrangian is quadratic in the derivatives of $A^\mu$,

$$\mathcal{K}^{\mu\nu\rho\sigma} = c_1 g^{\mu\nu}g^{\rho\sigma} + c_2 g^{\mu\rho}g^{\nu\sigma} + c_3 g^{\mu\sigma}g^{\nu\rho} + c_4 A^\mu A^\nu g^{\rho\sigma}, \tag{136}$$

where $c_1$, $c_2$, $c_3$ and $c_4$ are dimensionless constants.

In the Einstein–æther theory the speed of transverse-traceless GWs is given by $v_{\text{GW}} = c[1 - c_1 - c_3]^{-1/2}$, hence, because of the observational bound on the speed of gravity [412], we make the assumption $c_3 = -c_1$, reducing the theory to a three-parameter family of theories. In that case all the PPN parameters take the same values as in GR (in particular $\gamma = \beta = 1$) except for two preferred frame parameters given by [1142, 1143]

$$\alpha_1 = -4c_{14}, \qquad \alpha_2 = \frac{c_{14}(2c_2c_{14} + c_{14} - c_2)}{c_2(2 - c_{14})}, \tag{137}$$

[27] This cannot be seen from the disformal coupling alone, because generalized TeVeS admits a single metric formulation [1131]. The correct way to check this is to analyse the wave equation of the tensor mode; see [413].

where we pose $c_{14} = c_1 + c_4$. Note also that the Newton constant measured in a Cavendish experiment differs from the parameter $G$ in the action, $G_{\rm N} = G(1 - c_{14}/2)^{-1}$, and that the gravitational constant that appears in the cosmological evolution, i.e., in the modified Friedmann equations, also differs from $G_{\rm N}$ which is measured locally. Those features are shared with TeVeS.

The Einstein–æther theory was motivated independently of MOND, but a non-canonical generalization of it has been proposed in Refs. [1076, 1144, 1145] for a relativistic extension of MOND. It consists of replacing the æther action $\mathcal{K} \equiv \mathcal{K}^{\mu\nu\rho\sigma}\nabla_\mu A_\rho \nabla_\nu A_\sigma$ by a free function of it, hence defining[28]

$$L_{\text{non-canonical Ae}} = \frac{c^3}{16\pi G}\Big[ f\big(\mathcal{K}\big) + \lambda(A^\mu A_\mu + 1)\Big]. \tag{138}$$

In the NR limit, specifying the behavior of the function $f(\mathcal{K})$ around $\mathcal{K} = 0$ allows to recover the MOND phenomenology. The class of cosmologies that are possibly produced by this type of models has been investigated in [1122].

An important prediction of non-canonical Einstein-æther theories is that the light deflection and the gravitational lensing will be given by the same formula as in GR, but with a single potential (say $\varphi = \psi$) obeying the MOND modified Poisson equation. Hence, in this class of theories, unlike TeVeS in Sect. 5.4.1, there is no need to invoke a disformal coupling between the Einstein metric and the physical metric in order to get the light deflection correct. This nice property of non-canonical Einstein-æther theories has been proved in Ref. [1076]. There is also no need to introduce an additional scalar field. This distinguishes the non-canonical Einstein-aether theory from the generalized TeVeS theory.

### 5.4.3 Aether-Scalar-Tensor theory

**Contributors:** Will Barker, Oyvind Christiansen, Amel Durakovic, David Vokrouhlickỳ

The AeST theory [239] is a relativistic theory, TeVeS-like in field content but more GR-like in behavior, with a MOND limit on galactic scales, while accounting for the CMB anisotropies and the cosmological expansion history. The construction of AeST is based on the single metric formulation of TeVeS [1131] which was generalised and put in the context of GW propagation in [413]. AeST is the first relativistic MOND, purely MG theory to reproduce the observed cosmology, in agreement with the $\Lambda$CDM model.[29] Having tensor perturbations that travel at light speed it trivially satisfies the LIGO-Virgo constraints on the speed of propagation of GWs. When compared to $\Lambda$CDM, AeST contains no DM, and adds instead a scalar field $\phi$ and a unit timelike, dynamical vector field $A^\mu$. Just as in GR, the gravity sector is governed by the Einstein-Hilbert action for the metric $g_{\mu\nu}$, to which matter fields universally couple, and a cosmological constant.

Given the field content of the theory, various kinetic terms can be constructed by projecting along the time like vector field $A^\mu$ or perpendicular to it, using the projector $q^{\mu\nu} \equiv g^{\mu\nu} + A^\mu A^\nu$. Thus, the scalar field has the kinetic terms

$$\mathcal{Y} \equiv q^{\mu\nu}\nabla_\mu\phi\nabla_\nu\phi, \qquad \mathcal{Q} \equiv A^\mu\nabla_\mu\phi, \tag{139}$$

while we define for the vector field

$$J^\mu \equiv A^\nu\nabla_\nu A^\mu, \qquad F_{\mu\nu} \equiv 2\nabla_{[\mu}A_{\nu]} \equiv \partial_\mu A_\nu - \partial_\nu A_\mu. \tag{140}$$

[28] More generally, one can imagine introducing four arbitrary functions $f_1$, $f_2$, $f_3$ and $f_4$ corresponding to the various terms in Eq. (136).

[29] Actually, the first match with cosmology was the DDM model in GR described in Sect. 5.6.1, which is a MOND MDM theory, according to the classification of theories in Sect. 5.1.2.

The AeST Lagrangian reads

$$L_{\rm AeST} = \frac{c^3}{16\pi\tilde{G}} \left[ -\frac{K_{\rm B}}{2} F^{\mu\nu} F_{\mu\nu} + 2(2 - K_{\rm B}) J^\mu \nabla_\mu \phi - (2 - K_{\rm B}) \mathcal{Y} - \mathcal{F}(\mathcal{Y}, \mathcal{Q}) - \lambda \left( A^\mu A_\mu + 1 \right) \right], \tag{141}$$

where $K_{\rm B} \in \left]0, 2\right[$ is a constant, $\lambda$ is a Lagrange multiplier that enforces the unit timelike direction of $A^\mu$, and the constant $\tilde{G}$ is related to the measured Newton's constant $G$ by Eq. (146). The first term in Eq. (141) is the electromagnetic-like kinetic term for the vector field, the second term is a coupling between the vector and the scalar field, the third one could be seen as a kinetic terms for the scalar (but the theory has a non-trivial kinetic structure), while the important, “magic”, term to match MOND and the cosmology is the fourth one.

The magic function $\mathcal{F}(\mathcal{Y}, \mathcal{Q})$ is chosen by the requirements for the AeST fields to behave dust-like on cosmological scales where $\mathcal{Y} \sim 0$, and to establish the MOND force law on galactic scales and in the quasistatic regime where $\mathcal{Q} \sim \mathcal{Q}_0$ (see [239] for more details). Aside from this, there is some freedom in the choice of $\mathcal{F}$, leading to different choices of

$$\mathcal{F}(0, \mathcal{Q}) \equiv -2\mathcal{K}(\mathcal{Q}), \tag{142}$$

which are explored, albeit non-exhaustively, in Ref. [239].

**Cosmology and agreement with cosmological DM:** In order to satisfy the requirement for the AeST sector to behave like dust on cosmological scales, known facts about shift-symmetric $K$-essence were applied. It was shown in [1146] that a shift-symmetric scalar with Lagrangian $\sim K(X)$, where $X \equiv g^{\mu\nu} \nabla_\mu \phi \nabla_\nu \phi$, behaves approximately like dust plus a cosmological constant, provided that $K$ has a minimum for a nonzero $X$. This occurs in ghost condensates [1147, 1148] as noted in Ref. [239]. The scalar field $\phi$ is manifestly shift-symmetric in Eq. (141), and the otherwise free function $\mathcal{K}(\mathcal{Q})$, is chosen to have the nonzero minimum, at some $\mathcal{Q}_0$. When $\mathcal{K}$ is expanded around $\mathcal{Q}_0$, and $A^\mu$ is expanded around the local time direction $A^\mu = \delta^\mu_0 (1 - \Psi)$ (where $g_{00} = -1 - 2\Psi$), an effective mass term for the Bardeen potential $\mu^2_{\rm AeST} \Psi^2$ appears, where the mass is[30]

$$\mu^2_{\rm AeST} \equiv \frac{2\mathcal{K}_2}{2 - K_{\rm B}} \mathcal{Q}_0^2, \tag{143}$$

in the case of the “Higgs-like” choice

$$\mathcal{K}(\mathcal{Q}) = \frac{\mathcal{K}_2}{4\mathcal{Q}_0^2} \left( \mathcal{Q}^2 - \mathcal{Q}_0^2 \right)^2, \tag{144}$$

considered in Ref. [239], where $\mathcal{Q}_0, \mathcal{K}_2$ are constants that parameterize the specific choice of function $\mathcal{K}(\mathcal{Q})$. The effective mass $\mu_{\rm AeST}$ sets the lower scale of onset of effective dark fluid behavior, and is therefore chosen to be such that $\mu^{-1}_{\rm AeST} \gtrsim 1$ Mpc/$h$ in order to allow the MOND behavior in galaxies. In all instances explored in Ref. [239], $\mathcal{K}$ is bounded around a minimum $\mathcal{Q} = \mathcal{Q}_0$, with $\mathcal{K}(\mathcal{Q}_0) = 0$, from which $\mathcal{Q}$ is weakly perturbed. The corrections to the dust scaling on the background are $\rho_{\rm AeST} \sim a^{-3} + \mathcal{O}(\mathcal{Q} - \mathcal{Q}_0)$, where $a$ is the cosmic scale factor of a FLRW metric.

[30] It is denoted $\mu_{\rm AeST}$ to distinguish it from a similar mass scale in the Khronon theory (see Sect. 5.4.4) and denoted $\mu_{\rm K}$. Of course, $\mu_{\rm AeST}$ and $\mu_{\rm K}$ acquire the dimension of a mass when the Planck constant and speed of light are inserted.

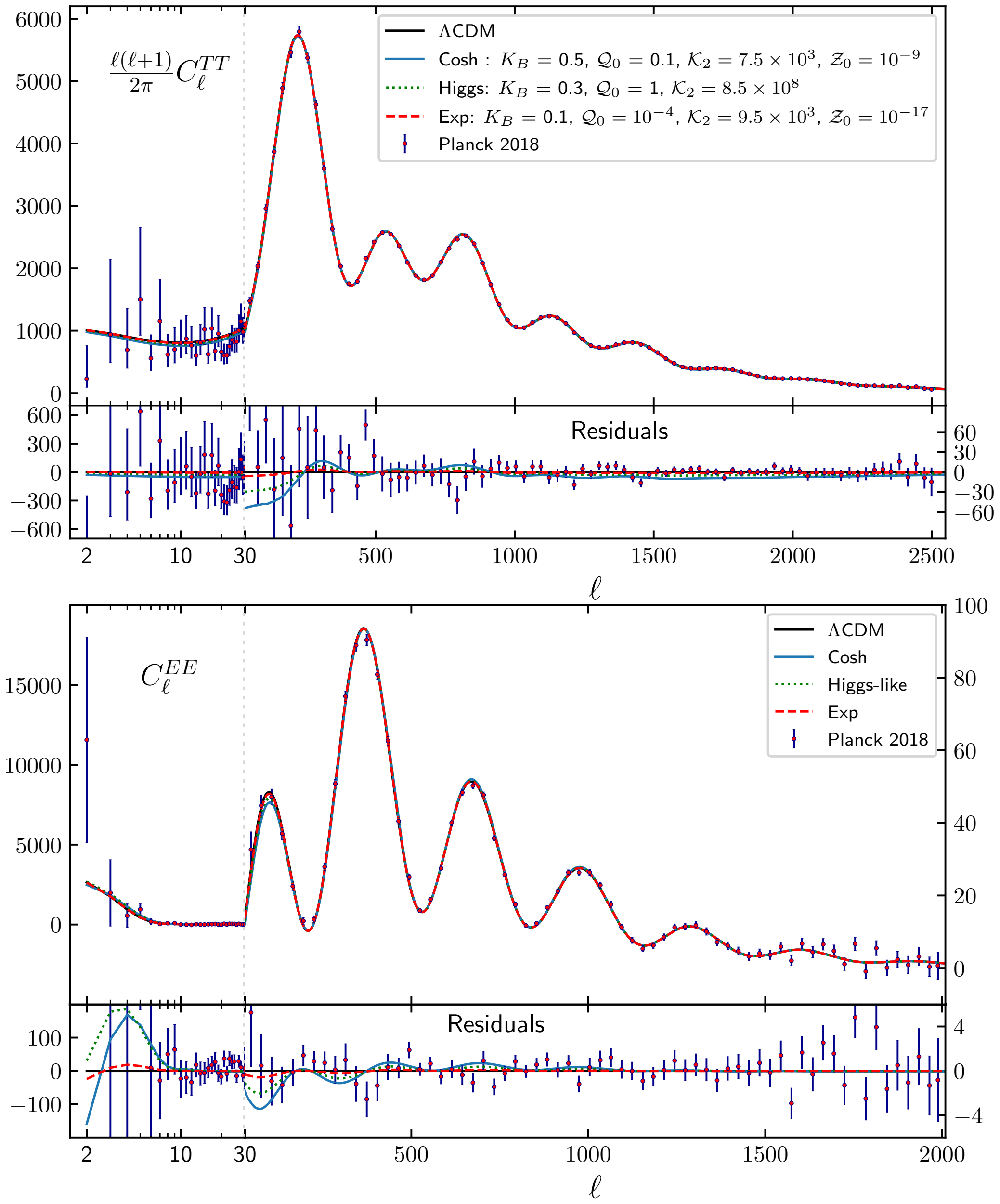

**Figure 45:** The CMB temperature $C_\ell^{TT}$ and $E$-mode polarization $C_\ell^{EE}$ angular power spectra compared to data (red points with dark blue error bars) for $\Lambda$CDM (black line) and the AeST theory, for a collection of choices of $\mathcal{K}(\mathcal{Q})$ and parameter values ($K_B$, $\mathcal{K}_2$ and $\mathcal{Q}_0$), with typical values for the $\Lambda$CDM parameters. The lower panels show the residuals with respect to $\Lambda$CDM. Reproduced from Ref. [239].

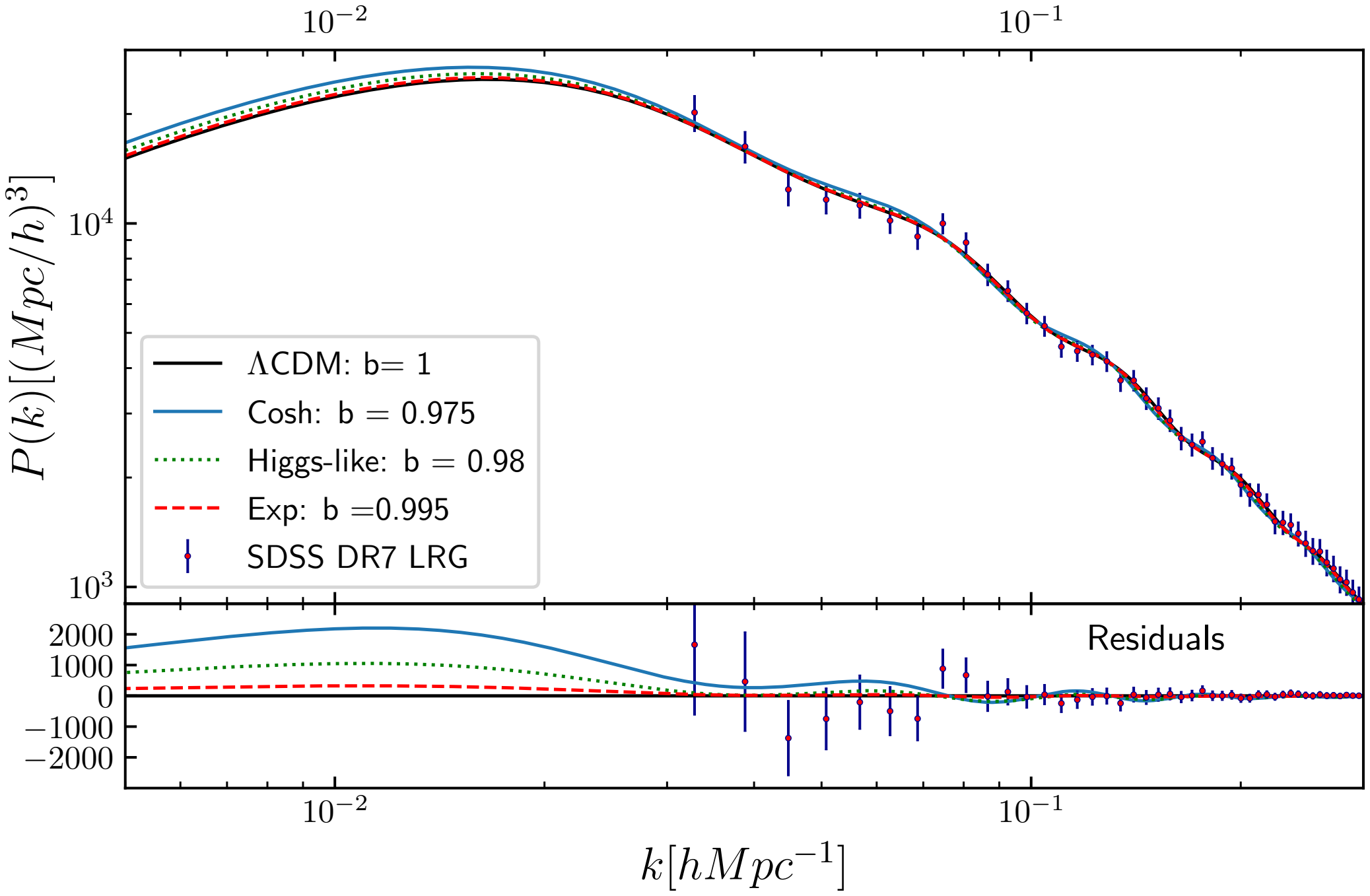

**Figure 46:** The linear matter power spectra $P(k)$ for the same models showing excellent fits to the SDSS luminous red galaxies [1149]. Reproduced from Ref. [239].

The effective AeST fluid on cosmological scales is nearly pressureless with an equation of state $\omega_{\rm AeST} \equiv P_{\rm AeST}/\rho_{\rm AeST}$ constrained by observations to be $\omega_{\rm AeST} < 0.02$ at scale factor $a \sim 10^{-4}$, leading to $\omega_{\rm AeST} < 2 \times 10^{-14}$ today for the “Higgs-like” choice of $\mathcal{K}$. Unlike a standard dark fluid with nonzero pressure, the AeST effective fluid couples to the perturbed aether field, which modifies its dynamics. In the limit where the equation of state and adiabatic speed of sound tend to zero, the background and linear fluctuations in AeST become approximately as those for pressureless matter, in agreement with the standard ΛCDM model at linear cosmological perturbation level. In particular, it reproduces the full spectrum of CMB anisotropies (both temperature and $E$-mode polarization) and agrees with the linear matter power spectrum from the Sloan Digital Sky Survey (SDSS), see the Fig. 45 and Fig. 46.

**Background cosmology:** As gravity is described by the Einstein-Hilbert action, the expansion history is described by the Friedmann equation

$$H^2 = \frac{8\pi\tilde{G}}{3} \sum_i \bar{\rho}_i, \tag{145}$$

where the sum $i$ goes over the background energy density $\bar{\rho}_i$ of all matter and radiation species, including the AeST contribution given in Eq. (147). The gravitational constant $\tilde{G}$ appearing in cosmological evolution and in the Lagrangian differs from the local Newtonian gravitational constant, $G_N$, by the relation

$$\tilde{G} = \frac{1 - \frac{K_{\rm B}}{2}}{1 + \beta_0} \, G, \tag{146}$$

where $\beta_0 \equiv 1/\lambda_s$ and $\lambda_s$ parametrizes a possible linear contribution $\lambda_s \mathcal{Y}$ to the free function $\mathcal{F}(\mathcal{Y}, \mathcal{Q})$, implementing screening of the scalar field, with the completely screened case being $\lambda_s \to \infty$ or $\beta_0 \to 0$. This means that $\tilde{G} \neq G$, even in the fully screened case, which instead the vector field is responsible for and which the dependence of the relation (146) on $K_{\rm B}$ suggests. This relation is obtained by considering the quasistatic, weak-field limit and finding a Poisson equation whose coefficient (different from the $\tilde{G}$ appearing in the Lagrangian Eq. (141)) is identified with $G$.

From the continuity equations, one can identify effective fluid variables for the background fields, with energy density $\bar{\rho}_{\rm AeST}$ and pressure $\bar{P}_{\rm AeST}$ given by

$$8\pi\tilde{G}\,\bar{\rho}_{\rm AeST} = \bar{\mathcal{Q}}\bar{\mathcal{K}}_{\mathcal{Q}} - \bar{\mathcal{K}}, \tag{147a}$$

$$8\pi\tilde{G}\,\bar{P}_{\rm AeST} = \bar{\mathcal{K}}, \tag{147b}$$

where we use the notation $\mathcal{K}_{\mathcal{Q}} \equiv \mathrm{d}\mathcal{K}/\mathrm{d}\mathcal{Q}$ and remind that the overbar refers to quantities in the FLRW background. In the Khronon theory described in Sect. 5.4.4 we shall meet exactly the same relations for the Khronon energy density and pressure, see Eq. (180). The equation of state parameter is then trivially found as $\bar{\omega}_{\rm AeST} = \bar{P}_{\rm AeST}/\bar{\rho}_{\rm AeST}$, and the sound speed is (with $\mathcal{K}_{\mathcal{Q}\mathcal{Q}} \equiv \mathrm{d}^2\mathcal{K}/\mathrm{d}\mathcal{Q}^2$)

$$c^2_{s,\rm AeST} \equiv \frac{\mathrm{d}\bar{P}_{\rm AeST}}{\mathrm{d}\bar{\rho}_{\rm AeST}} = \frac{\bar{\mathcal{K}}_{\mathcal{Q}}}{\bar{\mathcal{Q}}\,\bar{\mathcal{K}}_{\mathcal{Q}\mathcal{Q}}}. \tag{148}$$

As the Lagrangian is fully shift symmetric in the scalar field $\phi$, all of this can be found from the single background variable $\bar{\mathcal{Q}} = \dot{\phi}$, whose evolution equation is

$$\dot{\bar{\mathcal{Q}}} = -3H\frac{\bar{\mathcal{K}}_{\mathcal{Q}}}{\bar{\mathcal{K}}_{\mathcal{Q}\mathcal{Q}}}. \tag{149}$$

After using the chain rule, this is equivalent to $\dot{\bar{\mathcal{K}}}_{\mathcal{Q}} = -3H\bar{\mathcal{K}}_{\mathcal{Q}}$, which can be straightforwardly integrated to find

$$\bar{\mathcal{K}}_{\mathcal{Q}} = \frac{I_0}{a^3}, \tag{150}$$

for some integration constant $I_0$. In practice $\bar{\mathcal{K}} = 8\pi\tilde{G}\bar{P} \ll \bar{\mathcal{Q}}\bar{\mathcal{K}}_{\mathcal{Q}} \simeq 8\pi\tilde{G}\bar{\rho}_{\rm AeST}$, so that

$$8\pi\tilde{G}\bar{\rho}_{\rm AeST} \simeq \frac{\bar{\mathcal{Q}}I_0}{a^3}. \tag{151}$$

Hence we see that the $a^{-3}$ scaling of the effective fluid, or equivalently the pure dust equation of state parameter $\bar{\omega}_{\rm AeST} = 0$, receives corrections when $\mathcal{Q} \neq \mathcal{Q}_0$ is not a constant, as commented above in the cosmology paragraph. The constant $I_0$ is directly related to the AeST energy density today (at the current time $t_0$, when $a = 1$) and is fixed as an initial condition, typically so that $\tilde{G}\bar{\rho}_{\rm AeST}(t = t_0) \sim G\bar{\rho}_{\rm CDM}(t = t_0)$, where $\bar{\rho}_{\rm CDM}$ is the DM density in the $\Lambda$CDM model, in order to match observations.

An extended phase-space analysis of the AeST theory was carried out in [1150], demonstrating that the theory admits a well-defined sequence of cosmological epochs. The theory exhibits a richer structure than $\Lambda$CDM, possessing a larger number of fixed points. Consequently, different choices of initial conditions may give rise to deviations from the standard cosmological model.

**Galactic scales:** To achieve the MOND force law in the quasistatic, weak-field regime, while satisfying lensing constraints, AeST brings together ideas from stratified theories [1070], Einstein-aether theory [1073] and TeVeS (Sect. 5.4.1). Although the Lagrangian (141) is fully relativistic and covariant, the Lagrangian multiplier that enforces the timelike direction of $A^\mu$ spontaneously breaks Lorentz symmetry, by picking out a preferred frame. Since $A^\mu$ is contracted with the metric $g_{\mu\nu}$, locally in the weak field and quasistatic setting, it will be directed according to $A^\mu = \delta^\mu_0 (1 - \Psi)$. Coupling the scalar $\phi$ to the projector $q_{\mu\nu}$ that is orthogonal to $A^\mu$, see Eq. (139), means that the stress-energy tensor of the scalar field is defined with respect to the æther frame. This stress energy, through the ordinary Einstein's equations, generates the metric potentials, that in turn govern the motion of both massive particles and photons, thus achieving the equality of the gravitational potentials setting dynamics and lensing. This was managed in the stratified theories and TeVeS by coupling *all* matter fields to a conformally and disformally transformed metric, see Eq. (130), with the conformal part mediating a direct fifth force, and the disformal part providing lensing. The important distinction in AeST is that only the scalar is coupled to the projector $q_{\mu\nu}$, while the rest of the matter sector couples to the regular metric $g_{\mu\nu}$, and there are no fifth forces — both the MOND force and the lensing are mediated by Einstein's gravity as sourced by the AeST and matter stress-energies. The important term that provides the MOND force is

$$\mathcal{J}(\mathcal{Y}) \equiv \frac{\mathcal{F}(\mathcal{Y}, \mathcal{Q}_0)}{2 - K_{\rm B}}, \tag{152}$$

and we have the behavior (with $\mathcal{Y} \approx |\vec{\nabla}\phi|^2$)

$$\mathcal{J}(\mathcal{Y}) = \begin{cases} \lambda_s \mathcal{Y} & \text{when} \quad \mathcal{Y} \gg a_0^2, \\[2ex] \dfrac{2\lambda_s}{3(1+\lambda_s)} \dfrac{\mathcal{Y}^{3/2}}{a_0} & \text{when} \quad \mathcal{Y} \ll a_0^2. \end{cases} \tag{153}$$

Here $\lambda_s$ is the parameter used to model screening[31] as $\lambda_s \to \infty$ — a dynamical mechanism for which the theory is currently agnostic about, but which can be added straightforwardly, and is discussed briefly in Ref. [239]. In the quasistatic, weak-field regime we have $A^\mu = \delta^\mu_0 (1 - \Psi)$, $\mathcal{Q} = A^0 \mathcal{Q}_0$ and $\Phi = \Psi$. We introduce the effective DoF defined by $\chi \equiv \varphi + \mathcal{Q}_0 \alpha$, with $\varphi \equiv \phi - \mathcal{Q}_0 t$ the scalar perturbation and $\alpha$ the longitudinal perturbation from the Helmholtz decomposition of the spatial vector $\vec{A} \equiv \vec{\nabla}\alpha + \vec{\beta}$. Then the gravitational potential $\Phi$ obeys [886, 1151]

$$\nabla^2 \tilde{\Phi} = \vec{\nabla} \left( \mathcal{J}_{\mathcal{Y}} \vec{\nabla} \chi \right) = 4\pi G \rho - \mu^2_{\rm AeST} \Phi, \tag{154}$$

where $\mathcal{J}_{\mathcal{Y}} \equiv \mathrm{d}\mathcal{J}/\mathrm{d}\mathcal{Y}$ and the mass $\mu_{\rm AeST}$ is given by Eq. (143). We also have in the quasistatic weak-field regime $G \equiv \tilde{G}/(1 - K_{\rm B}/2)$. Thus, when $\mu_{\rm AeST}$ is negligible, we recover a Poisson equation for the field $\tilde{\Phi}$, which relates to the gravitational potential as $\Phi = \tilde{\Phi} + \chi$, and recovers Newtonian gravity in the screened regime commented in footnote 31. In turn, using the behavior of Eq. (153) we obtain the MOND phenomenology in the regime $|\vec{\nabla}\phi| \ll a_0$.

For a spherical mass distribution, in the far outskirts of a galaxy, where the effective mass term $\mu^2_{\rm AeST}\Phi$ becomes important, it modifies the potential profile with respect to the MOND case and causes spatial oscillations in $\Phi$ as investigated in [886, 1151]. The Khronon theory in Sect. 5.4.4 also predicts similar oscillations of the potential beyond the MOND regime. Such oscillations are remarkable and represent a unique signature, potentially testable, of the type of MG theories represented by AeST and the Khronon. The oscillating behavior of the gravitational potential in AeST is shown in Fig. 47. Note that the regime where such oscillations occur depends on the adopted value of the mass parameter $\mu_{\text{AeST}}$, see the caption of Fig. 47.

[31] By screening we mean that the contribution of the scalar field $\phi$ to the gravitational potential $\Phi$ goes to zero.

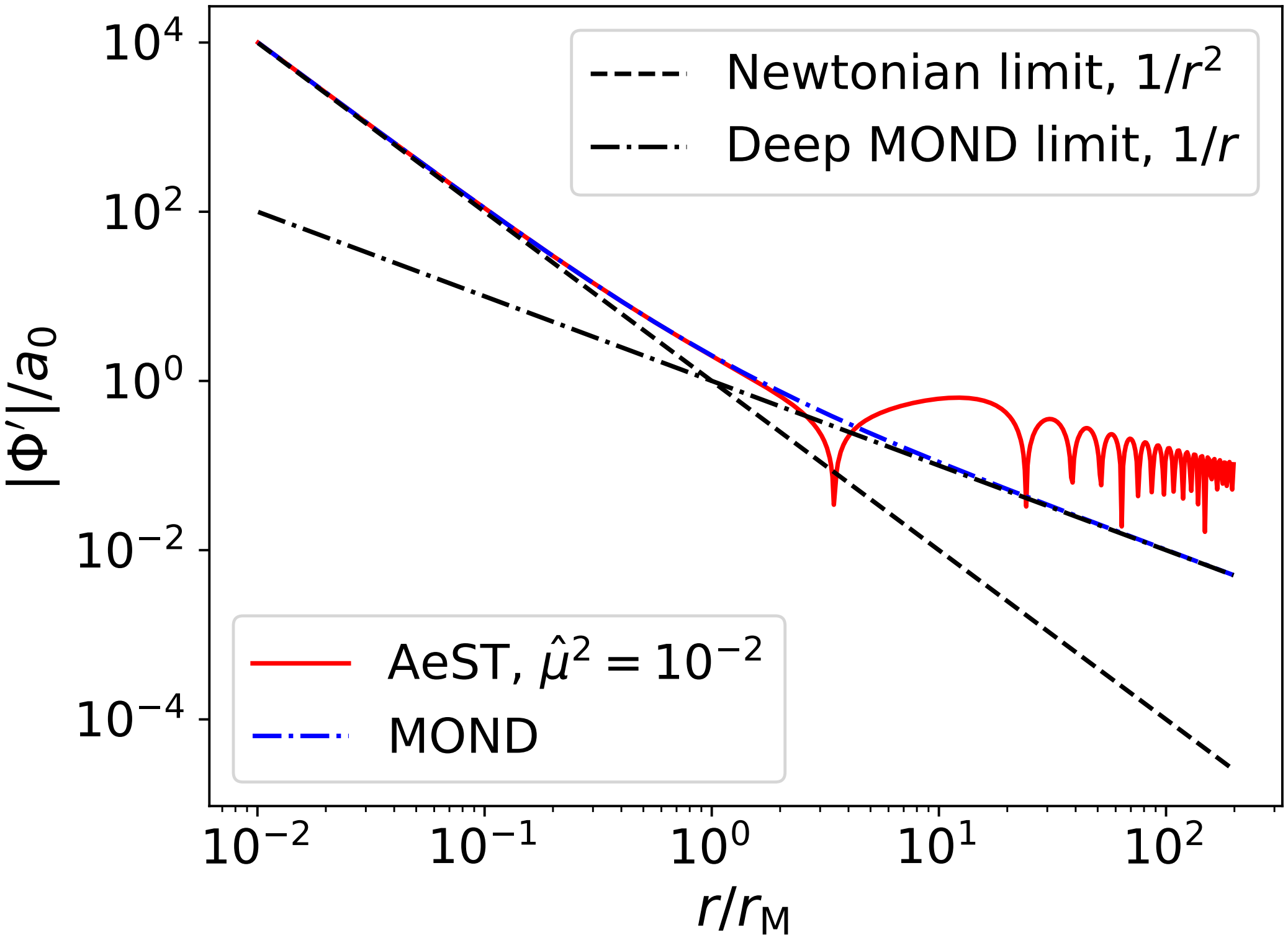

**Figure 47:** The gravitational acceleration $\Phi' \equiv \mathrm{d}\Phi/\mathrm{d}r$ (in units of $a_0$) as a function of the radius (in units of the MOND radius $r_{\text{M}} = \sqrt{GM/a_0}$) in AeST (red line), away from a point source (in vacuum), has three regimes [886] : A Newtonian regime $\Phi' \propto 1/r^2$ for $r/r_{\text{M}} \ll 1$; a MOND regime $\propto 1/r$ for $r/r_{\text{M}} \gtrsim 1$ and a distinct *oscillatory* regime for $r \gtrsim r_{\text{C}} = r_{\text{M}} \hat{\mu}^{-2/3}$, though the exact position of the onset of *oscillations* is also sensitive to the boundary conditions of $\Phi$ and $\Phi'$. Here $\hat{\mu}$ denotes the mass given by Eq. (143) rescaled by the MOND radius, $\hat{\mu} = \mu_{\text{AeST}} \, r_{\text{M}}$. A similar behavior occurs for the Khronon theory of Sect. 5.4.4, with the mass $\mu_{\text{K}}$. In both theories, MOND behaviour is only intermediate. Reproduced from Ref. [886].

**Early Universe:** The model assumes an inflationary scenario, as in $\Lambda$CDM cosmology. During inflation, quantum fluctuations of the inflaton field generate nearly scale-invariant, super-horizon curvature perturbations. After inflation ends, these perturbations remain conserved on super-horizon scales and source adiabatic density fluctuations in the various matter components. The initial curvature perturbation spectrum is given by the parametrisation $P_{\mathcal{R}}(k) = \mathcal{A}_s (k/k_p)^{n_s - 1}$, where $\mathcal{A}_s, k_p$ and $n_s$ are constants. This relates to the initial spectra of the matter components by the adiabatic condition

$$\frac{\delta\rho_i}{\dot{\rho}_i} = \frac{\delta\rho_j}{\dot{\rho}_j} \quad \Leftrightarrow \quad \frac{\delta_i}{1 + \omega_i} = \frac{\delta_j}{1 + \omega_j} \qquad (\forall \, i, j). \tag{155}$$

For example, for radiation ($\gamma$) on super-horizon scales and in the absence of anisotropic stress ($\Phi = \Psi$), one finds $\delta_\gamma = 2\Phi$, which closes the system. This allows one to set up the initial super-horizon spectra of all particle species immediately after inflation and evolve them as modes enter the horizon and begin clustering. See Ref. [1152] for more details. The subsequent evolution is computed in Boltzmann codes such as CAMB [1153] or CLASS [1154], with the addition of solving the relevant equations of motion for the DoFs of AeST, as in Ref. [239]. The present-time cosmological density parameters, $\Omega_i$, are fixed by late-time observations, and the AeST fields behave very nearly as pressureless matter ($\omega_{\rm AeST} \ll 1$) in the early Universe, producing effects very similar to CDM, as shown for both the CMB temperature and E-mode auto-spectra in Ref. [239].

**Canonical structure:** It is especially important for a theory such as AeST, whose phenomenological motivations drive a rich extra-field structure, that the propagating DoFs are shown to be under control [1155]. The gold-standard approach for this is the Dirac-Bergmann Hamiltonian constraint analysis, which has been applied successfully to AeST at both the linear and non-linear levels. Without such analyses having been performed, the good features of linearized perturbations in the cosmological setting, and exact (or even approximate) solutions in the astrophysical setting, would be of little intrinsic value, since field equations and Lagrangian can easily be reconstructed to match specific phenomena. In the case of AeST, it is known that there are extra propagating DoFs beyond the two tensor polarizations of GR, and that these modes are not strongly coupled on the cosmological background. Looking ahead, the presence of additional modes presents a new opportunity for observational tests. For example, there is no indication that gravitational radiation, propagating from inspiralling binary mergers at some moderate redshift and inducing a strain in detectors today, involves any non-tensor participation whatsoever (moreover, the dynamics is fully consistent with GR).

**Compact spherical solutions:** The existence of BHs is strongly supported by multiple lines of evidence, from X-ray binaries and Sgr A* astrometry to GW ringdowns and imaging with the Event Horizon Telescope [1156–1159]. A very basic requirement for any MG theory is to reproduce the Schwarzschild metric to high precision in the spherically symmetric case. For theories with extra fields, a further challenge is ensuring that local solutions, like BHs with hair, consistently embed within the cosmological background. In AeST, this is a non-trivial constraint: the BH scalar hair must asymptote to the timelike gradient of the evolving cosmological scalar field. Solutions with a spacelike gradient, for instance, can suffer from horizon-related pathologies.

In the spherically symmetric static configuration with an inclusion of a linearly time-dependent term in the scalar, AeST admits stealth BHs as a unique solution in the strong-field regime [1160] that is phenomenologically viable by precisely matching the cosmological asymptote. The general solution is a Reissner-Nordström metric, which in Schwarzschild-like coordinates takes the form

$$\mathrm{d}s^2 = -\mathrm{e}^{2\Phi}\mathrm{d}t^2 + \mathrm{e}^{-2\Phi}\mathrm{d}r^2 + r^2\mathrm{d}\Omega^2, \qquad \mathrm{e}^{2\Phi} = 1 - \frac{2GM}{r} + \frac{nq_A^2}{r^2}, \tag{156}$$

where $n = \frac{2+K_{\rm B}\lambda_s}{2(1+\lambda_s)}$, and the solution is characterized by parameters of mass and charge $M, q_A$. This solution is supported by non-trivial scalar and vector hair:

$$\begin{aligned} A_r &= s_A e^{-2\Phi}\sqrt{\frac{2(|q_A|+GM)}{r} + \frac{(1-n)q_A^2}{r^2}}, \quad \phi = \mathcal{Q}_0 t + \mathcal{Q}_0 R(r), \\ R' \equiv \frac{\mathrm{d}R}{\mathrm{d}r} &= -\frac{1}{1+\frac{|q_A|}{r}} \left[ \frac{1}{(1+\lambda_s)\mathcal{Q}_0}\frac{q_A}{r^2} + \epsilon_A e^{-2\Phi}\sqrt{\frac{2(|q_A|+GM)}{r} + \frac{(1-n)q_A^2}{r^2}} \right], \end{aligned} \tag{157}$$

where $\epsilon_A$ indicates a sign ambiguity. The stability of these solutions is an open question that could lead to interesting constraints on the theory's parameters.

Besides stealth BHs, AeST also admits additional exact, spherically symmetric branches including the Eling-Jacobson wormhole [1161] and a “weightless” configuration with vanishing Arnowitt-Deser-Misner mass and unconventional lensing properties [1162]. The latter does not generally admit the correct time-dependent scalar asymptote and are unlikely to be compatible with the cosmological background of AeST. However, the Eling-Jacobson wormhole exists in both the time-like and spacelike branch of the scalar field gradient. Thus, its possible formation from initial matter configurations, given that its topological structure is different than the BH solutions, needs further investigation.

Furthermore, a Tolman-Oppenheimer-Volkoff-like equation for relativistic stars and numerical neutron star solutions in AeST were found in Ref. [1163], and expanded towards the slowly rotating case to obtain relations between the moment of inertia and the compactness (so-called I-C relations) showing consistency with current observations [1164].

### 5.4.4 Khronon theory

**Contributor:** Luc Blanchet

It is possible to build a very simple MG theory leading to MOND behaviour, based on two dynamical fields, the metric and a scalar field called the Khronon. We assume a fundamental foliation of space-time by a family of spatial hypersurfaces labeled by the Khronon scalar field. This is thus a scalar-tensor theory, but it can also be viewed as a vector-tensor theory where the vector field is hypersurface-orthogonal.

The action is [1077, 1078]

$$S_{\text{Khronon}} = \frac{c^3}{16\pi G} \int \mathrm{d}^4x \, \sqrt{-g} \left[ R - 2\mathcal{J}(\mathcal{Y}) \right] + S_m \left[ \Psi, g \right], \tag{158}$$

where $R$ is the Ricci scalar, and the standard matter fields $\Psi$ (baryons) are coupled to the metric $g_{\mu\nu}$ in a standard way. This theory extends GR with the addition of the scalar function $\mathcal{J}(\mathcal{Y})$, postulated in order to recover MOND in the weak field, low acceleration regime. The unit-timelike vector field orthogonal to the family of three-dimensional hypersurfaces reads

$$n_\mu = -\frac{c}{\mathcal{Q}} \nabla_\mu \tau \qquad \text{with} \qquad \mathcal{Q} = c \sqrt{-g^{\mu\nu} \nabla_\mu \tau \nabla_\nu \tau}, \tag{159}$$

where $\tau$ is the Khronon scalar field, which has physical dimension of time, so that $n_\mu$ is dimensionless. Since MOND is a modification of gravity in the weak-acceleration regime it is natural to build a theory using the acceleration of the congruence of unit vector $n_\mu$, namely $A_\mu = c^2 n^\nu \nabla_\nu n_\mu$, or, equivalently,

$$A_\mu = -c^2 \gamma_\mu^\nu \, \nabla_\nu \ln \mathcal{Q}, \tag{160}$$

where $\gamma_\mu^\nu = \delta_\mu^\nu + n_\mu n^\nu$ is the projector perpendicular to the direction of $n_\mu$, and $c^2$ is introduced so that $A_\mu$ has physical dimension of acceleration. Posing then $\mathcal{Y} = A_\mu A^\mu / c^4$, which has dimension of inverse length squared like the cosmological constant, we assume that $\mathcal{J}(\mathcal{Y})$ vanishes in the high acceleration limit, when $\mathcal{Y}$ is much larger than the scale $a_0^2/c^4$ (where $a_0$ is the MOND acceleration), while it takes the specific form in the low acceleration limit when it is much smaller:[32]

$$\mathcal{J}(\mathcal{Y}) = 0 \qquad \text{for} \quad \mathcal{Y} \gg \frac{a_0^2}{c^4}, \tag{161a}$$

$$\mathcal{J}(\mathcal{Y}) = \Lambda - \mathcal{Y} + \frac{2c^2}{3a_0} \mathcal{Y}^{3/2} + \mathcal{O}\left(\mathcal{Y}^2\right) \qquad \text{for} \quad \mathcal{Y} \ll \frac{a_0^2}{c^4}. \tag{161b}$$

Note that the low acceleration regime of MOND is also the regime of linear cosmological perturbations, since the acceleration $A_\mu$ is a first order quantity in cosmological perturbations. Thus, $\mathcal{Y}$ is second order in cosmology and the constant $\Lambda$ in Eq. (161b) is the measured cosmological constant.

In the above theory the matter fields $\Psi$ (baryons) are universally coupled to the metric $g_{\mu\nu}$ and thus the Einstein equivalence principle holds (regarding the Khronon field as part of the gravitational sector). Furthermore, in the high acceleration limit GR is recovered and therefore the strong version of the equivalence principle holds; however, it does not hold at the low acceleration limit which includes MOND. In the MOND regime, the presence of the Khronon field in the local freely falling frames associated with matter fields implies an effective violation of the local Lorentz invariance. The theory was inspired by the Hořava-Lifshitz gravity [1139, 1165, 1166] for a possible violation of local Lorentz invariance and a completion of GR in a (power-counting) renormalizable theory at high energy. However, its motivation is quite different, as it postulates the violation of local Lorentz invariance at low energy, in the MOND regime for weak gravitational fields. This idea has been generalized and further discussed in [1167, 1168].

However, the main drawback of this theory is that, while accounting for MOND in galaxies, it does not explain the effects attributed to DM which occur at large scales in cosmological perturbations. The theory can be viable in scenarios where one postulates a DM component which is present on cluster scales and larger scales, but which is not significant on galactic scales. An example is the suggestion of a sterile neutrino of mass $\sim 11\,\text{eV}$, which would act as normal DM on cluster scales while not participating significantly on galactic scales due to the Tremaine-Gunn bound [18, 962].

Unfortunately, the possibility of sterile neutrinos (or any other form of HDM) is disfavored by the CMB data from Planck [1169–1171]. In addition, studies of galaxy cluster in MOND show that the sterile neutrino mass must be larger than $10 \pm 3$ eV [169], which is close to the upper limit from the KATRIN experiment for small values of active-to-sterile neutrino mixing [1172].

Considering the stringent observational constraints on the previous possibility, we describe a “new” Khronon theory, extending Eq. (158) by the addition of a kinetic term for the Khronon scalar field, and which will account for the DM measured in cosmology. Its action is [240]

$$S_{\text{new Khronon}} = \frac{c^3}{16\pi G} \int \mathrm{d}^4 x \, \sqrt{-g} \left[ R - 2\mathcal{J}(\mathcal{Y}) + 2\mathcal{K}(\mathcal{Q}) \right] + S_m \left[\Psi, g\right]. \tag{162}$$

The added term is the function $\mathcal{K}(\mathcal{Q})$ depending on the scalar field $\mathcal{Q}$ given in Eq. (159). Our interest is to determine the conditions on $\mathcal{K}(\mathcal{Q})$ that lead to approximate dust solutions for the Khronon, in accordance with cosmological observations. Following [1146, 1147], this will be realized in the so-called shift-symmetric $k$-essence model, when the action for the scalar field $\tau$ takes the form $(\mathcal{Q}^2 - 1)^2$. More generally, there will be approximate dust solutions in cosmology when $\mathcal{K}(\mathcal{Q})$ is expandable as a Taylor series around $\mathcal{Q} = 1$. This motivates the choice of the quadratic potential

$$\mathcal{K}(\mathcal{Q}) = \mu_{\text{K}}^2 \left(\mathcal{Q} - 1\right)^2, \tag{163}$$

[32] Beware that the detailed definitions of $\mathcal{Y}$ and $\mathcal{J}(\mathcal{Y})$ in the Khronon theory are different from those in the AeST theory, compare with Eqs. (139) and (152).

where $\mu_{\rm K}$ is a constant with dimension of an inverse length, and can thus be considered as a mass. The kinetic term similar to that in Eq. (163) plays a crucial role in the successful fit of the AeST theory to cosmological observations, see Sect. 5.4.3, and the cosmology of the Khronon theory will be very similar to the cosmology of AeST theory. Later we shall also consider a full non-perturbative expansion around $\mathcal{Q} = 1$ inspired by the Dirac-Born-Infeld (DBI) function [1173–1175],

$$\mathcal{K}_{\rm DBI}(\mathcal{Q}) = \frac{2\mu_{\rm K}^2}{\lambda_{\rm D}} \left[ 1 - \sqrt{1 - \lambda_{\rm D} \left(\mathcal{Q} - 1\right)^2} \right], \tag{164}$$

where $\lambda_{\rm D}$ is a second parameter. We shall show that the DBI kinetic term actually better fits the cosmological observations, while keeping the cogent MOND limit.

The stress-energy tensor $\mathcal{T}^{\mu\nu}$ of the Khronon field is defined as such that

$$G^{\mu\nu} \equiv \frac{8\pi G}{c^4} \Big[ T^{\mu\nu} + \mathcal{T}^{\mu\nu} \Big], \tag{165}$$

where $T^{\mu\nu}$ is the matter tensor. Posing $\mathcal{J}_{\mathcal{Y}} \equiv \mathrm{d}\mathcal{J}/\mathrm{d}\mathcal{Y}$ and $\mathcal{K}_{\mathcal{Q}} \equiv \mathrm{d}\mathcal{K}/\mathrm{d}\mathcal{Q}$, we obtain

$$\mathcal{T}^{\mu\nu} = \frac{c^4}{8\pi G} \left\{ -\left(\mathcal{J} - \mathcal{K}\right) g^{\mu\nu} + \frac{2}{c^4} \mathcal{J}_{\mathcal{Y}} A^\mu A^\nu + \left[ -\frac{2}{c^2} \nabla_\rho \left(\mathcal{J}_{\mathcal{Y}} A^\rho\right) + \mathcal{Q}\, \mathcal{K}_{\mathcal{Q}} \right] n^\mu n^\nu \right\}. \tag{166}$$

From the contracted Bianchi identity and the equations of motion of the matter fields (which imply $\nabla_\nu T^{\mu\nu} = 0$), we infer that the Khronon's stress-energy tensor given by Eq. (166) must be covariantly conserved, $\nabla_\nu \mathcal{T}^{\mu\nu} = 0$. This in turn is equivalent to the Khronon field equation obtained by variation of the action with respect to $\tau$, and which takes the form $\nabla_\mu \mathcal{S}^\mu = 0$ where

$$\mathcal{S}^\mu = \frac{2}{\mathcal{Q}} \mathcal{J}_{\mathcal{Y}}\, A^\mu\, n^\nu \nabla_\nu \ln \mathcal{Q} + \left[ \frac{2}{\mathcal{Q}} \nabla_\nu \left(\mathcal{J}_{\mathcal{Y}}\, A^\nu\right) - c^2\, \mathcal{K}_{\mathcal{Q}} \right] n^\mu. \tag{167}$$

**Slow-motion weak-field limit:** We investigate the slow-motion and weak-field limit (or PN approximation), and show how we recover the MOND phenomenology in the weak acceleration regime for stationary systems. Using the usual $3 + 1$ form of the metric [1092],

$$\mathrm{d}s^2 = -c^2 N^2 \mathrm{d}t^2 + \gamma_{ij} \Big( \mathrm{d}x^i + c N^i \mathrm{d}t \Big) \Big( \mathrm{d}x^j + c N^j \mathrm{d}t \Big), \tag{168}$$

we introduce two scalar potentials $\phi$ and $\psi$, and the “gravitomagnetic” vector potential $\zeta_i$, and make the usual PN ansatz on the metric components generated by an isolated system,

$$N = 1 + \frac{\phi}{c^2} + \mathcal{O}(c^{-4}), \tag{169a}$$

$$N_i = \frac{4}{c^3}\, \zeta_i + \mathcal{O}(c^{-5}), \tag{169b}$$

$$\gamma_{ij} = \delta_{ij} \left( 1 - \frac{2\psi}{c^2} \right) + \mathcal{O}(c^{-4}), \tag{169c}$$

where $\mathcal{O}(c^{-n})$ are the PN remainder terms. In order to justify the PN ansatz of Eq. (169) we must also take into account the Khronon field equation. In particular, we must ensure that the stress-energy tensor $\mathcal{T}^{\mu\nu}$ of the Khronon field given by Eq. (166) admits the same leading PN behaviour as $T^{\mu\nu}$ for the ordinary matter. As shown by Flanagan [1168] this will be satisfied if we assume that the expansion of the Khronon field is of the type

$$\tau = t + \frac{\sigma(\mathbf{x}, t)}{c^2} + \mathcal{O}(c^{-4}), \tag{170}$$

where $\sigma$ is the leading order perturbation. It is crucial to introduce the perturbation of the Khronon field, as the PN ansatz (169) for the metric is incompatible with the unitary gauge, *i.e.*, the adapted coordinates for which $\tau = t$.

Plugging equations (169)–(170) into the Einstein field equations (obtained by variation of the action (162) with respect to the metric) one readily obtains

$$\phi = \psi + \mathcal{O}(c^{-2}). \tag{171}$$

The equality of the two potentials $\phi$ and $\psi$ in the NR limit is very important for the viability of the theory as an alternative to DM, as it implies that the light deflection and the gravitational lensing is given by the same formula as in GR. That is, for any NR baryonic distribution of matter whose dynamics shows the presence of DM, the gravitational lensing will also derive the presence of the same DM.

The other Einstein field equations in the PN limit are

$$\Delta\phi = 4\pi G\Big(\rho_{\mathrm{m}} + \rho_\tau\Big) + \mathcal{O}(c^{-2}), \tag{172a}$$

$$\Delta\boldsymbol{\zeta} - \boldsymbol{\nabla}(\boldsymbol{\nabla}\cdot\boldsymbol{\zeta}) - \boldsymbol{\nabla}\dot{\phi} = 4\pi G\,(\rho_{\mathrm{m}}\boldsymbol{v}_m + \rho_\tau\boldsymbol{v}_\tau) + \mathcal{O}(c^{-2}), \tag{172b}$$

where $\rho_m, \boldsymbol{v}_m$ are the matter density and velocity and we have defined the Khronon “mass density” $\rho_\tau$ and “velocity” field $\boldsymbol{v}_\tau$ as [1168]

$$\rho_\tau \equiv -\frac{1}{4\pi G}\left[\boldsymbol{\nabla}\cdot(\mathcal{J}_{\mathcal{Y}}\boldsymbol{\nabla}\Xi) + \mu_{\mathrm{K}}^2\Xi\right], \qquad \boldsymbol{v}_\tau \equiv -\boldsymbol{\nabla}\sigma, \tag{173}$$

with $\Xi \equiv \phi - \dot{\sigma} + \frac{1}{2}|\vec{\nabla}\sigma|^2$. Equations (172), together with the ordinary continuity equation for matter, imply the continuity equation for the Khronon quantities (173), i.e.

$$\dot{\rho}_\tau + \boldsymbol{\nabla}\,(\rho_\tau\boldsymbol{v}_\tau) = \mathcal{O}(c^{-2}). \tag{174}$$

This equation is nothing but the PN limit of the Khronon field equation $\nabla_\mu\mathcal{S}^\mu = 0$ where $\mathcal{S}^\mu$ is given by Eq. (167).

Consider the case where the isolated system (a galaxy) is stationary. Thus $\dot{\phi} = \dot{\sigma} = 0$ for the fields and $\dot{\rho_{\mathrm{m}}} = \dot{\boldsymbol{v}}_m = 0$ for the matter, and the continuity equation for matter reduces to the constraint $\boldsymbol{\nabla}\,(\rho_{\mathrm{m}}\boldsymbol{v}_m) = 0$. Furthermore, the Khronon equation (174) reduces to

$$\boldsymbol{\nabla}\cdot(\rho_\tau\boldsymbol{\nabla}\sigma) = 0, \tag{175}$$

which we can solve by choosing $\sigma = 0$. This is the unitary gauge, where the Khronon field has no perturbation and is given by the time coordinate exactly. This choice then leads to $\Xi = \phi$ and the acceleration $A_\mu$ reduces to the physical Newtonian acceleration, namely

$$A_0 = \mathcal{O}(c^{-3}), \qquad \boldsymbol{A} = \boldsymbol{\nabla}\phi + \mathcal{O}(c^{-2}). \tag{176}$$

Combining Eqs. (172a) and (173) we obtain the field equation for $\phi$ in the form of the modified Poisson (or modified Helmholtz) equation

$$\boldsymbol{\nabla}\cdot\Big[(1 + \mathcal{J}_{\mathcal{Y}})\,\boldsymbol{\nabla}\phi\Big] + \mu_{\mathrm{K}}^2\phi = 4\pi G\rho_{\mathrm{m}} + \mathcal{O}(c^{-2}). \tag{177}$$

With the condition imposed on the function $\mathcal{J}$, see Eq. (161), this equation reduces to the usual MOND equation, apart from the presence of the “mass” term $\mu_{\mathrm{K}}^2\phi$. This term was absent is the initial Khronon theory [1077], and is the consequence of the function $\mathcal{K}(\mathcal{Q})$. The MOND modified equation (177) we obtain is actually the same as in the AeST theory [239, 886, 1151], see Eq. (154).

As such, the $\mu_{\mathrm{K}}^2 \phi$ term is connected to having viable cosmological solutions, as we shall discuss below. Exactly like for the AeST case this “mass” term is responsible for oscillations of the gravitational field at large distances from the center, beyond the MOND regime. While the MOND transition occurs at the radius $r_{\mathrm{M}} = \sqrt{GM/a_0}$, the transition to the oscillatory regime occurs at the radius $r_{\mathrm{C}} \sim (r_{\mathrm{M}}/\mu_{\mathrm{K}}^2)^{1/3}$. The typical behavior of the field with such oscillations has been shown for the AeST theory in Fig. 47 and is the same as in the present Khronon theory.

The analysis just given assumes that the stationary source is at rest with respect to the rest frame of the background Khronon field. The more general case can be treated by solving Eq. (175) for the Khronon field with the asymptotic boundary condition

$$\sigma(\mathbf{x}) \to -\mathbf{v}_0 \cdot \mathbf{x} \tag{178}$$

as $|\mathbf{x}| \to \infty$, where $\mathbf{v}_0$ is a constant velocity. There will be physical effects that arise due to the background Khronon field determining a preferred rest frame, which have not yet been explored in the literature, and which make this NR version of MOND have different properties to other versions.

**Background cosmology:** We consider a FLRW background cosmology with scale factor $a$, cosmic time $t$ and a spatially homogeneous and isotropic metric of spatial curvature $\kappa$:

$$\mathrm{d}s^2 = -\mathrm{d}t^2 + a^2 \gamma_{ij}^{\kappa} \, \mathrm{d}x^i \mathrm{d}x^j. \tag{179}$$

The symmetries of the FLRW metric require that the Khronon field be a function of time only, that is, $\tau = \overline{\tau}(t)$, so that the background value of $\mathcal{Q}$ is $\overline{\mathcal{Q}} = \dot{\overline{\tau}}$, with the dot denoting derivatives with respect to cosmic time $t$, and the overbar always denoting the background value.

As readily seen from the Friedmann equations, the background Khronon field contributes in the form of energy density and pressure given by

$$\overline{\rho}_{\mathcal{K}} = \frac{\overline{\mathcal{Q}} \, \overline{\mathcal{K}}_{\mathcal{Q}} - \overline{\mathcal{K}}}{8\pi G}, \qquad \overline{P}_{\mathcal{K}} = \frac{\overline{\mathcal{K}}}{8\pi G}, \tag{180}$$

where $\mathcal{K}(\mathcal{Q})$ and its derivative $\mathcal{K}_{\mathcal{Q}}(\mathcal{Q}) = \mathrm{d}\mathcal{K}/\mathrm{d}\mathcal{Q}$ are computed in the FLRW background. Thus, on the background, the Khronon field can be recast as a perfect fluid with time-dependent equation of state $w$ and adiabatic speed of sound $c_{\mathrm{ad}}^2$ given by

$$w \equiv \frac{\overline{P}_{\mathcal{K}}}{\overline{\rho}_{\mathcal{K}}} = \frac{\overline{\mathcal{K}}}{\overline{\mathcal{Q}} \, \overline{\mathcal{K}}_{\mathcal{Q}} - \overline{\mathcal{K}}}, \qquad c_{\mathrm{ad}}^2 \equiv \frac{\mathrm{d}\overline{P}_{\mathcal{K}}}{\mathrm{d}\overline{\rho}_{\mathcal{K}}} = \frac{\overline{\mathcal{K}}_{\mathcal{Q}}}{\overline{\mathcal{Q}} \, \overline{\mathcal{K}}_{\mathcal{Q}\mathcal{Q}}}. \tag{181}$$

This description of the Khronon field is consistent with the energy conservation, $\dot{\overline{\rho}}_{\mathcal{K}} + 3H(1+w)\overline{\rho}_{\mathcal{K}} = 0$, which is equivalent to the Khronon equation and can be integrated once to give

$$\overline{\mathcal{K}}_{\mathcal{Q}} = \frac{I_0}{a^3}, \tag{182}$$

with $I_0$ being a constant set by initial conditions.

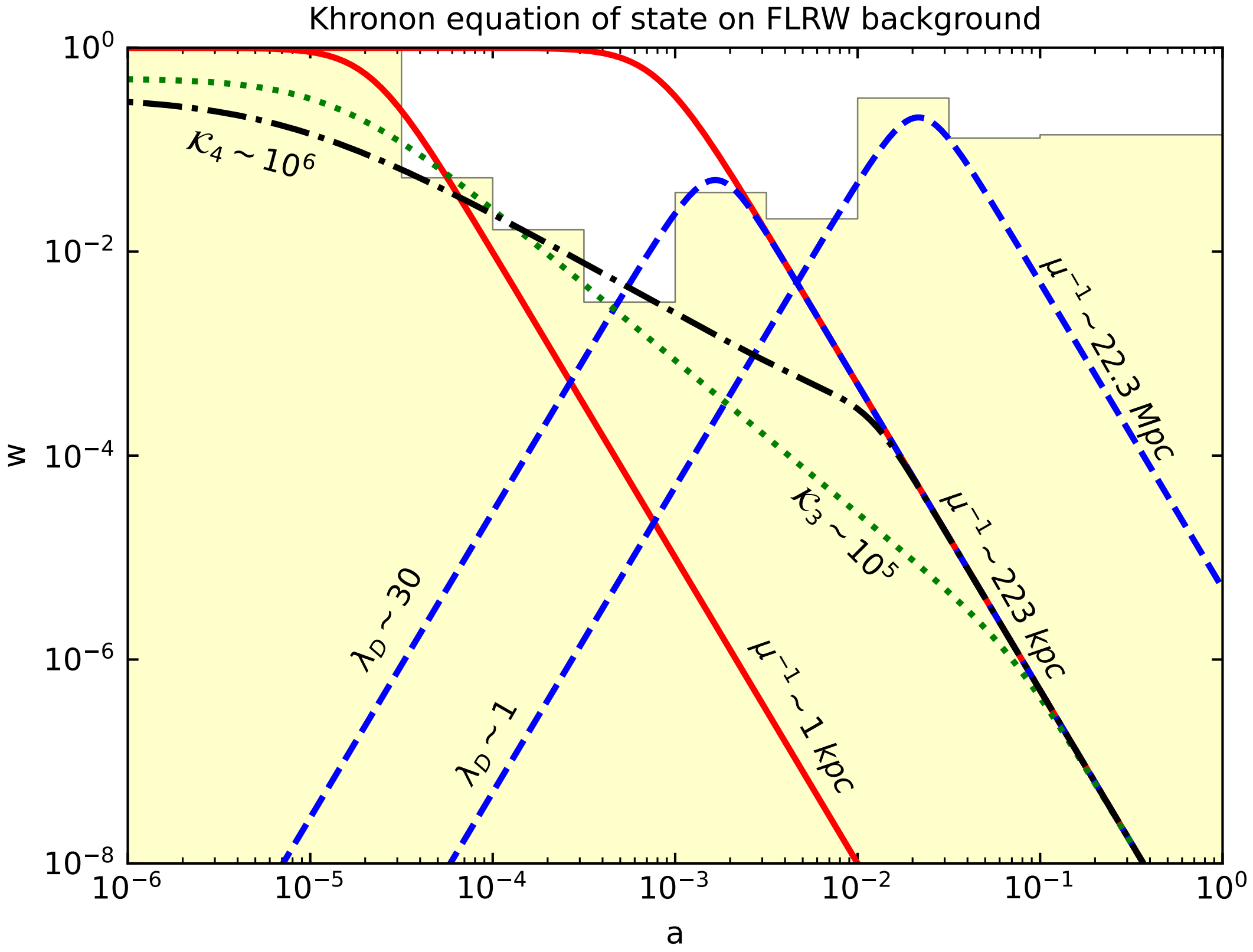

**Figure 48:** The Khronon equation of state parameter $w(a)$ versus scale factor $a$ for several models. The yellow shaded region is allowed by the CMB data. Displayed are two quadratic models $\mathcal{K} = \mu_{\rm K}^2(\mathcal{Q}-1)^2$ (solid red curves), one with $\mu_{\rm K}^{-1} \sim 223\,\text{kpc}$ which is consistent with a MOND limit but which cannot fit the CMB, and the other with $\mu_{\rm K}^{-1} \sim 1\,\text{kpc}$ which can fit the CMB but is inconsistent with the MOND limit. Adding to the quadratic potential a cubic term, i.e. considering $\mathcal{K} = \mu_{\rm K}^2(\mathcal{Q}-1)^2[1 + \frac{2}{3}\mathcal{K}_3(\mathcal{Q}-1)]$ with $\mathcal{K}_3 \sim 10^5$ (green dot) makes $\mu_{\rm K}^{-1} \sim 223\,\text{kpc}$ compatible with the CMB. *Idem* with a quartic term, i.e. $\mathcal{K} = \mu_{\rm K}^2(\mathcal{Q}-1)^2[1 + \frac{1}{2}\mathcal{K}_4(\mathcal{Q}-1)^2]$ with $\mathcal{K}_4 \sim 10^6$ (black dash-dot). However the values of parameters $\mathcal{K}_3$ or $\mathcal{K}_4$ look unnatural, and it seems that, continuing the expansion up to any finite order, large values for the parameters $\mathcal{K}_{n+1}$ are inevitable. By contrast, the two DBI-inspired models (164) with $\mu_{\rm K}^{-1} \sim 223\,\text{kpc}$ and $\lambda_{\rm D} \sim 30$, and $\mu_{\rm K}^{-1} \sim 22.3\,\text{Mpc}$ and $\lambda_{\rm D} \sim 1$ (blue dashed), which represent a non-perturbative expansion, are compatible with both a MOND limit and the CMB, with reasonable values of the parameters. ($\mu^{-1}$ in the figure stands for $\mu_{\rm K}^{-1}$.) Reproduced from Ref. [240].

Specifying a function $\mathcal{K}(\mathcal{Q})$ completely determines the form of $\overline{\rho}_{\mathcal{K}}$, $\overline{P}_{\mathcal{K}}$, $w$ and $c_{\rm ad}^2$. In addition, Eq. (182) may be inverted to find a solution for $\overline{\mathcal{Q}}(a)$. When inserted into Eq. (180), this determines the exact dependence of the Khronon energy density and pressure in terms of the scale factor $a$. For instance, with the “quadratic” function (163) we get

$$\overline{\rho}_{\mathcal{K}} = \frac{I_0}{8\pi G a^3}\left(1 + \frac{\tilde{w}_0}{a^3}\right), \qquad w = \frac{\overline{\mathcal{Q}} - 1}{\overline{\mathcal{Q}} + 1} = \frac{\tilde{w}_0}{\tilde{w}_0 + a^3}, \tag{183}$$

where we pose $\tilde{w}_0 = \frac{I_0}{4\mu_{\rm K}^2}$ and the constant $I_0$ is directly related to the Khronon energy density today (i.e., when $a = 1$). We thus obtain approximate dust solutions in the late universe which can make the Khronon theory in agreement with cosmological observations, provided these dust solutions can be extended as far back as the radiation-matter equality. But we observe that the equation of state in Eq. (183) tends to $w \to 1$ (i.e., behaves as a stiff fluid) in the early universe.

As shown in Ref. [240], choosing the constant parameter $\tilde{w}_0$ in Eq. (183) to be small enough to pass the constraints from the CMB and cosmology, implies a tension with MOND, in the sense that the mass parameter $\mu_{\mathrm{K}}$ (which controls the oscillatory behavior of the gravitational acceleration as shown in Fig. 47) is then too small to yield a consistent MOND solution in a typical galaxy. Fortunately, by postulating a different (non perturbative) behavior for the function $\mathcal{K}(\mathcal{Q})$ we can arrange the equation of state to behave approximatively as dust not only today but also in the early universe, hence to easily pass the constraints from the CMB, while being consistent with the MOND phenomenology at galactic scales. This is the case of the DBI-inspired function (164) which passes both constraints from the CMB and MOND for reasonable values of parameters $\mu_{\mathrm{K}}$ and $\lambda_{\mathrm{D}}$, as shown in Fig. 48.

**Linear perturbations on the FLRW background:** We now consider a linear perturbation on the background and show that the Khronon stress-energy tensor (166) can be recast into the form of the generalized dark matter (GDM) model [1176, 1177], ensuring the viability of the theory in cosmology. This model[33] is defined only on the FLRW background and linearized perturbation level (and thus without a unique non-linear completion), and determined by three parametric functions: the equation of state $w(t)$, the sound speed $c_{\mathrm{s}}^2(t,k)$ and viscosity $c_{\mathrm{vis}}^2(t,k)$. The last two parameters appear only at the linearized perturbed level and may depend on the wavenumber $k$.

Perturbing the background metric (179), and considering only scalar modes, the metric reads

$$\mathrm{d}s^2 = -\left(1+2\phi\right)\mathrm{d}t^2 - 2D_i\zeta\,\mathrm{d}t\,\mathrm{d}x^i + a^2\Big[\left(1-2\psi\right)\gamma^{\kappa}_{ij} + \hat{D}_{ij}\nu\Big]\mathrm{d}x^i\mathrm{d}x^j, \tag{184}$$

where $\phi$, $\zeta$, $\psi$, and $\nu$ are the scalar perturbations, and $\hat{D}_{ij} \equiv D_iD_j - \frac{1}{3}\gamma^{\kappa}_{ij}D^2$ is a traceless covariant derivative operator ($D_i\gamma^{\kappa}_{jk} \equiv 0$). We also perturb the Khronon field to first order as $\tau = \overline{\tau} + \sigma$, yielding the extra scalar perturbation $\sigma$. We then find $\overline{\mathcal{Q}} = \dot{\overline{\tau}}$ as previously, and $\mathcal{Q} = \overline{\mathcal{Q}}\,(1-\phi) + \dot{\sigma}$, while the normal $n_\mu$ to the spacetime foliation and acceleration $A_\mu$ components are found as $n_\mu = (-1-\phi, -\frac{1}{\overline{\mathcal{Q}}}D_i\sigma)$ and $A_\mu = (0, D_i\Upsilon)$, where we have posed

$$\Upsilon \equiv \phi - \partial_t\bigg(\frac{\sigma}{\overline{\mathcal{Q}}}\bigg) = \phi - \frac{1}{\overline{\mathcal{Q}}}\bigg(\dot{\sigma} + 3Hc_{\mathrm{ad}}^2\sigma\bigg). \tag{185}$$

Note that $\Upsilon$, being the perturbation of the acceleration which vanishes in the background, is a gauge invariant variable. In addition to $\Upsilon$ one can define in a usual way two other independent gauge invariant variables ($H = \dot{a}/a$):

$$\Psi \equiv \psi + \frac{1}{6}\vec{\nabla}^2\nu + H\left(\zeta + \frac{a^2}{2}\dot{\nu}\right), \qquad \Phi \equiv \phi - \partial_t\bigg(\zeta + \frac{a^2}{2}\dot{\nu}\bigg). \tag{186}$$

With these, we determine the perturbed Khronon equation (167) as

$$\vec{\nabla}^2\left(\dot{\Upsilon} + H\Upsilon\right) = 4\pi G a^2(1+w)\overline{\rho}_{\mathcal{K}}\left\{\partial_t\left[\frac{1}{c_{\mathrm{ad}}^2}\left(\phi - \frac{\dot{\sigma}}{\overline{\mathcal{Q}}}\right) + 3\psi\right] - \frac{1}{a^2}\vec{\nabla}^2\left(\zeta - \frac{\sigma}{\overline{\mathcal{Q}}}\right)\right\}. \tag{187}$$

[33] The GDM model is actually a class of models, defined at the level of first-order cosmological perturbation. Although extremely useful, the GDM model is not a “theory” in our sense, i.e., which is able to address a large variety of phenomena besides the cosmology: MOND and the ND, lensing, PPN parameters, GWs, etc. This is why we do not include this model in our taxonomy of theories in Fig. 42.

This equation is gauge invariant, as it can entirely be expressed in terms of the gauge invariant variables $\Psi$, $\Phi$ and $\Upsilon$.

In the GDM model, the general form of the components of the stress-energy tensor for any matter species “$I$” (at linear perturbation level) is

$$T_{I\,0}^{\;0} = -\overline{\rho}_I \Big(1 + \delta_I\Big), \tag{188a}$$

$$T_{I\,i}^{\;0} = -\Big(\overline{\rho}_I + \overline{P}_I\Big)\vec{\nabla}_i \theta_I, \tag{188b}$$

$$T_{I\,j}^{\;i} = \overline{\rho}_I \Big(w_I + \Pi_I\Big)\delta^i_{\;j} + \Big(\overline{\rho}_I + \overline{P}_I\Big)\hat{D}^i_{\;j}\Sigma_I. \tag{188c}$$

The density contrast is defined as $\delta_I \equiv \delta\rho_I/\overline{\rho}_I$ and $\theta_I$ is the velocity divergence, $\Pi_I$ is the pressure contrast and $\Sigma_I$ the anisotropic stress. Applying these definitions to the stress-energy tensor (166) of the Khronon (matter species “$K$”), we find

$$\delta_K = \frac{1+w}{c_{\text{ad}}^2}\left(\frac{\dot{\sigma}}{\overline{\mathcal{Q}}} - \phi\right) + \frac{\vec{\nabla}^2\Upsilon}{4\pi G a^2 \overline{\rho}_K}, \tag{189a}$$

$$\theta_K = \frac{\sigma}{\overline{\mathcal{Q}}}, \tag{189b}$$

$$\Pi_K = \Big(1+w\Big)\left(\frac{\dot{\sigma}}{\overline{\mathcal{Q}}} - \phi\right), \tag{189c}$$

$$\Sigma_K = 0. \tag{189d}$$

Combining the above results for $\delta_K$ and $\theta_K$ with Eq. (185) we note that the perturbation variable $\Upsilon$ for the Khronon can be obtained by solving the equation

$$D^2\Upsilon = 4\pi G \overline{\rho}_K a^2 \left\{\frac{1+w}{c_{\text{ad}}^2}\Upsilon + \Delta_K\right\}, \tag{190}$$

where we have introduced the (necessarily gauge-invariant) co-moving density contrast of the Khronon as $\Delta_K \equiv \delta_K + 3H(1+w)\theta_K$. From the match Eqs. (189), we see that the Khronon fluid is no longer an adiabatic fluid in first order perturbation, and we have $\Pi_K = c_{\text{ad}}^2\,\delta_K + \Pi_{\text{nad}}$ where the non-adiabatic pressure is

$$\Pi_{\text{nad}} = -\frac{c_{\text{ad}}^2}{4\pi G a^2 \overline{\rho}_K}\vec{\nabla}^2\Upsilon. \tag{191}$$

Furthermore, after further calculation, one can show that

$$\Pi_{\text{nad}} = \Big(c_{\text{s}}^2 - c_{\text{ad}}^2\Big)\,\Delta_K, \tag{192}$$

where $c_{\text{s}}^2(t, \boldsymbol{x})$ is the speed of sound (generally a function of both time and space) and $\Delta_K$ is the co-moving density contrast. The relation (192) is non-trivial and does not in general hold for any stress-energy tensor of the type (188); when it does (as in our case), the stress-energy tensor takes the form of the GDM model. Specifically, the speed of sound is found to be (in Fourier space)

$$c_{\text{s}}^2(t, k) = c_{\text{ad}}^2\left[1 + \frac{c_{\text{ad}}^2 k^2}{4\pi G a^2 \overline{\rho}_K (1+w)}\right]^{-1}, \tag{193}$$

and so as $k \to 0$, we have $c_s^2 \to c_{\rm ad}^2$, that is, the Khronon is adiabatic in the limit $k \to 0$.

Thus we conclude, up to linear order around the FLRW background,[34] that the Khronon field behaves as a GDM fluid [1176, 1177] with zero viscosity $c_{\rm vis}^2 = 0$, non-zero sound speed $c_{\rm s}^2$ in perturbations given by Eq. (193), and time-dependent equation of state $w = w(a)$ (see Fig. 48). We note, however, that once second order or higher perturbations are included, the correspondence with a perfect fluid will be lost. Moreover, the Khronon field does not contain a vector mode perturbation (being a scalar), thus, it does not lead to a purely vectorial velocity component even within the linearized fluid approximation, in sharp contrast with standard CDM.

For any kinetic function $\mathcal{K}(\mathcal{Q})$ in the action for which $w \to 0$ and $c_{\rm ad}^2 \to 0$, in the sense that they are arbitrarily small throughout the history of the Universe for $a \gtrsim 10^{-5}$ (*i.e.* for which the background solution to the Khronon energy density is approximately that of dust), the linear perturbations of the Khronon also behave as linear perturbations of dust. Thus, the approximate dust solutions discussed previously (see Fig. 48) can be extended to the linearized regime, so that the Khronon model is expected to fit large scale structure and CMB data equally well as the $\Lambda$CDM concordance model. See Fig. 45 and Fig. 46 for the comparison of the CMB and the matter power spectrum between $\Lambda$CDM and AeST; the comparison is expected to be as good in the case of the Khronon theory.

**Propagating modes:** We consider the linear stability of small fluctuations of the Khronon theory on a Minkowski background. We expand the metric as $g^{\mu\nu} = \eta^{\mu\nu} - h^{\mu\nu}$ and the Khronon field around a background value $\bar{\tau} = t$, as $\tau = t + \sigma$, so that $\mathcal{Q} = 1 - \phi + \dot{\sigma}$. Hence, only the quadratic part of the function $\mathcal{K}$ in the limit $\mathcal{Q} \to 1$ will contribute to this order in the action, that is, one can consider only $\mathcal{K}(\mathcal{Q}) = \mu_{\rm K}^2 \left(\phi - \dot{\sigma}\right)^2$. Meanwhile $A_i = D_i \left(\phi - \dot{\sigma}\right)$ so that $\mathcal{Y} = |D_i \left(\phi - \dot{\sigma}\right)|^2$. Hence, to lowest order the MOND term does not contribute. In order to be general enough, let us set $\mathcal{J} = -\alpha \mathcal{Y} + \cdots$ where $\alpha$ is a constant which in the MOND limit equals 1 and in the Newtonian limit equals 0. We find that the action (162) when expanded to second order in fluctuations reads

$$
\begin{aligned}
S = \frac{1}{16\pi G} \int {\rm d}^4 x \bigg\{ & -\frac{1}{2} \bar{\nabla}_\mu h \bar{\nabla}_\nu h^{\mu\nu} + \frac{1}{4} \bar{\nabla}_\rho h \bar{\nabla}^\rho h + \frac{1}{2} \bar{\nabla}_\mu h^{\mu\rho} \bar{\nabla}_\nu h^{\nu}{}_{\rho} - \frac{1}{4} \bar{\nabla}^\rho h^{\mu\nu} \bar{\nabla}_\rho h_{\mu\nu} \\
& + 2\alpha |D_i \left(\dot{\sigma} - \phi\right)|^2 + 2\mu_{\rm K}^2 (\dot{\sigma} - \phi)^2 + 8\pi G \, T_{\mu\nu} h^{\mu\nu} \bigg\}.
\end{aligned}
\tag{194}
$$

We observe that the only new terms compared to GR are the ones containing the combination $\dot{\sigma} - \phi$ which correspond to a scalar mode. Therefore both tensor and vector modes in the Khronon behave exactly like in GR. In addition to GR there is an extra scalar mode $\dot{\sigma} - \phi$ which is however non-dynamical since the kinetic term involves no time derivatives which corresponds to infinite propagation speed.

**Conclusions and prospects:** Although the Khronon theory (and AeST as well) cannot be considered as a fundamental MG theory – since its action (162) contains the arbitrary function $\mathcal{J}$ which is not explained by fundamental physics – it possesses a number of attractive features:

- It is based on only two dynamical fields: the metric and the scalar Khronon field (plus ordinary matter fields) and as such is simpler than AeST (see Sect. 5.4.3).

[34] We refer to [240] for the complete Einstein equations to linear order around FLRW, which shows in particular that the equations for $\delta_K$ and $\theta_K$ are the standard shearless fluid equations.

- It recovers MOND at the scale of galaxies (in the weak acceleration regime), with however the important restriction to systems being stationary.

- It agrees in the strong acceleration regime with GR and in particular has the same PPN limit as GR for tests in the Solar System.

- The light deflection and the gravitational lensing are given by the same formula as in GR.

- There are no propagating GW with helicity 0 or helicity 1, so GW are the same as in GR (in particular the speed of GW is $c$) and the theory passes binary pulsar tests.

- It can be arbitrarily close to the $\Lambda$CDM cosmological model at the level of linear cosmological perturbations, where it retrieves the full observed spectrum of CMB anisotropies.

While the Khronon theory (and AeST as well) matches observations at both galactic scales and cosmological scales, what about the intermediate scale of galaxy clusters? An important future direction would be to perform high precision numerical simulations of structure formation with the Khronon theory all the way from initial conditions in cosmology (at the epoch of the CMB) up to the scale of galaxy clusters (see Sect. 6 for further discussion).

## 5.5 Other modified gravity theories

### 5.5.1 Nonlocal metric theories

**Contributor:** Richard Woodard

In terms of the classification scheme for MG theories, nonlocal MOND is a purely metric-based model, which is generally coordinate invariant but whose field equations are not local. The physical motivation derives from the vast particle production which occurred during primordial inflation. For de Sitter background, with scale factor $a(t) = \mathrm{e}^{Ht}$ and constant Hubble-Lemaître parameter $H$, it is simple to show that the occupation number of each polarization of gravitons with wave vector $\boldsymbol{k}$ is [1178]

$$N(t, \boldsymbol{k}) = \left[\frac{a(t)H}{2c|\boldsymbol{k}|}\right]^2. \tag{195}$$

These quanta affect the kinematics and exchange forces of other particles. For example, the 1-loop graviton loop correction to the vacuum polarization on de Sitter background [1179] reveals secular corrections to the electric field strength of plane wave photons [1180] and the Coulomb potential $\Phi$ of a point charge $Q$

$$F_{0i}(t, \boldsymbol{x}) = F_{0i}^{\text{tree}} \left\{ 1 + \frac{2\hbar G H^2}{\pi c^5} \ln[a(t)] + \ldots \right\}, \tag{196a}$$

$$\Phi(t, r) = \frac{Q}{4\pi\epsilon_0 a(t) r} \left\{ 1 + \frac{2\hbar G}{3\pi c^3 a^2(t) r^2} + \frac{2\hbar G H^2}{\pi c^5} \ln\Big[a(t) H r\Big] + \ldots \right\}, \tag{196b}$$

where $F_{\mu\nu}$ is the Faraday tensor and $F_{\mu\nu}^{\text{tree}}$ is the tree-level approximation to $F_{\mu\nu}$; at the leading Coulombian order only the component $F_{0i}$ in Eq. (196) plays a role ($\epsilon_0$ is the vacuum permittivity).

The fractional $G/r^2$ correction in Eq. (196b) is the de Sitter descendant of a well-known flat space effect; the secular corrections proportional to $GH^2$ are due to inflationary particle production given by Eq. (195). During a long period of inflation these corrections grow so large that perturbation theory breaks down. The idea behind nonlocal MOND is that the MONDian changes in gravity are the late-time residual of these effects. Said another way, we are not now living in empty space but rather in the medium comprised of a vast ensemble of cosmological gravitons which were ripped from the vacuum during primordial inflation, and the gravitational vacuum polarization of these quanta can change the way gravity responds to matter.

The first nonlocal cosmology model to attempt supplanting DM [1181] modified GR by adding an algebraic function of gradients of the inverse of the scalar d'Alembertian operator[35]

$$\Box \equiv \frac{1}{\sqrt{-g}} \partial_\mu \Big[ \sqrt{-g}\, g^{\mu\nu} \partial_\nu \Big], \tag{197}$$

acting on the Ricci scalar:

$$\mathcal{L}_{\text{MOND}} = \frac{a_0^2}{16\pi G} \mathcal{F}\left( \frac{a_0^2}{c^4} g^{\mu\nu} \partial_\mu \Box^{-1} R \times \partial_\nu \Box^{-1} R \right) \sqrt{-g}. \tag{198}$$

[35] In ordinary flat space the (retarded) inverse d'Alembertian operator is a nonlocal integral

$$\Box^{-1}\big[f(\boldsymbol{x}, t)\big] = -\frac{1}{4\pi} \int \frac{\mathrm{d}^3\boldsymbol{x}'}{|\boldsymbol{x} - \boldsymbol{x}'|} f\big(\boldsymbol{x}', t - |\boldsymbol{x} - \boldsymbol{x}'|/c\big).$$

The choice of $\Box^{-1}R$ was motivated by searching for an invariant functional of the metric which reproduces the factors of $\ln[a(t)]$ that occur in explicit results such as Eq. (196) [1182]. One consequence of this choice is that enforcing the BTFR in the deep MONDian regime makes $\mathcal{L}_{\text{MOND}}$ globally Weyl invariant, which means that gravitational lensing is far too small. In consequence, all subsequent models abandoned the “top-down” format of specifying a model and then inferring its behavior in the deep MOND regime. What was done instead is to adopt a “bottom-up” format in which the data were used to infer the required field equations in simplified geometries and invariant models were then constructed to reproduce these equations when reduced to the simplified geometries.

Consider a static, spherically symmetric metric characterized by functions $\phi(r)$ and $\psi(r)$,

$$\mathrm{d}s^2 = -(1+2\phi)c^2\mathrm{d}t^2 + (1+2\psi)\,\mathrm{d}\boldsymbol{x}\cdot\mathrm{d}\boldsymbol{x}. \tag{199}$$

To lowest order in $\phi$ and $\psi$ the nontrivial equations of GR plus static, pressureless matter are

$$G_{00} = -2\nabla^2\psi = 8\pi G\rho, \tag{200a}$$

$$G_{ij} = (\phi'' + \psi'')(\delta_{ij} - \hat{r}_i\hat{r}_j) + \frac{1}{r}(\phi' + \psi')(\delta_{ij} + \hat{r}_i\hat{r}_j) = 0. \tag{200b}$$

The spatial equation tells us that $\psi = -\phi$, which seems to be required by observations of gravitational lensing. If $\rho$ contains only baryonic matter, and the system is always in the deep MOND regime, then the temporal equation (200a) provides too little gravitational force. We have already seen, see Eq. (128), that the algebraic MDAR implies a modified temporal equation

$$G_{00} + \Delta G_{00} = \frac{2}{a_0 r^2}\frac{\partial}{\partial r}\Big[(r\phi')^2\Big] = 8\pi G\rho. \tag{201}$$

This equation would reproduce asymptotically flat rotation curves, the BTFR, and gravitational lensing would follow if the general relativistic relation (200b) were undisturbed, at least at lowest order. Hence we seek a MOND addition to the action

$$\mathcal{L}_{\text{MOND}} = -\frac{a_0^2}{16\pi G} \times \mathcal{M}[g] \times \sqrt{-g}, \tag{202}$$

which when restricted to the metric form (199), depends only on $\phi$, and whose variation with respect to $\phi$ cancels $G_{00}$ and substitutes the MONDian term of Eq. (201). The desired functional $\mathcal{M}[g]$ is [1084]

$$\mathcal{M}[g] \longrightarrow -2\left(\frac{c^2}{a_0}\nabla\phi\right)^2 + \frac{4}{3}\left(\frac{c^2}{a_0}\nabla\phi\right)^3 + \cdots. \tag{203}$$

Many nonlocal invariants $\mathcal{M}[g]$ reduce to Eq. (203) when restricted to the geometry (199). All of them employ a timelike 4-velocity field $u_\mu[g]$ to select the 00 component of the Ricci tensor [1084, 1183]. Rather than introducing this as a fundamental field, one can construct it as the gradient of a scalar $\Phi[g]$, which is a nonlocal functional of the metric obeying the first order equation [1184]

$$\partial_\mu\Phi\partial_\nu\Phi g^{\mu\nu} = -1. \tag{204}$$

This equation defines a unique solution if we initialize the scalar to zero at the end of inflation, $\Phi(0, \boldsymbol{x}) = 0$. One of the many possible choices for $\mathcal{M}[g]$ has the form $\mathcal{M} = f(Z)$, where $Z[g]$ is [1183]

$$Z[g] \equiv \frac{4c^2}{a_0^2} g^{\mu\nu}\partial_\mu\Big[\Box^{-1}R_{\alpha\beta}u^\alpha u^\beta\Big]\partial_\nu\Big[\Box^{-1}R_{\rho\sigma}u^\rho u^\sigma\Big], \tag{205}$$

where the d'Alembertian operator is defined by Eq. (197). The inverse d'Alembertian becomes unique if it is also endowed with null initial value data at $t = 0$.

The nonlocal functional $Z[g]$ changes sign when passing from gravitationally bound systems, for which spatial derivatives dominate and $Z > 0$, to the cosmological setting, for which time derivatives dominate and $Z$ becomes large and negative. One can reproduce the MOND phenomenology, with sufficient lensing, and not disturb the solar system tests of GR by taking the positive branch to be [1084, 1183]

$$Z > 0 \implies f(Z) = \frac{1}{2} Z \exp\left[-\frac{1}{3}\sqrt{|Z|}\right]. \tag{206}$$

The negative branch can be chosen to reproduce the expansion history of cosmology [1185], but the resulting model has far too little structure formation [1186].

The key to reproducing cosmology without DM was based on two observations about how DM models work in the cosmological regime [1184]:

1. Their stress-energy tensors behave as a pressureless, perfect fluid, $T_{\mu\nu} = \rho_{\rm DM}\, u_\mu u_\nu$;

2. Because DM does not interact with normal matter, this stress-energy tensor is separately conserved.

Conservation implies

$$D^\nu T_{\mu\nu} = \rho_{\rm DM} u^\nu D_\nu u_\mu + u_\mu D_\nu (u^\nu \rho_{\rm DM}) = 0. \tag{207}$$

If one additionally assumes $u_\mu = \partial_\mu \Phi$, where $\Phi[g]$ obeys the constraint (204), then the first term of Eq. (207) vanishes,

$$u^\nu D_\nu u_\mu = u^\nu D_\mu u_\nu = \frac{1}{2} \partial_\mu (u^\nu u_\nu) = 0 \ . \tag{208}$$

The second term of Eq. (207) implies a first order equation for $\rho_{\rm DM}$ [1184],

$$\partial_\mu \left[\sqrt{-g}\, u^\mu \rho_{\rm DM}\right] = 0 \ . \tag{209}$$

It turns out that this cosmological generalization of MOND takes the same form as in Eq. (202), with the particular choice $\mathcal{M}[g] = \rho_{\rm DM}[g]$.

A complete model should interpolate between cosmology and gravitationally bound systems. A promising approach is to work in the context of a MOND addition of the form (202), by adding a source on the right hand side of the cosmological equation (209) which is small for the cosmological regime where time dependence dominates over spatial dependence, and becomes significant in the gravitationally bound regime for which space dependence is more important than time dependence. A simple model that would do this is [241]

$$\partial_\mu \left[\sqrt{-g}\, u^\mu \mathcal{M}\right] = \partial_\mu \left[\sqrt{-g}\, u^\mu f(Z)\right], \tag{210}$$

where $Z[g]$ is the nonlocal functional (205) and $f(Z)$ is the same algebraic function given in expression (206). For cosmology $Z[g]$ is large and negative,[36] so $f(Z)$ is exponentially suppressed and we recover the correct cosmological solution (209) for $\mathcal{M}[g]$. In the gravitationally bound regime time derivatives can be neglected but the spatial derivatives of (210) are nontrivial. For example, in the static, spherically symmetric geometry (199), a possible solution to Eq. (204) is

$$\dot{\Phi} = 1, \qquad\qquad \Phi'^2 = -2\phi\left(\frac{1+2\psi}{1+2\phi}\right). \tag{211}$$

[36] During radiation domination at redshift $z$, it goes like $-(1 + z)^4$ [1185].

That would make Eq. (210) imply a solution that works for the gravitationally bound regime,

$$\partial_i\left[\hat{r}^i(1+2\psi)\sqrt{-2\phi}\,\mathcal{M}\right] = \partial_i\left[\hat{r}^i(1+2\psi)\sqrt{-2\phi}\,f(Z)\right] \qquad \Longrightarrow \qquad \mathcal{M}[g] = f(Z). \tag{212}$$

The great advantage of nonlocal realizations of MOND is that they *must* fit the bound system and cosmological data because they are constructed to do so. This is especially apparent in cosmology, which was long held up as a regime that MG could never reproduce [1187].[37]

Nonlocal MOND is constructed by taking the DM stress tensor of standard-model theorists' and exploiting its separate conservation to express it as a nonlocal functional of the metric [1184]. The thing it lacks is precisely what the DM community has yet to demonstrate, that the energy density arises from new fundamental fields. The challenges for nonlocal realizations of MOND are:

1. Find simple and compelling sources that interpolate between the cosmological and gravitationally bound regimes, and also between the deep MOND and Newtonian regimes;

2. Derive testable predictions from the transition between the cosmological and deep MOND regimes, and for the transition between the deep MOND and Newtonian regimes;

3. Derive testable predictions for the EFE;

4. Derive a source $\mathcal{M}[g]$ from first principles.

Of course, the first issue is aesthetic, while the second and third issues approach the subject on the same, purely phenomenological level as the constructions presented in this Sect. 5.5.1. In contrast, success in the fourth endeavor would establish the validity of the method and, incidentally, of MOND. Recent progress in summing up the large logarithms induced by loops of inflationary gravitons, such as in Eq. (196), suggests that a derivation may not be hopelessly far off [1188, 1189].

### 5.5.2 Bimetric MOND

**Contributor:** Mordehai Milgrom

BIMOND [1083, 1190] employs two metrics as gravitational DoFs: $g_{\mu\nu}$, which couples minimally to matter, and a second, “auxiliary” metric, $\hat{g}_{\mu\nu}$. The latter may come with its own “twin-matter” sector, to which it couples minimally. The two matter sectors do not couple directly, but the two metrics do interact via functions of the various scalars that can be constructed from the difference in the Levi-Civita connections of the two metrics,

$$C^{\lambda}_{\mu\nu} = \Gamma^{\lambda}_{\mu\nu} - \hat{\Gamma}^{\lambda}_{\mu\nu}. \tag{213}$$

[37] In addition to nonlocal MOND, there are good MG theories which recover the correct cosmology, notably the æther-scalar-tensor [239] and Khronon [240] theories. See Sect. 5.4.

The Levi-Civita connection plays some role of gravitational acceleration as it appears in the geodesic equation. However, in itself it cannot be interpreted and used as such, because it is not a tensor. So, in the context of a MOND theory, it cannot be used as a measure of the gravitational acceleration (for example, it vanishes in the locally freely falling frame). The major advantage of adding a second metric DoF is that the difference between two connections is a tensor from which we can define frame-independent acceleration scalars that we can use to measure how close to, or deep in, the MOND regime we are. Thus, $C^\lambda_{\mu\nu}$ may be interpreted as the “relative-acceleration tensor”. The general, schematic form of BIMOND’s gravitational action is

$$S_{\rm G} = -\frac{c^3}{16\pi G} \int {\rm d}^4x \left[ |g|^{1/2} R + \hat{A} |\hat{g}|^{1/2} \hat{R} + v(g,\hat{g}) \ell_{\rm M}^{-2} \tilde{\mathcal{M}}(\{\ell_{\rm M} C\}) \right], \tag{214}$$

where $v(g,\hat{g})$ is some volume element, $\ell_{\rm M} = c^2/a_0$ is the “MOND length”, and $\tilde{\mathcal{M}}$ is a dimensionless function of dimensionless scalar variables constructed from $C^\lambda_{\mu\nu}$, schematically written as $\ell_{\rm M} C$. The BIMOND field equations (putting $\hat{A} = 1$ for the metric-symmetric subclass) are of the form

$$G^{\mu\nu} + \mathcal{T}^{\mu\nu} + 8\pi G T^{\mu\nu}_{\rm M} = 0, \tag{215a}$$

$$\hat{G}^{\mu\nu} + \hat{\mathcal{T}}^{\mu\nu} + 8\pi G \hat{T}^{\mu\nu}_{\rm M} = 0, \tag{215b}$$

where $G^{\mu\nu}$ and $\hat{G}^{\mu\nu}$ are the Einstein tensors of the two metrics, $T^{\mu\nu}_{\rm M}$ and $\hat{T}^{\mu\nu}_{\rm M}$ are the matter and twin-matter energy-momentum tensors, and $\mathcal{T}^{\mu\nu}$ and $\hat{\mathcal{T}}^{\mu\nu}$ are those gotten from varying the BIMOND interaction term.

The Bianchi identities, and the related Cauchy problem for BIMOND are discussed in Ref. [1083]: While $G^{\mu\nu}$ and $\hat{G}^{\mu\nu}$ are identically divergenceless (each with its own covariant divergence), $\mathcal{T}^{\mu\nu}$ and $\hat{\mathcal{T}}^{\mu\nu}$ are not. But they are so for solutions of the field equations. There are, however, four combined Bianchi identities following from the covariance of the interaction action.

Some BIMOND subclasses have AQUAL as their NR limit, and some have QUMOND as a limit. Some interesting subclasses of BIMOND are as follows:

Versions that are symmetric in the two sectors, taking $\hat{A} = 1$, and $v(g,\hat{g})$ symmetric in the two metrics. In this case it is natural to assume also a twin matter sector with the same content and physics as our own. If the scalar arguments are constructed from polynomials in $C^\lambda_{\mu\nu}$, these have to be even in $C^\lambda_{\mu\nu}$, so they are automatically metric symmetric if the contractions are done symmetrically.

A useful and relatively more manageable subclass of BIMOND versions (symmetric in the two metrics, or not) is the subclass of versions that restrict the scalar variables in $\tilde{\mathcal{M}}$ to quadratic ones in the $C^\lambda_{\mu\nu}$. All studies of BIMOND theories to date assume this restriction.

In this case there are only five basic independent scalars, up to differences in the metric combination that is used to contract the indices. For example, if we use only $g_{\mu\nu}$ to contract indices, the resulting independent quadratic scalars can be taken as

$$\begin{aligned}
& S_1 \equiv g^{\mu\nu} C^\gamma_{\mu\lambda} C^\lambda_{\nu\gamma}, \qquad S_2 \equiv \bar{C}^\gamma C_\gamma, \qquad S_3 \equiv g_{\mu\nu} \bar{C}^\mu \bar{C}^\nu, \\
& S_4 \equiv g^{\mu\nu} C_\mu C_\nu, \qquad S_5 \equiv g_{\alpha\lambda} g^{\beta\mu} g^{\gamma\nu} C^\alpha_{\beta\gamma} C^\lambda_{\mu\nu},
\end{aligned} \tag{216}$$

where $\bar{C}^\gamma \equiv g^{\mu\nu} C^\gamma_{\mu\nu}$ and $C_\gamma \equiv C^\alpha_{\gamma\alpha}$ are the two traces of $C^\lambda_{\mu\nu}$.

In the weak-field and NR limit, which is relevant for galactic dynamics, the two metrics are small departures from the Minkowski $\eta_{\mu\nu}$. Thus, to the lowest order, which we normally take, all the contracting metrics reduce to $\eta_{\mu\nu}$ and its inverse. So, there is a unique definition of the independent quadratic scalars in Eq. (216).

It was shown in Ref. [1190] that “correct” lensing, which requires that the NR metric can be brought to the form

$$g_{\mu\nu} \simeq \eta_{\mu\nu} - 2c^{-2}\mathrm{diag}(\phi, \phi, \phi, \phi), \tag{217}$$

is ensured within a large subclass of BIMOND, those that employ quadratic scalars spanned by only three independent quadratic scalars. This subclass comprises the scalars of the form

$$S_{q,u,v} = qQ + uU + vV, \tag{218}$$

for arbitrary $q$, $u$, and $v$, where

$$Q \equiv 3S_1 - 2S_2 - S_3 - S_4 + S_5, \qquad U \equiv S_1 - S_4 + S_5, \qquad V \equiv S_3. \tag{219}$$

In some interesting limits, the interaction function $\tilde{\mathcal{M}}$ becomes a constant, $\tilde{\mathcal{M}}_{\mathrm{c}}$, and then the two sectors decouple if we take $v(g, \hat{g}) = |g|^{1/2} + |\hat{g}|^{1/2}$. Each metric then obeys GR with a cosmological constant of order $\ell_{\mathrm{M}}^{-2}$ (supposing that the dimensionless constant $\tilde{\mathcal{M}}_{\mathrm{c}}$ is of order unity). This happens in the high-acceleration limit (argument values in $\tilde{\mathcal{M}}$ being $\gg 1$), or in the case of metric equality, in which case the arguments vanish.

The latter situation may be particularly relevant to early cosmology if the Universe started strictly symmetric in the geometries and material contents of the two sectors. Differences between the sectors, and the resulting departures from GR, occur at later times, when uncorrelated inhomogeneities develop in the two sectors.

With various imposed constraints on $\hat{g}_{\mu\nu}$, BIMOND reduces to the following classes of relativistic MOND theories: (i) If $\hat{g}_{\mu\nu}$ is constrained to be conformally related to $g_{\mu\nu}$, BIMOND reduces to RAQUAL [1083]. (ii) If $\hat{g}_{\mu\nu}$ is related to $g_{\mu\nu}$ disformally, by a constraint, BIMOND reduces to TeVeS. (iii) If $\hat{g}_{\mu\nu}$ is constrained to be flat, we end up with an $f(\mathbb{Q})$ version of MOND [1079]. This last type of MOND theories are discussed also in Ref. [1080], and expanded on below in the next Sect. 5.5.3.

Preliminary discussions of cosmology and structure formation in BIMOND can be found in Refs. [1056, 1083, 1190–1192]. In particular, the possibility of constructing BIMOND versions with a $k$-essence mimic of DM *à la* Ref. [1146], was discussed in Ref. [1190].

A succinct consideration of GWs in a doubly-flat background in metric-symmetric versions of BIMOND is described in Ref. [1193]. In particular, the questions of whether non-GR modes can be produced in the very-high-acceleration environments of compact objects, and whether such modes can penetrate, and be detected in, the very-high-acceleration inner solar system were raised.

Matter and twin-matter dynamics in the NR limit of BIMOND, and their possible implications to cosmology and structure formation, have been discussed in Refs. [1194]. Matter and twin matter, each self-attract gravitationally, but they repel each other via the mutual interaction of their respective metrics.[38] This leads to effective separation between matter and twin matter in structure formation, potentially leading to observable phenomena (such as divergent lensing by twin-matter structures).

An extension of BIMOND has been proposed, VGMOND [1056], where the Einstein-Hilbert part of the BIMOND action in Eq. (214) is replaced by

$$S_{\mathrm{G}}^{\mathrm{B}} = -\frac{c^3}{16\pi G} \int \mathrm{d}^4x \Big(1 + \mathcal{M}_{\mathrm{G}}\Big) \Big[|g|^{1/2} R + |\hat{g}|^{1/2} \hat{R}\Big], \tag{220}$$

[38] Similarly, in the DDM bigravity model below, Eq. (223) and the relativistic version (224), a mechanism of “gravitational repulsion” is at work between particles (interpreted as DM in this model) coupled to the different metrics.

where $\mathcal{M}_{\rm G}$, like $\tilde{\mathcal{M}}$, is a function of the above-mentioned scalars. In such theories, $G_{\rm eff} \equiv G/(1 + \mathcal{M}_{\rm G})$ plays the role of an effective gravitational constant. MOND's basic tenets require return to GR at high accelerations (measured by the scalar arguments). So, $\mathcal{M}_{\rm G} \to 0$, in this limit. This makes the theory compatible with all constraints on $G$ from high-acceleration systems (geophysics, solar system, lunar ranging, pulsar timing, stellar dynamics, etc.). With a choice of its arguments from a certain subclass, $\mathcal{M}_{\rm G}$ also vanishes in the NR limit, both for low and high accelerations. With such choices, the variable-$G$ effects disappear also in galactic dynamics. Only cosmology remains potentially affected. VGMOND is thus better described as introducing a phenomenon dependence of $G$, rather than a spacetime dependence.

$\mathcal{M}_{\rm G}$ also vanishes for zero value of the arguments, i.e., when $\hat{g}_{\mu\nu} = g_{\mu\nu}$. This is the case at early times in the cosmological solution that starts symmetric in the two sectors, compatible with constraints on $G$ from Big-Bang nucleosynthesis. At later times, when differences between the two metrics develop, $\mathcal{M}_{\rm G}$ does not vanish, and may modify cosmology, e.g., the expansion history during the matter-dominated era. Indeed, the observed expansion history during this era requires, within GR, an average mass density of NR matter that is $\approx 2\pi$ times that of baryons. This would require a cosmological density of DM about 5 times the baryonic density. However, a MOND-based theory, such as VGMOND, can potentially account for this without DM, if the expansion history during this era is governed by a $G_{\rm eff} \approx 2\pi G$ [1056].

VGMOND is a third-order theory, and the presence of Ostrogradsky instabilities is a worry [1195]. However, it is a degenerate, higher-order theory (the highest derivative in the action appearing linearly); so there may be versions of the theory that do not have such instabilities (see, e.g., Refs. [1195, 1196]). Interpreting the theory within the Palatini-Einstein framework may result in a better-behaved theory [1056].

Some future directions and open questions concerning BIMOND are as follows:

1. *Addressing basic questions*: (a) Investigate more general choices of the scalars (e.g., non-quadratic ones); (b) Investigate the possible appearance of ghosts in all BIMOND theories; identifying such ghosts if they appear, and assessing how deleterious they are. Given that the theory is only to be understood as an effective one, can such ghosts be tamed? Can we live with them (see Sect. 5.5.5 for further discussion)?

2. *Cosmology*: (a) A more thorough discussion of cosmological solutions in different versions of BIMOND; (b) BIMOND offers an explanation for possibly variable DE, with a density that aligns with the $a_0$-cosmology coincidence. Possible observational consequences? Tensions in cosmology? (c) Can we have cosmological solutions with DM mimickers *à la* Ref. [1146], as was implemented in AeST [239] and the Khronon theory [240], and as proposed but only briefly discussed in Ref. [1190]?

3. *VGMOND*: (a) Is there a version (i.e., a choice of variables, and the dependence of $\mathcal{M}_{\rm G}$ on them) that can, indeed, sensibly account for the expansion history without DM? (b) Does it conflict with known constraints on $G$? Is its higher-order nature problematic, in view of the fact that it is a degenerate, higher-order theory? (See Ref. [1196]).

4. *Twin-matter sector*: (a) Observational consequences of the twin matter; e.g., divergent lensing (because twin matter repels matter). (b) Separation of matter and twin matter in structure formation leads to separate “cosmic webs” that avoid each other. Structure-formation simulations with matter and twin matter. (c) Possible interpretation or physical meaning of the twin metric, and of the twin-matter sector.

5. *Gravitational waves*: A more thorough study of GWs in BIMOND is called for. In particular, answering the following questions: (a) Which modes propagate and at what speeds? (b) Are there versions of BIMOND in which the standard tensor mode always propagate with the speed of light? (c) To what extent are non-GR modes emitted in very-high-acceleration events, such a BH mergers? (d) If they are not emitted at the source can they be produced during propagation? (e) Are non-GR modes “reflected” from high-acceleration regions, such as the inner solar system?

### 5.5.3 MOND $f(\mathbb{Q})$ theories

**Contributor:** Mordehai Milgrom

These theories start from the symmetric, teleparallel formulation of GR (see, e.g., [1197, 1198]). It employs as gravitational DoFs the metric $g_{\mu\nu}$ and an affine connection $\bar{\Gamma}^{\alpha}_{\mu\nu}$. The independent connection is constrained to be symmetric ($\bar{\Gamma}^{\alpha}_{\mu\nu} = \bar{\Gamma}^{\alpha}_{\nu\mu}$ ), and to have an identically vanishing curvature (which is what makes the theory “teleparallel”). Both conditions are enforced by adding Lagrange-multiplier terms to the action. Since $\bar{\Gamma}^{\alpha}_{\mu\nu}$ may be viewed as the Levi-Civita of some auxiliary, flat metric, this may be viewed as a bimetric theory.

Define $L^{\alpha}_{\mu\nu} \equiv \Gamma^{\alpha}_{\mu\nu} - \bar{\Gamma}^{\alpha}_{\mu\nu}$, where $\Gamma^{\alpha}_{\mu\nu}$ is the Levi-Civita connection of $g_{\mu\nu}$; this difference is a tensor, being the difference of two affine connections. Defining then the scalar

$$\mathbb{Q} = g^{\mu\nu}\mathcal{Q}_{\mu\nu}, \quad \text{where} \quad \mathcal{Q}_{\mu\nu} \equiv \frac{1}{2}(L^{\gamma}_{\mu\nu}L^{\lambda}_{\lambda\gamma} - L^{\gamma}_{\mu\lambda}L^{\lambda}_{\nu\gamma}), \tag{221}$$

it can be seen that $\mathbb{Q}$ differs from the Ricci scalar of $g_{\mu\nu}$ by the covariant divergence of some vector. So, taking $\mathbb{Q}$ as the Lagrangian density gives an action that is equivalent to the Einstein-Hilbert one, and hence recovers GR. References [1199, 1200] then generalize this theory as some high-energy modification of GR (not with MOND in mind), introducing some relevant length scale $\ell$, and constructing Lagrangians that are more general functions of the type $f(\ell^2\mathbb{Q})$; these theories are called $f(\mathbb{Q})$ for simplicity.

As pointed out in Ref. [1079], by taking an appropriate form of $f$, one can obtain a relativistic MOND theory. The same MOND theory has also been arrived at from a different direction: wishing to formulate a single-metric, local, relativistic MOND theory, Ref. [1079] opted to forgo the general-covariance tenet of the Lovelock theorem, and took the theory’s Lagrangian density to be

$$\mathcal{F}(\ell_{\text{M}}^2\mathcal{R}), \quad \text{where} \quad \mathcal{R} = g^{\mu\nu}\mathcal{R}_{\mu\nu} \quad \text{with} \quad \mathcal{R}_{\mu\nu} \equiv \frac{1}{2}(\Gamma^{\gamma}_{\mu\nu}\Gamma^{\lambda}_{\lambda\gamma} - \Gamma^{\gamma}_{\mu\lambda}\Gamma^{\lambda}_{\nu\gamma}). \tag{222}$$

Since $\mathcal{R}$ is not a scalar (because $\mathcal{R}_{\mu\nu}$ is not a tensor), the theory is noncovariant, and should be understood to hold in a specific preferred frame. It was then noted that this theory can be viewed as the restriction of an appropriate MOND adaptation of an $f(\mathbb{Q})$ theory to the coordinate frame in which $\bar{\Gamma}^{\alpha}_{\mu\nu} = 0$ (which can always be found), with $\ell = \ell_{\text{M}}$ and $f \equiv \mathcal{F}$. Equivalently, the MOND adaptation of $f(\mathbb{Q})$ may be viewed as the covariantized version of the theory underlain by the Lagrangian density Eq. (222), *à la* Stückelberg, where the Stückelberg field is the flat connection, $\bar{\Gamma}^{\alpha}_{\mu\nu}$, that is an added gravitational DoF in $f(\mathbb{Q})$ theories.

As already pointed out above, MOND versions of $f(\mathbb{Q})$ are also equivalent to constrained versions of BIMOND, where the auxiliary metric is forced to be flat. Reference [1080] has further investigated the MOND version of $f(\mathbb{Q})$.

### 5.5.4 Dipolar dark matter bigravity

**Contributor:** Luc Blanchet

This model is a bimetric theory, with two species of DM particles, mimicking the effect of gravitational polarization (and the involved anti-gravity) by coupling the two types of sub-particles to two different metrics $g_{\mu\nu}$ and $\underline{g}_{\mu\nu}$. The model falls into the category of DDM models motivated by the dielectric analogy of MOND (see Sect. 5.2.2), and it is a hybrid in the sense that it can be viewed both as MG and as MDM.

We first describe the NR (Newtonian) limit of the model. Adopting a fluid formulation for the matter fields, they are described by usual Newtonian mass density and velocity: $(\rho^*_{\rm b}, \boldsymbol{v}_{\rm b})$ for the baryons, $(\rho^*, \boldsymbol{v})$ and $(\underline{\rho}^*, \underline{\boldsymbol{v}})$ for the two types of DM particles.[39] Like the baryons, the particles $(\rho^*, \boldsymbol{v})$ are coupled to the ordinary Newtonian potential $\phi$, but the particles $(\underline{\rho}^*, \underline{\boldsymbol{v}})$ are coupled to a different potential $\underline{\phi}$. The Newtonian model reads [1064]

$$
\begin{aligned}
L_{\rm N} = \int {\rm d}^3\mathbf{x} \Bigg\{ & -\frac{1}{16\pi G}\Bigg[ |\boldsymbol{\nabla}\phi|^2 + |\boldsymbol{\nabla}\underline{\phi}|^2 + \frac{1}{2\varepsilon}|\boldsymbol{\nabla}(\phi + \underline{\phi})|^2 - 2a_0^2 F\bigg(\frac{|\boldsymbol{\nabla}\psi|^2}{a_0^2}\bigg)\Bigg] \\
& + \rho^*_{\rm b}\bigg(-\phi + \frac{\boldsymbol{v}_{\rm b}^2}{2}\bigg) + \rho^*\bigg(-\phi - \psi + \frac{\boldsymbol{v}^2}{2}\bigg) + \underline{\rho}^*\bigg(-\underline{\phi} + \psi + \frac{\underline{\boldsymbol{v}}^2}{2}\bigg)\Bigg\} \,.
\end{aligned}
\tag{223}
$$

The two potentials $\phi$ and $\underline{\phi}$ admit standard kinetic terms, but they interact together in a non trivial way as specified by the term $\propto |\boldsymbol{\nabla}(\phi + \underline{\phi})|^2$ in Eq. (223). In addition, like in the dielectric analog model in Sect. 5.2.2, an internal non-gravitational force is needed, described here by a scalar potential $\psi$ that has a non-canonical kinetic term given by the last term in the top row of Eq. (223), where $a_0$ is the MOND acceleration constant scale. In the bottom row of Eq. (223), the DM particles are coupled in the standard way to their respective potentials $\phi$ and $\underline{\phi}$, and they couple also with the potential $\psi$.

The model depends on a dimensionless coupling constant $\varepsilon$. The interesting case of the model is when $\varepsilon \ll 1$, since in this limit the interaction term $\propto |\boldsymbol{\nabla}(\phi + \underline{\phi})|^2$ will force the two potentials $\phi$ and $\underline{\phi}$ to be (approximately) opposite to each other, hence the potential $\underline{\phi}$ will play the role of anti-gravity and we can build gravitational dipoles and describe a mechanism of gravitational polarization, exactly as in the DDM model of Sect. 5.2.2. Thus the MOND equation is recovered when $\varepsilon \ll 1$, provided that we impose that $F(x) = x - \frac{2}{3}x^{3/2} + \mathcal{O}\left(x^2\right)$ when $x \to 0$ and $F(x)$ tends to a constant when $x \to \infty$, i.e., exactly the same conditions as for the function $F$ in the model of Sect. 5.2.2.

The great advantage of the new model with respect to the model in Sect. 5.2.2 is that there are no negative masses and therefore the model can be promoted to a relativistic theory. The two potentials $\phi$ and $\underline{\phi}$ will represent the Newtonian limits of two different metrics $g_{\mu\nu}$ and $\underline{g}_{\mu\nu}$ and the model becomes a bimetric theory. One can write the following action for this theory [1065]

$$
\begin{aligned}
S = \int {\rm d}^4x \Bigg\{ & |g|^{1/2}\left(\frac{c^3}{32\pi G}R - \rho_{\rm b}c - \rho c\right) + |\underline{g}|^{1/2}\left(\frac{c^3}{32\pi G}\underline{R} - \underline{\rho}c\right) \\
& + |f|^{1/2}\left[\frac{c^3}{16\pi G}\left(\frac{\mathcal{R}}{\varepsilon} + \frac{2a_0^2}{c^4}\,F\bigg(-\frac{c^4 H^{\mu\nu}H_{\mu\nu}}{2a_0^2}\bigg)\right) + \left(j^\mu - \underline{j}^\mu\right)K_\mu\right]\Bigg\} \,,
\end{aligned}
\tag{224}
$$

[39] These variables are linked by the ordinary continuity equation, e.g. $\partial_t \rho^* + \boldsymbol{\nabla} \cdot (\rho^* \boldsymbol{v}) = 0$. The star refers to the coordinate density related to the scalar density by $\rho^* = \sqrt{-g}\rho u^0$. In this section (contrary to other sections) the baryons's density is denoted $\rho_{\rm b}$ while $\rho$ and $\underline{\rho}$ describe the DM.

comprising an ordinary sector (containing the baryons) coupled to the ordinary metric $g_{\mu\nu}$, first term in Eq. (224), a second sector coupled to $\underline{g}_{\mu\nu}$ in the second term,[40] and an interaction sector with a different, “interaction”, metric $f_{\mu\nu}$ in the third term and defined below. The interaction sector also contains the contribution of the internal field, chosen here to be a $U(1)$ vector field $K_\mu$ with strength $H_{\mu\nu} = \partial_\mu K_\nu - \partial_\nu K_\mu$ and $H^{\mu\nu} = f^{\mu\rho} f^{\nu\sigma} H_{\rho\sigma}$. For convenience we choose $K_\mu$ to be dimensionless. The internal vector field obeys a non-canonical kinetic term involving the same function $F(x)$ as in the Newtonian model (223).

The baryons and DM particles are described in their respective sectors by their conserved scalar densities $\rho_{\mathrm{b}}$, $\rho$ and $\underline{\rho}$, without pressure. The four velocities are $u^\mu_{\mathrm{b}}$, $u^\mu$ and $\underline{u}^\mu$, and are normalized with their respective metrics, i.e., $g_{\mu\nu} u^\mu_{\mathrm{b}} u^\nu_{\mathrm{b}} = g_{\mu\nu} u^\mu u^\nu = \underline{g}_{\mu\nu} \underline{u}^\mu \underline{u}^\nu = -1$.

The field $K_\mu$ in the interaction sector is coupled to the DM currents $j^\mu$ and $\underline{j}^\mu$, defined as follows. First, the ordinary DM currents are given as $J^\mu = \rho c u^\mu$ and $\underline{J}^\mu = \underline{\rho} c \underline{u}^\mu$, and are conserved in the sense that $\nabla_\mu J^\mu = \underline{\nabla}_\mu \underline{J}^\mu = 0$, where $\nabla_\mu$ and $\underline{\nabla}_\mu$ are the covariant derivatives associated with the metrics $g_{\mu\nu}$ and $\underline{g}_{\mu\nu}$. Then, the DM currents $j^\mu$ and $\underline{j}^\mu$ in the action (224) are defined with respect to the metric $f_{\mu\nu}$, solution of Eq. (225) below, and are given by $j^\mu = \beta \, J^\mu$ and $\underline{j}^\mu = \underline{\beta} \, \underline{J}^\mu$, where we denote $\beta \equiv |g/f|^{1/2}$ and $\underline{\beta} \equiv |\underline{g}/f|^{1/2}$. These two currents are thus conserved with respect to the interaction metric $f_{\mu\nu}$, i.e., we have $\mathcal{D}_\mu j^\mu = 0$ and $\mathcal{D}_\mu \underline{j}^\mu = 0$, where $\mathcal{D}_\mu$ is the covariant derivative associated with $f_{\mu\nu}$.

In the gravitational part of the action we have the Ricci scalars $R = R[g]$ and $\underline{R} = R[\underline{g}]$, and the interaction between the two metrics is through the Ricci scalar $\mathcal{R} = R[f]$ associated with the metric $f_{\mu\nu}$, which is uniquely specified given the two metrics $g_{\mu\nu}$ and $\underline{g}_{\mu\nu}$. The non-perturbative relations defining this metric are[41]

$$f_{\mu\nu} = f^{\rho\sigma} g_{\rho\mu} \, \underline{g}_{\nu\sigma} = f^{\rho\sigma} g_{\rho\nu} \, \underline{g}_{\mu\sigma}, \tag{225}$$

where $f^{\rho\sigma}$ is the inverse metric, $f^{\rho\sigma} f_{\sigma\tau} = \delta^\rho_\tau$. Interestingly, the metric $f_{\mu\nu}$ solution of Eq. (225) is identical to the so-called “effective” metric used in the definition of the mass term in resummed ghost-free massive gravity theories [1201].

Finally, in the NR limit the model (224) reduces to the Newtonian model (223) and therefore implies (as we said, in the formal limit $\varepsilon \to 0$) the MOND phenomenology for galaxies, with the previous adjustment of the function $F$ in the action. The cosmology in this theory has also been investigated in Ref. [1065] and shown to be indistinguishable from the standard cosmological model $\Lambda$CDM at the level of first order perturbations.

### 5.5.5 MOND bimetric theories and ghosts

**Contributors:** Luc Blanchet, Mordehai Milgrom

The MOND bimetric theories (“BIMOND” and the “DDM bigravity”) have been suspect from the outset of harboring ghosts. For example, it has been shown that under certain restrictions on the theory there is no consistent ghost-free coupling (in multi-metric theories), with at most two derivatives in the interaction terms of the metrics, and with a consistent generalized gauge invariance mixing up the various metrics [1202, 1203]. However, as explained in Ref. [1083], the conclusion does not apply to BIMOND, since it assumes analytic behavior of the theory around the uncoupled, double-Minkowski limit, while BIMOND may well be nonanalytic near this limit.

[40] The two sectors are not symmetrical due to the baryons which are put in the ordinary sector.

[41] Taking the determinant of Eq. (225) we observe that $\beta\underline{\beta} = 1$.

Reference [1080] considered the original version of BIMOND, from [1083], with a single scalar variable, and a specific form of the volume element, and argued that such a theory must harbor ghosts, except for its contraction to $f(\mathbb{Q})$ versions of MOND. They argued for this based on the general no-go theorem of Ref. [1204]. It remains to be checked, however, if BIMOND, with its idiosyncrasies, indeed satisfies the assumptions that underlie such general no-go theorems.

A crucial assumption at the basis of the no-go theorem of Refs. [1202, 1203] is the existence of a deformed gauge invariance of the theory, going beyond the superposition of the gauge invariances of the linearized Einstein (or Fierz-Pauli) actions. The MOND bimetric theories described in this section do not possess such a gauge invariance and are expected to escape the no-go theorem. In addition, the field content of the DDM bigravity is more complicated with an internal $U(1)$ field which implies an additional coupling between the two metrics and it remains to be seen what are the consequences for the viability of the theory regarding ghosts. It also needs to be assessed how deleterious such ghosts may be, since MOND theories can be taken as effective approximations of more complete theories that may be free of such ghosts, which are artifacts of the approximation (see an explanation of this point in Sect. 5.1.1).

The long quest of a consistent massive gravity theory, going beyond the linear Fierz-Pauli theory, has led to the de Rham-Gabadadze-Tolley theory [1205], which avoids the appearance of the Boulware-Deser ghost [1206] to any order in perturbations (see [1207] for a review). The de Rham-Gabadadze-Tolley theory has been extended and reformulated as a bimetric theory with two dynamical metrics [1208, 1209], in which the interaction between the two metrics is uniquely specified up to arbitrary constants related to the mass of the graviton. In particular, this interaction is purely algebraic, in contrast with the MOND bimetric theories in which the interaction is differential, through the difference between the Christoffel symbols (213) in BIMOND or through the Ricci scalar $\mathcal{R} = R[f]$ for the DDM bigravity [see Eq. (224)]. Thus the latter MOND theories are outside the general framework of ghost-free massive gravity theories. An attempt was made in Refs. [1210–1212] to build a bimetric theory for MOND using the formalism of the ghost-free massive bimetric theory (trying to obtain a consistent, ghost-free *à la* DDM model) but was finally shown to fail [1213].

### 5.5.6 Galileon $k$-mouflage

**Contributor:** Luc Blanchet

This proposal [1068] is a simple field theory reproducing the MOND phenomenology at galaxy scale, while predicting negligible deviations from GR at small scales (e.g., the solar system scale). The large-distance behavior is obtained as in Bekenstein-Sanders TeVeS theory [1070–1072] (see Sect. 5.4.1), but with several simplifications. In particular, no fine-tuned function is needed to interpolate between the MOND and Newtonian regimes, and no dynamics need to be defined for the vector field because preferred-frame effects are negligible at small distances.

The suppression (or “camouflage”) of the deviations from GR at small scales is worked out thanks to an extension of the Vainshtein mechanism occurring in massive gravity theory [1214, 1215] and induced by a covariant cubic Galileon-type Lagrangian. In the model, the magnitude itself of the anomalous force tends towards zero at small distances, and not only its ratio to the gravitational force as in the standard Vainshtein mechanism.

One considers a scalar-tensor theory of gravity defined by the action

$$S = \frac{c^3}{4\pi G} \int \mathrm{d}^4 x \sqrt{-g} \left( \frac{R}{4} + \mathcal{L}_{\text{standard}} + \mathcal{L}_{\text{MOND}} + \mathcal{L}_{\text{Galileon}} \right) + S_{\text{matter}} \left[ \psi_{\text{matter}}; \tilde{g}_{\mu\nu} \right]. \tag{226}$$

The physical metric $\tilde{g}_{\mu\nu}$ will be defined in Eq. (228) below. The scalar field $\varphi$ is chosen dimensionless, and its kinetic term is the sum of the following three contributions, where $s \equiv g^{\mu\nu}\varphi_{,\mu}\varphi_{,\nu}$,

$$\mathcal{L}_{\text{standard}} = -\frac{\epsilon}{2}\, s = -\frac{\epsilon}{2}(\partial_\lambda\varphi)^2, \tag{227a}$$

$$\mathcal{L}_{\text{MOND}} = -\frac{c^2}{3a_0} s\sqrt{|s|}, \tag{227b}$$

$$\mathcal{L}_{\text{Galileon}} = -\frac{k}{3}\varepsilon^{\alpha\beta\gamma\delta}\varepsilon^{\mu\nu\rho\sigma}\varphi_{,\alpha}\varphi_{,\mu}\varphi_{;\beta\nu}R_{\gamma\delta\rho\sigma}. \tag{227c}$$

In the Galileon term $\varepsilon^{\alpha\beta\gamma\delta}$ is the Levi-Civita tensor, related to the fully antisymmetrical symbol $[\alpha\beta\gamma\delta]$ (whose values are 0 or $\pm 1$, with $[0123] = +1$) by $\varepsilon^{\alpha\beta\gamma\delta} \equiv (-g)^{-1/2}\,[\alpha\beta\gamma\delta]$.

The constant $k$ entering $\mathcal{L}_{\text{Galileon}}$ has dimension of a $[\text{length}]^4$, and it is shown in Ref. [1068] that a numerical value $k \approx (100\,\text{kpc})^4$ allows the model to pass solar-system tests while predicting MOND effects even for the lightest known dwarf galaxies.

The piece $\mathcal{L}_{\text{standard}}$ involves a small positive factor $\epsilon < 0.1$ (say), so that it does not contribute to the Newtonian nor MOND dynamics, but ensures the consistency of the model when $s$ passes through a vanishing value. A small mass term $-\frac{1}{2}m^2\varphi^2$, with $1/m$ greater than the largest cluster sizes, might also be added to the above kinetic term. Note that this action does not involve any MOND IF as in ordinary MG theories; only the deep-MOND regime $\propto s|s|^{1/2}$ is inserted by hand.

As in TeVeS, the matter action $S_{\text{matter}}$ assumes that all matter fields $\psi$ are minimally coupled to a physical metric

$$\tilde{g}_{\mu\nu} \equiv \mathrm{e}^{-2\varphi}g_{\mu\nu} - 2\,\sinh(2\varphi)\,U_\mu U_\nu, \tag{228}$$

where $U_\mu$ is a timelike unit vector field with respect to the Einstein metric, $g^{\mu\nu}U_\mu U_\nu = -1$. Light deflection by galaxies and clusters would indeed be inconsistent with observations if matter was merely coupled to the scalar field via a conformal metric $\tilde{g}_{\mu\nu} = \mathrm{e}^{-2\varphi}g_{\mu\nu}$ (*cf.* Sect. 5.3.1).

As argued in Ref. [1068], it is not necessary to specify the kinetic term of this unit vector field because the Vainshtein screening mechanism makes preferred-frame effects to be negligible at small distances (where they are experimentally well constrained). Nevertheless, if one wishes a fully dynamical diffeomorphism-invariant action, it suffices to choose one of the stable and consistent Einstein-æther models analyzed in [1073, 1074] (see Sect. 5.4.2), thus

$$\mathcal{L}_{\text{vector}} = \left(c_1 g^{\mu\nu}g^{\rho\sigma} + c_2 g^{\mu\rho}g^{\nu\sigma} + c_3 g^{\mu\sigma}g^{\nu\rho} + c_4 U^\mu U^\nu g^{\rho\sigma}\right)\nabla_\mu U_\rho \nabla_\nu U_\sigma + \lambda(U^\mu U_\mu + 1), \tag{229}$$

where $c_1$, $c_2$, $c_3$ and $c_4$ are dimensionless constants, and $\lambda$ is a Lagrange multiplier enforcing the normalization condition $U^\mu U_\mu = -1$. When the coefficients $c_i$ are large, the vector field almost decouples from matter, and it basically becomes a frozen vector defining a preferred frame at each spacetime point of the Universe.

Looking for the perturbative solution for a static and spherically symmetric scalar field $\varphi$ generated by a body of Schwarzschild radius $r_s \equiv 2GM/c^2$ one obtains

$$4k\frac{r_s}{r^2}\varphi'^2 + \frac{r^2c^2}{a_0}\varphi'^2 + \epsilon\, r^2\varphi' \simeq \frac{r_s}{2}, \tag{230}$$

where $\varphi' \equiv \mathrm{d}\varphi/\mathrm{d}r$, and $r \gg r_s$ is assumed to simplify the expression. The large number of field derivatives involved in $\mathcal{L}_{\text{Galileon}}$ in Eq. (227c), is responsible for the negative power of $r$ in the first term of Eq. (230), which makes this first term to dominate at small distances (this is the central idea of the Vainshtein mechanism [1214, 1215]). Imposing that $\varphi' \to 0$ for $r \to \infty$ (otherwise $\varphi$ would diverge at infinity), we can write the unique solution of Eq. (230) as

$$\varphi' = \left( \sqrt{\frac{8k}{r^2} + \frac{r^2 c^4}{GMa_0} + \left(\frac{\epsilon\, r^2}{r_s}\right)^2} + \frac{\epsilon\, r^2}{r_s} \right)^{-1}. \tag{231}$$

It gives thus an asymptotic Brans-Dicke type behavior $\varphi' \approx GM/\epsilon\, r^2 c^2$ at very large distances $r$, the MOND regime $\varphi' \approx \sqrt{GMa_0}/(rc^2)$ at intermediate scales, but a small derivative $\varphi' \approx r/\sqrt{8k}$ at small distances. Note that this small-distance behavior of $\varphi'$ does not depend on the mass $M$, which means that any body generates strictly the same scalar force $\varphi' c^2$ in its vicinity, but it scales with the constant $k$ chosen before to pass solar-system tests. This very efficient screening of local scalar effects is caused by the Galileon term $\mathcal{L}_{\text{Galileon}}$ given in Eq. (227c).

## 5.6 Modified dark matter theories

### 5.6.1 Dipolar dark matter in standard General Relativity

**Contributor:** Luc Blanchet

This model [1060, 1061] is a paragon of MDM theories, in which some (new) form of DM is introduced, whose unusual intrinsic properties modify the gravitational potential with respect to ordinary particle DM, in a way that the MOND formula is recovered. In this case, the MDM is described by a relativistic fluid in standard GR endowed with an intrinsic vector field called a gravitational dipole moment, and motivated by the dielectric analogy of MOND (see Sec. 5.2.2).

The dynamical variables are the conserved mass current $J^\mu = \sigma u^\mu$, where $u^\mu = \mathrm{d}x^\mu/\mathrm{d}\tau$ is the time-like four-velocity of the fluid (with $\mathrm{d}\tau$ being the proper time), and $\sigma = (-J_\mu J^\mu)^{1/2}$ is the rest mass density, and the dipole moment $\xi^\mu$. The current is conserved in the covariant sense $\nabla_\mu J^\mu = 0$, where $\nabla_\mu$ is the covariant derivative associated with the metric $g_{\mu\nu}$. The associated polarization vector is $\Pi^\mu = \sigma\xi^\mu$, and both $\xi^\mu$ and the polarization $\Pi^\mu$ should be regarded as effective variables coming from some unspecified more fundamental microscopic physics.

The action of the model is $S = S_{\mathrm{EH}} + S_{\mathrm{b}} + S_{\mathrm{DDM}}$, where $S_{\mathrm{EH}}$ is the Einstein-Hilbert term of standard GR, $S_{\mathrm{b}}$ is the contribution from baryons, and $S_{\mathrm{DDM}}$ is the DM, which in this case is called DDM, and reads

$$S_{\mathrm{DDM}} = \int \mathrm{d}^4x \sqrt{-g} \left[ -\sigma + J_\mu \dot{\xi}^\mu - \mathcal{W}(\Pi_\perp) \right]. \tag{232}$$

The DDM action consists of three terms: a mass term $\sigma$ as for an ordinary fluid without internal energy, an interaction term built from the coupling between the current $J^\mu$ and the dipole $\xi^\mu$, and a potential term $\mathcal{W}$ characterizing an internal force acting on the dipolar particles, and depending on the polarization field. We denote by $\dot{\xi}^\mu \equiv \mathrm{d}\xi^\mu/\mathrm{d}\tau = u^\nu \nabla_\nu \xi^\mu$ the proper time derivative of the dipole moment. The potential $\mathcal{W}$ is assumed to depend only on the norm $\Pi_\perp$ of the projection of the polarization field perpendicular to the four-velocity, i.e., $\Pi_\perp = \sigma\xi_\perp$ where $\xi_\perp = (\perp_{\mu\nu} \xi^\mu \xi^\nu)^{1/2}$, with the usual orthogonal projector $\perp_{\mu\nu} = g_{\mu\nu} + u_\mu u_\nu$ (note that $\xi_\perp^\mu = \perp_\nu^\mu \xi^\nu$ is space-like).

To achieve agreement with MOND in galaxies, the potential $\mathcal{W}$ has to be fine tuned. It is determined “phenomenologically” up to third order in the expansion when the polarization field $\Pi_\perp \to 0$ (in fact $\Pi_\perp \ll a_0$), and takes the anharmonic form

$$\mathcal{W}(\Pi_\perp) = \frac{\Lambda}{8\pi} + 2\pi\, \Pi_\perp^2 + \frac{16\pi^2}{3a_0}\, \Pi_\perp^3 + \mathcal{O}(\Pi_\perp^4). \tag{233}$$

The minimum is directly related to the cosmological constant $\Lambda$, and the deviations from the minimum are fixed by the agreement with MOND; in particular, the MOND acceleration $a_0$ enters the third-order deviation. Assuming that $a_0$ is the only new fundamental constant that enters the theory, the ratio $\Pi_\perp/a_0$ is of order one when entering the MOND regime, and $\mathcal{W}$ naturally scales with $a_0^2$. Therefore in this model the cosmological constant $\Lambda$ should be numerically of the order of $a_0^2$ which is in good agreement with astrophysical observations [1101], see Eq. (78).

Varying the action with respect to the dipole moment $\xi^\mu$ we obtain

$$\dot{u}^\mu = -\mathcal{F}^\mu \equiv -\hat{\xi}_\perp^\mu\, \mathcal{W}', \tag{234}$$

where $\dot{u}^\mu = u^\nu \nabla_\nu u^\mu \equiv \mathrm{D}u^\mu/\mathrm{d}\tau$ is the four-acceleration, $\hat{\xi}_\perp^\mu \equiv \xi_\perp^\mu/\xi_\perp$ is the unit direction along $\xi_\perp^\mu$, and $\mathcal{W}' \equiv \mathrm{d}\mathcal{W}/\mathrm{d}\Pi_\perp$. The motion is non-geodesic because of the internal force density $\mathcal{F}^\mu$ caused by the dipole moment $\xi^\mu$. The variation with respect to $J^\mu$ yields the evolution equation for the dipole moment as[42]

$$\dot{\Omega}^\mu = \frac{1}{\sigma}\nabla^\mu\left(\mathcal{W} - \Pi_\perp \mathcal{W}'\right) - \xi_\perp^\nu R^\mu{}_{\rho\nu\lambda}u^\rho u^\lambda, \tag{235}$$

where we define for convenience the “linear momentum” $\Omega^\mu \equiv \dot{\xi}_\perp^\mu + u^\mu\left(1 + 2\xi_\perp \mathcal{W}'\right)$. The first term is a pressure term, while the second is the analogue of the coupling to Riemann curvature for spinning particles in GR [1216]. Finally, varying with respect to the metric, we get the stress-energy tensor, with $A^{(\mu}B^{\nu)} = \frac{1}{2}(A^\mu B^\nu + A^\nu B^\mu)$,

$$T^{\mu\nu} = \Omega^{(\mu}J^{\nu)} - \nabla_\rho\left(\left[\Pi_\perp^\rho u^{(\mu} - u^\rho \Pi_\perp^{(\mu}\right]u^{\nu)}\right) - g^{\mu\nu}\left(\mathcal{W} - \Pi_\perp \mathcal{W}'\right), \tag{236}$$

composed of a monopolar term associated with $\Omega^\mu$, of a dipolar term equal to minus the divergence of a polarization tensor, and of a term proportional to the metric which reduces in first approximation to the cosmological constant introduced in Eq. (233). We observe that the full dynamics depends *in fine* only on the perpendicular projection $\xi_\perp^\mu = \perp_\nu^\mu \xi^\nu$ of the dipole moment.

The DDM model (232) has the same predictions as the standard cosmological model $\Lambda$CDM at first order in cosmological perturbations around a homogeneous and isotropic FLRW universe. Since the dipole moment $\xi_\perp^\mu$ is space-like, it will break the spatial isotropy of the FLRW background, and must necessarily belong to the first-order perturbation, which we indicate as $\xi_\perp^\mu = \mathcal{O}(1)$. For instance, from Eq. (233) we see that the internal force is also of first order, $\mathcal{F}^\mu = 4\pi\,\Pi_\perp^\mu + \mathcal{O}(2)$. By a simple calculation we find that at that order the stress-energy tensor (236) can be decomposed into a DE and a DM component, $T^{\mu\nu} = T_{\mathrm{DE}}^{\mu\nu} + T_{\mathrm{DM}}^{\mu\nu}$, where the DE is simply given by the cosmological constant, *i.e.* $T_{\mathrm{DE}}^{\mu\nu} = -\frac{\Lambda}{8\pi}\,g^{\mu\nu} + \mathcal{O}(2)$, while the DM part takes the form of a perfect fluid without pressure,

$$T_{\mathrm{DM}}^{\mu\nu} = \rho_{\mathrm{DM}}\,\tilde{u}^\mu\tilde{u}^\nu + \mathcal{O}(2). \tag{237}$$

Here $\rho_{\mathrm{DM}}$ and $\tilde{u}^\mu$ denote some effective energy density and four-velocity field that are valid at the linear cosmological perturbation level and are defined by

$$\rho_{\mathrm{DM}} \equiv \sigma - \nabla_\mu \Pi_\perp^\mu, \qquad \tilde{u}^\mu \equiv u^\mu + \dot{\xi}_\perp^\mu - \xi_\perp^\nu \nabla_\nu u^\mu. \tag{238}$$

These quantities satisfy $\tilde{u}_\mu\tilde{u}^\mu = -1 + \mathcal{O}(2)$ and the approximate conservation law

$$\nabla_\mu(\rho_{\mathrm{DM}}\,\tilde{u}^\mu) = \mathcal{O}(2). \tag{239}$$

Equations (237)–(238) show that, at linear perturbation level, the DM cannot be distinguished from a pressureless fluid [in particular the fluid motion is geodesic, $\tilde{u}^\nu\nabla_\nu\tilde{u}^\mu = \mathcal{O}(2)$], therefore this model is equivalent to the $\Lambda$CDM cosmological model at linear order. In particular, by adjusting the background value of $\rho$ to the measured value of DM today, $\Omega_{\mathrm{DM}} \simeq 0.23$, and choosing $\Lambda$ in such a way that the DE contribution is $\Omega_{\mathrm{DE}} \simeq 0.73$, the model is in agreement with the observed fluctuations of the CMB. The linearized perturbation equations are identical with those of $\Lambda$CDM with no additional DoF, since the dipole moment has been absorbed at linear order into the effective

[42] The constraint that the matter current is conserved, $\nabla_\mu J^\mu = 0$, is to be satisfied and we apply a convective variational procedure which gives

$$J^\nu\left[\nabla_\nu\left(\frac{\delta S_{\mathrm{DDM}}}{\delta J^\mu}\right) - \nabla_\mu\left(\frac{\delta S_{\mathrm{DDM}}}{\delta J^\nu}\right)\right] = 0.$$

mass density $\rho$ and vector field $\tilde{u}^\mu$. Therefore, the model reproduces both the location and the height of the peaks of the CMB. However, at non-linear order in cosmological perturbation, the model differs from the standard ΛCDM scenario, in particular the fluid's dynamics is no longer geodesic. In Ref. [1217] it is shown that at second order in perturbations the DDM model (232) predicts a new type of non-Gaussianity in the bispectrum of the curvature perturbation with respect to standard ΛCDM, which could in principle be distinguished from primordial non-Gaussianities.

This particular standard-GR DDM model has been implemented numerically with the Ramses code, in a first-ever galaxy simulation of this kind [1218], checking that the analytical predictions of the model are indeed recovered numerically. More involved simulations should be required to test the model with cosmology and structure formation.

### 5.6.2 Dipolar dark matter based on a non-Abelian graviphoton

**Contributor:** Luc Blanchet, Emeric Seraille

The “graviphoton” DDM model [1062] aims at providing a physical mechanism to describe the gravitational polarized dipolar DM medium discussed in Sect. 5.2.2, which implements the dielectric analogy of MOND. At the same time, the model is supposed to be “fundamental” in the sense that it is based on an action which does not depend on an arbitrary free function related *in fine* to the MOND IF (as is the case of most MG theories to date).

In the DDM model of Sect. 5.2.2 a non-gravitational internal interaction acting on the microscopic DM constituents, and which is attractive between unlike gravitational masses, is required.

Here, to model this internal interaction specific to the dipole moments, a Yang-Mills (YM) gauge field, $K_\mu$, associated with the gauge group $SU(2)$ is introduced and the corresponding covariant derivative is defined such that

$$\mathcal{D}_\mu = \nabla_\mu + \frac{1}{\ell} K_\mu, \qquad \text{with} \qquad K_\mu = \sum_a \underset{a}{K}{}_\mu \, \underset{a}{t}, \tag{240}$$

where $\ell$ is a constant, and the YM field $K_\mu$ is an element of the $SU(2)$ Lie algebra. The generators of the algebra are defined such that $[t_a, t_b] = -\sum_c \epsilon_{abc} t_c$ (with $a, b, c = 1, 2, 3$) and normalized such that $\text{Tr}(t_a t_b) = -\frac{1}{2}\delta_{ab}$, where $\epsilon_{abc}$ is the totally antisymmetric Levi-Civita symbol with $\epsilon_{123} = 1$. The associated field strength tensor is then defined as

$$H_{\mu\nu} \equiv \mathcal{D}_\mu K_\nu - \mathcal{D}_\nu K_\mu = \partial_\mu K_\nu - \partial_\nu K_\mu + \frac{1}{\ell}\Big[K_\mu, K_\nu\Big] = \ell\,\Big[\mathcal{D}_\mu, \mathcal{D}_\nu\Big]. \tag{241}$$

To describe the internal interaction and the coupling between this extra field and the DM, an effective-field-theory approach is adopted, in which all the terms preserving the $SU(2)$ symmetry are written up to cubic order in the field strength tensor.

In the Abelian case (e.g., standard electromagnetism) the action is quadratic in the field strength and there is no cubic term; the next-order term in the effective-field-theory expansion is quartic and given by the Euler-Heisenberg Lagrangian [1219]. In the non-Abelian YM case, on the contrary, there is the possibility of a cubic term in the action. We shall show that this particular term permits to recover the DML from a supposed-to-be fundamental non-Abelian $SU(2)$ field. Furthermore, we shall assume that the YM field is (a non-Abelian version of) a “graviphoton” in the sense that its coupling constant is given by the gravitational constant $G$.[43]

[43] See Ref. [1220]. The name “graviphoton” is due to P. Fayet.

Thus, the effective-field theory describing the internal interaction reads

$$L_{\rm YM} = \mathrm{Tr}\left\{ c^2 \hat{\Pi}^{\mu\nu} H_{\mu\nu} + \frac{c^4}{8\pi G}\left[ -\frac{\Lambda}{2} + H_{\mu\nu}H^{\mu\nu} + \alpha\, H_{\mu\tau} H^{\tau}{}_{\nu} \overset{\star}{H}{}^{\mu\nu} + \mathcal{O}(\alpha^2) \right] \right\}, \tag{242}$$

where the antisymmetric tensor $\hat{\Pi}_a^{\mu\nu} = \eta_a \Pi_a^{\mu\nu}$ with $\Pi_a^{\mu\nu} = \frac{1}{c}(J_a{}^{\mu}\, \xi_a{}^{\nu} - J_a{}^{\nu}\, \xi_a{}^{\mu})$ can be interpreted as a polarization tensor, with $J_a^{\mu} = c\, \rho_a\, u_a{}^{\mu}$ the conserved current associated with the dipole moment, and the parameter $\eta_a$ is the ratio between the YM charge and the gravitational mass for each pair of particle, labeled with a YM index $a$. The cubic term in Eq. (242) involves the Hodge dual of the field strength tensor, defined as $H^{\star\mu\nu} = \varepsilon^{\mu\nu\rho\sigma} H_{\rho\sigma}$. In Eq. (242) we have neglected the other possible cubic term $\mathrm{Tr}(H_{\mu\tau} H^{\tau}{}_{\nu} H^{\mu\nu})$ as it would not contribute to the non-relativistic limit. An effective-field-theory length scale $\alpha$ is also introduced, associated with the effective-field-theory expansion in the field strength tensor. Moreover, the parameter $\Lambda$ plays the role of the cosmological constant and naturally scales as $\Lambda \sim 1/\alpha^2$.

The DM particles are modeled by generalizing the toy model (95), considering three doublets of particles coupled to the internal YM field and the gravitational potential $U$ (denoted $\phi = -U$ in other sections). In the non-relativistic limit ($c \to +\infty$), the model then reads[44]

$$\begin{aligned}
L = & -\frac{1}{8\pi G}\, \partial_i U \partial_i U + \rho_{\rm b}^* \left( U + \frac{v_{\rm b}^2}{2} \right) + \sum_a \underset{a}{\rho}{}_* \left( \underset{a}{v}{}^2 + \frac{1}{4}\, \underset{a}{\dot{\xi}}{}_{\perp}^{i} \underset{a}{\dot{\xi}}{}_{\perp}^{i} \right) \\
& + \sum_a \left\{ \underset{a}{\Pi}{}_i \left( \partial_i U + \underset{a}{\eta}\, \underset{a}{E}{}_i \right) + \frac{1}{8\pi G} \left[ \underset{a}{E}{}_i\, \underset{a}{E}{}_i + \frac{\alpha}{2c^2} \sum_{b,c} \epsilon_{abc}\, \epsilon_{ijk}\, \underset{a}{E}{}_i\, \underset{b}{E}{}_j\, \underset{c}{E}{}_k \right] \right\} + \mathcal{O}\left( \xi_{\perp}^3 \right).
\end{aligned} \tag{243}$$

We recognize the Newtonian kinetic term and the standard interaction with baryons. In the non-relativistic limit, the polarization tensor reduces to the ordinary polarization vector $\Pi_a^i = \rho_a^* \xi_{a\perp}^i$, and its coupling to $\partial_i U$ follows from Eq. (95), with the dipole moment projected perpendicularly (denoted $\perp$) to the four-velocity of the particles. The parameter $\eta_a$ is the ratio of the coupling between the YM charge and the gravitational mass for each pair labeled with a YM index $a$.

Finally, in the non-relativistic approximation the YM field is described by the “electric field” $E_a^i$ such that the field strength tensor reduces to $H_a^{0i} = \frac{1}{c^2} E_a^i + \mathcal{O}\,(c^{-4})$, with the “magnetic” components $H_a^{ij}$ being negligible. Note that the last term in Eq. (243), cubic in the electric field, will be responsible, ultimately, for the MOND effect. Note also that the Lagrangian (243) cannot be “covariantized” in standard GR due to the two terms $\Pi_a^i \partial_i U$ and $\rho_a^*\, v_a^2$ in the dark sector. Hence, the model implies a violation of the weak equivalence principle in the weak acceleration regime, which is a consequence of the negative gravitational masses introduced in the DDM sector.

The model naturally recovers the DML under the assumption that the three YM mass ratios of the DDM particles satisfy $\sum_a \frac{1}{\eta_a^2} \simeq 1$ and that one type of particles (labeled by convention by the YM index 1) plays a privileged role, establishing a hierarchy such that:

$$(\underset{2}{\omega} - \underset{3}{\omega})^2 \;\ll\; \omega_{\rm obs}^2 \;\ll\; \underset{1}{\omega}{}^2 \;\ll\; (\underset{2}{\omega} + \underset{3}{\omega})^2, \tag{244}$$

where $\omega_a^2 = 8\pi G \eta_a^2 \rho_a^*$ is the “plasma” frequency of the DDM and $\omega_{\rm obs} = 2\pi/T_{\rm obs}$ is associated with the observation timescale of the DM effects at galactic scales.[45]

[44] Here, like in the DDM bigravity model in Sect. 5.5.4, the baryon’s scalar density is denoted $\rho_{\rm b}$ (with a star indicating the associated coordinate density) while $\rho_a$ refers to the DM particles. We follow Einstein’s convention on summed indices for spatial indices $ij$... but indicate explicitly the summations in the case of YM indices $ab$....

[45] As a first approximation, we can show that the dipolar particle densities remain at their cosmological value. Thus, such a hierarchy can be maintained at all times, provided suitable initial densities.

For a given galaxy, assuming spherical symmetry, the problem can be reduced to a locally one-dimensional case, with the gravitational field $g = U'(x)$ pointing toward the center of the galaxy. In this case, the equations of motion derived from (243) yield

$$\left(-\frac{3\alpha}{8c^2}\frac{k}{\eta_1\eta_2\eta_3}\, g^2\right)' = -4\pi G\rho_{\rm b}^*, \tag{245}$$

where $k$ is a dimensionless parameter associated with the initial conditions at the beginning of the formation of the galaxy. Equation (245) appears as the DML of the MOND equation, with an effective acceleration constant that depends on the properties of the particles.

$$a_0 = -\frac{8c^2}{3\alpha}\frac{\eta_1\eta_2\eta_3}{k}. \tag{246}$$

As a consequence, since $\Lambda \sim 1/\alpha^2$, we see that the cosmological constant has naturally the correct order of magnitude to match the observations, provided that $k$ and $\eta_a$ are of order unity: $\Lambda \sim a_0^2/c^4$.

A relativistic version of this model can be formulated by introducing an additional scalar field $\tau$ (the Khronon) associated with a particular spatial foliation. The same physics is then recovered in the NR limit for stationary systems and the Lagrangian of this model reads

$$\begin{aligned} L = {} & \frac{c^3}{16\pi G}\left[R - 2\Lambda + \sum_a\left(-\underset{a}{H}{}_{\mu\nu}\,\underset{a}{H}{}^{\mu\nu} + \frac{\alpha}{2}\sum_{b,c}\epsilon_{abc}\,\underset{a}{H}{}_{\mu\tau}\,\underset{b}{H}{}^{\tau}{}_{\nu}\,\underset{c}{\overset{\star}{H}}{}^{\mu\nu} + \mathcal{O}(\alpha^2)\right)\right] - \rho_{\rm b}c^2 \\ & + \sum_a\left[\underset{a}{\Pi}{}^{\mu\nu}\left(\underset{a}{u}{}_{\mu}a_\nu - \frac{c^2}{2}\,\underset{a}{\eta}\,\underset{a}{H}{}_{\mu\nu}\right) - 2\,\underset{a}{\rho}\left(c^2(1 + \underset{a}{u}{}^{\mu}n_\mu) - \frac{1}{8}\,\underset{a}{\dot{\xi}}{}_{\perp}^{\lambda}\,\underset{a}{\dot{\xi}}{}_{\perp\lambda}\right) + \mathcal{O}\left(\xi_\perp^3\right)\right], \end{aligned} \tag{247}$$

where $R$ is the Ricci scalar and the time derivative of the dipole writes $\dot{\xi}_a{}_{\perp}^{\lambda} \equiv c\, u_a{}^{\mu}\nabla_\mu\, \xi_a{}_{\perp}^{\lambda}$. In this formulation, the model also depends on the hypersurface orthogonal unit-timelike vector field $n^\mu$ and the covariant spacelike acceleration $a^\mu$ given by (see Sect. 5.4.4)

$$n_\mu = -\frac{1}{\sqrt{-g^{\mu\nu}\nabla_\mu\tau\nabla_\nu\tau}}\nabla_\mu\tau, \qquad a_\mu = c^2 n^\nu\nabla_\nu n_\mu. \tag{248}$$

Alternatively, one may accept the violation of the local Lorentz invariance and build a relativistic model in which MOND will be valid even for non-stationary systems by imposing at the level of the action the Khronon field $\tau$ to be the time $t$ (adapted coordinates).

**Prospects:** Further work is required to improve the model in several directions.

- The existence of a DML for each galaxy is a consequence of the model, but the MOND acceleration obtained in Eq. (246) is non-universal, as it may depend through the constant $k$ on the formation scenario of the particular galaxy considered and may differ, e.g., for spiral and elliptical galaxies. The universality of $a_0$ in this model should be tested numerically by considering different galaxy formation scenarios.

- The DML is recovered but remains disconnected from the usual regime of Newtonian gravity or GR. In MOND theories like AQUAL and QUMOND, a single IF plays this role and permits studying the high acceleration regime of the theory. In this model the transition to the high acceleration regime may be implemented by using the theory of effective Lagrangians [1219], i.e., going beyond Eq. (242) in a non perturbative expansion. It is likely that the transition to this transition is more complicated than a single IF.

- There is no mechanism to support the assumptions regarding the dipole properties, notably Eq. (244), that we use to obtain MOND. It would be interesting to associate these assumptions with a concrete particle physics model. Such a model could also provide constraints on the particle properties, as well as on the nature of the particles involved (fermions or bosons).

- The model does not explain the effects of DM at large scales in cosmological perturbations. It could be extended to mimic the DM in cosmology by adding a kinetic term in the action (247) for the Khronon field, as was done for the Khronon theory in Sect. 5.4.4.

### 5.6.3 Superfluid dark matter

**Contributors:** Will Barker, Oyvind Christiansen, Tobias Mistele

SFDM was proposed as a way to explain both the tight scaling relations observed in galaxies and the fluctuations in the CMB [1066, 1067, 1085]. The basic idea is that there exists a specific type of matter that forms a superfluid condensate around galaxies and transitions to a normal, non-condensed phase at larger, cosmological scales. This type of matter would then explain the CMB in the same way the CDM does in $\Lambda$CDM. Galactic scaling relations such as the BTFR and the RAR, on the other hand, would be explained by the special properties of the superfluid condensates around galaxies. Specifically, the idea is that the (massless) phonons mediate a long-range interaction between baryonic matter and that this long-range interaction reproduces MOND. To this end, it is postulated that the phonon field in the condensed phase is described by a MOND-like kinetic term in the Lagrangian, with a characteristic fractional power of $3/2$. Such fractional powers have precedent in, for example, the unitary Fermi gas which describes a specific regime of a gas of cold fermionic atoms.

Phenomenologically, the transition from the condensed to the not-condensed phase has some appeal: This transition is usually assumed to occur at scales $\lesssim 100\,\mathrm{kpc}$. As a result, galaxy clusters are mostly in the non-condensed phase. The non-condensed phase may then explain observations of galaxy clusters, where the normal particle DM phase may have similar effects as the CDM and so may explain the offset from the galaxy-scale RAR and the Bullet cluster (see Sect. 3.2).

The normal, not-condensed phase can also be probed around galaxies, at large radii: For example, the weak-lensing measurements from [60, 64, 111], which found MOND-like behavior at hundreds of kpc, directly probe this regime. This is inconvenient for SFDM, since the phenomenology of this normal, not-condensed phase is usually assumed to be similar to the phenomenology of $\Lambda$CDM, so that SFDM has no advantage compared to $\Lambda$CDM in explaining these observations [1221].

From a theoretical perspective, as of today, no fully-satisfactory microscopic theory of SFDM exists. For example, for the condensed phase an effective Lagrangian for the phonon field $\theta$ is postulated,

$$\mathcal{L} = \left( \dot{\theta} - m\phi - \frac{1}{2m} \left( \overrightarrow{\nabla} \theta \right)^2 \right)^{3/2} - \frac{\alpha}{M_{\mathrm{Pl}}} \rho\theta. \tag{249}$$

Here, $m$ is the mass of the non-condensed particles, $\phi$ is the Newtonian gravitational potential, $\rho$ is the baryonic matter density, $M_{\mathrm{Pl}}$ is the Planck mass, and $\alpha$ is a coupling constant. One oddity is that the coupling between the baryonic matter and the phonons is not shift-symmetric and so violates one of the symmetries usually assumed when building effective Lagrangians for superfluids [1222]. Ref. [1067] mentions that this coupling could originate in two components of the superfluid interacting through a Rabi-Josephson interaction. Another oddity is that stability of perturbations around static, spherically symmetric solutions seems to require finite-temperature corrections which, as of today, are somewhat *ad-hoc* [1066]. In addition, there exists no microscopic description of the transition between the condensed and the not-condensed phase. Overall, there are many aspects which currently can only be modeled heuristically and phenomenologically. This may be seen as serious drawback, but is perhaps not surprising for a non-trivial condensed matter system with rich phenomenology.

**Connection to phase-coupling gravity:** In general, massive complex scalar fields are commonly used to provide a field-theoretic description of superfluids (e.g. [1222]). In the non-relativistic limit, their $U(1)$ symmetry corresponds to the particle number conservation which characterizes real-world non-relativistic many-body systems. The non-relativistic limit of the complex scalar field $\varphi = \frac{1}{\sqrt{2}} A \, \mathrm{e}^{\mathrm{i}\theta}$ is obtained by expanding around $\theta = m \cdot t$ (with $m$ the mass of the complex scalar) which spontaneously breaks the $U(1)$ symmetry (note that $\theta = m \cdot t$ with $A = \mathrm{const}$ solves the field equations). The associated Goldstone bosons describe the phonons of the superfluid.

As described in Sect. 5.3.2, a complex scalar field is also used in phase-coupling gravity.[46] Indeed, the mechanisms in SFDM and phase-coupling gravity by which one obtains an AQUAL-like implementation of MOND are quite similar (see Sect. 5.3.2 for more details). An important difference compared to phase-coupling gravity is that the complex scalar of phase-coupling gravity is massless. That difference is, however, less important than one might naively think. To see this, consider the action of a massive complex scalar field

$$\mathcal{L} = \frac{1}{2} A^2 \left( \partial_\mu \theta \, \partial^\mu \theta - m^2 \right) + \frac{1}{2} \partial_\mu A \, \partial^\mu A - (\text{self interactions}) \, . \tag{250}$$

Note that there are two terms quadratic in $A^2$: The mass term and the kinetic term of the phase $\theta$. The important point is that these two cancel in the non-relativistic limit. Indeed, consider the non-relativistic limit by shifting $\theta \to m \cdot t + \theta$ and then assuming $|\dot{\theta}| \ll m$. This gives

$$\mathcal{L} = \frac{1}{2} A^2 \left( 2 m \, \dot{\theta} - |\vec{\nabla} \theta|^2 \right) + \frac{1}{2} \partial_\mu A \, \partial^\mu A - (\text{self interactions}) \, . \tag{251}$$

If we add a coupling of the phase $\theta$ to the baryonic matter density $\rho$, just as in phase-coupling gravity, the static limit of this non-relativistic limit is now identical to the static limit of phase-coupling gravity. In the context of superfluids, the approximation of neglecting the $A$ kinetic term (i.e. the $\partial_\mu \partial^\mu A$ term in the $A$-field equation) is well established as the Thomas-Fermi approximation. Thus, trying to reproduce MOND with PCG has many similarities with reproducing MOND with the non-relativistic limit of a superfluid. Indeed, the case of the sextic potential is explicitly discussed in the Appendix of [1066].

One difference is that explicitly breaking the $U(1)$ symmetry by coupling $\theta$ to $\rho$ in a superfluid context means that one loses the connection to particle number conservation, which is one of the main motivations for using scalar fields to describe superfluids in the first place. That may be undesirable, but see the discussions in, for example, Ref. [1067].

[46] Models of DE and DM based on this action were previously considered in Ref. [1223], where they were dubbed “spintessence”.

## 5.7 Modification of inertia

**Contributor:** Mordehai Milgrom

For NR theories, it is quite clear how to define strictly-modified-gravity MOND theories, strictly-modified-inertia theories, and mixed modifications (see details in Sect. 1.2). Start from the Newtonian action for a self-gravitating system of (point-like) masses $m_{\rm p}$, with trajectories $\mathbf{r}_{\rm p}(t)$, $\mathrm{S} = \int L \, \mathrm{d}t$, where the Lagrangian is

$$L = -\frac{1}{8\pi G} \int (\nabla\phi_{\rm N})^2 \ \mathrm{d}^3r - \sum_{\rm p} m_{\rm p}\phi_{\rm N}(\mathbf{r}_{\rm p}) + \frac{1}{2}\sum_{\rm p} m_{\rm p}\mathbf{v}_{\rm p}^2. \tag{252}$$

- MG theories modify only the first term, in ways that may involve additional gravitational DoFs [50].

- MI MOND theories replace the particle action $\mathrm{S}_{\rm p} = m_{\rm p}\int (\mathbf{v}_{\rm p}^2/2)\,\mathrm{d}t$ by $m_{\rm p}\mathcal{I}[\{\mathbf{r}_{\rm p}(t)\}, a_0]$, where $\mathcal{I}$ is some universal functional of the particle's trajectory $\{\mathbf{r}_{\rm p}(t)\}$, and a function of $a_0$. The universality of $\mathcal{I}$ ensures the universality of free fall. In such theories, $\phi$ is still the Newtonian gravitational potential, but the particle equation of motion has the form Eq. (44); i.e.,

  $$\boldsymbol{\mathcal{A}}[\{\mathbf{r}(t)\}, t, a_0] = -\nabla\phi_{\rm N}[\mathbf{r}(t)], \tag{253}$$

  with $\boldsymbol{\mathcal{A}}$ an acceleration functional of the trajectory, and a function of the time and of $a_0$, and $-\nabla\phi_{\rm N}[\mathbf{r}(t)]$ is the Newtonian gravitational acceleration at the position of the particle at time $t$.

Of the various existing paths to a MOND theory, MI is the avenue least explored and least articulated, and is less advanced in comparison with MG or MDM. For example, we do not even have candidate effective relativistic MI theory, in contrast with the large number of relativistic MG theories that have been propounded. Thus, here we only discuss succinctly some matter-of-principle points, and some open questions that arise in connection with the construction of MI MOND theories.

Some points that are useful to note in this context are as follows:

- Specific effective models of MOND as MI are described in Refs. [40, 147, 393, 396].

- Examples of differences in predictions between MG and MI are given in Ref. [396]. These concern, e.g., small MOND effects in the solar system, the EFE, and perpendicular motions in disk galaxies (see also Sect. 1.2).

- There is a result (a “theorem”) obtained in Ref. [393]: an action-based MI theory, for NR particles, that has the Newtonian and MOND limits, and is Galilei invariant, cannot be local, neither the limit of local theories (with increasing derivative order).

- In the DML, scale invariance dictates that $\boldsymbol{\mathcal{A}}[\{\mathbf{r}(t)\}, t, a_0] \to a_0^{-1}\boldsymbol{\mathcal{U}}[\{\mathbf{r}(t)\}, t]$, with $\boldsymbol{\mathcal{U}}$ universal (for a given theory) and depending only on the trajectory (and no dimensionful constants appearing).

### 5.7.1 Special relativity as modified inertia

Some insights about possible features of MI MOND may be gained by considering the facets of special relativity as a modification of Newtonian inertia [396]. In special relativity we have

$$m\frac{\mathrm{d}(\gamma \mathbf{v})}{\mathrm{d}t} \equiv m\overset{\leftrightarrow}{\mu}\left(\frac{\mathbf{v}}{c}\right)\mathbf{a} = \mathbf{F}, \tag{254}$$

which can be inverted to read

$$m\mathbf{a} = \overset{\leftrightarrow}{\nu}\left(\frac{\mathbf{v}}{c}\right)\mathbf{F}. \tag{255}$$

These expressions use the “interpolation matrices” $\overset{\leftrightarrow}{\mu}$ and $\overset{\leftrightarrow}{\nu}$, defined as

$$\overset{\leftrightarrow}{\mu}\left(\frac{\mathbf{v}}{c}\right) \equiv \gamma\left(1 + \gamma^2\frac{\mathbf{v}\otimes\mathbf{v}}{c^2}\right), \qquad \overset{\leftrightarrow}{\nu}\left(\frac{\mathbf{v}}{c}\right) \equiv \overset{\leftrightarrow}{\mu}{}^{-1}\left(\frac{\mathbf{v}}{c}\right) = \gamma^{-1}\left(1 - \frac{\mathbf{v}\otimes\mathbf{v}}{c^2}\right). \tag{256}$$

They are written so as to resemble MOND relations – with $\mu(x)$ appearing in AQUAL, and $\nu(y)$ in QUMOND.

Some lessons from special relativity as MI: (a) How the “correct” center-of-mass motion emerges in special relativity. For example, the center of mass motion of a composite body in slow motion is Newtonian, even if the intrinsic dynamics is highly relativistic (e.g., a tight binary of BHs falling in the gravitational field of a galaxy). (b) *Accelerations* (which is what we measure in astronomy)[47] depend not only on position in a field; they may be different at the same position for bodies with different trajectories. An acceleration field is not generally defined. Thus, unlike MG theories, in MI theories we may not have a potential field that gives the acceleration as $\mathbf{a} = -\boldsymbol{\nabla}\phi$, due to the above-mentioned nonlocality – and as happens in special relativity – the inertia depends not only on the momentary acceleration.

### 5.7.2 Modified inertia from quantum vacuum

An intriguing suggestion for MOND inertia (and inertia in general), invoking the quantum vacuum as the Machian medium, is described in Ref. [1059]. It is based on the following observations: An inertial observer in a de Sitter background sees a thermal spectrum with a temperature $T_\Lambda = \frac{\hbar}{2\pi c K_{\mathrm{B}}}\, a_\Lambda$, where $a_\Lambda = c^2(\Lambda/3)^{1/2}$ is the Gibbons-Hawking [1057] horizon surface gravity of de Sitter, as in Eq. (78). An accelerated observer with the (unrealistic) worldline of a constant (covariant) acceleration in a de Sitter spacetime detects a thermal spectrum with temperature

$$T_\Lambda(a) = \frac{\hbar}{2\pi c K_{\mathrm{B}}}\sqrt{a^2 + a_\Lambda^2}, \tag{257}$$

which generalizes the Unruh temperature to the de Sitter background [1224, 1225]. The following were proposed in Ref. [1059]: (i) The quantum vacuum defines an absolute inertial frame, since an observer can detect its acceleration relative to the vacuum via the Unruh effect. (ii) The inertial force in Newton’s second law is proportional to the *excess* of Unruh temperature given by Eq. (257) over the background de Sitter temperature $T_\Lambda$.[48] This gives the modification of inertia of the form

$$F = m\frac{2\pi c K_{\mathrm{B}}}{\hbar}\Big[T_\Lambda(a) - T_\Lambda\Big] = m\left(\sqrt{a^2 + a_\Lambda^2} - a_\Lambda\right) \equiv m a \mu(a/a_0), \tag{258}$$

[47] As distinguished from the rate of change of momentum.

[48] Different positions on a rigid body at a constant acceleration have different accelerations in the vacuum frame. The gradient of the Unruh temperature points in the direction of the acceleration. So, the body can tell also the direction of its acceleration.

with $a_0 \equiv 2a_\Lambda$, and

$$\mu(x) = \frac{\sqrt{1+4x^2}-1}{2x}, \tag{259}$$

which has the two limits dictated by MOND: $\mu(x \ll 1) \approx x$, and $\mu(x \gg 1) \approx 1$.

This form of $\mu(x)$ cannot be taken as a universal IF for MOND, as it approaches 1 at high $x$ much too slowly (like $1 - 1/2x$) to be compatible with planetary motions in the solar system. And, the resulting value of $a_0$ – while it is fixed by the cosmological constant – is not quite what is gotten from galactic dynamics. It would give a wrong normalization of the MASR (underlying the BTFR), by a factor $\simeq 4\pi$, compare with that given in Eq. (78). However, in any event, we should not expect the above ansatz for inertia to apply generally. It applies only to bodies on unrealistic worldlines with eternally constant, linear acceleration. More generally, the Unruh spectrum is not thermal, and does not depend only on the instantaneous acceleration, but depends nonlocally on the body's worldline.

So, while the above argument lends some support to the inertia-from-vacuum idea, it would take much more elaboration to make a case for this approach. It does, however, teach us already some important lessons, as follows:

(a) MOND, especially as MI, may be time nonlocal.

(b) IFs are expected to be derivable from some basic underlying physics, not put in by hand into the theory.

(c) A more fundamental MOND theory will not be encapsulated by some unique, fundamental IF. Rather, even if the descriptions of some phenomena involve IFs, different phenomena, or different circumstances, may be underlain by different IFs. This happens in quantum theory, where, e.g., the black-body function may be viewed as interpolating between the low-frequency, Rayleigh-Jeans limit and the high-frequency Wien limit; or, the expression for the specific heat of solids, interpolating between the low-temperature limit and the high-temperature Dulong-Petit limit. In relativity, the Lorentz factor may be an example of such an IF.

### 5.7.3 Open questions concerning modified inertia

Below is a list of some of the questions, concerns, and possible obstacles in the way to interpreting MOND as MI.

1. How to generalize the definition of MI to the relativistic case, and how to construct such relativistic MOND theories?

2. In the above NR action, Eq. (252), both terms in the sum fall from the relativistic, kinetic, particle action $-mc^2 \int \mathrm{d}\tau$. Can we modify the relativistic particle action in a way that, in the NR limit, only the $v^2/2$ term is modified (in possibly a nonlocal manner, otherwise we are apt to get a higher-order theory)?

3. Inertia is presumably encapsulated in the free actions of all DoFs; is a good general definition of MI, one that modifies all the free actions?

4. If so, with MI, MOND effects should show up in nongravitational phenomena. Can we think of feasible tests of this?

5. For example, gravitational lensing dictates that within MI we modify the Maxwell action to fit within MOND, since this action dictates the behavior of electromagnetic radiation in a gravitational field.[49]

6. Is there such a thing as fundamental, or “inherent”, inertia, so that MOND modifies it only in the low-acceleration regime? Or, do we need to understand MOND inertia within some framework of a fully emergent inertia?

7. If the latter is the case, how would we implement the idea that the matter DoFs do not have inherent inertia? Perhaps with inertia being fully generated by interaction with some omnipresent agent, *à-la*-Mach’s principle.

8. Can we modify inertia without modifying gravity? It would seem not, because (i) Maxwell’s action needs to be modified, and the speed of GWs equals that of light, we must then also modify gravity. (ii) If the free actions carry inertia, then the Einstein-Hilbert action carries the inertia of gravitation and would also be modified.

9. Do we need a new underlying boost symmetry as the basis for MOND as MI, e.g., de Sitter symmetry instead of Poincaré [58, 395]? Perhaps this will allow a local theory, bypassing the above-mentioned theorem from Ref. [393]. For example, replacing Galilei-invariance with Lorentz-boost invariance forced a modification of Newtonian inertia to that of special relativity. The “triply special relativity”, discussed in Sect. 5.8.2, was also an attempt in such a vein.

10. Physics is replete with examples of modified or acquired inertia that emerges from well-established physics. What can we learn from these examples on how what we think of as “fundamental” inertia might, in fact, be emergent?

11. An analog model based on “acoustic spacetime”, as an example of emergent *special-relativistic* inertia and passive gravity, with universality of free fall, is described in Ref. [1096]. The background spacetime is a flow field of an inviscid, barotropic, irrotational fluid, whose speed of sound, $c$, plays the role of the speed of light. Earlier work discussing only the analogous behavior of massless objects (reviewed in Ref. [1095]) has shown that the background flow field of the fluid defines an “acoustic metric”, with its null geodesics being the world lines of sound (“light”) waves. Reference [1096] extended the analogy to massive particles with their inertia and response to gravity. Masses are represented by small regions – free to move across the fluid – of either a weak fluid source distribution, or a weak potential that couples to the fluid density. The effective particle Lagrangian is derived from the standard equations of hydrodynamics, and emerges as a function of $v/c$, which diverges as $v \to c$. analogs of rotating and nonrotating BHs, of a vacuum, and of antiparticles, emerge in this analog system. But gravity is given as an external field.

    Can we extend these models to satisfy the following additional desiderata? To derive gravity from sources; to obtain the exact relativistic limit; above all, to obtain a MOND analog inertia; this last may require accounting for nonlocal effects, which are natural in this model, but which at present are ignored.

[49] Modifications of the inertia of the electromagnetic field are known even within standard dynamics, where vacuum effects modify the Maxwell action by the quartic Euler-Heisenberg correction, in a way that does not seem relevant to MOND. See however Sect. 5.6.2 where it is argued that in the non-Abelian case the (Yang-Mills) action receives a cubic correction which could be used to define a MOND theory.

12. Quantum mechanics modifies Newtonian inertia – among its major modifications to Newtonian mechanics. There are also interesting lessons to learn from this on what we may expect from MOND MI [395]. For example, quantum mechanics describes particle and their behavior by wave functions, not by classical trajectories. Is MOND inertia also underlain by some major conceptual aspects of the description of motion?

## 5.8 More exotic and nonconventional approaches

### 5.8.1 Emergent gravity

**Contributors:** Eanna Flanagan, Federico Lelli

The starting point is the notion of an *entropic force*, i.e., an effective force that arises from the natural tendency of systems to increase their entropy by evolving to the most probable, disordered states. For example, the entropy of a stretched polymer chain in a thermal environment is reduced when it is stretched, since the number of possible configurations is reduced. The chain therefore experiences an entropic force that acts to return it to its coiled, higher-entropy state.

Verlinde [1226] has argued that gravity is an entropic force, and has given derivations of both Newtonian gravitation and the Einstein field equation from a set of assumptions that are rooted in holography. He also argues [1227] that with additional assumptions, the entropic force idea can be used to explain the acceleration of the Universe, removing the need for DE, and naturally explains the MOND modification of Newton's law of gravitation at accelerations smaller than the acceleration scale $cH_0$, in some restricted situations, where $H_0$ is the Hubble-Lemaître constant. This more general proposal is called “emergent gravity”, and effectively argues that MOND is an effect of quantum gravity [1228]. Here we first review the original arguments of Ref. [1226] for an entropic origin of conventional gravity, and then the modifications argued for in Ref. [1227].

We recall one of the arguments of Bekenstein for the area-entropy relationship for a BH. A small particle of mass $m$ suspended on a light string a distance $\ell$ from the horizon of a Schwarzschild BH of mass $M$ has an energy $\sim m\ell c^4/(GM)$. In the holographic paradigm, the microscopic DoFs of the BH can be thought of as living on the horizon, and one assumes that when the particle is within one Compton wavelength $\ell = \hbar/(mc)$ of the horizon, it is absorbed into these microscopic DoFs and increases their amount of information by one bit. Therefore the change in mass of the black hole, $\Delta M \sim \hbar c/(GM)$, corresponds to a change in entropy $\Delta S \sim k_B$, giving rise to the Bekenstein-Hawking formula $S \sim k_B GM^2/(\hbar c)$.

Generalizing now to contexts without BHs, one assumes that there are surfaces called *holographic screens* on which microphysical gravitational DoFs are distributed, like on a BH horizon. Again one assumes that a particle of mass $m$ gets absorbed by the screen once it is within one Compton wavelength of it, and that the absorption increases the information on the screen by one bit. This corresponds to the following relationship between the change in entropy $\Delta S$ and distance from the screen $\Delta x$,

$$\Delta S \sim \frac{k_B mc\Delta x}{\hbar}. \tag{260}$$

Now, when a particle generates a change of entropy while crossing from one side of a membrane to the other, and the membrane has a temperature $T$, then the particle experiences an entropic force $F = T\Delta S/\Delta x$. This is true for example of osmosis across a semi-permeable membrane. Hence we obtain that

$$F \sim \frac{k_B mcT}{\hbar}. \tag{261}$$

Specialize now to a spherical holographic screen of area $A = 4\pi R^2$, containing a mass $M$ or energy $E = Mc^2$. Assume that the number of bits of information on the holographic screen is proportional to the area, giving $N \sim c^3 A/(G\hbar)$. Here $G$ is just a constant of proportionality, it will later be identified as Newton's constant. Assume that the energy is uniformly distributed over the $N$ bits of information, giving $E \sim Nk_B T$. Combining these relations with Eq. (261) and eliminating $A$, $E$, $T$ and $N$ gives Newton's law of gravitation

$$F \sim \frac{GmM}{R^2}, \tag{262}$$

up to an overall constant. This argument is also generalized to non-spherical situations in Ref. [1226], which also derives the fully relativistic generalization to Einstein's equations.

Turn now to the emergent gravity proposal. In a de Sitter spacetime with de Sitter radius $L$, the entropy associated with the horizon is $S_{\text{dS}} \sim L^2$ (working in Planck units for simplicity). If we add a small BH of mass $M$, the entropy is reduced to $S \sim L(L - M)$ [1229], and the argument is that this is also true for any small localized mass $M$ [1227]. Consider now a spherical region of radius $r$. Verlinde argues that the entanglement entropy between this region and the exterior microscopic de Sitter DoFs is proportional to the volume, $S(r) \sim r^3/L$, reducing to $S_{\text{dS}}$ when $r \sim L$. When a mass $M$ is added to the interior of the spherical region the entanglement entropy becomes

$$S \sim \frac{r^3}{L} - rM. \tag{263}$$

There are now two different regimes. When the first term dominates, one is in the deep MOND regime, $M/r^2 \ll 1/L \sim a_0$,[50] while when the second term is larger one is in the Newtonian regime.

Thus, in this proposal the origin of the transition between the two regimes is the behavior of the total entanglement entropy in the two different regimes. A heuristic derivation [1227] of the (baryonic) Tully-Fisher scaling relation follows by positing a more detailed model for how the entanglement entropy is modified by adding a mass, in terms of a displacement field similar to the one arising in elasticity theory. This derivation and the entropy relation (263) are at this stage quite speculative.

On the observational side:

1. As pointed out in [1230], the emergent gravity approach has so far derived a formula, of rather limited applicability, for the effective gravitational field of a spherical, isolated, static baryonic system.

2. Verlinde's formula cannot be used to exactly calculate the gravitational field inside or near disk galaxies, nor to predict their rotation curves, except asymptotically. However, given the current observational uncertainties, it is expected to provide a reasonable approximation also in cylindrical symmetry [465]. Importantly, differently from the algebraic MOND law, one expects that $a = \nu(g_N; r; \frac{\mathrm{d}M}{\mathrm{d}r})\, g_N$ where the IF has an explicit dependence on the galaxy radius and on the radial derivative of the mass distribution. This expectation is in tension with the lack of residual correlations in the RAR [465]. It also leads to systematically less good fits to rotation curves than MOND [1231].

3. Verlinde's formula predicts larger mass discrepancies than MOND in the inner parts of galaxies (that is, more gravitational force than MOND for a given mass distribution), so it may fit the observations only if the fiducial stellar mass-to-light ratios are substantially decreased. This has been demonstrated in nearly spherical galaxies, such as dSphs [1232] and giant ellipticals [1233], as well as in disk galaxies by extrapolating Verlinde's spherical formula [465, 1231]. Thus, this seems to be a rather general result, which is in tension with the galaxy data.

[50] Remind from Eq. (78) the numerical coincidence with the cosmological constant, namely $a_0 \sim \sqrt{\Lambda} \sim 1/L$.

4. In relation to the previous point, Verlinde's formula implies a smaller mass deficit than MOND in the inner parts of galaxy clusters, which may in principle be a good news. But it seems to overpredict the dynamical mass at large radii, or equivalently to predict less baryons than observed, which is clearly unphysical [299]. Discrepancies between Verlinde's formula and galaxy clusters have also been reported in [1234, 1235].

5. Verlinde's formula, as it stands, conflicts with Solar System data [1231].

### 5.8.2 Triply special relativity

**Contributor:** Luc Blanchet

Finally, we shortly mention the idea that MOND could come from a modification of special relativity. An interesting proposal is called the “triply special relativity” [1236], where the modification is through a non-linear deformation of the Poincaré algebra, parametrized by two new invariants, in addition to the speed of light $c$: a parameter $\kappa$ which can be taken to be the Planck mass, and a length $L$ associated with the cosmological constant $\Lambda \sim 1/L^2$. When $\kappa = 0$ the algebra reduces to the de Sitter algebra. The above triple special relativity is motivated by the hope that the deformed algebra is relevant for the low energy behavior of quantum gravity.

The induced modification of the motion of relativistic particles follows from the assumption that the algebra defines the Poisson structure of the phase space of the particle. Then the question is whether the phenomenology of MOND could be recovered just from this modification of the dynamics (of course after identifying $a_0$ with $1/L$). Unfortunately, as shown in [1236], while a MONDian behavior is indeed found (i.e., with a term in the force law behaving like $\sim 1/r$), it occurs at the Planck scale and the model, although valid in its own, fails to see the emergence of the MOND critical acceleration in the motion.

**Other attempts:** Refs. [1228, 1237–1241] attempt to derive MONDian relations from quantum gravitational considerations. Refs. [1242–1245] attempt to recover MOND from the replacement of the fundamental Riemannian geometry by the generalized Finslerian geometry.

# 6 Numerical Simulations

**Coordinator:** Françoise Combes

## 6.1 Numerical codes

**Contributors:** Nikolaos Samaras, Francoise Combes, Pierfrancesco Di Cintio, Graeme Candlish, Stephan Eijt, Paul Visser

Simulating the gravity in MOND is a challenge because it is non-linear, so it is not possible to simply sum the contributions of particles as in Newtonian gravity. In addition, there are complications related to conservation of energy and momentum, and boundary conditions. Conservation of momentum and energy are ensured because the equations derive from a Lagrangian action. However, at each time-step, there are more quantities to compute, and the variation of the error is slightly larger in MOND codes than in ND codes. In the framework of QUMOND, this is due to the fact that the numerical error induced by the computation of the PDM density adds to the energy error [1039]. Another point with respect to the ΛCDM model is the much larger importance of hydrodynamics and baryonic physics, that must be treated at all scales, galactic and cosmological scales, since gravity relies only on baryons.

In the AQUAL theory [35], the Poisson equation is transformed into:

$$\nabla \cdot [\mu(|\nabla\Phi|/a_0)\nabla\Phi] = 4\pi G\rho, \tag{264}$$

In this AQUAL framework, the solutions are unique once the boundary conditions are given, i.e. either the Dirichlet (potential $\Phi$ given) or the Neumann ($\nabla\Phi$ given) boundary conditions. For Neumann conditions, we have to dictate, not the normal derivative, but $\mu(|\nabla\Phi|/a_0)\partial_n\Phi$ [791].

The QUMOND theory [36] is computationally more efficient. This formulation has the advantage of being much easier to solve, since the IF $\mu(a/a_0)$ has been transferred to its inverse equivalent $\nu(g_{\mathrm{N}}/a_0)$, with $g_{\mathrm{N}}$ the Newtonian gravitational acceleration. It is a NR complete theory, derivable from an action, but the nonlinearity can be reduced to solve the linear Poisson equation several times. Indeed, the equation to solve is the following:

$$\nabla^2\Phi = \nabla \cdot [\nu(|\nabla\Phi_{\mathrm{N}}|/a_0)\nabla\Phi_{\mathrm{N}}] \tag{265}$$

where $\Phi$ is the MOND potential and $\Phi_{\mathrm{N}}$ the Newtonian one. Since the normal Poisson equation links $\Phi_{\mathrm{N}}$ and the density $\rho$ by the relation $\nabla^2\Phi_{\mathrm{N}} = 4\pi G\rho$, (Eq. (265)) can be written as the function of two densities:

$$\nabla^2\Phi = 4\pi G\rho_b + 4\pi G\rho_{\mathrm{ph}}$$

where $\rho_b$ is the baryonic density, and $\rho_{\mathrm{ph}}$ the so-called phantom density, which is the equivalent of the missing mass within the Newtonian gravity. Examples of the phantom density distribution are given by Ref. [338]; it can sometimes (rarely) be negative.

Let us emphasize that these are two examples of a possible MOND formulation. Although they are the most used in the literature, they are not the only ones. There does not exist a parent relativistic theory and a full-fledged cosmological model, without oscillatory behavior (see Sect. 6.4), from which the AQUAL/QUMOND codes are derived, and from which cosmological initial conditions can yet be generated. Waiting for that, we can still learn a lot from non-cosmological NR simulations on the scales of galaxies and galaxy clusters, in the same way that the first simulations of Newtonian gravity with or without DM were done before the ΛCDM paradigm was established.

Another proposition has been formulated by Ref. [39]: TRIMOND (see Sect. 1.2). There are three gravitational DoFs in TRIMOND, which are the MOND potential and two auxiliary potentials, one of which emerges as the Newtonian potential. The transition from the Newtonian to the MOND regime is then richer than in AQUAL and QUMOND. Unlike AQUAL and QUMOND, whose DML is fully dictated by the required scale invariance, here the scale-invariant DML still requires specifying a function of two variables. For spherical mass distributions, in all TRIMOND theories the MOND acceleration is a function of the Newtonian acceleration; differences appear in nonsymmetric situations. All TRIMOND theories predict the same DML.

Test configurations for which analytic solutions are known have been used to test codes, such as 1D systems, the force between two bodies in the DML, rotation curves, momentum conservation [791]. First estimations of disk stability in MOND, through the computation of the kinetic rotational energy to potential energy ratio, show that MOND disks could be more stable than their Newtonian+CDM counterparts [116]. It was also shown that dwarf satellites around Milky-Way like galaxies are more fragile to tidal destruction because of the EFE [157].

The first cosmological simulations in the framework of MOND were carried out by Ref. [189], showing that, in a low density universe, large-scale structures and galaxies are similar to observations at $z = 0$, although there is not enough structures beyond $z > 3$. The agreement at redshift $z = 0$ is driven by the more rapid structure evolution in MOND than in ΛCDM. The detailed amount of clustering at $z = 0$ is dependent on the code used, as shown by Ref. [190], who developed the cosmological N-body code AMIGA.

Let us emphasize that all existing codes are based on MG theories. Important aspects of galaxy dynamics, in particular the EFE and dynamical friction, can be rather different in MI theories (e.g., [396]). But there does not yet exist a full-fledged MI theory, let alone a numerical code based on such theories.

Another possible development, which should be tested through numerical simulations in the future, is the BIMOND theory [1194]. This theory suggests a unique gravitational relationship between standard and hypothetical “twin” matter. In this framework, two distinct metrics exist: standard matter couples to the first, while twin matter couples exclusively to the second. Cosmological models within BIMOND imply that this twin matter may mirror the attributes of the matter we observe (see Sect. 5.5.2).

The most significant finding arises when investigating interactions between NR mass concentrations in the deep-MOND regime. Within their own sectors, both matter and twin matter experience standard attractive MOND gravity. Between matter and twin matter, gravity acts repulsively. In these symmetric theories, twin matter functions as if it possesses negative gravitational mass (both active and passive) while maintaining positive inertial mass. In high-acceleration regions, matter and twin matter could be made to not interact at all.

These interactions could fundamentally reshape our understanding of cosmic structure. For instance, repulsion likely leads to sector segregation, where the “cosmic webs” of matter and twin matter intermesh rather than overlap. High-density nodes of twin matter would occupy the voids of standard matter, potentially explaining the efficient evacuation of those voids. Simulations would involve essentially solving an AQUAL equation, with the difference in matter and twin matter densities as source, plus solving the Poisson equation for the sum of densities.

An attempt to explore what BIMOND can do for the early universe, structure formation, and DE emergence, has been worked in Ref. [1056].

### 6.1.1 N-MODY

N-MODY [1246] is a FORTRAN90 scalar and parallel implementation of a PM scheme that solves the AQUAL field equation on a spherical grid. It has been originally conceived to study different problems of relaxation [1247–1249] and instabilities [331, 1250, 1251] in isolated systems, as well as two galaxies merging [1252].

The code works on a spherical grid where the non-linear Poisson equation for the (MONDian) gravitational potential $\phi(\mathbf{x})$ and density $\rho$ is solved by successive iterations of the non-linear boundary value problem

$$\hat{M}\left[\phi(\mathbf{x})\right] \equiv \nabla \cdot \left[\mu(g/a_0)\nabla\phi(\mathbf{x})\right] - 4\pi G\rho(\mathbf{x}) = 0, \tag{266}$$

with boundary condition on the gravitational $g = ||-\nabla\phi(\mathbf{x})||$ set such that one has the asymptotic trend $g \sim \mathcal{O}(r^{-1})$ for $r \to \infty$.
N-MODY starts with a guess solution $\phi_0$ and iterates (Eq. (266)) as a sequence of linear steps

$$\hat{R}_i\delta\phi_i = -\hat{M}\left[\phi_i\right]; \quad i = 0, 1..., n, \tag{267}$$

where each increment $\delta\phi_i$ is simply $\phi_{i+1} - \phi_i$ and the relaxation operator $\hat{R}$ is required to be invertible and conditioned to the maximum norm $||...||_\infty$ such that

$$\left|\left|\hat{R}_i^{-1}\hat{M}[\phi_i]\right|\right|_\infty \leq ||\delta\phi_{i-1}||_\infty. \tag{268}$$

For the specific choice of the IF, one has

$$\hat{R}_i = \omega\mu_i\nabla^2, \tag{269}$$

where $\omega > 1$ is an empirical dimensionless parameter, $\nabla^2$ is the standard Laplace operator (here written in spherical coordinates) and $\mu_i = \mu(g_i/a_0)$. In practice the potential evaluation step of N-MODY amounts to solving the series of $n$ Poisson steps

$$\nabla^2\delta\phi_i = -\frac{\hat{M}\left[\phi_i\right]}{\omega\mu_i}. \tag{270}$$

In this form, due to the adopted spherical grid, the code is best suited to evolve isolated initial conditions not presenting a particularly marked clumpiness. However, the relaxation procedure described above is independent of the specific grid, so in principle, a generalization to other geometries as well as the introduction of an adaptive or refined grid is possible.

### 6.1.2 Full Multi-Grid

FMG is the full multi-grid code, using AQUAL to calculate the MOND potential, and implemented also with gas dynamics and star formation [135, 323].

The modified Poisson equation and the consequent partial differential equations can be solved using multigrid techniques [1253]. Both Ref. [134] and Ref. [135] have implemented a FMG algorithm with full-approximation scheme for the potential solver. Like in a PM code, particles evolve in a 3D Cartesian grid. Density is computed using the cloud in cell interpolation, the potential is deduced by multi-grid techniques, the equation of motion is solved by the leapfrog scheme. The multi-grid computes the solution on finer and finer grids by calculating correction terms on each level and converges more quickly than by solving the same equation directly on the finest grid.

The Gauss-Seidel relaxation with red and black ordering is used [1253], to solve the system of equations obtained by discretisation, as shown in Ref. Fig. 49.

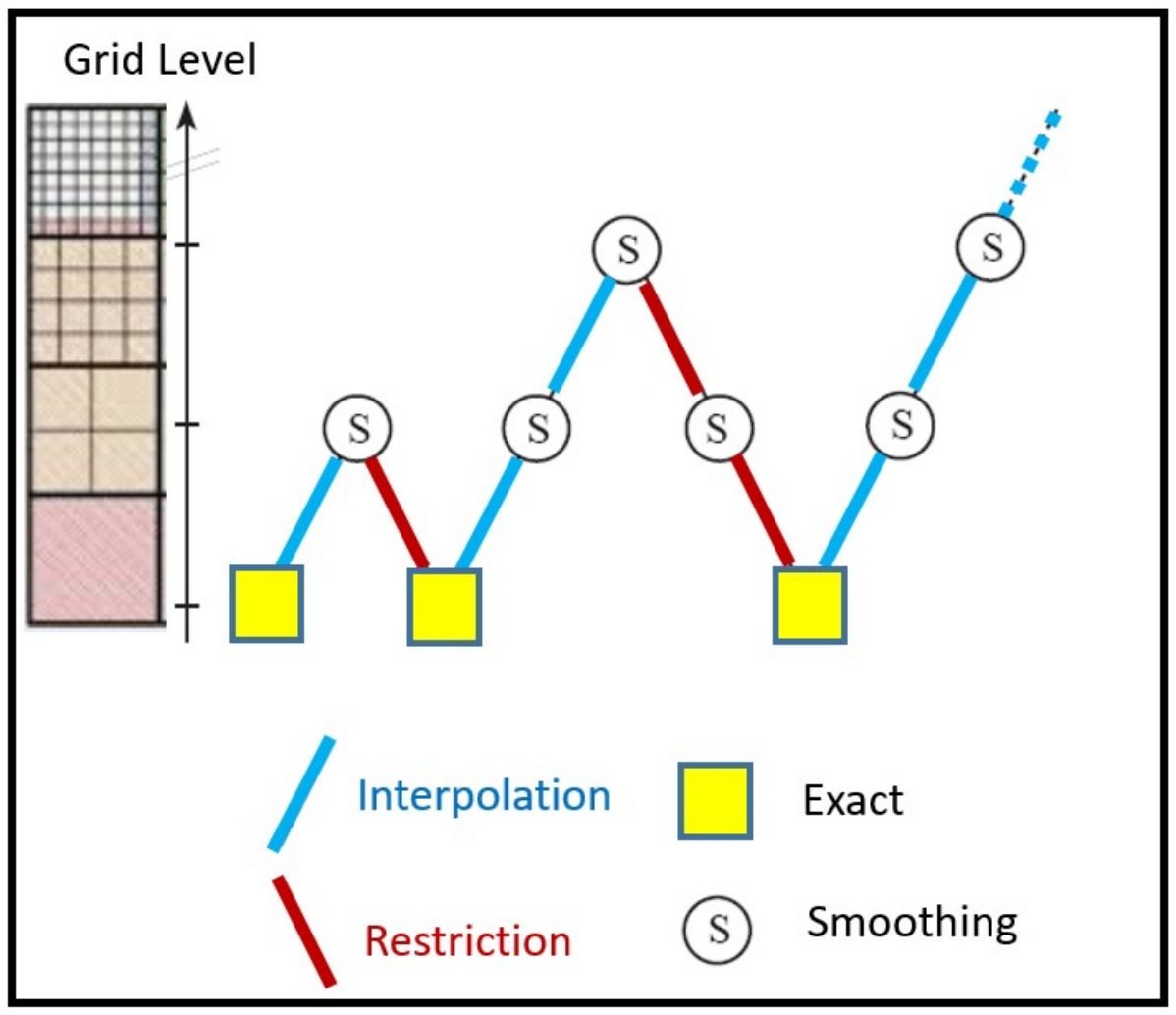

**Figure 49:** The FMG algorithm is used to accelerate the convergence in the resolution of the modified Poisson equation: the Gauss-Seidel iteration procedure is used to solve first in a coarser grid (smoothing process, with linear interpolation), then a restriction process is used to go to a finer grid.

To avoid the usual 2-body relaxation in simulated galaxies with insufficient number of particles, the gravitational potential is softened through a convolution with a Gaussian function of 1.2 cell variance. The same code is used to solve the Newtonian and MOND equations, with different coefficients of the equations.

The choice of boundary conditions to simulate isolated galaxies might be a problem in MOND. With cosmological simulations, periodic boundary conditions are acceptable. For isolated galaxies in Newtonian gravity, the galaxy is surrounded by a quasi-spherical DM halo, and the internal potential does not depend much on the mass distribution of the outer halo. On the contrary, the potential in the MOND regime scales as $\log(r)$ far from the galaxy, and the baryonic disk with its spiral shape is quite important. To compute isolated boundary conditions, an approximation has to be made. The MOND formula of the deep MOND regime is used, to link the true acceleration to the Newtonian acceleration. The approximation consists of considering that the galaxy disk is almost axisymmetric in the outer parts. The evolution of spiral arms and bars involves essentially the inner parts of the galaxy. This approximation is quite good, since the potential at large distance becomes more spherical. To obtain the Newtonian potential at large distance, the usual fast-Fourier-transform technique is used on a larger grid, suppressing the images [1254]; then the Newtonian acceleration on each edge of the simulation box is computed, and finally the MOND acceleration and the MOND potential on the border. In this way, the obtained boundary conditions are not fixed in time and are not required to be homogeneous.

### 6.1.3 MLAPM-AMIGA

The first cosmological simulations in the frame of MOND have been carried out with an adaptation of the MLAPM code [1255], transformed to solve MOND equations [189]. The code has been further adapted, to become AMIGA, and applied to revisit cosmological structure formation, and predict satellite galaxy velocities, within the MOND framework [190, 1256]. At galaxy cluster-scale, MOND predicts larger relative velocities between galaxies than in Newtonian gravity. The MLAPM code is purely grid-based and uses a recursively refined Cartesian grid to solve Poisson's equation for the potential. It is a multi-grid code meant to follow structure formation in a collisionless medium. Refinements can have arbitrary shapes, to closely follow the complex morphology of the density field. The advantage of a multi-grid code is that the softening length is automatically regulated, and also the time steps are adaptively refined. It is also easy to deal with periodic boundary conditions. In some formulations of MOND equations, there is a curl-field introduced, which leads to a non alignment of Newton and MOND accelerations; this is taken into account in [190]. They noted slight differences between the runs with and without curl-field. The main surprise was that the curl-field drives structure formation, and leads to more objects at z = 0. Globally they find that the large-scale structure evolution is faster in an Open MOND model with baryons only without cosmological constant, than in the standard $\Lambda$CDM paradigm.

### 6.1.4 MONDPMesh

MONDPMesh is a Python N-body code made for MOND simulations [1257]. This code has two components: a potential solver and a particle propagator. The potential is iteratively solved in the AQUAL version of MOND, based on the following system of equations:

$$
\begin{aligned}
\mathbf{f} &= \mathbf{g}\mu(g/a_0) & \text{[interpolation formula]} \\
\mathbf{f} &= -\nabla\phi_N + \mathbf{h} & \text{[Newtonian gravity field]} \\
\mathbf{g} &= -\nabla\phi & \text{[MOND gravity field]}
\end{aligned}
$$

where $h$ is the curl-field, causing non alignment between Newton and MOND accelerations. It uses fast-Fourier transforms to solve the two (linear) differential equations in Fourier space. A single iteration produces the QUMOND solution for the potential. Further iterations converge to the AQUAL solution. At each iteration, the error is reduced by a factor $|\mathbf{h}|/|\mathbf{f}|$. There are two versions of the code, one that runs mainly on the Graphics Processing Unit (GPU) and one that runs on the Central Processing Unit (CPU). Currently, a homogeneous EFE is implemented, while the inhomogeneous case is under construction. For the case of 6 GB GPU, the code solves the AQUAL potential for $10^5$ particles on a $128^3$ grid in $\sim 100$ seconds.

The MONDPMesh code has been used in simulations of wide binaries, Solar System dynamics, GCs, and galaxy clusters. Future applications will also include structure formation in the early universe.

### 6.1.5 PoR

Phantom of Ramses (PoR) [1039] is an extension of the Ramses [1258] adaptive-mesh-refinement (AMR) code to include a QUMOND [36] solver. Ramses incorporates an hydrodynamics module and parametrized physics recipes (SN feedback, cooling and heating, star formation) as well as a magnetohydrodynamics solver. The code is highly parallelized using Message Passing Interface (MPI). Therefore, all of these aspects of Ramses are also available in PoR. A user guide [1259] for test runs is published describing the basic operations of the code. The program has been employed for idealized galaxy simulations [136, 883, 1260–1262], both for pure N-body studies as well as hydrodynamical models [170, 340]. It has also been used as the main tool for hydrodynamical cosmological simulations [929, 1263]. It is important to note that the MONDification of Ramses is based on the 2015 version, while the standard Ramses code has been updated a few times since.

PoR is a powerful engine to conduct numerical analysis on the theory of MOND gravitation but it comes with its computation limitations and its intrinsic theoretical modeling. The baryonic subgrid prescriptions implemented in Ramses, including star formation and feedback, AGN fueling and feedback, were largely developed and calibrated in the context of ΛCDM galaxy formation simulations. Their calibration may require supplementary studies to emulate the response of the non-linear effects of MOND gravity [1000, 1264]. The characteristic prediction of the EFE is another primary aim to examine the evolution of the gravitationally bound systems in galaxy, interacting galaxies and cosmological simulations with PoR. Especially for the galaxy runs, the generation of the initial conditions are relying more and more on the MONDification of DICE [170, 1265]. The MOND version of DICE is able to set up a disc galaxy with a thin and a thick disc (exponential profile) but initially there is no option for a bulge component. Additional work can introduce more complicated models with arbitrary gas fractions, bars, nuclear bars, rings or shells in order to inspect the morphology and the evolution of the simulated galaxies. PoR numerical studies have shown that isolated galaxies might be unstable in MOND in their outer parts, as the gas fragments in pieces because of strong self-gravity. Of course, the occurrence and strength of these instabilities depend on the adopted initial conditions, gas fraction, feedback prescriptions and numerical setup. However, all these factors being equal, the Newton+DM model is more stable, stabilized by the DM halo. The underlying feedback increases fragmentation in the outer parts, creating multiple dwarf satellite galaxies [1262]. In addition, artificial volume effects might be present and the center-of-mass shift of the simulated galaxy might be considered as a hint to future research directions.

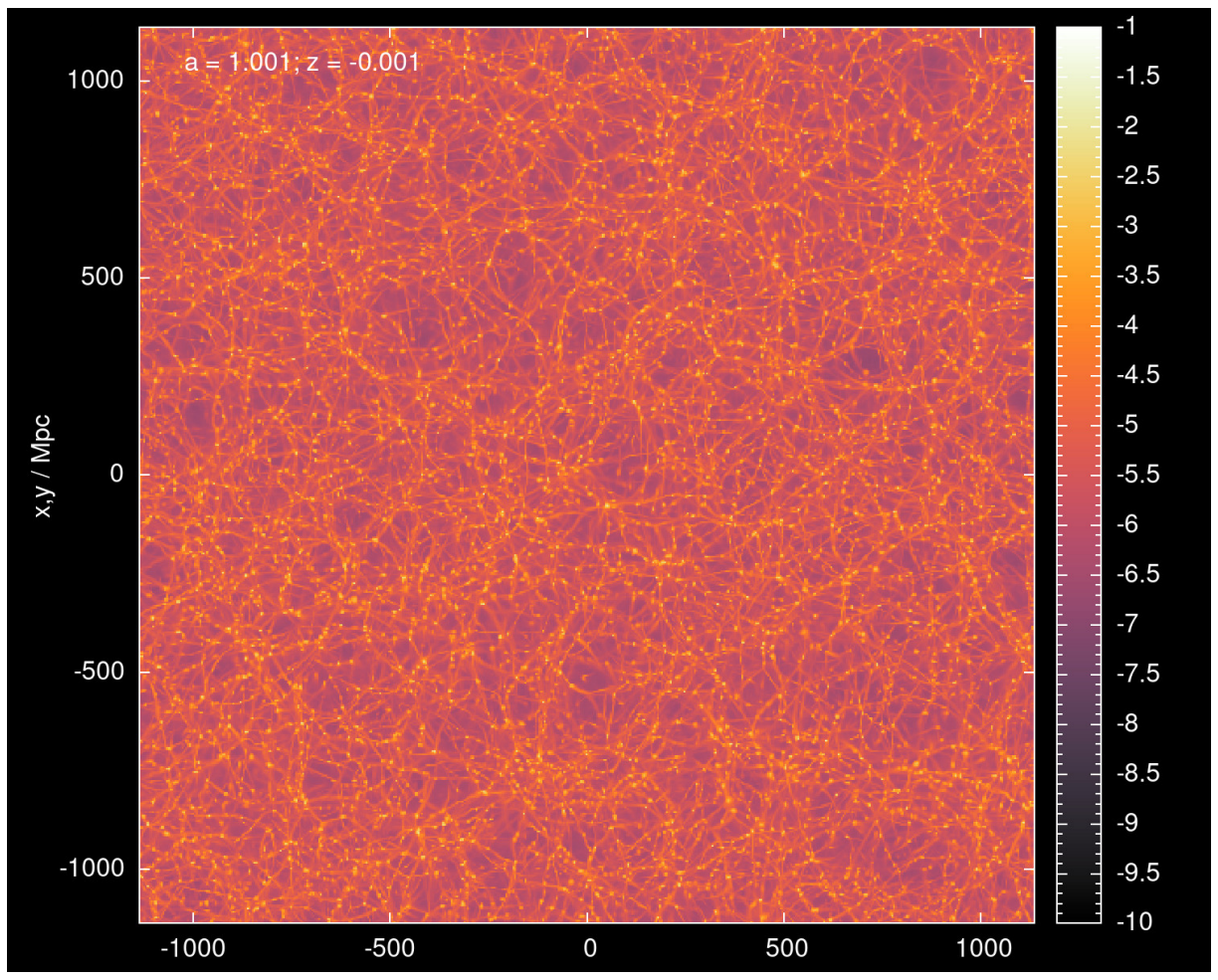

**Figure 50:** Snapshot at redshift $z = 0$ of the density contrast of the hybrid $\nu$HDM cosmological model. The homogeneity scale is reached in larger scales than the typical $\approx 250$ Mpc in the ΛCDM model. The color-bar is in log scale with units of $M_{\odot}/\mathrm{kpc}^2$.

Last but not least, until a proper covariant MOND theory is invented to yield the AQUAL or QUMOND equations, and from which cosmological initial conditions can be generated, there are two ways to carry out cosmological MOND simulations: either with idealized initial conditions [188] or with realistic ones that fit the CMB power spectrum [1266]. At the moment, there are no available packages to deliver a density and velocity field with random perturbations which could be amplified with MOND gravity to tackle problems like the high redshift galaxies observed by JWST [1267]. Ref. [1268] have proposed hybrid ideas to address cosmology, comprising sterile neutrinos to match the temperature fluctuations of the CMB. Combining a HDM component with MOND is a possible alternative but one should be able to distinguish effects from both contributions, as illustrated in Fig. 50. The reader should be warned that the bigger part of the available open-source packages are gauged with respect to the ΛCDM model and the FLRW metric; they might not be optimally adapted to a MONDian framework.

Concerning cosmological simulations, identifying the bound structures (equivalent to DM halos in ΛCDM) stands as a major problem. Delicate patches offer narrow possibilities to detect “galaxies” or “clusters of galaxies”. For instance, AHF has been used, while modifying the last step to check whether the structure is bound or not, since there is no version with MOND gravity. Because MOND low-mass structures are generally more bound, due to a stronger self-gravity, there could be a low-mass bias in these estimations [929, their section 2.5].

Every simulator should be aware of the PoR computation costs, which is determined by the level of refinement and the number of particles: Indicatively, Ramses [51] needs approximately, with MPI, memory requirements of:

$$1.4 \left(\textbf{ngridmax } /10^6\right) + 0.7 \left(\textbf{npartmax } /10^7\right) \text{ Gb per CPU}, \tag{271}$$

for N-body and hydro runs. The parameter **ngridmax** denotes the maximum number of grids (or octs) that can be allocated during the run within each MPI process and the **npartmax** is the maximum number of particles of all types that can be allocated during the run within each MPI process.

The user is advised to cast 10% more memory due to the MPI functionality. For example, hydrodynamical integrations of refinement level 10 (*levelmax = 9*), a *boxsize* of 750 Mpc/$h$ and number of particles = $256^3$ (= 16,777,216 = *npart*) reached a total of 36 Gb per CPU for 16 tasks on 4 nodes, summing up the memory requirements up to $\approx$ 600 GB for a single run. For bigger boxsizes of 1.5 Gpc/$h$, with the same number of particles but with worse spatial resolution ($\textit{boxsize}/2^{\textit{levelmax}} \approx 3$ Mpc/$h$), the memory cost was approximately 4.2 Gb per CPU for 16 tasks on 4 nodes.

The Ramses code has also been used to test propositions of MDM models. A successful simulation with this code of the dipolar dark matter (a model of MDM in standard GR) has been carried out, as described in Sect. 5.6.1. This first simulation considers a spherically symmetric configuration in the deep MOND regime (dwarf galaxy). The dynamical instability predicted analytically is retrieved in the simulation, and the baryonic galaxy dissolves in less than a Hubble time [1218]. It is likely that this instability would disappear when taking better account of the transition between the deep-MOND regime (where the instability is created) and the Newtonian regime. Further simulations are required to test fully the model.

### 6.1.6 RAyMOND

RAyMOND [401] is another extension of the Ramses AMR code which includes both a QUMOND solver and an AQUAL solver. This code has been used for N-body only idealized galaxy simulations [1269] and gravity-only cosmological simulations [1270]. In some simulations, the critical MOND acceleration was varied with time, linearly with the scale factor. One of the main results was much larger relative velocities between galaxies, at cluster-scale in MOND than in ΛCDM, especially at late time, and this might be a stringent test of gravity. The AQUAL solver provides extra possibilities to probe which MOND theory is more appropriate to the relevant scales (for galaxies or cosmology). Comparisons with PoR runs should be made in the future to verify how consistent the codes are and uncover elemental differences between the two.

[51] https://ramses-organisation.readthedocs.io/en/latest/wiki/Amr.html

### 6.1.7 PySCo

The Python code PySCo [1271] is a multi-threaded N-body only cosmological simulations code using the PM method, but without AMR. As well as Newtonian gravity, various other MG models are available, including QUMOND.

Taking advantage of its agile computational capabilities, PySCo is ideal for matter power spectrum calculations. Although the underlining cosmological model remains open, the user can choose between different MOND transition functions and Friedmann parameters, exploring multiple configurations and distinct box-sizes. Its efficient design provides an exceptional apparatus to compare with expensive and heavier hydrodynamical integrations of PoR.

The backbone of PySCo is the FLRW metric. It delivers information regarding the background evolution of the chosen cosmology. Importantly, the input power spectrum should be given at $z = 0$ and calculated by the standard cosmology software like CAMB [1272], CLASS [1273] or MUSIC [1274]. PySCo is going to work backwards with 1st order Lagrangian perturbation theory (or 2nd or 3rd order). It is frequently assumed to begin with $\Lambda$CDM initial conditions but alternative setups [1268] with sterile neutrinos have been proven capable to conform to the standard Big Bang, inflation and CMB physics too, see Fig. 51.

The comparison of all presented codes is summarized in Tab. 10.

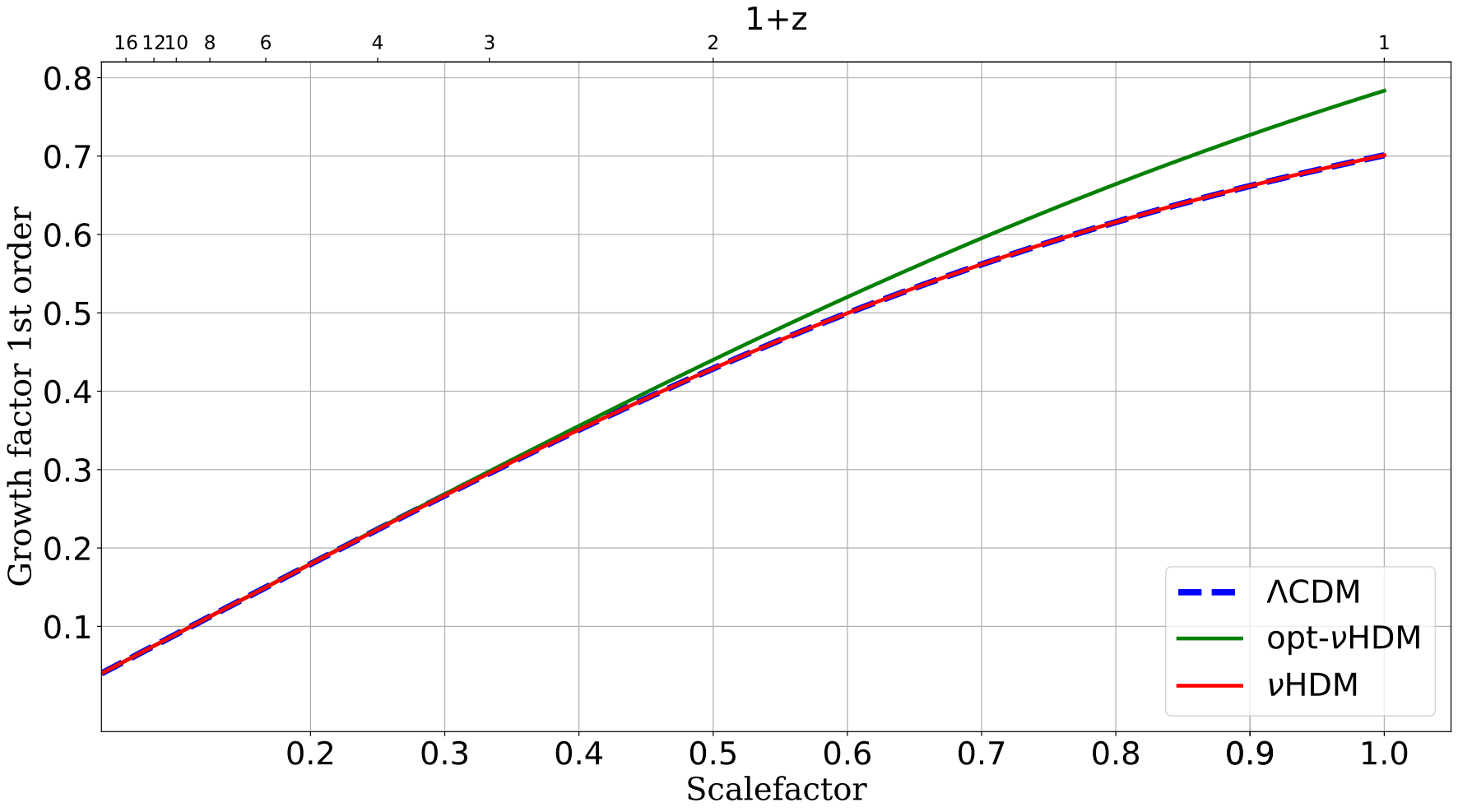

**Figure 51:** PySCo example output for 3 different cosmologies. The $\nu$HDM and opt-$\nu$HDM models rely on MOND, while the blue dashed line refers to the $\Lambda$CDM model. The $\nu$HDM model, having identical $\Omega_m$ and $\Omega_\Lambda$ as the $\Lambda$CDM model, exhibits similar growth throughout the whole evolution. On the other hand, the opt-$\nu$HDM model is a much heavier universe with $\Omega_m \approx 0.5$, so it predicts a more rapid growth of structure at the 1st order of linear perturbation theory. The growth factor describes how the density fluctuations grow over time in an expanding FLRW universe and is defined [187] as: $g\left(\Omega_m, \Omega_\Lambda\right) = \frac{D}{a} = \frac{5\Omega_m}{2} \int_0^a \frac{dx}{x^3 H^3(x)}$.

**Table 10:** Summary of the codes' properties. All codes can solve for Newtonian gravity.

| **Name** | **Gravity** | **Type** | **Parallel** | **Gas dynamics** | **Stellar evolution** | **Ref** |
| --- | --- | --- | --- | --- | --- | --- |
| N-MODY | AQUAL | PM | ✓ | ✗ | ✗ | [1246] |
| FMG | AQUAL | AMR | ✓ | ✓ | ✓ | [135] |
| AMIGA | AQUAL | AMR | ✓ | ✗ | ✗ | [1256] |
| MONDPMesh | QUMOND, AQUAL | PM | ✓ | ✗ | ✗ | [1257], (a) |
| PoR | QUMOND | AMR | ✓ | ✓ | ✓ | [1039] |
| RAyMOND | QUMOND, AQUAL | AMR | ✓ | ✓ | ✓ | [401] |
| PySCo | QUMOND | PM | ✓ | ✗ | ✗ | [1271], (b) |

QUMOND runs more rapidly than AQUAL. The physics is more resolved with AMR than with PM and more complete with gas dynamics and stellar evolution

(a) https://github.com/Joost987/MONDPMesh

(b) https://github.com/mianbreton/pysco

## 6.2 Tests using galaxies

**Contributors:** Francoise Combes, Srikanth Nagesh, Pierfrancesco Di Cintio, Michal Bílek, Tahere Kashfi

MOND is providing a boosted gravitational force at low acceleration, solving the problem of flat rotation curves in disk galaxies without DM. However, the self-gravity of galaxy disks is then much higher, while there is no spheroidal DM halo to stabilize them. The disk dynamics, their stability, and spontaneous development of non-axisymmetric features, like spiral waves and bars, might be a way to discriminate between gravity models. Also very different is dynamical friction, controlling galaxy mergers, or internal processes in galaxies.

### 6.2.1 Secular evolution of galaxy disks

**Frequency of bars as a function of type:** Observations show that two thirds of disk galaxies in the local Universe host a central bar. About one third are strong bars and another third intermediate-strength bars [1275, 1276]. In addition, there exist about 20% of double bars [1277]. The bar fraction depends on the host properties, such as the atomic gas content [1278]. With HST galaxy surveys, it was discovered that the bar fraction decreased significantly with redshift [1279]. However, when NIR rest-frame became available with JWST, the bar fraction at high redshift doubled [623].

All these observations are potential probes of the gravity model. The bar frequency and strength should be studied widely through MOND simulations as a function of mass, type, gas fraction, and redshift, both in isolated galaxies, and in rich environments, to probe the EFE.

**Disk Stability against bar formation:** The stability of spiral disks in MOND has been investigated by several works, and is quite different from the standard $\Lambda$CDM scenario. The first study by Ref. [134] considered a thin disk, ignoring the z-dependent dynamics, and their halo was only an analytical potential in the Newtonian case. They show that disks in the MOND regime are more stable, in the sense that the Toomre Q-parameter could be chosen lower than in the Newtonian case, to obtain the same stability level. However, this result was mainly due to the reductive hypotheses made. As for instability to bar formation, they also find a smaller growth rate in the MOND regime, concluding that spiral disks in MOND are more stable. With fully consistent numerical simulations, Ref. [135] find that MOND disks are more unstable than the Newtonian ones, and they develop a bar instability sooner, for the same initial conditions. The latter is first constructed with a baryonic disk in MOND, stabilized with the Q-Toomre criterion, with a flat outer rotation curve. Then, the same disk is considered in the $\Lambda$CDM model, with an added DM halo radially distributed to fit the same rotation curve.

A simple but powerful criterion for the global stability of exponential galactic disks is the Efstathiou-Lake-Negroponte criterion [1280]. The criterion introduces the stability parameter $\epsilon$ as

$$\epsilon = \frac{V_{\rm max}}{\sqrt{G\, M_{\rm d}/R_{\rm d}}} \tag{272}$$

where $V_{\rm max}$, $M_{\rm d}$, and $R_{\rm d}$ refer to the maximum rotational velocity, the stellar disc mass, and the radial scale length of the exponential disc respectively. This criterion is based only on the global properties of the galaxy, which can be directly inferred from observations – an advantage particularly relevant for gas-poor discs, which tend to exhibit exponential profiles more closely than gas-rich systems [see, e.g., 20]. The performance of the Efstathiou-Lake-Negroponte criterion has recently been evaluated using the TNG50 cosmological simulation. Despite the inclusion of numerous complex physical processes in this simulation – such as feedback and galaxy mergers – the criterion successfully identifies about 75% of strongly barred and 80% of unbarred galaxies [1281]. However, stability appears more complex than just depending on a single criterion [1282]. Drawing implicit dependence on the gravitational force, the Efstathiou-Lake-Negroponte criterion offers a potential diagnostic for testing different gravitational theories. In this context, Ref. [1283], conducted a suite of numerical simulations to investigate the stability of stellar discs against bar formation within both the $\Lambda$CDM and MOND frameworks, with the aim of deciphering the meaning of the Efstathiou-Lake-Negroponte stability criterion within these two paradigms. These gas-less simulations confirm that bars develop significantly more readily in MOND than in the DM case [135], particularly in gas-poor systems. As expected, galaxies with large $\epsilon$ values remain stable in DM simulations. However, in MOND, all stellar discs are self-gravitating, and gas-poor galaxies appear inherently prone to bar formation.

The time evolution is very different in the two scenarios, MOND and CDM. As the bar has tendency to weaken, because of heating, and disk thickening due to z-resonances, the live DM halo (that is simulated with particles and not as a rigid potential) is able to accept angular momentum from the bar particles, and to re-enforce the bar strength. A detailed bar strength history has then to be worked out, to compare with the observed bar fraction statistics. However, the introduction of gas dynamics is quite important in the stability of bars, as shown by Ref. [323]. The bar exerts gravity torques on the gas, driving it toward the center. At the same time, the bar accepts angular momentum and is weakened. It requires new gas accretion from cosmic filaments or companions to strengthen the bar again, or trigger a new bar instability. Averaged over a series of models representing the Hubble sequence, the MOND models have more bars, and stronger bars, than the equivalent Newton models, better fitting the observations [323]. The length of bars can also vary [1262]. Given the highly varying gas fraction with redshift, this kind of study must be extended to cosmological simulations of galaxy formation in MOND.

Ref. [1262] run hydrodynamical simulations of disc galaxies with stellar mass $10^7 \leq M_* \leq 10^{11} \mathrm{M}_\odot$ in MOND and find that 3 out of 5 models form strong bars, with their average bar strengths decreasing with stellar mass. This is in agreement with observations that show that the barred galaxy fraction in the local Universe peaks at stellar mass $M_* \approx 10^{9.78}\ \mathrm{M}_\odot$ [1276]. The authors also note that the bar strength decreases with time which could be either due to lack of angular momentum absorption by the disk, and/or due to enhanced gas inflow into the central regions that can weaken bars over time. This requires a detailed study on angular momentum exchange in MOND galaxies. However, on the first outlook, the inflow of gas weakening the bar seems more plausible as $N-$body simulations of barred galaxies in MOND show that bars evolve with roughly constant strength throughout the simulations, while their $\Lambda$CDM counterparts show increasing bar strength with time [135, 1283]. This has potential implications that even bars weaken over time in gas poor galaxies, and cosmologically it could mean that galaxies at lower redshifts should have lower bar strengths compared to their high redshift counterparts in MOND. This is of course based on idealised galaxies that have no gas accretion, whereas real galaxies constantly accrete gas, and studies show that cold gas accretion can reinforce a weakened bar [1284]. So far we have discussed only isolated galaxy simulations without including the EFE from the environment, which can play an important role in the stability of disks. For example, Ref. [170] investigate the disk properties of M33 and show that their model with a constant EFE better reproduces observed disk properties (e.g. weak bar, velocity dispersion), compared to its isolated counterpart. In both isolated and the EFE case, the bars are weak at the end, but the latter case has an overall higher bar strength, emphasizing the role of EFE on disk stability.

Gas inflows driven by bars produce accumulations at rings or pseudo-rings at Lindblad resonances, and MOND models can reproduce observed morphologies quite well, as was found before in the Newtonian dynamics [323]. However, the formation of rings depend on the gas physics considered. In Lagrangian codes using smoothed-particle hydrodynamics, such as Gadget, gas particles are considered like clouds, which collide and dissipate energy in shocks, but infrequently. In the adaptive-mesh-refinement (AMR) codes, such as Ramses, the gas is more dissipative, and hardly remains in gaseous rings, to form stars [1285].

**Pattern speed of bars and dynamical friction:** Studies on dynamical friction in MOND compared to Newtonian gravity with DM have led to seemingly conflicting results. Early theoretical studies [331, 1286] suggested that dynamical friction might be stronger in MOND for very small perturbations, implying that GCs or small galaxies could quickly spiral inward. However, more realistic simulations [135, 1252] found the opposite: dynamical friction is actually weaker in MOND when considering full galaxy systems or stellar bars, because MOND galaxies lack massive DM halos that absorb angular momentum. As a result, dynamical friction timescales are longer in MOND, when perturbations are strong, meaning that satellite galaxies and bars retain their angular momentum longer than in DM-dominated systems. In the small perturbation limit, gas physics and star formation feedback have to be taken into account [1287].

The dynamical friction from the DM halo slows down bars, and observations of fast bars put constraints on the amount of halo mass in the central parts of disks [1288]. Observations favor MOND, where bars are not slowed down [135, 613]. However, bar life-times may be short, and faster bars can be triggered by gas accretion [1284]. Therefore, a statistically significant number of MOND simulations are required to finalize the constraints [613], together with a method to measure pattern speeds at high redshift [1289].

The measurement of pattern speeds in barred galaxies within the IllustrisTNG and EAGLE cosmological simulations indicates that bars are slow relative to observational results [614]. A similar behavior has also been reported in the FIRE-2 cosmological zoom-in simulation [1290]. The only cosmological simulation that claims to avoid this tension is Auriga [1291]. However, this comes at the expense of host galaxies violating the commonly used abundance-matching relation, in the sense that they are more baryon-dominated systems.

The redshift evolution of bar pattern speeds in the TNG50 cosmological simulation has been studied in [1292] and [1293]. By analyzing the merger trees of galaxies, Ref.[1292] shows that dynamical friction is the main mechanism behind the increase of the mean pattern speed with redshift in TNG50. This behavior provides a clear prediction of $\Lambda$CDM, namely that bars rotate faster at higher redshifts. This is not expected in MOND. Future high-redshift observations of bar pattern speeds are therefore necessary to determine which paradigm is more consistent with the data. It should also be noted that factors other than dynamical friction, such as AGN feedback, may contribute to the slowdown of bars [1293].

Another effect of the corotation resonance with the bar, is the efficiency of radial migration. Simulations show that the radial migration is much more pronounced in the MOND regime compared to the CDM one [1294], and the main parameters are the contrast of the spiral structure, and the position of the resonance.

**Vertical instabilities, and box/peanut bulges:** When comparing simulated spiral disks in the MOND and Newton regime, it is possible to distribute particles with the same positions and velocity field in the disk. However, the vertical dynamics could help to distinguish the two scenarios [1250]. Vertical resonances with the bar induce a box/peanut shape, which are quite similar in the two models [135, 613]. A comparison between bars simulated in the MOND and ΛCDM scenarios is displayed in Fig. 52. One striking feature is the disk extension, which is much larger in MOND.

However, if dynamical friction can slow down the bar in the ΛCDM model, the box/peanut shape evolves in radius, forming progressively at larger radii, leading to a larger pseudo-bulge. Larger and ubiquitous bulges may form in the ΛCDM model, due to dynamical friction of high-redshift clumps against the DM haloes [324]. To better compare with higher statistics the models to observations, a MOND N-body hydro-simulation is required in the cosmological context.

### 6.2.2 Merger-driven galaxy evolution

**Merger timescales and tidal features:** One of the largest dynamical differences between the ΛCDM model and MOND in regard to interaction between galaxies is the dynamical friction. Dynamical friction is crucial to determine the merger time-scale in a galaxy interaction. This effect could rule out one or the other models.

In the CDM model, the galaxy discs are embedded in massive halos of particles mostly in brownian motions with little rotation. The halo particles are able to accept the angular momentum of the orbital motion of the interacting galaxies. In the MG models, DM halos do not play a role, and the merging time-scale is much longer. Inside galaxy disks, the baryons are dominated by ordered motions, through rotation, and the orbital angular momentum must be conveyed away by outer disk particles, through tidal tails and perturbations. The process is much less efficient and depend strongly on the orientation and rotation sense of the galaxy disks.

The dynamical friction in MOND has first been studied in the approximation of weak linear perturbations, in the deep MOND regime. This is adapted to the infall of GCs in a dwarf galaxy, and the conclusion is that the infall time-scale is shorter, and dynamical friction stronger in MOND in those conditions [1286]. However, these approximations do not apply to usual galaxy interactions, and the N-body simulations of the prototypical antennae system show that the dynamical friction is weaker and the merging time-scale longer in MOND [333, 863, 1252]. They do not apply either to the slowing down of bars in spiral galaxies, which remains a problem for CDM models [135, 1295], except for gas-rich barred spirals [615]. The very different time-scales for dynamical friction with MOND in these two application domains are explained by the fact that with very small perturbations, there remains a very massive baryonic background to accept angular momentum, and it does so with the boost of MG in its deep regime. When the bar is strong, and the companion massive, it is not the case, and the DM halo is then strongly missing to provide the main friction [331]. To better compare the merger frequencies in the two gravity models, cosmological simulations of galaxy formation and evolution in MOND should be carried out.

It is also interesting to test whether tidal tails and bridges have the same extensions and contrast in the two models. The observations show that tails can be quite extended [1296]. Interacting systems have been simulated many times in Newtonian gravity, not only in cosmological context, but also isolated with high spatial resolution. Studies of all halo parameters show that extended flat rotation curves, with dominating halos at large distance are not favorable to long tails. Observations are recovered when halos are cut off at the disk edge, or when the disks dominate in mass until their edge [865, 1297]. With MOND, the right tail length could be recovered as well as in the DM model [333]. The dynamical friction time-scales are however completely different: in the DM scenario galaxies merge in $\sim$ 200 Myrs, while in MOND, it is a few Gyrs, when the impact parameter is about equal to the visible radius of the Galaxies, and larger than the Hubble time if the impact parameter is larger. TDGs can be naturally formed at the tip of the tidal tails, in MOND, while it requires an extended DM halo in a $\Lambda$CDM model [1298]. TDGs formed in MOND are quite compatible with observations, although they are frequently out of equilibrium, and do not follow the BTFR [336]. It is unlikely that tidal debris or tidal streams could distinguish both models from the shape of their potentials, given the large number of parameters [320, 1299].

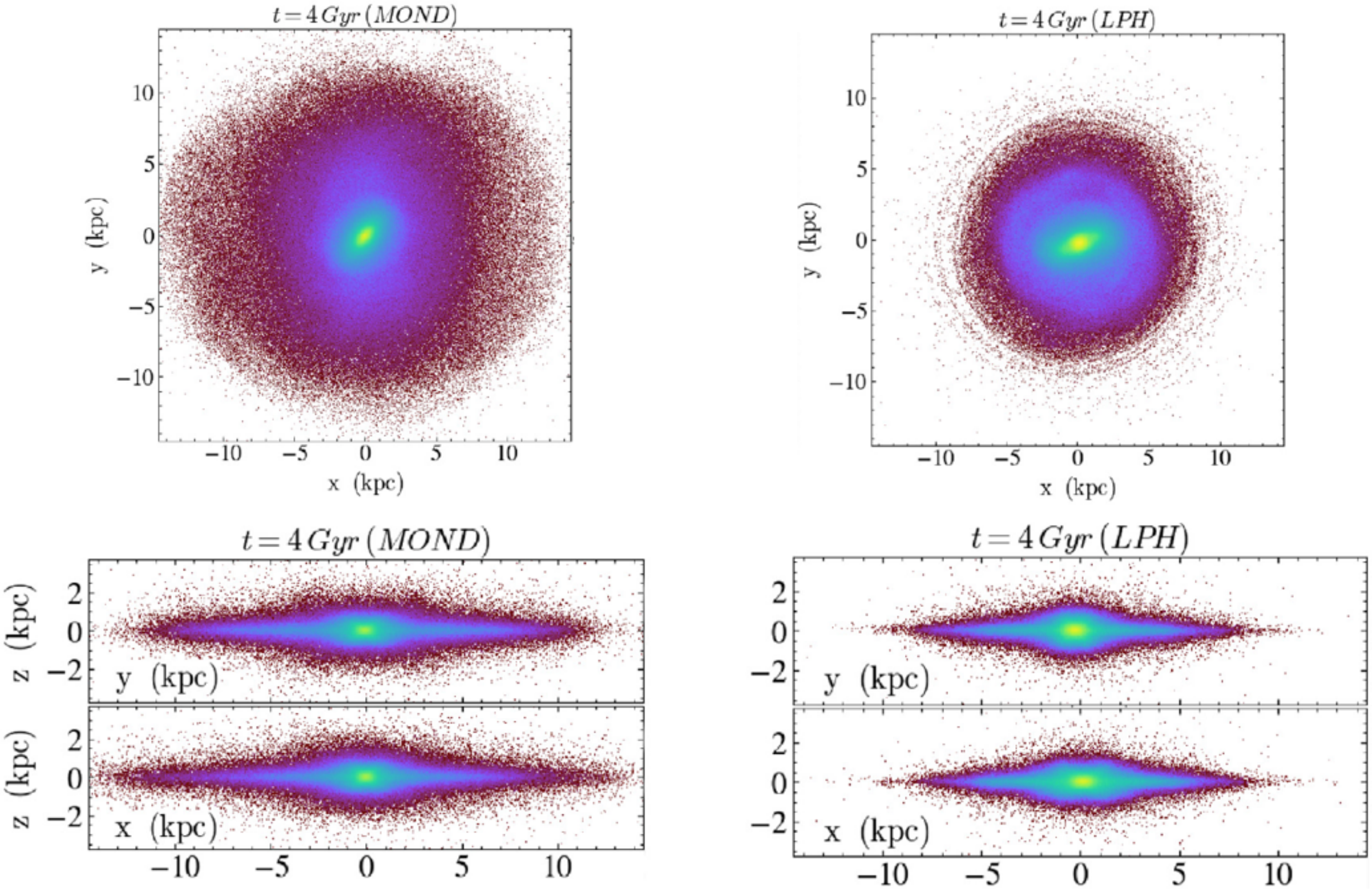

**Figure 52:** Bar formation simulation [613] in MOND (left panel) and CDM with live DM halo (right panel). The disk in the MOND scenario is much more extended, since the bar gives its angular momentum to the disk particles to grow, while in the CDM scenario it grows by transferring angular momentum to the DM halo particles. Reproduced from Ref. [613].

The merger between a small satellite and a massive ETG form a series of stellar shells, in a phase-wrapping mechanism, that can yield the age of the merger [852]. Shells are formed easily in MOND, with a distribution compatible with observations [854, 1300]. However, the radial position of shells depends also on the dynamical friction exerted on the satellite, when only a few shells have formed, and the number of parameters is again large [1301].

Collisional ring galaxies, like the Cartwheel, are formed in a head-on collision between a primary massive galaxy, with an intruder of at least one tenth of its mass [1302]. In MOND, these collisions encounter some specific constraints. Because of the EFE, the PDM around the intruder is suppressed when the galaxies approach each other. The intruder appears less massive if interpreted with ND and the collisional ring is less contrasted [1303]. It results from the simulations that collisional rings should be rarer in MOND than in the standard DM model. It is even more difficult to form collisional rings in the deep MOND regime.

Numerical simulations offer a powerful tool to test galaxy dynamics with MOND, compare with $\Lambda$CDM, to find their relative weakness/strength. With interactions and mergers, it is not yet possible to discriminate between the two models. But some points have to be explored, in particular the fact that mergers in MOND are more difficult to obtain because of the weaker dynamical friction. Large differences are expected in the cosmic merger history, which is now still degenerate. The fraction of galaxies showing signs of interaction might be observed equal in the two scenarios: in the CDM model, the duration of each merger is short, but their number is high, while in MOND the number of mergers is small but each lasts a longer time. Starbursts occur at each pericenter, but the number of pericenters during a galaxy interaction is quite different in the two models. Mergers in a cosmological context should be simulated with MOND. A possible test is to determine observationally the number of mergers, as a function of mass, that galaxies experience during their life time.

Since the EFE and the dynamical friction are key factors to predict the specific results of a galaxy interaction with MOND, it is necessary to build a library of galaxy interaction and mergers, varying morphological types, mass ratios, and geometrical parameters of the encounter. Such a library of mergers (GALMER) has been performed with Newtonian gravity and DM [1304], and a similar project will be very fruitful with MOND in the near future.

Nearly radial collisions of galaxies often form tidal shells. The radii of the shells depend on the time since the merger and the gravitational potential of the host galaxy. This makes them useful both for investigating galaxy evolution and testing various gravity theories. The simulations of the prototypical shell galaxy NGC 474 showed that MOND can reproduce many morphological and kinematic details of the galaxy [859]. The same work showed reproducing certain features in the galaxy might be a distinguishing tool between MOND and Newtonian gravity, which must be investigated by exploration of the parameter space of the simulation. Analytic models of shell evolution can be highly useful in finding initial conditions of the simulations aiming to reproduce concrete observed galaxies [851, 859, 1300].

Galaxies can be deformed in a characteristic way by the EFE. The outer isophotes of the affected objects are predicted to be lopsided in the direction approximately away from the source of the external field. The typical subjects involve GCs [151] and dwarf satellites [672] of massive host and the galaxies in clusters [164, 1269]. Because of the geometry of the deformation, it is more promising to look for it among the satellites of nearby external galaxies than around the MW [672]. A tidal stream has been predicted to extend from the Fornax dwarf galaxy, which might be detectable in existing data [672].

**Tidal dwarf galaxies, DM-free objects:** Interesting test of MOND versus CDM can be performed thanks to special objects, where no DM is expected in the standard model, such as TDGs formed during a galaxy-galaxy interaction [1305]. TDGs result from the collapse of dissipative gas debris coming from the disks of spirals, where there is no DM. They are expected to be devoid of the non-dissipative CDM because such DM is not part of the rotation-supported galactic disk, but distributed in a pressure-supported spheroidal halo.

For their formation in the first place, the simulations by Ref. [1298] require that the DM halo of the parent galaxies are very extended. Then the star forming clumps, devoid of DM, can survive for a sufficient time. These clumps constitute dwarf galaxies, and the observation of their rotation curves may be a test for MOND: indeed, if they are in the deep MOND regime, they should show the presence of “dark matter”, while this is not expected in the CDM scenario. However the difficulties are numerous, since these systems are very light and small, and the observations lack in sensitivity and resolution. Some studies conclude that TDGs appear to have DM and therefore are favoring MOND [334, 335, 363]. Others come to the opposite conclusion, that TDG rotation curves can be reproduced with only baryonic matter [336]. However, these TDGs are still quite close from their parents, and they are not in virial equilibrium; moreover, they are subject to the EFE, and the topic is still open.

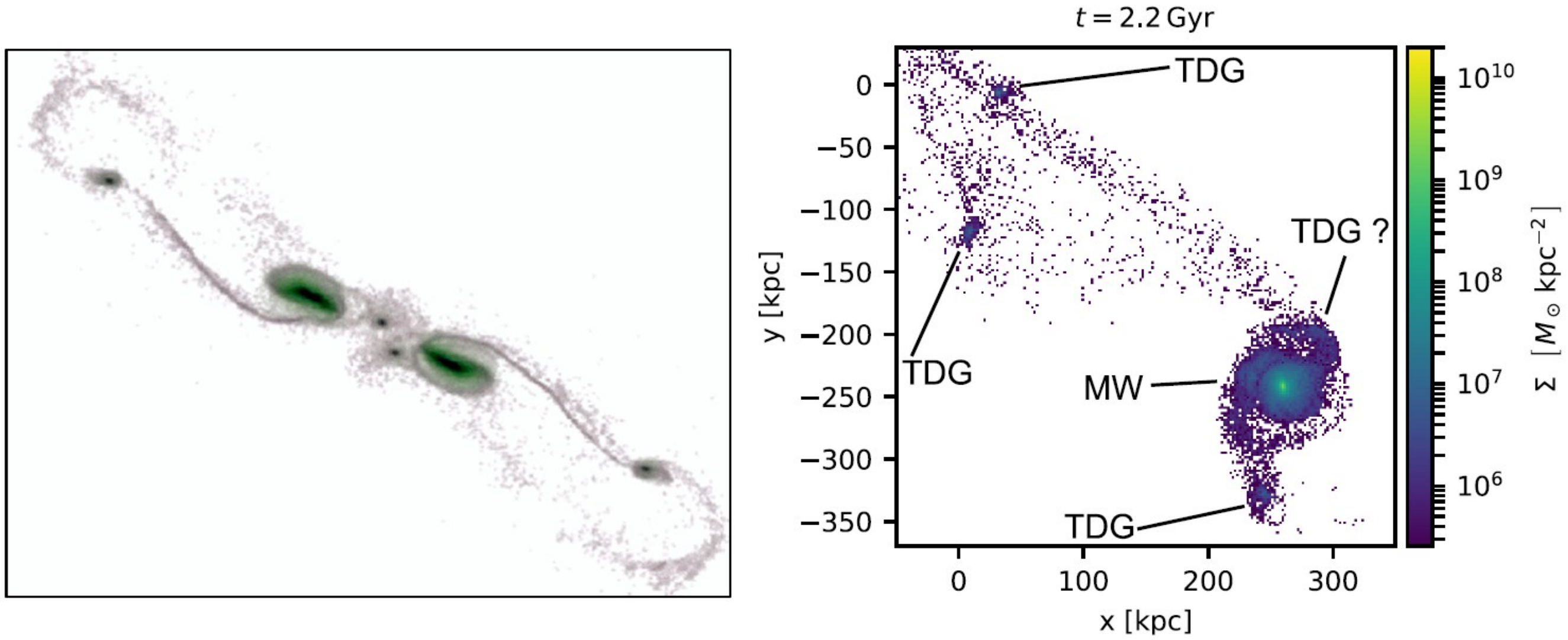

**Figure 53:** Formation of TDGs in MOND numerical simulations. Left panel: Formation of TDGs during a major merger, simulated with the FMG code using AQUAL. The simulation includes both stars and gas. Adapted from Ref. [333]. Right panel: Formation of TDGs during a MW-Andromeda interaction. The encounter was computed with the PoR code using QUMOND. Only collisionless particles were considered. Adapted from Ref. [402].

The formation of TDG in MOND was found to be favored with respect to CDM, since in a merger, the orbital angular momentum must be taken by the baryons, instead of DM. This means that baryonic clouds will be thrown away, at large radii. Simulations with gas formed TDG at the end of tidal tails [333]. The encounter between the MW and M31 was simulated with MOND, without gas, and some temporal condensations formed among the tidal streams, after 2 Gyr [402], as seen in Fig. 53.

Cosmological simulations in the TNG50 project have identified some dark-matter free dwarf galaxies, forming at the tip of the jelly-fish extended tail, or ram-pressure-formed dwarfs [1306]. Ref. [1307] demonstrated the validity of the dual dwarf galaxy theorem using Illustris simulations in which the TDGs have, for the same baryonic mass, a smaller radius than primordial (i.e., DM-dominated) dwarf galaxies. More of these simulations should be done, to find TDGs, both in the Newton+DM scenario, and in the MOND model, to try disentangling the models.

### 6.2.3 Low-mass and low-surface-density systems

**Dynamical friction on globular clusters:** GCs are frequently observed in dwarf galaxies, and one of the prototype is the Fornax dwarf [1308]. Since dwarf galaxies are dominated by DM, the time-scale of GC decay through dynamical friction is smaller than the life time of the galaxy, and all GC should merge into the center. One solution is that the dwarf is out of equilibrium, being disrupted by its central galaxy. The GC decay within the body of the galaxy should be even faster in MOND than in CDM, since the friction is in the small perturbation regime.

N-body simulations with the PoR code of gas-poor UDGs have shown that the sinking of GCs initially progresses quickly, following the analytic prediction, but once the GC moves within about one effective radius, the dynamical friction becomes ineffective, which is known as the core stalling [1309, 1310]. The same effect is however not guaranteed for all galaxies. In disky gaseous dwarfs [1287] and in the Fornax dwarf galaxy [672], it is not sufficient to explain the surviving of the GCs. In gaseous dwarf galaxies, another mechanism can be invoked, the star formation feedback: explosions of supernovae are quite impactful in the shallow potential of dwarfs. This has been simulated with the PoR code through hydrodynamics, star formation and feedback [1287]. The energy of the supernovae explosions produces fluctuations in the gravitational potential, that prevent the GC from sinking to the center. This is even more efficient in the CDM model than in MOND. This might be a solution for the less massive GC, but not for GC masses higher than $4 \times 10^5$ $M_\odot$. The outcomes of similar simulations depend on the implementation of the gas physics. The GCs of the Fornax dwarf can be explained in MOND due to the combination of the specific conditions of its formation and the tidal forces from the MW. The problem should be investigated further, with more realistic simulations, releasing simplifying assumptions.

**Low-surface-brightness and dwarf galaxies, gas-rich or not:** LSB galaxies constitute a significant fraction of the galaxy population. The internal accelerations of LSB galaxies are typically lower than $a_0$, placing them in the deep-MOND regime. They are typically located in sparse environments, and have higher reservoirs of gas than their HSB counterparts [1311]. Observations show that LSB galaxies also host bars, which in MOND is more likely because of higher disk self-gravity, but their presence raises important question about the survivability of bars due to their high gas fractions. All this discussion is centered around secular formation of bars, but bars are also shown to be formed due to tidal interactions. In the $\Lambda$CDM context, tidally formed bars seem to be longer and slower compared to secular bars [1312], but the situation is less clear in MOND. In parallel to tidal triggering of bars, it is also important to test the role of environment on bars in MOND, especially since galaxies are more susceptible to tides in MOND. Ref [293] run hydrodynamical simulations of a gas-rich LSB AGC 114905, with and without EFE. The authors find that the system deviates from initial axisymmetry in both cases, which can plausibly lead to an overestimation of inclination and subsequently an error in the estimation of the rotation curves. This strong deviation from axisymmetry is rather unique to MOND due to a higher self-gravity of the disc. Another important result is that under the influence of EFE, a clump of gas detaches from a spiral arm like structure in the main disc and becomes a self-gravitating, star forming region. This raises an important question about the nature of formation of satellite galaxies, in particular TDGs in MOND (see Sect. 6.2.2). Such a phenomenon could also arise due to numerical issues in the simulations and thus needs to be investigated in more detail.

### 6.2.4 Cold collapse and dynamical instabilities

MOND is characterized by a departure from the $1/r^2$ force law in the weak field regime, where a $1/r$ trend becomes evident. It is natural to ask how the collective relaxation processes and the dynamical instabilities work in (the different formulations of) MOND and what are the differences with respect to the purely Newtonian case with (or without) DM. Ciotti and collaborators [1247, 1251, 1313] and more recently [1248, 1249] performed extensive studies on the dissipationless collapse as well as the onset of the radial-orbit instability in the AQUAL formulation of MOND using the code N-MODY. The main results of these works are as follows

- Starting from spherical cold initial conditions (i.e. vanishing initial kinetic energy $K$), the initial stages of the violent relaxation process, as quantified by the evolution of the virial ratio $2K/|W|$, where $W = \sum_i \mathbf{x}_i \cdot \mathbf{g}_i$ is the virial function, is faster in MOND with respect to baryon-only or baryon+DM Newtonian systems. The subsequent phase-mixing regime on the contrary is always much less effective in MOND, with remnant oscillations even at late times ($t$ larger than, say, 100 crossing times.).

- The end products of MOND collapses are characterized by a large degree of radial velocity anisotropy with respect to their Newtonian counterparts, and typically tend to assume nearly prolate shapes.

- The halos of the equivalent Newtonian systems (i.e., same baryon distribution and gravitational potential due to the assumption of a DM halo) of models produced by a MOND collapse have always a cored inner density profile, or a cusp shallower than $\gamma \approx 0.3$.

- MOND collapses with initial conditions presenting sub clumps typically produce flat end states with persistent sub-structures that are not disrupted by tidal forces.

- In general, for a fixed (baryon) density profile, MOND models are able to sustain a larger amount of kinetic energy stored in radial motion, while being substantially more prone to radial-orbit instability than their parent, equivalent Newtonian systems with DM.

Moreover it appears that, while being more efficient than a baryon only Newtonian case, MOND dynamics happens on longer time scales, both in natural units and in terms of dynamical time scale. The reason of such difference with respect to the classical Newtonian picture is ascribed to the more long-range nature of the MOND force, rather than to the non-linearity of its field equation in all its different formulations. Numerical work on additive long-range forces of the form $1/r^{\alpha}$ (with $-1 \leq \alpha < 3$) [1314–1317] evidenced that the stronger the departure from the $1/r^2$ force in the direction of $\alpha = -1$, corresponding to an harmonic oscillator system where no instability takes place, the less effective becomes the phase-space mixing and the whole relaxation process. Surprisingly, the phase-space structure of the products of cold collapses in the $\alpha = 1$ case, associated to a logarithmic inter-particle potential and thus close to the non-linear DML of AQUAL and QUMOND bear a strong resemblance to what one obtains from simulations in the DML using N-MODY.

**Initial cloud collapse to form early-type galaxies in MOND:** The collapse of initially isolated, non-rotating post Big Bang gas clouds under MOND gravity has been explored as a formation pathway for ETGs [1261]. The simulated systems form the bulk of their stellar mass on short timescales, comparable to the star formation timescales inferred for observed massive ETGs, and reproduce the observed downsizing trend, whereby more massive galaxies form their stars on shorter timescales and at earlier epochs. The resulting systems are initially compact; while their effective radius-mass relation falls below the observed present day relation, subsequent size growth through minor mergers remains possible. A subset of the simulated systems matches the properties of compact massive relic galaxies such as NGC 1277 [1318], the largely unaltered local descendants of the compact massive galaxies of the early universe, for which recent kinematic analyses indicate baryon dominated dynamics [578].

The structural and kinematic properties of these model galaxies have been compared with the observed ETG scaling relations, including the Fundamental Plane, the Kormendy relation, the mass-size relation, rotational support, and isophotal shapes; some collapses produce systems with small disks which, when formed in pairs, can merge into ellipticals consistent with the observed relations [403]. Rotating disks can be formed in dissipative collapses, in contrast with those of the dissipationless collapses discussed above, which are characterised by strong radial anisotropy and prolate shapes, The central gas inflows arising in these simulations have furthermore been used to investigate the growth of supermassive BHs: although accretion onto the BH itself is not resolved, the central gas accumulation provides an estimate of the available fuel, and the resulting BH masses are consistent with the observed BH-host galaxy scaling relations [1319].

## 6.3 Tests using galaxy groups & clusters

**Contributors:** Francoise Combes, Jonathan Freundlich, Srikanth Nagesh

### 6.3.1 Planes of satellites

As already discussed in Sect. 3.2.1 and Sect. 3.2.2, in the MOND framework, the satellite planes of galaxies around the MW seem to have a tidal origin due to an encounter between MW and M31 between 7 - 11 Gyr ago [737]. Ref [402] run the first, self-consistent N-body simulation of MW and M31 interaction using PoR code. The authors show that the galaxies encounter only one pericentric passage ($d \approx 24$ kpc), which seems adequate to form a substantial tidal debris that then wraps around the two galaxies over time. The enhanced self-gravity in MOND results in the clumping of tidal debris, which the authors interpret as TDGs. It is important to note that the simulations do not include EFE from the large scale structure, which can potentially impact the orbital parameters by weakening the self-gravity of the galaxies. Building on this, [340] perform a hydrodynamical simulation of the MW and M31 interaction using orbital parameters that include reflex from LMC, EFE from large scale structure, and tidal forces from objects outside the Local Group. The authors show that their simulations accurately reproduce the current properties of the MW and M31, they also find tidal debris in both stars and gas that clump due to enhanced self-gravity. However, their simulations suffer from insufficient resolution to resolve individual remnants, interpreted as TDGs. Since they do not have star formation, it is difficult to compare the properties of TDGs with observed satellites. Both works demonstrate the significance of a past interaction between MW and M31 in generating the plane of satellites in the MOND framework. Looking ahead, such simulations should be run with higher spatial and mass resolution, including star formation and feedback which can allow for a detailed comparison with observations. A fully self-consistent simulation of the entire Local Group requires cosmological simulations in MOND, constrained as in the CLUES simulations [1320].

### 6.3.2 External-field effect in groups and clusters

As already discussed in Sect. 1.1.4, a peculiarity of MOND is that the non-linearity of the gravitational attraction results in a breach of the strong equivalence principle of GR, which notably manifests itself by the EFE. Namely, a system embedded in an external gravitational field stronger than its internal field should experience a suppression of the deviation from ND when the external field exceeds the critical acceleration $a_0$. Consequently, a rotationally supported (or pressure-supported) system orbiting a massive host or moving in a dense group or cluster environment should exhibit a lower rotational velocity (or velocity dispersion) compared to a similar system in isolation.

However, observations of UDGs in cluster environments have shown no such effect [291, 609, 1321]. Ref [609] discussed several options to alleviate this tension between the observed kinematics and the MOND predictions with EFE: (i) observations of UDGs may be biased towards objects further away from the cluster centre than it seems; (ii) observed UDGs may be falling into the Coma cluster for the first time before being disrupted by tides and still have internal kinematics that reflect their earlier, larger distance from the cluster center; (iii) they may be out-of-equilibrium objects whose stars have been heated up by tides, and gas stripped by ram-pressure; (iv) the stellar mass-to-light ratios may be higher in such objects or they could be embedded in an undetected baryonic DM; (v) the MOND effects may depend on the whole trajectory of the system, as can be the case in MI theories; (vi) the critical acceleration of MOND may depend on the potential depth;

and (vii) the EFE could be screened in galaxy clusters. Option (i) was deemed unlikely given the projected distances of the observed UDGs, but options (ii), (iii), (v) and even (vi) could be tested against numerical simulations. Note that the presence of so many UDG in clusters might be the clue for the existence of dark baryons that can solve the MOND-cluster conundrum [948].

Ref [158] simulated UDGs in a cluster potential in MOND using the PoR code to address options (ii) and (iii). On one hand, they found that tides are not sufficient to increase the UDG velocity dispersion without destroying the galaxy if the UDGs are initially at equilibrium in the cluster potential, including the EFE. On the other hand, simulated UDGs on first infall on radial orbits could retain their high velocity dispersion without being dispersed until their first pericentric passage. Hence, UDGs could in principle be out-of-equilibrium objects on their first infall onto the cluster in the MOND framework. But the parameter space and the implications of this could be explored more systematically. In particular, what would it entail for the accretion history of galaxies in a cluster like Coma? Is it compatible with other observables, e.g. the distribution of UDGs and their velocities? How would the EFE and tidal forces affect UDGs in the presence of substructures and other galaxies in the cluster environment? Simulations of such systems would be highly beneficial to address the issue of the EFE in rich environments in the standard MOND framework, e.g. with PoR. Extensions such as EMOND [399], where the critical acceleration $a_0$ is replaced by an acceleration $A_0(\Phi)$ that increases with the depth of the gravitation potential $\Phi$, could be implemented in PoR and other numerical codes without a major change in their architecture. A persistence of the EFE issue despite these numerical efforts would help guide future theoretical developments, e.g. with additional DoFs (as in Ref. [239]) that would be able to simultaneously account for the absence of EFE and the residual missing mass.

### 6.3.3 Dark baryons and sterile neutrinos in clusters

One solution to the problem of missing mass in clusters in the frame of MOND is to invoke dark baryons. Ref. [85] recognized that the problem involves mainly the center of galaxy clusters, where the gravitational acceleration is not small with respect to the critical $\mathrm{a}_0$. As mentioned above, the many UDG present in clusters point towards a more abundant population of destroyed ones, that could then provide the missing dark baryons [948]. Also, it has been proposed that massive elliptical galaxies in clusters could have formed with highly top-heavy IMFs. They would then leave a substantial mass in stellar remnants and metals, after the intense nucleosynthesis that occurred when galaxy clusters formed [356, 1322].

There could exist dark baryons in the core of clusters, even more concentrated than the assumed CDM or the visible IGM, without the need to have them in galaxies [169]. In galaxy groups, on the contrary, the acceleration is low (of the order of one percent of $\mathrm{a}_0$), and MOND is working rather well [75]. A non-zero neutrino density, however, is favored for the fit of rotation curves in the Ursa Major group of galaxies [1323].

Dark baryons are widely distributed. Only about 6% of baryons shine as stars and gas in galaxies [930]. From the Lyman-$\alpha$ forest in absorption in front of remote quasars, about 20-25% of baryons could be associated with ionized cosmic filaments. There is also a fraction of baryons in the WHIM at $10^5$-$10^6$K, however, the amount is very uncertain, between 5 and 75% [954, 1324–1326]. In summary about half of the baryons are not yet accounted for. Most of them are to be found in the cosmic filaments, in the IGM, but some could exist as cold gas in galaxies themselves [942, 1327]. No more than 10% of baryons could be found in galaxies, however, to avoid over-predicting the rotation speeds. The best fit of rotation curves and the BTFR is obtained when the surface density of the total gas is between 3 and 9 times the atomic gas alone [1328]. The addition of dark baryons would lead to a lower value of $a_0$ in galaxies by 25% [105]. Numerical simulations can test whether some dark baryons are favored or not, on a dynamical point a view. In the Newtonian regime with DM, the introduction of a dark baryonic gas, with a factor up to 5 between the total and atomic gas is realistic to reproduce the global behavior of the galaxy [1329]. It will be highly interesting to take into account the possible existence of dark baryons in the framework of MOND, both at galactic scales, and galaxy cluster scales.

**Evolution with redshift:** Cosmological simulations have tried to retrieve the RAR/MDAR of rotationally supported galaxies within the standard $\Lambda$CDM model [1330]. The RAR/MDAR is recovered but with a much larger scatter (see Sect. 1.1.9). Also, the BTFR does not have the same power-law slope: $\sim 3$ instead of 4 in MOND. In the simulations, the RAR is obtained locally at $z = 0$.

Different $\Lambda$CDM simulations, with different choices of star formation and feedback, may give different results. With the MassiveBlack-II simulations, for example, [390] find that radial accelerations contributed by baryonic matter only and by total matter are highly correlated, with only small scatter around their mean. They find, however, that their RAR differs from that of the SPARC sample, and can be described by a simple power law in the acceleration range they are probing. Other simulations such as the MUGS2 series for example [376] find that the slope of the low-acceleration branch of their RAR evolves with redshift. At $z = 0$, they reproduce the RAR with small scatter, and interpret this relation as a consequence of dissipative collapse of baryons. At higher redshifts ($z = 0.5$ to 2), the curve $g_{obs}$ rises above the RAR, in the low acceleration end of the relation, because of intense feedback that depletes galaxies from their baryons.

When the relation between the total gravitational acceleration $g_{\rm tot}$ and the baryonic one $g_{\rm bar}$ is computed at higher redshifts, and fit with the formula [1331]:

$$g_{\rm tot} = \frac{g_{\rm bar}}{1 - e^{-\sqrt{\frac{g_{\rm bar}}{a_0}}}}$$

CDM simulations reveal an $a_0$ increasing with redshift by a factor 3 from z=0 to z=2.3, meaning that the need for DM is increasing at high redshift [1330]. Cosmological simulations should be performed with MOND at high redshift, to compare and try to disentangle the two models.

The MOND constant $a_0$ is numerically close to the current expansion rate of the universe ($a_0 \approx cH_0/(2\pi)$). This suggests $a_0$ might decrease as the universe ages. In the deep-MOND regime, a decreasing $a_0$ leads to predictable, uniform changes called adiabatic scaling laws [1332]. The system expands with size $\propto a_0^{-1/4}$, the internal orbital velocities decrease ($V \propto a_0^{1/4}$), and the rotation drops as ($\Omega \propto a_0^{1/2}$). Interestingly, internal accelerations actually increase relative to the shrinking $a_0$, potentially pushing parts of the galaxy back toward standard Newtonian physics. The evolution is harder to estimate, when part of the system becomes Newtonian. These mixed-regime effects are complex and require advanced numerical simulations to fully understand, see also Sect. 6.4.2.

**Central galaxies in galaxy clusters:** The dynamics of galaxy clusters have been studied over more or less virialised systems, by computing the dynamical mass assuming hydrostatic equilibrium of the X-ray gas, or through galaxy velocity distributions [115]. Both techniques converge in relaxed clusters, but unrelaxed or low-richness systems have systematically larger total dynamical masses than X-ray derived masses by 50%. Although the central accelerations are about 10 times below $a_0$, dark baryons or sterile neutrinos are required to account for the cluster dynamics with MOND.

When plotted against the acceleration of visible baryons, the dynamical acceleration is located above the RAR relation, as discussed in Sect. 3.2, see Fig. 30 [112]. The introduction of dark baryons towards the center may solve the problem, in translating the observed points to the right of the diagram, since the actual $g_{bar}$ is then higher for a given $g_{obs}$. In addition, it will solve the outer parts equilibrium, since baryons are missing in the standard CDM scenario.

A similar figure has been obtained using weak-lensing reconstruction, assuming spherical symmetry by [114] (e.g., their Figure 15). They focus on lower accelerations, but not higher ones. These low accelerations correspond to the outer parts of the cluster. Since the gas mass profiles are poorly constrained at large radii, it is unclear whether the galaxy clusters reach the universal cosmic baryon fraction, as expected in the CDM model. In any case, within the MOND framework, there is no baryon fraction to satisfy locally, only a global universe content.

The RAR in galaxy clusters was simulated within the frame of standard CDM in Ref. [1333]. The CDM simulations, as seen in Fig. 54, succeed quite well to fit the observed RAR in CLASH galaxy clusters from [301]. The strong acceleration regime near the BCG is well reproduced due to the high DM concentration in the cluster center, corresponding to the cusp feature of CDM halos [33].

From the observed $g_{obs}$, as in Fig. 54 it is possible to study the spatial distribution of the missing matter[169]. The result is a physical density profile with an inner core and an outer $\mathrm{r}^{-4}$ decline, within 1 Mpc. At larger radii, the fit is less satisfactory but this may be explained by the combination of the MOND EFE and the possible out of hydrostatic equilibrium state of the outer gas. The missing mass must be more centrally concentrated than the hot ICM.

Ref. [1334] have stacked thousands of central galaxies, either star forming or not, to compute their gravitational potential, through both satellite galaxies kinematics and galaxy-galaxy-lensing. Assuming spherical symmetry and no DM, they can apply QUMOND equations to derive the density of dark baryons, once they have subtracted the visible ones (stars, cold and hot gas). Assuming the missing mass distributed azimutally as the hot component, they find a density of hot gas which is decreasing with radius faster than the visible hot gas, which requires that the dark baryons are more concentrated. The derived rotation curves are flat up to 200 kpc. Also there is a good correlation between the mass of baryons and the velocity dispersion of satellites, reminiscent of the Tully-Fisher relation.

To probe the realism of this hypothesis, multi-phase hydro simulations should be performed of the center of a galaxy cluster, with a cold component made of compact clouds of molecular hydrogen, encountering few collisions per crossing time. The clouds are distributed in a fractal structure, with the smallest size clouds being optically thick to their own radiation. They exchange energy with the rest of the gas only via their kinetic energy and collisions. In a collision, clouds lose a fraction of their mass at the interface, but this is compensated through gas accretion in the cooling flow from the intermediate radii of the cluster. The surface filling factor of these clouds can be much below 1% [942]. Given the extreme spatial resolution to simulate such a component, some sub-grid recipes should be adopted [1329]. Collisions of such gas clouds would also transfer their kinetic energy into heat of the gas, addressing some of the cooling flow problem [85].

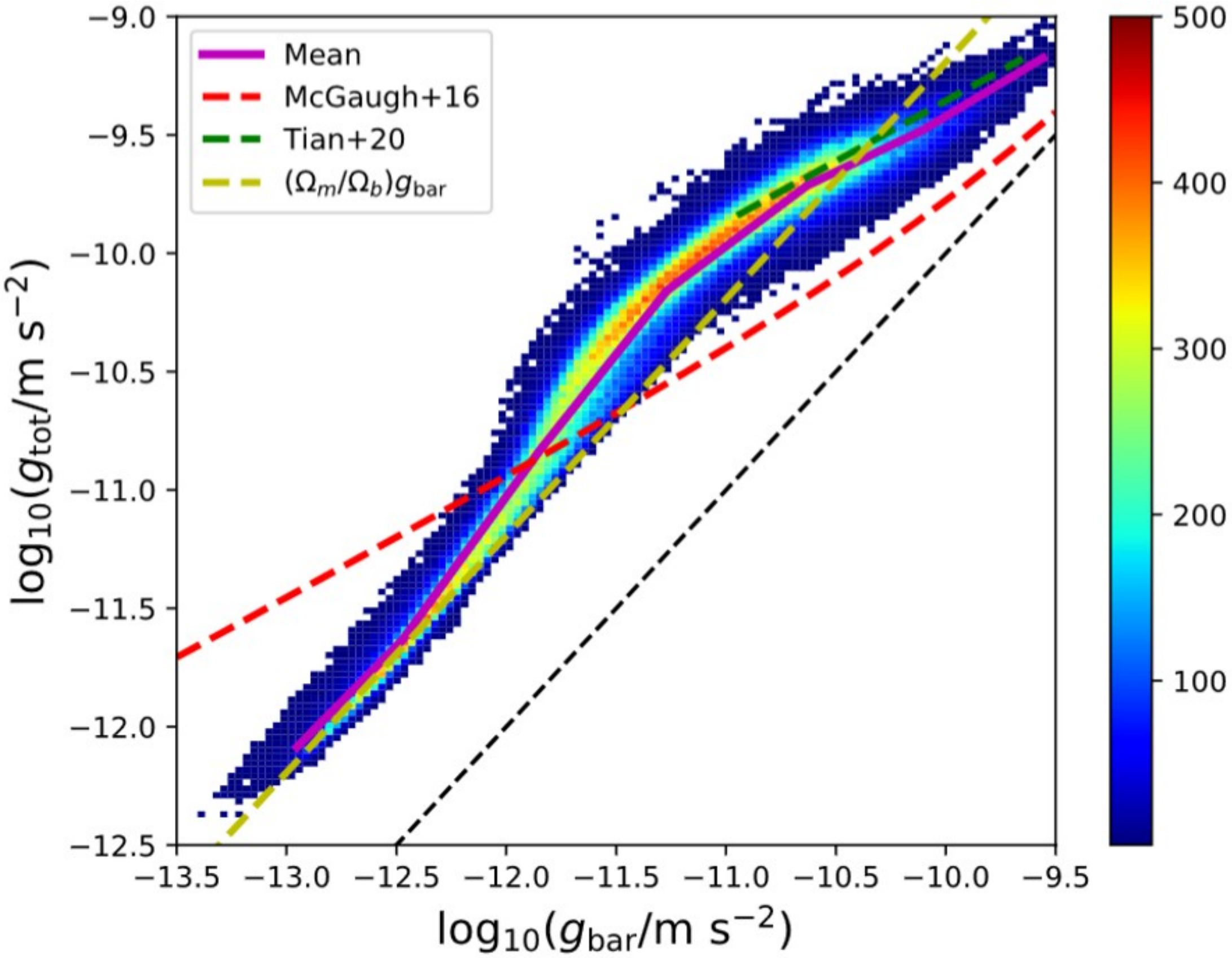

**Figure 54:** Number distribution (color scale) of the baryonic and total accelerations ($g_{\text{bar}}$, $g_{\text{tot}}$) derived from CDM simulations [1333]. The magenta solid line represents the mean $g_{\text{tot}}$ as a function of $g_{\text{bar}}$ for the CDM simulation. The red dashed line shows the MOND RAR relation [56, 107]. The yellow dashed line shows the linear relationship $g_{\text{tot}} = (\Omega_m/\Omega_b)g_{\text{bar}}$ corresponding to the total-to-baryon cosmic density ratio. The green dashed line is the best-fit RAR observed for 20 high-mass galaxy clusters in the CLASH sample [301]. The black dashed line shows the one-to-one relation. Reproduced from Ref. [1333].

Addition of light sterile neutrinos (11 eV) has also been invoked to solve the problem of MOND in galaxy clusters [962, 963]. Apart from the non-satisfying issue to add another unseen DM particle, it has the problem of not being able to concentrate in a restricted region in the cluster center, but on the contrary this component is diffuse at inter-galactic scale. The main advantage of sterile neutrinos is that they allow to fit the CMB anisotropies, and to carry on cosmological MOND simulations [964]. They show that structures form rapidly, even more than in the standard CDM picture, although the number of very rich clusters is overpredicted while the number of lower mass clusters is seriously underpredicted. The spatial resolution is not enough to check the radial distribution of components in comparison with observations [966]. The first cosmological hydrodynamical simulations with MOND, assuming that $a_0$ does not vary with redshift, have been carried out with the PoR with the 11 eV neutrinos as HDM [929]. Since HDM replaces CDM, the structure formation is top-down, instead of bottom-up. The filamentary cosmic web is reproduced (cf Fig. 55), there is however an over-production of massive structures, and they form late at z$\sim$ 4, contrary to JWST observations. The fraction of neutrinos decreases with scale, to reach zero at galaxy scale, as expected. Structures form through gas accretion more than through mergers, in these simulations. One of the main difficulties of these MOND cosmological simulations is to fix initial conditions. These cannot be the same as those used for ΛCDM simulations, since the cosmological parameters are not the same. With light (11eV) sterile neutrinos and HDM, the parameters depart significantly from the standard values, with a lower $H_0$ (56 km/s/Mpc) and higher total mass density $\Omega_m$ (0.5) [1268]. A larger number of simulations should be made with the hot neutrino model, but also with other recently proposed models such as AeST (see Sect. 5.4).

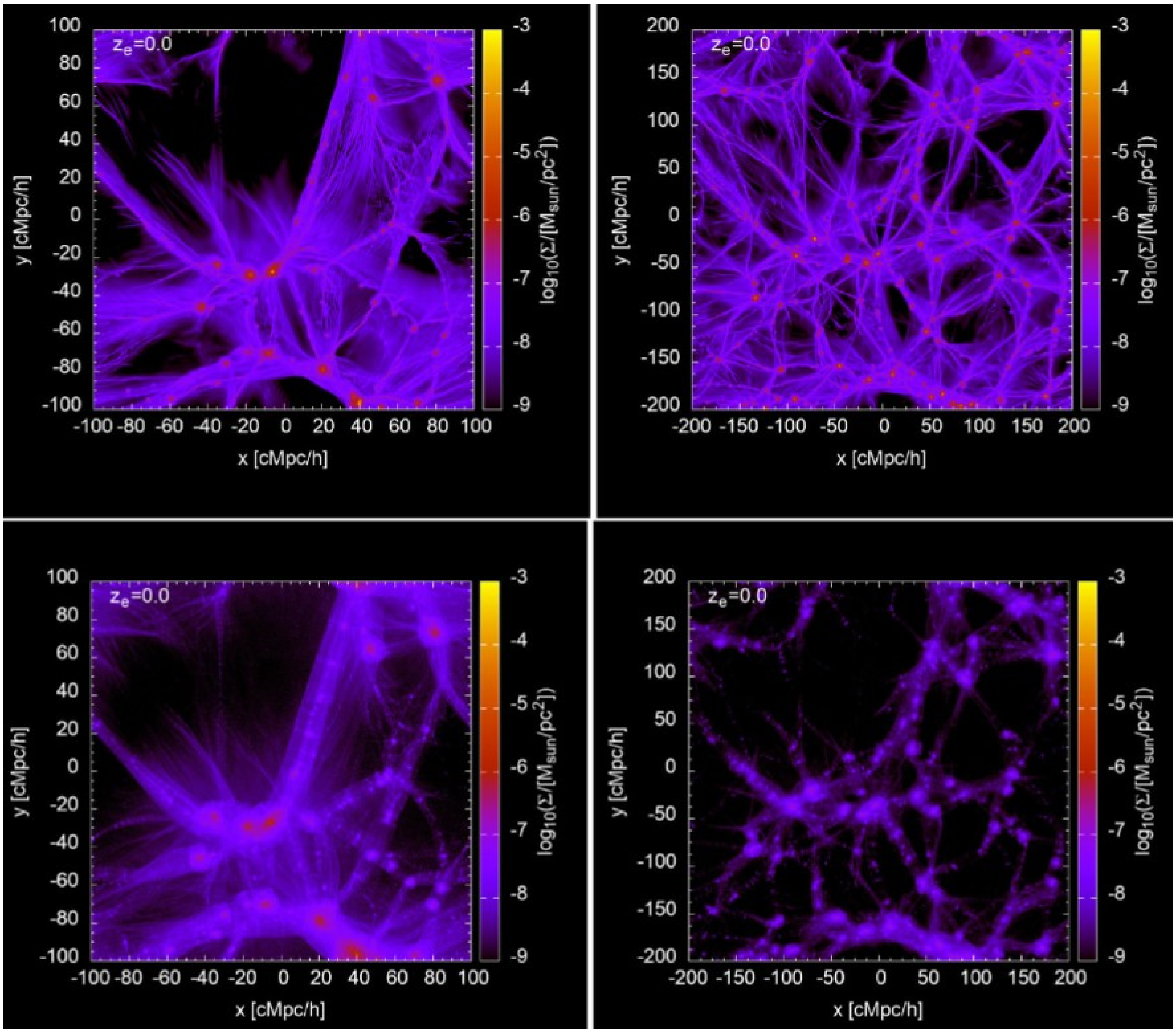

**Figure 55:** Formation of the large-scale structure in $\nu$HDM cosmological simulations. Top panels: Baryonic surface density at $z = 0$ for two models, with the mass of the sterile-neutrino particle in the simulation of $0.65 \times 10^{10}$ $M_\odot$ (left) and $5.21 \times 10^{10}$ $M_\odot$ (right). Bottom panels: Same as the top panels but for the neutrino surface density in these two models. Adapted from Ref. [929].

## 6.4 Tests on cosmological scales

**Contributors:** Nikolaos Samaras, Graeme Candlish, Øyvind Christiansen, Francoise Combes, Luc Blanchet

Until very recently, it was not possible to model the early universe with baryons only. Observed density fluctuations at recombination are so weak that DM without any interaction with photons is necessary to produce collapsed structures earlier. The Doppler acoustic peaks, and in particular the third one was a challenge, as well as the power spectrum of initial large-scale structures. The first attempts at simulating cosmic structure formation under the influence of MOND provided some insights into the non-linear clustering behaviour of MONDian objects [188–190]. They were still based on gravity only, without the physics of baryons, and under rather unrealistic assumptions, in particular incoherent initial conditions, and an open hyperbolic model with 5% of baryons, and $\Omega_\Lambda = 0$.

To be able to test more realistically the feasibility of structure formation with MOND gravity and their evolution, it was necessary to rely on some sort of DM in the form of light sterile neutrinos in the mass range 11-300 eV. Simulations within this framework, called $\nu$HDM, have produced some insights in the issue, and revealed what were the successes and failures. They are described in the next subsection, and should be interpreted as a first attempt to explore structure formation involving MOND gravity.

Running cosmological simulations in MOND is still a difficult challenge. The setting of the initial conditions depends on the parent relativistic theory, the growth of structures is immediately non-linear, and the simulations have to start just at recombination. Moreover, the hydrodynamics of the baryons have to be deeply understood and modelled completely, since they are the only source of gravity.

Next will be presented relativistic theories leading to MOND in weak-field quasistatic situations. They are extensions of GR, like AeST and Khronon. They share the oscillating behavior problem, and realistic (not only spherically symmetric) numerical simulations have not yet begun.

### 6.4.1 Large-scale structure

**Cosmic structures with neutrinos and MOND:** Addressing cosmology in MOND [179, 1335] has been a challenge ever since its inaugural mathematical conception. The role of the CMB temperature fluctuations and the missing mass (or gravity) on the scale of galaxy clusters [84] continue to be the two main enigmas. Although separate authors have pursued ideas with varying IMF [356, 1322, 1336] to approach the mass deficit in gas-rich, X-ray emitting clusters of galaxies, hybrid cosmologies (MOND gravity and some kind of DM particle) can offer their insight to probe the formation and the evolution of the most massive cosmic objects. Radical modifications on the cosmology find interestingly MOND-like behavior [1337], when studying the large-scale structure.

According to a conservative hybrid scheme, the Big Bang initial singularity, the cosmological inflation, along with the FLRW metric are kept in place. In the $\nu$HDM cosmology (likewise in its optimized version called opt-$\nu$HDM model), a light sterile neutrino as neutral fermion with zero chemical potential $\mu_{\nu_s} = 0$ is assumed, in order to bridge the apparent discrepancy of the predicted MOND dynamical mass and the observed mass in clusters that Sanders had discovered [296]. The sterile neutrino $\nu_s$ is designed to be a thermal relic without having experienced any Boltzmann suppression (exponential decrease of the particle number density as the Universe expands). It is relativistic only until recombination ($\Omega_b + \Omega_\Lambda \ll \Omega_{rad} + \Omega_{\nu_s}$) and it is later on contributing to the total matter density as an extra matter component ($\Omega_m = \Omega_b + \Omega_{\nu_s}$). It is right-handed in addition to the three already existing active ones ($\nu_e, \nu_\mu, \nu_\tau$), mainly motivated as ordinary neutrinos interchange their masses while they propagate.

The precursor $\nu$HDM cosmological model, based on MOND-gravity, with sterile neutrinos of rest-mass 11 eV allows the examination of the gravitational collapse in a top-down scenario (huge over-densities form first and afterwards they fragment to smaller ones) under MOND. Angus and collaborators [965, 966] have firstly carried out simulations with a cosmological particle-mesh N-body code to inspect structure formation with MOND and light sterile neutrinos (of mass $<$ keV). They have found that the existence of low-mass galaxy clusters requires a sterile neutrino mass larger than 30 eV, but even then, and whatever the primordial power spectrum normalization adopted, the model over-produces the number of high-mass galaxy clusters.

In succeeding hydrodynamical adaptations, workers [929, 1263] have managed to model immaculately the cosmological web, relying on the $\nu$HDM model. The large-scale distribution of the matter in the simulation box was an encouraging outset of MOND-based hybrid cosmologies, although the emergence of unrealistically massive clusters was not alleviated by modest feedback. Russell et al. [1338] recently showed that the $\nu$HDM scenario can produce vast matter anisotropies, without providing a valid resolution to the Hubble tension.

The optimized version of the model is able to provide an almost perfect fit to the CMB power spectrum, paving the way to conduct numerical experiments with realistic initial conditions. Notably, MOND simulations in the past used to rely either on $\Lambda$CDM initial conditions or on unrealistic ones [188, 189], those being arbitrarily perturbed density and velocity fields. Given the limitations on resolution and depending on the targeted scales, the well-studied $\Lambda$CDM TNG-runs [1339] are no longer necessary for picking up massive objects ($M \gtrapprox 10^{11.5} M_\odot$) and examining their evolution, since hybrid products should be more MOND-relevant. Let alone, $\Lambda$CDM and MOND have never been commensurable [46]. Hence, the pipeline is now established to investigate the behavior of QUMOND on various box sizes, with available multiple feedback mechanisms (cooling/heating, SN). Not to be overlooked that regarding the possible additional effects, the inclusion of the EFE in a cosmological simulations has never been studied before in a similar context and the supplementary simulations will extend the understanding on the topic.

Elementary work on the properties of the gravitational bodies of the $\nu$HDM simulations are shown in Fig. 56. The simulation outcomes are compared to the galaxy clusters from the SRG/eROSITA (Spectrum-Roentgen-Gamma / extended ROentgen Survey with an Imaging Telescope Array) catalog [1340]. The observations are depicted with black and gray dots for the gas and the total mass, respectively. Trying to comprehend the role of the sterile neutrinos and the baryonic gas in each of the simulated objects under QUMOND, the AHF [1341] has been used to detect bound structures inside the cosmological volume. The software gives the option to focus the overdensity calculation on a specific particle type; that means only on baryonic gas or on the DM particles plus the associated gas mass. When spherical over-densities ($\rho_{\text{vir}} = 500 \times \rho_{\text{crit}}$, where $\rho_{\text{crit}} = \frac{3H_0^2}{8\pi G}$ and $H_0^{\nu\text{HDM}} = 67.4$ km/s/Mpc, $H_0^{\text{opt-}\nu\text{HDM}} = 55.6$ km/s/Mpc) are calculated based on the sterile neutrino mass and on the gas mass, the number of identified bound objects is 2 orders of magnitude more ($N \approx 15,000$) than those which are only based on gaseous ones ($N \approx 50$). The small colored circles show the gas mass of the bound objects, and the bigger ones represent the total mass (gas plus sterile neutrino mass). The red circles refer to the $\nu$HDM model, and the green ones to the opt-$\nu$HDM model.

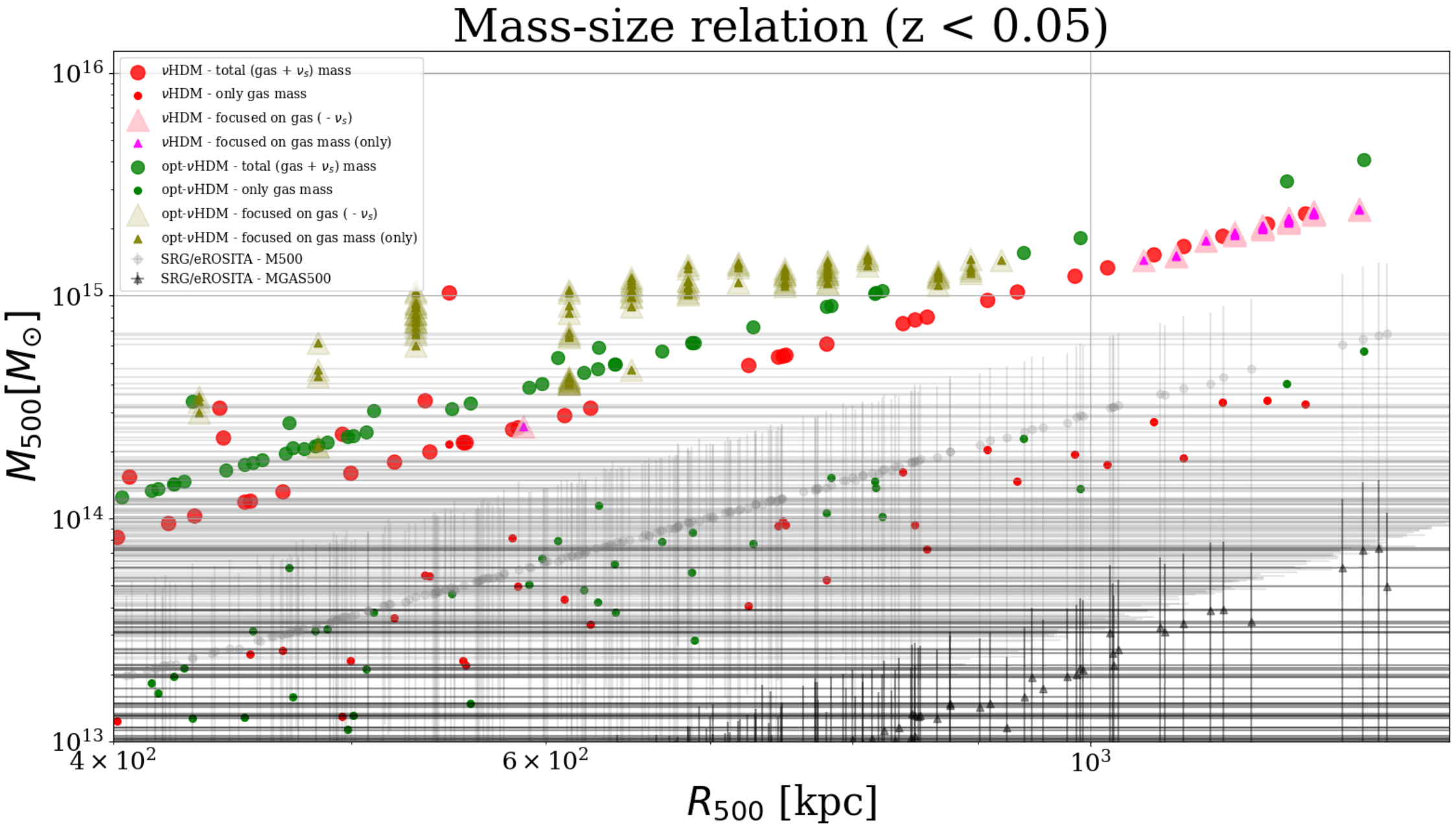

**Figure 56:** Preliminary results on the mass-size relation based on hydrodynamical simulations with QUMOND gravity and sterile neutrinos compared against the SRG/eROSITA X-ray data at $z < 0.05$. The observations are galaxy clusters of the all-sky survey [1340] as black (for gas mass) and gray (for the total mass) points with asymmetric error-bars through Newtonian weak-lensing analysis. The $\nu$HDM model ($\Omega_m = 0.3$, $H_0 = 67.4$ km/s/Mpc) is in red, and the opt-$\nu$HDM model ($\Omega_m = 0.49$, $H_0 = 55.6$ km/s/Mpc) is in green. The small (red and green) circles represent the gas mass. When the sterile neutrino mass is added, the bigger colored circles are obtained for both models, if the AHF conversion of the PoR data takes into account both gas and sterile neutrino masses. The (pink and olive) triangles rely exclusively on the gas mass after the sterile neutrino mass is chosen to be totally disregarded by the AHF conversion. The fact that the small (pink and olive) overlap with the bigger triangles (with the similar color) for both models is a consistency check that AHF restricts the mass calculation on the gas particles. The figure reveals a systematic disagreement between the SRG/eROSITA observations and the total MOND dynamical mass [296].

Moreover, as a consistency check, we re-run the AHF, with the sterile neutrino mass being neglected in the overdensity calculation for both cosmological models. In this case, the dynamical mass of the bound objects is based only on the gas mass, and therefore the two separate AHF output columns (total mass and gas mass) have the same value. Thus, the small triangles overlap with the big ones for both models. We restrict all the samples to $R_{500} > 400$ kpc and to the present-day Universe ($z < 0.05$). The systematic offset between the simulated gas mass and the observed one, as well as the simulated total mass and the observed total one, should be investigated further (see also Samaras & Kroupa 2026, currently under review). Importantly, the observational total mass “M500” (intra-cluster mass plus DM mass) should be taken with a grain of salt, since the SRG/eROSITA mass function is calibrated, assuming that the gravitational potential provided by the DM halo is balanced by thermal pressure [1342, their section 3].

Concerning the underlying physics of the simulated developments, deep analysis of the morphology of the cosmological filaments, their length, size, mass and temperature will be a straightforward starting point. The gravitation attraction of the gas to the nodes of the cosmic crossroads and their redshift evolution invited wider tests. The inability of the $\Lambda$CDM model to account for the enormous matter anisotropies, such as the local Keenan-Barger-Cowie void [225, 227] and the bulk flows [1343, 1344], makes imperative an investigation based on MOND.

In conjunction, earlier theoretical estimations have demonstrated that in MOND, voids are bigger and emptier than in the $\Lambda$CDM model. Focused simulations (zoom-in) and analysis (void-finders) need to be realized. Accounting for the possible connection of a far-reaching ($\approx 600$ Mpc long in diameter), local under-dense region and the Hubble tension [242, 1345], the $\nu$HDM model can give immediate explanations [226] to modern questions of Cosmology. The neat formation of the cosmic web was well performed in $\nu$HDM simulations, but the scale of homogeneity between $\Lambda$CDM and $\nu$HDM model is to be studied.

Furthermore, software-wise, a specialized MOND version of a finder of bound objects will be vital. Standard halo finders (e.g., MHF [1341], AHF [1346], and ROCKSTAR [1347]) seek for spherical over-densities, collapsing under Newtonian gravity. In contrast, gravitationally bound objects under MOND will have to be hunted in vast volume hydrodynamical simulations. Biases against low-mass objects are likely to occur, wrongly neglecting smaller bound objects [929, section 2.5]. Major revisions (if not, invention of new programs) are required intending to delve into the formation of the building blocks of the Universe.

Nonetheless, the hybrid models are significantly less developed than Khronon or AeST theories [240, 1348]. The background evolution (perturbations) are encoded in the FLRW metric, artlessly mimicking the $\Lambda$CDM expansion history (although, Einstein-Aether cosmologies can also follow the FLRW metric [1349]). Combining MOND with a cold/warm/hot DM particle is a potential intermediate solution to comprehend and recognize the effects of both (MOND and sterile neutrinos) on the evolution of the cosmic entities but amalgamated ideas suffer from the well-known dynamical friction [796, 804] and other DM problems [1350].

More particularly, the existence of sterile neutrinos of right-handed chirality, to explain the DM, experiences several issues. There are constraints on their mass, accounting with the rest left-handed neutrinos, for them to exist; their mixing with active neutrinos is the source of radiative decay and emission of observable X-rays [1351]. Those sterile neutrinos could be detected by KATRIN experiments [1352]. The possibility was also considered that the right-handed sterile neutrino is a five-dimensional state propagating along a micron-size extra dimension [1353].

**Power-spectra in MG simulations:** It is usually more important for the numerical works to tune the cosmological parameters in order to fit the input power spectrum as *Planck* CMB. However, a secondary test to probe the large-scale structure is the examination of the output (resulted) power spectrum of the simulations. The calculations should be contrasted against standard $\Lambda$CDM model predictions (also acclaimed as success of the concordance model). The fundamental physical reasons of the MOND surplus $P(k)$ behavior on the corresponding scales is to be uncovered.

As previously discussed, the $\nu$HDM model may not constitute a full fledged theory but it can provide an estimate of the excess of the gravitational potential compared to the standard Newtonian one. We emphasize that the classical gravity is inadequate on the galaxy scales ($k > 10^{-2}\ h/\text{Mpc}$), hence the demand of additional (dark) matter. By looking at Fig. 57, the power spectrum is portrayed at $z = 0$ by different simulations and techniques. It is mathematically defined as: $< \tilde{\delta}\left(\vec{k}\right) \tilde{\delta}\left(\vec{k'}\right) > = (2\pi)^3 P(k)\, \delta^3\left(\vec{k} - \vec{k'}\right)$, where $\tilde{\delta}$ is the Fourier transform of the density contrast field $\delta(\vec{x})$, $\delta^3$ is the Dirac delta function and $k$ is the wavevector. The dimensionless (total) matter density contrast (field) is: $\delta(x) = \frac{\rho(x) - \rho_0}{\rho_0}$, where the matter density field is $\rho(x)$ and the mean matter density being $\rho_0$.

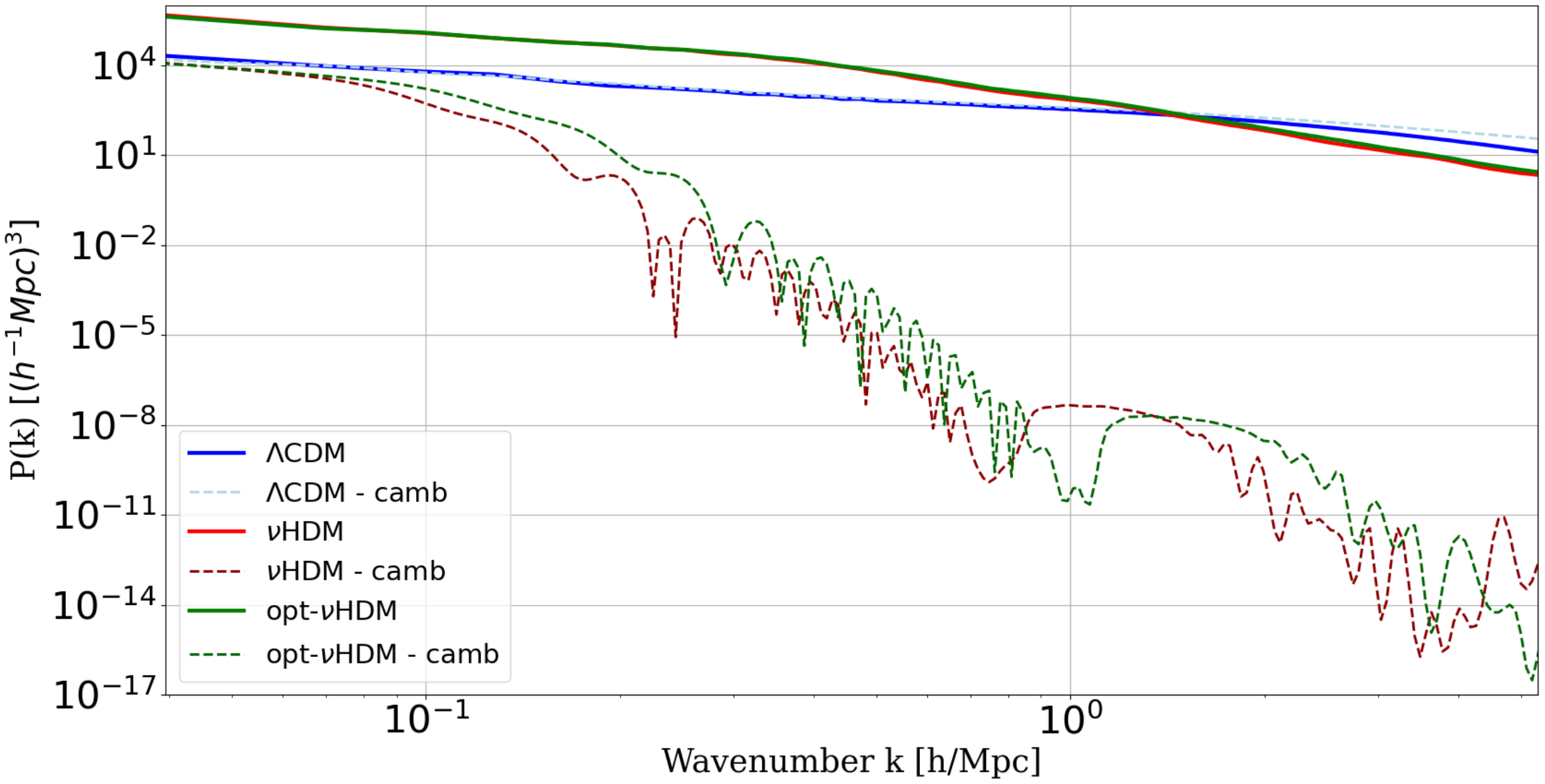

**Figure 57:** Preliminary results of the total matter power spectrum at $z = 0$ of 3 different cosmological models (full lines). Comparisons with the output of linear structure formation calculated by CAMB (dashed lines). The contrast between the inclusion of the non-linear hydrodynamical and N-body calculations is evident by 10 orders of magnitude at scales $k \approx 1$ h/Mpc. The hybrid MOND models with sterile neutrinos $\Omega_m^{\nu\text{HDM}} = 0.3, \Omega_\Lambda^{\nu\text{HDM}} = 0.7$ (in red) and $\Omega_m^{\text{opt-}\nu\text{HDM}} \approx 0.5, \Omega_\Lambda^{\text{opt-}\nu\text{HDM}} \approx 0.5$ (in green) manifest systematically more power in large scales ($k \lesssim 1$ h/Mpc) with respect to the standard ΛCDM model (in blue). The suppression of power in scales of $k \gtrsim 1$ h/Mpc is caused by the sterile neutrino streaming property. Although it is not reheated after recombination, its light ($m_{n_s}^{\nu\text{HDM}} = 11$ eV and $m_{n_s}^{\text{opt-}\nu\text{HDM}} \approx 13$ eV) but massive configuration erases all the collapsing structures below its free-streaming length $\lambda \approx 3$ Mpc/$h$. The blue solid line of ΛCDM is calculated by PySCo (N-body) (Sect. 6.4.1). The $\nu$HDM red solid line and the opt-$\nu$HDM green line are calculated by PoR in a hydro mode. The oscillations (of the red and green dashed lines of the $\nu$HDM and opt-$\nu$HDM model respectively) are caused by the gravitational interaction between the baryons and sterile neutrinos in intermediate and small scales while baryons collapse under MOND gravity and sterile neutrino fragment into less and less dense regions. On the other hand, the CDM component of the ΛCDM model has no oscillations because of its collision-less nature. Adapted from Ref. [1263] and Ondro & Samaras (in prep.).

The blue line is the standard ΛCDM model by CAMB which is often used as initial conditions for simulations. The difference is minimal between the blue and the light blue dashed line which is based on fast N-body integrations by PySCo (Sect. 6.4.1) with $N_{part} = 256$. Enlarging the figure to smaller scales shows the augmentation of power because of the gravitational collapse (the light-blue-colored line includes under-forming non-linearities, while ΛCDM blue line by CAMB as a traditional Boltzmann solver, does not). The hybrid models on their behalf, the $\nu$HDM and the opt-$\nu$HDM model, appear more vigorous against the ΛCDM model on the larger scales ($k < 1h$/Mpc). This is an unequivocal outcome of the MOND boosted gravity (combined with the sterile neutrinos). Marginal discrepancies are present between the hydro models (solid red and green lines) by PoR (Sect. 6.4.1) and the N-body integrations (dashed red and green lines) by PySCo. On the high-$k$ end (small scales, $k = \frac{2\pi}{\lambda}$), the MONDian models drop intriguingly below the ΛCDM model, because of the sterile neutrino free-streaming length.

Additionally, the striking gap of 10 orders of magnitude of the predicted power is the consequence of the gravitational collapse under QUMOND, which is not accounted by CAMB (dashed lines), since the program is mainly utilized to produce the initial conditions for the subsequent simulations. One should consider that the CAMB dashed (red and green) lines for both hybrid models do not accommodate any MOND effect and thus lack of (a lot of) power. It is simply the development of the light sterile neutrino ($m_{\nu_S} \approx 11\mathrm{eV}$) with ND. Without the MOND gravity, it will not grow any matter perturbations; the oscillations die out with less and less power to galaxy cluster and groups scales.

On the scales relevant for ($10^1 > k[h/\mathrm{Mpc}] > 10^0$), these oscillations of the HDM models are foreseen, as the sterile neutrino oscillates in a collapsing gravitational well, intensely interacting with baryons, contrary to the long-established collisionless CDM paradigm. The oscillations are of insignificant power ($10^{-2} > P(k) > 10^{-11}$) under Newtonian gravitation, which translates to mere formation of structure. The oscillations are also present in the transfer function ([1268]) of the density and the velocity of the baryonic and the sterile neutrino parts. Regardless, the redshift evolution of the power spectrum in the course of the simulations and possible systematic excess in opposition to the ΛCDM counterpart at high scales (lower $k$) would be anticipated.

Besides the differences between the models and the divergence between the N-body and hydro runs, convergence between the simulations is to be achieved but not yet tackled. Resolution limitations, especially for the smaller scales ($k > 1h/\mathrm{Mpc}$) are also expected. Finally as a remark, the nature of these sterile neutrino oscillations has only a little to do with the oscillating behavior in Aether Scalar Tensor (AeST, see below).

### 6.4.2 Early universe and cosmology

Efforts have been carried out in the past in order to fit the CMB power spectrum with a MOND-like baryon-only universe [180], but these relied on early CMB experiments [1354]. A baryon-only universe correctly predicted the ratio of the first-to-second CMB peaks, but predicted a third CMB peak lower than the second one [1355]. Subsequent CMB missions, in particular the Planck mission [1356], revealed that the third peak is as high as the second peak. This is a problem for the initial MOND model. Later work [1119] initiates the attempt to develop a mathematical GR extension to reproduce the MOND phenomenology at the weak-field limit. As such, relativistic extension of MOND can reproduce the ΛCDM expansion history. In such hybrid schemes, it should be further explored whether the scale of the baryonic acoustic oscillations overlaps to the ΛCDM prediction at about 150 Mpc.

**Oscillating behavior in spherical symmetry (AeST & Khronon theory):** While the AeST introduced by Ref. [239, 1348] proposes solutions and good fits to the CMB anisotropies and reproduces the power spectrum for large-scale structures, the behavior of the theory in the weak-field regime is not yet worked out in general configurations. The work of Verwayen et al. in 2024 [1151] identifies in the simplified static spherical geometry three gravitational regimes: Newtonian, MOND, and a third regime, as oscillations in the gravitational potential, see Fig. 58. The spherical symmetry helps in ignoring the effect of the vector field, since the curl of the spatial vector vanishes.

The oscillatory regime appears beyond the MOND one, when the Newtonian acceleration is much lower than $\mathrm{a}_0$, or at very large distances from the central gravitational source. In this regime, not only the gravitational force is lower than the Newtonian one, but can also become repulsive, in a spatial oscillatory way. The transition from Newtonian to MOND occurs as usual when the acceleration becomes comparable to $\mathrm{a}_0$, but the transition from the MOND and oscillatory regime depends on the mass distribution at the origin, and not only on the distance, for a given total baryonic mass [1151].

The Khronon theory [240] also exhibits a similar oscillating behavior of the potential (in the non relativistic limit) beyond the MOND regime. The oscillations in both AeST and Khronon theories are due to the fact that in the non-relativistic limit the theory reduces to a modified Helmholtz type equation instead of the modified Poisson equation or AQUAL for MOND (Sect. 5.4.3, Eq. (154)). The mass parameter $\mu$ which is responsible for the oscillations (actually this is an imaginary mass parameter) is a fundamental scale in the theory which is introduced to ensure the consistency of the cosmological solution with the standard model at large scales (see the section 5.4 for more details). The transition between MOND and the oscillating regime occurs at the radius $r_C \sim (r_M/\mu^2)^{1/3}$ where $r_M = \sqrt{GM/a_0}$ is the MOND radius. By adjusting the scale $\mu^{-1}$ to be large enough (for instance $\mu^{-1} \geq 1Mpc$ or even larger) the usual high-acceleration regime (GR) will be recovered, then followed at large distance from the galaxy by the MOND regime and at even larger distances (say $r > 100kpc$ or $1Mpc$) by the oscillating behavior (see the Fig. 2 in Sec. 5.4.3).

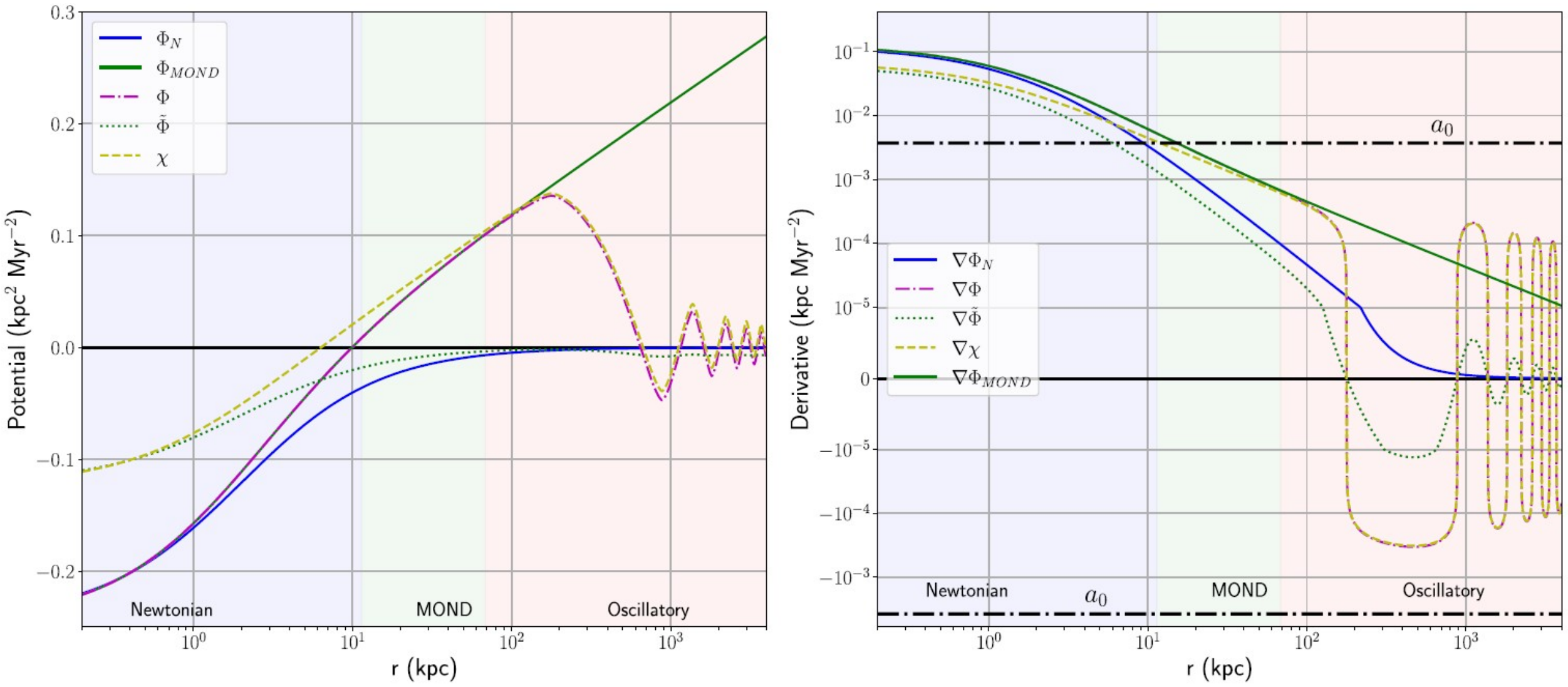

**Figure 58:** Illustration of the oscillation regime of the AeST theory. Left panel: Potential as a function of the distance to the spherically-symmetric source. Right panel: Corresponding forces, per unit mass. Reproduced from Ref. [1151].

Observations do not show evidence of repulsive forces at galactic scales, so certainly the oscillatory regime must be kept at very large scales ($>$ Mpc). However, the solutions depend on boundary conditions, and N-body simulations are required to investigate the consequences in large-scale structures, with non-linear regimes, and releasing all simplifying assumptions.

**Behavior in general configurations, and without symmetry:** To simulate the behavior of galaxy clusters in AeST, the first approximation is to keep the spherical symmetry, but consider an isothermal sphere. This represents the main baryon component, which is the hot gas in hydrostatic equilibrium. The situation is different from the bounded spherical source surrounded by vacuum, considered previously. The isothermal sphere reveals a more boosted gravity than in the MOND case, although it is not exempt from oscillatory behavior at large distances [886]. The derived RAR shows a bump at low accelerations, as was remarked by observations, as can be seen in Fig. 30. For the lowest accelerations, the AeST predicted RAR drops below the MOND curve, as if there was a negative phantom mass density. Overall, the predictions are in better agreement than MOND with observations. These encouraging preliminary results must be extended to more general configurations, without symmetry, through numerical simulations.

### 6.4.3 Relation between dark energy and MOND

Already in the first MOND developments, it was noticed that the critical acceleration $\mathrm{a}_0$ might be related to the Hubble-Lemaître constant $\mathrm{a}_0 = \mathrm{c}H_0/(2\pi)$ [8], and/or to the cosmological constant, $\mathrm{a}_0 \propto \Lambda^{1/2}$. The question of the variation of $\mathrm{a}_0$ with time or redshift has been mentioned, and cosmological simulations should take that into account, see also Sect. 6.3.3. An increase of $\mathrm{a}_0$ with redshift as a power law has been proposed, implying that galaxies of fixed baryonic mass rotate faster at a higher redshift. Existing cosmological simulations can be exploited to draw heuristic findings, inspiring for new simulations [1330, 1357].

### 6.4.4 Outlook

The MOND force successfully explains many features of galaxy dynamics (see Sect. 1 and Sect. 2), but reconciling it with the larger scales of galaxy clusters and cosmology has historically been difficult (see Sect. 3 and Sect. 5). This motivated the development of relativistic extensions of MOND designed to capture the appropriate phenomenology on those scales. As described in this section 6, two such models Aether-Scalar-Tensor (AeST) [239] and the Khronon [240] reproduce the CMB anisotropies while maintaining effective MOND-like force laws in the quasistatic, weak-field regime relevant to galaxies.

Unique and testable signatures of AeST and the Khronon are expected outside the quasistatic and symmetric regime or on quasinonlinear/nonlinear scales, where they remain largely unexplored and will likely require simulations to predict. In spherical quasistatic setups, AeST has been shown to produce oscillations in the gravitational potential in the outskirts of isolated densities [1151], whose prevalence and impact in more general matter configurations are still unknown. Similar oscillations are expected in the Khronon model [240].

Cosmological simulations will enable predictions for matter-halo statistics, weak-lensing spectra, other secondary CMB effects, and cosmic structure such as filaments and voids. Incorporating (magneto)hydrodynamics and baryonic processes will further connect dark-matter-like halos to observable galaxy clusters, allowing direct analogues of systems such as the Bullet Cluster or El Gordo (Sect. 3.2 and [342]) to be studied as an essential test of these theories.

The Khronon theory recovers the CMB anisotropies in linear cosmological perturbations by matching to the GDM model [1176, 1177]. However, there are specificities in this theory with respect to $\Lambda$CDM: the GDM in the Khronon has a time-dependent equation of state in the background (there are no pure dust solutions); the GDM in the Khronon theory is a specific non-adiabatic fluid with $k$-dependent sound speed and zero viscosity; there are no vector perturbation mode in the Khronon (since the Khronon is a scalar field). All these features should be revealed through numerical simulations.

Developing such simulations is therefore critical for AeST and the Khronon. Boltzmann codes for both models already reproduce CMB anisotropies [239, 240], and can be used to generate initial conditions for N-body or lattice simulations. The creation of dedicated codes will, for the first time, allow fully top-down simulations of a relativistic MOND-type theory consistent with cosmological data

On the side of hybrid cosmologies (MOND and sterile neutrino as Hot DM), they can in principle offer useful insights, making simulations with realistic initial conditions (matching the *Planck* CMB temperature fluctuation power spectrum) and relying on modern software for high-resolution hydrodynamical calculations. For all MOND-based approaches, the validity of the Planck CMB power spectrum as an initial condition needs to be reconsidered [1268]. For high-resolution simulations, the pipeline is mostly developed and competently adapted to the QUMOND gravity solver in order to tackle further gravitational experiments.

# 7 Epilogue

**Contributor:** Mordehai Milgrom

MOND is an ongoing research program; it is a paradigm still under construction, as demonstrated by the preceding sections. However, as also demonstrated, there are cogent reasons to believe that MOND's basic premises and its salient phenomenological features are correct. We shall conclude that MOND is basically correct if the following claims of the paradigm are vindicated: (a) The dynamical anomalies in galactic systems are not due to DM whose mass adds to that of known matter (baryons) to produce elevated, but standard Newtonian gravity. (b) A breakdown of ND and GR is responsible for the observed mass anomalies.[52] (c) This breakdown occurs at low accelerations, below some universal acceleration, $a_0$. (d) The acceleration constant $a_0$ is central to all this in the ways discussed above.[53,54]

New paradigms, even if they are initially rooted in phenomenology, usually turn out to have deep ramifications touching on the foundations of physics, far beyond their accounting for the phenomenology that led to them. Relativity has led to the realization that time intervals are observer dependent, and then to the notion that gravity is the effect of spacetime geometry, and that this geometry is dynamical. Quantum theory has brought the fall of classical determinism, entanglement of seemingly noninteracting systems, discreteness of allowed values of observables, the dual, particulate-continuous nature of matter, etc.

MOND too, while strongly rooted in phenomenology, is radically different, as a scientific paradigm, from standard dynamics with DM; its defining differences point to possibly deep ramifications that are not part of present mainstream dynamics.

In the case of MOND, the abolition of DM would, in itself, be a far-reaching implication – on a par with the abolition of the electromagnetic Aether by special relativity. It would, at the same time, imply a complete turn over of the standard model of cosmology. But MOND could have even deeper ramifications regarding gravity and/or inertia. Since MOND implies the breakdown of ND, it automatically implies the breakdown of GR.

The numerical coincidence of $a_0$ with cosmologically significant accelerations, Eq. (78), may be telling us that local dynamics and that of the Universe at large are tightly connected: Either they are both controlled by the same agent that leaves its mark in the form of $a_0$ on both, or the Universe at large is not only an arena for local dynamics, but it directly affects them. This would mean that local dynamics and cosmology cannot be treated as detached systems, but are part and parcel of the same physical system. This, in turn, raises the possibility that gravity and/or inertia as we now understand them are emergent, namely, not fundamental, but resulting from some more basic underlying cause.

Such a far-reaching conclusion – taken from the $a_0$-cosmology connection, which can also be expressed as $a_0 \sim c^2/R_U$, where $R_U$ is a cosmologically relevant length (e.g., the de Sitter length defined by $\Lambda$) – would be similar to the indication we have from the relation between the near-earth-surface, Galilei acceleration, $g$, the radius of the earth, $R_\oplus$, and the escape speed from the surface $V_{\rm e}$ : $g = V_{\rm e}^2/2R_{\oplus}$. In retrospect, this latter could have told us that the constant, $g$, and near-surface dynamics emerge from the more fundamental Newtonian gravity.

[52] This breakdown could be due to some yet unknown medium that effectively modifies the gravitational interaction between baryons.

[53] We are not adding the requirement of compatibility with some principles of relativity. These criteria are not listed here as requirements from a MOND theory, but as pieces of evidence required from Nature. And, if Nature does exhibit these pieces of evidence, it surly knows how to do the rest, even if we cannot show it the way.

[54] These are not criteria to be proven in absolute terms; it is possible, for example, that the nonexistence of DM will never be proven, just as the nonexistence of the Aether has not been proven.

If the surmise that the Universe at large strongly affects local dynamics – in the spirit of Mach's principle – is indeed correct, it will be a major turn in our understanding of these concepts, whatever the exact underlying mechanism may be.

The profound implications of quantum theory and of relativity had not been foreseen for years after the initial advent of these paradigms. It is also possible that MOND will bring with it such deep ramifications that are, for now, beyond our ken. We may then end up with a FUNDAMOND - a fundamental world view emerging from MOND - that looks very different from how we view MOND today, preserving perhaps only the skeleton facts described above as the most basic implications of MOND.

# Acknowledgements

The authors are grateful to the Lorentz Center (Leiden, The Netherlands) for hosting the workshop “MOND: Alternative paths in the dark matter problem”, during which some of us started conceiving and writing this white paper.

We thank David Merritt for helping us to appreciate, through his influential book “A philosophical approach to MOND”, that the scientific efforts described in this white paper should be viewed within the wide context of what can be called “the MOND research program”.

We acknowledge Robert H. Sanders for his major, lifelong contributions to MOND from multiple perspectives: theory, observations, and simulations. It is unfortunate that Bob could not contribute to the writing of this white paper due to personal reasons.

The MOND research program has largely benefited from the early involvement and central theoretical contributions of Jacob Bekenstein, who passed away in 2015.

This research has made use of NASA’s Astrophysics Data System Bibliographic Services.

# List of figures

# List of tables

# List of acronyms

AeST = Aether-Scalar-Tensor
AGN = Active Galactic Nucleus
AMR = Adaptive-Mesh Refinement
AQUAL = AQUAdratic Lagrangian
AU = Astronomical Unit
BCG = Brightest Cluster Galaxy
BH = Black Hole
BIMOND = BImetric MOND
BTFR = Baryonic Tully-Fisher Relation
CBE = Collisionless Boltzmann Equation
CDM = Cold Dark Matter
CGM = Circum-Galactic Medium
CMB = Cosmic Microwave Background
CSDR = Central Surface Density Relation
CPU = Central Processing Unit
DBI = Dirac-Born-Infeld
DDM = Dipolar Dark Matter
DE = Dark Energy
dE = dwarf Elliptical (galaxy)
dI = dwarf Irregular (galaxy)
DM = Dark Matter
DML = Deep MOND Limit
DoF = Degree of Freedom
DR = Data Release
dSph = dwarf Spheroidal (galaxy)
EFE = External Field Effect
EMOND = Extended MOND
ETG = Early-Type Galaxy
FLRW = Friedmann-Lemaître-Robertson-Walker
FMG = Full Multi-Grid
FIR = Far-InfraRed
GC = Globular Cluster
GDM = Generalized Dark Matter
GPU = Graphics Processing Unit
GQUMOND = Generalized QUasi-linear MOND
GR = General Relativity
GW = Gravitational Wave
HDM = Hot Dark Matter
HSB = High Surface Brightness
HVS = Hyper-Velocity Star
ICM = Intra-Cluster Medium
IF = Interpolation Function
IFU = Integral-Field Unit
IGIMF = Integrated Galaxy-wide Initial Mass Function
IGM = Inter-Galactic Medium

IMF = Initial Mass Function
ISM = Inter-Stellar Medium
LMC = Large Magellanic Cloud
LRG = Luminous Red Galaxy
LSB = Low Surface Brightness
LTG = Late-Type Galaxy
MASR = Mass-Asymptotic-Speed Relation
MDAR = Mass-Discrepancy Acceleration Relation
MDM = Modified Dark Matter
MG = Modified Gravity
MI = Modified Inertia
MOND = MOdified Newtonian Dynamics or MilgrOmiaN Dynamics
MPI = Message Passing Interface
MW = Milky Way
ND = Newtonian Dynamics
NIR = Near-InfraRed
NR = Non-Relativistic
opt-$\nu$HDM = optimized $\nu(y)$ Hot Dark Matter
PDM = Phantom Dark Matter
PM = Particle Mesh
PN = Post-Newtonian
PNe = Planetary Nebulae
PPN = Parametrized Post-Newtonian
QUMOND = QUasi-linear MOND
RAQUAL = Relativistic AQUAdratic Lagrangian
RAR = Radial Acceleration Relation
SFDM = Super-Fluid Dark Matter
SI = Scale-Invariant
SGL = Strong Gravitational Lensing
SMC = Small Magellanic Cloud
SN = Supernovae
TDG = Tidal Dwarf Galaxy
TeVeS = Tensor-Vector-Scalar
TRGB = Tip of the Red Giant Branch
TRIMOND = TRIpotential MOND
UDG = Ultra Diffuse Galaxy
UFD = Ultra Faint Dwarf (galaxy)
VGMOND = Variable-G MOND
WHIM = Warm-Hot Intergalactic Medium
YM = Yang-Mills
$\Lambda$CDM = $\Lambda$ Cold Dark Matter
$\nu$HDM = $\nu(y)$ Hot Dark Matter

# List of facilities, instruments, projects

ALMA = Atacama Large Millimeter/submillimeter Array
ANDES = ArmazoNes high Dispersion Echelle Spectrograph
APERTIF = APERture Tile In Focus
ASKAP = Australian SKA Pathfinder
AWES = APERTIF Wide-area Extragalactic Survey
BIG-SPARC = Broad Inventory of Galaxies with Surface Photometry and Accurate Rotation Curves
CLASH = Cluster Lensing And Supernova survey with Hubble
COIN-Gaia = COsmostatistic INitiative using Gaia
CONDOR = Cosmic Noon Disks with Observed Rotation
CSA = Canadian Space Agency
CSST = Chinese Space Station Telescope
CXC = Chandra X-ray Center
DDO = David Dunlap Observatory (Catalogue of Galaxies)
DES = Dark Energy Survey
DESI = Dark Energy Spectroscopic Instrument
DINGO = Deep Investigation of Neutral Gas Origins
DSA = Deep Synoptic Array
EDGES = Experiment to Detect the Global Epoch-of-reionization Signature
ELT = Extremely Large Telescope
eROSITA = extended ROentgen Survey with an Imaging Telescope Array
ESO = European Southern Observatory
ESA = European Space Agency
FLAMES = Fibre Large Array Multi Element Spectrograph
HARMONI = High Angular Resolution Monolithic Optical and NIR Integral-field spectrograph
HARPS = High Accuracy Radial velocity Planet Searcher
HyperLEDA = Hyper-Linked Extragalactic Databases and Archives
HSC = Hyper Suprime-Cam
HST = Hubble Space Telescope
JPL = Jet Propulsion Laboratory
JWST = James Webb Space Telescope
KATRIN = KArlsruhe TRItium Neutrino experiment
KiDS = Kilo-Degree Survey
KMOS = K-band Multi-Object Spectrograph
LADUMA = Looking At the Distant Universe with the MeerKAT Array
LIGO = Laser Interferometer Gravitational-wave Observatory
LSST = Legacy Survey of Space and Time
MACS = MAssive Cluster Survey
MATLAS = Mass Assembly of early-Type GaLAxies with their fine Structures
MeerKAT = “Meer” (More of) Karoo Array Telescope
MIGHTEE = MeerKAT International GHz Tiered Extragalactic Exploration
MIRI = Mid-InfraRed Instrument
MHONGOOSE = MeerKAT HI Observations of Nearby Galactic Objects − Observing Southern Emitters
MOONS = Multi-Object Optical and NIR Spectrograph
MOSAIC = Multi-Object Spectrograph for Astrophysics, Intergalactic medium, and Cosmology
MUSE = Multi-Unit Spectroscopic Explorer

NASA = National Aeronautics and Space Administration
NewAthena = New Advanced Telescope for High Energy Astrophysics
NGC = New General Catalogue (of Nebulae and Clusters of Stars)
NIKA = Néel IRAM Kinetic Inductance Detector Array
NIRSpec = Near-InfraRed Spectrograph
NOEMA = NOrthern Extended Millimeter Array
Pan-STARRS = Panoramic Survey Telescope and Rapid Response System
RGS = Reflection Grating Spectrometer
RST = Roman Space Telescope
SINFONI = Spectrograph for INtegral Field Observations in the Near Infrared
SDSS = Sloan Digital Sky Survey
SPT = South Pole Telescope
SRG = Spectrum-Roentgen-Gamma
SKA = Square Kilometre Array
SPARC = Spitzer Photometry and Accurate Rotation Curves
STScI = Space Telescope Science Institute
THINGS = The HI Nearby Galaxy Survey
UGC = Uppsala General Catalogue (of Galaxies)
VLT = Very Large Telescope
XMM = X-ray Multi-mirror Mission
XRISM = X-Ray Imaging and Spectroscopy Mission
WALLABY = Widefield ASKAP L-band Legacy All-sky Blind surveY
WISE = Wide-field Infrared Survey Explorer
WSRT = Westerbork Synthesis Radio Telescope
WST = Wide-field Spectroscopic Telescope
X-COP = XMM-Newton Cluster Outskirts Project
4MOST = 4-metre Multi-Object Spectroscopic Telescope

# List of numerical codes and simulations

AHF = AMIGA Halo Finder
AMIGA = Adaptive Mesh Investigations of Galaxy Assembly
CAMB = Code for Anisotropies in the Microwave Background
CLASS = Cosmic Linear Anisotropy Solving System
CLUES = Constrained Local UniversE Simulations
DICE = Disk Initial Conditions Environment
DYNAMITE = DYnamics, Age and Metallicity Indicators Tracing Evolution
EAGLE = Evolution and Assembly of GaLaxies and their Environments
FIRE = Feedback In Realistic Environments
FMG = Full Multi-Grid
HDBSCAN = Hierarchical Density-Based Spatial Clustering of Applications with Noise
IllustrisTNG = Illustris The Next Generation
INPOP = Intégration Numérique Planétaire de l'Observatoire de Paris
JAM = Jeans Anisotropic Modeling
MAMPOSSt = Modeling Anisotropy and Mass Profiles of Observed Spherical Systems
MHF = MLAPM Halo Finder

MLAPM = Multi-Level Adaptive Particle Mesh
MONDPMesh = MOND Particle Mesh
MUSIC = MUlti-Scale Initial Conditions
PoR = Phantom of Ramses
PySCO = Python Simulations for COsmology
RAyMOND = RAmses “y” (and) MOND
ROCKSTAR = Robust Overdensity Calculation using K-Space Topologically Adaptive Refinement